\documentclass[12pt]{article}
\usepackage{amsfonts}
\usepackage{amsmath}
\usepackage{amssymb}
\usepackage{graphicx}
\usepackage{color}
\usepackage[all, knot]{xy}
\usepackage{tikz}
\usepackage{array}
\usepackage[sort,nocompress,space]{cite}
\usepackage{hyperref}
\usepackage{booktabs}
\usepackage{needspace}

\usepackage{comment}

\usepackage[utf8]{inputenc}
\usepackage{epstopdf}
\usepackage{subcaption}
\usepackage{amsthm}
\usepackage{enumitem}
\usepackage{mathrsfs}
\usepackage{mathtools}

\usepackage[margin=3cm]{geometry}

\def \be {\begin{equation}}
\def \ee {\end{equation}}%
\def \bea {\begin{eqnarray}}
\def \eea {\end{eqnarray}}

\def \rr {\raise.35ex\hbox{\small $\prime$}\kern-.17em{\mbox{\large $\imath$}}}

\def \dels {\partial\kern-.6em /\kern.1em}
\def \As {{A\kern-.5em / \kern.5em}}
\def \Ds {D\kern-.7em / \kern.5em}
\def \a {\alpha}

\def \ks {k\kern-.5em /}
\def \ls {l\kern-.5em /}

\def \t {\tau}
\def \z {\zeta}

\def \R {{\mathbb{R}}}

\newcommand{\ci}[1]{}

\newcommand{\ke}{\rangle}

\newcommand{\ba}{\begin{eqnarray}}
\newcommand{\ea}{\end{eqnarray}}
\newcommand{\bal}{\begin{align}}
\newcommand{\eal}{\end{align}}%
\newcommand{\bay}[1]{\left(\begin{array}{#1}}
\newcommand{\eay}{\end{array}\right)}

\newcommand{\st}[1]{|#1\ke}

\def\baselinestretch{1.2}

\newcommand{\hide}[1]{}

\newlist{axioms}{enumerate}{2}
\setlist[axioms,1]{label=\textbf{A\arabic{axiomsi}.}, ref=A\arabic{axiomsi}}
\setlist[axioms,2]{label=\textbf{A\arabic{axiomsi}\rlap{\myEnumCounter{axiomsii}}.},%
                   ref=A\arabic{axiomsi}\myEnumCounter{axiomsii},%
                   align=parleft,%
                   leftmargin=0em,%
                   itemsep=1.4ex,%
                   before={\stepcounter{axiomsi}}}

  \usetikzlibrary{decorations.markings}

\newcommand{\tightaftersubstitution}{%
  \setlength{\belowdisplayskip}{0pt}%
  \setlength{\belowdisplayshortskip}{0pt}}
\newcommand{\ii}{\mathrm{i}}
\newcommand{\FP}{\operatorname{FP}}
\hypersetup{
 hidelinks,
 pdftitle={Bending Phases and Parity-Odd Displacement Anomalies of Surface Defects},
 pdfauthor={Chen-Te Ma},
 pdfsubject={Geometric anomalies and nonlinear shape response of surface defects}
}

\begin{document}
\hypersetup{pageanchor=false}
\begin{titlepage}
\begin{center}
\textbf{\LARGE
Bending Phases and Parity-Odd\\
Displacement Anomalies of Surface Defects
\vskip.3cm
}
\vskip .5in
{\large
Chen-Te Ma$^{a}$ \footnote{e-mail address: yefgst@gmail.com}
\\
\vskip 1mm
}
{\sl
$^a$
Hetao Institute of Mathematics and Interdisciplinary Sciences, Shenzhen,\\
Guangdong 518017, China.
}
\\
\vskip 1mm
\vspace{40pt}
\end{center}
\begin{abstract}
\noindent
Four couplings of an interacting surface theory yield normalized partition functions of equal magnitude for every smooth, compactly supported bend of a plane. Two disjoint bends reveal phase differences proportional to $b_N$. With regular sources fixed, the parity-odd displacement sum rule gives \mbox{$a_-=12(b_N-b_T)/\pi$} if the normal and tangent frame anomalies $b_N,b_T$ exhaust the projected cubic tilt response modulo allowed local counterterms. Coincident pairs can generate $a_-$ despite vanishing separated four-point functions. Conversely, separated signals can cancel upon integration. For a Weyl fermion with a smooth flux core, integration near coincidences yields cubic flux dependence despite fifth-order behavior at generic separations.
\end{abstract}
\end{titlepage}
\hypersetup{pageanchor=true}
\setcounter{tocdepth}{3}
{\hypersetup{linkcolor=black}\renewcommand{\baselinestretch}{1.1}\selectfont\tableofcontents}
\newpage

\section{Introduction}
\label{sec:introduction}

\noindent
Can two surface defects agree on the magnitude of the partition function for every bend and still respond differently to a change of shape? We find four couplings of one interacting theory for which the normalized magnitudes agree for every smooth, compactly supported deformation of a plane. Two small bends in disjoint disks distinguish all four through the phase. The key is to change the relative orientation of the bends while keeping every distance on the surface fixed.
\\

\begin{figure}[!htb]
\centering
\includegraphics[width=0.86\textwidth,trim=0bp 157bp 0bp 15bp,clip]{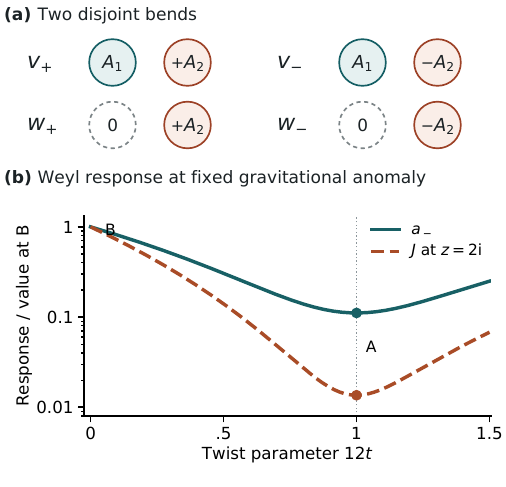}
\caption{Four shapes used to compare phases. Each circle is a disk. The signs on $A_2$ indicate the sense of rotation of the perpendicular axes in the second disk. Read across each row to reverse one height. Read down each column to remove the first bend, shown by the dashed circle. Subtracting the phase differences of the two rows isolates the response linking the disks.}
\label{fig:disk-shapes}
\end{figure}

\noindent
A flat sheet in four dimensions has two independent perpendicular directions at each point. A bend assigns heights $v^1(x),v^2(x)$ along these directions to each point $x=(x^1,x^2)$ of the original plane. The resulting surface is the graph of $v=(v^1,v^2)$. We take the heights to be smooth and to vanish outside a bounded region, a condition called compact support. For a short step along the graph, the squared distance is
\[
d\ell^2=(dx^1)^2+(dx^2)^2+(dv^1)^2+(dv^2)^2 .
\]
Bend the sheet inside each of two disjoint disks and reverse $v^2$ in the second disk alone. Since $(dv^2)^2$ is unchanged, a ruler on the sheet records the same lengths. Fig.~\ref{fig:disk-shapes} isolates the effect of the change in relative orientation.
\\

\noindent
For each shape $v$ in Fig.~\ref{fig:disk-shapes}, the Euclidean partition function $Z[v]$ sums the complex weights of all field configurations. Fix a phase convention and draw nonzero $Z[v]$ as an arrow in the complex plane $\mathbb C$. Its length is the magnitude, and its angle is the phase. We follow $W[v]=\ln Z[v]$ continuously from the undeformed plane wherever $Z$ stays nonzero. Write the change in $W$ as $z=u+\ii w$ with real $u,w$ and $\ii=\sqrt{-1}$. The real part $\operatorname{Re}z=u$ tracks the change in log magnitude and the imaginary part $\operatorname{Im}z=w$ tracks the phase shift. Exponentiating gives
\[
\frac{Z[v]}{Z[0]}
=\exp\!\left(\operatorname{Re}(W[v]-W[0])\right)
\exp\!\left(\ii\operatorname{Im}(W[v]-W[0])\right).
\]
The first factor gives the relative magnitude and the second records the phase modulo a full turn. In the top row of Fig.~\ref{fig:disk-shapes}, the first bend is unchanged, so its own phase drops out of the difference. The bottom row measures the phase change of the second bend alone. Subtracting the bottom reading from the top one leaves only the phase that depends on both bends. Eq.~\eqref{eq:intro-ratio} implements this subtraction with four partition functions.
\\

\noindent
A surface defect is a two-dimensional surface $\Sigma$ on which the fields of the surrounding space, or bulk, obey special conditions or couple to additional fields. We call a theory confined to the surface an intrinsic theory. The displacement operator $D_i$ measures the local force conjugate to a change of height $v^i$, for $i=1,2$~\cite{Billo:2016cpy}. Differentiating $W$ once gives the mean force. Further derivatives give connected correlations, with products of independent averages removed. At four distinct points, the fourth derivative measures the correlation of four forces. Where two variations coincide, one can also change the operator inserted by the other. Contributions supported only at such coincidences are called contact terms.
\\

\noindent
The phase in Fig.~\ref{fig:disk-shapes} is sensitive to the orientation of local axes. At each point, two orthogonal unit vectors along the surface form a tangent frame and two perpendicular to the surface form a normal frame. We orient both pairs. A rotation of the axes relabels the classical fields. If this relabeling changes the phase of the quantum partition function, the theory has a frame anomaly. By adding a suitable local counterterm, a function of background fields and their derivatives at the same point integrated over the surface, we can express the gravitational anomaly as a tangent-frame anomaly~\cite{Alvarez-Gaume:1983ihn,Bardeen:1984pm,Harvey:2005it,Wang:2020xkc}.
\\

\noindent
Conformal symmetries preserve local angles. In a conformal field theory (CFT), varying the metric, which sets lengths and angles, probes the stress tensor. In an independent two-dimensional CFT, the two chiralities correspond to propagation to the left and right. The central charges $c_L,c_R$ set the strengths of the corresponding stress-tensor correlations. The difference between the central charges is the gravitational anomaly $\kappa=c_L-c_R$. For a unitary defect with a discrete spectrum and no decoupled surface CFT, an integral of bulk stress-tensor correlations fixes $\kappa$~\cite{Diatlyk:2026xqh}. Unitarity requires nonnegative state norms, and a discrete spectrum has isolated scaling dimensions. An independent surface theory adds its own contribution.
\\

\noindent
Bending also changes the normal frame. Rotations of its axes couple to the transverse spin current~\cite{Armas:2017pvj}. In our intrinsic theories, the sum of the two chiral current strengths enters the log magnitude, and their difference enters the phase. Our four couplings vary the difference while keeping the sum fixed. Thus, even measuring the magnitude for every bend cannot distinguish them.
\\

\noindent
For $X=T,N$, the connection $\Omega_X$ records the infinitesimal rotation of the tangent or normal axes along a path. Its curvature $F_X=d\Omega_X$ measures the rotation around a small loop per unit oriented area. In Fig.~\ref{fig:disk-shapes}, $A_1$ and $A_2$ are the normal connections in the two disks. An external field coupled to an operator is called a source. A flavor source couples to an internal symmetry such as the phase rotation of a fermion. At zero regular flavor curvature, the part of the anomaly polynomial invariant under reflection of a normal axis is
\begin{equation}
I_4=b_T e_T^2+b_N e_N^2,\qquad b_T=-\frac{\kappa}{24}.
\label{eq:ward-pol}
\end{equation}
The Euler forms $e_X=F_X/(2\pi)$ measure rotation in units of a full turn. The exterior product $e_X^2=e_X\wedge e_X$ takes four directional arguments and thus vanishes on a two-dimensional surface. To extract a phase law on the surface, we evaluate $I_4$ on a formal extension of the background.
\\

\noindent
For either frame, $dF_X=0$ implies $d(\Omega_X\wedge F_X)=F_X\wedge F_X$. A rotation through a small angle $\lambda_X$ changes the connection by $d\lambda_X$ at fixed curvature, so the three-form changes by $d(\lambda_XF_X)$. Integrating the two-form $\lambda_XF_X$ over the surface with coefficient $2\pi\ii\,b_X/(2\pi)^2$ gives the anomalous response. This procedure, called descent~\cite{Bilal:2008qx}, yields the two frame contributions,
\[
\delta W=\frac{\ii}{2\pi}\int_\Sigma
(b_T\lambda_T F_T+b_N\lambda_N F_N).
\]
We use the same local rule to choose frames and subtract short-distance divergences on every shape.
\\

\noindent
The displacement sum rule relates a weighted integral of the four-point function to a parity-odd coefficient $a_-$~\cite{Drukker:2025dfm}. Its derivation suggested a connection to the gravitational anomaly but left the identification of $a_-$ open. In four bulk dimensions, knowing $\kappa$ fixes the tangent contribution but leaves the response to a rotation of the normal axes undetermined. We identify the combination measured by bending as $b_N-b_T$, with the normalization in Eq.~\eqref{eq:central}, when the two frame rotations account for the projected variation up to local counterterms.
\\

\noindent
The projection selects the part that changes sign under reflection of one tangent axis and is even under a global normal reflection. The latter reverses one height in both disks, whereas Fig.~\ref{fig:disk-shapes} reverses it in only one. To compare $b_T$ and $b_N$, we choose a rigid tilt as the fourth variation. This rotation mixes tangent and normal directions. On a graph in flat space, the angles needed to restore the frames are linear in the slopes to leading order, and both curvatures start at second order in the bend. The product of angle and curvature therefore probes three bends in addition to the tilt.
\\

\noindent
The cancellation of a common shift of $b_T$ and $b_N$ has a geometric origin. At each point of $\Sigma$, the tangent space of the ambient manifold $M$ splits into tangent and normal planes. Each family of planes over the surface forms a bundle. The first Pontryagin class $p_1$ is a curvature invariant additive under this splitting. For the embedding $\iota:\Sigma\hookrightarrow M$, this gives $\iota^*p_1(TM)=e_T^2+e_N^2$~\cite{Bott:1982xhp}, so a common shift adds a multiple of an ambient class. Sec.~\ref{sec:geometry} derives the cancellation with three waves. In flat space, an oriented tangent plane corresponds to two points, one on each of two spheres~\cite{PengTang2010}. Appendix~\ref{app:curvature-and-cancellation-at-finite-slope} uses this representation to extend the cancellation to finite slopes.
\\

\noindent
A trace anomaly measures the response to a local rescaling of lengths. Examples include even-dimensional holographic defects described by gravity in a higher-dimensional space~\cite{Graham:1999pm}. Bending an entangling surface relates displacements to parity-even data~\cite{Bianchi:2015liz}. In boundary CFT, Ward identities express symmetries as equations for correlations and relate contact terms to trace anomalies~\cite{Herzog:2017kkj,Herzog:2021spv}. Normal reflection distinguishes the odd trace anomaly of a conical surface, which changes sign~\cite{Cvitan:2015ana}, from $a_-$, which stays fixed. A probe D7-brane has seven spatial dimensions and negligible effect on the background. It can carry both frame anomalies even when its odd trace anomalies vanish~\cite{Jensen:2018rxu}. Its curvature coupling contains a difference of Pontryagin forms~\cite{Cheung:1997az}. For $N_c$ units of five-form flux with $N_c$ a positive integer~\cite{Buchbinder:2007ar}, the frame contribution to $a_-$ is $N_c/(2\pi)$ in our orientation.
\\

\noindent
Can measurements at four distinct points recover the full response? At distinct points, the weight involves a scalar box integral~\cite{Alday:2014tsa}. Each of four propagators gives the amplitude to reach one probe from a common starting point. The integral sums their product over that point. The result involves the dilogarithm $\operatorname{Li}_2(z)=\sum_{m=1}^{\infty}z^m/m^2$ for $|z|<1$, continued without crossing the ray $[1,\infty)$. Fixing three distinct positions excludes configurations in which two of them coincide. Yet two variations in each disk can insert currents whose correlation survives across the gap. Such terms supported on partial coincidences are called semilocal~\cite{Nakayama:2019mpz}. We retain them by varying smooth profiles on the sphere before fixing positions. A convergent calculation for a stationary surface in hyperbolic space, a space of constant negative curvature, fixes the normalization. Its boundary kernels have dimension three, as in holographic displacement calculations~\cite{Drukker:2020swu}.
\\

\noindent
A bulk fermion provides an independent test. Its phase after one circuit around the defect is called its monodromy. One can impose the phase across a cut~\cite{Bianchi:2021snj} or work on hyperbolic space times a circle~\cite{Giombi:2021uae}. A bulk variation can contribute to the defect anomaly through anomaly inflow~\cite{Copetti:2026ncv}. We distribute the flux over a smooth tube that follows the bend. On general surfaces, intersections with a displaced copy can constrain the flux~\cite{Gukov:2006jk}. Smooth axion strings illustrate the distinction between a surface variation and a bulk current~\cite{Harvey:2000yg}.
\\

\noindent
To compare the angular mode sum with the tube integral, we fix the same regular flavor source~\cite {Corvilain:2017luj}. For an isolated singularity with a noninteger power law, preserving its scaling fixes the extension to coincidence~\cite{Nikolov:2013nba}. Adding one flux quantum leaves the phase around the plane unchanged but changes the polynomial of the smooth tube. The transverse spectrum also depends on the behavior at both ends of the radial interval. A transverse zero mode is normalizable only if its squared magnitude is integrable at the core and at infinity~\cite{Aharonov:1978gb}.

\subsection{Summary of Results}
\label{sec:summary-results}

\noindent
Four disjoint probes measure the force correlation $G(z)$. A conformal map sends three probes to $\infty,1,0$ and the fourth to the cross ratio $z$. Varying $z$ scans their relative positions. When probes overlap, they also sample contact terms in the full fourth shape derivative $\mathcal G_4$. Even complete knowledge of $G(z)$ at distinct points need not fix the odd response $a_-$. Conversely, different functions $G(z)$ can give the same $a_-$.
\\

\noindent
Three questions organize the nine results below. The first two results identify the difference of frame anomalies measured by a tilt and fix its normalization. The next four explain the phase in free and interacting theories. In our free surface theory, $G(z)$ vanishes, yet two variations in each disk insert currents whose correlation produces a phase. For a bulk Weyl fermion, the finite part of the separated integral gives $a_-$. At weak flux, the leading term comes from arbitrarily close but distinct points. The last three results bound the response and recover signed twist counts from probe positions. Five axial pairs can cancel in the integral yet leave a measurable odd correlation. Tab.~\ref{tab:notation} lists the observables.
\begin{table}[!ht]
\centering
\caption{Observables and conventions for the shape response.}
\label{tab:notation}
\small
\renewcommand{\arraystretch}{1.25}
\begin{tabular}{@{}>{\raggedright\arraybackslash}p{.176\linewidth}
>{\raggedright\arraybackslash}p{.437\linewidth}
>{\raggedright\arraybackslash}p{.296\linewidth}@{}}
\toprule
Symbol & Meaning & Convention\\
\midrule
$W[v]$, $D_i$ & Logarithm of the partition function and its local insertion for a change in height $v^i$ & $W=\ln Z$, $i=1,2$\\
$\mathcal G_4$ & Fourth derivative including coincident insertions & Eqs.~\eqref{eq:shape-kernel} and~\eqref{eq:profile-partitions}\\
$b_T,b_N$ & Tangent and normal frame anomalies & $b_T=-\kappa/24$\\
$b,d_1,d_2$ & Coefficients of the trace anomaly under a change of scale & Eq.~\eqref{eq:even-anomaly-convention-main}\\
$\mathcal P$ & Difference of two tilt responses on the plane & Eq.~\eqref{eq:real-tilt-extraction}\\
$\mathcal J_-,a_-$ & Odd sphere pairing and its normalized value & $a_-=\mathcal J_-/(96\ii\pi)$\\
$\mathscr R_{12}$ & Ratio for two disjoint bends & Eq.~\eqref{eq:intro-ratio}\\
$G(z)$, $J(\alpha)$ & Connected correlator at distinct points and its odd part at a fixed cross ratio & $J(\alpha)=-\operatorname{Im}G(2\ii)$\\
$M_\pm$ & Weighted integrals of separated correlators & Finite part in Sec.~\ref{sec:fourpoint-main}\\
$C$, $C_D$ & Displacement norms for one Weyl field and for $N\geq1$ independent Weyl fields & $C_D=\sum_{j=1}^{N}C(\alpha_j)$\\
$N_B$ & Norm of the operator created by two coincident variations & Eq.~\eqref{eq:m7-norm}\\
\bottomrule
\end{tabular}
\end{table}

\begin{itemize}

\item
\noindent
Which combination of anomalies does a tilt measure? The gravitational anomaly $\kappa$ fixes only the tangent part of $a_-$. With regular sources fixed, tilt a smoothly bent equatorial two-sphere in a four-sphere. In the infinitesimal tilt response, keep the term cubic in the bend, odd under tangent reflection and even under normal reflection. If frame rotations exhaust it up to allowed local counterterms, Secs.~\ref{sec:geometry} and~\ref{sec:sphere-main} give
\begin{equation}
\boxed{\displaystyle a_-=\frac{12}{\pi}(b_N-b_T)
=\frac{12}{\pi}b_N+\frac{\kappa}{2\pi}.}
\label{eq:central}
\end{equation}
For $b_N=b_T$, the response vanishes even at $\kappa\ne0$. Under the same assumption, $a_-$ and $\kappa$ fix $b_N=\pi a_-/12-\kappa/24$. Fixed sources alone do not suffice. Eq.~\eqref{eq:residual-shape-anomaly-main} isolates the effect of departures from geometric transport (Appendix~\ref{app:transport-of-additional-sources}). On the plane, the wave numbers of two perpendicular waves set the tilt weights in Eq.~\eqref{eq:unequal-wave-tilts}.

\item
\noindent
To retain pair contacts in this test, we vary smooth profiles before fixing positions. Pairing $T_-$ in Eq.~\eqref{eq:lift} with the fourth derivative gives $\mathcal J_-$. Separate calibrations (Appendices~\ref{subsec:sphere-normal-calibration} and~\ref{subsec:sphere-tangent-calibration}) fix its normalization and, under the frame hypothesis, its value
\begin{equation}
a_-=\frac{\mathcal J_-}{96\ii\pi},\qquad
\mathcal J_-=1152\ii(b_N-b_T).
\label{eq:summary-pairing}
\end{equation}
As all four insertions approach the same point, the weight vanishes to at least eighth order. It removes local terms with up to six derivatives but can retain derivatives of contacts between two pairs. If orientation-preserving rotations leave the phase convention unchanged, six deformed spheres per amplitude yield the three mixed fourth derivatives as the bends shrink to zero.

\item
\noindent
What can four distinct probes miss? For free surface fermions, every separated displacement four-point function vanishes, yet pair contacts generate all of $a_-$. Their partition function factors into chiral determinants~\cite{Bornyakov:1998xg}. For any $m\in\mathbb Z$, give two left movers normal charges $\pm(m+1/2)$ and two right movers $\pm(m-1/2)$. Equal numbers of each chirality give $\kappa=0$. Half the difference of the two sums of squared charges gives $b_N=2m$, hence $a_-=24m/\pi$. Adding the same independent defect gives all examples a common positive displacement norm while preserving their differences in $a_-$. Comparing phases requires a common basis in the complex line of the partition function~\cite{Dai:1994kq}. The graph slopes supply a local frame.

\item
\noindent
The levels (strengths) $k_L,k_R$ of the chiral normal currents constrain this response because their sum bounds their difference. A unit-charge complex chiral fermion has level one. With $K_N=k_L+k_R$ and $2b_N=k_L-k_R$, positivity~\cite{Karateev:2020axc} gives $|\pi a_--\kappa/2|\leq6K_N$ for a unitary intrinsic theory with minimal geometric coupling. For positive integer $k$, the interacting $\mathrm{SU}(2)_k$ Wess--Zumino--Witten field is a unitary $2\times2$ matrix of determinant one. The diagonal spectrum pairs equal left and right spins~\cite{Witten:1983ar,Knizhnik:1984nr}. Since $(-\mathbf 1,-\mathbf 1)$ acts trivially~\cite{Yu:2021kzr}, integers $p,q$ count the windings of the two first-row phases in one normal rotation. The anomaly and current Ward identity~\cite{Sevrin:1993sz,Thorngren:2021yso} give
\begin{equation}
K_N=k(p^2+q^2),\qquad b_N=kpq,\qquad \kappa=0.
\label{eq:intro-currents}
\end{equation}
At fixed $k$, all choices of $p,q$ give the same metric contribution for each compactly supported graph. With a common subtraction prescription, this contribution and $K_N$ fix the normalized magnitude. Counting possible $|a_-|$ at fixed $K_N$ amounts to counting representations of $K_N/k$ as a sum of two squares~\cite{CooperHirschhorn2007}.
\\

\noindent
At $k=3$, the choices $(p,q)=(\pm1,8),(\pm4,7)$ share $K_N=195$ since $1^2+8^2=4^2+7^2=65$. Their products $pq=\pm8,\pm28$ give $\pi a_-=\pm288,\pm1008$. In Fig.~\ref{fig:disk-shapes}, the phase difference in the top row minus that in the bottom row gives the argument of
\begin{equation}
\mathscr R_{12}=\frac{Z[v_+]Z[w_-]}{Z[v_-]Z[w_+]} .
\label{eq:intro-ratio}
\end{equation}
Local terms cancel because each patch has identical data in the numerator and denominator. For the orthogonal bends of Eq.~\eqref{eq:intrinsic-radial-phase}, $|\mathscr R_{12}|=1$ at every amplitude. The leading phase is proportional to $b_N$ times the fourth power of the amplitude. For small nonzero bends, the positive phases have ratio $84/24=7/2$. Oblique bends also give $K_N$, fixing both levels.

\item
\noindent
For a bulk Weyl fermion, the integrated odd response is cubic in flux. This massless fermion of one chirality has unit flavor charge. It acquires the phase $\exp(2\pi\ii\alpha)$ around the defect, with real twist $-1/2<\alpha<1/2$. A smooth core selects the branch connected to zero flux. For the chirality with $\kappa=\alpha$, integrating the anomaly polynomial gives $b_T=-\alpha/24$ and $b_N=-\alpha/24+\alpha^3/6$. The linear terms cancel. Independently, restoring the frame on the four-sphere requires a gauge transformation proportional to $\alpha$. The two field strengths in the gauge anomaly each supply another factor of $\alpha$. At every radius $r_c>0$ admitting a smooth tube, $\mathcal J_-(r_c)=192\ii\alpha^3$ before the thin-tube limit (Appendix~\ref{app:rotation-identity-at-finite-core-radius}).

\item
\noindent
Here, the finite part of the separated integral reproduces the cubic response. On the plane, define $D_\pm=(D_1\pm\ii D_2)/\sqrt2$ and $\langle D_+(w)D_-(0)\rangle=C/|w|^6$ for $w=x^1+\ii x^2\ne0$. Let $M_+$ and $M_-$ be the even- and odd-weighted integrals of the separated correlator, respectively. The finite part is the constant term after analytic continuation to zero regulator. The heat kernel propagates initial data by diffusion and gives both fermion propagators through radial Bessel functions~\cite{Olver:2010ouy}. We obtain
\begin{equation}
C=\frac{2\alpha^2(1-\alpha^2)}{\pi^2},\qquad
M_+=\frac{\alpha^4}{2},\qquad
M_-=a_-=\frac{2\alpha^3}{\pi}.
\label{eq:main}
\end{equation}
At generic fixed $z$, the odd correlation starts at order $\alpha^5$. The integral diverges for nonzero twist before subtraction. Its continued radial factor scales as $1/\alpha$, so multiplying by $C^2$ gives order $\alpha^3$ (Appendix~\ref{app:weak-twist-and-finite-resolution}). For this fermion, the odd sphere measurement gives $M_-$ without a contact correction (Sec.~\ref{sec:contact-main}). A logarithmic Ward identity retains a pair operator of norm $N_B=(8+4\alpha^2)C$. Such operators also enter bulk--defect correlations~\cite{Girault:2025kzt}. For disks of radius $\ell$ and separation $R>2\ell$, a zero-mean radial bend measures $N_B$ after geometric normalization with error $O(C^2(\ell/R)^{12})$ at fixed twist (Eq.~\eqref{eq:zero-mean-leading-error}).

\item
\noindent
Which twist data can we recover by moving the probes? Let the positive integer $L$ bound the number of independent Weyl species on the regular branch. Then, $2L$ exact samples of the odd correlator give the net signed multiplicities. At each nonzero twist magnitude, we sum twist signs weighted by chirality. For three independent Weyl fermions, $a_-$ can vary while $\kappa$ is fixed. Redistributing the twist from $(0,0,1/4)$ to $(1/12,1/12,1/12)$ keeps $\kappa=1/4$ but scales the response by $3(1/12)^3/(1/4)^3=1/9$. The correlation at $z=2\ii$ falls by a different factor (Fig.~\ref{fig:fixed}). An axial Dirac pair consists of opposite chiralities with opposite twists. For $n\geq1$ pairs with left twists $\alpha_j$, $j=1,\ldots,n$, write $\tau_m=\sum_{j=1}^{n}\alpha_j^m$ for integers $m\geq1$. Then, $\kappa=2\tau_1$ and $a_-=4\tau_3/\pi$. For $(t,t,-2t)$ with $0<|t|<1/4$, we find $\kappa=0$ and $a_-=-24t^3/\pi$. Two flavor sources can isolate a mixed cubic anomaly as in Eq.~\eqref{eq:m5-mixed-flavor-shape}.

\item
\noindent
For four axial pairs, compare $12\boldsymbol\alpha=(1,1,-2,2)$ with $12\boldsymbol\alpha=(-1,-1,2,2)$. Both have $\kappa=1/3$, identical absolute twists and the same even data at distinct points. They share the trace coefficients $b,d_1,d_2$ for intrinsic curvature, directional bending, and ambient curvature, respectively. Yet $\pi a_-$ equals $1/216$ or $7/216$. Sec.~\ref{sec:examples-main} determines all responses at fixed $\kappa,b,d_1$. The pair norm leaves at most two possibilities. A nonzero $\kappa$ alone fixes the sign of $a_-$ precisely for $3^{2/3}-1\leq|\kappa|<4$.
\\

\noindent
At $\kappa=0$, measurements of $b$ and $d_1$ can force a nonzero odd response without fixing its sign. The unrestricted fourth moment satisfies $4\tau_4/\tau_2^2\leq7/3$ for $\tau_2>0$~\cite{Dalen1987}, and the joint domain of the third and fourth standardized moments of four observations is known~\cite{DeBartolo2026}. The open twist bound $|\alpha_j|<1/2$ further restricts the data. Fig.~\ref{fig:even-domain} shows this domain for $\tau_2=b-d_1/3$ and $\tau_4=b-2d_1/3$. At an admissible point, every compatible quartet has $a_-\ne0$ if and only if $2\tau_4>\tau_2^2$. A centered-ball entanglement entropy and the displacement two-point function supply the two required measurements.

\item
\noindent
On the regular branch, five independent axial Dirac pairs are the minimum for $\kappa=a_-=0$ with a nonzero odd signal at distinct points. For $\alpha_j=q_jt$, $j=1,\ldots,5$, the charges $(q_1,q_2,q_3,q_4,q_5)=(1,5,-7,-8,9)$ give the traces~\cite{Batra:2005rh}
\[
\begin{aligned}
\sum_{j=1}^{5}q_j&=1+5-7-8+9=0,\\
\sum_{j=1}^{5}q_j^3&=1+125-343-512+729=0.
\end{aligned}
\]
Thus, $a_-=\kappa=0$, yet reversing $t$ reverses the nonzero signal at $z=2\ii$ for $0<|t|<1/18$ (Sec.~\ref{sec:separated-quintet-main}). At $z=\ii\exp(nh)$ with $h>0$ and $n=1,\ldots,2L$, removing known factors from the odd correlator leaves a finite sum of exponentials in the logarithm of $|z|$. A recurrence~\cite{PottsTasche2010} recovers their rates and coefficients. An independent surface current can change the bending phase without affecting any sample.

\end{itemize}

\noindent
For Eq.~\eqref{eq:central}, combine the planar tilt in Sec.~\ref{sec:geometry} with the sphere normalization in Sec.~\ref{sec:sphere-main}. Sec.~\ref{sec:intrinsic-main} uses Fig.~\ref{fig:disk-shapes} to detect pair contacts in free and interacting surface theories. For a Weyl fermion, Sec.~\ref{sec:monodromy-main} derives the displacement and anomaly from a smooth flux tube. Sec.~\ref{sec:fourpoint-main} integrates the separated correlator. Sec.~\ref{sec:contact-main} explains why the logarithmic weight retains a contact the sphere weight misses (Appendices~\ref{sec:ward-pair-reduction} and~\ref{sec:all-collisions-main}). Sec.~\ref{sec:examples-main} bounds the odd response and recovers net signed twist multiplicities. Appendix~\ref{sec:spectrum-two-nodes} uses four derivatives for two magnitudes, and Appendix~\ref{app:recovery-from-finite-samples} treats finite samples. Sec.~\ref{sec:conclusion} discusses interacting defects and surfaces with handles. Appendices~\ref{app:2}--\ref{app:8} follow Secs.~\ref{sec:geometry}--\ref{sec:examples-main} in order.

\section{Geometric Sources and Rotation Test}
\label{sec:geometry}

\noindent
Why can a rigid tilt change the phase of the partition function if it preserves every distance on the sheet? Mark two perpendicular axes at each point before tilting it. Carrying the marks along gives one orthonormal frame. Constructing the axes afresh from the new slopes gives another. The rotation between them can vary from point to point, and a frame anomaly makes the phase sensitive to this rotation.
\\

\noindent
We combine a tilt with three planar waves to take four shape derivatives. A weighted difference between two tilt directions cancels local counterterms and isolates the difference of the frame contributions. To identify what else survives, we first allow several variations on the same patch. Appendices~\ref{app:area-variation-and-connected-insertions} and~\ref{app:curvature-and-cancellation-at-finite-slope} derive the contact terms and the cancellation at finite slope, respectively.

\subsection{Generating Functional and Distributional Derivatives}
\label{sec:body-generating-functional-and-distributional-derivatives}

\noindent
In a pure bend, the induced metric and frames change with the sheet. We hold the ambient metric and all independent, nonsingular background fields fixed, choosing them to preserve the symmetries of the undeformed plane or sphere used in the Ward identities. For a defect with monodromy, the flux tube follows the sheet through the ambient coordinates. Its twist and the smoothing of its core stay fixed, as does the rule for transporting the flavor source, called the flavor lift in Sec.~\ref{sec:monodromy-main}.
\\

\noindent
Under a bend, a point of the plane moves to $X^\mu(x)=(x^1,x^2,v^1(x),v^2(x))$ in Euclidean space, with Cartesian index $\mu=1,2,3,4$. For $x=(x^1,x^2)\in\mathbb R^2$, both coordinates range over the real line $\mathbb R$. The normal displacements $v^i(x)$ are real, smooth and compactly supported in the planar calculations. Tangent indices $a,b=1,2$ label coordinates and normal indices $i,j=1,2$ label heights. In coordinates $(x,y)=(x^1,x^2)$, we choose $dx^1\wedge dx^2=dx\wedge dy>0$.
\\

\noindent
The planar metric $\delta_{ab}$ equals one for $a=b$ and zero otherwise, so raising or lowering an index leaves its value unchanged. We sum repeated tensor indices over their stated ranges unless a sum or component is specified. For instance, $1122$ fixes two variations along each normal in that order, with no sum.
\\

\noindent
Conjugating a partition function reverses its phase while keeping the magnitude fixed. For $z=u+\ii w\in\mathbb C$ with real $u,w$, conjugation gives $\bar z=u-\ii w$, preserving $\operatorname{Re}z=u$ and reversing the sign of $\operatorname{Im}z=w$. The imaginary unit $\ii$ differs from the standard index $i$. For $z\ne0$, the identity $z=|z|\exp(\ii\arg z)$ fixes $\arg z$ up to full turns. We specify a branch whenever we measure the angle itself.
\\

\noindent
Varying $\ln Z$ gives the force, which probes changes in both magnitude and phase. To isolate the response of order $q$, differentiate once in each independent amplitude. For amplitudes $s$ and $t$, the mixed derivative at $s=t=0$ selects the coefficient of $st$. It removes $s^2$ and $t^2$ because each lacks one amplitude. For any integer $q\geq1$, label positions by $I=1,\ldots,q$ and normal directions by $i_I\in\{1,2\}$. The connected shape kernel is
\begin{equation}
\mathcal G_{i_1\cdots i_q}(x_1,\ldots,x_q)
=\left.
\frac{\delta^q W[v]}{\delta v^{i_1}(x_1)\cdots\delta v^{i_q}(x_q)}
\right|_{v=0},\qquad W[v]=\ln Z[v].
\label{eq:shape-kernel}
\end{equation}
At distinct points, this kernel is the connected correlator of $q$ displacements. At coincidence, it also records changes in the operator definition and its geometric couplings. Both enter the formal expansion about the plane,
\begin{align}
W[v]-W[0]
&=\sum_{q=1}^{\infty}\frac1{q!}
\sum_{i_1,\ldots,i_q=1}^{2}
\int_{(\mathbb R^2)^q}\prod_{I=1}^q d^2x_I
\nonumber\\[-2pt]
&\hspace{10mm}\times
v^{i_1}(x_1)\cdots v^{i_q}(x_q)
\mathcal G_{i_1\cdots i_q}(x_1,\ldots,x_q).
\label{eq:shape-expansion}
\end{align}
Each insertion integrates over the plane with measure $d^2x_I=dx_I^1dx_I^2$ for $I=1,\ldots,q$. Finite sums and products include both endpoints, with independent integer indices unless constrained. Either normal direction is available at each site, so $\sum_{i_1,\ldots,i_q=1}^2$ contains $2^q$ terms for each integer $q\geq1$. The $q$ derivatives give the same coefficient in all $q!$ orders. We therefore divide by the factorial $q!$, equal to $\prod_{j=1}^{q}j$ for positive integers, with $0!=1$. In limits, counts run through integers in $\mathbb Z$ and lengths through positive reals. For a bend amplitude, $t\to0^+$ means approaching zero from above. We use only the first four derivatives near the plane. The finite result in Sec.~\ref{sec:intrinsic-main} follows from a separate current identity that does not assume convergence of the series.
\\

\noindent
At a collision, the kernel need not have a pointwise value. As a distribution, it assigns a finite number to each smooth test function of compact support, linearly and continuously. This operation, called pairing, requires the whole bend profile. In one real variable $x$, the delta function at zero returns $f(0)$ for a test function $f$. Its derivative returns $-f^\prime(0)$ because integration by parts transfers the derivative to $f$ with a minus sign. A test avoiding zero misses both terms.
\\

\noindent
To see which contacts occur in the fourth derivative, take four independent real profiles $f_I=(f_I^1,f_I^2)$ and use $v=\sum_{I=1}^4 t_I f_I$, with dimensionless $t_I$. Introduce a regulator, a temporary prescription that makes the integrals well defined at short distances, and write the integrand of $Z$ as $\exp \mathcal V[v]$, including any source dependence of the measure in $\mathcal V$. For an action with a fixed measure, $\mathcal V=-S$. Use a subscript $I$ for $\partial/\partial t_I$ and evaluate at $t_I=0$ after differentiation. If $\mathcal O$ depends on the bend, differentiation of the numerator and denominator of its expectation gives
\begin{equation}
\partial_{t_I}\langle\mathcal O\rangle
=\langle\partial_{t_I}\mathcal O\rangle
+\langle\mathcal O\,\mathcal V_I\rangle
-\langle\mathcal O\rangle\langle \mathcal V_I\rangle .
\label{eq:profile-chain}
\end{equation}
The last two terms are the connected expectation, denoted by the subscript $c$. More generally, consider $m\geq1$ insertions $O_\ell$ with $\ell=1,\ldots,m$. Hold them fixed and form $\ln\langle\exp(\sum_{\ell=1}^m s_\ell O_\ell)\rangle$. Its derivative with respect to each $s_\ell$ at $s_1=\cdots=s_m=0$ is the corresponding connected expectation, also called the joint cumulant. If the average factorizes into two independent groups, the logarithm becomes a sum, and this mixed derivative vanishes.
\\

\noindent
Repeating the product rule produces one term for every way of grouping the derivatives. At each step, the new label either joins an existing insertion or starts a new one. For example, $\langle\mathcal V_{12}\mathcal V_3\rangle_c$ produces the three groupings $(124)|3$, $(12)|(34)$ and $(12)|3|4$. The three labels in $W_{123}$ can be grouped as $1|2|3$, $(12)|3$, $(13)|2$, $(23)|1$ or $(123)$. Inserting $4$ in all five cases gives
\begin{equation}
\begin{aligned}
W_{1234}={}&\langle \mathcal V_1\mathcal V_2\mathcal V_3\mathcal V_4\rangle_c
+\sum_{(IJ)|K|L}\langle \mathcal V_{IJ}\mathcal V_K\mathcal V_L\rangle_c\\
&+\sum_{(IJ)|(KL)}\langle \mathcal V_{IJ}\mathcal V_{KL}\rangle_c
+\sum_{(IJK)|L}\langle \mathcal V_{IJK}\mathcal V_L\rangle_c
+\langle \mathcal V_{1234}\rangle .
\end{aligned}
\label{eq:profile-partitions}
\end{equation}
In each sum, the indices $I,J,K,L$ are distinct elements of $\{1,2,3,4\}$. Parentheses group the derivatives acting on one insertion, and vertical bars separate insertions. Neither the order within a block nor the order of the blocks affects the term. For example, the sum over $(IJ)|(KL)$ has precisely $(12)|(34)$, $(13)|(24)$ and $(14)|(23)$. There are six choices of a single pair, three ways to make two pairs and four choices of a triple. All enter once because the four amplitudes are independent. The left side is the pairing of the fourth kernel in Eq.~\eqref{eq:shape-kernel} with $f_1,f_2,f_3,f_4$.
\\

\noindent
For a local coupling, $\mathcal V_{12}$ contains products of $f_1,f_2$ and their derivatives at one point. Disjoint supports give zero. Consider the metric $g_{ab}=\delta_{ab}+\partial_a v^i\partial_b v^i$, the scalar product of graph tangents, with $\partial_a=\partial/\partial x^a$. Arranging the slopes as $V_{ai}=\partial_a v^i$ gives $g=\mathbf1+VV^{\mathsf T}$. For a $d\times d$ matrix $M$ with positive integer $d$, $M^{\mathsf T}$ exchanges rows and columns and $M^\dagger$ also conjugates entries. They agree for real slopes. Applied to $VV^{\mathsf T}$, the trace $\operatorname{tr}M=\sum_{j=1}^d M_{jj}$ sums the squared slopes.
\\

\noindent
If $\partial_1 v^1$ is the sole nonzero slope, only the first direction stretches. Thus, $g=\operatorname{diag}(1+(\partial_1 v^1)^2,1)$. Here, $\operatorname{diag}(u_1,\ldots,u_d)$ places the listed entries on the diagonal and zeros elsewhere. In general, slopes change both lengths and angles. In $\partial_a v^i\partial_b v^i$, only $i$ is summed, giving $\partial_a v^1\partial_b v^1+\partial_a v^2\partial_b v^2$ for each $a,b$. On the plane, all slopes vanish. A first variation leaves one slope intact, but two variations can act on different slopes. Thus, at zero amplitude,
\[
\left.\partial_{t_I} g_{ab}\right|_0=0,\qquad
\left.\partial_{t_1}\partial_{t_2}g_{ab}\right|_0
=\partial_a f_1^i\,\partial_b f_2^i
+\partial_a f_2^i\,\partial_b f_1^i .
\]
The metric thus inserts a stress tensor through $\mathcal V_{12}$. Put $f_1,f_2$ in one disk and $f_3,f_4$ in another. Suppose the only sources are the metric and the normal connection. Both first change at quadratic order, as we derive below for the connection. Then, $\mathcal V_I=0$ and locality gives $\mathcal V_{1234}=0$. The four derivatives measure a two-point function, $W_{1234}=\langle \mathcal V_{12}\mathcal V_{34}\rangle_c$. With four disjoint disks, the same measurement gives zero (Tab.~\ref{tab:profile-support}).

\begin{table}[!htb]
\centering
\caption{Support of four test profiles for a local coupling. Each circle represents a disk. Labels in one circle denote profiles that overlap there. Contact terms require an overlap, but their coefficients depend on the theory.}
\label{tab:profile-support}
\small
\newcommand{\profiledisk}[2]{\draw[line width=.65pt,draw=blue!47!black,fill=blue!5] (#1,0) circle (.39cm) node[black] {$#2$};}
\begin{tabular}{@{}m{.307\linewidth}m{.31\linewidth}m{.325\linewidth}@{}}
\toprule
Support & Possible contacts & When $\mathcal V_I=0$\\
\midrule
\addlinespace[3pt]
\begin{tikzpicture}[baseline=-2.5pt]
\profiledisk{0}{1}\profiledisk{1}{2}\profiledisk{2}{3}\profiledisk{3}{4}
\end{tikzpicture}
& None & Zero\\[8pt]
\begin{tikzpicture}[baseline=-2.5pt]
\path (-.39,0) -- (3.39,0);
\profiledisk{.65}{1,2}\profiledisk{2.35}{3,4}
\end{tikzpicture}
& One or two pairs & $\langle\mathcal V_{12}\mathcal V_{34}\rangle_c$\\[8pt]
\begin{tikzpicture}[baseline=-2.5pt]
\path (-.39,0) -- (3.39,0);
\draw[line width=.65pt,draw=blue!47!black,fill=blue!5] (1.5,0) circle (.56cm) node[black] {$\begin{smallmatrix}1,2\\3,4\end{smallmatrix}$};
\end{tikzpicture}
& All groupings & Three pairings and $\langle\mathcal V_{1234}\rangle$\\
\addlinespace[3pt]
\bottomrule
\end{tabular}
\end{table}

\subsection{Reflections and Local Terms}

\noindent
The reflection in Fig.~\ref{fig:disk-shapes} acts on one disk. A parity measurement also involves a second operation that reflects the same normal axis everywhere. To see the difference, write $L(A_1,A_2)$ for a contribution linear in the normal connection of each disk, such as the leading current correlation. Then,
\[
L(A_1,-A_2)=-L(A_1,A_2),\qquad
L(-A_1,-A_2)=L(A_1,A_2).
\]
Subtracting the responses to the two shapes in the first identity doubles the signal. The second leaves it in the normal-even part of the response. This is why the phase difference in the figure can measure a normal-even quantity.
\\

\noindent
Even without reflection symmetry, comparing reflected profiles separates the two parities. Take the tangent reflection $R_T(x^1,x^2)=(-x^1,x^2)$ and the normal reflection $R_N=\operatorname{diag}(1,-1)$. For $d\geq1$, $\operatorname{diag}(u_1,\ldots,u_d)$ scales component $j$ by $u_j$ for $j=1,\ldots,d$. Here, the first height stays fixed and the second changes sign. The commuting reflections act on the fourth kernel as
\begin{align}
(\mathscr P_T\mathcal G)_{i_1\cdots i_4}(x_1,\ldots,x_4)
&=\mathcal G_{i_1\cdots i_4}(R_Tx_1,\ldots,R_Tx_4),\nonumber\\
(\mathscr P_N\mathcal G)_{i_1\cdots i_4}(x_1,\ldots,x_4)
&=\sum_{j_1,\ldots,j_4=1}^2
\prod_{I=1}^4(R_N)_{i_Ij_I}\,
\mathcal G_{j_1\cdots j_4}(x_1,\ldots,x_4).
\label{eq:parity-operations-main}
\end{align}
The first line reflects all positions. At coincidence, this means reflecting the test functions. The second line reflects the four normal components, with each $i_I=1,2$ for $I=1,\ldots,4$. The change of variables by $R_T$ preserves the area element because its absolute Jacobian determinant is one. Reversing the tangent orientation exchanges a configuration with its reflected partner. The signed odd response consequently reverses, while its magnitude and the ratio of two nonzero odd responses are preserved. The tangent-odd, normal-even projection is
\begin{equation}
\mathcal G_{-,+}=\frac14(1-\mathscr P_T)(1+\mathscr P_N)\mathcal G.
\label{eq:parity-projection-main}
\end{equation}
In all four terms of this projection, we keep the physical parameters and the source prescription fixed. On the sphere, $\mathscr P_T$ is the corresponding orientation-reversing isometry acting on all four positions. The tensor $T_-$ introduced below has these same parity eigenvalues, so its pairing with $\mathcal G$ equals its pairing with $\mathcal G_{-,+}$.
\\

\noindent
Each reflection squares to the identity and the two commute. Thus, the factor $1/4$ in Eq.~\eqref{eq:parity-projection-main} makes the projection idempotent, meaning that applying it twice gives the same result as applying it once. Operationally, one adds the original measurement to the one with the second height reversed, repeats that sum on the reflected plane and takes one quarter of the difference. This prescription keeps a response that changes sign under reflection of the plane even when the microscopic theory has no reflection symmetry.
\\

\noindent
The linear coupling $\sum_{i=1}^2\int_\Sigma d^2x\,v^iD_i$ is dimensionless. With lengths measured in inverse mass units, a derivative has mass dimension $+1$ and $d^2x$ has dimension $-2$. The scaling dimension of $v$ is $-1$ in mass units, and the displacement dimension is $p+1=3$ for a surface of dimension $p=2$. The allowed scheme changes below are local source functionals with dimensionless coefficients and a regular expansion about the undeformed geometry, preserving the unbroken symmetries. This restriction fixes their engineering dimension without requiring the counterterm itself to be Weyl invariant. If a quartic monomial has $d$ tangent derivatives on the four displacement sources and fixed background tensors of total mass dimension $w\geq0$, dimensional balance gives
\begin{equation}
-2-4+d+w=0,\qquad d=6-w\leq6.
\label{eq:local-contact-dimension-main}
\end{equation}
The first two terms count the dimensions of the surface measure and the four sources. In the plane, $w=0$ gives six derivatives. At the same time, curvature factors on the round sphere consume part of the same dimension and cannot increase $d$. To force four positions to coincide, three two-dimensional delta functions suffice. The local kernel can differentiate these delta functions at most six times in total. We will use this bound on the sphere. It assumes that the subtraction introduces no new dimensional coefficients.

\subsection{Tangent and Normal Rotation Anomalies}
\label{sec:body-tangent-and-normal-rotation-anomalies}

\noindent
To understand the phase accumulated around a loop, we first need a rule for adding infinitesimal rotations along a path. Consider a one-form $A=A_1dx^1+A_2dx^2$ on the plane. It assigns $A_1 u^1+A_2 u^2$ to a tangent vector $u$. The wedge product records an oriented area. For another one-form $B$ and a scalar function $\lambda$, we have
\[
\begin{aligned}
A\wedge B&=(A_1B_2-A_2B_1)\,dx^1\wedge dx^2,\\
d\lambda&=\sum_{a=1}^2\partial_a\lambda\,dx^a,\qquad
dA=(\partial_1 A_2-\partial_2 A_1)\,dx^1\wedge dx^2 .
\end{aligned}
\]
Here, $d$ differentiates the coefficients and antisymmetrizes. In particular, $d(d\lambda)=0$ because mixed partial derivatives commute. A form is closed if its exterior derivative is zero, and exact if it is the derivative of a form of one degree lower, called a primitive. Restricting a form to a parameterized surface by substituting its coordinates and their differentials is called pulling it back. These rules apply equally to a space of slopes or of frame orientations.
\\

\noindent
Let $\Omega_T$ and $\Omega_N$ be the real one-form connections of oriented orthonormal tangent and normal frames, with curvatures $F_T=d\Omega_T$ and $F_N=d\Omega_N$. Their Euler forms are $e(T\Sigma)=F_T/(2\pi)$ and $e(N\Sigma)=F_N/(2\pi)$. For the normal-reflection-even geometric sector at zero regular flavor curvature, the anomaly polynomial is Eq.~\eqref{eq:ward-pol}. The mixed product $e(T\Sigma)e(N\Sigma)$ is odd under a normal reflection and is outside this sector. We use $e_T=e(T\Sigma)$ and $e_N=e(N\Sigma)$. A connection is represented by a one-form in a chosen frame. If $m_1,m_2$ are orthonormal normal vectors, then $\Omega_N=m_1\cdot dm_2$. Replacing $m_1+\ii m_2$ by $\exp(\ii\lambda_N)(m_1+\ii m_2)$ gives $m'_1=m_1-\lambda_Nm_2$ and $m'_2=m_2+\lambda_Nm_1$ to first order. Consequently,
\[
m'_1\cdot dm'_2=m_1\cdot dm_2+d\lambda_N,\qquad
d(\Omega_N+d\lambda_N)=F_N .
\]
The curvature is unchanged. Stokes' theorem identifies the integral of $F_N$ over a small disk with the integral of the connection around its edge. This is why a varying orientation of the normal plane can act as a source for a current even in a flat ambient space.
\\

\noindent
A consistent anomaly is a variation obtained from one generating functional and satisfying the commutator relations of the background symmetries. Let $(\delta W)_{\mathrm{geom}}$ denote the contribution of the two displayed geometric polynomial terms. The phase law, or descent representative, is
\begin{equation}
(\delta W)_{\mathrm{geom}}=\frac{\ii}{2\pi}
\int_\Sigma\left(b_T\lambda_TF_T+b_N\lambda_NF_N\right),
\qquad \delta\Omega_T=d\lambda_T,\quad
\delta\Omega_N=d\lambda_N.
\label{eq:descent-convention}
\end{equation}
For the normal and tangent frames, the variations add. The sign of the measured combination depends on the rotations that bring each frame back to the chosen axes. Appendix~\ref{app:oriented-planes-and-anomaly-descent} derives the phase law from the curvature polynomial, including its normalization for a single chiral fermion. In this convention, a left mover of normal charge $q_N$ contributes $b_N=q_N^2/2$ and $b_T=-1/24$. A right mover contributes the negatives of both numbers.
\\

\noindent
An ambient rotation changes both the embedding and its induced frames. Restoring the canonical graph frames therefore produces both $\lambda_T$ and $\lambda_N$. Even in flat space, the tangent plane can turn from point to point. Its orthogonal complement then turns with it. Neither induced curvature has to vanish so that both anomaly coefficients can enter the response.
\\

\noindent
Eq.~\eqref{eq:central} requires the following condition for every smooth profile and every infinitesimal rotation that tilts the surface. After the projection in Eq.~\eqref{eq:parity-projection-main}, the two terms in Eq.~\eqref{eq:descent-convention} must account for the entire cubic tilt response up to an allowed local counterterm. We call this completeness of the frame contribution. When reflecting the configuration, we also reflect the tilt generator and keep the physical twists and couplings fixed.
\\

\noindent
For the sphere sum rule, this condition concerns deformations of the round equator. A planar tilt alone cannot test a source that depends on ambient curvature. Knowing the two coefficients in the anomaly polynomial is therefore insufficient. An extra term with different reflection properties drops out of the projection. In contrast, a cubic anomaly with the same properties can change the result. Sec.~\ref{sec:intrinsic-main} gives examples in which only the two frames contribute. For a flux tube, we determine what is transported with the surface using the prescription in Sec.~\ref{sec:monodromy-main}.
\\

\noindent
We can often identify the contributing sources by examining the couplings before taking any shape derivatives. Suppose that the embedding enters the functional only through induced frames and fields $J_A[v]$, where $A$ ranges over the set $\mathcal I_J$ of all further source types and their independent components. Assume that the functional of these independent sources is invariant under surface coordinate changes and that its only projected variation under frame rotations is Eq.~\eqref{eq:descent-convention}. Compare sources at corresponding points of a graph and its rigidly rotated image. Define $\Delta_KJ_A$ as the actual first-order change in $J_A$ minus the coordinate and frame transformation of $J_A$ as a background field. The functional chain rule then gives
\begin{equation}
\delta_K W=(\delta_K W)_{\mathrm{geom}}
+\sum_{A\in\mathcal I_J}\int_{\Sigma}d^2x\,
\frac{\delta W}{\delta J_A(x)}\,\Delta_KJ_A(x)
\label{eq:relative-source-chain-rule}
\end{equation}
in the projected channel, with the component sum performing the tensor contractions and the response densities defined relative to $d^2x$. A covariantly induced tensor, for example the second fundamental form measuring the normal part of the derivative of a tangent vector, has $\Delta_KJ_A=0$ because the ambient rotation transports it together with the graph. Thus, dependence on such tensors, including nonlocal dependence, is consistent with the frame formula. For an independent source, one must extract the part of the second term in Eq.~\eqref{eq:relative-source-chain-rule} that is cubic in the bend, odd under tangent reflection and even under normal reflection. Any surviving term can alter the inferred frame coefficients (Appendix~\ref{app:transport-of-additional-sources}). The smooth sphere measurement in Sec.~\ref{sec:sphere-main} remains well defined in that case.

\subsection{Graph Frames under Rigid Tilts}

\noindent
The heights locate the sheet, while their slopes determine its tangent and normal planes. Comparing axes before and after a tilt requires a common rule for choosing them on every patch. Write the $2\times2$ matrix of graph slopes as $V_{ai}=\partial_av^i$, with $a,i=1,2$. Orthonormal tangent and normal frames can be chosen as
\begin{equation}
E(V)=\begin{pmatrix}\mathbf1\\ V^{\mathsf T}\end{pmatrix}
(\mathbf1+VV^{\mathsf T})^{-1/2},\qquad
N(V)=\begin{pmatrix}-V\\ \mathbf1\end{pmatrix}
(\mathbf1+V^{\mathsf T}V)^{-1/2}.
\label{eq:canonical-frames}
\end{equation}
In Eq.~\eqref{eq:canonical-frames}, $\mathbf1$ is the $2\times2$ identity and $\mathsf T$ denotes transposition. For a complex matrix $M$, Hermitian scalar products use $M^\dagger$ in place of $M^{\mathsf T}$. Here, the columns of the rectangular factors, denoted by $E_0$ and $N_0$, are real vectors tangent and normal to the graph, respectively. The inverse square roots correct for unequal lengths and possible nonorthogonality within each pair. Indeed, the scalar products are
\[
E_0^{\mathsf T}E_0=\mathbf1+VV^{\mathsf T},\qquad
N_0^{\mathsf T}N_0=\mathbf1+V^{\mathsf T}V,\qquad
E_0^{\mathsf T}N_0=-V+V=0 .
\]
Both matrices of squared lengths and mutual scalar products are positive definite. For example, $u^{\mathsf T}N_0^{\mathsf T}N_0u=|u|^2+|Vu|^2$ for every real two-vector $u$. In a basis that diagonalizes this matrix, the normalization multiplies each eigenvector by the reciprocal square root of its positive eigenvalue. Hence, $E^{\mathsf T}E=N^{\mathsf T}N=\mathbf1$ and $E^{\mathsf T}N=0$.
\\

\noindent
To extract the effect of two bends, put $Q=V^{\mathsf T}V$ and $H=(\mathbf1+Q)^{-1/2}$. Differentiating $N=N_0H$ before expanding gives
\[
\begin{aligned}
N^{\mathsf T}dN
&=H V^{\mathsf T}dV H + H(\mathbf1+Q)dH\\
&=V^{\mathsf T}dV-\tfrac12dQ+O(V^3dV),\\
dQ&=dV^{\mathsf T}V+V^{\mathsf T}dV .
\end{aligned}
\]
Here, $O(Q^2)$ denotes matrix terms of degree at least two in $Q$, so the expansion $(\mathbf1+Q)^{-1/2}=\mathbf1-Q/2+O(Q^2)$ with $Q=V^{\mathsf T}V$ gives
\begin{equation}
N^{\mathsf T}dN=\frac12\big(V^{\mathsf T}dV-dV^{\mathsf T}V\big)
+O(V^3dV).
\label{eq:normal-frame-expansion-main}
\end{equation}
The antisymmetric component $(N^{\mathsf T}dN)_{12}$ is $\Omega_N$, and its exterior derivative gives
\begin{equation}
\Omega_N^{(2)}=\frac12\sum_{a=1}^{2}
(V_{a1}\,dV_{a2}-V_{a2}\,dV_{a1}),\qquad
F_N^{(2)}=\sum_{a=1}^{2} dV_{a1}\wedge dV_{a2}.
\label{eq:normal-graph}
\end{equation}
The superscript $(2)$ denotes terms of second degree in $v$, and the remainder symbols record higher powers of the small graph slopes. For example, $O(KV^3)$ is linear in the rotation parameter and at least cubic in $V$.
\\

\noindent
An infinitesimal ambient rotation mixing tangent and normal directions has real parameters $K_{ai}$, $a,i=1,2$, and acts, with $\mathbf1_4$ the four-dimensional identity, by $R_K=\mathbf1_4+\left(\begin{smallmatrix}0&-K\\K^{\mathsf T}&0\end{smallmatrix}\right)$ to first order in $K$. At corresponding graph points, the rotated coordinates satisfy $x'=x-Kv(x)$ and $v'(x')=v(x)+K^{\mathsf T}x$ to first order in $K$. The distinction between the two arguments $x$ and $x'$ matters because a point on the tilted surface moves both horizontally and vertically. To express the new height at a fixed horizontal position $y$, solve the first relation for $x$. One iteration gives $x=y+Kv(y)+O(K^2)$. In the second relation, Taylor expansion at $y$ gives
\[
\begin{aligned}
v'(y)&=v\big(y+Kv(y)\big)+K^{\mathsf T}y+O(K^2)\\
&=v(y)+V(y)^{\mathsf T}Kv(y)+K^{\mathsf T}y+O(K^2).
\end{aligned}
\]
Here, $O(K^2)$ collects terms at least quadratic in the infinitesimal rotation parameters. The term $K^{\mathsf T}y$ is the height of a tilted plane. The term $V^{\mathsf T}Kv$ records the horizontal shift and is quadratic in the bend. Both terms enter the shape identity below.
\\

\noindent
To compare frames, we instead follow the same physical point. Differentiating the rotation law with $dv=V^{\mathsf T}dx$ gives
\[
dx'=(\mathbf1-KV^{\mathsf T})\,dx,\qquad
dv'=V'(x')^{\mathsf T}dx'=(V^{\mathsf T}+K^{\mathsf T})\,dx.
\]
Substituting $dx'$ into $dv'$ and transposing gives the first identity below. For the second, expand the inverse as $(\mathbf1-VK^{\mathsf T})^{-1}=\mathbf1+VK^{\mathsf T}+O(K^2)$. We find
\[
(\mathbf1-VK^{\mathsf T})V'(x')=V(x)+K,\qquad
V'(x')=V+K+VK^{\mathsf T}V+O(K^2).
\]
At first order in $K$, the correction to $V'=V+K$ is quadratic in the slopes. Comparing the transported normal frame to the new canonical frame gives $R_KN(V)=N(V')h_N$, where $h_N\in\mathrm{SO}(2)$ is the relative normal-frame rotation. The group $\mathrm{SO}(2)$ consists of real $2\times2$ matrices preserving both lengths and orientation. Its elements commute because their rotation angles add.
\\

\noindent
The sign of the rotation can be seen before extracting its angle. To the order needed, the upper and lower blocks of the rotated unnormalized frame $R_KN_0(V)$ are $-V-K$ and $\mathbf1-K^{\mathsf T}V$. Multiplying by $N_0(V')^{\mathsf T}$ gives $\mathbf1-K^{\mathsf T}V+V'^{\mathsf T}(V+K)$. The two normalizations in Eq.~\eqref{eq:canonical-frames} subtract half of $V^{\mathsf T}V$ and half of $V'^{\mathsf T}V'$. The terms of total degree two are therefore
\[
\begin{aligned}
&-K^{\mathsf T}V+(V+K)^{\mathsf T}(V+K)
-\tfrac12 V^{\mathsf T}V-\tfrac12(V+K)^{\mathsf T}(V+K)\\
&\hspace{14mm}=\tfrac12(V^{\mathsf T}K-K^{\mathsf T}V)+O(K^2).
\end{aligned}
\]
The terms independent of $K$ cancel because $N$ is orthonormal. The next term linear in $K$ has at least three slopes, since the inverse square roots contain even powers of their slopes. This gives
\begin{equation}
h_N=N(V')^{\mathsf T}R_KN(V)
=\mathbf1+\frac12(V^{\mathsf T}K-K^{\mathsf T}V)+O(KV^3,K^2).
\label{eq:relative-normal-frame-main}
\end{equation}
Write $h_N=\mathbf1+\theta_N\left(\begin{smallmatrix}0&1\\-1&0\end{smallmatrix}\right)$ to first order in $K$, where $\theta_N=(h_N)_{12}$. Because $R_K$ is constant and $N(V')=R_KN(V)h_N^{-1}$, differentiation with all one-forms pulled back to the same graph coordinates yields
\begin{align}
N(V')^{\mathsf T}dN(V')
&=h_N\bigl(N(V)^{\mathsf T}dN(V)\bigr)h_N^{-1}
+h_Ndh_N^{-1},\nonumber\\
\Omega_N'&=\Omega_N-d\theta_N,
\qquad \lambda_N=-\theta_N.
\label{eq:normal-compensator-sign-main}
\end{align}
The second line uses commutativity of $\mathrm{SO}(2)$ and the convention $\delta\Omega_N=d\lambda_N$ in Eq.~\eqref{eq:descent-convention}. Thus, returning to the canonical frame fixes the compensator sign without changing the anomaly convention. For the tangent comparison, the two inverse square roots in the normalized frames contribute $-VV^{\mathsf T}/2$ and $-V'V'^{\mathsf T}/2$ to the product, and the lower components contribute $V'(V^{\mathsf T}+K^{\mathsf T})$. Keeping terms at most linear in $K$ gives
\[
\begin{aligned}
h_T&=E(V')^{\mathsf T}R_KE(V)\\
&=\mathbf1-KV^{\mathsf T}
-\tfrac12(VV^{\mathsf T}+V'V'^{\mathsf T})
+V'(V^{\mathsf T}+K^{\mathsf T})+\cdots\\
&=\mathbf1+\tfrac12(VK^{\mathsf T}-KV^{\mathsf T})
+O(KV^3,K^2).
\end{aligned}
\]
Here, the middle line retains terms through total degree two in the slopes and the rotation. All $K$-independent corrections cancel because $E(V)$ is orthonormal. Using $\lambda_T=-(h_T)_{12}$ and differentiating $(E^{\mathsf T}dE)_{12}$ gives
\begin{equation}
\begin{aligned}
\lambda_N&=\frac12\sum_{a=1}^{2}(K_{a1}V_{a2}-K_{a2}V_{a1})+O(KV^3),\\
\lambda_T&=\frac12\sum_{i=1}^{2}(K_{1i}V_{2i}-K_{2i}V_{1i})+O(KV^3),
\qquad F_T^{(2)}=\sum_{i=1}^{2} dV_{1i}\wedge dV_{2i}.
\end{aligned}
\label{eq:compensators}
\end{equation}
The product $\lambda F$ is cubic in $v$ at the displayed order. A simple bend illustrates the two curvatures. In a patch near the origin, take $v^1=c x^1x^2$, $v^2=c(x^1)^2/2$, where $c$ has units of inverse length. To obtain a compactly supported bend, multiply both heights by a smooth function equal to one on the patch and vanishing outside a larger disk. The rows of $V$ on the patch are $(cx^2,cx^1)$ and $(cx^1,0)$. Hence,
\[
F_N^{(2)}=-c^2\,dx^1\wedge dx^2,\qquad
F_T^{(2)}=-c^2\,dx^1\wedge dx^2 .
\]
Setting $v^2$ to zero leaves $F_T^{(2)}$ unchanged and removes $F_N^{(2)}$. Bending in just one normal direction can curve the induced metric even when the second normal vector stays constant.

\subsection{Three Waves and Fourth Shape Derivatives}
\label{sec:planar-waves}
\label{sec:mixed-rotation}

\noindent
Tilt a plane carrying three waves of independently adjustable amplitudes. The part of the response linear in each wave gives the desired fourth derivative apart from a two-point term removed by reflection. Let $\mathcal G_q[g_1,\ldots,g_q]$ denote the integral of the $q$th kernel against the profiles $g_1,\ldots,g_q$. At fixed coordinates, the tilt consists of a height $f_K(x)=K^{\mathsf T}x$ independent of $v$ and a quadratic correction $Q_K(v)=V^{\mathsf T}Kv$. To keep track of orders, multiply the original bend by a real parameter $u$ and keep $K$ fixed. Since both $V$ and $v$ scale with $u$, the tilt of $uv$ is $f_K+u^2Q_K(v)$. The $q$th term of Eq.~\eqref{eq:shape-expansion} then varies as
\[
\begin{aligned}
\delta_K\!\left(\frac{\mathcal G_q[uv,\ldots,uv]}{q!}\right)
&=\frac{u^{q-1}}{(q-1)!}\,
\mathcal G_q[f_K,\underbrace{v,\ldots,v}_{q-1}]\\
&\quad+\frac{u^{q+1}}{(q-1)!}\,
\mathcal G_q[Q_K(v),\underbrace{v,\ldots,v}_{q-1}]
\qquad(q\geq1).
\end{aligned}
\]
The derivative acts on any one of $q$ identical arguments, giving $q/q!=1/(q-1)!$. For $q=1$, the lists of repeated arguments are empty. To obtain $u^3$, we need $q-1=3$ in the first term or $q+1=3$ in the second. In particular, the third derivative of $W$ supplies powers $u^2$ and $u^4$ and cannot contribute. Denoting the coefficient of $u^3$ by $\left.\delta_K W\right|_{v^3}$, we find
\begin{equation}
\left.\delta_K W\right|_{v^3}
=\frac{1}{3!}\mathcal G_4[f_K,v,v,v]
+\mathcal G_2[Q_K(v),v] .
\label{eq:planar-cubic-ward}
\end{equation}
On the infinite plane, inserting $x^a$ means a momentum derivative at zero, as specified in Appendix~\ref{subsec:tilt-counterterms}. On the compact sphere, the corresponding linear profiles are smooth everywhere.
\\

\noindent
The normal-even two-point kernel is proportional to $\delta_{ij}$, and tangent rotations restrict its scalar factor to depend on a single squared separation. The local part obeys the same statement in momentum space, with $|p|^2$ as its argument. To reflect the experiment, reflect both the bend and the tilt. Set $v'(x)=v(R_Tx)$ and $K'=R_T^{\mathsf T}K$, so that $f_{K'}(x)=f_K(R_Tx)$. The ordinary chain rule gives $V'(x)=R_T^{\mathsf T}V(R_Tx)$ and hence
\[
Q_{K'}(v')(x)=V(R_Tx)^{\mathsf T}R_TR_T^{\mathsf T}K v(R_Tx)
=Q_K(v)(R_Tx).
\]
Changing both integration variables by $R_T$ preserves their squared distance and the measure. Thus, $\mathcal G_2[Q_K(v),v]$ has the same value in both experiments. Taking their difference removes this term even when the two-point function has a local part. The remaining cubic expression measures the odd fourth derivative with one leg specified by the tilt. Its sign can be found by choosing the other three profiles to have definite momenta.
\\

\noindent
Why does the tilt response scale with the fifth power of the wave number? At fixed height amplitudes, scaling the three wave vectors by $\gamma>0$ multiplies each slope by $\gamma$. The frame angle is linear in a slope, while the curvature contains two differentiated slopes, each supplying $\gamma^2$. Hence, the mixed cubic frame coefficient per unit area scales as $\gamma(\gamma^2)^2=\gamma^5$. Doubling all wave numbers multiplies this coefficient by $2^5$.
\\

\noindent
We can isolate the $k^5$ dependence with three real waves. Choose a wave number $k>0$, set $X=kx^1$, $Y=kx^2$, and use $v^1=\varepsilon_1\sin X$ and $v^2=\varepsilon_2\cos Y+\varepsilon_3\cos(X+Y)$ with real amplitudes of length dimension one. For $a=1,2$, let $C_a$ be the coefficient of $\varepsilon_1\varepsilon_2\varepsilon_3$ in the tangent-odd, normal-even part of $\delta_K W$ per unit area for the tilt $K_{bi}=\delta_{ba}\delta_{i1}$. Apply the projector in Eq.~\eqref{eq:parity-projection-main} to the profiles and tilt together. A tangent reflection sends $v(x)$ to $v(R_Tx)$ and $K$ to $R_T K$, while a normal reflection sends $v(x)$ to $R_N v(x)$ and $K$ to $K R_N^{\mathsf T}$.
\\

\noindent
Although a plane wave fills all of space, the response per unit area also describes a large finite sample. For the two local cubic descent densities, average over a period cell of area $(2\pi/k)^2$. Equivalently, taper the profiles smoothly to zero in a layer of fixed width around a square of side $L$. At fixed $k$, the profiles and their derivatives are bounded, so the layer contributes $O(L)$. Dividing by the area and taking $L\to+\infty$ at fixed $k$ removes this contribution. The same estimate covers partial cells at the edges. In general, $t\to+\infty$ denotes unbounded growth through integers for a count and through real values for a distance or scale.
\\

\noindent
The signs of the two descent contributions can be read off directly from the real profiles. For $A=T,N$ and the tilt in direction $a$, let $j_{A,a}$ be the coefficient of $\varepsilon_1\varepsilon_2\varepsilon_3\,dx^1\wedge dx^2$ in $\lambda_A F_A$. For $K_{11}=1$ alone, the tangent angle is proportional to $\partial_2 v^1=0$. The normal angle is proportional to $\partial_1v^2$, which contains only the third wave, and the first two waves have perpendicular momenta in Eq.~\eqref{eq:normal-graph}. Thus, $j_{T,1}=j_{N,1}=0$. For $K_{21}=1$ alone, the normal angle is $\partial_2v^2/2$ and the tangent angle is $-\partial_1v^1/2$. Substitution of the curvatures from Eqs.~\eqref{eq:normal-graph} and~\eqref{eq:compensators} yields
\[
\begin{aligned}
j_{N,2}&=-\tfrac12 k^5\sin X\sin Y\cos(X+Y),\\
j_{T,2}&=-\tfrac12 k^5\cos X\cos Y\cos(X+Y).
\end{aligned}
\]
Write $\langle h\rangle_{\rm cell}=(2\pi)^{-2}\int_0^{2\pi}dX\int_0^{2\pi}dY\,h(X,Y)$. Expanding $\cos(X+Y)=\cos X\cos Y-\sin X\sin Y$ leaves two types of terms. Those containing $\sin X\cos X$ integrate to zero, while each squared sine or cosine has average $1/2$. Thus,
\[
\begin{aligned}
\langle j_{N,2}\rangle_{\rm cell}
&=\tfrac12 k^5\langle\sin^2X\sin^2Y\rangle_{\rm cell}=k^5/8,\\
\langle j_{T,2}\rangle_{\rm cell}
&=-\tfrac12 k^5\langle\cos^2X\cos^2Y\rangle_{\rm cell}=-k^5/8 .
\end{aligned}
\] The two descents therefore give $C_1=0$ and $C_2=\ii k^5(b_N-b_T)/(16\pi)$ in the stated frame convention. For the observable, take the difference of the two tilts,
\begin{equation}
\mathcal P=\frac{4}{k^5}\operatorname{Im}(C_2-C_1)
=\frac{b_N-b_T}{4\pi}
\qquad\text{for the two frame descents}.
\label{eq:real-tilt-extraction}
\end{equation}
The three amplitudes vary independently. Differentiating their product once in each amplitude gives one, so the mixed coefficient carries no additional factorial. Dividing by $k^5$ lets us compare measurements at different wavelengths with the same angles between the waves.
\\

\noindent
To see why the order of the tilts reverses, and a factor of four appears, resolve the real waves into complex ones. Set $p=k(1,0)$, $r=k(0,1)$ and $t=-p-r$. Each real wave contains two exponentials. Of the eight products, only $(p,r,t)$ and $(-p,-r,-t)$ have zero total momentum and survive the period average. Each cosine supplies $1/2$, while the sine supplies $1/(2\ii)$ and $-1/(2\ii)$, respectively. Reversing all momenta also reverses the frame coefficient because it contains five derivatives. The two contributions therefore add with a factor $2/(8\ii)=1/(4\ii)$. For the second tilt, this turns the real coefficient $-k^5(b_N-b_T)/(4\pi)$ of the complex waves into $\ii k^5(b_N-b_T)/(16\pi)$. Since $1/\ii=-\ii$, the imaginary part carries a minus sign. This is why the complex waves in Eq.~\eqref{eq:projector-main} use the first tilt minus the second, while Eq.~\eqref{eq:real-tilt-extraction} uses $C_2-C_1$.
\\

\noindent
The weight in this difference also removes the freedom to add a local term to $W$. To see what must cancel, allow a second wave number $\rho k$ with $\rho>0$. Replace $\cos Y$ and $\cos(X+Y)$ in the second height by $\cos(\rho Y)$ and $\cos(X+\rho Y)$. Denote the two measured coefficients by $C_a(\rho)$, $a=1,2$. In the period average, changing variables from $Y$ to $\rho Y$ leaves the trigonometric averages unchanged. For the frame contribution, the two derivatives in the second spatial direction supply $\rho^2$. Thus, the first tilt still vanishes and the second is multiplied by $\rho^2$.
\\

\noindent
A local term contains six powers of momentum by Eq.~\eqref{eq:local-contact-dimension-main}. A uniform displacement translates the entire graph, so this polynomial must vanish when one momentum is zero. A tilt has a height linear in position and differentiates the polynomial once at that zero momentum. Appendix~\ref{subsec:tilt-counterterms} imposes the translation condition and the rotation and permutation symmetries. The resulting pair of momentum derivatives is proportional to $(1,\rho)$ for every allowed choice of local coefficients. Subtracting $\rho$ times the first tilt from the second therefore cancels the local term. Under the frame hypothesis, we obtain
\begin{equation}
\frac{4}{k^5\rho^2}
\operatorname{Im}\!\big[C_2(\rho)-\rho C_1(\rho)\big]
=\frac{b_N-b_T}{4\pi},\qquad k>0,\quad \rho>0 .
\label{eq:unequal-wave-tilts}
\end{equation}
At $\rho=1$, Eq.~\eqref{eq:unequal-wave-tilts} reduces to Eq.~\eqref{eq:real-tilt-extraction}. At $\rho=2$, the left side becomes $\operatorname{Im}[C_2(2)-2C_1(2)]/k^5$. As $\rho\to0^+$, the frame signal tends to zero. Here and below, $t\to0^+$ denotes approach through positive real values. At $\rho=0$, the waves are collinear, and the division is undefined.
\\

\noindent
This argument removes local subtraction ambiguities with fixed sources and fixed anomaly content. An independent cubic anomaly or a correlation between distinct regions still requires a physical calculation. Adding a localized sector is compatible with the coefficient relation when its anomaly coefficients and full shape distribution are included in the totals and the same completeness condition holds. Changing the flavor lift or making a regular source vary with the shape changes the source prescription, so the coefficients and the measured response must be recomputed. For example, a bulk one-form in an axion-string model, where a periodic scalar winds around the defect, can enter a counterterm~\cite{Harvey:2005it}. We fix the regular flavor lift for monodromy defects, and the intrinsic surface theories in Sec.~\ref{sec:intrinsic-main} use only the induced geometry. In Fig.~\ref{fig:disk-shapes}, a local quartic counterterm requires all four bends at one point, whereas a current correlation requires only two bends in each disk. The sphere weight constructed next removes the local term while retaining sensitivity to the current correlation.

\section{Smooth Sphere Sum Rule}
\label{sec:sphere-main}

\noindent
Imagine bringing four probes closer together while keeping their supports disjoint. At every step, a term requiring overlap within each of two pairs gives zero, just as a term requiring all four probes to meet does. Even perfect measurements along this sequence leave both coefficients undetermined. Two defects can therefore agree at every set of distinct points and respond differently to a tilt. We let the profiles overlap before differentiating and choose a weight that distinguishes the two kinds of coincidence.
\\

\noindent
A tilt gives an unbounded height on the infinite plane and a smooth bounded height on the round sphere. On the sphere, we can describe the same motion by rotating the bent surface in space or by changing its height functions at fixed coordinates. The Ward identity relates this symmetry transformation to the induced changes in the sources. Varying the tilt and three other bends independently then gives a sum rule that equates a weighted integral of the fourth shape derivative to a coefficient of the rotation response. The choice of weight determines which contacts the partition functions reveal.

\subsection{Orientation and Coincident Points}

\noindent
Embed a unit two-sphere as the equator of a unit four-sphere. For a unit vector $n\in\mathbb R^3$ and two real heights $v=(v^1,v^2)$ with $|v|<1$, the bent point is $X(n)=(\sqrt{1-|v|^2}\,n,v)$. The square root keeps $X$ at unit distance from the origin. Write $d\Omega$ for the area element of the reference sphere, with $\int_{S^2}d\Omega=4\pi$. We define the shape derivatives of $W=\ln Z$ per unit reference area.
\\

\noindent
To distinguish four points from their mirror image, we need an orientation as well as distances. For sites $I,J=1,2,3,4$, let $s_{IJ}=1-n_I\cdot n_J=|n_I-n_J|^2/2$. Form the determinant $E$ with rows $(1,n_I)$ in order of increasing $I$. Subtracting the first row from each of the others gives the scalar triple product of three edges of the tetrahedron. Thus, $E$ is six times its signed volume. For normal labels $i_I\in\{1,2\}$, write $\delta_{IJ}=\delta_{i_Ii_J}$ and set
\[
\mathcal A=s_{12}s_{34},\qquad
\mathcal B=s_{13}s_{24},\qquad
\mathcal C=s_{14}s_{23}.
\]
The two weights we use are
\[
\begin{aligned}
T_+&=E^2(\delta_{12}\delta_{34}+\delta_{13}\delta_{24}
+\delta_{14}\delta_{23}),\\
T_-&=E\big[\delta_{12}\delta_{34}(\mathcal C-\mathcal B)
+\delta_{13}\delta_{24}(\mathcal A-\mathcal C)
+\delta_{14}\delta_{23}(\mathcal B-\mathcal A)\big].
\end{aligned}
\]
An exchange of two sites reverses both $E$ and the bracket in $T_-$. A reflection of the sphere reverses only $E$. Thus, $T_-$ respects the exchange symmetry of the four variations and selects the response odd under a tangent reflection. Both weights are even under a common reflection of the normal axes.
\\

\noindent
Apply the fourth derivative $\mathcal G_4$ to these smooth weights before fixing any positions. In components, the two measurements are
\[
\mathcal J_\pm=\sum_{i_1,\ldots,i_4=1}^{2}
\big\langle\mathcal G_{i_1\cdots i_4},
(T_\pm)^{i_1\cdots i_4}\big\rangle_{(S^2)^4}.
\]
For ordinary functions, the bracket integrates their product with measure $\prod_{I=1}^4 d\Omega_I$. For a delta function or one of its derivatives, the bracket evaluates the weight or its derivatives on the appropriate set of coincident points.
\\

\noindent
When all four sites approach one point within distance $\delta$, each edge has two tangent components of order $\delta$ and a component perpendicular to the tangent plane of order $\delta^2$. Hence, $E=O(\delta^4)$. Each $s_{IJ}$ is $O(\delta^2)$, so both weights vanish to at least eighth order as $\delta\to0^+$. A local term with at most six derivatives of delta functions therefore gives zero. This covers the local fourth variations allowed by the dimension of the displacement operator.
\\

\noindent
Two coincident pairs behave differently. Put sites 1 and 3 at opposite poles. Move site 2 away from the north pole along the first Cartesian axis by a small angle $t$ and site 4 away from the south pole along the second axis by $w$. Their positions are $(\sin t,0,\cos t)$ and $(0,\sin w,-\cos w)$. In the $1212$ component, the weight is
\[
T_-^{1212}=2\sin t\sin w\,[-2(\cos t+\cos w)],
\qquad
\left.\partial_t\partial_w T_-^{1212}\right|_{t=w=0}=-8.
\]
Although the weight itself vanishes on both pairs, one derivative within each pair can produce a finite signal. The two pair centers remain a diameter apart.
\\

\noindent
For example, an undifferentiated delta function in each relative coordinate samples the weight at $t=w=0$, which is zero. Differentiating each delta function transfers one derivative to the weight. The two minus signs from integration by parts cancel, so this term samples the mixed derivative $-8$. This number describes the weight's sensitivity. The defect theory determines the coefficient multiplying it. We will see both possibilities in Secs.~\ref{sec:intrinsic-main} and~\ref{sec:contact-main}.

\subsection{Rotation Identity for Smooth Profiles}

\noindent
An infinitesimal rotation mixing the first three coordinates of $X$ with the height directions produces the tilt $f^i(n)=K_i\cdot n$, where $K_i\in\mathbb R^3$ for $i=1,2$. Put $s=\sqrt{1-|v|^2}$. At corresponding points, the changes of $v^i$ and $s n$ are $s f^i$ and $-\sum_{j=1}^2 v^jK_j$. The tangent projection of $K_j$ is the sphere gradient $\nabla f^j$. Subtracting the change of $v^i$ caused by the shift of $n$ gives the variation at a fixed coordinate,
\[
\delta_f v^i=s f^i+\frac1s\sum_{j=1}^2 v^j\nabla f^j\cdot\nabla v^i
= f^i+\tfrac12\ell_{2,f}^i[v,v]+O(v^4).
\]
For profiles $g,h$, the bilinear term follows by collecting the coefficient of $tu$ in this expression with $v=tg+uh$. It is
\[
\ell_{2,f}^i[g,h]=-f^i(g\cdot h)
+\sum_{j=1}^2\nabla f^j\cdot(g^j\nabla h^i+h^j\nabla g^i).
\]
Let $\mathcal G_q$ denote the $q$th derivative on smooth profiles, for $q=2,4$. Set $v=\sum_{I=1}^3 t_Ig_I$ and denote the coefficient of $t_1t_2t_3$ in $\delta_f W$ by $\mathcal A_3[g_1,g_2,g_3]$. The $f$ part of the tilt, independent of $v$, acts on the quartic term of $W$, while its quadratic correction acts on the quadratic term. Thus,
\[
\mathcal G_4[f,g_1,g_2,g_3]+
\sum_{(I,J,L)\,\mathrm{cyclic}}\mathcal G_2[\ell_{2,f}[g_I,g_J],g_L]
=\mathcal A_3[g_1,g_2,g_3],
\]
where the triples are $(1,2,3),(2,3,1),(3,1,2)$. This is the cubic rotation Ward identity.
\\

\noindent
Assume that the fixed sources preserve proper rotations of the sphere and the normal plane. A rotation-invariant quadratic kernel in the normal-even channel has no tangent-odd part. Indeed, it pairs only spherical harmonics of the same degree $\ell=0,1,\ldots$. These are angular modes with Laplacian eigenvalue $-\ell(\ell+1)$ and parity $(-1)^\ell$ under $n\mapsto-n$. Their product is even, including for a distributional kernel. The gradient contraction in $\ell_{2,f}$ also preserves parity. Hence, the quadratic terms drop out of the odd projection.
\\

\noindent
Every monomial in $T_-$ has degree at most two at each site and odd total degree. At least one site therefore enters linearly, exactly as a tilt. Applying the identity term by term shows that the projected cubic variation determines $\mathcal J_-$. By Eq.~\eqref{eq:ward-matching-sphere-main}, two theories with the same projected variation up to allowed local counterterms give the same integral even if their separated correlations differ.

\subsection{Three Measurements of Fourth Derivatives}
\label{sec:body-three-measurements-of-fourth-derivatives}

\noindent
Write $n=(x,y,z)$ and define $q=x^2-y^2$, $r=2xy$ and $h=x^2+y^2-2z^2$. The tilt $z$ raises one pole and lowers the other. The quadratic profile $q$ bends the ends of the first and second axes in opposite directions, and rotating it through $\pi/4$ gives $r$. Let $\mathscr D[p_1,p_2;p_3,p_4]$ denote the coefficient of $t_1t_2t_3t_4$ in $W$ for $v=(t_1p_1+t_2p_2,t_3p_3+t_4p_4)$.

\subsubsection{Angular Profiles}

\noindent
At each site, a quadratic polynomial on the unit sphere is the sum of a constant, a linear function, and a traceless quadratic form. These have angular momenta $0,1,2$, respectively. Since $T_-^{1111}=T_-^{2222}=0$ and a lone normal index cannot be paired, only permutations of $1122$ contribute. A string such as $1122$ fixes the four normal directions in order, with no sum. For the final contraction to be a scalar, the two profiles of each polarization must combine to the same angular momentum as the other pair. Identical angular momenta within a symmetric pair combine only to even values. With one or three linear profiles, the allowed patterns are $(1,2;0,2)$, $(1,2;2,2)$ and $(1,2;1,1)$ up to exchanges. We can therefore take the three representatives
\[
\mathscr D_1=\mathscr D[z,q;1,r],\quad
\mathscr D_2=\mathscr D[z,q;h,r],\quad
\mathscr D_3=\mathscr D[z,q;x,y].
\]
Here, $1$ denotes a constant height in the second normal direction.

\subsubsection{Six Deformed Spheres}
\label{sec:body-six-deformed-spheres}

\noindent
How can reversing only the tilt $p_1=z$ isolate a derivative in four amplitudes? At fixed values of the other three bends, the reversal selects every term odd in the tilt. Rotations of the sphere and normal axes let the same two shapes select odd powers of the other three amplitudes as well. For each quartet $p$, take $v_{p,\pm}=\epsilon(\pm p_1+p_2,p_3+p_4)$ with $0<\epsilon<1/\sqrt{13}$. This bound keeps $|v|<1$. Choose $\epsilon$ small enough that $Z$ stays nonzero throughout the cube $|t_I|\leq\epsilon$, $I=1,\ldots,4$, and follow its logarithm continuously from zero deformation. In a phase convention invariant under the proper rotations used here,
\[
\mathscr D[p_1,p_2;p_3,p_4]=
\lim_{\epsilon\to0^+}\frac{1}{2\epsilon^4}
\ln\frac{Z[v_{p,+}]}{Z[v_{p,-}]} .
\]
The factor $1/2$ follows by averaging $W$ over the sixteen choices $t_I=\pm\epsilon$, weighted by the product of their signs. Only powers odd in every amplitude survive, beginning with the desired product. For the first quartet, a quarter-turn about the $z$ axis reverses $q$ and $r$, and a half-turn about the $x$ axis reverses $z$ and $r$. A half-turn of the normal plane reverses all four signs. These operations generate the eight choices with positive sign product. Starting from $v_{p,-}$ gives the other eight. The second quartet uses the same rotations. For the third quartet, half-turns about the $x$ and $y$ axes reverse $(z,y)$ and $(z,x)$, respectively. Together with the normal half-turn, they give the same count. Each group has weight $8/16$ in magnitude. The next allowed powers raise the total degree from four to six. For a smooth functional, division by $\epsilon^4$ therefore leaves a leading bias of at most order $\epsilon^2$.
\\

\noindent
At fixed profiles, estimate the same mixed derivative at $\epsilon$ and $\epsilon/2$. Halving the amplitude divides the $\epsilon^2$ term by four. Multiplying the second estimate by four, subtracting the first and dividing by three cancels that term. For a sufficiently smooth functional, the remaining bias is of fourth order by Eq.~\eqref{eq:sphere-two-amplitudes}.
\\

\noindent
Smaller bends demand more precise phases. If each logarithm has absolute error at most $\delta_W$, their difference has error at most $2\delta_W$. Division by $2\epsilon^4$ gives a bound of $\delta_W/\epsilon^4$, which increases sixteenfold at half amplitude. The combined estimate thus has measurement error at most $(4\cdot16+1)\delta_W/(3\epsilon^4)$. The smallest accessible bend need not give the most accurate result.

\subsubsection{Relative Weights from Local Terms}

\noindent
Each derivative can depend on the local subtraction convention. To find a combination that cancels this dependence, apply the three measurements to the local functionals in Eq.~\eqref{eq:sphere-local-angular-probes}. Their triples are proportional to $(0,24,-7)$ and $(14,8,7)$, respectively. Since all four variations in each functional act at one point, the two scalar products with the desired weights must vanish. Thus, $24w_2=7w_3$ and $14w_1+8w_2+7w_3=0$, giving $(w_1,w_2,w_3)\propto(16,-7,-24)$. Projecting $T_-$ on the first quartet fixes the remaining scale. In Eq.~\eqref{eq:three-sphere-angular-weights}, the first projection gives $10/2$ per ordering, with eight orderings and six normal assignments. Hence, $w_1=240$ and
\[
\mathcal J_-=240\mathscr D_1-105\mathscr D_2-360\mathscr D_3 .
\]
Correlations between distinct pairs can still contribute.

\subsection{Normalization and Frame Contributions}
\label{sec:body-normalization-and-frame-contributions}

\noindent
To relate the sphere measurement to a planar integral, first consider four distinct sites. A conformal map sends their ordered positions to $(\infty,z,1,0)$, where $z\in\mathbb C\setminus\{0,1\}$ now denotes the cross ratio. For $z=u+\ii w$ with real $u,w$, reflection across the real axis sends the variable point to its complex conjugate $\bar z=u-\ii w$. After extracting the scaling factors, the $1122$ component of $T_-$ becomes $\ii(z-\bar z)(1-z-\bar z)/16$. Only the factor $z-\bar z$ changes sign under this reflection. The integral over transformations of the three reference positions in Appendix~\ref{subsec:sphere-unfolding} gives $16\pi^3\bar D_{1111}$, with the scalar box function
\[
\bar D_{1111}=\int_0^1 da\int_0^{1-a}
\frac{db}{ab+a(1-a-b)|z|^2+b(1-a-b)|1-z|^2}.
\]
The resulting coefficient $\ii\pi^3$ divided by the planar coefficient $\pi^2/96$ in Eq.~\eqref{eq:dkk-kernels-main} gives $96\ii\pi$. We therefore use $a_-=\mathcal J_-/(96\ii\pi)$. In the even channel, the corresponding normalization is $-\mathcal J_+/384$. For example, a decoupled surface CFT with $c_L=c_R=c$ coupled only through its induced metric gives $\mathcal J_+=-384c$.
\\

\noindent
Matching the planar displacement sum rule~\cite{Drukker:2025dfm} fixes the normalization at distinct points. Extending it to the full shape response requires care. No conformal map can send coincident reference points to distinct positions. A term supported on their coincidence can therefore disappear from the planar integral. To fix the normalization without this ambiguity, we first use a reference functional whose weighted integral converges absolutely. Let $\mathfrak M$ be a three-dimensional surface spanning the bent sphere in five-dimensional hyperbolic space, stationary under interior variations of its volume. For its normal connection $\Omega_N$, define
\[
W_{\rm cal}=\frac{\ii b_N}{2\pi}\int_{\mathfrak M}\Omega_N\wedge d\Omega_N,
\qquad
\delta W_{\rm cal}=\frac{\ii b_N}{2\pi}
\int_{\partial\mathfrak M}\lambda_N\,d\Omega_N .
\]
The variation follows by substituting $\delta\Omega_N=d\lambda_N$ and integrating the exterior derivative. The connection begins at second order in the bend, so the fourth derivative requires only the linear solution for the interior heights. The kernel in Eq.~\eqref{eq:ballK} gives this solution. For a boundary layer of thickness $\varepsilon$, the convergence estimate in Eq.~\eqref{eq:calibrator-tail-bound-main} bounds the absolute contribution by a constant times $\varepsilon^2(1+|\ln\varepsilon|)$ as $\varepsilon\to0^+$. Thus, changing the order of integration preserves the complete result in this example. The cubic rotation identity transfers the normalization to other representatives of the same projected variation.
\\

\noindent
We can now evaluate the two frame contributions separately on the surface. For a normal rotation, each pair of bends inserts a current through the induced connection. The inverse sphere Laplacian with the constant mode removed links the two pair centers $n,m$. In terms of $t=(1-n\cdot m)/2$, its kernel is $(1+\ln t)/(4\pi)$. The angular integral over $m$ contributes $4\pi\,dt$ after the azimuthal average. Differentiating the two connections with respect to $T_-$ gives the polynomial in Eq.~\eqref{eq:normal-calibration-polynomial-main}. For one assignment of profiles, the integral is
\[
\int_0^1(1+\ln t)(-32-128t+576t^2-384t^3)\,dt=24 .
\]
The polynomial has zero average, and $\int_0^1t^j\ln t\,dt=-1/(j+1)^2$ for $j=0,1,2,3$. The six normal assignments, four ways to distribute the profiles between the connections and area $4\pi$ of the first center give
\[
\mathcal J_N=6\cdot4\cdot24\cdot4\pi\,\frac{\ii b_N}{2\pi}
=1152\ii b_N.
\]
For a tangent rotation, two bends change the metric and insert the stress tensor. In our orientation, the holomorphic and antiholomorphic central charges are $c_R$ and $c_L$, so $c_R-c_L=24b_T$. With $u=n\cdot m$, the metric variation differentiates the weight once at each site. Contracting these derivatives with the two chiral polarizations gives $-16\ii(1-u)^2$ and its conjugate by Eq.~\eqref{eq:sphere-stress-derivative-main}. Their difference divided by the stress correlation denominator $4(1-u)^2$ is $-8\ii$. Including the normal contraction and angular measures gives
\[
\mathcal J_T=6\,\frac{c_R-c_L}{16\pi^2}\,8\pi^2
\int_{-1}^{1}(-8\ii)\,du=-1152\ii b_T .
\]
The opposite signs follow from the orientation dependence of the two correlations. Appendices~\ref{subsec:sphere-normal-calibration} and~\ref{subsec:sphere-tangent-calibration} give the respective angular contractions.
\\

\noindent
At fixed regular sources, if the two frame rotations account for the projected cubic variation up to local counterterms, we obtain
\[
a_-=\frac{\mathcal J_N+\mathcal J_T}{96\ii\pi}
=\frac{12}{\pi}(b_N-b_T).
\]
If the same coefficients account for the planar tilt experiment, this also gives $a_-=48\mathcal P$. An additional variation contributes the residual in Eq.~\eqref{eq:residual-shape-anomaly-main}. Matching one measured number constrains only its projection onto the chosen weight.
For example, the curvature coupling of a probe D7-brane gives $b_N=-b_T=N_c/48$ for $N_c$ units of flux. The D3 contribution shifts both coefficients by $-N_c/48$. Their difference remains $N_c/24$, so the frame contribution is $N_c/(2\pi)$ in both descriptions. Determining whether this exhausts the full displacement response requires transporting the remaining sources through the bend. The same weight also tests what four distinct probes miss. In the theories of Sec.~\ref{sec:intrinsic-main}, the entire odd signal comes from coincident pairs and is invisible to those probes.

\section{Intrinsic Surface Theories and Pair Contacts}
\label{sec:intrinsic-main}

\noindent
Bend four disjoint patches of the plane. In our surface theories, the mixed fourth derivative of $\ln Z$ vanishes. Now apply two variations in each of two distant disks. The phase can depend on their separation even though the disks never touch. What carries the correlation across the gap?
\\

\noindent
Surface fields propagate across the flat region between the disks. They couple to the induced metric and the normal connection, both of which first change at quadratic order in the heights. Within each disk, one bend changes the source seen by the other. Each pair thus inserts a local operator. The four variations measure the two-point function of these operators.
\\

\noindent
Near the plane, the bend directions in each disk select the normal current of free fermions. Appendix~\ref{app:pair-contacts-in-position-and-momentum-space} derives its kernels in position and momentum space and Appendix~\ref{app:two-disjoint-bends-and-normal-current} integrates them against smooth profiles. For the interacting theory, we keep the full slopes at finite amplitude. In Fig.~\ref{fig:disk-shapes}, reverse $v^2$ only in the second disk. Taking the phase of $Z[v_+]$ minus that of $Z[v_-]$ cancels the phase of the first bend alone. Flatten the first disk and repeat to measure the phase change from the second bend alone. Subtracting the bottom reading from the top one isolates the phase linking the disks. It distinguishes four couplings whose magnitudes agree on every graph.

\subsection{Local Sources and Coincident Pairs}
\label{sec:body-local-sources-and-coincident-pairs}

\noindent
For the fields on $\Sigma$, minimal coupling means that the shape enters only through the induced metric $g$ and the normal connection $A$ in the graph frame. For heights $v^1,v^2$ over the plane, write $\partial_a=\partial/\partial x^a$ for $a=1,2$. If the columns of $N$ are the orthonormal normal vectors, then
\[
\begin{aligned}
g_{ab}&=\delta_{ab}+\sum_{i=1}^2\partial_a v^i\,\partial_b v^i,
\qquad a,b=1,2,\\
A&=(N^{\mathsf T}dN)_{12},\\
A^{(2)}&=\frac12\sum_{a=1}^2
\left(\partial_a v^1\,d\partial_a v^2
-\partial_a v^2\,d\partial_a v^1\right).
\end{aligned}
\]
Only the quadratic part $A^{(2)}$ of the connection mixes the two heights at this order. Here, $d$ differentiates along the plane. Varying each height once therefore probes the normal current. Varying one height twice probes the stress tensor through the metric.
\\

\noindent
In one disk, set $v^1=s f$ and $v^2=t g$ for independent real amplitudes $s,t$ and smooth real profiles $f,g$ of compact support. Here, the second profile is a scalar distinct from the metric. The metric contains $s^2$ and $t^2$ but no $st$. In the connection, exchanging $f$ and $g$ reverses the coefficient of $st$. For proportional profiles, bilinearity leaves it unchanged, so it vanishes even for complete overlap. The two different profiles in Fig.~\ref{fig:disk-shapes} allow us to probe the current without a mixed metric variation.
\\

\noindent
To see the support of the response, write $Y=(g,A)$ and $W[v]=\widehat W[Y[v]]$. Set $v=\sum_{j=1}^4t_j f_j$, where the $t_j$ are real amplitudes and the $f_j$ are smooth two-component profiles. For $i,j=1,\ldots,4$, denote the mixed derivative of $Y$ at zero amplitudes by $Y_{ij}=\partial_{t_i}\partial_{t_j}Y|_{t=0}$. Let $D^2\widehat W[B,C]$ denote the second derivative at $Y[0]$ in the two source directions $B,C$. Place $f_1,f_2$ in one disk and $f_3,f_4$ in a disjoint disk. Then,
\begin{equation}
\left.\partial_{t_1}\partial_{t_2}\partial_{t_3}\partial_{t_4} W[v]\right|_{t=0}
= D^2\widehat W[Y_{12},Y_{34}] .
\label{eq:m4-pairs}
\end{equation}
On the plane, the first derivatives of $Y$ vanish, and locality excludes any derivative of $Y$ involving both disks. Only the quadratic term in the Taylor expansion of $\widehat W$ can survive, with two derivatives on each factor. Interchanging the factors cancels the coefficient $1/2!$. For four disjoint supports, even $Y_{12}$ and $Y_{34}$ vanish.
\\

\noindent
In position space, the two variations in each disk must meet at a point. Derivatives of the profiles in $A^{(2)}$ correspond to derivatives of the delta functions that impose these coincidences, giving the pair contact in Eq.~\eqref{eq:m4-pairs}. A local term involving all four variations would require the disks to overlap. For disjoint disks, the correlation between the two local insertions carries the signal. With fixed profiles and nonzero leading moments and angular factors, the decay at large center separation $R$ measures the scaling dimension of the exchanged operator. A dimension-one current gives a term proportional to $R^{-2}$, while a dimension-two stress tensor gives a term proportional to $R^{-4}$. Eqs.~\eqref{eq:intrinsic-even-odd-packets} and~\eqref{eq:intrinsic-tangent-packets} give the angular dependence.

\subsection{Fermion Determinants and Current Bounds}

\noindent
A complex fermion of normal weight $q_N$ acquires a factor $\exp(\ii q_N\lambda)$ when the normal axes rotate by $\lambda$. For half-integer $q_N$, a full turn contributes the same minus sign as a full tangent rotation of a spinor. The two signs cancel for a simultaneous turn, as required by the ambient spin representation. Choosing opposite weights in each chirality implements a normal reflection by exchanging the two fields. Integrating over these free fermions gives the determinant of their kinetic operator in the chosen frame.
\\

\noindent
For chirality $X=L,R$, the level $k_X$ of the normal current is the coefficient of the inverse square of the chiral separation in its two-point function. A complex fermion of unit charge has level one. A fermion of charge $q_N$ contributes $q_N^2$ because each insertion brings one power of the charge. Independent determinants multiply, so their contributions to $W=\ln Z$ add. The level sum and difference enter the response through
\[
K_N=k_L+k_R,\qquad 2b_N=k_L-k_R,\qquad
\pi a_-=6(k_L-k_R)+\frac{\kappa}{2}.
\]
The factor of two in the middle relation comes from the term $q_N^2e_N^2/2$ in the anomaly polynomial for a left mover, with the opposite sign for a right mover. The last relation follows from Eq.~\eqref{eq:central}. A rigid tilt transports all the geometric sources in these theories, leaving only the two frame rotations in the projected variation.
\\

\noindent
For an integer $m$, give two left-mover weights $\pm(m+1/2)$ and two right-mover weights $\pm(m-1/2)$. Each chirality has central charge two, so $\kappa=0$. The levels are $2(m+1/2)^2$ and $2(m-1/2)^2$, giving
\[
K_N=4m^2+1,\qquad b_N=2m,\qquad a_-=\frac{24m}{\pi}.
\]
The choices $m=1$ and $m=-1$ both give $K_N=5$ and vanishing force correlations at four distinct points. Yet their sphere measurements are $\mathcal J_-=\pm2304\ii$, respectively. This answers the question in Sec.~\ref{sec:sphere-main}. The entire signal comes from coincident pairs, for which exchanging the chiral current strengths reverses the odd response.
Varying $m$ makes $|a_-|$ arbitrarily large at fixed $\kappa$ while all separated displacement correlators vanish. Multiplying each determinant by the partition function of the same independent defect with positive displacement norm yields all examples that share a common positive norm without changing any differences in $a_-$.
\\

\noindent
An independent measurement of $K_N$ changes the conclusion. In a unitary intrinsic theory, a current creates a state of squared norm $k_X$, so both levels are nonnegative~\cite{Karateev:2020axc}. Thus, $|k_L-k_R|\leq K_N$. Whenever the two frame contributions exhaust the projected tilt response, this gives
\[
\left|\pi a_- -\frac{\kappa}{2}\right|\leq6K_N .
\]
Equality holds precisely when at least one level vanishes. For one pair of opposite half-integer weights $\pm q_X$ in each chirality, the restriction is stronger. Since $k_X=2q_X^2$ and $\kappa=0$, the two numbers $K_N\pm\pi a_-/6$ must be odd squares (Eq.~\eqref{eq:intrinsic-level-square-test}). At $K_N=25$, the two squares add to $50$. The ordered possibilities $(49,1)$, $(25,25)$ and $(1,49)$ give $\pi a_-=144,0,-144$, respectively. Thus, the level sum alone fixes neither sign nor magnitude.

\subsection{Magnitude and Phase at Finite Amplitude}
\label{sec:body-magnitude-and-phase-at-finite-amplitude}

\noindent
To compare magnitude and phase at finite amplitude, take $c_L=c_R$ and the planar vacuum with compactly supported bends. At fixed metric $g$, we first determine how the partition function $Z[g,A]$ depends on an independent normal source $A$. Only then do we substitute the induced connection. We use common local subtraction and frame conventions on all graphs and quote the surface determinant phase before any cancellation by the bulk.
\\

\noindent
Separate the connection into a gradient and a gradient turned through a right angle,
\[
A=d\phi+*_g d\psi,\qquad
\Delta_g\phi=\nabla^a A_a,\qquad \Delta_g\psi=*_g dA.
\]
In an oriented orthonormal frame, the Hodge star $*_g$ rotates one-forms by a positive quarter turn. Taking the metric divergence $\nabla^a A_a$ of $A$, summed over $a=1,2$, removes the rotated gradient. This leaves the Laplacian $\Delta_g$ of $\phi$, the divergence of its gradient. The curl removes the ordinary gradient by taking $dA$ and applying the star, which divides two-forms by the area form. We fix the additive constants by setting both potentials to zero at infinity. To see uniqueness, add the point at infinity to form a sphere. For every smooth curl-free one-form, there is a gradient. If its divergence vanishes, integrating that equation against the potential shows that the gradient has zero squared norm.
\\

\noindent
The same current identity governs the free determinants and the interacting example below. Since normal rotations commute, the current product in each chirality has a double pole of strength $k_X$ and no simple pole. Holding the other insertions fixed and subtracting the double poles leaves a regular chiral one-form on the sphere. Its coefficient is analytic on the entire complex plane and decays at infinity, so it vanishes. Iterating the subtraction pairs all currents. For the same reason, the Ward identity with a finite source is linear in $A$~\cite{Sevrin:1993sz}, and its solution admits no extra regular one-form. For $0\leq t\leq1$, set $Z(t)=Z[g,tA]/Z[g,0]$. If $Q_g[A]$ denotes the coefficient of $t^2$ in $\ln Z(t)$, the identity including the local two-current contact gives
\[
\frac{dZ(t)}{dt}=2t Q_g[A]Z(t),\qquad Z(0)=1,
\qquad Z(t)=\exp\!\left(t^2 Q_g[A]\right).
\]
Appendix~\ref{app:current-ward-identity-at-finite-source} shows that the logarithm is exactly quadratic in $A$. Since $A$ depends nonlinearly on the heights, higher powers of the bend still occur.
\\

\noindent
To identify the two parts of $Q_g$, write $(B,C)_g=\int_\Sigma B\wedge *_g C$ without complex conjugation and $u_\pm=\phi\pm\ii\psi$. Integrating the double poles gives the first two terms below. In a scale-free prescription, a quadratic local term has no derivatives because the two factors of $A$ already supply two inverse powers of length. Since $A\wedge A=0$, the only such scalar integral is proportional to $(A,A)_g$. A pure gradient has zero curvature, so turning it on from zero source leaves the determinant unchanged. This fixes the local term to cancel the result at $\psi=0$,
\[
8\pi Q_g[A]
=k_R(du_+,du_+)_g+k_L(du_-,du_-)_g-K_N(A,A)_g .
\]
The gradient and the turned gradient are orthogonal under the integral. Consequently, $(A,A)_g=(d\phi,d\phi)_g+(d\psi,d\psi)_g$. The terms quadratic in $d\phi$ cancel. Integrating the remaining mixed term by parts gives $(d\phi,d\psi)_g=-\int_\Sigma\phi\,dA$. We obtain
\begin{equation}
\ln\frac{Z[g,A]}{Z[g,0]}
=-\frac{K_N}{4\pi}\int_\Sigma d\psi\wedge *_g d\psi
+\frac{\ii b_N}{2\pi}\int_\Sigma\phi\,dA .
\label{eq:m4-current}
\end{equation}
A rotation through angle $\lambda$ shifts $\phi$ to $\phi+\lambda$ up to a constant, leaving $dA$ unchanged. Thus, the second term reproduces the frame anomaly, while the first determines the magnitude at fixed metric. In two dimensions, local rescalings of the metric preserve $*_g$ on one-forms. Since the purely metric anomaly cancels in the ratio and normal reflection forbids a trace anomaly linear in $dA$, the calculation in flat conformal coordinates applies to the induced metric.

\subsection{Two Disks and Four Interacting Couplings}
\label{sec:interacting-disks-main}

\noindent
Return to Fig.~\ref{fig:disk-shapes}. For disk labels $s=1,2$, let $f_s,g_s$ be real smooth heights supported inside disk $s$. The four graphs are
\[
v_\pm=(f_1+f_2,g_1\pm g_2),\qquad w_\pm=(f_2,\pm g_2).
\]
Within each pair, reversing the second height preserves the metric. In the graph frame, the connection of $v_\pm$ is $\mathcal A_1\pm\mathcal A_2$, where $\mathcal A_s$ is the connection in disk $s$ of the plus graph. The connections of $w_\pm$ are opposite. The pure metric terms cancel within each pair, and any local change of phase cancels point by point in the quotient $\mathscr R_{12}$ of Eq.~\eqref{eq:intro-ratio}. Choose its logarithm continuously from zero at the plane.
\\

\noindent
Using the common metric of $v_+,v_-$, decompose each $\mathcal A_s=d\phi_s+*_g d\psi_s$. The potential of the sum or difference is the corresponding sum or difference of potentials. Subtracting the two quadratic expressions in Eq.~\eqref{eq:m4-current} retains only the cross terms,
\begin{equation}
\begin{aligned}
\pi\ln\mathscr R_{12}
&=-K_N(d\psi_1,d\psi_2)_g+\ii b_N\mathcal I_{12},\\
\mathcal I_{12}
&=\int_\Sigma(\phi_1\,d\mathcal A_2+\phi_2\,d\mathcal A_1).
\end{aligned}
\label{eq:m4-mixed}
\end{equation}
Although the connections have disjoint supports, their potentials solve differential equations on the entire graph. They can overlap as in Eq.~\eqref{eq:m4-mixed}. This explains why the frame convention must be local. Rotating each graph by its own angle $-\phi$ would erase the phase, but finding this angle requires solving a global equation. Bending only the second disk could then change the axes in the first.
\\

\noindent
Measure lengths in units of the disk radius and set the centers at $(0,0)$ and $(R,0)$ with $R>2$. For a nonzero smooth radial function $\chi$ supported inside the unit disk, use $(f_s,g_s)=\eta(\chi,\partial_s\chi)$ in local coordinates about each center, with real $\eta$ and no sum over $s$. Reflection across the line of centers preserves the metric and $\mathcal A_1$ and reverses $\mathcal A_2$. The real overlap therefore vanishes at every amplitude. For the phase, the leading moment of each connection follows from $A^{(2)}$ by integration by parts and radial symmetry,
\[
\int_{\mathbb R^2}d^2x\,(\mathcal A_s)_a
=-\eta^2\delta_{as}\mathcal Q_\chi+O(\eta^4),\qquad
\mathcal Q_\chi=\int_{\mathbb R^2}d^2x\sum_{b=1}^2
(\partial_1\partial_b\chi)^2>0 .
\]
With its source in either disk, the flat Green function $G_0(x)=\ln|x|/(2\pi)$ is harmonic throughout the other, with zero Laplacian. For these radial profiles, the divergence and curl of the leading connection contain only first angular harmonics, proportional to $\cos\theta$ or $\sin\theta$ at polar angle $0\leq\theta<2\pi$. Angular averaging therefore selects the first derivative of a harmonic test function at the center (Eq.~\eqref{eq:intrinsic-packet-dipoles}). The overlap $\int_\Sigma d\phi_1\wedge\mathcal A_2$ therefore reduces at leading order to the product of the two moments times $\partial_1^2G_0(R,0)=-1/(2\pi R^2)$.
\\

\noindent
To see why both terms in $\mathcal I_{12}$ give the same answer, expand $\int_\Sigma\mathcal A_1\wedge\mathcal A_2=0$. The wedge of two gradients integrates to zero by parts, as does the wedge of two turned gradients. The remaining terms give $\int_\Sigma d\phi_1\wedge\mathcal A_2=\int_\Sigma d\phi_2\wedge\mathcal A_1$. Integration by parts then gives $\mathcal I_{12}=-2\int_\Sigma d\phi_1\wedge\mathcal A_2$. Hence, at fixed $R>2$,
\[
|\mathscr R_{12}|=1,\qquad
\arg\mathscr R_{12}=
\frac{b_N\mathcal Q_\chi^2}{\pi^2R^2}\eta^4+O_R(\eta^6).
\]
The flat plane fixes the starting angle. For $z\ne0$, adding a full turn to $\arg z$ leaves $z=|z|\exp(\ii\arg z)$ unchanged. To measure the angle itself, we follow the phase of the ratio continuously from zero as we turn on the bends. The error constant can depend on $R$ and the profile. The coefficient is nonzero for $b_N\ne0$, so small bends give a signed measurement without a full-turn ambiguity.
\\

\noindent
For an interacting realization, take the diagonal $\mathrm{SU}(2)_k$ Wess--Zumino--Witten theory at positive integer level $k$~\cite{Witten:1983ar,Knizhnik:1984nr}. Its matrix field is unitary with determinant one, and $c_L=c_R=3k/(k+2)$. Couple the normal rotation through angle $\lambda$ to left and right diagonal rotations generated by $n_X\operatorname{diag}(1,-1)$ for $X=L,R$. Left multiplication and inverse right multiplication give the two first-row entry phases $\exp(\ii p\lambda)$ and $\exp(\ii q\lambda)$, with $p=n_L-n_R$ and $q=n_L+n_R$. The winding numbers $p,q$ must be integers so that a full turn acts trivially. When $p$ and $q$ have different parities, $n_L=(p+q)/2$ and $n_R=(q-p)/2$ are both half-odd-integers. Each rotation then contributes a minus sign under a full turn, and the two signs cancel in the action on the matrix field. The reference current for the generator $\operatorname{diag}(1,-1)/2$ has level $k/2$. Multiplying this generator by $2n_X$ multiplies its current two-point function by $(2n_X)^2$. Thus,
\[
\begin{aligned}
k_L&=\tfrac{k}{2}(p+q)^2,& k_R&=\tfrac{k}{2}(q-p)^2,\\
K_N&=k(p^2+q^2),& b_N&=kpq .
\end{aligned}
\]
Only one generator in each chirality couples to $A$, so the commuting current calculation applies even in this interacting theory.
\\

\noindent
Choose $k=3$ and $p^2+q^2=65$. The metric contribution at $A=0$ is the same for all couplings, and Eq.~\eqref{eq:m4-current} fixes the remaining magnitude through $K_N=195$ for every graph. For the smaller absolute winding $u=0,\ldots,5$, only $65-1^2=64$ and $65-4^2=49$ are squares. Thus, representatives $(\pm1,8)$ and $(\pm4,7)$ give $b_N=\pm24,\pm84$ and $\pi a_-=\pm288,\pm1008$, respectively. For the same profiles and nonzero reference phase, Eq.~\eqref{eq:m4-mixed} gives a ratio $84/24=7/2$ between the two positive phase responses. The common geometric factor preserves this ratio at finite amplitude on the continuous branch (Eq.~\eqref{eq:intrinsic-wzw-phase-ratio}). Changing the sign of $p$ leaves $p^2+q^2$ fixed and reverses $pq$. The phase magnitude identifies $|pq|$ and the sign selects the coupling within each pair.
\\

\noindent
Turn the derivative in the second disk through $\pi/4$ from the line of centers. Both overlaps are nonzero for sufficiently small nonzero bends. Repeat with $(p,q)=(1,1)$ at level one, where $K_N=2$ and $b_N=1$. Dividing the real and imaginary parts of $\ln\mathscr R_{12}$ by their reference values gives $K_N/2$ and $b_N$. Their sum and difference give $k_L$ and $k_R$, respectively. Eq.~\eqref{eq:finite-calibrated-levels} requires only the four shapes in Fig.~\ref{fig:disk-shapes} and a common local frame convention.

\section{Free Monodromy Defects in Curved Geometry}
\label{sec:monodromy-main}

\noindent
What changes when a bend moves flux through a charged field? Confine the flux to a small disk in each normal plane. As the surface bends, the disks move with it, keeping the flux fixed. At a fixed bulk point, the profile changes to first order wherever it slopes along the motion—the shift in the gauge potential couples to the bulk current. On the plane, integrating the current weighted by the field strength over the disk gives the local force operator (Sec.~\ref{sec:body-displacement-normalization}). Rotational symmetry sets the mean force to zero but allows force correlations. The intrinsic geometric sources of Sec.~\ref{sec:intrinsic-main} first change at second order.
\\

\noindent
The phase acquired by a unit charge on circling the tube, its monodromy, determines the flux only modulo one quantum. Adding a quantum increases the field strength integral over the disk by one quantum while preserving the phase. Even in the thin-tube limit, a gauge transformation with nonzero winding around the circle cannot extend smoothly across the disk.
\\

\noindent
How does halving a weak flux affect two measurements on the same tube? The leading force correlation at two distinct points falls to one quarter of its value. The odd phase response to tilting the bent surface falls to one eighth.
\\

\noindent
Moving the core couples the force to a current through the field strength, whose integral over a normal disk is $2\pi\alpha$. Two forces thus supply two factors of $\alpha$. The gauge anomaly governing the phase also contains two field strengths. Restoring the normal frame through an angle $\lambda_N$ requires a flavor rotation by $\lambda_F=\alpha\lambda_N$, supplying a third factor of $\alpha$. We identify the two angular waves carrying the force and follow the flux through moving disks of fixed proper radius. Only after varying the shape do we take the thin-tube limit.

\subsection{Standard Angular Branch}
\label{sec:body-standard-angular-branch}

\noindent
In four dimensions, a massless Dirac fermion splits into two Weyl fields of opposite chirality, exchanged by reflection. We take one complex Weyl field of unit flavor charge, so a flavor rotation changes its phase at fixed position. In positively oriented Cartesian coordinates $X^\mu$ with $\mu=1,2,3,4$, the Euclidean action is
\begin{equation}
S_E[\widetilde\psi,\psi;A]
=\int_{\mathbb R^4}d^4X\,
\widetilde\psi_{\dot{\mathfrak a}}
(\bar\sigma^\mu)^{\dot{\mathfrak a}\mathfrak b}
(\partial_\mu+\ii A_\mu)\psi_{\mathfrak b}.
\label{eq:m5-weyl-action-main}
\end{equation}
The spinor indices $\dot{\mathfrak a},\mathfrak b$ run from one to two, and we sum over repeated indices. The weight for the independent anticommuting fields $\psi,\widetilde\psi$ in the external connection $A$ is $\exp(-S_E)$. The volume scales as length to the fourth power and the derivative as inverse length, so each field has dimension $3/2$.
\\

\noindent
To fix the sign of chirality, use the Pauli matrices
\[
\boldsymbol{\tau}_1=\begin{pmatrix}0&1\\1&0\end{pmatrix},
\quad\boldsymbol{\tau}_2=\begin{pmatrix}0&-\ii\\\ii&0\end{pmatrix},
\quad\boldsymbol{\tau}_3=\begin{pmatrix}1&0\\0&-1\end{pmatrix}.
\]
In the ordered coordinates $(X^1,X^2,X^3,X^4)$, take
\begin{equation}
\bar\sigma^\mu=(\mathbf1_2,\ii\boldsymbol{\tau}_3,\ii\boldsymbol{\tau}_1,\ii\boldsymbol{\tau}_2),\qquad
\sigma^\mu=(\mathbf1_2,-\ii\boldsymbol{\tau}_3,-\ii\boldsymbol{\tau}_1,-\ii\boldsymbol{\tau}_2).
\label{eq:m5-weyl-pauli-basis}
\end{equation}
Here, $\mathbf1_2$ denotes the identity. Exchanging the two chiral blocks reverses the odd responses. On curved space, we use an orthonormal frame, the spin derivative that tracks its rotation and the metric volume element.
\\

\noindent
Take $\Sigma$ to be the plane $X^3=X^4=0$ and write $X^3+\ii X^4=r_\perp\exp(\ii\vartheta)$ with $r_\perp>0$ and $0\leq\vartheta<2\pi$. For a smooth tube of radius $r_c>0$, take $A_{\rm bg}=\alpha\rho(r_\perp)d\vartheta$, with $\rho$ a fixed, smooth, nondecreasing function of $r_\perp^2/r_c^2$ equal to zero near the axis and one at and beyond the rim. Outside the tube, multiplication of the single-valued spinor by $\exp(\ii\alpha\vartheta)$ removes the potential on an angular interval. Indeed, $(\partial_\vartheta+\ii\alpha)\psi_{\rm bg}=\exp(-\ii\alpha\vartheta)\partial_\vartheta\psi_{\rm tw}$. The new spinor obeys
\[
\psi_{\rm tw}(\vartheta+2\pi)=\exp(2\pi\ii\alpha)\psi_{\rm tw}(\vartheta).
\]
The phase in this boundary condition joins the two ends of the angular interval. Parallel transport around the same circle with $d+\ii A_{\rm bg}$ gives the inverse phase. We retain the anomalous phase from the change of variables and restrict the calculation to distinct points, $-1/2<\alpha<1/2$, with no additional fields or tuned interactions at the core.
\\

\noindent
In the rotating polar frame, a full turn contributes a further minus sign for a spinor. The angular factor before removing the potential is $\exp(\ii k_m\vartheta)$ with $k_m=m+1/2$, $m\in\mathbb Z$. Outside, the effective angular momentum is $\ell_m=k_m+\alpha$. For zero momentum along the surface, the two polar components, labeled by $s=\pm1$, obey
\begin{equation}
\left[r_\perp\partial_{r_\perp}+\frac12
-s\bigl(k_m+\alpha\rho(r_\perp)\bigr)\right]
\psi_{m,s}=0.
\label{eq:m5-core-radial-main}
\end{equation}
Integrating the logarithmic radial derivative yields
\begin{equation}
\psi_{m,s}(r_\perp)
=c_{m,s}\,r_\perp^{s k_m-1/2}
\exp\left[s\alpha\int_0^{r_\perp}\frac{\rho(t)}{t}\,dt\right].
\label{eq:m5-integrated-core-radial-app}
\end{equation}
Differentiating the rotating spin frame gives the radial term $1/2$. The constant $c_{m,s}$ sets the amplitude. Nonnegativity of $s k_m-1/2$ at the axis selects $s=\operatorname{sgn}(k_m)$, the sign of $k_m$. For positive or negative real $u$, $\operatorname{sgn}(u)$ gives $+1$ or $-1$, respectively. The other power is at most $-1$.
\\

\noindent
Outside the tube, the integral acquires the term $\ln(r_\perp/r_c)$. Since $k_m$ and $\ell_m$ have the same sign on this branch, the exterior power becomes $|\ell_m|-1/2$. Under a dilation by $L>0$, a radial power $r_\perp^{\Delta_m-3/2}$ multiplying a surface field of dimension $\Delta_m$ scales together with that field as $L^{-3/2}$. The regular core therefore selects $\Delta_m=1+|\ell_m|$. For $0<|\ell_m|<1/2$, even the alternative power $-|\ell_m|-1/2$ has a finite norm near the origin, since its squared norm with the polar measure involves $\int_0^{r_c}r_\perp^{-2|\ell_m|}dr_\perp$. Regularity inside the tube resolves this ambiguity.
\\

\noindent
At fixed tangent momentum of magnitude $p_\parallel>0$, the radial equations mix the components through $p_\parallel r_\perp$. At the rim, the induced component is of relative order $p_\parallel r_c$. Matching the two independent exterior powers consequently bounds the alternative contribution relative to the leading one by $O(p_\parallel r_c(r_c/r_\perp)^{2|\ell_m|})$ for fixed $m$ and $r_c\leq r_\perp\ll1/p_\parallel$. For wavelengths comparable to $r_c$, this argument gives no uniform bound. We will keep the core smooth when varying the sources at coincident points.
\\

\noindent
The two angular momenta nearest zero have $m=0,-1$. Denote their surface fields by $A,B$, reserving subscripts on the gauge connection to distinguish it from $A$. Their spins and dimensions are
\begin{equation}
\ell_A=\frac12+\alpha,\quad \ell_B=-\frac12+\alpha,
\qquad
\Delta_A=\frac32+\alpha,\quad
\Delta_B=\frac32-\alpha.
\label{eq:m5-neighbor-modes-main}
\end{equation}
The force conjugate to a normal translation has dimension three because its product with a height integrates to a dimensionless quantity over the two-dimensional surface. Each circular component carries one unit of normal charge in absolute value. A flavor-neutral fermion bilinear with this charge pairs neighboring waves and has dimension $2+|\ell_m|+|\ell_m+1|\geq3$. Equality requires the two momenta to straddle zero, leaving only $A^\dagger B$ and $B^\dagger A$. The dagger denotes the conjugate insertion from $\widetilde\psi$.

\subsection{Displacement Normalization}
\label{sec:body-displacement-normalization}

\noindent
To measure the force, move the tube along $X^3,X^4$ by heights $v^1,v^2$. Let $V^\mu=(0,0,v^1,v^2)$ and $F=dA_{\rm bg}$, with $F_{\nu\mu}=\partial_\nu A_{{\rm bg},\mu}-\partial_\mu A_{{\rm bg},\nu}$ for $\mu,\nu=1,2,3,4$. Pulling the potential back by the inverse displacement gives
\[
\delta A_{{\rm bg},\mu}=-V^\nu F_{\nu\mu}-\partial_\mu(V^\nu A_{{\rm bg},\nu}).
\]
The last term is a gauge change. For a separated force insertion on the plane, the local gauge variation vanishes because the curvature has only one independent component and $F\wedge F=0$. The term $-\delta S_E$ in the variation of $\ln Z$ thus inserts $\ii F_{34}(v^1J^4-v^2J^3)$ with $J^\mu=\widetilde\psi\bar\sigma^\mu\psi$.
\\

\noindent
Since $F_{34}=\alpha\rho'(r_\perp)/r_\perp$, integrating over a disk containing the core gives $2\pi\alpha$. To factor this flux out of the force insertion, we need the current's radial dependence. At zero momentum along the surface, the regular mode profiles $u_A,u_B$ obey $r_\perp\partial_{r_\perp}\ln u_{A,B}=\pm\alpha\rho(r_\perp)$. The opposite signs make their product constant, and matching to the exterior powers $r_\perp^{\pm\alpha}$ fixes it to one. At fixed nonzero momentum, corrections from mixing the radial components vanish as $r_c\to0^+$ (Appendix~\ref{app:boundary-condition-from-smooth-core-regularity}). In the thin-core limit, the endpoint bilinear therefore carries the total flux independently of its distribution within the core.
\\

\noindent
Write $A_0,B_0$ for the coefficients of these two powers in the bulk field. In the combinations $D_\pm=(D_1\pm\ii D_2)/\sqrt2$, the current matrices are $\pm(\bar\sigma^3\pm\ii\bar\sigma^4)/\sqrt2$. The upper-right entry of $D_+$ is $\ii\sqrt2$, and the lower-left entry of $D_-$ is $-\ii\sqrt2$. Integrating the current across the disk gives
\begin{equation}
D_+=\ii\sqrt2\,(2\pi\alpha)A_0^\dagger B_0,\qquad
D_-=-\ii\sqrt2\,(2\pi\alpha)B_0^\dagger A_0 .
\label{eq:m5-pair}
\end{equation}
The same sign follows by integrating momentum conservation. With the stress convention $\partial_\mu T_{\mu I}=-\ii F_{I\mu}J^\mu$ for $I=3,4$, moving the core inserts minus the outward flux of momentum through a small circle.
\\

\noindent
We determine the two bulk normalizations at a tangent separation $w=x^1+\ii x^2\ne0$ after the core has shrunk. Multiplying the kinetic operator by $-\sigma^\mu\partial_\mu$ on the exterior gives the negative scalar Laplacian in each component. The propagator thus follows from the scalar inverse by applying this numerator. For a positive eigenvalue $\lambda$, the identity $\lambda^{-1}=\int_0^\infty\exp(-\tau\lambda)d\tau$ expresses the inverse as an integral over diffusion time. For radii $r,r'>0$, put $\mathscr L=|w|^2+r^2$. Omitting the angular phases, the heat kernel of the selected mode of order $\nu=\alpha$ or $-\alpha$ is~\cite{Olver:2010ouy}
\[
\mathscr K_\nu(\tau)=\frac{1}{(4\pi\tau)^2}
\exp\!\left[-\frac{\mathscr L+r'^2}{4\tau}\right]
I_\nu\!\left(\frac{rr'}{2\tau}\right),\qquad \tau>0 .
\]
The factor $(4\pi\tau)^{-2}$ combines diffusion in the tangent plane with propagation in the normal plane projected onto one angular wave. To extract the endpoint power, expand the modified Bessel function $I_\nu$ using the gamma function $\Gamma$. For $y,z>0$, we have
\[
I_\nu(y)=\sum_{h=0}^\infty\frac{(y/2)^{2h+\nu}}{h!\,\Gamma(h+1+\nu)},
\qquad \Gamma(z)=\int_0^\infty t^{z-1}\exp(-t)\,dt .
\]
Dividing by $r'^\nu$ to extract the endpoint field leaves each term in the Bessel series proportional to $r'^{2h}$. Only $h=0$ survives as $r'\to0^+$. Integrating over $\tau$ gives
\[
\frac{(r/4)^\nu}{16\pi^2\Gamma(1+\nu)}
\int_0^\infty \tau^{-2-\nu}
\exp\!\left(-\frac{\mathscr L}{4\tau}\right)d\tau
=\frac{r^\nu}{4\pi^2\mathscr L^{1+\nu}} .
\]
With $v=\mathscr L/(4\tau)$, the integral is $(4/\mathscr L)^{1+\nu}\Gamma(1+\nu)$. After division by $r^\nu$, the limit $r\to0^+$ gives $|w|^{-2(1+\nu)}/(4\pi^2)$. Nonzero separation suppresses small $\tau$, and $\nu>-1/2$ ensures convergence at large $\tau$ (Appendix~\ref{app:normalization-of-both-endpoint-fields}).
\\

\noindent
Only tangent derivatives contribute to the diagonal entries of the numerator. With $N_\nu=(1+\nu)/(2\pi^2)$, the upper entry is
\[
-(\partial_{x^1}-\ii\partial_{x^2})
\frac{|w|^{-2-2\nu}}{4\pi^2}
=N_\nu\frac{\bar w}{|w|^{4+2\nu}} .
\]
The corresponding lower entry follows by changing the sign of $\ii\partial_{x^2}$, which interchanges $w$ and $\bar w$. The radial powers have already been divided out. In contracting $A_0^\dagger B_0$ with $B_0^\dagger A_0$, the fermionic minus sign in the reversed $A_0$ contraction cancels the sign from its odd propagator at $-w$. The factors $\bar w$ and $w$ multiply to $|w|^2$, and the two dimensions add to three. Hence,
\begin{equation}
C=|w|^6\langle D_+(w)D_-(0)\rangle_{\rm Weyl}
=2(2\pi\alpha)^2 N_\alpha N_{-\alpha}
=\frac{2\alpha^2(1-\alpha^2)}{\pi^2}.
\label{eq:m5-C}
\end{equation}
Each insertion supplies one power of flux. The two propagators give $(1+\alpha)(1-\alpha)=1-\alpha^2$. Thus, $C$ is positive for nonzero twist on the standard branch and vanishes for the trivial defect. The unit-normalized fields used below are $A=A_0/\sqrt{N_\alpha}$ and $B=B_0/\sqrt{N_{-\alpha}}$.

\subsection{Smooth Flux Tube and Anomaly Polynomial}
\label{sec:body-smooth-flux-tube-and-anomaly-polynomial}

\noindent
On a bent surface, a normal rotation by $\lambda_N$ shifts both $\vartheta$ and the connection, with $\vartheta\mapsto\vartheta+\lambda_N$ and $\Omega_N\mapsto\Omega_N+d\lambda_N$. Using only $\alpha\rho\,d\vartheta$ would change the curvature by $\alpha\,d\rho\wedge d\lambda_N$ inside the tube. To remove this dependence on the axes, add $\alpha(1-\rho)\Omega_N$. Fix a regular flavor source $A_{\rm reg}$ with normalized curvature $x_F=dA_{\rm reg}/(2\pi)$. Write $F_N=d\Omega_N$ and $\mathsf n=F_N/(2\pi)$. For proper normal distance $r_\perp$ and sufficiently small $r_c$, the connection and curvature are
\begin{align}
A_{\rm tube}
&=A_{\rm reg}+\alpha\bigl[\Omega_N
+\rho(d\vartheta-\Omega_N)\bigr],\nonumber\\
\frac{dA_{\rm tube}}{2\pi}
&=x_F+\alpha\left[
\frac{d\rho\wedge(d\vartheta-\Omega_N)}{2\pi}
+(1-\rho)\mathsf n\right]
=x_F+\alpha U.
\label{eq:m5-explicit-tube-main}
\end{align}
At the rim, $\rho=1$ leaves $A_{\rm reg}+\alpha d\vartheta$, and removing the angular potential gives the prescribed monodromy. At the center, $\rho=0$ leaves $A_{\rm reg}+\alpha\Omega_N$. Setting $x_F=0$ switches off the field strength of the regular flavor background. Bending the surface can still induce a nonzero normalized flavor curvature $\alpha\mathsf n$ at the center through the normal connection. The circle calculation must retain this curvature to describe the same tube.
\\

\noindent
The resulting change of $A_{\rm tube}$ is the gauge transformation $d\lambda_F$ with $\lambda_F=\alpha\lambda_N$. This rule for lifting a normal rotation to a flavor transformation will also fix the circle calculation. If both regular and core connections describe ordinary unit-charge line bundles on a closed surface, the difference of their normalized fluxes must be integral. Hence, $\alpha\int_\Sigma\mathsf n=\alpha(\Sigma\cdot\Sigma)\in\mathbb Z$, where the self-intersection number $\Sigma\cdot\Sigma$ counts signed intersections with a displaced copy~\cite{Gukov:2006jk}. For the plane and the equatorial sphere, the normal bundle is trivial, and this restriction is absent.
\\

\noindent
To obtain the surface anomaly, we integrate forms over the oriented normal disk at each point of $\Sigma$, an operation denoted by $\pi_*$. Set $\eta_N=(d\vartheta-\Omega_N)/(2\pi)$, whose integral around the disk boundary is one. The smooth closed two-form $U=d\rho\wedge\eta_N+(1-\rho)\mathsf n$ represents the Thom class of the normal bundle, with unit flux per disk. Products of forms denote wedge products. The two-dimensional fiber integral selects one radial and one angular differential. Since $(d\rho\wedge\eta_N)^2=0$, the binomial expansion gives, for every integer $j\geq1$,
\begin{align}
U^j
&=(1-\rho)^j\mathsf n^j
+j(1-\rho)^{j-1}d\rho\wedge\eta_N\,\mathsf n^{j-1},\nonumber\\
\pi_*U^j
&=\left[j\int_0^1(1-\rho)^{j-1}d\rho\right]\mathsf n^{j-1}
=\mathsf n^{j-1}.
\label{eq:m5-thom-profile-powers-app}
\end{align}
The endpoints of the profile fix this integral independently of its width. For example, in the physical four-dimensional tube, the flux through the disk and the curvature along the surface give the two equal cross terms in $U^2$. The factor $2\int_0^1(1-\rho)d\rho=1$ leaves precisely $\mathsf n$.
\\

\noindent
For the chosen chirality, the six-form encoding the four-dimensional anomaly is~\cite{Bilal:2008qx}
\begin{equation}
I_6(x_F)=[\widehat A(TM)\exp(x_F)]_6
=\frac{x_F^3}{6}-\frac{x_F}{24}p_1(TM).
\label{eq:m5-weyl-index-density-main}
\end{equation}
The projection $[\cdot]_6$ retains two contributions of degree six. In the spinor index form $\widehat A(TM)=1-p_1(TM)/24+\cdots$ of the ambient space $M$, the constant term multiplies three factors of $x_F$ from the exponential and the degree-four term multiplies one. The omitted degrees exceed six. The first Pontryagin form $p_1$ is additive for the connection split into tangent and normal planes, giving $p_1(TM)|_\Sigma=p_1(T\Sigma)+\mathsf n^2$. We evaluate the polynomials on the formal extensions used in descent.
\\

\noindent
Subtract the zero-flux reference at the same metric and regular source. In the difference of cubes, the three terms have factors $3\alpha x_F^2 U$, $3\alpha^2x_F U^2$ and $\alpha^3 U^3$. The disk integrals in Appendix~\ref{sec:flux-classes} give
\begin{align}
I_4^{\mathrm{rel}}
&=\pi_*\big[I_6(x_F+\alpha U)-I_6(x_F)\big]\nonumber\\
&=\frac{\alpha}{2}x_F^2+\frac{\alpha^2}{2}x_F\mathsf n
+\left(\frac{\alpha^3}{6}-\frac{\alpha}{24}\right)\mathsf n^2
-\frac{\alpha}{24}p_1(T\Sigma).
\label{eq:m5-poly}
\end{align}
At $x_F=0$, the tangent term contains $p_1(T\Sigma)=e_T^2$. Reading off the frame coefficients gives
\begin{equation}
\kappa=\alpha,\qquad
b_T=-\frac{\alpha}{24},\qquad
b_N=\frac{\alpha^3}{6}-\frac{\alpha}{24},\qquad
b_N-b_T=\frac{\alpha^3}{6}.
\label{eq:m5-weyl-geometric-data-main}
\end{equation}
The tangent and normal planes enter the ambient Pontryagin form with equal weights, so the terms linear in flux cancel in the difference measured by the tilt. The continuous value of $\kappa$ represents a relative anomaly induced by the bulk theory, with no need for an independent two-dimensional theory of chiral central charge $\alpha$.
\\

\noindent
Could the core contribute an extra variation? At finite radius, we can answer this directly. On the round unit $S^4$, a rigid rotation carries each normal disk to its rotated image without changing its proper radius or the profile $\rho$. In a prescription preserving ambient coordinate and frame symmetries, the ambient Pontryagin density vanishes pointwise. Indeed, the curvature forms in an orthonormal coframe $e^a$ are $R^a{}_b=e^a\wedge e^b$ for $a,b=1,\ldots,4$, so every term in the trace of $R\wedge R$ has a repeated factor. Restoring the graph frame leaves only the flavor variation $\lambda_F=\alpha\lambda_N$ on the support of $U$.
\\

\noindent
To vary the phase of the partition function, use the consistent anomaly, obtained by differentiating a single generating functional. With $a_{\rm tube}=A_{\rm tube}/(2\pi)$, the primitive of the flavor cube is $a_{\rm tube}(da_{\rm tube})^2/6$. A gauge change varies only its first factor, giving the exterior derivative of $(\lambda_F/2\pi)(da_{\rm tube})^2/6$. Multiplying by $2\pi\ii$ gives the tilt variation of the relative functional $W_{r_c}$ at $x_F=0$,
\begin{equation}
\delta_f W_{r_c}
=\frac{\ii}{24\pi^2}\int_{S^4}
\lambda_F F_{\rm tube}\wedge F_{\rm tube}
=\frac{\ii\alpha^3}{12\pi}\int_\Sigma\lambda_N F_N .
\label{eq:m5-round-core-ward}
\end{equation}
Here, $F_{\rm tube}=2\pi\alpha U$ supplies two factors of $\alpha$ and the gauge parameter supplies the third. We used $\pi_*U^2=F_N/(2\pi)$. The geometric tilt also changes the heights at quadratic order. However, the rotation-invariant two-point term in this variation has zero odd projection. The normal calibration in Sec.~\ref{sec:sphere-main} therefore gives
\begin{equation}
\mathcal J_-(r_c)=1152\ii\,\frac{\alpha^3}{6}
=192\ii\alpha^3,\qquad
a_-=\lim_{r_c\to0^+}\frac{\mathcal J_-(r_c)}{96\ii\pi}
=\frac{2\alpha^3}{\pi}.
\label{eq:m5-round-core-pairing}
\end{equation}
We differentiate and pair the four profiles while the core is smooth, subtract divergent local terms covariantly and then take the conformal limit. This order retains all coincident variations of the source. Since the rotation preserves $r_c$, the identity for $\mathcal J_-(r_c)$ holds at every sufficiently small positive radius (Appendix~\ref{app:rotation-identity-at-finite-core-radius}).
\\

\noindent
We can now compare the two measurements directly. For $0<|\alpha|<1/2$, Eqs.~\eqref{eq:m5-C} and~\eqref{eq:m5-round-core-pairing} give
\[
\frac{C(\alpha/2)}{C(\alpha)}
=\frac{1-\alpha^2/4}{4(1-\alpha^2)},
\qquad
\frac{a_-(\alpha/2)}{a_-(\alpha)}=\frac18 .
\]
The two propagator normalizations supply the factor $1-\alpha^2$ in $C$. As $\alpha\to0$, this factor approaches one and the first ratio tends to $1/4$, whereas the second ratio equals $1/8$ throughout the branch. Reversing the flux also distinguishes the two measurements, since it preserves $C$ and reverses $a_-$.

\subsection{Circle Spectrum and Fixed Flavor Lift}
\label{sec:body-circle-spectrum-and-fixed-flavor-lift}

\noindent
The modes at the rim of the tube give a second way to compute the relative anomaly. Dividing the flat exterior metric by $r_\perp^2$ gives
\[
d\widehat s^2=\frac{dr_\perp^2+\sum_{a=1}^2(dx^a)^2}{r_\perp^2}
+d\vartheta^2 .
\]
The first term describes unit hyperbolic space $H^3$, with constant sectional curvature $-1$. The second describes a unit circle. After this local rescaling of lengths, each angular momentum $\ell_m$ becomes a signed mass on $H^3$~\cite{Diatlyk:2026xqh}. The coefficient of $\exp(\ii\ell_m\vartheta)$ transforms by $\exp(-\ii\ell_m\lambda_N)$ when the angle shifts by $\lambda_N$. The normalized curvature felt by this coefficient is
\[
x_F+\ell_m\mathsf n=(x_F+\alpha\mathsf n)+(m+1/2)\mathsf n .
\]
In the first basis, the angular momentum contains the twist. In the second, the flavor curvature contains it. Setting $x_F=0$ leaves the contribution $\alpha\mathsf n$ in the second basis.
\\

\noindent
For a mode connection $\mathscr A$, the local term with one derivative in the odd determinant phase is $\ii\operatorname{sgn}(\ell_m)\int_{H^3}\mathscr A\wedge d\mathscr A/(8\pi)$. This is the parity anomaly of a massive three-dimensional fermion in the prescription matched to the smooth tube. The outward normal at a lower radial cutoff points toward decreasing $r_\perp$. Under $\delta\mathscr A=d\lambda$ supported near this boundary, the term therefore varies by $-\ii\operatorname{sgn}(\ell_m)\int_\Sigma\lambda\,d\mathscr A/(8\pi)$. A unit chiral mode contributes $+\ii\int_\Sigma\lambda\,d\mathscr A/(4\pi)$. The mode weight is consequently $-\operatorname{sgn}(\ell_m)/2$. Its jump at a mass crossing multiplies the whole chiral polynomial, including the gravitational contribution. The polynomial to which the weight applies is
\[
\frac12(x_F+\ell_m\mathsf n)^2-\frac{p_1(T\Sigma)}{24}
=\left(\frac{x_F^2}{2}-\frac{p_1(T\Sigma)}{24}\right)
+\ell_m x_F\mathsf n+\frac{\ell_m^2}{2}\mathsf n^2 .
\]
The mode sum runs over all integers $\mathbb Z$. To sum the three powers of $\ell_m$ with $j=0,1,2$, introduce a complex regulator $\omega$ and write
\begin{equation}
\begin{aligned}
S_j(\alpha)&=
\left.\sum_{m\in\mathbb Z}\operatorname{sgn}(\ell_m)
\ell_m^j|\ell_m|^{-\omega}\right|_{\omega=0}^{\mathrm{cont}},
\\
L_j(\alpha)&=-\frac12\big[S_j(\alpha)-S_j(0)\big].
\end{aligned}
\label{eq:m5-angular-finiteparts-main}
\end{equation}
No mode has $\ell_m=0$ on this branch. For positive $v$, use $v^{-u}=\exp(-u\ln v)$ with the real logarithm. Linear growth of the angular momenta makes the series of moduli $|\ell_m|^{j-\operatorname{Re}\omega}$ converge for $\operatorname{Re}\omega>j+1$. The superscript $\mathrm{cont}$ denotes analytic continuation to $\omega=0$.
\\

\noindent
For $b_\alpha=1/2+\alpha\in(0,1)$, positive and negative angular momenta have magnitudes $h+b_\alpha$ and $h+1-b_\alpha$, respectively, with integers $h\geq0$. Each sequence gives a Hurwitz zeta function $\zeta(u,b)=\sum_{h=0}^\infty(h+b)^{-u}$ for $b>0$ and $\operatorname{Re}u>1$, continued analytically elsewhere. Negative modes contribute a minus sign and a factor $(-1)^j$, giving
\[
S_j(\alpha)=\zeta(-j,b_\alpha)-(-1)^j\zeta(-j,1-b_\alpha).
\]
The values $\zeta(-j,b)=-B_{j+1}(b)/(j+1)$ use the Bernoulli polynomials $B_1(b)=b-1/2$, $B_2(b)=b^2-b+1/6$ and $B_3(b)=b^3-3b^2/2+b/2$. Inserting $b=1/2\pm\alpha$ gives
\[
S_0(\alpha)=-2\alpha,\qquad S_1(\alpha)=-\alpha^2+\frac1{12},\qquad
S_2(\alpha)=-\frac{2\alpha^3}{3}+\frac{\alpha}{6}.
\]
Subtracting the corresponding values at $\alpha=0$ and multiplying by $-1/2$ yields
\[
L_0=\alpha,\qquad L_1=\frac{\alpha^2}{2},\qquad
L_2=\frac{\alpha^3}{3}-\frac{\alpha}{12}.
\]
The resulting combination $L_0[x_F^2/2-p_1(T\Sigma)/24]+L_1x_F\mathsf n+L_2\mathsf n^2/2$ agrees with Eq.~\eqref{eq:m5-poly}. The term $-\alpha/24$ in $L_2/2$ cancels against the tangent coefficient in the tilt measurement.
\\

\noindent
The subtraction at zero flux matters because $S_1(0)=1/12$. The unsubtracted reference polynomial is $-x_F\mathsf n/24$. If we use the shifted source $\widetilde x_F=x_F+\alpha\mathsf n$, the same reference becomes
\[
-\frac{(\widetilde x_F-\alpha\mathsf n)\mathsf n}{24}
=-\frac{\widetilde x_F\mathsf n}{24}+\frac{\alpha\mathsf n^2}{24}.
\]
Appendix~\ref{app:reference-source-transport} shows why subtracting only the first term would leave a spurious linear normal anomaly. The smooth tube fixes the local terms in the angular regulator~\cite{Corvilain:2017luj}. Changing the bulk variation supplied at the surface, called inflow, changes the anomalous defect~\cite{Copetti:2026ncv}.
\\

\noindent
At $|\alpha|=1/2$, one angular mode is massless, so the sign formula needs a separate treatment. The disk polynomial $P(\alpha;x_F)$ of Eq.~\eqref{eq:m5-poly} still defines a local smooth extension for any real flux. Increasing the flux by one unit leaves the exterior phase unchanged, but the corresponding gauge transformation winds once around the circle. A smooth gauge transformation on a disk has zero winding because the circle contracts to a point. Subtracting the two smooth extensions gives
\begin{equation}
P(\alpha+1;x_F)-P(\alpha;x_F)
=\frac12\big[x_F+(\alpha+\tfrac12)\mathsf n\big]^2
-\frac{p_1(T\Sigma)}{24}.
\label{eq:m5-unit-flux-index}
\end{equation}
The shift by $1/2$ follows by completing the square in the difference of the two cubic polynomials.
\\

\noindent
A unit shift of $\kappa$ does not guarantee an additional mode bound to the surface. For real flux $\beta$ in units of $2\pi$, write $k_m=s(j+1/2)$ with $s=\operatorname{sgn}(k_m)$ and integer $j\geq0$. The exterior norm is proportional to $\int_{r_c}^\infty r_\perp^{2j+1+2s\beta}\,dr_\perp$. Convergence requires $s\beta<-(j+1)$~\cite{Aharonov:1978gb}. Thus, there are $\max(0,\lceil|\beta|\rceil-1)$ normalizable transverse zero modes, where $\lceil y\rceil$ is the least integer greater than or equal to $y$. For example, neither $\beta=-1/4$ nor $\beta=3/4$ supports a normalizable transverse zero mode. Determining the full displacement response outside the standard branch requires the corresponding boundary and contact data.

\subsection{Axial Dirac Pairs and Additivity}

\noindent
Contracting normal indices with Kronecker deltas selects the part of the Weyl response even under normal reflection. However, a single Weyl theory need not have this symmetry. Pairing two species can make the defect itself invariant. At vanishing regular flavor source, a left Weyl fermion of twist $\alpha$ and a right Weyl fermion of twist $-\alpha$ form an axial Dirac defect with full normal $\mathrm{O}(2)$ symmetry. A normal reflection preserves the pair because it reverses the linking orientation and exchanges the two chiralities.
\\

\noindent
Set $\chi=+1$ for the Weyl chirality in Eq.~\eqref{eq:m5-poly} and $\chi=-1$ for the opposite. Reversing both $\chi$ and $\alpha$ in the second member of an axial pair leaves the signed contributions $\chi\alpha$ and $\chi\alpha^3$ unchanged. Even quantities add without a sign. Combining these facts with the single-fermion result $M_+=\alpha^4/2$ derived in Sec.~\ref{sec:fourpoint-main} gives
\begin{equation}
\kappa_{\mathrm{axial}}=2\alpha,\qquad
a_{-,\mathrm{axial}}=\frac{4\alpha^3}{\pi},\qquad
M_{+,\mathrm{axial}}=\alpha^4.
\label{eq:m5-axial-main}
\end{equation}
Independent species have factorized partition functions, so their contributions to $W=\ln Z$ and to every connected shape derivative add. For $N$ Weyl species, with $N$ a positive integer, fixed flavor charges $q_j$, twists $\alpha_j=q_j\alpha$, and chiralities $\chi_j\in\{+1,-1\}$ for $j=1,\ldots,N$, this gives
\begin{equation}
\kappa=\alpha\sum_{j=1}^N\chi_jq_j,\qquad
a_-=\frac{2\alpha^3}{\pi}\sum_{j=1}^N\chi_jq_j^3,
\qquad |q_j\alpha|<\frac12\quad(j=1,\ldots,N).
\label{eq:m5-multiplet}
\end{equation}
The gravitational anomaly depends on the signed sum of charges. In contrast, the odd shape response depends on the signed sum of their cubes. Redistributing the charges can therefore change the response while keeping the gravitational anomaly fixed.
\\

\noindent
Consider $r$ independent flavor symmetries, with integer $r\geq1$. Let $q_{jA}$ denote the integer charge of species $j=1,\ldots,N$ under symmetry $A=1,\ldots,r$. For real parameters $t_A$, a unit charge acquires phase $\exp(2\pi\ii t_A)$. Each twist becomes $\alpha_j=\sum_{A=1}^r q_{jA}t_A$. The cubic law reads
\[
a_-(\boldsymbol t)=\frac2\pi\sum_{A,B,C=1}^r k_{ABC}t_A t_B t_C,
\qquad k_{ABC}=\sum_{j=1}^N\chi_j q_{jA}q_{jB}q_{jC}.
\]
For fixed $A,B,C\in\{1,\ldots,r\}$, put $(\Delta_{\boldsymbol h}f)(\boldsymbol t)=f(\boldsymbol t+\boldsymbol h)-f(\boldsymbol t)$ and let $\boldsymbol e_A$ be the unit vector along direction $A$. For $\varepsilon>0$ keeping all sampled twists inside the branch, we find
\begin{equation}
k_{ABC}=\frac{\pi}{12\varepsilon^3}
\big(\Delta_{\varepsilon\boldsymbol{e}_A}
\Delta_{\varepsilon\boldsymbol{e}_B}
\Delta_{\varepsilon\boldsymbol{e}_C}\,a_-\big)(\boldsymbol 0).
\label{eq:m5-mixed-flavor-shape}
\end{equation}
A cubic term survives only if the three differences act on distinct factors. All six assignments give the same coefficient, even when labels coincide.
\\

\noindent
An example needs only two flavor sources, with holonomies $u,v$. Take two left Weyl fields of charges $(1,1)$ and $(1,-1)$ and two right Weyl fields each of charge $(1,0)$. The twists are $u+v,u-v,u,u$, respectively, and $|u|+|v|<1/2$ puts all four on the regular branch. The signed linear sum vanishes for every $(u,v)$, so $\kappa=0$. The signed cubic sum is $(u+v)^3+(u-v)^3-2u^3=6uv^2$, which gives $a_-(u,v)=12uv^2/\pi$. Thus, either holonomy alone gives zero odd anomaly, while switching on both detects the mixed coefficient $k_{122}=2$.
\\

\noindent
Appendices~\ref{app:standard-angular-branch}--\ref{sec:flux-angular} derive the radial matching, propagator normalization, descent and spectral sums, respectively. We next compare the smooth response with the signal from four distinct probes. For a single Weyl fermion without extra surface fields, Sec.~\ref{sec:fourpoint-main} integrates their force correlation and subtracts the short-distance divergences at fixed twist. Comparing the resulting $M_-$ with $a_-$ also requires overlapping bends. Sec.~\ref{sec:contact-main} shows why the sphere weight removes the pair contact while the logarithmic measurement in Eq.~\eqref{eq:m7-log} retains it.

\section{Chiral Correlator and Analytic Moments}
\label{sec:fourpoint-main}

\noindent
For one Weyl fermion, the tilt in Sec.~\ref{sec:monodromy-main} produces a response cubic in the twist. Yet, the odd four-point function at generic fixed positions begins at fifth order. Can the integral over distinct points recover the cubic term without a contact contribution?
For four small disjoint bends, differentiating $\ln Z$ once in each amplitude at zero integrates the connected displacement four-point function against the four profiles. For nonnegative profiles of nonzero integral, dividing by the product of the integrals gives a weighted average. As the supports shrink about distinct centers, the correlation becomes nearly constant across them, and the average tends to its value at the centers. What changes upon integrating over positions? The centers can now approach arbitrarily closely. After the prescribed subtraction, this region supplies the cubic term.
\\

\noindent
To describe the relative positions, we add a point at infinity to the complex $w$ plane. On the resulting Riemann sphere, the coordinate $u=1/w$ places infinity at $u=0$. A conformal transformation sends three probes to $\infty,1,0$, leaving the fourth at the cross ratio $z$. Subtracting products of independent two-point functions leaves fermion contractions that form cycles through all four probes, so the two pairs can still be correlated. Under reflection, $z$ goes to its complex conjugate $\bar z$. The two weights in Eq.~\eqref{eq:dkk-kernels-main} give the even and odd moments $M_+$ and $M_-$, respectively.
\\

\noindent
For nonzero twist, the odd integral diverges as the separation cutoff tends to zero. We obtain its finite part by subtracting the divergent terms derived below. In the even weight, an extra factor of $z-\bar z$ suppresses the short-distance contribution enough for the integral to converge. Both calculations use distinct points, however small their separation. A contact term, supported only at exact coincidence, remains invisible throughout. Sec.~\ref{sec:contact-main} determines which contacts enter the corresponding derivatives of $\ln Z$.
For real twist $-1/2<\alpha<1/2$, we set $s=2\alpha$ and use the chirality of Sec.~\ref{sec:monodromy-main}. For $r>0$ and $\lambda\in\mathbb C$, we define $r^\lambda=\exp(\lambda\ln r)$ with real $\ln r$, allowing complex exponents during integration before returning to real twists for the physical results.

\subsection{Endpoint Fields and Connected Correlation}
\label{sec:body-endpoint-fields-and-connected-correlation}

\noindent
The displacement involves two fermion modes, one on each side of zero transverse spin. We call the unit-normalized modes $A$ and $B$. Their scaling dimensions are $3/2+\alpha$ and $3/2-\alpha$, and their tangent spins are $+1/2$ and $-1/2$. At a tangent separation $w=\rho\exp(\ii\varphi)$, with $\rho>0$ and $0\leq\varphi<2\pi$, a field of dimension $\Delta$ and tangent spin $j$ has propagator $\rho^{-2\Delta}\exp(-2\ii j\varphi)$. The two insertions each supply one scaling factor and one rotation phase. Writing $S_A(w)=\langle A(w)A^\dagger(0)\rangle$ and likewise for $B$, we get
\[
S_A(w)=\rho^{-3-s}\exp(-\ii\varphi),\qquad
S_B(w)=\rho^{-3+s}\exp(+\ii\varphi).
\]
Reversing the separation adds $\pi$ to $\varphi$ and changes the sign of each propagator. For nonzero twist, the two circular displacements $D_\pm=(D_1\pm\ii D_2)/\sqrt 2$ take the form
\[
D_+=\ii\,\operatorname{sgn}(\alpha)\sqrt C\, A^\dagger B,\qquad
D_-=-\ii\,\operatorname{sgn}(\alpha)\sqrt C\, B^\dagger A ,
\qquad C=\frac{2\alpha^2(1-\alpha^2)}{\pi^2}.
\]
For $\alpha\ne0$, the sign $\operatorname{sgn}(\alpha)=\alpha/|\alpha|$ occurs twice in the two-point function and squares to one. Exchanging a fermion with its conjugate, marked by a dagger, gives $\langle A^\dagger(w)A(0)\rangle=-S_A(-w)=S_A(w)$. Since both lines span the same separation, $\langle D_+(w)D_-(0)\rangle=C S_A(w)S_B(w)=C/\rho^6$. Both the tangent phases and the shifts $\pm s$ in the radial powers cancel. In a four-point function, the $A$ and $B$ lines can have different lengths, allowing the radial-shift dependence to survive.
\\

\noindent
Let $x_I\in\mathbb C$ for $I=1,2,3,4$ denote four distinct tangent positions, $x_{IJ}=x_I-x_J$ and $S_{A,IJ}=S_A(x_{IJ})$ for $I\ne J$, with the same convention for $B$. For independent free fields, Wick's rule sums over all pairings of each field with its conjugate. With plus charges at sites $1,4$, the two conjugate $A$ fields there must pair with the ordinary $A$ fields at $2,3$. Either assignment works, and exchanging partners reverses the sign. For $B$, the roles of the sites are reversed. Collecting each pair of assignments in a determinant gives
\begin{align}
&\langle D_+(x_1)D_-(x_2)D_-(x_3)D_+(x_4)\rangle\nonumber\\
&\quad=C^2\big(S_{A,21}S_{A,34}-S_{A,24}S_{A,31}\big)
\big(S_{B,12}S_{B,43}-S_{B,13}S_{B,42}\big).
\label{eq:m6-det}
\end{align}
Moving the four $A$ fields ahead of the four $B$ fields requires $0+2+3+3=8$ interchanges, so the overall sign is positive. Restoring the propagator order gives a minus sign common to both assignments in each group. These two signs cancel. When the fields choose the same pairing, we obtain the disconnected products $C^2/|x_{12}x_{34}|^6$ and $C^2/|x_{13}x_{24}|^6$. Subtracting them leaves the two connected terms. Each traces a single cycle through all four sites and carries a minus sign because the determinants select different pairings.
\\

\noindent
To describe the relative positions, use the fractional linear map
\[
f(w)=\frac{(x_1-x_3)(w-x_4)}{(x_1-w)(x_3-x_4)} ,
\qquad z=f(x_2)=\frac{x_{13}x_{24}}{x_{12}x_{34}} .
\]
The map preserves angles. Its numerator vanishes at $w=x_4$ and equals the denominator at $w=x_3$. At $w=x_1$, only the denominator vanishes, so $1/f(w)$ tends to zero. Thus, the images of $x_1,x_3,x_4$ are $\infty,1,0$, respectively. The remaining coordinate $z\in\mathbb C\setminus\{0,1\}$ is the cross ratio. Each site appears once in the numerator and once in the denominator, so all factors from a fractional linear transformation cancel. If $G(z)$ denotes the connected correlator in the frame $(\infty,z,1,0)$, the original correlator is $G(z)/|x_{12}x_{34}|^6$ because each displacement has dimension three and zero tangent spin.
\\

\noindent
To compute $G$, place the first operator on the positive real axis at $L>0$. The prescription at infinity is $D_+(\infty)=\lim_{L\to+\infty}L^6D_+(L)$ inside the correlation. In Eq.~\eqref{eq:m6-det}, multiplying the first determinant by $L^{3+s}$ gives $S_A(z)-1$ in this limit. In fact, both $S_{A,21}$ and $S_{A,31}$ approach $-L^{-3-s}$ to leading order, while $S_{A,34}=1$ and $S_{A,24}=S_A(z)$. The other determinant multiplied by $L^{3-s}$ tends to $S_B(z)-1$. With $z=r\exp(\ii\theta)$, $r>0$ and $0\leq\theta<2\pi$, their normalized product is
\[
C^2[S_A(z)-1][S_B(z)-1]
= C^2(1+r^{-6})-C^2[S_A(z)+S_B(z)] .
\]
Subtracting the first two terms, both disconnected products (Appendix~\ref{app:wick-contractions-and-cross-ratios}), leaves
\begin{align}
G(z)&=\langle D_+(\infty)D_-(z)D_-(1)D_+(0)\rangle_c\nonumber\\
&=-2C^2r^{-3}\big[\cosh(s\ln r)\cos\theta
+\ii\sinh(s\ln r)\sin\theta\big].
\label{eq:m6-G}
\end{align}
For $u=s\ln r$, the half-sum and half-difference of $\exp(u)$ and $\exp(-u)$ give $\cosh u$ and $\sinh u$, respectively. Reflection across the real axis, $z\mapsto\bar z$, reverses only the imaginary term. Its zeros at real $z$ and at $r=1$ make these configurations insensitive to chirality. As $z\to1$, each determinant vanishes linearly, so the full product vanishes quadratically while the connected term tends to $-2C^2$. Neither limit detects a term supported only at $z=1$.
\\

\noindent
One well-chosen configuration fixes the signed twist of a single species. Set $t=\chi\alpha$, where $\chi=+1$ for Eq.~\eqref{eq:m6-G} and $\chi=-1$ for the opposite chirality, which reverses the imaginary part. At $z=1+\ii$, we have $\ln r=(\ln 2)/2$ and $\sin\theta=\cos\theta$. Dividing the imaginary part by the real part cancels the normalization and gives
\[
\rho_G=\frac{\operatorname{Im}G(1+\ii)}{\operatorname{Re}G(1+\ii)}
=\frac{2^{2t}-1}{2^{2t}+1},\qquad
t=\frac{1}{2\ln2}\ln\frac{1+\rho_G}{1-\rho_G}.
\]
The branch $0<|t|<1/2$ gives $0<|\rho_G|<1/3$. At zero twist, both parts vanish, and their ratio is undefined.
\\

\noindent
For $n\geq1$ independent species with signed twists $t_j$ and weights $w_j=C(t_j)^2$ for $j=1,\ldots,n$, the connected functions add. Evaluate their sum $G_{\rm tot}$ along $z=\exp(y+\ii\pi/4)$ for real $y$. The two angular factors agree, so
\[
\mathcal A(y)=-\frac{\exp(3y)}{\sqrt{2}}
[\operatorname{Re}G_{\rm tot}(z)+\operatorname{Im}G_{\rm tot}(z)]
=\sum_{j=1}^n w_j\exp(2t_jy).
\]
Choose $h>0$ and set $x_j'=\exp(2t_jh)$. Expanding the products and combining the terms with indices $j,k$ and $k,j$ gives
\[
\mathcal A(0)\mathcal A(2h)-\mathcal A(h)^2
=\sum_{1\leq j<k\leq n} w_jw_k(x_j'-x_k')^2\geq0 .
\]
For $\mathcal A(0)>0$, equality holds precisely when every nonzero signed twist has the same value $t$. In that case, $\mathcal A(h)/\mathcal A(0)=\exp(2th)$ determines $t$ and $\mathcal A(0)/C(t)^2$ counts the species of nonzero twist. Even two opposite twists whose odd correlations cancel give a strictly positive difference in this test.

\subsection{Charge Sums and Collision Prescription}
\label{sec:body-charge-sums-and-collision-prescription}

\noindent
To compare with the tilt, we combine measurements at different cross ratios into a moment. For each parity, contract the Cartesian connected function $G_{i_1i_2i_3i_4}(z)$ with the corresponding weight of Eq.~\eqref{eq:dkk-kernels-main} and integrate over the plane,
\[
M_\pm=\FP\int_{\mathbb C} d^2z\,
\sum_{i_1,\ldots,i_4=1}^{2}
\mu_\pm^{i_1i_2i_3i_4}(z,\bar z)\,
G_{i_1i_2i_3i_4}(z).
\]
Here, $d^2z=d(\operatorname{Re}z)\,d(\operatorname{Im}z)$, and $\FP$ denotes the finite part specified below. Both weights contain the real, single-valued function
\[
\mathcal B(z)=\operatorname{Im}\operatorname{Li}_2(z)+\ln|z|\arg(1-z),
\qquad (z-\bar z)\bar D_{1111}=4\ii\mathcal B(z).
\]
To check single-valuedness, expand the dilogarithm for $|z|<1$ as $\operatorname{Li}_2(z)=\sum_{n=1}^\infty z^n/n^2$. Its continuation is $-\int_0^z\ln(1-u)\,du/u$ on the plane cut along $[1,\infty)$ with the principal logarithm, whose argument lies in $(-\pi,\pi)$. For real $x>1$, approaching the cut from above or below gives imaginary parts $\pm\pi\ln x$. The argument term contributes $\mp\pi\ln x$, so $\mathcal B$ extends continuously across the cut.
\\

\noindent
For charges $q_I\in\{+,-\}$, $I=1,2,3,4$, write $G_{q_1q_2q_3q_4}$ for the corresponding connected function. Normal rotations require two charges of each sign. The circular vectors $e_\pm=(1,\pm\ii)/\sqrt 2$ satisfy $e_+\cdot e_-=1$ and $e_\pm\cdot e_\pm=0$ under the bilinear metric. Hence, only pairings of opposite charges survive. For the three pairings $(12)(34),(13)(24),(14)(23)$, the odd polynomials are
\[
P_1=1-z-\bar z,\qquad P_2=z+\bar z-|z|^2,\qquad P_3=|z|^2-1 .
\]
Their sum is zero. For $+--+$, the third pairing is forbidden, and the first two give $P_1+P_2=-P_3$. Reversing all charges reverses four fermion lines and preserves the sign. Combining the six assignments in pairs therefore gives
\[
-2\big[P_1G_{++--}+P_2G_{+-+-}+P_3G_{+--+}\big]
\]
in the odd bracket. In the even bracket, both allowed pairings have unit weight. Summing over the reversed charges gives $4(G_{++--}+G_{+-+-}+G_{+--+})$.
\\

\noindent
Crossing relates charge orderings by relabeling positions and restoring the coordinates. With $v=|1-z|^2$ and $\zeta=z/(z-1)$, we obtain
\[
G_{+-+-}(z)=G(1-z),\qquad
G_{++--}(z)=v^{-3}G(\zeta),\qquad G_{+--+}(z)=G(z).
\]
For the second map, the change of coordinates $w\mapsto(w-z)/(1-z)$ has scale $v^{-1/2}$. The three finite fields each contribute the third power of this scale and the insertion at infinity contributes its inverse third power, giving $v^{-3}$. To transform the weight, use
\[
d\mathcal B=\ln|z|\,d\arg(1-z)-\ln|1-z|\,d\arg z ,
\]
which follows by differentiating the integral for $\operatorname{Li}_2$. Both $z\mapsto1-z$ and $z\mapsto\zeta$ reverse this differential. The additive constant vanishes because $\mathcal B$ is zero at real noncollision points. Since $P_1(z)=-vP_3(\zeta)$ and $d^2z=v^2d^2\zeta$, the two minus signs cancel and $v^2 v v^{-3}=1$. For $1-z$, the same cancellation uses $P_2(z)=-P_3(1-z)$. In the even weight, the extra factor $z-\bar z=-v(\zeta-\bar\zeta)$ plays the role of the polynomial. The three terms in each channel thus have equal integrals if the collision prescription respects crossing.
\\

\noindent
Crossing permutes the three collision limits. Before relabeling the probes, we regulate all three alike while keeping the physical twist fixed. For an integrand $\mathcal I$ and a complex parameter $\eta$, set
\[
H(z)=\frac{|z|\,|1-z|}{(1+|z|^2+|1-z|^2)^{3/2}},\qquad
\FP\int_{\mathbb C}\mathcal I\,d^2z
=\operatorname{CT}_{\eta=0}\int_{\mathbb C}H^\eta\mathcal I\,d^2z .
\]
Crossing permutes and rescales the triple $(1,|z|,|1-z|)$, leaving the product of its entries divided by the cube of its length invariant. Near each of $0,1,\infty$, $H$ vanishes linearly in a local coordinate. Both moments converge absolutely for $\operatorname{Re}\eta>|s|$ (Appendix~\ref{app:regulating-three-collision-limits}). From this region, we continue at fixed $s$ and extract the constant term $\operatorname{CT}_{\eta=0}$ in the expansion in powers of $\eta$. For example, for real $\lambda>0$, the integral $\int_0^1r^{\eta-\lambda-1}dr$ equals $1/(\eta-\lambda)$ for $\operatorname{Re}\eta>\lambda$. Its continuation to zero gives $-1/\lambda$. Integrating from $\epsilon>0$ to one at $\eta=0$ and subtracting $\epsilon^{-\lambda}/\lambda$ gives the same constant as $\epsilon\to0^+$.
\\

\noindent
The weights of the three orderings combine to $-6$ in the odd channel and $12$ in the even channel. Multiplying by the respective normalizations $\pi^2/96$ and $\pi^3/384$ gives
\begin{equation}
\begin{aligned}
M_-&=-\frac{\pi^2}{16}\FP\int_{\mathbb C}d^2z\,
4\ii\mathcal B(z)(|z|^2-1)G(z),\\
M_+&=\frac{\pi^3}{32}\FP\int_{\mathbb C}d^2z\,
4\ii\mathcal B(z)(z-\bar z)G(z).
\end{aligned}
\label{eq:m6-moments}
\end{equation}
One measured charge ordering now supplies both integrals. The additional zero of $z-\bar z$ at short distances makes the even integral convergent without subtraction.

\subsection{Odd Moment and Order of Limits}
\label{sec:body-odd-moment-and-order-of-limits}

\noindent
The angular integral selects one harmonic of the dilogarithm. Put $r_<=\min(r,r^{-1})$. For $0<r<1$, expand $\operatorname{Li}_2(z)$ and $\ln(1-z)=-\sum_{n=1}^\infty z^n/n$. For $r>1$, use $\mathcal B(1/z)=-\mathcal B(z)$ and the reversal of the angle. Together, these give
\[
\mathcal B(r\exp(\ii\theta))
=\sum_{n=1}^\infty r_<^n
\left(\frac1{n^2}-\frac{\ln r_<}{n}\right)\sin(n\theta).
\]
Each coefficient is $(1+q)\exp(-q)/n^2$ with $q=-n\ln r_<\geq0$. It is bounded by $1/n^2$, allowing term-by-term angular integration. Near either radial endpoint, the series gives $\mathcal B=O(r_<(1+|\ln r_<|))$. Using $d^2z=r\,dr\,d\theta$ and Eq.~\eqref{eq:m6-G}, the unregulated odd integrand per $dr_<\,d\theta$ is therefore bounded by a constant times $r_<^{-1-|s|}(1+|\ln r_<|)$. The remaining collision at $z=1$ is integrable in this ordering.
\\

\noindent
For the angular integration, we can replace $H^\eta$ by $r_<^\eta$ after combining the charge orderings. To see why, put $c=2^{-3/2}$. At either radial end, $H=c r_<[1+O(r_<)]$, uniformly in the angle. Hence, $H^\eta-(c r_<)^\eta$ contains an explicit factor $\eta$ and gains one power of $r_<$ relative to $r_<^\eta$. After division by $\eta$, the integrand is integrable for $\operatorname{Re}\eta>|s|-1$, which includes a neighborhood of zero. At $z=1$, the extra logarithm from this division is also integrable. Thus, the difference contributes no constant term. The factor $c^\eta$ also leaves the constant unchanged provided the continued radial integral has no pole at zero. We verify this condition below for $0<|s|<1$.
\\

\noindent
For positive integers $m,n$, $\int_0^{2\pi}\sin(m\theta)\sin(n\theta)\,d\theta=\pi\delta_{mn}$, and the overlap of a sine and a cosine vanishes. Only the first sine harmonic couples to the imaginary part of $G$. Its coefficient is $r_<(1-\ln r_<)$. In Eq.~\eqref{eq:m6-moments}, the factor $4\ii$ combines with $-\ii C^2r^{-3}(r^s-r^{-s})\sin\theta$ to give a positive factor $4C^2$ multiplying the radial and angular dependence. With the radial regulator, the result before continuation is
\[
M_-^{\rm rad}(\eta)=-\frac{\pi^3 C^2}{4}
\int_0^\infty dr\,r^{-2}(r^2-1)(r^s-r^{-s})
r_<^{1+\eta}(1-\ln r_<).
\]
Setting $r=1/t$ for $r>1$ turns $dr\,r^{-2}$ into $-dt$. Reversing the integration limits and using $(t^{-2}-1)(t^{-s}-t^s)=t^{-2}(t^2-1)(t^s-t^{-s})$ gives another copy of the interior integral. Thus,
\begin{equation}
\begin{aligned}
M_-^{\rm rad}(\eta)&=-\frac{\pi^3C^2}{2}
[F(\eta+s)-F(\eta-s)],\\
F(u)&=\int_0^1dr\,(r-r^{-1})r^u(1-\ln r)\\
&=\frac1{2+u}+\frac1{(2+u)^2}-\frac1u-\frac1{u^2},
\qquad \operatorname{Re}u>0 .
\end{aligned}
\label{eq:m6-radial}
\end{equation}
For $\operatorname{Re}u>0$, the two basic integrals are $\int_0^1r^{u-1}dr=1/u$ and, by differentiation in $u$, $\int_0^1 r^{u-1}\ln r\,dr=-1/u^2$. Applying both formulas at the two exponents gives the four fractions above. Without the common shift $\eta$, the defining integrals at $u=s$ and $u=-s$ would require opposite signs of $\operatorname{Re}s$.
\\

\noindent
For $\operatorname{Re}\eta>|s|$, both shifted integrals converge. The only possible poles of their rational continuation are at $\eta=\pm s,-2\pm s$, all away from zero for fixed $0<|s|<1$. This justifies the change of regulator and lets us set $\eta=0$ before subtracting the fractions. We obtain
\[
F(s)-F(-s)
=-\frac2s-\frac{2s}{4-s^2}-\frac{8s}{(4-s^2)^2}
=-\frac{32}{s(4-s^2)^2}.
\]
The double poles cancel. Since $C=s^2(4-s^2)/(8\pi^2)$, the answer is
\begin{equation}
M_-=\frac{16\pi^3C^2}{s(4-s^2)^2}
=\frac{s^3}{4\pi}=\frac{2\alpha^3}{\pi}.
\label{eq:m6-odd}
\end{equation}
At zero twist, the result vanishes by continuity, as required by the absence of a displacement at zero flux. Reversing chirality reverses its sign. For this coupling, the result agrees with the geometric response in Sec.~\ref{sec:monodromy-main}. We still need to determine which contacts survive the sphere measurement.
\\

\noindent
Why does the order of limits matter? The weak-flux expansion at fixed separation need not hold uniformly as the points approach one another. For fixed $z$, Eq.~\eqref{eq:m6-G} gives
\[
\frac{G(z)-G(\bar z)}2
=-\frac{16\ii\alpha^5}{\pi^4r^3}\ln r\sin\theta
+O(\alpha^7),\qquad \alpha\to0 .
\]
At fixed separation, $C^2$ supplies four powers of $\alpha$ and $\sinh(s\ln r)$ supplies the fifth. The expansion is uniform on any fixed compact region away from collisions. The integral also samples $r\leq\exp(-1/|s|)$ and $r\geq\exp(1/|s|)$, where $|s\ln r|\geq1$ even for arbitrarily small nonzero twist. To isolate the contribution from these regions, separate the $r$ and $-r^{-1}$ terms in $F$. This gives
\[
F(s)-F(-s)
=\int_0^1dr\,r(r^s-r^{-s})(1-\ln r)-\frac{2}{s}.
\]
The ordinary integral is of order $s$ near zero. The entire term of order $s^3$ in the moment comes from multiplying the endpoint term $-2/s$ by $-\pi^3C^2/2$. Appendix~\ref{app:weak-twist-and-finite-resolution} explains why a fixed resolution misses it.
\\

\noindent
For a measurement with finite resolution, let $M_-^{(\epsilon)}$ denote the integral in the first line of Eq.~\eqref{eq:m6-moments} restricted to $\epsilon<|z|<1/\epsilon$, with $0<\epsilon<1$ and no subtraction. On the folded interval, put $u=-\ln r$ and $L=\ln(1/\epsilon)$. Then,
\[
-\frac{M_-^{(\epsilon)}}{\pi^3 C^2}
=\int_0^L(1-\exp(-2u))(1+u)\sinh(su)\,du .
\]
At fixed $L$, the odd moment before subtraction starts at fifth order. At fixed $s>0$, it diverges to negative infinity as $L\to+\infty$. To extract the finite part, integrate each endpoint power using the primitive
\[
\mathcal Q_t(r)=r^t\left[\frac{1-\ln r}{t}+\frac1{t^2}\right],
\qquad \frac{d\mathcal Q_t}{dr}=r^{t-1}(1-\ln r),
\quad 0<r\leq1,\quad t\ne0 .
\]
For real $0<|s|<1$, the contribution from the lower endpoint of the folded integral with exponents $\pm s$ is $\mathcal Q_s(\epsilon)-\mathcal Q_{-s}(\epsilon)$. Subtracting it gives
\[
\begin{aligned}
-\frac{2M_-^{(\epsilon)}}{\pi^3C^2}
-\mathcal Q_s(\epsilon)+\mathcal Q_{-s}(\epsilon)
&= F(s)-F(-s)\\
&\quad+\mathcal Q_{2-s}(\epsilon)-\mathcal Q_{2+s}(\epsilon).
\end{aligned}
\]
The last two terms vanish as $\epsilon\to0^+$. This subtraction gives a positive finite part even though the integral diverges to negative infinity for positive twist (Appendix~\ref{app:radial-cutoff-and-endpoint-subtraction}).
\\

\noindent
For a finite set of independent species, group the signed twists $t_j$ by their magnitude $\beta>0$. Write $\nu_\beta$ for the number at $+\beta$ minus the number at $-\beta$. If any such difference survives, let $\beta_*$ be the largest magnitude with $\nu_{\beta_*}\ne0$. The leading term of $-\mathcal Q_{-2\beta}(\epsilon)$ is $\epsilon^{-2\beta}\ln(1/\epsilon)/(2\beta)$. Consequently, for the sum of the unrenormalized moments,
\[
\lim_{\epsilon\to0^+}
\frac{\epsilon^{2\beta_*} M_-^{(\epsilon)}}{\ln(1/\epsilon)}
=-\frac{\pi^3}{4\beta_*}\,\nu_{\beta_*}C(\beta_*)^2 .
\]
Every smaller magnitude is suppressed by a positive power of $\epsilon$, so the unsubtracted sum can diverge even when the cubic contributions cancel. If all signed counts vanish, the cancellation already occurs at distinct points.

\subsection{Even Moment and Logarithmic Odd Identity}
\label{sec:body-even-moment-and-logarithmic-odd-identity}

\noindent
The even integral involves the same four-point function but samples the angular dependence differently. Its extra factor $z-\bar z=2\ii r\sin\theta$ makes the density per $dr\,d\theta$ at most of order $r^{-|s|}(1+|\ln r|)$ near zero and $r^{-2+|s|}(1+\ln r)$ near infinity. The third collision at $z=1$ is integrable, so the ordinary integral converges absolutely for $|s|<1$. The imaginary part of $G$ drops out by reflection. Its real part supplies a cosine, and $\sin\theta\cos\theta=\sin(2\theta)/2$ selects the second harmonic. Thus,
\[
\int_0^{2\pi}\mathcal B(r\exp(\ii\theta))\sin\theta\cos\theta\,d\theta
=\frac{\pi}{2}r_<^2\left(\frac14-\frac12\ln r_<\right).
\]
The change $r\mapsto1/r$ again gives equal contributions from both radial intervals. Using the same two power integrals as in Eq.~\eqref{eq:m6-radial}, we get
\begin{align}
M_+
&=\frac{\pi^4C^2}{4}
\sum_{\sigma=\pm1}\int_0^1
r^{1+\sigma s}\left(\frac14-\frac12\ln r\right)dr\nonumber\\
&=\frac{\pi^4C^2}{4}\sum_{\sigma=\pm1}
\left[\frac1{4(2+\sigma s)}
+\frac1{2(2+\sigma s)^2}\right]\nonumber\\
&=\frac{2\pi^4C^2}{(4-s^2)^2}
=\frac{\alpha^4}{2}.
\label{eq:m6-even}
\end{align}
For a single species of the chosen chirality, this gives $sM_-=8M_+/\pi$. For several independent species, each term carries its own twist, so $s$ cannot generally be taken outside the sum.
\\

\noindent
On this angular branch, the two chiralities contribute equally to the parity-even trace anomaly. Halving the free Dirac result~\cite{Bianchi:2021snj}, as in Eq.~\eqref{eq:even-data-main}, gives
\[
b=\frac{\alpha^2(2-\alpha^2)}{2},\qquad
d_1=d_2=\frac{3\alpha^2(1-\alpha^2)}{2}.
\]
In flat space, the ambient Weyl tensor vanishes, so the $d_2$ term is zero for any shape. A round sphere bends equally in both tangent directions, isolating the intrinsic response $b$ to a local rescaling. A cylinder is intrinsically flat and bends in only one direction, isolating the coefficient $d_1$ of the squared trace-free bending tensor. The combination $b-2d_1/3=\alpha^4/2$ reproduces the convergent moment~\cite{Drukker:2025dfm}. The Euler coefficient $b$ is distinct from the frame anomaly coefficients $b_T,b_N$.
\\

\noindent
A second odd measurement illustrates the importance of the weight. The logarithmic Ward identity~\cite{Drukker:2025dfm} uses alternating charges and the separated contribution
\[
\left.R^-\right|_{\mathrm{sep}}=-\frac{\ii\pi}{6}\FP\int_{\mathbb C}d^2z\,
\ln\left|\frac{z}{(z-1)^2}\right|(z-\bar z)G_{+-+-}(z).
\]
Put $w=1-z=r\exp(\ii\theta)$ with $r>0$ and $0\leq\theta<2\pi$. Then, $G_{+-+-}(z)=G(w)$, $z-\bar z=-2\ii r\sin\theta$ and the weight becomes $L(w)=\ln|1-w|-2\ln|w|$. As before, the real part of $G$ integrates to zero by reflection. Define the angular integral
\[
\mathcal L(r)=\int_0^{2\pi}\sin^2\theta\,L(r\exp(\ii\theta))\,d\theta .
\]
Inverting the radius at fixed angle takes $w$ to $1/\bar w$. Since $|1-1/\bar w|=|1-w|/r$, the difference $L(w)-L(1/\bar w)$ equals $-3\ln r$. Hence, $\mathcal L(r)-\mathcal L(1/r)=-3\pi\ln r$. The logarithmic singularity at $w=1$ is integrable. At the two radial ends, the density has the same bound as for the odd moment. We can therefore use the radial regulator for the constant term once more. Folding gives
\begin{align}
\left.R^-\right|_{\mathrm{sep}}
&=-\ii\pi^2C^2\operatorname{CT}_{\eta=0}
\int_0^1dr\,r^{\eta-1}(r^s-r^{-s})\ln r\nonumber\\
&=-\ii\pi^2C^2\operatorname{CT}_{\eta=0}
\left[-\frac1{(\eta+s)^2}+\frac1{(\eta-s)^2}\right]=0.
\label{eq:m6-log}
\end{align}
For $0<|s|<1$, both fractions are regular at $\eta=0$ and their constant terms cancel. 
In the dilogarithmic moment, the constant accompanying the logarithm produced a simple pole in $s$. 
Here, folding leaves only the logarithm, so the simple pole is absent. Appendix~\ref{app:vanishing-logarithmic-projection} derives the endpoint cancellation. 
To detect terms supported only at coincidence, we must also ask how one bend changes the force inserted by another.

\section{Microscopic Contact Contribution}
\label{sec:contact-main}

\noindent
The finite part in Sec.~\ref{sec:fourpoint-main} reproduces the cubic response of the smooth tube. Is the contact term absent, or does the sphere weight remove it? For four small disjoint bends, the mixed fourth derivative of $\ln Z$ measures the connected correlation of four forces. If two bends overlap, one can change the force measured by the other. Two distant pairs probe correlations between these changes that four disjoint bends miss.
\\

\noindent
Consider one Weyl fermion with $0<|\alpha|<1/2$, the smooth flux prescription of Sec.~\ref{sec:monodromy-main} and no additional surface fields. We first derive the operator created by two bends, independently of any integration weight. A logarithmic Ward identity detects this operator, while the sphere weight removes its contribution. Thus, the equality $a_-=M_-$ depends on both the weight and the defect.

\subsection{Force Variation under Translation}
\label{sec:body-force-variation-under-translation}

\noindent
In the circular basis $p_\pm=(1,\pm\ii)/\sqrt2$, combining the two real height derivatives along $p_\pm$ inserts $D_\pm$. For the $+$ polarization, the two unit-normalized angular modes adjacent to the cut, $A=\psi_0$ and $B=\psi_{-1}$, give $D_+=\zeta_\alpha\sqrt C\,A^\dagger B$ with $\zeta_\alpha=\ii\operatorname{sgn}(\alpha)$ and $C=2\alpha^2(1-\alpha^2)/\pi^2$. A second $+$ variation at $y$ acting on $D_+(x)$ produces a local term called a pair contact. Its two-dimensional delta function $\delta^{(2)}(x-y)$ identifies $x,y\in\mathbb R^2$ under integration. We seek its operator coefficient $B_{++}$.
\\

\noindent
The first bend inserts $D_+$. Place two bulk fermions of opposite flavor charge at distinct points off the plane. Translating the plane in the $+$ direction is equivalent to moving both probes in opposite directions. One translation derivative acts on the product of the two propagators joining the probes to $D_+$. By the product rule, each term differentiates one propagator with respect to its probe coordinate. Varying the insertion and the statistical weight directly gives a local term and a correlation with a second displacement integrated over the plane. At distinct points, a contraction between the two insertions requires a field and its conjugate in the same angular mode. Neither copy of $A^\dagger B$ contains $A$ or $B^\dagger$. The two bulk probes can contract with at most two of the four fields, leaving at least two unpaired. The separated correlation therefore vanishes. A constant translation removes derivatives of delta functions, leaving only $B_{++}$.
\\

\noindent
A bulk probe lies at squared distance $\mathscr L=|z_\perp|^2+|w|^2$ from the insertion, with complex normal coordinate $z_\perp=X_\perp^1+\ii X_\perp^2$ and complex tangent separation $w$. In a local gauge with the probe phases transported with the cut, the normalized mixed propagator and its translation obey
\[
\begin{aligned}
U_\nu&=\sqrt{\frac{1+\nu}{2\pi^2}}\,
\frac{z_\perp^\nu}{\mathscr L^{2+\nu}}
\begin{pmatrix}w_{\rm t}\\z_\perp\end{pmatrix},\\
-\sqrt2\,\partial_{\bar z_\perp}U_\nu&=d_\nu U_{\nu+1},
\qquad d_\nu=\sqrt{2(1+\nu)(2+\nu)} .
\end{aligned}
\]
Here, $(\nu,w_{\rm t})=(\alpha+n,\bar w)$ on the $A^\dagger$ line and $(-\alpha+n,w)$ on the $B$ line, with $n=0,1,\ldots$ and both original fields at $n=0$. Shifting the plane subtracts the same shift from the probe coordinate, so the translation derivative is $-(\partial_{X_\perp^1}+\ii\partial_{X_\perp^2})/\sqrt2=-\sqrt2\,\partial_{\bar z_\perp}$. Only the denominator depends on $\bar z_\perp$. Including the translation sign, differentiation supplies the factor $(2+\nu)z_\perp$ and raises the power of $\mathscr L$ in the denominator by one. Dividing by the normalization of the next mode gives $d_\nu$.
\\

\noindent
Each bulk point has its own polar angle, so the two possible changes of mode can be distinguished by their angular dependence. Let $A_1=\psi_1$ and $B_1=\psi_{-2}$ denote the next modes. The product rule gives
\[
B_{++}=\zeta_\alpha\sqrt C\,
(d_\alpha A_1^\dagger B+d_{-\alpha} A^\dagger B_1),
\qquad B_{--}=B_{++}^\dagger .
\]
The two bilinears have dimension four and normal charge two. Their raised modes differ, so the cross contraction vanishes (Appendix~\ref{app:local-operator-from-repeated-translation}). Each diagonal term has unit coefficient before multiplication by its prefactor. Thus, for $w\ne0$,
\begin{equation}
\langle B_{++}(w)B_{--}(0)\rangle=\frac{N_B}{|w|^8},
\qquad N_B=C(d_\alpha^2+d_{-\alpha}^2)=(8+4\alpha^2)C .
\label{eq:m7-norm}
\end{equation}
The terms linear in $\alpha$ cancel between the two squares. A single charge-two pair vertex has zero correlation with two separated displacements because neither contains the raised mode. Two pair vertices, however, can contract with each other. For example, at $x_1\ne x_3$, the fourth derivative contains
\[
\delta^{(2)}(x_1-x_2)\delta^{(2)}(x_3-x_4)
\frac{N_B}{|x_1-x_3|^8}
\]
in the $++--$ channel. Each pair occurs with unit weight. The two assignments of its derivatives cancel the factor $1/2$ in the quadratic coupling.

\subsection{Logarithmic Weight from Radial Ordering}
\label{sec:body-logarithmic-weight-from-radial-ordering}

\noindent
The conformal algebra gives an independent check on the pair contribution. For normal directions $r,s=1,2$, evaluate $(P_rK_s-K_sP_r)/2$ using height profiles at tangent positions $x,y\in\mathbb C$. The normal translation generated by $P_r$ gives $1$ at $x$. An inversion, a normal translation and a second inversion give the special conformal transformation generated by $K_s$, with profile $|y|^2$ at $y$. The commutator generates a normal rotation and a dilation with coefficient $-\delta_{rs}$. Acting on $D_t(0)$ and pairing with $D_u(\infty)$ requires~\cite{Drukker:2025dfm,Girault:2025kzt}
\[
R^0_{rstu}=-3C\delta_{rs}\delta_{tu}
+C(\delta_{rt}\delta_{su}-\delta_{ru}\delta_{st}),
\qquad r,s,t,u\in\{1,2\}.
\]
The weight for $R^0$ differs from that for $R^-$ in Eq.~\eqref{eq:m6-log}. The dilation supplies the displacement dimension three, while the last two terms rotate the two normal components. For the alternating component $\mathsf B$ with $(r,s,t,u)=(+,-,+,-)$, the bilinear metric satisfies $p_\pm\cdot p_\pm=0$ and $p_+\cdot p_-=1$, giving $R^0_{\mathsf B}=-3C-C=-4C$.
\\

\noindent
To implement the two orders, measure radii in units of a reference circle. Integrate the fourth variation over $|x|>1>|y|$ for the first order and $|x|<1<|y|$ for the second. At distinct points, put $y=Y\exp(\ii\varphi)$ and $x=yz$, with $Y>0$, $0\leq\varphi<2\pi$ and $z\in\mathbb C$. The measure contributes $Y^3dY\,d\varphi\,d^2z$, the correlation with fixed sites at zero and infinity scales as $Y^{-6}$, and the second profile gives $Y^2$. The powers of $Y$ thus leave $dY/Y$. Integrating from $1/|z|$ to $1$ gives $\ln|z|$, whose sign records the order. Including the angle integral and the factor of one half gives
\[
\left.R^0_{\mathsf B}\right|_{\rm sep}
=\pi\FP\int_{\mathbb C}d^2z\,\ln|z|\,
\langle D_-(\infty)D_+(z)D_-(1)D_+(0)\rangle_c .
\]
As in Sec.~\ref{sec:fourpoint-main}, we take the finite part $\FP$ at fixed twist, now integrating the connected correlation (subscript $c$) against the logarithmic weight.
\\

\noindent
In the coordinate $1-z=\rho\exp(\ii\theta)$ with $\rho>0$ and $0\leq\theta<2\pi$, the real part of the correlator is $-C^2\sum_{\epsilon=\pm1}\rho^{-3+2\epsilon\alpha}\cos\theta$. Reflection cancels the imaginary part. The first cosine coefficient of $\ln|1-\rho\exp(\ii\theta)|$ is $-\min(\rho,\rho^{-1})$, as follows by expanding the logarithm in $\rho$ inside the circle and in $1/\rho$ outside. For each $\epsilon=\pm1$, put $q=2\epsilon\alpha$. At fixed $0<|q|<1$, the angular correction from the regulator carries a factor of its exponent and encounters no pole at zero. Eq.~\eqref{eq:log-regulator-matching-main} and the ensuing estimates justify dropping that correction. The radial integrals of $\rho^{q-1}$ from zero to one and $\rho^{q-3}$ from one to infinity give $1/q$ and $1/(2-q)$ by continuation. Consequently,
\[
\left.R^0_{\mathsf B}\right|_{\rm sep}
=\pi^2 C^2\sum_{\epsilon=\pm1}
\left(\frac{1}{2\epsilon\alpha}+\frac{1}{2-2\epsilon\alpha}\right)
=\frac{\pi^2 C^2}{1-\alpha^2}=2\alpha^2C .
\]
The positive contribution from distinct points has the opposite sign to the prediction from symmetry. The missing term lies precisely where the logarithm is singular and cannot be evaluated against a delta function.
\\

\noindent
To evaluate this term, return to the two radial domains before changing variables. Keep the second fixed insertion at $R\widehat e$ with $R>1$ and $\widehat e$ a tangent unit vector. The $+$ pair meets at the origin and the $-$ pair at $R\widehat e$. Only the second domain contains both coincidences, fixing the weight at $-1/2$ (Appendix~\ref{sec:ward-pair-reduction}). The insertion at infinity supplies $R^6$, and the quadratic profile supplies $R^2$. Both factors cancel against the denominator of the pair correlator $N_B/R^8$ before we take $R\to+\infty$. We obtain
\begin{equation}
R^0_{\mathsf B}=2\alpha^2C-\frac{N_B}{2}
=2\alpha^2C-(4+2\alpha^2)C=-4C .
\label{eq:m7-log}
\end{equation}
We can smooth the radial cut without changing this result. Replace the difference of domain indicators with $\chi(\ln|x|)-\chi(\ln|y|)$, where $\chi$ is smooth, zero far to the left, and one far to the right. For a real shift $a$, the integral of $\chi(t+a)-\chi(t)$ over $t\in\mathbb R$ is $a$. Indeed, its derivative with respect to $a$ is 1, and it equals 0 at $a=0$. With $t=\ln Y$ and $a=\ln|z|$, this gives the original logarithm. At the two distinct ends, the switch still gives $-1$ for the alternating contact. A triple contact at either end sees both moving positions on the same side of the cut and gives zero. Appendix~\ref{app:linear-and-quadratic-profiles} treats the remaining polarizations and Appendix~\ref{sec:weakflux} gives the leading response at weak flux.

\subsection{Pair Measurement with Two Disks}
\label{sec:body-pair-measurement-with-two-disks}

\noindent
We can measure $N_B$ directly with two disjoint disks of radius $\ell>0$ centered at $X,Y\in\mathbb R^2$ with $R=|X-Y|>2\ell$. Give them identical bends $f_Z(x)=f((x-Z)/\ell)$ for $Z=X,Y$. On the unit disk $\mathbb D$, the profile $f$ is real, smooth, radial and compactly supported. We normalize $\int_{\mathbb D}f^2\,d^2u=1$ because each pair samples the squared profile. Apply the fourth derivative to two $+$ bends at $X$ and two $-$ bends at $Y$,
\[
\begin{aligned}
\mathcal B_\ell(R)&=\ell^{-4}\mathcal G_4[p_+f_X,p_+f_X,p_-f_Y,p_-f_Y],\\
J_\ell(R)&=\int_{\mathbb D\times\mathbb D}
\frac{f(u)^2f(v)^2\,d^2u\,d^2v}{|X-Y+\ell(u-v)|^8}.
\end{aligned}
\]
Each delta function identifies two positions, leaving two area factors whose product $\ell^4$ cancels the prefactor. The full response minus its separated part is therefore exactly $N_BJ_\ell(R)$. At distinct points, every contraction connects the disks across a distance of at least $R-2\ell$, so the separated kernel stays bounded as $\ell\to0^+$ at fixed $R$. Its four independent areas supply $\ell^8$ before normalization. Since $J_\ell(R)\to R^{-8}$, we obtain
\[
N_B=\frac{\mathcal B_\ell(R)-\mathcal B_\ell^{\rm sep}(R)}{J_\ell(R)}
=\lim_{\ell\to0^+}R^8\mathcal B_\ell(R).
\]
The first expression works even at finite radius because $J_\ell(R)\geq(R+2\ell)^{-8}>0$. The second avoids computing the separated term.
\\

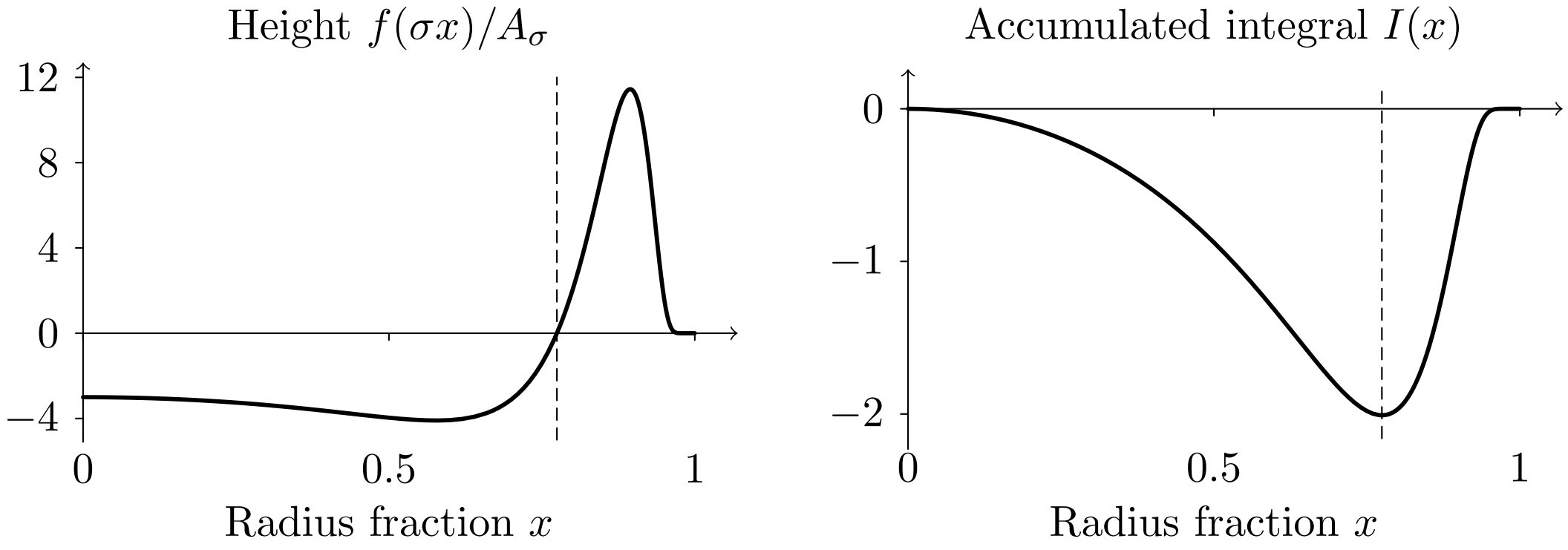
\begin{figure}[!tbh]
\centering
\begin{tikzpicture}[font=\small,line join=round,line cap=round]
\begin{scope}[x=5.45cm,y=.19cm]
\node at (.5,14.3) {Height $f(\sigma x)/A_\sigma$};
\draw[->] (0,-5.1) -- (0,12.7);
\draw[->] (0,0) -- (1.07,0);
\foreach \h in {-4,0,4,8,12}{
\draw (-.012,\h) -- (0,\h) node[left=2pt] {$\h$};}
\draw[densely dashed,thin] (.77460,-5) -- (.77460,12);
\draw[line width=1.08pt] plot coordinates {
(0.00000,-3.00000) (0.02000,-3.00160) (0.04000,-3.00640) (0.06000,-3.01442) (0.08000,-3.02566)
(0.10000,-3.04015) (0.12000,-3.05790) (0.14000,-3.07894) (0.16000,-3.10331) (0.18000,-3.13103)
(0.20000,-3.16211) (0.22000,-3.19659) (0.24000,-3.23448) (0.26000,-3.27576) (0.28000,-3.32042)
(0.30000,-3.36839) (0.32000,-3.41959) (0.34000,-3.47386) (0.36000,-3.53099) (0.38000,-3.59066)
(0.40000,-3.65244) (0.42000,-3.71572) (0.44000,-3.77969) (0.46000,-3.84328) (0.48000,-3.90503)
(0.50000,-3.96304) (0.52000,-4.01478) (0.54000,-4.05696) (0.56000,-4.08522) (0.58000,-4.09385)
(0.60000,-4.07540) (0.62000,-4.02010) (0.64000,-3.91519) (0.66000,-3.74402) (0.67000,-3.62708)
(0.68000,-3.48503) (0.69000,-3.31419) (0.70000,-3.11042) (0.71000,-2.86904) (0.72000,-2.58484)
(0.73000,-2.25206) (0.74000,-1.86435) (0.75000,-1.41485) (0.76000,-0.89631) (0.77000,-0.30124)
(0.77460,0.00000) (0.78000,0.37770) (0.78250,0.56135) (0.78500,0.75077) (0.78750,0.94603)
(0.79000,1.14722) (0.79250,1.35441) (0.79500,1.56766) (0.79750,1.78702) (0.80000,2.01252)
(0.80250,2.24419) (0.80500,2.48202) (0.80750,2.72601) (0.81000,2.97610) (0.81250,3.23224)
(0.81500,3.49435) (0.81750,3.76229) (0.82000,4.03592) (0.82250,4.31504) (0.82500,4.59943)
(0.82750,4.88882) (0.83000,5.18286) (0.83250,5.48120) (0.83500,5.78339) (0.83750,6.08892)
(0.84000,6.39723) (0.84250,6.70767) (0.84500,7.01952) (0.84750,7.33195) (0.85000,7.64405)
(0.85250,7.95481) (0.85500,8.26311) (0.85750,8.56770) (0.86000,8.86724) (0.86250,9.16023)
(0.86500,9.44506) (0.86750,9.71996) (0.87000,9.98304) (0.87250,10.23224) (0.87500,10.46539)
(0.87750,10.68014) (0.88000,10.87403) (0.88250,11.04444) (0.88500,11.18866) (0.88750,11.30387)
(0.89000,11.38716) (0.89250,11.43559) (0.89500,11.44622) (0.89750,11.41612) (0.90000,11.34250)
(0.90250,11.22272) (0.90500,11.05440) (0.90750,10.83552) (0.91000,10.56451) (0.91250,10.24041)
(0.91500,9.86297) (0.91750,9.43283) (0.92000,8.95163) (0.92250,8.42222) (0.92500,7.84873)
(0.92750,7.23676) (0.93000,6.59341) (0.93250,5.92732) (0.93500,5.24864) (0.93750,4.56882)
(0.94000,3.90038) (0.94250,3.25643) (0.94500,2.65011) (0.94750,2.09382) (0.95000,1.59834)
(0.95250,1.17190) (0.95500,0.81931) (0.95750,0.54127) (0.96000,0.33408) (0.96250,0.18985)
(0.96500,0.09749) (0.96750,0.04412) (0.97000,0.01702) (0.97250,0.00535) (0.97500,0.00128)
(0.97750,0.00021) (0.98000,0.00002) (0.98250,0.00000) (0.98500,0.00000) (0.98750,0.00000)
(0.99000,0.00000) (0.99250,0.00000) (0.99500,0.00000) (0.99750,0.00000) (1.00000,0.00000)
};
\foreach \x/\z in {0/0,.5/0.5,1/1}{
\draw (\x,0) -- (\x,-.32);
\node at (\x,-6.35) {$\z$};}
\node at (.5,-8.8) {Radius fraction $x$};
\end{scope}
\begin{scope}[xshift=7.35cm,yshift=2cm,x=5.45cm,y=1.36cm]
\node at (.5,.53) {Accumulated integral $I(x)$};
\draw[->] (0,-2.23) -- (0,.26);
\draw[->] (0,0) -- (1.07,0);
\foreach \h in {-2,-1,0}{
\draw (-.012,\h) -- (0,\h) node[left=2pt] {$\h$};}
\draw[densely dashed,thin] (.77460,-2.16) -- (.77460,.14);
\draw[line width=1.08pt] plot coordinates {
(0.00000,-0.00000) (0.02000,-0.00120) (0.04000,-0.00481) (0.06000,-0.01083) (0.08000,-0.01928)
(0.10000,-0.03020) (0.12000,-0.04362) (0.14000,-0.05957) (0.16000,-0.07812) (0.18000,-0.09932)
(0.20000,-0.12323) (0.22000,-0.14994) (0.24000,-0.17952) (0.26000,-0.21207) (0.28000,-0.24769)
(0.30000,-0.28648) (0.32000,-0.32857) (0.34000,-0.37407) (0.36000,-0.42310) (0.38000,-0.47580)
(0.40000,-0.53230) (0.42000,-0.59272) (0.44000,-0.65719) (0.46000,-0.72580) (0.48000,-0.79864)
(0.50000,-0.87576) (0.52000,-0.95715) (0.54000,-1.04273) (0.56000,-1.13233) (0.58000,-1.22562)
(0.60000,-1.32207) (0.62000,-1.42092) (0.64000,-1.52102) (0.66000,-1.62074) (0.67000,-1.66978)
(0.68000,-1.71782) (0.69000,-1.76443) (0.70000,-1.80911) (0.71000,-1.85131) (0.72000,-1.89036)
(0.73000,-1.92548) (0.74000,-1.95580) (0.75000,-1.98031) (0.76000,-1.99784) (0.77000,-2.00709)
(0.77460,-2.00817) (0.78000,-2.00660) (0.78250,-2.00477) (0.78500,-2.00220) (0.78750,-1.99887)
(0.79000,-1.99474) (0.79250,-1.98979) (0.79500,-1.98400) (0.79750,-1.97732) (0.80000,-1.96974)
(0.80250,-1.96121) (0.80500,-1.95172) (0.80750,-1.94122) (0.81000,-1.92969) (0.81250,-1.91710)
(0.81500,-1.90342) (0.81750,-1.88861) (0.82000,-1.87265) (0.82250,-1.85551) (0.82500,-1.83715)
(0.82750,-1.81756) (0.83000,-1.79669) (0.83250,-1.77453) (0.83500,-1.75105) (0.83750,-1.72623)
(0.84000,-1.70005) (0.84250,-1.67249) (0.84500,-1.64353) (0.84750,-1.61317) (0.85000,-1.58139)
(0.85250,-1.54819) (0.85500,-1.51358) (0.85750,-1.47755) (0.86000,-1.44011) (0.86250,-1.40130)
(0.86500,-1.36112) (0.86750,-1.31961) (0.87000,-1.27681) (0.87250,-1.23277) (0.87500,-1.18756)
(0.87750,-1.14123) (0.88000,-1.09387) (0.88250,-1.04557) (0.88500,-0.99644) (0.88750,-0.94659)
(0.89000,-0.89616) (0.89250,-0.84530) (0.89500,-0.79416) (0.89750,-0.74291) (0.90000,-0.69176)
(0.90250,-0.64090) (0.90500,-0.59055) (0.90750,-0.54094) (0.91000,-0.49230) (0.91250,-0.44488)
(0.91500,-0.39894) (0.91750,-0.35472) (0.92000,-0.31247) (0.92250,-0.27244) (0.92500,-0.23485)
(0.92750,-0.19991) (0.93000,-0.16778) (0.93250,-0.13863) (0.93500,-0.11254) (0.93750,-0.08956)
(0.94000,-0.06969) (0.94250,-0.05287) (0.94500,-0.03895) (0.94750,-0.02775) (0.95000,-0.01902)
(0.95250,-0.01246) (0.95500,-0.00774) (0.95750,-0.00452) (0.96000,-0.00245) (0.96250,-0.00121)
(0.96500,-0.00054) (0.96750,-0.00021) (0.97000,-0.00007) (0.97250,-0.00002) (0.97500,-0.00000)
(0.97750,-0.00000) (0.98000,-0.00000) (0.98250,-0.00000) (0.98500,-0.00000) (0.98750,-0.00000)
(0.99000,-0.00000) (0.99250,-0.00000) (0.99500,-0.00000) (0.99750,-0.00000) (1.00000,0.00000)
};
\foreach \x/\z in {0/0,.5/0.5,1/1}{
\draw (\x,0) -- (\x,-.045);
\node at (\x,-2.35) {$\z$};}
\node at (.5,-2.70) {Radius fraction $x$};
\end{scope}
\end{tikzpicture}
\caption{Radial bend with zero mean. The dashed lines mark $x=\sqrt{3/5}$, where the height changes sign and the accumulated integral reaches its minimum. Each ring contributes in proportion to its area, so the narrow positive ring cancels the wider negative center.}
\label{fig:zero-mean-bend}
\end{figure}

\noindent
To suppress the separated contribution at small radius, bend the central region and an outer ring in opposite directions so that $\int_{\mathbb D} f\,d^2u=0$. The pair signal uses $f^2$ and survives. In each of the four independent integrations against $f$, zero mean removes the constant Taylor coefficient of the separated kernel and radial symmetry removes the linear term. The four integrations therefore contribute at least eight additional powers of $\ell/R$. For fixed twist and profile, the error in using $\mathcal B_\ell/J_\ell$ to estimate $N_B$ falls from order $C^2(\ell/R)^4$ for nonzero mean to $O(C^2(\ell/R)^{12})$. For $0<|\alpha|<1/2$ and $\int_{\mathbb D}|u|^2 f(u)\,d^2u\ne0$, Eq.~\eqref{eq:zero-mean-leading-error} gives a strictly negative leading correction of this twelfth order. Fig.~\ref{fig:zero-mean-bend} shows a smooth example. For a support radius $\sigma$ in units of the disk radius, the horizontal coordinate is $x=|u|/\sigma$. The right panel integrates the height over the disk up to $x$, with the normalization in Appendix~\ref{app:limit-of-shrinking-disks}.

\subsection{Collision Terms on Sphere}
\label{sec:body-collision-terms-on-sphere}

\noindent
Why do the disks detect a nonzero pair norm while the sphere gives the separated moments? Delta functions sample the weight itself, while their derivatives can probe nonzero mixed derivatives. A pair vertex with $m$ tangent derivatives of a delta function, for integer $m\geq0$, requires an operator of dimension $6-(2+m)=4-m$. A flavor-neutral bilinear of normal charge two joins angular spins $h$ and $h+2$, where $h\in\mathbb Z+1/2+\alpha$. Its dimension is at least $2+|h|+|h+2|\geq4$, forcing $m=0$. The two bilinears in $B_{++}$ exhaust the possibilities at equality. For opposite charges, a neutral bilinear has dimension $2+2|h|+k$, where $k\geq0$ is an integer counting tangent derivatives. This dimension is nonintegral for $0<|\alpha|<1/2$. Four or more fermions have dimension at least $6-4|\alpha|>4$, and the identity drops out of a connected correlation.
\\

\noindent
Thus, each pair samples only the weight itself. Both weights contain the oriented volume of the four sites. This vanishes when two sites coincide, so the sphere misses the pair operator despite its nonzero norm. At a triple collision, only the displacement or its derivatives can correlate with the fourth displacement. The three colliding displacements have total dimension nine. The two delta functions account for four units of dimension and the remaining displacement for three, leaving at most two derivatives. Both weights vanish to fourth order there. At total coincidence, their eighth-order zeros remove all terms with up to six derivatives. Appendix~\ref{sec:all-collisions-main} treats singular separated propagators and collisions with different rates of approach.
\\

\noindent
For the specified Weyl defect, the full odd and even measurements therefore give
\[
a_-=M_-=\frac{2\alpha^3}{\pi},\qquad
-\frac{\mathcal J_+}{384}=M_+=\frac{\alpha^4}{2}.
\]
At zero twist, the defect disappears, and both responses vanish continuously. In the intrinsic theories of Sec.~\ref{sec:intrinsic-main}, derivatives of pair delta functions probe nonzero derivatives of the same weights. The models differ in how a second bend changes the force. For the independent Weyl fields below, $a_-=M_-$ holds for each field. This lets us study cancellations under integration without a contact correction.

\section{Fixed-Anomaly Families and Separated Data}
\label{sec:examples-main}

\noindent
Can both anomalies vanish while four distinct probes still detect an odd signal? For independent axial Dirac pairs on the regular branch, the minimum is five. With four or fewer, $\kappa$ and $a_-$ vanish together only if each nonzero left twist occurs as often as its negative. Their odd signals then cancel at every separation. With five pairs, a single measurement at $z=2\ii$ can distinguish opposite signs of the twists (Sec.~\ref{sec:separated-quintet-main}).
\\

\noindent
The observables weight each field differently. Consider three independent Weyl fermions of the same chirality. Keep the fields, chiralities and geometric couplings fixed, varying only the phases acquired around the defect. Initially, one field acquires $\exp(\ii\pi/2)$ and two return unchanged. The untwisted fields still propagate in the bulk but give no defect response. Sharing the quarter turn equally preserves the twist sum and hence $\kappa$. The sum of cubes, and hence $a_-$, falls to one ninth. The signal at fixed positions changes by a different factor.
\\

\noindent
For unknown twists, we first bound $|a_-|$ using $\kappa$ alone. Measurements invariant under twist reversal can tighten the bound and, at $\kappa=0$, exclude zero without fixing the sign. Given a bound on the number of fields, we can move the probes to recover the signed count at each absolute twist, weighted by chirality. This resolves cancellations between magnitudes. Opposite contributions at the same magnitude cancel everywhere.
\\

\begin{figure}[tb]
\centering
\includegraphics[width=0.92\textwidth]{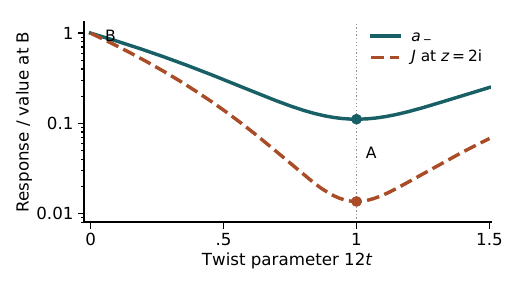}
\caption{Odd shape responses for three Weyl fermions with twists
$(t,t,1/4-2t)$ and fixed gravitational anomaly $\kappa=1/4$.
The solid curve shows the odd displacement anomaly and the dashed curve shows the separated response $J^{(3)}=-\operatorname{Im}G(2\ii)$, each divided by its value at B ($t=0$). At A ($t=1/12$), the three twists are equal, giving the normalized ordinates $1/9$ and $1/R_J$, with the exact $R_J$ in Eq.~\eqref{eq:figure-ratio-main}. The horizontal variable is $12t$, and the vertical axis is logarithmic. A vanishing twist at either endpoint gives a trivial defect for that species.}
\label{fig:fixed}
\end{figure}

\noindent
Take $N\geq1$ independent Weyl species with the smooth flux coupling of Sec.~\ref{sec:monodromy-main}. For each $j=1,\ldots,N$, let $\chi_j=\pm1$ denote its chirality and $\alpha_j\in(-1/2,1/2)$ its twist. Since the partition functions multiply, their logarithms and connected responses add. The two anomalies and a separated measurement at cross ratio $z=2\ii$ follow from
\[
\kappa=\sum_{j=1}^{N}\chi_j\alpha_j,\qquad
a_-=\frac{2}{\pi}\sum_{j=1}^{N}\chi_j\alpha_j^3,\qquad
-\operatorname{Im}G_{\rm tot}(2\ii)=\sum_{j=1}^{N}\chi_j J(\alpha_j).
\]
Here, $G_{\rm tot}$ is the connected four-point function of the total displacement in the charge ordering of Sec.~\ref{sec:fourpoint-main}. For a single field of positive chirality, the separated response is
\[
J(\alpha)=\frac{C(\alpha)^2}{4}\sinh(2\alpha\ln 2),\qquad
C(\alpha)=\frac{2\alpha^2(1-\alpha^2)}{\pi^2}.
\]
Sharing the twist equally among the three Weyl fermions multiplies the cubic sum by $3(1/3)^3=1/9$ and the separated signal by $3J(1/12)/J(1/4)$. The difference in the two weights is particularly simple at weak twist. For real $u$, the expansion of $\sinh u=(\exp u-\exp(-u))/2$ contains only odd powers. For small twists, the hyperbolic sine supplies one power of $\alpha$ and $C^2$ four, so $J$ weights the fields differently from $a_-$ (Fig.~\ref{fig:fixed}). Redistributing the phases in this way requires independent control of the twists.

\subsection{Bounds from Gravitational and Parity-Even Data}
\label{sec:body-bounds-from-gravitational-and-parity-even-data}

\noindent
In an axial Dirac pair, both the chirality and the twist change sign between the two fields. The two sign changes cancel, so the contributions to each odd observable add. For $n\geq1$ pairs, it therefore suffices to sum powers of the left twists $\alpha_j$, $j=1,\ldots,n$. Writing these sums as $\tau_m=\sum_{j=1}^n\alpha_j^m$ for integers $m\geq1$, we obtain
\[
\kappa=2\tau_1,\qquad a_-=\frac{4}{\pi}\tau_3,\qquad
b=2\tau_2-\tau_4,\qquad d_1=d_2=3(\tau_2-\tau_4).
\]
Thus, the gravitational anomaly fixes $\tau_1$, and the trace anomaly gives $\tau_2=b-d_1/3$ and $\tau_4=b-2d_1/3$. How tightly do these three sums constrain the missing cubic sum? The answer depends on the number of pairs.
\\

\noindent
Consider four pairs with a measured anomaly $\kappa$ in the range $0<|\kappa|<4$. Every compatible response $a_-$ has the sign of $\kappa$ precisely when $|\kappa|\geq 3^{2/3}-1$ (Appendix~\ref{app:response-sign-for-four-axial-pairs}). To make the linear sum positive, set $x_j=2\operatorname{sgn}(\kappa)\alpha_j$ for $j=1,\ldots,4$. Here, $\operatorname{sgn}$ returns the sign of a real number and vanishes at zero. Suppose $\sum_{j=1}^4 x_j^3\leq0$. Let $P$ be the sum of positive entries, $Q$ the sum of magnitudes of negative entries, and $r$ the largest magnitude among the negative entries. The positive sum $P-Q=|\kappa|$ requires a positive entry. The assumed nonpositive cubic sum then requires a negative entry. Convexity gives a lower bound $P^3/9$ on the sum of at most three positive cubes. The negative cubes have total magnitude at most $r^2Q$. Hence, with $y=Q/r\geq1$,
\[
|\kappa|\leq r(3^{2/3}y^{1/3}-y)
\leq r(3^{2/3}-1)<3^{2/3}-1 .
\]
The middle inequality follows because the expression in parentheses decreases for $y\geq1$. Below this threshold, take $x_4$ close to $-1$ from above and the three positive entries equal to $(|\kappa|-x_4)/3$. Their total cubic sum including $x_4^3$ approaches $(|\kappa|+1)^3/9-1<0$. Four equal entries give a positive cubic sum at the same $\kappa$.
\\

\noindent
To test whether real twists on the regular branch reproduce the even data and a proposed $c=\tau_3$, expand $P_c(z)=\prod_{j=1}^4(z-\alpha_j)$, filling unused slots with zeros for fewer than four pairs. For $k=1,\ldots,4$, the coefficient $(-1)^ke_k$ of $z^{4-k}$ comes from choosing twists in $k$ factors. Thus, $e_k$ sums their products over all distinct index sets. Equating powers in the expansion of $P_c'(z)/P_c(z)=\sum_{j=1}^4(z-\alpha_j)^{-1}$ at large $|z|$ gives
\[
\begin{aligned}
P_c(z)&=z^4-e_1 z^3+e_2z^2-e_3 z+e_4,\qquad e_1=\tau_1,\\
2e_2&=e_1^2-\tau_2,\qquad 3e_3=c-e_1\tau_2+e_1 e_2,\\
4e_4&=e_1c-e_2\tau_2+e_1e_3-\tau_4 .
\end{aligned}
\]
Eliminating $e_2$ and $e_3$ yields
\[
8\tau_1 c=6\tau_4-\tau_1^4+6\tau_1^2\tau_2-3\tau_2^2+24e_4 .
\]
With at most three pairs, $e_4=0$, so the three measurements determine $c$ whenever $\kappa$ is nonzero. A fourth pair introduces the product $e_4$, which can change the inferred response.
\\

\noindent
To understand the difference between the responses in Tab.~\ref{tab:matched}, compare $t(1,1,-2,2)$ with $t(-1,-1,2,2)$ for $0<t<1/4$. Both have $\tau_1=2t$, $\tau_2=10t^2$ and $\tau_4=34t^4$. Their absolute twists agree, so even the full parity-even part of the separated correlator is identical. The last entry contributes $8t^3$ to both cubic sums, while the first three contribute $-6t^3$ and $6t^3$, respectively. Thus, the responses are $8t^3/\pi$ and $56t^3/\pi$.
\\

\noindent
These values are the endpoints of a continuous interval. Indeed, inserting the measured sums in $P_c$ gives $P_c(2t)=0$ for every $c$. The other three twists have sum zero and squared sum $6t^2$, so they lie on a circle in a plane. A parametrization of this circle is $u_j=2t\cos(\theta+2\pi j/3)$ for $j=0,1,2$ and $0\leq\theta<2\pi$. All three stay inside the branch. Their fourth powers sum to $18t^4$, since for a zero-sum triple the fourth power sum is half the square of the second. Summing $4\cos^3 x=3\cos x+\cos(3x)$ now gives
\[
a_-(\theta)=\frac{4t^3}{\pi}\big[8+6\cos(3\theta)\big].
\]
The ratio seven therefore compares the largest and smallest responses at these fixed data.
\\

\noindent
For a general quartet, a proposed $c$ is allowed exactly when all four roots of $P_c$, counted with multiplicities, are real and strictly between $-1/2$ and $1/2$. The set of allowed values of $c$ consists of at most two intervals, including possible isolated points. To see why, subtract the mean $m=\tau_1/4$ from each twist and call the deviations $\xi_j=\alpha_j-m$ for $j=1,\ldots,4$. Since the deviations sum to zero, complementary pairs have opposite sums. The squared sums for the three pairings are the roots of a cubic. All four twists are real exactly when these roots are real and nonnegative. Put $u=\xi_1+\xi_2$, $v=\xi_1+\xi_3$ and $w=\xi_1+\xi_4$. The relation $\sum_{j=1}^4\xi_j=0$ gives $2\xi_1=u+v+w$, so these three quantities recover all four deviations. Expanding their powers gives
\[
\begin{aligned}
S&=u^2+v^2+w^2=\tau_2-4m^2,\qquad U=3uvw=c-3mS-4m^3,\\
E&=u^2v^2+v^2w^2+w^2u^2
=\tau_4-4mU-6m^2S-4m^4-S^2/4 .
\end{aligned}
\]
The squares $u^2,v^2,w^2$ are the roots of $X^3-SX^2+EX-R$ with $R=U^2/9$. Three real nonnegative roots suffice, since we can choose the signs of their square roots to reproduce $uvw=U/3$. To test whether the roots are real, we use the cubic discriminant, the product of the squared differences of all three root pairs,
\[
\Delta=S^2 E^2-4E^3-4S^3 R+18SER-27R^2 .
\]
A nonreal conjugate pair gives one negative factor and two conjugate factors with positive product; hence $\Delta<0$. For $\Delta\geq0$ and $S,E\geq0$, all roots are real, and none is negative because the cubic is negative for $X<0$. Since $E$ is at most linear in $c$ and $R$ is quadratic, $\Delta$ has leading term $-c^4/3$. Its nonnegative set therefore has at most two intervals.
\\

\noindent
It remains to impose $|\alpha_j|<1/2$. For each sign $\sigma=\pm1$, the polynomial $P_c(\sigma(1/2+y))$ must have strictly positive coefficients in $y$. This follows by writing it as $\prod_{j=1}^4(y+1/2-\sigma\alpha_j)$. Conversely, positive coefficients exclude roots at every $y\geq0$. Since $P_c(z)=P_0(z)+c(e_1-z)/3$, these constraints and $E\geq0$ are linear inequalities in $c$. They can only shorten or remove intervals. Appendix~\ref{app:endpoints-of-allowed-intervals} determines which endpoints to include.
\\

\noindent
The disk measurement in Sec.~\ref{sec:contact-main} can tighten the bound because the total pair norm $N_{\rm tot}$ probes the sixth power sum. Summing the two Weyl contributions of each pair gives
\[
N_{\rm tot}=2\sum_{j=1}^4(8+4\alpha_j^2)C(\alpha_j)
=\frac{16}{\pi^2}(2\tau_2-\tau_4-\tau_6).
\]
This determines $\tau_6$. To relate it to $c$, multiply the root equation by $\alpha_j$ and by $\alpha_j^2$ in turn and sum over $j=1,\ldots,4$. Eliminating $\tau_5$ gives
\[
\tau_6=(e_1^2-e_2)\tau_4-e_1e_2c
+e_3(e_1\tau_2+c)-e_4(e_1^2+\tau_2).
\]
Since $e_3$ and $e_4$ are linear in $c$ up to constants, the only squared term is $c^2/3$. Thus, the measured norm leaves at most two candidates for $a_-$.

\begin{table}[tb]
\centering
\caption{Two defects in one four-Dirac bulk theory at $t=1/12$.
Each entry in $\boldsymbol\alpha$ is the twist of one axial Dirac pair.
All signed odd quantities use the common orientation fixed in
Sec.~\ref{sec:geometry}. The common even moment is
$M_+=34t^4=17/10368$.}
\label{tab:matched}
\begin{tabular}{@{}llccc@{}}
\toprule
& $\boldsymbol\alpha/t$ & $\kappa$ & $\pi\mathcal P$ & $\pi a_-$\\
\midrule
I  & $(1,1,-2,2)$  & $1/3$ & $1/10368$ & $1/216$\\
II & $(-1,-1,2,2)$ & $1/3$ & $7/10368$ & $7/216$\\
\bottomrule
\end{tabular}
\end{table}

\subsection{Nonzero Odd Response at Zero Gravitational Anomaly}
\label{sec:body-nonzero-odd-response-at-zero-gravitational-anomaly}

\noindent
At $\kappa=0$, the four twists have zero mean, yet a large negative twist can outweigh three smaller positive ones in the cubic sum. For example, $(t,t,t,-3t)$ with $0<t<1/6$ gives $a_-=-96t^3/\pi$. Reversing every twist reverses this response without changing any even measurement. Can the even data alone exclude zero?
\\

\noindent
Assume the measured $\tau_2,\tau_4$ are realized by some quartet on the regular branch. At $\tau_1=0$, the candidate polynomial reduces to
\[
P_c(z)=z^4-\frac{\tau_2}{2}z^2-\frac c3 z+
\frac{\tau_2^2-2\tau_4}{8}.
\]
If $c=0$, the twists must occur in opposite pairs. Solving the quadratic equation for $y=z^2$ gives
\[
y_\pm=\frac{\tau_2}{4}\pm\frac12\sqrt{\tau_4-\frac{\tau_2^2}{4}} .
\]
The square root is real since $\tau_2^2\leq4\tau_4$. Since the sum of $y_\pm$ is nonnegative, both are nonnegative if and only if their product $(\tau_2^2-2\tau_4)/8$ is nonnegative. In this case, they also obey the upper bound on squared twists. Indeed, for any realized $c$, both $P_c(1/2)$ and $P_c(-1/2)$ are positive. Their average is $(1/4-y_+)(1/4-y_-)$, and $y_-\leq\tau_2/4<1/4$. Hence, $y_+<1/4$. The four twists $\pm\sqrt{y_+},\pm\sqrt{y_-}$ then realize zero response.
\\

\noindent
It follows that every compatible quartet has $a_-\ne0$ if and only if $2\tau_4>\tau_2^2$. For the triple of equal twists and one compensating twist above, the excess is $(168-144)t^4>0$. Equivalently, let $s_{\rm EE}$ be the defect contribution to the logarithmic coefficient of the entropy of a ball centered on the defect. In four bulk dimensions, $3s_{\rm EE}=b-d_2/3=\tau_2$~\cite{Jensen:2018rxu}. The displacement norm gives $\pi^2 C_D=4(\tau_2-\tau_4)$. The threshold becomes
\[
\pi^2 C_D<6s_{\rm EE}(2-3s_{\rm EE}).
\]
Fig.~\ref{fig:even-domain} shows where this inequality holds in the domain derived in Appendix~\ref{app:domain-of-even-measurements}. At $\kappa=0$, the sixth power sum above reduces to $\tau_6=3\tau_2\tau_4/4-\tau_2^3/8+c^2/3$. Thus, the pair norm fixes the magnitude of $a_-$. Reversing all twists preserves these three even measurements and reverses the sign of the response.

\begin{figure}[tb]
\centering
\includegraphics[width=0.88\textwidth]{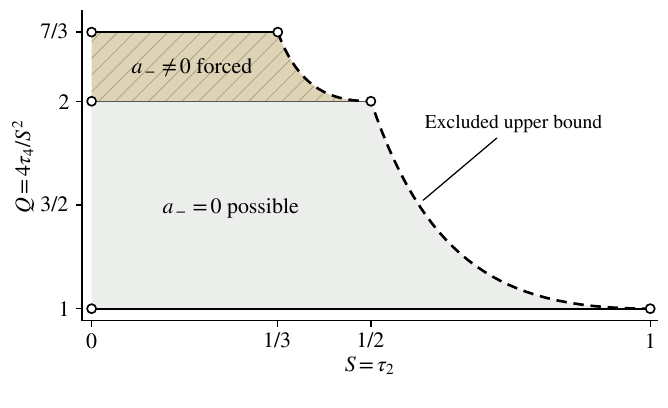}
\caption{Allowed parity-even measurements for four axially twisted Dirac fermions at $\kappa=0$, with $S=\tau_2$ and $Q=4\tau_4/S^2$. Above $Q=2$, both signs of $a_-$ occur, and its magnitude has a positive lower bound. At or below $Q=2$, a zero odd response is compatible with the measurements. The solid upper boundary is attained for $0<S<1/3$. The dashed upper boundary is approached as a twist reaches $|\alpha_j|=1/2$. Open circles mark excluded endpoints. The untwisted point $S=0$ has no defined $Q$, and $S=1$ lies outside the open branch.}
\label{fig:even-domain}
\end{figure}

\subsection{Signed Twists from Separated Measurements}
\label{sec:body-signed-twists-from-separated-measurements}

\noindent
For $N$ independent Weyl species, varying the positions of four disjoint probes can resolve the sign ambiguity. For each distinct nonzero absolute twist $\beta$, define the signed count
\[
\nu_\beta=\sum_{\substack{1\leq j\leq N\\|\alpha_j|=\beta}}
\chi_j\operatorname{sgn}(\alpha_j).
\]
Let $\mathcal S$ contain the values $\beta$ for which $\nu_\beta\ne0$. At cross ratio $z=\ii\exp y$, with $y$ real, the known position dependence factors out of the imaginary part. The remaining function is
\[
Y(y)=-\tfrac12\exp(3y)\operatorname{Im}G_{\rm tot}(\ii\exp y)
=\sum_{\beta\in\mathcal S}\nu_\beta C(\beta)^2\sinh(2\beta y).
\]
Opposite contributions at the same $\beta$ cancel for every $y$. Different magnitudes give distinct growth rates in $y$. Equally spaced samples let us recover these rates from the roots of the polynomial.
\\

\noindent
For the reconstruction in Appendix~\ref{app:recovery-from-finite-samples}, fix $h>0$ and sample $s_n=Y(nh)$ for positive integers $n$. Oddness supplies $s_0=0$ and $s_{-n}=-s_n$. For $u=2\beta h$ and integer $k\geq0$, expand $\sinh u\,\cosh^k u$. Each factor $\cosh u=(\exp u+\exp(-u))/2$ shifts the exponential index by one in either direction. Pairing opposite exponents gives the moments
\[
\begin{aligned}
\widetilde m_k&=2^{-k}\sum_{j=0}^{k}\binom{k}{j}s_{k+1-2j}
=\sum_{\beta\in\mathcal S}\widetilde w_\beta \widetilde x_\beta^k,\\
\widetilde x_\beta&=\cosh(2\beta h),\qquad
\widetilde w_\beta=\nu_\beta C(\beta)^2\sinh(2\beta h).
\end{aligned}
\]
For $0\leq j\leq k$, $\binom{k}{j}=k!/[j!(k-j)!]$ counts the choices of $j$ negative shifts. If $K=|\mathcal S|>0$, the first $2K$ samples give the moments through $k=2K-1$. For $K=1$, their first ratio $\widetilde m_1/\widetilde m_0$ already gives $\widetilde x_\beta$.
\\

\noindent
For general $K\geq1$, find a polynomial $P(X)=X^K+\sum_{j=0}^{K-1}p_jX^j$ by solving
\[
\sum_{j=0}^{K-1}\widetilde m_{i+j}p_j=-\widetilde m_{i+K},
\qquad i=0,\ldots,K-1 .
\]
The coefficient matrix factors as $V\operatorname{diag}(\widetilde w_\beta)V^{\mathsf T}$, where $V_{i\beta}=\widetilde x_\beta^i$ for $0\leq i<K$ has one column for each $\beta\in\mathcal S$. The rows of $V$ are independent because a polynomial of degree below $K$ vanishing at the $K$ distinct $\widetilde x_\beta$ must vanish identically. Since each weight is nonzero, the system is invertible even for signed weights. Substitution gives $\sum_{\beta\in\mathcal S}V_{i\beta}\widetilde w_\beta P(\widetilde x_\beta)=0$ for every row. Thus, the roots of $P$ are precisely the $\widetilde x_\beta$. Inverting the increasing function $\cosh(2\beta h)$ for $\beta>0$ gives the twists in magnitude. The first $K$ moments then determine the weights and hence the signed counts~\cite{PottsTasche2010}.
\\

\noindent
For a known bound $L\geq K$ with $L$ a positive integer, use $2L$ exact samples to form $(\widetilde m_{i+j})_{0\leq i,j<L}$. Its rank, the number of independent columns, gives $K$. In the same factorization, the taller $V$ still has independent columns, so $V^{\mathsf T}$ maps onto all $K$ components. Rank zero means complete cancellation. Otherwise, the recovered counts give
\[
\kappa=\sum_{\beta\in\mathcal S}\nu_\beta\beta,\qquad
a_-=\frac2\pi\sum_{\beta\in\mathcal S}\nu_\beta\beta^3 .
\]
This inference uses the specified free coupling. An independent intrinsic sector of Sec.~\ref{sec:intrinsic-main} can shift $a_-$ without affecting $Y$.
\\

\noindent
Finite precision introduces another limitation. Take $n$ copies of three axial pairs $(t,t,-2t)$, with $t=t_0 n^{-1/3}$ and $0<t_0<1/4$. As the positive integer $n$ grows, $a_-=-24t_0^3/\pi$ stays fixed while every fixed separated odd sample is $O(nt^5)=O(n^{-2/3})$. The displacement norm $C_D=\sum_{j=1}^{N}C(|\alpha_j|)$ grows as $n^{1/3}$. Bounding it gives $\sum_{\beta\in\mathcal S}|\nu_\beta|\beta^2\leq2\pi^2 C_D/3$ since $C(\beta)\geq3\beta^2/(2\pi^2)$. For each integer $r\geq1$, Eq.~\eqref{eq:bounded-norm-separated-estimator} uses this bound to estimate $a_-$ from exact odd derivatives of $Y$ at zero through order $6r-5$, with error at most $2\pi C_D/[3(2r+1)]$. This is an approximation bound before any errors in the derivatives themselves.

\subsection{Separated Signal with Vanishing Anomalies}
\label{sec:separated-quintet-main}

\noindent
Vanishing linear and cubic sums need not force every signed count to vanish. Given at most four axial pairs with $\kappa=a_-=0$, extend the list of left twists to length four by adding zeros. This preserves the vanishing linear and cubic sums, so $P_0$ in Sec.~\ref{sec:body-nonzero-odd-response-at-zero-gravitational-anomaly} is even. Each nonzero root occurs with its negative at equal multiplicity, so the odd signal cancels at every separation. For five pairs, take $\alpha_j=q_jt$ for $j=1,\ldots,5$ with $(q_1,\ldots,q_5)=(1,5,-7,-8,9)$~\cite{Batra:2005rh} and $0<|t|<1/18$. The sums of the charges and their cubes vanish, while the fifth powers sum to $12600$. Since $J$ starts at fifth order, Appendix~\ref{sec:quintet-expansion} gives
\[
2\sum_{j=1}^5J(q_jt)=\frac{50400\ln 2}{\pi^4}t^5+O(t^7).
\]
The expansion fixes the sign near $t=0$. 
To prove that the signal at $z=2\ii$ has the sign of $t$ throughout $0<|t|<1/18$, we compare the exact contributions (Appendix~\ref{app:opposite-signs-throughout-regular-branch}). 
For $t>0$ and a charge of magnitude $q$, the absolute contribution is a common positive factor times $A_q\sinh(2qt\ln2)/q$, where $A_q=q^5(1-q^2t^2)^2$. 
The hyperbolic factor divided by $q$ increases with $q>0$ by its power series. 
For $q=7,8$, the ratios $A_q/A_9$ increase with $t^2$, yet even at $t^2=1/324$, $A_9-A_7-A_8=11819/1944>0$. 
The charge nine therefore outweighs both negative charges together. 
Reversing $t$ reverses the separated signal while both anomalies stay zero. 
The position dependence retains information lost in the two integrated coefficients.

\section{Discussion and Conclusion}
\label{sec:conclusion}

\noindent
What can a vanishing signal rule out? The displacement sum rule~\cite{Drukker:2025dfm} relates the odd response to a weighted four-point function. Its interpretation depends on which anomaly the bend probes and which correlations survive the weighting. Tab.~\ref{tab:roles} distinguishes two ways a measurement can miss a response.
\\

\noindent
If the four-point function vanishes at all distinct positions, allow the probes to overlap within each pair while keeping the pair centers apart. In the intrinsic theories, the resulting phase varies with the separation of the disks. The magnitude of the partition function misses this correlation between pair contacts.
\\

\noindent
If the integral vanishes, keep the probes disjoint and vary their relative positions. Fields that cancel under integration can carry unequal weights at fixed positions. In the last row of the table, both defects built from five axial pairs have zero integrated odd response. One measurement at $z=2\ii$ distinguishes them by the sign of the common twist parameter $t$.
\\

\begin{table}[!hbt]
\centering
\caption{What can be distinguished by bending the surface? Each row compares defects within one family, with a common prescription for the geometric sources. The last row uses the nonzero twists of Sec.~\ref{sec:separated-quintet-main}.}
\label{tab:roles}
\small
\renewcommand{\arraystretch}{1.24}
\begin{tabular}{@{}>{\raggedright\arraybackslash}p{.269\linewidth}
>{\raggedright\arraybackslash}p{.31\linewidth}
>{\raggedright\arraybackslash}p{.334\linewidth}@{}}
\toprule
Defects compared & Data held fixed & Distinguishing observable\\
\midrule
Intrinsic fermions, Sec.~\ref{sec:intrinsic-main}
& $\kappa=0$ and all separated four-point data
& Pair contacts give $a_-=24m/\pi$ for $m\in\mathbb Z$.\\
Interacting $\mathrm{SU}(2)_3$, Sec.~\ref{sec:interacting-disks-main} and Appendix~\ref{sec:intrinsic-wzw}
& $\kappa=0$ and $|Z[v]/Z[0]|$ on every graph
& The two-disk phase gives four signed responses.\\
Three Weyl fermions, Fig.~\ref{fig:fixed}
& Total twist $\kappa=1/4$
& Equal sharing gives $a_{-,\mathrm A}/a_{-,\mathrm B}=1/9$.\\
Four axial pairs, Tab.~\ref{tab:matched}
& $\kappa=1/3$, absolute twists and even coefficients
& The two values of $\pi a_-$ are $1/216$ and $7/216$.\\
Opposite twists of five axial pairs, Sec.~\ref{sec:separated-quintet-main} and Appendix~\ref{sec:quintet-main}
& $\kappa=a_-=0$ and all absolute twists
& The odd signal at $z=2\ii$ reverses sign.\\
\bottomrule
\end{tabular}
\end{table}

\noindent
Even measuring the magnitude for every bend leaves a specific ambiguity in the diagonal $\mathrm{SU}(2)_3$ model. On every smooth, compactly supported graph, $|Z[v]/Z[0]|$ depends on the windings $(p,q)$ only through $K_N=3(p^2+q^2)$. The two-disk phase measures the missing product through $b_N=3pq$. Since $1^2+8^2=4^2+7^2=65$, the windings $(1,8)$ and $(4,7)$ have the same $K_N=195$ but different products. Reversing $p$ reverses each product. At fixed central charges and $\kappa=0$, the four couplings give $\pi a_-=36pq$ with values $\pm288$ and $\pm1008$.
\\

\noindent
The profiles in Eq.~\eqref{eq:intrinsic-radial-phase} isolate $pq$ in a pure phase. Reverse the height of the second disk, with and without the first bend. Subtracting the readings cancels contributions confined to either disk and gives the phase of $\mathscr R_{12}$ in Fig.~\ref{fig:disk-shapes}. Reflection across the line of centers enforces $\operatorname{Re}\ln\mathscr R_{12}=0$. The ratio lies on the unit circle, so its phase identifies the coupling for sufficiently small nonzero bends.
\\

\noindent
The distance dependence identifies the current exchanged between the disks. In units of the disk radius, choose local coordinates centered on each disk with the first axis along the line of centers. For a nonzero smooth radial function $\chi$ supported inside the unit disk, take heights $\eta(\chi,\partial_s\chi)$ in disk $s=1,2$ with real amplitude $\eta$ and no sum over $s$. The derivative runs along the line of centers in the first disk and across it in the second. The positive shape factor is
\[
\mathcal Q_\chi=\int_{\mathbb R^2}d^2x\,\sum_{b=1}^2
(\partial_1\partial_b\chi)^2 .
\]
The powers of amplitude and distance have separate origins. Each disk induces a connection of order $\eta^2$, so their product is quartic in $\eta$. The current two-point function supplies the inverse square of the separation. At fixed center separation $R>2$, the phase near $\eta=0$ is
\begin{equation}
\arg\mathscr R_{12}
=\frac{b_N\mathcal Q_\chi^2}{\pi^2 R^2}\eta^4+O_R(\eta^6).
\label{eq:conclusion-two-disks}
\end{equation}
The error is bounded near the plane by a constant times $|\eta|^6$, with the constant depending on $R$ and the profile. Thus, the phase determines the normal anomaly through
\[
b_N=\frac{\pi^2R^2}{\mathcal Q_\chi^2}
\lim_{\eta\to0^+}\frac{\arg\mathscr R_{12}}{\eta^4},
\]
where we follow the phase continuously from zero. For identical profiles and separation, the common geometric factor $\mathcal Q_\chi^2\eta^4/R^2$ cancels in the ratio of leading phases. The windings $(p,q)=(4,7)$ and $(p,q)=(1,8)$ give $b_N=3(4)(7)=84$ and $b_N=3(1)(8)=24$. The phase ratio $84/24=7/2$ therefore requires no calibration of the profile. It persists at finite amplitude on this branch wherever the reference phase is nonzero, since the phase remains proportional to $b_N$. Small nonzero bends avoid a $2\pi$ ambiguity while retaining the signal.
\\

\noindent
To isolate a correlation between disks, we must choose the normal axes locally. A rule based on the shape near each point rotates identical patches identically ensures the induced phase shifts cancel in the quotient. A frame obtained by solving a differential equation on the entire graph can depend on the other disk. For example, removing the longitudinal connection separately on each graph sets the phase of the current functional to zero even though the current algebra retains its anomaly.
With the canonical local graph frame on every shape, a reference theory calibrates the phase. For oblique bends, both parts of the logarithm can be nonzero, allowing Eq.~\eqref{eq:finite-calibrated-levels} to recover the chiral levels separately.
\\

\noindent
The two-disk measurement isolates the normal current in this intrinsic theory. Tilting the whole surface also changes the graph coordinates and rotates both frames. The tangent-odd, normal-even projection counts these rotations with opposite signs, allowing a comparison with the gravitational anomaly.
\\

\noindent
On the sphere, the normal current gives $\mathcal J_N=1152\ii b_N$ and the tangent stress tensor gives $\mathcal J_T=-1152\ii b_T$. The planar three-wave test fixes the same relative sign for these frame coefficients. The absolutely convergent hyperbolic integral and the two independent surface calculations fix the normalization. If the two frame descents account for the entire projected cubic variation on the sphere at fixed regular sources, we obtain
\begin{equation}
a_-=\frac{12}{\pi}(b_N-b_T),\qquad
b_N=\frac{\pi a_-}{12}-\frac{\kappa}{24}.
\label{eq:conclusion-inversion}
\end{equation}
An independent measurement of $b_N$ through a normal-frame rotation tests this assumption. For the estimate $b_N^{\rm inferred}=\pi a_-/12-\kappa/24$ from bending, Eq.~\eqref{eq:residual-shape-anomaly-main} gives
\[
b_N^{\rm inferred}-b_N
=\frac{\pi}{12}
\left[a_--\frac{12}{\pi}(b_N-b_T)\right]
=\frac{\pi}{12}a_-^{\rm res}.
\]
With identical source transport, a discrepancy measures the extra response selected by those profiles. Agreement for one choice does not establish the identity. A contribution that integrates to zero for one choice can survive for another, so the full test requires independent variation of all three profiles and the tilt.
\\

\noindent
Two checks distinguish a physical discrepancy from measurement ambiguities. On the plane, changing the local subtraction convention can shift individual tilt coefficients even in an exact calculation. For perpendicular waves with wave numbers in the ratio $1:\rho$, where $\rho>0$, the shifts occur in this same ratio. Varying the wavelengths tests this prediction. Subtracting $\rho$ times the first coefficient from the second removes the ambiguity in Eq.~\eqref{eq:unequal-wave-tilts}.
\\

\noindent
On the sphere, fix the four profiles and assume $W$ has eight continuous derivatives in its amplitudes. Halving $\epsilon>0$ divides the quadratic bias by four. In Eq.~\eqref{eq:sphere-two-amplitudes}, the weights $4/3$ at $\epsilon/2$ and $-1/3$ at $\epsilon$ cancel this term, leaving a bias of order $\epsilon^4$. If both logarithms have absolute errors at most $\delta_W$, dividing their difference by $2\epsilon^4$ gives a bound of $\delta_W/\epsilon^4$. Halving the amplitude multiplies this bound by sixteen. The combined measurement error per mixed derivative is at most $(4\cdot16+1)\delta_W/(3\epsilon^4)=65\delta_W/(3\epsilon^4)$. Both bias and phase error enter the comparison with the independent frame measurement.
\\

\noindent
A contact can contribute across a gap because the two points within each pair coincide while the pairs remain apart. In the intrinsic theories, the induced metric and normal connection first change at second order. The first shape derivative vanishes on the plane, yet two variations at one point can insert a local operator. Repeating the operation in the other disk measures a two-point function. The current and stress contributions on the plane decay as $R^{-2}$ and $R^{-4}$, respectively. The sphere weight retains these correlations while removing the allowed local terms at total coincidence.
\\

\noindent
Thus, the displacement norm and $\kappa$ alone cannot bound the odd response. The free intrinsic determinants realize $a_-=24m/\pi$ for every integer $m$ at $\kappa=0$. Adding the same independent bulk sector with positive displacement norm leaves the separated four-point functions identical. It gives the same positive norm for every $m$. For the minimally coupled intrinsic sector, both chiral current strengths are nonnegative. Their sum bounds the magnitude of their difference, giving $|\pi a_--\kappa/2|\leq6K_N$.
\\

\noindent
A smooth tube carrying nonzero flux lets us compare both measurements in a theory with a nonzero force correlation. Its twist $\alpha$ is the phase acquired by the fermion in one circuit, in units of a full turn. A Weyl fermion on the regular branch $-1/2<\alpha<1/2$ has $\kappa=\alpha$ and a normal coefficient $b_N=-\alpha/24+\alpha^3/6$. The linear term is common to the tangent and normal anomalies. On the round four-sphere, the lifted flavor variation gives $\mathcal J_-(r_c)=192\ii\alpha^3$ for every sufficiently small positive tube radius $r_c$. Dividing by $96\ii\pi$ gives $a_-=2\alpha^3/\pi$. The same number follows by multiplying $b_N-b_T=\alpha^3/6$ by $12/\pi$. Applying the test before the radius tends to zero fixes the collision prescription.
\\

\noindent
Does the integral over distinct points recover this cubic response? An independent calculation using the two angular modes adjacent to the cut gives the displacement norm $C=2\alpha^2(1-\alpha^2)/\pi^2$ and the moments $M_+=\alpha^4/2$ and $M_-=2\alpha^3/\pi$. For this coupling, the continued odd moment agrees with the full response $a_-$.
\\

\noindent
The equality $M_-=a_-$ for this single fermion rests on the prescribed finite part. At generic fixed positions, the odd signal starts at fifth order in $\alpha$. The integrated response is cubic because the small-$\alpha$ expansion at fixed cross ratio is no longer uniform near the endpoints. The normalization $C^2$ supplies four powers of $\alpha$, and the radial integral continued as in Sec.~\ref{sec:fourpoint-main} supplies a factor proportional to $1/\alpha$. The resulting cubic term comes from arbitrarily close, distinct points. In a finite free multiplet, the largest absolute twist with nonzero net signed multiplicity fixes the leading divergence before subtraction.
\\

\noindent
At exact coincidence, the same fermion produces a pair operator of scaling dimension four and norm $N_B=(8+4\alpha^2)C$. The odd sphere projection removes its contribution, while the logarithmic identity in Sec.~\ref{sec:contact-main} requires it. We can measure this norm by the finite-disk subtraction in Eq.~\eqref{eq:disk-contact-subtraction} or by the zero-radius limit in Eq.~\eqref{eq:disk-contact-limit}.
\\

\noindent
To isolate the pair contribution more accurately, bend the center of each disk and a surrounding ring in opposite directions. Choose a smooth radial profile $f$ of zero mean, so its positive and negative parts cancel when integrated over the disk. Each coincident pair samples $f^2$, which preserves the signal. At distinct points, we integrate against four independent copies of $f$. The constant part of the separated kernel then gives zero because each copy integrates to zero.
\\

\noindent
For disks of radius $\ell$ and separation $R$, divide by the geometric factor $J_\ell(R)$. At fixed twist, the error falls from order $(\ell/R)^4$ for nonzero mean to $O((\ell/R)^{12})$ for zero mean. For nonzero twist and nonzero signed second moment, the ratio approaches $N_B$ from below with precisely this twelfth power, as in Eq.~\eqref{eq:zero-mean-leading-error}. Fig.~\ref{fig:zero-mean-bend} gives such a profile. The power relies on a smooth separated kernel for these charges. A singularity within either disk could change it for another defect.
\\

\noindent
Even an exact measurement at every separation can miss part of the phase. Take the twist $\alpha=1/4$ and add the intrinsic fermions of Eq.~\eqref{eq:intrinsic-unbounded-family} for an integer $m$. The two sectors share a shape, but they have no interaction. Their partition functions multiply, so their logarithms and connected shape derivatives add. At four distinct points, the intrinsic contribution is zero. For all $m$, the displacement norm, the separated moment and the gravitational anomaly are
\[
C_D=\frac{15}{128\pi^2},\qquad
M_-=\frac{1}{32\pi},\qquad \kappa=\frac14 .
\]
The gravitational anomaly stays fixed because the added left and right central charges are equal. The normal rotation anomaly, however, receives the contribution $2m$. With the common frame convention, the resulting coefficients are
\[
\begin{aligned}
b_T&=-\frac{1}{96},\qquad b_N=-\frac{1}{128}+2m,\\
a_-&=\frac{12}{\pi}\left(\frac{1}{384}+2m\right)
=\frac{1}{32\pi}+\frac{24m}{\pi}.
\end{aligned}
\]
Taking the difference between $a_-$ and $M_-$ for the same defect, with identical frame and flux conventions, cancels the common Weyl contribution $1/(32\pi)$. The intrinsic fields supply the difference $24m/\pi$, giving $m=\pi(a_--M_-)/24$ for this choice of defect. At $m=\pm1$, even the intrinsic level $K_N=4m^2+1$ agrees. The two products have the same positive $M_-$ and opposite signs of the full response. Greater precision at distinct points cannot resolve the ambiguity.
\\

\noindent
Two discrepancies therefore test different physics. In this family, $a_--M_-$ measures the contribution missed by the separated integral. The residual $a_-^{\rm res}$ in Eq.~\eqref{eq:residual-shape-anomaly-main} isolates any contribution not explained by the two-frame anomalies. The shift $2m$ in $b_N$ accounts for the entire pair contribution, so $a_-^{\rm res}=0$ even when $a_-\ne M_-$.
\\

\noindent
Even when the separated integral gives the full response, integration can erase information about individual fields. In Fig.~\ref{fig:fixed}, sharing a twist of $1/4$ equally among three Weyl fermions preserves the linear sum $\kappa$ but reduces the cubic response to $1/9$ of its value when one field carries the entire twist. The signal at fixed positions changes by a different factor. For axial Dirac pairs with left twists $\alpha_j$ and right twists $-\alpha_j$ for $j=1,\ldots,n$, set $\tau_m=\sum_{j=1}^n\alpha_j^m$ for integers $m,n\geq1$. Then, $\kappa=2\tau_1$ and $a_-=4\tau_3/\pi$.
\\

\noindent
How much does adding parity-even data recover? For up to three pairs with $\kappa\ne0$, the data $\kappa,b,d_1$ fix $a_-$ uniquely. For four pairs, they can leave $\alpha_1\alpha_2\alpha_3\alpha_4$ undetermined. At fixed $\kappa,b,d_1$, the allowed responses form at most two intervals, with an endpoint included only if every twist satisfies $|\alpha_j|<1/2$. The pair norm narrows the set to at most two candidates. In Eq.~\eqref{eq:sharp-four-dirac-main}, the largest response is seven times the smallest at $\alpha_\star=2t$. This factor of seven compares integrated anomalies at fixed $\kappa,b,d_1$ in the free theory. The ratio $7/2$ compares phases at fixed magnitude in the interacting theory.
\\

\noindent
For four axial pairs subject only to $\kappa=0$, the allowed range is $-4/(9\pi)<a_-<4/(9\pi)$. Given admissible parity-even data, Fig.~\ref{fig:even-domain} shows exactly when the origin drops out of the allowed set. The threshold $2\tau_4>\tau_2^2$ rules out cancellation for a simple reason. If four twists sum to zero and their cubes also sum to zero, their monic polynomial has only even powers. The twists must occur as $x,-x,y,-y$ for real $x,y$, so $\tau_2^2-2\tau_4=8x^2y^2\geq0$. Conversely, the construction in Sec.~\ref{sec:examples-main} produces such opposite pairs whenever the even data are admissible and $2\tau_4\leq\tau_2^2$.
\\

\noindent
A centered-ball entropy and the displacement norm suffice to perform this test. For fixed $\tau_2$ in the range where the threshold can be crossed, the smallest possible $|a_-|$ grows as the square root of the excess above threshold. The extra pair measurement fixes $|a_-|$ through Eq.~\eqref{eq:four-pair-magnitude-contact}. Simultaneously reversing all twists preserves every even measurement and reverses the sign of $a_-$.
\\

\noindent
For a concrete example, take $(\alpha_1,\alpha_2,\alpha_3,\alpha_4)=(t,t,t,-3t)$ with $0<t<1/6$. The linear sum vanishes. The next three sums are
\[
\tau_2=(3+9)t^2=12t^2,\qquad
\tau_3=(3-27)t^3=-24t^3,\qquad
\tau_4=(3+81)t^4=84t^4.
\]
Thus, $2\tau_4-\tau_2^2=(168-144)t^4>0$. Even if the twists themselves were unknown, these two even moments would exclude zero odd response. For this assignment, $a_-=-96t^3/\pi$, whereas the opposite assignment gives $+96t^3/\pi$. As $t$ approaches $1/6$ from below, the magnitude approaches $4/(9\pi)$. Attaining that endpoint would require a twist of magnitude $1/2$, which also explains the open bound in this example.
\\

\noindent
For at most four axial pairs, simultaneous cancellation of the linear and cubic sums forces opposite twists to pair off. The odd signal then vanishes at every separation. Five pairs are the minimum that can evade this conclusion. For the five charges $(1,5,-7,-8,9)$ in the last row of Tab.~\ref{tab:roles}, both traces vanish, and the integrated contributions cancel. At $z=2\ii$, the weights differ, and opposite signs of the common twist parameter give opposite nonzero signals throughout $0<|t|<1/18$. With an upper bound on the number of independent Weyl species, finitely many exact samples recover the net signed multiplicities. Equal and opposite contributions at the same absolute twist cancel at every position.
\\

\noindent
Without a bound on the number of species, the displacement norm still controls the error in estimating $a_-$ through Eq.~\eqref{eq:bounded-norm-separated-estimator}. The same bound cannot guarantee uniform recovery of $\kappa$ from odd samples. Neither reconstruction detects an independent intrinsic sector supported on coincident pairs.
\\

\noindent
Does the frame contribution $N_c/(2\pi)$ exhaust the displacement response when a D3/D7 defect interacts with bulk fields? To test this, one could transport the fields on the brane and the regular sources through the three deformations in Eq.~\eqref{eq:three-sphere-derivatives}. Computing each mixed derivative before forming the weighted sum would distinguish a correction to an individual measurement from one that survives the odd projection.
\\

\noindent
A related question is whether separated bulk probes can determine the contact term of an interacting defect. In the free theory, a single translation derivative acting on the pair of mixed propagators fixes the operator created by two bends. Interactions can mix operators of equal charge and dimension. Several independent bulk probes could resolve the mixing and allow a comparison of the resulting correlation matrix with the sphere and disk measurements.
\\

\noindent
A surface with handles tests a different assumption behind the equality of magnitudes. A loop around a handle cannot be contracted to a point, and transport around it can rotate the normal axes even for a flat connection. Varying these rotations at fixed $K_N$ would test whether the magnitudes remain equal and whether two disks still isolate $b_N$.
\\

\noindent
Can positivity bound the odd response when bulk and surface fields interact? In the intrinsic examples, fixing the displacement norm and $\kappa$ alone leaves $|a_-|$ unbounded. For minimal geometric coupling, an independent measurement of the current strength supplies the missing constraint, $|\pi a_--\kappa/2|\leq6K_N$. Which independent measurement could replace the current strength for an interacting defect? One could vary the disk separation in Fig.~\ref{fig:disk-shapes} and measure correlations of the operators created by pairs of bends. It remains to determine whether positivity of these correlations, together with the displacement norm and $\kappa$, suffices to bound the response.
\\

\noindent
On a single defect, one can vary the positions of four disjoint probes to reveal a signal that cancels under integration. Varying the overlap within each pair can reveal a phase invisible at all distinct positions. In the examples of Tab.~\ref{tab:roles}, these two tests distinguish cancellation among separated contributions from a response carried by pair contacts.

\section*{Acknowledgements}
\noindent
The author thanks Ziwen Kong for helpful discussions and Nan-Peng Ma for his encouragement.

\appendix
\numberwithin{equation}{section}

\section{Shape Derivatives and Frame Geometry}
\label{app:2}

\noindent
The fourth shape derivative in Sec.~\ref{sec:geometry} measures the response to a rigid tilt and three waves. We first show how overlapping variations generate the extra insertions of Sec.~\ref{sec:body-generating-functional-and-distributional-derivatives}. We then use the transformation law of Sec.~\ref{sec:body-tangent-and-normal-rotation-anomalies} to distinguish a frame rotation from an independent change in the external fields. For a compactly supported graph, a common shift of $b_N$ and $b_T$ drops out of the integrated frame response to an infinitesimal rotation even at finite slope. For two perpendicular waves with wave numbers $k$ and $\rho k$, where $k,\rho>0$, the allowed local terms shift the tilt coefficients in the ratio $1:\rho$. The combination $C_2(\rho)-\rho C_1(\rho)$ in Sec.~\ref{sec:planar-waves} cancels these shifts.

\subsection{Area Variation and Connected Insertions}
\label{app:area-variation-and-connected-insertions}

\noindent
In a bending experiment, we can vary a single real amplitude $t$ while keeping the shape of the probe fixed. The rate of change with amplitude measures the functional derivative integrated against that profile. For a smooth two-component test profile $f$ and a functional $H$,
\begin{equation}
\left.\frac{d}{dt}H[v+tf]\right|_{t=0}
=\sum_{i=1}^2\int_{\mathbb R^2}d^2x\,
f^i(x)\frac{\delta H[v]}{\delta v^i(x)} .
\label{eq:directional-generic}
\end{equation}
For example, the quadratic change in the area of a graph is
\[
\mathcal A_2[v]=\frac12\int_{\mathbb R^2}d^2x
\sum_{i=1}^{2}\sum_{a=1}^{2}(\partial_a v^i)^2 .
\]
To see why only the trace enters at this order, start from the area density $\sqrt{\det g}$, with $g_{ab}=\delta_{ab}+\sum_{i=1}^2\partial_av^i\partial_bv^i$. Put $B=g-\mathbf1$, where $\mathbf1$ is the identity matrix. The trace of a square matrix $M$ of size $d\geq1$ is the sum of its diagonal entries, $\operatorname{tr}M=\sum_{j=1}^{d}M_{jj}$. For a $2\times2$ matrix, $\det(\mathbf1+B)=1+\operatorname{tr}B+\det B$. Each entry of $B$ is quadratic in the slopes, so $\det B$ is fourth order. Since the derivative of the square root at one is $1/2$, the quadratic change in the area density is $\tfrac12\operatorname{tr}B$. Differentiating $\mathcal A_2[v+tf]$ at zero amplitude picks out the cross term in each square. Its factor of two cancels the factor of one half, and one integration by parts gives
\[
\left.\frac{d}{dt}\mathcal A_2[v+tf]\right|_{t=0}
=\sum_{i=1}^2\int_{\mathbb R^2}d^2x\sum_{a=1}^2
\partial_a f^i\partial_a v^i
=-\sum_{i=1}^2\int_{\mathbb R^2}d^2x\,f^i\Delta_x v^i ,
\qquad \Delta_x=\partial_1^2+\partial_2^2 .
\]
The boundary term vanishes because $f$ has compact support. Comparing the coefficient of $f^i$ with Eq.~\eqref{eq:directional-generic} gives the first derivative $-\Delta_x v^i(x)$. A change of height at $y$ affects $v^i(x)$ directly only when $x=y$ and the component labels agree. Taking a second derivative in direction $j=1,2$ at $y\in\mathbb R^2$ therefore gives
\begin{equation}
\frac{\delta^2\mathcal A_2}{\delta v^i(x)\delta v^j(y)}
=-\delta_{ij}\Delta_x\delta^{(2)}(x-y) .
\label{eq:area-contact-generic}
\end{equation}
The planar Dirac delta evaluates a test function at its center. Each distributional derivative transfers one derivative to the test function and introduces a minus sign. For $i=j$, pairing the kernel in Eq.~\eqref{eq:area-contact-generic} with the scalar profiles $f_0(x)h_0(y)$ therefore gives $-\int d^2x\,f_0\Delta_x h_0$. For disjoint supports, the Laplacian of the second profile vanishes wherever the first is nonzero. For identical profiles, integration by parts gives $\int d^2x\sum_{a=1}^2(\partial_a f_0)^2$ when $h_0=f_0$. Two copies of the same nonconstant profile thus produce a positive response that disjoint probes miss entirely. The area example illustrates the support of a contact term. Below, we also impose a dimensional constraint on local terms in $W$.
\\

\noindent
For the four profiles and the regulated exponent $\mathcal V$ of Eq.~\eqref{eq:profile-chain}, bending also changes the operators we insert. For instance, $W_{12}=\langle \mathcal V_1\mathcal V_2\rangle_c+\langle \mathcal V_{12}\rangle$. To take a third derivative, apply Eq.~\eqref{eq:profile-chain} to both terms. In the connected part, differentiate the product of one-point averages and the two-point average. We obtain
\[
\begin{aligned}
\partial_{t_3}\langle\mathcal V_1\mathcal V_2\rangle_c
&=
\langle\mathcal V_{13}\mathcal V_2\rangle_c+
\langle\mathcal V_1\mathcal V_{23}\rangle_c+
\langle\mathcal V_1\mathcal V_2\mathcal V_3\rangle_c,\\
\partial_{t_3}\langle\mathcal V_{12}\rangle
&=\langle\mathcal V_{123}\rangle+
\langle\mathcal V_{12}\mathcal V_3\rangle_c .
\end{aligned}
\]
For the first line, set $A=\mathcal V_1$, $B=\mathcal V_2$ and $D=\mathcal V_3$ temporarily. The terms from the change in the statistical weight add up to
\[
\begin{aligned}
\langle ABD\rangle_c={}&\langle ABD\rangle
-\langle AB\rangle\langle D\rangle
-\langle AD\rangle\langle B\rangle
-\langle BD\rangle\langle A\rangle\\
&+2\langle A\rangle\langle B\rangle\langle D\rangle .
\end{aligned}
\]
The factor of two comes from differentiating the two denominators in the product of one-point averages. This calculation also shows why the change in an insertion, such as $\mathcal V_{13}$, must be retained even after the products of averages are removed.

\subsection{Mixed Derivative from Two Adjustable Heights}

\noindent
The two disks of Fig.~\ref{fig:disk-shapes} let us measure a fourth derivative using only two adjustable heights. Let $f$ and $g$ be real two-component profiles supported in the first and second disks, respectively. For real amplitudes $s,t$ close to zero, form the change caused by putting the two bends together after subtracting their individual effects,
\begin{align}
H_{f,g}(s,t)
&=W[sf+tg]-W[sf]-W[tg]+W[0]\nonumber\\
&=\ln\!\left(\frac{Z[sf+tg]Z[0]}{Z[sf]Z[tg]}\right).
\label{eq:two-control-subtraction}
\end{align}
Choose the logarithm continuously from $H_{f,g}(0,0)=0$. In the first disk, $tg$ vanishes, so $sf+tg$ agrees with $sf$ to every derivative order. In the second disk, the roles are reversed—consequently, any local term in $W$ cancels point by point. A correlation linking the two disks can survive this subtraction.
\\

\noindent
When the shape enters an intrinsic theory only through the metric and the normal connection, reversing both heights in either disk leaves the sources unchanged. For the metric, this follows from its quadratic dependence on the slopes. For the normal frame $N$ of Eq.~\eqref{eq:canonical-frames}, reversing the slope matrix $V$ gives $N(-V)=P N(V)$, where $P=\operatorname{diag}(-1,-1,1,1)$ is constant. Since $P^{\mathsf T}P=\mathbf1$, we have $N(-V)^{\mathsf T}dN(-V)=N(V)^{\mathsf T}dN(V)$. Since both profiles vanish near the disk boundaries, we can reverse the heights independently in each disk. Thus, $H_{f,g}$ is even in each of $s$ and $t$ and vanishes by construction when either argument is zero.
\\

\noindent
For a twice continuously differentiable even function $h$ with $h(0)=0$, integrating $h''$ twice gives $h(s)=s^2\int_0^1(1-u)h''(us)\,du$. Applying this identity to each amplitude gives
\[
H_{f,g}(s,t)=s^2t^2\int_0^1du\int_0^1dw\,
(1-u)(1-w)\,H^{(2,2)}_{f,g}(us,wt),
\]
where $H^{(2,2)}$ denotes two derivatives in each argument taken before substitution. If this mixed derivative is continuous near the origin, each weight integrates to $1/2$, and we obtain
\begin{equation}
4\lim_{\substack{(s,t)\to(0,0)\\st\ne0}}
\frac{H_{f,g}(s,t)}{s^2t^2}
= H^{(2,2)}_{f,g}(0,0)=\mathcal G_4[f,f,g,g].
\label{eq:two-control-derivative}
\end{equation}
The brackets mean that we integrate the kernel against the four indicated profiles in order. The factor four is $2!\,2!$ because there are two derivatives with respect to each height control. This argument uses only derivatives near zero, even when the full power series for the partition function is unavailable.
\\

\noindent
Reversing just the second height in the second disk has a different effect. Set $g^\sharp=(g^1,-g^2)$. This reflection preserves the metric and reverses the sign of the normal connection in that disk. To compare with Eq.~\eqref{eq:intro-ratio}, take $v_+=sf+tg$, $v_-=sf+tg^\sharp$, $w_+=tg$ and $w_-=tg^\sharp$. The common single-bend terms cancel, giving
\[
\ln\mathscr R_{12}=H_{f,g}(s,t)-H_{f,g^\sharp}(s,t).
\]
Thus, a signal that changes sign under the reflection is doubled. For the intrinsic theories of Sec.~\ref{sec:intrinsic-main}, a correlation of the two normal currents has precisely this property. For a defect with a linear displacement coupling, $H_{f,g}$ can already contain a term proportional to $st$. In that case, the mixed derivative is still defined. However, the simple division in Eq.~\eqref{eq:two-control-derivative} need not isolate it.

\subsection{Oriented Planes and Anomaly Descent}
\label{app:oriented-planes-and-anomaly-descent}

\noindent
How can a bend relate the tangent and normal frames if we can rotate the axes of each independently? The freedom to choose axes applies within each plane. The bend fixes both planes at once. At each point, the normal plane is the orthogonal complement of the tangent plane. Hence, a single oriented area element in four dimensions describes both. Choose an oriented orthonormal tangent basis $t_1,t_2$ and form its unit bivector $p=t_1\wedge t_2$, the oriented area spanned by those vectors. The Euclidean Hodge star $\star$ exchanges an oriented tangent area element with its normal area element. On the basis of oriented areas $e_\mu\wedge e_\nu$ in a positive orthonormal basis of $\mathbb R^4$, its action is
\[
\star(e_\mu\wedge e_\nu)
=\frac12\sum_{\rho,\sigma=1}^4
\epsilon_{\mu\nu\rho\sigma}\,e_\rho\wedge e_\sigma ,
\qquad 1\leq\mu<\nu\leq4 .
\]
The symbol $\epsilon$ equals $+1$ on $1234$, changes sign under any exchange and vanishes on repeated indices. The factor $1/2$ removes the double count of each complementary pair. The six independent areas form three complementary pairs, and $\star^2=1$ on them. Each pair thus gives one eigenvector of eigenvalue $+1$ (self-dual) and one of eigenvalue $-1$ (anti-self-dual). Since $p$ describes a plane, $p\wedge p=0$. Equivalently, $p$ and $\star p$ are orthogonal. They have equal unit length because the Hodge star preserves lengths. Thus, $(p+\star p)/\sqrt{2}$ and $(p-\star p)/\sqrt{2}$ are unit vectors in the three-dimensional spaces of self-dual and anti-self-dual bivectors. Each unit vector picks out a point on a two-sphere.
\\

\noindent
To establish the converse, we must check that an arbitrary pair of points on the two spheres yields a single oriented plane. A general bivector in four dimensions can contain area elements in two mutually perpendicular planes. Take arbitrary unit vectors $g_\pm$ in the two eigenspaces. Their combination $p=(g_++g_-)/\sqrt{2}$ has norm one and satisfies $p\cdot\star p=(|g_+|^2-|g_-|^2)/2=0$. In an orthonormal basis, a real antisymmetric matrix has two planar blocks, so the corresponding bivector has the form $u\,e_1\wedge e_2+w\,e_3\wedge e_4$ for real $u,w$. Its wedge square is $2uw$ times the volume form. The coefficient of the volume form in this square is the inner product of the bivector with its Hodge dual. Hence, $p\cdot\star p=0$ forces one of $u,w$ to vanish, leaving a single oriented plane. Thus, the space of oriented planes is a product of two unit spheres. Let $u_+$ and $u_-$ be the area classes of these spheres, each normalized to integral one and pulled back to the product.
\\

\noindent
Two closed two-forms define the same area class if their difference is the derivative of a one-form. By Stokes' theorem, this change does not affect its integral over a closed surface. To fix the signs and the factor of two, complete $t_1,t_2$ to a positive orthonormal basis $t_1,t_2,m_1,m_2$ of the ambient space. The complex bivectors $(t_1+\ii t_2)\wedge(m_1\pm\ii m_2)$ have Hodge eigenvalues $+1$ and $-1$, respectively. For example, $\star(t_1\wedge m_1)=-t_2\wedge m_2$ in the chosen ambient orientation. The ordered real and imaginary parts span and orient the tangent plane of each bivector sphere.
\\

\noindent
To track the two independent frame rotations, choose angles $\gamma_T,\gamma_N$ so that $t_1+\ii t_2$ and $m_1+\ii m_2$ acquire phases $\exp(\ii\gamma_T)$ and $\exp(\ii\gamma_N)$. The two bivectors then acquire phases $\exp[\ii(\gamma_T\pm\gamma_N)]$. Thus, the pulled-back sphere tangent bundles have Euler classes $e_T\pm e_N$, where $e_T$ and $e_N$ are the Euler classes of the universal plane and its orthogonal complement. The unit sphere has Euler number two, so $e_T\pm e_N=2u_\pm$, giving $e_T=u_++u_-$ and $e_N=u_+-u_-$ in these orientations~\cite{PengTang2010}. Each $u_\pm^2$ vanishes because its sphere is two-dimensional. Substitution into the frame polynomial gives
\begin{equation}
b_T e_T^2+b_N e_N^2=2(b_T-b_N)u_+u_- .
\label{eq:grassmann-relative}
\end{equation}
This equality holds on the four-dimensional space of oriented planes, where the product of the two area classes is nonzero. A bend assigns to each point of the sheet a point in this space. Eq.~\eqref{eq:grassmann-relative} explains why shifting $b_T$ and $b_N$ by the same amount leaves this class unchanged. To find the sign and size of the measured phase, we still need the rotation angles for the chosen frames.
\\

\noindent
Here, $d$ is the exterior derivative, $\lambda_T$ and $\lambda_N$ are real infinitesimal frame angles, and products of differential forms are wedge products. For example, let $I_{4,N}=b_N(F_N/2\pi)^2$ be the normal four-form anomaly polynomial. Its three-form potential is denoted by $I_{3,N}^{(0)}$, and $I_{2,N}^{(1)}$ denotes the two-form linear in the infinitesimal rotation angle. The subscripts give the form degrees. Their descent chain is
\begin{align}
I_{4,N}&=d I_{3,N}^{(0)},
& I_{3,N}^{(0)}&=\frac{b_N}{4\pi^2}\Omega_N\wedge F_N,
\nonumber\\
\delta I_{3,N}^{(0)}&=d I_{2,N}^{(1)},
& I_{2,N}^{(1)}&=\frac{b_N}{4\pi^2}\lambda_NF_N.
\label{eq:descent-chain-main}
\end{align}
Indeed, $d(\Omega_N\wedge F_N)=F_N\wedge F_N$ since $dF_N=0$. Varying just the connection gives $d\lambda_N\wedge F_N=d(\lambda_NF_N)$. The four-form lives on an auxiliary space of sufficient dimension. On the physical surface, we integrate only the resulting two-form. Multiplying $\int_\Sigma I_{2,N}^{(1)}$ by $2\pi\ii$ gives Eq.~\eqref{eq:descent-convention}. A local redistribution of the consistent anomaly gives an equivalent description in which the gravitational anomaly appears under tangent diffeomorphisms. To keep a single convention throughout the calculation, we use the description in terms of tangent-frame rotations.
\\

\noindent
The relative sign of the normal and gravitational coefficients follows from the chiral index polynomial in the same descent convention. For a complex left-moving fermion of normal weight $q_N$, meaning normal-frame charge $q_N$, the degree-four part is
\begin{equation}
\left[\widehat A(T\Sigma)\exp\!\big(q_N e(N\Sigma)\big)\right]_4
=\frac{q_N^2}{2}e(N\Sigma)^2-\frac1{24}p_1(T\Sigma).
\label{eq:chiral-index-sign-main}
\end{equation}
To see the coefficients, let $x_T=F_T/(2\pi)$ be the formal curvature variable. The index counts the difference of the numbers of chiral zero modes. Its gravitational factor for a single oriented two-plane is
\[
\widehat A=\frac{x_T/2}{\sinh(x_T/2)}
=1-\frac{x_T^2}{24}+O(x_T^4),\qquad
\sinh u=\frac{\exp u-\exp(-u)}2 .
\]
The ratio at $x_T=0$ is defined by continuity. In the charge factor $\exp(q_N e_N)$, the quadratic term is $q_N^2e_N^2/2$. Both $x_T$ and $e_N$ have degree two, and the gravitational factor has no linear term. Thus, only these two quadratic terms contribute. Here, $[\,\cdot\,]_4$ selects the four-form component, $\widehat A=1-p_1/24+\cdots$ is the characteristic form entering the chiral Dirac index, and $p_1(T\Sigma)=e(T\Sigma)^2$ for an oriented rank-two tangent bundle. A right-moving fermion contributes the negative polynomial, so the gravitational coefficient is $b_T=-(c_L-c_R)/24=-\kappa/24$ when the defect has an intrinsic chiral stress tensor. For a defect coupled to a bulk, $\kappa$ denotes its gravitational anomaly in this same normalization. This definition also applies when the defect has no independent pair of central charges.

\subsection{Transport of Additional Sources}
\label{app:transport-of-additional-sources}

\noindent
To illustrate the second term of Eq.~\eqref{eq:relative-source-chain-rule}, suppose a smooth scalar field $\Phi$ in the surrounding space sets the surface source $J(x)=\Phi(X(x))$. A scalar assigns a number to each point, so transporting $J$ with the surface's material points leaves its value at each point fixed. If we hold the ambient field fixed instead, a point displaced by $\delta X$ samples a different value,
\[
\Delta_K J(x)=\sum_{\mu=1}^4
\delta_K X^\mu(x)\,\partial_\mu\Phi(X(x)).
\]
Here, $\partial_\mu$ differentiates with respect to the ambient coordinate $X^\mu$. A constant field gives no change. A nonzero gradient can produce a response even where the field itself vanishes. For example, take $\Phi(X)=g X^3$ with constant gradient $g$. At a point of the plane, a rotation with the single nonzero component $K_{11}$ moves the point by $\delta_K X^3=K_{11}x^1$. The unperturbed source is zero on the plane, yet $\Delta_K J=g K_{11}x^1$. This example distinguishes the two ways of transporting the source before any symmetry projection. A prescribed gradient singles out a direction and need not respect the symmetries of the planar state assumed in the rotation test.
\\

\noindent
To isolate the cubic order for one source, multiply the profile $v$ by a dimensionless number $u$. Write $R_j(x)$ and $S_j(x)$ for the coefficients of $u^j$ in the response density $\delta W/\delta J(x)$ and in $\Delta_KJ(x)$, respectively, at the profile $uv$. For each $j=0,1,2,3$, the coefficient is the $j$th derivative at zero divided by $j!$. The cubic term in their integrated product is
\[
\int_\Sigma d^2x\,
\big(R_0 S_3+R_1 S_2+R_2 S_1+R_3 S_0\big).
\]
The density includes the area factor in these fixed surface coordinates. For example, even when $S_0=0$, a change $S_1$ linear in the bend can couple to the quadratic response $R_2$. If each source is transported with the graph, all four $S_j$ vanish. Otherwise, one must project the displayed sum before concluding the odd response.

\subsection{Curvature and Cancellation at Finite Slope}
\label{app:curvature-and-cancellation-at-finite-slope}

\noindent
The normal curvature in Eq.~\eqref{eq:normal-graph} follows directly from the two height functions. At a point, let $H_i$ be the Hessian of $v^i$, the symmetric matrix with entries $(H_i)_{ab}=\partial_a\partial_bv^i$ for $i,a,b=1,2$. In Eq.~\eqref{eq:normal-graph}, substitute $dV_{ai}=\sum_{b=1}^2(H_i)_{ab}\,dx^b$. Antisymmetry of the two differentials gives
\[
\begin{aligned}
\frac{F_N^{(2)}}{dx^1\wedge dx^2}
&=\sum_{a=1}^2
\big[(H_1)_{a1}(H_2)_{a2}-(H_1)_{a2}(H_2)_{a1}\big]
=(H_1H_2-H_2H_1)_{12},\\
\frac{F_T^{(2)}}{dx^1\wedge dx^2}
&=\sum_{i=1}^2
\big[(H_i)_{11}(H_i)_{22}-(H_i)_{12}^2\big]
=\det H_1+\det H_2 .
\end{aligned}
\]
The quotients denote the coefficients of the oriented area form. The difference $H_1H_2-H_2H_1$ is the commutator of the two matrices. In axes that diagonalize $H_1$ with eigenvalues $h_1,h_2$, its $12$ entry is $(h_1-h_2)(H_2)_{12}$. Thus, the quadratic normal curvature vanishes if the two bends share principal directions, the axes in which both Hessians are diagonal. It also vanishes if the first bend has equal curvatures along all directions.
\\

\noindent
Conversely, take $v^1=c(x^1)^2/2$ and $v^2=c(x^1+x^2)^2/4$ on the same patch. Both bends have only one direction of nonzero curvature. The two directions make an angle of $\pi/4$, and
\[
H_1=c\begin{pmatrix}1&0\\0&0\end{pmatrix},\qquad
H_2=\frac c2\begin{pmatrix}1&1\\1&1\end{pmatrix}.
\]
Both determinants vanish, while $(H_1H_2-H_2H_1)_{12}=c^2/2$. This patch has $F_T^{(2)}=0$ and $F_N^{(2)}\ne0$ for $c\ne0$. The opposite signs in the integrated tilt response below therefore cannot follow from a pointwise equality of the two curvatures.
\\

\noindent
A common shift of $b_T$ and $b_N$ cancels in the integrated cubic variation for every compactly supported planar bend. To see the cancellation before choosing a bend, temporarily regard the four entries $V_{ai}$ as independent coordinates on $\mathbb R^4$. Write $\mathbf d$ for the exterior derivative on this space and define
\[
\widehat F_T=\sum_{i=1}^2\mathbf dV_{1i}\wedge\mathbf dV_{2i},
\qquad
\widehat F_N=\sum_{a=1}^2\mathbf dV_{a1}\wedge\mathbf dV_{a2}.
\]
Substitution of $V_{ai}(x)=\partial_a v^i(x)$ pulls these forms back to the quadratic curvatures in Eqs.~\eqref{eq:normal-graph} and \eqref{eq:compensators}. Denote the linear parts of the angles in Eq.~\eqref{eq:compensators} by $\widehat\lambda_T$ and $\widehat\lambda_N$. Inserting the constant vector $\mathcal K=\sum_{a,i=1}^2 K_{ai}\partial/\partial V_{ai}$ into the first slot of $\widehat F_X$ gives $\iota_{\mathcal K}\widehat F_X=2\mathbf d\widehat\lambda_X$ for $X=T,N$. For instance, the insertion into $\mathbf dV_{11}\wedge\mathbf dV_{12}$ yields $K_{11}\mathbf dV_{12}-K_{12}\mathbf dV_{11}$. Define the volume form on this slope space by
\[
\nu_V=\mathbf dV_{11}\wedge\mathbf dV_{12}\wedge
\mathbf dV_{21}\wedge\mathbf dV_{22}.
\]
Each square has two equal cross terms, since exchanging two two-forms costs four transpositions. The normal product is already in the order of $\nu_V$, while the tangent product exchanges the middle two differentials. Consequently,
\[
\widehat F_N\wedge\widehat F_N=2\nu_V,\qquad
\widehat F_T\wedge\widehat F_T=-2\nu_V .
\]
Insertion into $\widehat F_X\wedge\widehat F_X$ gives $2(\iota_{\mathcal K}\widehat F_X)\wedge\widehat F_X$. Thus, the two-form $\omega_K=\widehat\lambda_T\widehat F_T+\widehat\lambda_N\widehat F_N$ obeys
\[
\mathbf d\omega_K=\tfrac14\iota_{\mathcal K}
\big(\widehat F_T\wedge\widehat F_T+\widehat F_N\wedge\widehat F_N\big)=0.
\]
Under $V\mapsto sV$ with $s>0$, the pullback of $\omega_K$ scales as $s^3$, with one factor from the angle and two from the differentials. The derivative of the pulled-back form at $s=1$ is called the Lie derivative along the radial vector $\mathcal E=\sum_{a,i=1}^2 V_{ai}\partial/\partial V_{ai}$. It differentiates both the coefficients and the basis differentials. Cartan's formula expresses these two effects as
\[
3\omega_K
=\mathbf d(\iota_{\mathcal E}\omega_K)
+\iota_{\mathcal E}(\mathbf d\omega_K)
=\mathbf d(\iota_{\mathcal E}\omega_K) .
\]
To see the origin of the factor three, let $u,v,w$ denote three scalar slope coordinates in this calculation and take $\beta=u\,\mathbf dv\wedge\mathbf dw$. Inserting $\mathcal E$ replaces a differential by its coordinate, with a minus sign for each slot passed. We obtain
\[
\begin{aligned}
\iota_{\mathcal E}\beta
&=uv\,\mathbf dw-uw\,\mathbf dv,\\
\mathbf d(\iota_{\mathcal E}\beta)
&=2\beta+v\,\mathbf du\wedge\mathbf dw-w\,\mathbf du\wedge\mathbf dv,\\
\iota_{\mathcal E}(\mathbf d\beta)
&=\beta-v\,\mathbf du\wedge\mathbf dw+w\,\mathbf du\wedge\mathbf dv .
\end{aligned}
\]
The last two lines add to $3\beta$. A single monomial can have $\mathbf d\beta\ne0$. The cancellation between the two frame contributions gives $\mathbf d\omega_K=0$ and makes $\tfrac13\iota_{\mathcal E}\omega_K$ a primitive of $\omega_K$.
\\

\noindent
Pulling the primitive back to the plane means setting $V_{ai}=\partial_a v^i$ and replacing $\mathbf d V_{ai}$ by $d(\partial_a v^i)$ for $a,i=1,2$. Outside the bend, this one-form vanishes. By Stokes' theorem, the integral of its derivative over any disk enclosing the bend is zero. At cubic order, the integrals of $\lambda_T F_T$ and $\lambda_N F_N$ therefore have equal magnitude and opposite sign. Multiplying the two by $b_T$ and $b_N$, respectively, leaves the factor $b_N-b_T$ multiplying the normal contribution. An additional transforming source would have its own Ward variation.
\\

\noindent
For a compactly supported graph, a common shift of the frame coefficients drops out of the infinitesimal rigid-rotation response even at finite slope. Write $g_\pm=(p\pm\star p)/\sqrt{2}$ for the two unit bivectors associated with its oriented tangent plane and $g_{\pm,0}$ for their values on the undeformed plane with bivector $p_0$. Before normalization, the tangent area $\partial_1 X\wedge\partial_2 X$ has component one along $p_0$ and norm $\sqrt{\det(\mathbf1+VV^{\mathsf T})}$. Projecting the unit area back to the reference plane therefore gives
\[
g_+\cdot g_{+,0}+g_-\cdot g_{-,0}=2p\cdot p_0
=\frac{2}{\sqrt{\det(\mathbf1+VV^{\mathsf T})}}>0.
\]
Each dot product is at most one. If either vector reached its antipode, its dot product would equal $-1$ and the sum could not be positive. Set $F_\pm=F_T\pm F_N$ and $\lambda_\pm=\lambda_T\pm\lambda_N$. The canonical graph frame in Eq.~\eqref{eq:canonical-frames} induces the shortest rotation from $g_{\pm,0}$ to $g_\pm$ on each sphere.
\\

\noindent
To see which rotations the graph frame selects, choose axes along the two principal slopes. Let $U(V)$ be the orthogonal matrix whose first two columns are $E(V)$ and whose last two are $N(V)$. Independent oriented rotations of the two reference planes diagonalize the real slope matrix to $\operatorname{diag}(s_1,s_2)$ with signed singular values $s_1,s_2$. Here, $s_j^2$ for $j=1,2$ are the eigenvalues of $V^{\mathsf T}V$. Allowing signs on the diagonal keeps both changes of basis orientation-preserving. In those bases, $U(V)$ rotates the first tangent axis into the first normal axis through $\theta_1=\arctan s_1$ and rotates the second tangent axis into the second normal axis through $\theta_2=\arctan s_2$. Indeed, a normalized column in plane $j$ has components $(1,s_j)/\sqrt{1+s_j^2}=(\cos\theta_j,\sin\theta_j)$, with $\arctan$ the inverse of the tangent on $(-\pi/2,\pi/2)$. Write $e_{\mu\nu}=e_\mu\wedge e_\nu$ for $1\leq\mu<\nu\leq4$, with tangent axes $e_1,e_2$ and normal axes $e_3,e_4$. In these coordinates,
\[
\begin{aligned}
p&=(\cos\theta_1\, e_1+\sin\theta_1\,e_3)
\wedge(\cos\theta_2\,e_2+\sin\theta_2\,e_4),\\
p\cdot p_0&=\cos\theta_1\cos\theta_2,\qquad
p\cdot\star p_0=\sin\theta_1\sin\theta_2,\\
g_\pm\cdot g_{\pm,0}
&=p\cdot p_0\pm p\cdot\star p_0=\cos(\theta_1\mp\theta_2).
\end{aligned}
\]
Each of the rotations leaves $e_{13}$ and $e_{24}$ fixed. Thus, the unit vectors $(e_{13}\mp e_{24})/\sqrt2$ are fixed axes in the two respective eigenspaces of $\star$. They are perpendicular to $g_{\pm,0}=(e_{12}\pm e_{34})/\sqrt2$. Consequently, $g_{\pm,0}$ moves along a great circle, the intersection of its sphere with a plane through the center. Since $|\theta_1\mp\theta_2|<\pi$, the arc has length less than half the circumference and is the unique shortest one.
\\

\noindent
We can now read off the connection on each sphere. A rotation of the tangent and normal frames by angles $\gamma_T,\gamma_N$ acts on the oriented two-planes perpendicular to $g_\pm$ by $\gamma_T\pm\gamma_N$ in the chosen orientations. Therefore, their induced connection and compensating angle are $\Omega_T\pm\Omega_N$ and $\lambda_T\pm\lambda_N$, respectively, with each determined by the corresponding sphere frame.
\\

\noindent
Thus, $F_\pm$ is the pullback of the curvature on its own sphere and $\lambda_\pm$ is a function on that same sphere for a fixed infinitesimal ambient rotation. The common-shift density becomes
\begin{equation}
\lambda_T F_T+\lambda_N F_N
=\tfrac12(\lambda_+F_++\lambda_-F_-).
\label{eq:common-shift-finite-slope}
\end{equation}
Each summand is the pullback of a two-form on a sphere with one point removed. Every such two-form is closed by dimension and exact because this chart is contractible. Concretely, projecting from the omitted point identifies the chart with a plane, where all points can be continuously moved to the origin. In those coordinates $(u,w)$, the form $h(u,w)\,du\wedge dw$ has the explicit primitive $\big(\int_0^u h(s,w)\,ds\big)dw$. The map $g_\pm$ is constant outside the bend, so its pulled-back primitive has zero boundary integral. In the relative term, the factors in $\lambda_+F_-$ and $\lambda_-F_+$ come from different spheres, so the same exactness argument no longer applies. This explains the cancellation of the common shift for the two frame descents throughout the graph chart.

\subsection{Momentum Dependence of Three Waves}

\noindent
For a tilt into normal direction 1, so $K_{a2}=0$, the contribution proportional to $b_N$, denoted by $\delta_KW_N$, becomes
\begin{equation}
\left.\delta_KW_N\right|_{v^3}
=\frac{\ii b_N}{4\pi}
\int_{\mathbb R^2}\left(\sum_{a=1}^{2} K_{a1}\partial_av^2\right)\sum_{b=1}^{2}
d(\partial_bv^1)\wedge d(\partial_bv^2).
\label{eq:normal-cubic-main}
\end{equation}
For two defects $A$ and $B$ of equal $\kappa$, let $\Delta W=W_B-W_A$ and $\Delta b_N=b_{N,B}-b_{N,A}$. The tangent frame descents cancel in $\Delta W$, and a rigid rotation has zero Weyl factor. Writing $\mathsf n=F_N/(2\pi)$, the normal Euler form, gives the difference of the frame polynomials and the associated variation,
\begin{equation}
\Delta I_4=\Delta b_N\,\mathsf n^2,
\qquad
(\delta_K\Delta W)_{\mathrm{geom}}
=\frac{\ii\,\Delta b_N}{2\pi}\int_\Sigma\lambda_N F_N.
\label{eq:geom-mixed-cubic}
\end{equation}
Its cubic term is Eq.~\eqref{eq:normal-cubic-main} with $b_N$ replaced by $\Delta b_N$. At $\kappa=0$, we can use a trivial reference with $b_N=0$. This comparison also applies to the families of fixed gravitational anomaly considered below.
\\

\noindent
To describe a bend by its wavelengths, we use the Fourier transform. For a smooth scalar profile $f$ of compact support in the plane, the transform and its inverse in our convention read
\[
\widetilde f(p)=\int_{\mathbb R^2}d^2x\,\exp(-\ii p\cdot x)f(x),
\qquad
f(x)=\int_{\mathbb R^2}\frac{d^2p}{(2\pi)^2}
\exp(\ii p\cdot x)\widetilde f(p) .
\]
A plane wave converts a derivative $\partial_a$ into multiplication by $\ii p_a$. Integrating a product of three waves then enforces zero total momentum. Indeed, with wave vector $P\in\mathbb R^2$, the inverse transform of a constant gives $\int_{\mathbb R^2}d^2x\,\exp(\ii P\cdot x)=(2\pi)^2\delta^{(2)}(P)$. This identity holds after pairing with a smooth test function. It allows one to extract a coefficient for extended waves even though a single plane wave has infinite support.
\\

\noindent
To isolate a definite number, choose momenta $p,r,t\in\mathbb R^2$ and three independent amplitudes $\varepsilon_1,\varepsilon_2,\varepsilon_3$. The profiles are
\begin{equation}
v^1=\varepsilon_1\exp(\ii p\cdot x),\qquad
v^2=\varepsilon_2\exp(\ii r\cdot x)
+\varepsilon_3\exp(\ii t\cdot x),\qquad p+r+t=0.
\end{equation}
Polarization means recovering a multilinear response from the coefficient of a product of independent amplitudes in a superposition. Here, we extend the real response by linearity to complex waves, each of which is a cosine plus $\ii$ times a sine. For instance, the six assignments of the three distinct waves to the three $v$ slots in Eq.~\eqref{eq:planar-cubic-ward} cancel $3!$ exactly. Differentiate once with respect to each amplitude $\varepsilon_I$, $I=1,2,3$, and remove the momentum-conserving factor $(2\pi)^2\delta^{(2)}(p+r+t)$. Here, the delta distribution acts on the total momentum in the same way that the delta distribution in Eq.~\eqref{eq:area-contact-generic} acts on a position difference. Define the scalar and oriented cross products by
\[
p\cdot t=\sum_{a=1}^2p_at_a,\qquad p\times t=p_1t_2-p_2t_1.
\]
The normal symbol is then
\begin{equation}
-\frac{b_N}{4\pi}\sum_{a=1}^{2}K_{a1}\mathcal T_a,
\qquad
\mathcal T_a=r_a(p\cdot t)(p\times t)
+t_a(p\cdot r)(p\times r).
\label{eq:normal-symbol}
\end{equation}
Here, $a=1,2$. For example, $d(\partial_b\exp(\ii p\cdot x))=-p_b\sum_{c=1}^2p_c\,dx^c\exp(\ii p\cdot x)$, so the two-form in Eq.~\eqref{eq:normal-cubic-main} contributes $(p\cdot t)(p\times t)dx^1\wedge dx^2$. The derivative in the compensator contributes $\ii r_a$. Together with the prefactor $\ii$, it gives the displayed minus sign. The second term exchanges the roles of the two $v^2$ waves. For the tangent contribution, the $v^1$ wave occupies $\lambda_T$, while the two $v^2$ waves occupy $F_T$. To see the second factor of the oriented area explicitly, let $e_r(x)=\exp(\ii r\cdot x)$ and define $e_t$ in the same way. The first ordering of the waves in the curvature gives
\[
d(\partial_1 e_r)\wedge d(\partial_2 e_t)
=r_1t_2(r\times t)e_{r+t}\,dx^1\wedge dx^2 .
\]
Exchanging the waves gives $t_1r_2(t\times r)$ in place of $r_1t_2(r\times t)$. Adding the two coefficients gives $(r_1t_2-t_1r_2)(r\times t)=(r\times t)^2$. The remaining wave $e_p$ cancels $e_{r+t}$ because $p+r+t=0$. Thus, Eq.~\eqref{eq:compensators} yields
\begin{equation}
-\frac{b_T}{4\pi}
(K_{11}p_2-K_{21}p_1)(r\times t)^2.
\label{eq:tangent-symbol}
\end{equation}
Momentum conservation gives a compact expression before choosing any momenta. Put $Jp=(-p_2,p_1)$ and substitute $p=-r-t$ in Eq.~\eqref{eq:normal-symbol}. Since $p\times t=-r\times t$ and $p\times r=r\times t$, one factor of $r\times t$ comes out of both terms. The remaining vector is
\[
\begin{aligned}
t(p\cdot r)-r(p\cdot t)
&=\begin{pmatrix}
(t_1r_2-r_1t_2)p_2\\
(t_2r_1-r_2t_1)p_1
\end{pmatrix}
=(r\times t)Jp .
\end{aligned}
\]
In the first component, the two terms proportional to $p_1$ cancel. In the second, the two proportional to $p_2$ cancel. Thus, $\mathcal T=(r\times t)^2Jp$. The factor $K_{11}p_2-K_{21}p_1$ in Eq.~\eqref{eq:tangent-symbol} equals $-(K_{11},K_{21})\cdot Jp$. Thus, for arbitrary three-wave momenta in this frame representative, the two terms sum to
\[
-\frac{b_N-b_T}{4\pi}(r\times t)^2\,(K_{11},K_{21})\cdot Jp .
\]
Collinear momenta yield zero, as does a tilt with $(K_{11},K_{21})$ parallel to $p$. Choose $p=(1,0)$, $r=(0,1)$, and $t=(-1,-1)$ in a common inverse-length unit. Then, $\mathcal T=(0,1)$, whereas the polynomial multiplying $-b_T/(4\pi)$ in Eq.~\eqref{eq:tangent-symbol} has coefficient vector $(0,-1)$ with respect to $(K_{11},K_{21})$. The tangent-parity-odd response for $K_{11}=1$ minus that for $K_{21}=1$ is therefore
\begin{equation}
\mathcal P=\frac{b_N-b_T}{4\pi}.
\label{eq:projector-main}
\end{equation}
At fixed $\kappa$, the difference of the two tests is $\Delta\mathcal P=\Delta b_N/(4\pi)$. For the three axial Dirac pairs of twists $(t_0,t_0,-2t_0)$ with $0<|t_0|<1/4$, the normal coefficient relative to the trivial reference is $-2t_0^3$, so $\Delta\mathcal P=-t_0^3/(2\pi)$. For the single Weyl fermion on the smooth branch, $b_N-b_T=\alpha^3/6$ gives $|\mathcal P|=|\alpha|^3/(24\pi)$. Both examples use the curved coupling derived in Sec.~\ref{sec:monodromy-main}.
\\

\noindent
For the real profiles of Eq.~\eqref{eq:real-tilt-extraction}, the mixed coefficient uses each real amplitude once and therefore carries no additional factorial. The reversed order of the two tilt directions in the real measurement follows from the sine wave. For $p=k(1,0)$, $r=k(0,1)$ and $t=-p-r$, denote the complex wave coefficient of the tilt in direction $a$ by $\mathcal T^{\rm wave}_a(p,r,t)$, including its anomaly prefactor. Of the eight terms in the product of the three trigonometric functions, only $(p,r,t)$ and $(-p,-r,-t)$ conserve momentum. Their respective weights are $1/(8\ii)$ and $-1/(8\ii)$. The coefficient is odd under simultaneous momentum reversal, so
\[
C_a=\frac{\mathcal T^{\rm wave}_a(p,r,t)
-\mathcal T^{\rm wave}_a(-p,-r,-t)}{8\ii}
=\frac{\mathcal T^{\rm wave}_a(p,r,t)}{4\ii}.
\]
The coefficient for the complex waves is real. Dividing by $4\ii$ makes the measured coefficient purely imaginary, with the imaginary part equal to minus one quarter of the original coefficient. This accounts for both the order of the tilts and the factor of four in Eq.~\eqref{eq:real-tilt-extraction}. As we show below, an allowed local counterterm shifts both tilt coefficients by the same amount. Their difference fixes the relative sign of the frame contributions. Agreement with this test alone does not establish completeness of the cubic Ward variation for arbitrary profiles. The sphere construction in Sec.~\ref{sec:sphere-main} independently fixes the normalization. If the frame descents exhaust the projected variation for both the planar and the spherical sources with the same coefficients, the two measurements obey $a_-=48\mathcal P$.

\subsection{Cancellation of Local Counterterms in Tilt Differences}
\label{subsec:tilt-counterterms}

\noindent
Adding a finite local counterterm to $W$ changes how we subtract short-distance contributions in the three-wave calculation of Sec.~\ref{sec:planar-waves}. Since the counterterm depends on the heights and their derivatives at a single point, its shape derivatives contribute only when the insertion points coincide. To see why the tilt difference survives, we need to know which shifts of the two tilt coefficients can come from a single local functional. Four shape derivatives on the plane select the quartic part in the heights. On the plane, Eq.~\eqref{eq:local-contact-dimension-main} allows six derivatives. Since each derivative acting on a plane wave supplies one momentum component, the quartic term gives a polynomial of degree six in the four momenta. Let $P(q,p,r,t)$ denote its $1122$ component, with $q,p$ the momenta of the two normal-1 sources and $r,t$ those of the two normal-2 sources. Translating the entire graph by a constant normal displacement inserts a leg with zero momentum, often called a soft leg. Invariance under this translation requires $P(0,p,r,-p-r)=0$ even for expressions that become invariant only after integration by parts. Normal $\mathrm{O}(2)$ invariance, meaning invariance under rotations and reflections of the normal plane, permutation symmetry of the four commuting (bosonic) shape sources, and tangent rotational invariance reduce the tangent-parity-odd polynomials to four basis elements $B_1,\ldots,B_4$. If we write $P=\sum_{j=1}^{4}c_jB_j$ with coefficients $c_j$, $j=1,2,3,4$, the soft constraint acts separately on their real and imaginary parts and gives
\begin{equation}
c_1+c_2-c_4=0,\qquad c_3+c_4=0.
\label{eq:counterterm-constraints-main}
\end{equation}
The component $1122$ suffices because its momentum permutations recover the coefficients of all three invariant contractions of the four normal indices $i,j,k,l\in\{1,2\}$. The contractions are
\[
\delta_{ij}\delta_{kl},\qquad
\delta_{ik}\delta_{jl},\qquad
\delta_{il}\delta_{jk}.
\]
To see that these exhaust the possibilities, reflect one normal axis. A component with an odd number of either index must vanish. Exchanging the two axes makes $1111$ and $2222$ equal and pairs every component with two indices of each kind with its complement. Denote the four remaining values, at fixed ordered momenta, by $A_{1111},A_{1122},A_{1212},A_{1221}$. Rotate the common direction of all four slots from $(1,0)$ to $(1,1)/\sqrt2$. Expanding the four slots of the invariant tensor gives
\[
A_{1111}=\tfrac14(2A_{1111}+2A_{1122}+2A_{1212}+2A_{1221}).
\]
Thus, $A_{1111}=A_{1122}+A_{1212}+A_{1221}$. Each of the three mixed components selects exactly one of the displayed contractions. Since exchanging two shape derivatives exchanges both their indices and their momenta, the last two mixed components follow from $P=A_{1122}$ by permuting momentum arguments. For example, interchanging the second and third slots gives $A_{1212}(q,p,r,t)=A_{1122}(q,r,p,t)=P(q,r,p,t)$. The exchanged momentum arguments keep each wave attached to its original normal direction.
\\

\noindent
To construct $P$, identify a planar momentum $k=(k_1,k_2)$ with the complex number $k_1+\ii k_2$, and define $S=q+p$, $U=q-p$, and $L=r-t$. The pair exchanges send $U$ or $L$ to its negative, while exchanging the two normal pairs sends $(S,U,L)$ to $(-S,L,U)$. A convenient real basis is
\begin{align}
B_1&=2\operatorname{Im}[(U^2|L|^2+L^2|U|^2)\bar S^2],\nonumber\\
B_2&=2|S|^2\operatorname{Im}[(U^2+L^2)\bar S^2],\nonumber\\
B_3&=2\operatorname{Im}[(U^2|U|^2+L^2|L|^2)\bar S^2],\nonumber\\
B_4&=2(|U|^2-|L|^2)\operatorname{Im}[U^2\bar L^2].
\label{eq:counterterm-basis-main}
\end{align}
Under a tangent rotation by $\theta$, every unbarred momentum acquires $\exp(\ii\theta)$ and every barred momentum acquires $\exp(-\ii\theta)$. A degree-six term can stay invariant only if it has three of each. Thus, one starts with $S^aU^bL^{3-a-b}$ with $a,b\in\mathbb Z_{\geq0}$ and $a+b\leq3$, and its conjugate with an independently chosen pair of exponents satisfying the same bounds. Terms with an odd total power of $U$ or $L$ drop out. When we multiply a cubic by its own conjugate, the product is real and contributes nothing to the imaginary part. The remaining terms pair a cubic in the unbarred variables with the conjugate of a different cubic of the same $U,L$ parities.
\\

\noindent
The cubics with even powers of both $U$ and $L$ are $S^3,SU^2,SL^2$ and give one odd combination after exchange. The class with both powers odd has the single element $SUL$. The three cubics $S^2U,U^3,UL^2$ contribute three imaginary bilinears, combined with their $U\leftrightarrow L$ images. For example, $U^3$ times the conjugate of $UL^2$ gives $|U|^2U^2\bar L^2$. Exchanging the two pairs adds $|L|^2L^2\bar U^2$, whose imaginary part carries the opposite sign. This gives $B_4$ up to the overall factor of two. The other two bilinears in this class give $B_1$ and $B_3$, and the even class gives $B_2$. To see why the even class supplies only one term, take the three possible off-diagonal products of $S^3,SU^2,SL^2$. The products involving $S^3$ are exchanged under $U\leftrightarrow L$ and must be added with equal coefficients. The third product is $|S|^2U^2\bar L^2$. Exchanging the pairs conjugates it, so its imaginary part drops out. The single cubic $SUL$ contributes only its real absolute square. This accounts for all four independent odd structures.
\\

\noindent
At $q=0$, put $A=|p|^2$, $Z_L=|L|^2$, and $g=2\operatorname{Im}(L^2\bar p^2)$. Since $S=p$ and $U=-p$ in this limit, every term proportional to $U^2\bar S^2=|p|^4$ has zero imaginary part. The terms containing $L^2\bar S^2$ yield $g/2$, while $\operatorname{Im}(U^2\bar L^2)=-g/2$. The four values are therefore $g(A,A,Z_L,Z_L-A)$, and
\[
P(0,p,r,-p-r)
=g\big[(c_1+c_2-c_4)A+(c_3+c_4)Z_L\big].
\]
For fixed $p\ne0$, the vector $L=2r+p$ ranges over the entire plane. Take $L$ at an angle $\pi/4$ to $p$ and vary its positive length. Then, $g\ne0$ and $Z_L$ varies independently of $A$. The two coefficients in brackets must vanish separately. This proves Eq.~\eqref{eq:counterterm-constraints-main} without dividing by $g$ on configurations where it vanishes.
\\

\noindent
The tilt inserts $x^a=-\ii\,\partial_{q_a}\exp(\ii q\cdot x)|_{q=0}$ on the soft leg, with $a=1,2$. To take this derivative, first integrate the hard momentum $t$ against a smooth test function $u(t)$ of compact support. Put $t_q=-q-p-r$ and $t_0=-p-r$. The momentum-conserving delta function fixes $t=t_q$. Write $P_0=P(0,p,r,t_0)$ and use the subscript $0$ to evaluate derivatives at these same arguments. The product rule gives
\[
\left.\partial_{q_a}\big[P(q,p,r,t_q)u(t_q)\big]\right|_{q=0}
=\big[(\partial_{q_a}-\partial_{t_a})P\big]_{0}u(t_0)
-P_0\,\partial_{t_a}u(t_0).
\]
The last term vanishes by the soft constraint. The surviving derivative runs along the momentum-conservation surface. Adding a multiple of any component of $q+p+r+t$ to $P$ therefore leaves the result unchanged.
\\

\noindent
Let $\mathbf B=(B_1,B_2,B_3,B_4)$, and denote this constrained derivative at $q=0$ by $\mathfrak d_a$. For $p=(1,0)$ and $r=(0,1)$, set $q=q_1+\ii q_2$. Eliminating $t$ gives $S=1+q$, $U=-1+q$, and $L=1+2\ii+q$. For example, the first expression in Eq.~\eqref{eq:counterterm-basis-main} has the expansion
\[
2\operatorname{Im}[(U^2|L|^2+L^2|U|^2)\bar S^2]
=8+8q_1-24q_2+O(|q|^2).
\]
The zero in the fourth column has a different origin. The two factors of $B_4/2$ change at first order, but their product does not. In fact,
\[
\begin{aligned}
|U|^2-|L|^2&=-4-4(q_1+q_2)+O(|q|^2),\\
\operatorname{Im}(U^2\bar L^2)&=-4+4(q_1+q_2)+O(|q|^2).
\end{aligned}
\]
Expanding all four basis polynomials in this way yields
\[
\mathfrak d_1\mathbf B=(8,40,136,0),\qquad
\mathfrak d_2\mathbf B=(-24,8,104,0).
\]
The difference $\mathfrak d_1\mathbf B-\mathfrak d_2\mathbf B$ is $(32,32,32,0)$, whose contraction with the coefficient vector is $32(c_1+c_2+c_3)$. Eq.~\eqref{eq:counterterm-constraints-main} implies $c_3=-c_1-c_2$ and $c_4=c_1+c_2$. Thus, both derivatives of $P$ equal $-128c_1-96c_2$. The constraints permit a common shift in the two tilt responses, which cancels in their difference in Eq.~\eqref{eq:projector-main}. A tangent pseudoscalar is invariant under proper rotations in the plane, and changes sign under a reflection. With only one momentum $p$, the only possible oriented product is $p\times p=0$. Hence, a quadratic kernel cannot be a tangent pseudoscalar, and a normal rotation by $\pi$ forbids an invariant cubic vertex. Therefore, the nonlinear part of the rotation supplies no lower-order local contribution in this channel.
\\

\noindent
It is useful to vary the wavelengths independently. This also explains why the unweighted tilt difference worked for the two equal wave numbers. Let $k>0$ have units of inverse length and let $\rho>0$ be the ratio of the second wave number to the first. Choose
\[
p=k(1,0),\qquad r=k(0,\rho),\qquad t=-p-r.
\]
For the derivative of a local polynomial, replace $t$ by $-q-p-r$ before differentiating. Put $q=k(x,y)$ with dimensionless $x,y$ and divide the three complex momenta $S,U,L$ by $k$. Denote the resulting variables by $s_0,u_0,l_0$. They are
\[
s_0=1+x+\ii y,\qquad u_0=-1+x+\ii y,\qquad
l_0=1+2\ii\rho+x+\ii y .
\]
At $x=y=0$, the terms needed for the constrained derivative follow from the next six expansions. In each line, $\simeq$ means that the omitted terms are of order $x^2+y^2$ as $(x,y)\to(0,0)$.
\[
\begin{aligned}
|s_0|^2&\simeq1+2x,&
|u_0|^2&\simeq1-2x,\\
|l_0|^2&\simeq1+4\rho^2+2x+4\rho y,&
\operatorname{Im}(u_0^2\bar s_0^2)&\simeq-4y,\\
\operatorname{Im}(l_0^2\bar s_0^2)&\simeq4\rho+12\rho x+8\rho^2 y,&
\operatorname{Im}(u_0^2\bar l_0^2)&\simeq-4\rho+4\rho x+4(2\rho^2-1)y .
\end{aligned}
\]
For example, $l_0\bar s_0\simeq 1+2x+2\rho y+2\ii\rho(1+x)$. Twice the product of its real and imaginary parts gives the first entry on the last line. Terms of total degree two and higher disappear upon taking the derivative at the origin.
\\

\noindent
Let $D_x$ and $D_y$ denote differentiation with respect to $x$ and $y$, respectively, followed by evaluation at $x=y=0$. Multiplication of the six factors above as in Eq.~\eqref{eq:counterterm-basis-main} gives
\[
\begin{array}{c|rr}
j & D_x(B_j/k^6)&D_y(B_j/k^6)\\ \hline
1&8\rho&-8(2\rho^2+1)\\
2&40\rho&8(2\rho^2-1)\\
3&8\rho(12\rho^2+5)&8(8\rho^4+6\rho^2-1)\\
4&32\rho(1-\rho^2)&64\rho^2(1-\rho^2)
\end{array}
\]
For instance, the second row follows by differentiating
$2(1+2x)[4\rho+12\rho x+(8\rho^2-4)y]$.
Substitute $c_3=-c_1-c_2$ and $c_4=c_1+c_2$. To obtain the coefficient of $c_1$, subtract the third row from the first and add the fourth. For $c_2$, start from the second row and make the same two operations. Regrouping the two columns gives
\[
(\mathfrak d_1P,\mathfrak d_2P)
=-32 k^5\rho\big[4\rho^2c_1+(4\rho^2-1)c_2\big](1,\rho).
\]
One factor of $k$ is lost because $\partial_{q_1}=k^{-1}\partial_x$ and $\partial_{q_2}=k^{-1}\partial_y$. Thus, the local contribution lies along $(1,\rho)$ for every allowed choice of coefficients. The combination $\mathfrak d_2P-\rho\mathfrak d_1P$ eliminates it.
\\

\noindent
For the frame contribution, the oriented area is $r\times t=\rho k^2$ and $Jp=k(0,1)$. In the real experiment, replace $\cos Y$ and $\cos(X+Y)$ by $\cos(\rho Y)$ and $\cos(X+\rho Y)$ in the second height of Sec.~\ref{sec:planar-waves}. Denote the resulting tilt coefficients by $C_a(\rho)$ for $a=1,2$. The period lengths are $2\pi/k$ and $2\pi/(\rho k)$. Averaging over this rectangle again selects the same two signs of the momentum triple, with weights $\pm1/(8\ii)$. In the complex wave coefficient, the frame contribution is $-(b_N-b_T)k^5\rho^2(0,1)/(4\pi)$. Multiplication by $1/(4\ii)$ gives the corresponding real-profile response. Combining this coefficient with the cancellation of the local polynomial proves Eq.~\eqref{eq:unequal-wave-tilts}. The argument requires the frame rotations to account for the projected variation up to the stated local terms.

\section{Sphere Weights, Contact Terms and Normalization}
\label{app:3}
\label{sec:sphere}

\noindent
Fixing three positions by a conformal transformation requires them to be distinct. Applied too early, this step would discard contributions from coincident pairs that the sphere measurement in Sec.~\ref{sec:sphere-main} must retain. We therefore construct the weight on the sphere, apply it to the full fourth derivative and reduce the result to the three measurements with smooth profiles in Sec.~\ref{sec:body-three-measurements-of-fourth-derivatives}. Only then do we change variables at distinct points to obtain the kernels used in Sec.~\ref{sec:fourpoint-main}. An absolutely convergent integral fixes the normalization in Sec.~\ref{sec:body-normalization-and-frame-contributions}. Independent calculations with the normal current and the tangent stress tensor give $1152\ii b_N$ and $-1152\ii b_T$, respectively, fixing the relative sign of the two frame contributions.

\subsection{Test Tensors before Conformal Reduction}

\noindent
To allow two independent directions of bending, we embed a unit two-sphere as an equator of a four-dimensional sphere, $S^2\subset S^4$. Here, $S^d=\{X\in\mathbb R^{d+1}:|X|=1\}$ for a positive integer $d$, and the last two Cartesian coordinates vanish on the equator. Let $g_{ab}$ be the round metric on the equator and $g^{ab}$ its inverse. We compare vectors at different points by parallel transport along a path on the surface. The corresponding covariant derivative $\nabla_a$, called the Levi--Civita derivative, preserves the metric and has zero torsion. In a coordinate basis, zero torsion means that the two lower indices of the connection coefficients are interchangeable.
\\

\noindent
On the equator, tangent indices $a,b,c,d$ and normal indices $i,j$ each range over $1,2$. Repeated tangent indices are contracted with the metric or its inverse. At a specified point $n=(n_1,n_2,n_3)$, the three subscripts on its components instead denote Cartesian directions in $\mathbb R^3$. For several points, we use $n_I$ for point $I$ and $n_{I,A}$ for its component $A\in\{1,2,3\}$. Write $\Delta=g^{ab}\nabla_a\nabla_b$ and $d\Omega=\sqrt{\det(g_{ab})}\,d^2x$ in a local chart. This Laplacian has nonpositive eigenvalues, and the area measure is unnormalized, with $\int_{S^2}d\Omega=4\pi$. At each point $n$, prescribe two heights $v^1(n),v^2(n)$. To keep the deformed point on the unit four-sphere, reduce the length of the vector formed by its first three components accordingly. This gives
\begin{equation}
X(n)=\left(\sqrt{1-\sum_{i=1}^{2}(v^i)^2}\,n,v^1,v^2\right),
\qquad n\cdot n=1,\qquad \sum_{i=1}^{2}(v^i)^2<1.
\label{eq:sphere-graph-main}
\end{equation}
The graph in Eq.~\eqref{eq:sphere-graph-main} reduces to the equator when both heights vanish. To distinguish four points from their mirror image, we need a signed measure of their orientation as well as the distances between them. For four sites $I=1,2,3,4$ with positions $n_I\in S^2\subset\mathbb R^3$, define null vectors $P_I=(1,n_I)$ in signature $(-+++)$ and the oriented determinant $E=\det(P_1,P_2,P_3,P_4)$, with the vectors as rows in the displayed order. Each vector is null because $-1+n_I\cdot n_I=0$. For $I,J\in\{1,2,3,4\}$, we also set
\begin{equation}
s_{IJ}=1-n_I\cdot n_J,\qquad
\mathcal A=s_{12}s_{34},\quad
\mathcal B=s_{13}s_{24},\quad
\mathcal C=s_{14}s_{23}.
\end{equation}
The chord joining the two points on the sphere is the straight line segment between them in the surrounding Euclidean space. Expanding the square gives $s_{IJ}=|n_I-n_J|^2/2$, so $s_{IJ}$ is half the squared length of this chord. For a fixed set of normal indices $i_1,\ldots,i_4\in\{1,2\}$, the abbreviation $\delta_{IJ}$ means $\delta_{i_Ii_J}$, where the Kronecker symbol $\delta_{ij}$ equals one for $i=j$ and zero otherwise. We use two smooth tensors to weight the response. Under reversal of the sphere orientation, $T_+$ keeps its sign and $T_-$ changes sign. Their explicit forms are
\begin{equation}
\begin{aligned}
T_+&=E^2(\delta_{12}\delta_{34}+\delta_{13}\delta_{24}
+\delta_{14}\delta_{23}),\\
T_-&=E\big[\delta_{12}\delta_{34}(\mathcal C-\mathcal B)
+\delta_{13}\delta_{24}(\mathcal A-\mathcal C)
+\delta_{14}\delta_{23}(\mathcal B-\mathcal A)\big].
\end{aligned}
\label{eq:lift}
\end{equation}
The determinant $E$ measures signed volume. Subtracting its first row from the others leaves the scalar triple product of the three edges starting at $n_1$, which equals six times the oriented volume of the tetrahedron. The determinant and the bracket in $T_-$ change sign together when two sites are exchanged, making the full tensor appropriate for the symmetric fourth functional derivative. Under a tangent orientation reversal, $E$ changes sign while the chord products do not. Thus, $T_-$ selects the part of the response that changes sign under a tangent reflection. It is even under a normal reflection because the normal indices occur only in pairs contracted by Kronecker deltas.
\\

\noindent
For a concrete configuration, place sites 1 and 2 at the north and south poles, site 3 at $(1,0,0)$, and site 4 at $(0,3/5,4/5)$. For normal polarizations $1122$, only $\delta_{12}\delta_{34}$ survives. The third component of $(n_3-n_1)\times(n_4-n_1)$ is $3/5$, while $n_2-n_1=(0,0,-2)$. Thus, $E=-6/5$. The chords give $s_{14}=1/5$, $s_{24}=9/5$, and $s_{13}=s_{23}=1$, so
\[
T_+^{1122}=\frac{36}{25},\qquad
T_-^{1122}=\left(-\frac65\right)\left(\frac15-\frac95\right)
=\frac{48}{25}.
\]
Reflecting the second Cartesian coordinate of every point leaves all six distances unchanged and reverses the sign of $E$. Exchanging labels 1 and 2 changes the signs of both $E$ and $\mathcal C-\mathcal B$. The odd measurement can therefore distinguish a configuration from its mirror image while giving identical weights to equivalent orderings of the insertions.
\\

\noindent
We use the invariant area measure in the first variation $\delta W=\sum_{i=1}^2\int_{S^2}d\Omega\,\langle D_i\rangle_v\,\delta v^i$. Here, $\langle D_i\rangle_v$ is the force conjugate to the graph height, expressed per unit area of the reference sphere. The kernel $\mathcal G$ in this appendix uses the sphere delta distribution characterized by $\int_{S^2}d\Omega_m\,\delta_{S^2}(n,m)f(m)=f(n)$ for every smooth scalar $f$. In this convention, the sphere functionals are
\begin{equation}
\mathcal J_\pm=\sum_{i_1,\ldots,i_4=1}^2
\left\langle\mathcal G_{i_1\cdots i_4},
(T_\pm)^{i_1\cdots i_4}\right\rangle_{(S^2)^4}.
\label{eq:sphere-pairing-definition}
\end{equation}
For an ordinary kernel, the bracket denotes integration over all four positions with measure $\prod_{I=1}^4d\Omega_I$. For a distribution, it denotes the action of the distribution on the smooth weight. Why define the pairing before fixing three sites? A conformal transformation preserves angles and can move three distinct sites to prescribed positions. If two of the three coincide, this would require mapping one point to two different positions. For two coincident pairs, every choice of three sites includes a complete pair. Fixing the sites at the outset would therefore exclude the entire contribution from such pairs. Defining the pairing first retains every contact term that can act on the weight. We write $\mathcal J[T_\pm]=\mathcal J_\pm$ for this full integral. The quantity $J(\alpha)$ in Eq.~\eqref{eq:J} instead samples a separated correlator at one cross ratio.
\\

\noindent
The graph height $v$ in Eq.~\eqref{eq:sphere-graph-main} can also be specified by the geodesic normal displacement $u=(u^1,u^2)$ from the equator. A geodesic on a round sphere is an arc of a great circle. For $0\leq |u|<\pi/2$, the normal geodesic of length $|u|$ ends at $(\cos|u|\,n,v)$, where $v=(\sin|u|/|u|)u$ with the ratio set to one at $u=0$. Thus, $v=u-|u|^2u/6+O(|u|^5)$ pointwise. For three normal profiles $f,g,h$, the third derivative of this coordinate map at zero is
\[
B(f,g,h)=-\tfrac13\big[(f\cdot g)h+(g\cdot h)f+(h\cdot f)g\big],
\]
where the dot contracts the two normal components at the same sphere point. At zero displacement, the first derivative of the map $u\mapsto v$ is the identity. Its second and fourth derivatives vanish because the map is odd. By the chain rule, the fourth derivative of $W[v(u)]$ on profiles $f_1,\ldots,f_4$ equals the one in graph coordinates plus four terms. For each $l=1,\ldots,4$, the extra term is the second derivative of $W$ at zero on $B(f_i,f_j,f_k)$ and $f_l$, with $i,j,k$ the other three labels. The three profiles inside $B$ are multiplied at a single point. This restricts the test to three coincident positions without differentiating it. On each such triple diagonal, $E$ has repeated rows. Hence, either $T_+$ or $T_-$ is identically zero when restricted to the two remaining positions. The second derivative therefore acts on the zero test even when it is distributional. Consequently, the two coordinates give the same sphere pairings for a fixed curved coupling and frame rule.

\subsection{Contact Terms and Cubic Ward Class}
\label{subsec:sphere-ward-class}

\noindent
To determine whether the local subtraction convention affects the result, bring all four sites together. They approach the total diagonal, the set $n_1=n_2=n_3=n_4$ in $(S^2)^4$. In a smooth local tangent chart, let $\delta$ measure the largest displacement from the first site. Rotate $n_1$ to the north pole and write $n_I=(\xi_I,\sqrt{1-|\xi_I|^2})$ for $I=2,3,4$ with $\xi_I\in\mathbb R^2$ and $\delta=\max_{2\le I\le4}|\xi_I|$. The three row differences in $E$ contain the spatial vectors
\[
n_I-n_1=\left(\xi_I,-\frac{|\xi_I|^2}{2}+O(\delta^4)\right).
\]
To first order, the three edges lie in the same tangent plane and enclose no volume. The first two columns of the reduced determinant are linear in the separations. The third measures the departure from that plane and begins at quadratic order. Hence, $E=O(\delta^4)$ as $\delta\to0^+$. This bound holds in every direction of approach, even if one pair closes faster than the others. Since each $s_{IJ}$ is at least second order, the bracket in $T_-$ is at least fourth order. Hence, $T_-=O(\delta^8)$ near the total diagonal. A derivative of a delta function samples the corresponding derivative of its smooth test on the diagonal, where all derivatives of $T_-$ of total order at most seven vanish. In particular, the test annihilates the local fourth-variation terms of derivative order at most six allowed by Eq.~\eqref{eq:local-contact-dimension-main}. The same order-eight zero of $T_+$ gives the corresponding local protection in the even channel.
\\

\noindent
Now bring together two sites at a time, keeping the two pair centers apart. Consider two small disks with disjoint interiors and choose two profiles supported strictly inside each disk. A local fourth variation vanishes because the four supports have no point in common. A product of two pair delta functions with derivatives can still act on those profiles, one pair in each disk.
\\

\noindent
For example, in local coordinates, the action of $\partial_{x^a}\delta^{(2)}(x-y)$ on a test $F(x,y)$ is $-\int_{\mathbb R^2}d^2y\,(\partial_{x^a}F)(y,y)$ for $a=1,2$ fixed. The derivative can therefore survive when $F(y,y)=0$. For instance, fix $a=1$ and take $F(x,y)=(x^1-y^1)\rho(x)\rho(y)$ for a nonzero real smooth profile $\rho$ of compact support. On the diagonal, $\partial_{x^1}F$ equals $\rho(y)^2$. Thus, the derivative of the delta distribution gives $-\int_{\mathbb R^2}\rho(y)^2\,d^2y$, even though the undifferentiated delta gives zero. Similarly, the derivatives can probe the variation of $T_-$ near the pairs, even though $E$ itself vanishes on each pair diagonal. This term correlates changes made in two separated regions. No integral of the sources and their derivatives at a single point can reproduce that dependence. Sec.~\ref{sec:intrinsic-main} exhibits an anomaly carried entirely by this type of term.
\\

\noindent
To see which derivatives the actual sphere test detects, put one pair at each pole. Let $e_1,e_2,e_3$ be the positive Cartesian basis of $\mathbb R^3$ and let $\varphi\in[0,2\pi)$ specify a direction in the $xy$ plane. Keep sites 1 and 3 fixed. Move sites 2 and 4 along great circles through small signed angles $t,w$, respectively, by setting
\[
\begin{aligned}
n_1&=e_3,\qquad&
n_2&=\cos t\,e_3+\sin t\,e_1,\\
n_3&=-e_3,&
n_4&=-\cos w\,e_3+\sin w\,(\cos\varphi\,e_1+\sin\varphi\,e_2).
\end{aligned}
\]
At $t=w=0$, the two pair centers are still a diameter apart. The three edge vectors in $E$ give $E=2\sin t\sin w\sin\varphi$. Taking scalar products yields
\[
\begin{aligned}
\mathcal A&=(1-\cos t)(1-\cos w),\\
\mathcal B&=2(1+\cos t\cos w-\sin t\sin w\cos\varphi),\\
\mathcal C&=(1+\cos t)(1+\cos w).
\end{aligned}
\]
For the component $1212$, the chord factor is $\mathcal A-\mathcal C=-2(\cos t+\cos w)$. For $1122$, the factor is $\mathcal C-\mathcal B=2\sin t\sin w\cos\varphi-\mathcal A$. Since $\mathcal A$ starts with $t^2w^2/4$, the first nonzero mixed derivatives for a generic direction are
\[
\left.\partial_t\partial_w T_-^{1212}\right|_{t=w=0}
=-8\sin\varphi,\qquad
\left.\partial_t^2\partial_w^2 T_-^{1122}\right|_{t=w=0}
=16\sin\varphi\cos\varphi .
\]
The second result uses the factor $2!\,2!$ from differentiating $t^2w^2$. For example, at $\varphi=\pi/4$, the second derivative in each angle gives $8$. An undifferentiated pair delta samples the weight's vanishing value. Moving the two members of a pair together keeps them coincident, so it cannot change that value. The derivatives above separate the members of each pair and can therefore give a finite signal. This calculation tells us which distributions the test can detect. The surface theory determines their coefficients.
\\

\noindent
We next ask how much of this four-point measurement a rotation identity determines. Two anomalous variations belong to the same Ward class if, at fixed sources, they differ only by the variation of an allowed local counterterm. To relate the odd measurement to this class, expand $T_-$ into products of polynomials, one at each site. The determinant contributes three spatial components and the chord factors have even total degree. Every monomial therefore has odd total degree. At each site, the polynomial has degree at most two, so at least one site must have degree one. A function linear in $n_I$ is precisely a height profile produced by tilting the equator in the ambient sphere. In each term of the measurement, we can thus interpret one of the four deformations as a tilt.
\\

\noindent
To derive the Ward identity, write the sphere graph in Eq.~\eqref{eq:sphere-graph-main} as $(s n,v)$, with $s=(1-\sum_{j=1}^2(v^j)^2)^{1/2}$. Choose an infinitesimal tilt with constant vectors $K_i\in\mathbb R^3$ and define $f^i(n)=K_i\cdot n$ for $i=1,2$. At corresponding graph points, the changes are $\delta(s n)=-\sum_{j=1}^2v^jK_j$ and $\delta v^i=s f^i$. Projecting the first change perpendicular to $n$ gives $s\,\delta n=-\sum_{j=1}^2v^j\nabla f^j$, since the tangent projection of $K_j$ is $\nabla f^j$. To evaluate the rotated profile at the original $n$, subtract the directional derivative of $v^i$ along $\delta n$. To first order in the tilt and at arbitrary graph amplitude $s>0$, the resulting variation is
\begin{equation}
\delta_f v^i(n)=s f^i(n)+\frac1s\sum_{j=1}^2v^j\nabla^a f^j\nabla_a v^i
= f^i+\frac12\ell_{2,f}^i[v,v]+O(v^4),
\quad i=1,2,
\label{eq:sphere-nonlinear-rotation-main}
\end{equation}
where the tangent index $a$ is summed over $1,2$. Expanding $s$ and $1/s$ gives $\ell_{2,f}^i[v,v]=-f^i\sum_{j=1}^2(v^j)^2+2\sum_{j=1}^2v^j\nabla^af^j\nabla_av^i$. For distinct profiles $g,h$, the coefficient of $t_1t_2$ in $\ell_{2,f}[t_1g+t_2h,t_1g+t_2h]/2$ is
\[
\ell_{2,f}^i[g,h]=-f^i(g\cdot h)+
\sum_{j=1}^2\nabla^af^j\big(g^j\nabla_a h^i+h^j\nabla_a g^i\big).
\] Both exact terms are even under $v\mapsto-v$, so only the fourth and second shape derivatives of $W$ can contribute to the cubic rotation response.
\\

\noindent
Let $\mathcal G_q[g_1,\ldots,g_q]$ denote the shape kernel paired with $q$ smooth normal profiles $g_I$, $I=1,\ldots,q$, for a positive integer $q$, and define $\mathcal A_3$ for this tilt by $\left.\delta_f W\right|_{v^3}=\mathcal A_3[v,v,v]/3!$. In the Taylor expansion of $W$, varying its quartic term gives $\mathcal G_4[f,v,v,v]/3!$ at cubic order. Varying its quadratic term gives $\mathcal G_2[\ell_{2,f}[v,v],v]/2$. Setting $v=\sum_{I=1}^3 t_I g_I$ for independent real amplitudes $t_I$ and equating the coefficients of $t_1t_2t_3$ gives
\begin{equation}
\mathcal G_4[f,g_1,g_2,g_3]+
\sum_{(I,J,L)\,\mathrm{cyclic}}\mathcal G_2[\ell_{2,f}[g_I,g_J],g_L]
=\mathcal A_3[g_1,g_2,g_3].
\label{eq:cubic-ward-main}
\end{equation}
The sum runs over $(I,J,L)=(1,2,3),(2,3,1),(3,1,2)$. For example, $(1,2,3)$ combines $g_1$ and $g_2$ in the quadratic change of coordinates and pairs the result with $g_3$. Each choice of the unpaired profile occurs once. For equal profiles, the three terms coincide. This form applies directly to the different polynomial profiles in $T_-$.
\\

\noindent
We want to know whether the two-point terms in this identity can obscure the odd four-point response. Consider two functionals $W_A$ and $W_B$ whose complete cubic rigid-rotation variations agree in the tangent-odd, normal-even channel at fixed graph coordinates and source prescription. Both obey the unbroken sphere and normal rotation Ward identities. For this argument, replace each functional by its normal-even part $\bigl(W[v]+W[R_Nv]\bigr)/2$, where $(R_Nv)^i=\sum_{j=1}^2(R_N)_{ij}v^j$ and $R_N$ is the matrix in Eq.~\eqref{eq:parity-operations-main}. This replacement leaves its $T_-$ pairing unchanged, and the resulting difference $\mathcal H=W_A-W_B$ has zero cubic anomaly in the selected channel.
\\

\noindent
For an ordinary rotation-invariant scalar two-point function, the angle between the two points is the only angular variable. A reflection preserves this angle, so the reflection-odd part vanishes. An expansion in spherical harmonics extends the argument to contact terms. Choose a reflection $\rho\in\mathrm{O}(3)$ with $\rho^2=1$ and $\det\rho=-1$ and define the reflected shape $v_\rho^i(n)=v^i(\rho n)$ for $i=1,2$. A spherical harmonic of degree $\ell=0,1,\ldots$ is the restriction to $S^2$ of a homogeneous polynomial of degree $\ell$ in three coordinates whose Cartesian Laplacian vanishes. For $r>0$ and $n\in S^2$, separation of radial and angular derivatives gives
\[
\Delta_{\mathbb R^3}\big[r^\ell Y(n)\big]
=r^{\ell-2}\big[\ell(\ell+1)Y(n)+\Delta Y(n)\big].
\]
Thus, each harmonic is an eigenfunction of $\Delta$ with eigenvalue $-\ell(\ell+1)$. The $2\ell+1$ independent harmonics of fixed degree form one irreducible space under proper rotations. This means that no smaller nonzero linear subspace is preserved by all rotations. They play the role on the sphere of plane waves at a fixed wave number.
\\

\noindent
The projector onto degree $\ell$ has a kernel invariant under simultaneous rotation of its two arguments, $n$ and $m$. Write its orthonormal basis as $Y_{\ell k}$ for $k=-\ell,\ldots,\ell$ in unit steps. For two unit vectors, the only continuous parameter left after a common rotation is $u=n\cdot m$. To find the equation for a kernel $F(u)$, fix $m$ at the north pole and let $\theta\in(0,\pi)$ be the polar angle of $n$. With $u=\cos\theta$, the azimuthal derivative vanishes and
\[
\Delta_n F(u)
=\frac{1}{\sin\theta}\frac{d}{d\theta}
\left(\sin\theta\frac{dF}{d\theta}\right)
=\frac{d}{du}\left[(1-u^2)\frac{dF}{du}\right].
\]
The eigenvalue equation is therefore the Legendre equation. At $u=\pm1$, the kernel is regular because it is a finite sum of products of smooth harmonics. Its overall constant follows by integrating its diagonal over $S^2$, which must give the dimension $2\ell+1$. This proves the addition formula
\[
\sum_{k=-\ell}^{\ell}Y_{\ell k}(n)\overline{Y_{\ell k}(m)}
=\frac{2\ell+1}{4\pi}P_\ell(n\cdot m).
\]
Here, $P_\ell$ is the regular polynomial solution of
$[(1-u^2)P_\ell']'+\ell(\ell+1)P_\ell=0$ with $P_\ell(1)=1$. A rotation-invariant quadratic kernel commutes with the generators of rotations and hence with their sum of squares, the angular Laplacian. It can therefore mix only harmonics with the same $\ell$. Within each such space, rotations about one axis distinguish the $2\ell+1$ values of $k$, so the kernel is diagonal in that basis. The other two generators connect consecutive values of $k$, forcing all diagonal entries to coincide. Denote their common value by $q_\ell$. In the normal indices, a reflection across the second axis alone forces the off-diagonal components to vanish, and a quarter turn equates the two diagonal components. Consequently,
\begin{equation}
(\mathcal G_2^{\mathcal H})_{ij}(n,m)
=\delta_{ij}\sum_{\ell=0}^{\infty}
q_\ell\frac{2\ell+1}{4\pi}P_\ell(n\cdot m),
\qquad i,j=1,2.
\label{eq:quadratic-sphere-distribution-main}
\end{equation}
Here, $P_\ell$ denotes a Legendre polynomial, distinct from the null vector $P_I$ carrying a site label. For a distribution, the coefficients $q_\ell$ grow at most as a power of the degree $\ell$. The series is understood after pairing with smooth tests and therefore includes local kernels, with $q_\ell=1$ giving the sphere delta function and $q_\ell=-\ell(\ell+1)$ its Laplacian. Since $(\rho n)\cdot(\rho m)=n\cdot m$, every term is reflection-even, independent of the coefficients. Consequently, the tangent-parity-odd functional has zero quadratic kernel as a distribution,
\begin{equation}
\mathcal H_{\mathrm{odd}}[v]
=\frac12\bigl(\mathcal H[v]-\mathcal H[v_\rho]\bigr),
\qquad
\mathcal G^{\mathcal H_{\mathrm{odd}}}_2=0.
\label{eq:homogeneous-odd-functional-main}
\end{equation}
Reflecting the graph and its tilt together gives another allowed tilt experiment. Subtracting the reflected identity from the original and dividing by two gives the cubic identity for $\mathcal H_{\mathrm{odd}}$ with zero anomalous variation. This use of reflection does not require reflection symmetry of either microscopic theory. Substitution of its vanishing quadratic kernel gives
\begin{equation}
\mathcal G^{\mathcal H_{\mathrm{odd}}}_4[f,g_1,g_2,g_3]=0,
\qquad f^i(n)=K_i\cdot n,
\label{eq:homogeneous-soft-leg-main}
\end{equation}
for arbitrary smooth normal profiles $g_1,g_2,g_3$ and constant vectors $K_i\in\mathbb R^3$, $i=1,2$. Every monomial of $T_-$ has a degree-one leg of precisely this form, so Eq.~\eqref{eq:homogeneous-soft-leg-main} annihilates its full contraction. The test itself changes sign under $n_I\mapsto\rho n_I$ at all four sites, which gives
\begin{equation}
\mathcal J_-[\mathcal H]=\mathcal J_-[\mathcal H_{\mathrm{odd}}]=0,
\qquad
\mathcal J_-[W_A]=\mathcal J_-[W_B].
\label{eq:ward-matching-sphere-main}
\end{equation}
Here, $\mathcal J_-[W]$ denotes the sphere pairing with the fourth derivative of $W$. If the two variations differ by an allowed local counterterm, subtract that term first and use the order-eight zero of the test to obtain the same result. The two theories can have different four-point functions and different pair contacts. The theorem fixes their weighted sum whenever the complete cubic variation agrees in the selected channel. A rotation by $\pi$ in the normal plane also rules out all odd Taylor coefficients of $W$ at the equator. Invariance under this rotation is compatible with a nonzero quartic term of odd \emph{tangent} parity.

\subsection{Measurement with Three Mixed Derivatives}

\noindent
We can use the same tilt in every term of the measurement if the fixed sources preserve the rotations of the sphere and the normal plane. This reduction also works when other sources contribute to the cubic variation. For $I=1,2,3,4$, let $\Pi_I F=[F(\ldots,n_I,\ldots)-F(\ldots,-n_I,\ldots)]/2$ extract the part of a test function odd under $n_I\mapsto-n_I$ with the other three sites held fixed. Since $T_-$ has degree at most two at each site, $\Pi_I$ selects precisely its degree-one spherical harmonics there. To count the possible tilts, send all four sites to their antipodes. The oriented volume changes sign, and every distance stays fixed. Each monomial in the expanded weight must therefore be odd at an odd number of sites. With four sites, this leaves either one or three choices for the tilt. A term with one possible tilt gets weight one. A term with three possible tilts must get weight $1/3$ for each choice to avoid counting it three times. The expression $1-(r-1)/3$ gives these two weights for $r=1,3$ possible tilts. Hence,
\[
T_-=\sum_{I=1}^4 \Pi_I
\left(1-\frac13\sum_{\substack{J=1\\J\ne I}}^4 \Pi_J\right)T_- .
\]
Write $e_3=(0,0,1)$ and choose $f^1(n)=e_3\cdot n$, $f^2(n)=0$. The coefficient of $n_{1,3}$ in the first summand is obtained by setting $n_1=e_3$ after the projection, where $n_{I,A}$ denotes Cartesian component $A$ at site $I$. Define the scalar test on the three remaining sites by
\[
B(n_2,n_3,n_4)=
\left[\Pi_1\left(1-\frac13\sum_{J=2}^4\Pi_J\right)
T_-^{1122}\right]_{n_1=e_3}.
\]
Let $\mathcal A^{-,+}_{3,f;122}$ be the tangent-odd, normal-even cubic Ward response of Eq.~\eqref{eq:cubic-ward-main} to this tilt, with the three remaining profiles polarized along normal directions $1,2,2$ in that order. The quadratic term vanishes after projection by the same argument as in Eq.~\eqref{eq:homogeneous-odd-functional-main}. We can choose any of the four sites for the tilt, since exchanging two shape derivatives leaves the answer unchanged. The three Cartesian components and the two possible normal directions of the tilt are equally contracted by the unbroken rotations. For each choice, the all-equal normal component of $T_-$ vanishes by Eq.~\eqref{eq:lift}, leaving three equivalent placements of the second leg with the same normal polarization as the tilt. Thus, the smooth distributional pairing reduces to
\begin{equation}
\mathcal J_-[W]=72\,
\big\langle\mathcal A^{-,+}_{3,f;122}, B\big\rangle_{(S^2)^3}.
\label{eq:single-sphere-tilt-main}
\end{equation}
The product $72=4\cdot3\cdot2\cdot3$ counts the equivalent choices. We still have to specify the three profiles that accompany the tilt. The low polynomial degree of $T_-$ allows us to replace the entire integral by three mixed fourth derivatives.
\\

\noindent
Write $x,y,z$ for the components of $n$ in a right-handed Cartesian frame and set $q=x^2-y^2$, $r=2xy$, and $h=x^2+y^2-2z^2$. Here, $x^2+y^2+z^2=1$, so each component ranges from $-1$ to $1$. The tilt $z$ moves the poles in opposite directions. The profile $q$ raises the two ends of the $x$ axis and lowers the two ends of the $y$ axis. Rotating this pattern through $\pi/4$ gives $r$, while $h$ distinguishes the poles from the equator. The three quadratic polynomials have zero Cartesian Laplacian and are degree-two spherical harmonics. For real profiles $p_1,p_2,p_3,p_4$, define $\mathscr D[p_1,p_2;p_3,p_4]$ as the coefficient of $t_1t_2t_3t_4$ in $W[v]$ with $v^1=t_1p_1+t_2p_2$, $v^2=t_3p_3+t_4p_4$, and independent real amplitudes $t_I$. With this coefficient convention, Eq.~\eqref{eq:sphere-pairing-definition} reduces to
\begin{equation}
\mathcal J_-=240\mathscr D[z,q;1,r]-105\mathscr D[z,q;h,r]-360\mathscr D[z,q;x,y].
\label{eq:three-sphere-derivatives}
\end{equation}
In Eq.~\eqref{eq:three-sphere-derivatives}, the first measurement uses $v^1=t_1z+t_2q$ and $v^2=t_3+t_4r$. In the second measurement, replace the uniform offset $t_3$ by $t_3h$. In the third, use $v^2=t_3x+t_4y$. The first height stays the same throughout. In each measurement, the product of the four profiles changes sign when all points go to their antipodes. The tangent-even response therefore integrates to zero. Every orientation-reversing isometry of the sphere is the antipodal map followed by a proper rotation, so the argument also applies when the microscopic theory breaks tangent parity.
\\

\noindent
We derive the three coefficients below using rotations and the symmetry of the two deformations in each normal direction. All derivatives act on the same source functional, so they include contributions from pair contacts. The weighted sum cancels the allowed local changes of prescription because $T_-$ vanishes to eighth order at total coincidence. Equality of this sum for two defects establishes equality of their sphere coefficients. Testing equality of the full cubic Ward classes requires arbitrary smooth profiles.

\subsubsection{Six Deformed Spheres at Each Amplitude}

\noindent
The reduction to six shapes in Sec.~\ref{sec:body-six-deformed-spheres} relies on rotational symmetry. Isolating a product of four amplitudes by independent sign reversals ordinarily requires $2^4=16$ measurements per quartet. With the rotation convention specified below, only two configurations per quartet are independent, giving six deformed spheres in total at each amplitude. Use the ordered profile quartets $p=(p_1,p_2;p_3,p_4)$ in Eq.~\eqref{eq:three-sphere-derivatives} and form the two graphs $v_{p,\pm}=\epsilon(\pm p_1+p_2,p_3+p_4)$ for each quartet. The choice $0<\epsilon<1/\sqrt{13}$ ensures $|v|^2<1$ for every graph, since $|p_1|+|p_2|\leq2$ and $|p_3|+|p_4|\leq3$. Use a common source and phase convention in which the normalized amplitudes $Z[v]/Z[0]$ are invariant under the required proper sphere and normal rotations. Choose $\epsilon$ small enough that $Z$ stays nonzero throughout the cube $|t_I|\leq\epsilon$ for $I=1,2,3,4$. Its logarithm then has the branch obtained continuously from the undeformed sphere. With $\mathscr D_p$ denoting the derivative for quartet $p$ and $Z[v]$ evaluated on Eq.~\eqref{eq:sphere-graph-main}, define
\[
\mathscr D_p(\epsilon)=\frac{1}{2\epsilon^4}
\ln\frac{Z[v_{p,+}]}{Z[v_{p,-}]},
\qquad \mathscr D_p=\lim_{\epsilon\to0^+}\mathscr D_p(\epsilon).
\]
To see the factor of two, assign a sign to each of the four profile amplitudes. For the first two quartets, a rotation by $\pi/2$ about the $z$ axis reverses the signs of $q$ and $r$. A rotation by $\pi$ about the $x$ axis flips $z$ and $r$. For the third quartet, rotations by $\pi$ about the $x$ and $y$ axes flip $(z,y)$ and $(z,x)$, respectively. In all cases, a normal rotation by $\pi$ flips all four signs. Each operation reverses an even number of signs. The three independent operations give eight combinations, exhausting the sign changes with positive product. Thus, the eight graphs with positive sign product all give $W$ at $v_{p,+}$. The other eight give its value at $v_{p,-}$. The signed average assigns each graph weight $1/16$ in magnitude, so each of the two values enters the difference with weight $8/16=1/2$.
\\

\noindent
The sign average is especially transparent on a single monomial. For four nonnegative integers $m_j$, $j=1,\ldots,4$, the signed contribution of $\prod_{j=1}^4 t_j^{m_j}$, before dividing by $\epsilon^4$, is
\[
\frac{1}{16}\sum_{\sigma\in\{-1,1\}^4}
\prod_{j=1}^4\sigma_j(\epsilon\sigma_j)^{m_j}
=\prod_{j=1}^4\left[\epsilon^{m_j}
\frac{1+(-1)^{m_j+1}}2\right].
\]
Every exponent must be odd to contribute. At degree four, only $t_1t_2t_3t_4$ remains. At degree six, a term such as $t_1^3t_2t_3t_4$ survives and contributes at order $\epsilon^2$ after division. The integral argument below bounds that error without assuming convergence of an infinite Taylor series.
\\

\noindent
The finite-source error follows by integrating the ordinary mixed derivative over a four-dimensional cube. For a fixed quartet $p$, write $F(t)=W[t_1p_1+t_2p_2,t_3p_3+t_4p_4]$ on a continuous logarithm branch, with $t=(t_1,t_2,t_3,t_4)$. Let $F_{1234}=\partial_{t_1}\partial_{t_2}\partial_{t_3}\partial_{t_4}F$. Four applications of the fundamental theorem of calculus give
\[
\frac{1}{16\epsilon^4}
\sum_{\sigma\in\{-1,1\}^4}
\Big(\prod_{j=1}^4\sigma_j\Big) F(\epsilon\sigma)
=\frac1{16}\int_{[-1,1]^4} d^4u\, F_{1234}(\epsilon u).
\]
If $F_{1234}$ is continuous, the right-hand side tends to $\mathscr D_p$ with no factorial factor. If $F$ has six continuous derivatives, let $M_p$ bound the magnitude of the second directional derivative of $F_{1234}$ over unit directions and the sampled cube. For each point of the cube, the opposite point has the same integration weight. The linear terms in the Taylor expansions at these two arguments cancel upon averaging. For a point $u$ in the cube, the difference after removing the constant and linear terms is the integral of the second derivative along the segment from $0$ to $\epsilon u$, with weight $1-t$ at parameter $0\le t\le1$. Its absolute value is therefore bounded by $\epsilon^2|u|^2M_p\int_0^1(1-t)\,dt=\epsilon^2|u|^2M_p/2$. Since the cube average of $|u|^2$ is $4/3$, the absolute error of the signed average on the left is at most $2M_p\epsilon^2/3$. This formula uses all signs and applies with a common admissible source convention even when the rotations do not identify the finite graphs.
\\

\noindent
Let $M_1,M_2,M_3$ be the bounds for the three quartets in Eq.~\eqref{eq:three-sphere-derivatives}. Adding the errors with the absolute values of their weights bounds the error in $a_-=\mathcal J_-/(96\ii\pi)$ by $\epsilon^2(240M_1+105M_2+360M_3)/(144\pi)$. This bound concerns the weighted sum. Local fourth variations cancel in that sum, but higher derivatives can still enter the measurement at nonzero $\epsilon$.
\\

\noindent
If we have two amplitudes, we can remove the leading error. Suppose $F$ has eight continuous derivatives throughout the sampled cube. Let $B_p$ bound the absolute fourth directional derivative of $F_{1234}$ along every unit vector there. Taylor expansion of $F_{1234}(\epsilon u)$ through degree three, followed by the cube average, gives
\[
\begin{aligned}
\mathscr D_p(\epsilon)
&=\mathscr D_p+\frac{\epsilon^2}{6}
\sum_{j=1}^4\partial_{t_j}^2 F_{1234}(0)+R_p(\epsilon),\\
|R_p(\epsilon)|&\leq \frac{4B_p}{45}\epsilon^4 .
\end{aligned}
\]
Indeed, each component $u_j$ has mean zero and second moment $1/3$, and different components are independent. All terms of odd total degree and all quadratic cross terms average to zero. The remainder before averaging is bounded by $B_p\epsilon^4|u|^4/4!$. For $j=1,\ldots,4$, the average of $u_j^4$ is $1/5$. Expanding $|u|^4$ gives four such terms and six cross terms with a factor of two each. Their mean is $4/5+2\cdot6/9=32/15$, proving the bound.
\\

\noindent
Halving the amplitude divides the quadratic term by four. Thus, the combination
\begin{equation}
\widehat{\mathscr D}_p(\epsilon)
=\frac{4\mathscr D_p(\epsilon/2)-\mathscr D_p(\epsilon)}3,\qquad
\left|\widehat{\mathscr D}_p(\epsilon)-\mathscr D_p\right|
\leq \frac{B_p}{27}\epsilon^4
\label{eq:sphere-two-amplitudes}
\end{equation}
has an error of fourth order. The factor $1/27$ is $(4/45)(4/16+1)/3$. This improvement concerns the bias caused by using finite bends. For example, if each measured $W$ has an absolute error at most $\delta_W$ on the chosen branch, the two terms in the logarithmic difference contribute an error at most $\delta_W/\epsilon^4$ to $\mathscr D_p(\epsilon)$. At half the amplitude, this bound increases by a factor of sixteen. The corresponding bound on the measurement error in Eq.~\eqref{eq:sphere-two-amplitudes} is $(4\cdot16+1)\delta_W/(3\epsilon^4)=65\delta_W/(3\epsilon^4)$. Thus, smaller bends reduce the finite-amplitude bias while demanding more precise phase measurements.

\subsubsection{Angular Momenta of Three Profile Quartets}

\noindent
To see why the three profile choices in Eq.~\eqref{eq:three-sphere-derivatives} suffice, we first find the angular momenta available at each site. We then ask which combinations of four profiles can give a rotational scalar that changes sign under reflection. Every polynomial of degree at most two on the unit sphere has a unique decomposition $p(n)=c+v\cdot n+n^{\mathsf T}Qn$. Here, $c$ is a scalar, $v$ is a three-vector, and $Q$ is a symmetric traceless $3\times3$ matrix. Their angular momenta are $0,1,2$, respectively. The trace of a quadratic matrix multiplies $n\cdot n=1$ after division by three and is absorbed into $c$. For example, $\langle p\rangle_{S^2}=c$, where $\langle\cdot\rangle_{S^2}$ denotes integration with the probability measure $d\Omega/(4\pi)$. The linear term changes sign at antipodal points, while the constant and quadratic terms are even. Odd total parity permits one or three vector legs.
\\

\noindent
To combine the legs, we use the angular momentum addition rule. For nonnegative integer angular momenta $j_1,j_2$, the product has one copy of each total spin $J$ from $|j_1-j_2|$ to $j_1+j_2$ in integer steps, and exchanging two equal integer spins gives sign $(-1)^J$ in the total spin $J$ component. The identical normal polarizations within a pair require symmetry under their simultaneous exchange of sites and profiles.
\\

\noindent
We call a degree-two harmonic a quadrupole, represented by its real symmetric traceless matrix. First, combine the two profiles along each normal direction separately. Then, combine the two pairs. Since the final answer is a scalar, its angular momentum must be zero. The addition rule permits zero only when the two pairs have the same intermediate angular momentum. With one vector, a scalar under proper rotations requires at least two quadrupoles. If the only two quadrupoles carry the same normal polarization, their symmetric product has angular momenta $0,2,4$ and cannot couple to a lone vector. With three quadrupoles, the vector and the quadrupole in its normal pair have angular momenta $1,2,3$ in their product, so only angular momentum two matches the symmetric product of the other pair.
\\

\noindent
With three vectors, two share a normal polarization, and their symmetric product has angular momenta zero and two. A fourth scalar would require angular momentum one from that pair. In contrast, a fourth quadrupole admits precisely the matching angular momentum two. Thus, the allowed patterns in the $1122$ component are $(1,2;0,2)$, $(1,2;2,2)$, and $(1,2;1,1)$, together with exchanges within and between the normal pairs.
\\

\noindent
For a vector $v$ and symmetric matrices $Q,S$, define $\chi(v;Q,S)=\sum_{i,j,k,a=1}^3\epsilon_{ijk}v_i Q_{ja}S_{ka}$, where $\epsilon_{ijk}$ is totally antisymmetric, vanishes on repeated indices and has $\epsilon_{123}=1$. All four indices in this sum are Cartesian. The antisymmetric symbol supplies the sign change under reflection, just as the signed volume did for the four sites. In the three patterns, the unique scalar is proportional to $\chi(v;Q,S)$, with $S$ equal, respectively, to the remaining quadrupole times the constant leg, the symmetric matrix product $R\circ H=(RH+HR)/2$ of the remaining quadrupoles, or the symmetric outer product $u\odot w=(uw^{\mathsf T}+wu^{\mathsf T})/2$ of the remaining vectors. A trace part of $S$ drops out by antisymmetry of $\epsilon_{ijk}$. On the profiles in Eq.~\eqref{eq:three-sphere-derivatives}, the three values of $\chi$ are $2,2,1$ in that order. For example, $q$ has matrix $\mathrm{diag}(1,-1,0)$ and $r$ has $xy$ and $yx$ entries one with all other entries zero. Their contraction with the unit $z$ vector therefore receives two equal contributions.
\\

\noindent
The integer weights follow by projecting the explicit polynomial $T_-^{1122}$ at each site. Write $\langle\cdot\rangle_4$ for the average over four independent unit spheres, each with measure $d\Omega/(4\pi)$. For a single site, averaging $p(n)$ against $1$, $a(n)=3n$, and $B(n)=\tfrac{15}{2}(nn^{\mathsf T}-\mathbf 1/3)$ extracts $c,v,Q$, respectively, where $\mathbf 1$ is the three-dimensional identity matrix. To determine these factors, take $i,j,k,l\in\{1,2,3\}$. Rotational invariance and complete symmetry give
\[
\begin{aligned}
\langle n_i n_j\rangle_{S^2}&=A_2\delta_{ij},\\
\langle n_i n_j n_k n_l\rangle_{S^2}
&=A_4(\delta_{ij}\delta_{kl}+\delta_{ik}\delta_{jl}
+\delta_{il}\delta_{jk}).
\end{aligned}
\]
Tracing the first line gives $3A_2=1$. Tracing the first two indices in the second gives $5A_4\delta_{kl}=A_2\delta_{kl}$, so $A_4=1/15$. The first identity recovers the linear term by $\langle n_i p(n)\rangle_{S^2}=v_i/3$. In the second identity, contraction with $Q_{kl}$ removes the first term by tracelessness, and the other two give equal contributions. Subtracting the scalar part of the test yields
\[
\left\langle\left(n_i n_j-\frac{\delta_{ij}}{3}\right)p(n)
\right\rangle_{S^2}=\frac{2}{15}Q_{ij}.
\]
The factors $3$ and $15/2$ invert these two relations. Set $a_I=a(n_I)$, $B_I=B(n_I)$, and $I(S)=\langle T_-^{1122}\chi(a_1;B_2,S)\rangle_4$. The coefficients for one ordering and the corresponding counts are
\begin{equation}
\begin{array}{c|r|r|r}
S & I(S) & \chi\text{ on the chosen profiles} & \text{orderings in }1122\\ \hline
B_4 & 10 & 2 & 8\\
B_3\circ B_4 & -35/4 & 2 & 4\\
a_3\odot a_4 & -15 & 1 & 4
\end{array}
\label{eq:three-sphere-angular-weights}
\end{equation}
To see how these columns enter, write a rotation-invariant response of the first pattern as $\mathscr D=\lambda\chi$. On $z,q;1,r$, it gives $\mathscr D=2\lambda$. Its contraction with the projected test gives $\lambda I(B_4)$ for each ordering. Thus, translating the projected test back into the measured derivative requires division by $2$, followed by multiplication by the number of orderings. The same argument applies row by row.
\\

\noindent
To compute $I(S)$ analytically, set $x=n_1$, $y=n_2$, $c=n_3$, $d=n_4$, and $u=c\cdot d$. Introduce $p=c\times d$, $b=d-c$, and the symmetric matrix $M=pp^{\mathsf T}-bb^{\mathsf T}$. The two factors in $T_-^{1122}$ are
\begin{align*}
E&=(y-x)\cdot p+x\cdot(y\times b),\\
\mathcal C-\mathcal B&=(y-x)\cdot b+(x\cdot d)(y\cdot c)-(x\cdot c)(y\cdot d).
\end{align*}
Since $d(y\cdot c)-c(y\cdot d)=p\times y$, the part of their product linear in $x$ and quadratic in $y$ is $x\cdot[(My)\times y]$. These are the only degrees selected by $a_1$ and $B_2$. The vector projection reads off the coefficient of $x_i$, and the quadrupole projection takes one half of the traceless Hessian in $y$. Its trace drops out against $\epsilon_{ijk}S_{ka}$ because $S$ is symmetric. Thus, averaging the first two sites gives the scalar
\[
\Phi_S(u)=\frac12\sum_{i,j,k,a=1}^{3}
\epsilon_{ijk}S_{ka}\,\partial_{x_i}\partial_{y_j}\partial_{y_a}
\bigl(x\cdot[(My)\times y]\bigr)
=\frac{\operatorname{tr}(M)\operatorname{tr}(S)-3\operatorname{tr}(MS)}{2}.
\]
To derive the trace expression, write the polynomial as $\sum_{i,b,c',d'=1}^3 x_i\epsilon_{ibc'}M_{bd'}y_{d'}y_{c'}$. The two derivatives in $y$ act in either order on the last two factors. After differentiation with respect to $x_i$, the coefficient is
\[
\sum_{b=1}^3\big(\epsilon_{iba}M_{bj}+\epsilon_{ibj}M_{ba}\big).
\]
Here, $i,j,a=1,2,3$ are fixed. In the first term, contracting with $\epsilon_{ijk}$ uses $\sum_{i=1}^3\epsilon_{ijk}\epsilon_{iba}=\delta_{jb}\delta_{ka}-\delta_{ja}\delta_{kb}$. In the second, $\sum_{i,j=1}^3\epsilon_{ijk}\epsilon_{ibj}=-2\delta_{kb}$. Multiplying by $S_{ka}$ and summing all remaining labels over $1,2,3$ therefore yields $\operatorname{tr}M\operatorname{tr}S-\operatorname{tr}(MS)$ and $-2\operatorname{tr}(MS)$, respectively. The overall factor $1/2$ comes from the quadrupole projection.
\\

\noindent
To evaluate the three traces, use $p\cdot c=p\cdot d=0$, $|p|^2=1-u^2$ and $|b|^2=2(1-u)$. It follows that
\[
\operatorname{tr}M=c^{\mathsf T}Mc=d^{\mathsf T}Md=-(1-u)^2,
\qquad c^{\mathsf T}Md=(1-u)^2 .
\]
Any multiple of $\mathbf1$ added to $S$ cancels in $\Phi_S$, since $\operatorname{tr}\mathbf1=3$. Up to such multiples, the matrices in the three rows are
\[
\frac{15}{2}dd^{\mathsf T},\quad
\frac{225}{4}\left[u(c\odot d)
-\frac{cc^{\mathsf T}+dd^{\mathsf T}}3\right],\quad
9(c\odot d).
\]
For example, $\operatorname{tr}(c\odot d)=u$ and $\operatorname{tr}[M(c\odot d)]=c^{\mathsf T}Md$. Applying the trace expression to these matrices gives, in order,
\[
\bigl(\Phi_{B_4},\Phi_{B_3\circ B_4},\Phi_{a_3\odot a_4}\bigr)
=(1-u)^2\left(\frac{15}{2},
-\frac{75}{8}(3u^2+9u+4),-\frac92(u+3)\right).
\]
The remaining angular average is $I(S)=\tfrac12\int_{-1}^1\Phi_S(u)\,du$ because $c$ and $d$ are independent unit vectors distributed uniformly on the sphere. Using $\tfrac12\int_{-1}^1u^{2j}du=1/(2j+1)$ for nonnegative integer $j$ and zero average for odd powers gives $10,-35/4,-15$, respectively. The vector--quadrupole pair occupies either normal polarization in either site order, giving four orderings, and the constant and remaining quadrupole in the first row permit a further exchange. Multiplying each second-column entry by its ordering count and by the six equivalent normal assignments, then dividing by its third-column entry, gives Eq.~\eqref{eq:three-sphere-derivatives}.
\[
6\left(8\,\frac{10}{2},\;4\,\frac{-35/4}{2},\;4\,\frac{-15}{1}\right)
=(240,-105,-360).
\]
These are purely geometric conversion factors. The dependence of this observable on the surface theory resides in the three mixed derivatives.

\subsubsection{Relative Weights from Local Terms}

\noindent
The integers $240,-105,-360$ also follow, up to a common factor, from the cancellation of contact terms at total coincidence. To recover their ratios, we can ask which combinations of measurements vanish on two independent local functionals. Write $\langle f\rangle=(4\pi)^{-1}\int_{S^2} d\Omega\,f$, and define the oriented bracket $\{f,g\}=n\cdot(\partial f\times\partial g)$ with $\partial$ the Cartesian gradient of a polynomial extension off the sphere. Radial components of either gradient drop out. Consider
\begin{align}
L_1[v]&=\sum_{i,j=1}^2\big\langle\{v^i,\Delta v^j\}\,\nabla v^i\cdot\nabla v^j\big\rangle,\nonumber\\
L_2[v]&=\sum_{i,j=1}^2\big\langle v^i\Delta v^j\,\{v^i,v^j\}\big\rangle .
\label{eq:sphere-local-angular-probes}
\end{align}
All four variations of either functional must act at the same point, with at most six derivatives on the profiles. Hence, both pairings with $T_-$ vanish. Individual mixed derivatives of the same functionals can be nonzero. For any functional $W$, let $\mathbf d(W)$ list its three mixed derivatives in the order of Eq.~\eqref{eq:three-sphere-derivatives}.
\\

\noindent
Polarize Eq.~\eqref{eq:sphere-local-angular-probes} with the same four independent amplitudes used to define $\mathscr D$. If $a,b$ denote the two profiles of normal index $i$ and $c,d$ the two of the other index $j$, each ordering gives $\{a,\Delta c\}\,\nabla b\cdot\nabla d$ in $L_1$ and $a\Delta c\,\{b,d\}$ in $L_2$. Sum both orders within each normal pair and both choices of $i$. For harmonic profiles of degree $\ell$, replace $\Delta c$ by $-\ell(\ell+1)c$ and use $\nabla b\cdot\nabla d=\partial b\cdot\partial d-(n\cdot\partial b)(n\cdot\partial d)$. The required moments can be derived without angular integration.
\\

\noindent
For this calculation, $a,b,c$ will denote nonnegative integer exponents. Let $X$ have three independent real Gaussian components of mean zero and variance one. Each has probability density $\exp(-u^2/2)/\sqrt{2\pi}$ on the real line. Its direction $n=X/|X|$ is uniform on $S^2$ and independent of its length. Integration by parts in a single component gives $\langle X_1^{2a}\rangle_X=(2a-1)\langle X_1^{2a-2}\rangle_X$ for integers $a\geq1$, where the subscript $X$ denotes Gaussian expectation. For a nonnegative integer $k$, the radial measure gives
\[
\langle |X|^{2k}\rangle_X
=\frac{\int_0^\infty dr\,r^{2k+2}\exp(-r^2/2)}
{\int_0^\infty dr\,r^2\exp(-r^2/2)}
=(2k+1)!! .
\]
The last equality follows by integrating by parts $k$ times. Dividing the product of the three one-dimensional moments by this radial moment with $k=a+b+c$ gives
\[
\big\langle x^{2a}y^{2b}z^{2c}\big\rangle
=\frac{(2a-1)!!(2b-1)!!(2c-1)!!}{(2a+2b+2c+1)!!},
\qquad a,b,c=0,1,2,\ldots ,
\]
where an odd exponent gives zero and the double factorial multiplies alternate positive integers, with $(-1)!!=1$. In particular, let $t=z^2$ and average first over the azimuth $\varphi$ at fixed $z$. Set $(x,y)=\sqrt{1-t}\,(\cos\varphi,\sin\varphi)$ and use the probability measure $d\varphi/(2\pi)$ on $0\leq\varphi<2\pi$. For example, to evaluate the last row, take $a,b$ from $\{z,q\}$ and $c,d$ from $\{x,y\}$ in both orders, then exchange the two sets. The sum of the eight terms in each column, before averaging in $\varphi$, is
\[
\begin{aligned}
L_1\colon\quad &-8z^2(x^2+y^2)=-8t(1-t),\\
L_2\colon\quad &-4(x^2-y^2)^2=-4(1-t)^2\cos^2(2\varphi).
\end{aligned}
\]
The average of $\cos^2(2\varphi)=(1+\cos(4\varphi))/2$ is $1/2$. For the first two rows, the quartic terms reduce by the same trigonometric identities to $\langle x^4\rangle_\varphi=\langle y^4\rangle_\varphi=3(1-t)^2/8$ and $\langle x^2y^2\rangle_\varphi=(1-t)^2/8$. For instance, in the second row, the first column before averaging is $96z^2(x^2-y^2)^2$ on the unit sphere. These substitutions give
\[
\begin{array}{c|rr}
p & L_1 & L_2 \\ \hline
(z,q;1,r)& 0 & 2(1-t)(7t-3)\\
(z,q;h,r)& 48t(1-t)^2 & 8t(1-t)(9t-5)\\
(z,q;x,y)&-8t(1-t)&-2(1-t)^2
\end{array}
\]
Integrating each entry with $\tfrac12\,dz$ from $-1$ to $1$ gives
\[
\mathbf d(L_1)=\left(0,\frac{128}{35},-\frac{16}{15}\right),\qquad
\mathbf d(L_2)=\left(-\frac{32}{15},-\frac{128}{105},-\frac{16}{15}\right).
\]
For instance, the second entry of $\mathbf d(L_1)$ is $48(1/3-2/5+1/7)=128/35$ using $\langle z^{2k}\rangle=1/(2k+1)$. The first entry of $\mathbf d(L_1)$ vanishes because all four profiles are differentiated and one is constant. Let $(w_1,w_2,w_3)$ be the weights of the three measurements. The two zero pairings require
\[
\frac{128}{35}w_2-\frac{16}{15}w_3=0,\qquad
-\frac{32}{15}w_1-\frac{128}{105}w_2-\frac{16}{15}w_3=0.
\]
The first equation gives $w_3=24w_2/7$, and substitution into the second gives $w_1=-16w_2/7$. Choosing $w_2=-7$ gives the relative weights $(16,-7,-24)$. Thus, requiring the sphere measurement to eliminate these two local responses fixes both weight ratios. The common factor is $15$ from the angular projections above. We will also recover it directly from the normal rotation anomaly.

\subsection{Reduction to Dilogarithmic Kernels}
\label{subsec:sphere-unfolding}

\noindent
We now derive the change of variables used in Sec.~\ref{sec:body-normalization-and-frame-contributions} to relate the smooth measurement to the four-point function at distinct points. Four positions on a sphere require eight real coordinates. If all four points are distinct, a conformal transformation can place three of them at prescribed positions. Two real coordinates then locate the fourth. We will integrate over the six coordinates of the transformation and determine the weight of the remaining integral. The change of variables fails when the three points used to define the transformation cease to be distinct.
\\

\noindent
Use a complex stereographic coordinate $w=w^1+\ii w^2$ on the unit sphere away from the point corresponding to $w=\infty$, with $d^2w=dw^1dw^2$, and define
\begin{equation}
h(w)=\frac{1+|w|^2}{2},\qquad
p(w)=\left(h(w),\operatorname{Re}w,\operatorname{Im}w,
\frac{1-|w|^2}{2}\right).
\end{equation}
Differentiating the unit vector $n(w)=(2\operatorname{Re}w,2\operatorname{Im}w,1-|w|^2)/(1+|w|^2)$ gives the metric $ds^2=h(w)^{-2}dw\,d\bar w$. Hence, $P=p/h$, $d\Omega=h^{-2}d^2w$, and $s_{IJ}=|w_I-w_J|^2/(2h_Ih_J)$, where $h_I=h(w_I)$ and $I,J=1,2,3,4$. Each test is homogeneous of degree two in every null vector. In other words, multiplying just one $P_I$ by a number multiplies the test by the square of that number. The displacement is a conformal primary, so its transformation under a local metric rescaling is fixed by its dimension. At each separated insertion, the area measure contributes $h_I^{-2}$, and the test gives another $h_I^{-2}$. The displacement has dimension three and therefore contributes $h_I^3$. The three exponents add to $-2-2+3=-1$, leaving one inverse power of $h_I$ for each insertion. The four resulting factors are called propagators because each connects the same point in hyperbolic space to one boundary insertion.
To see the homogeneity, use the scalar product of signature $(-+++)$, denoted here by a subscript $L$. For each pair, $s_{IJ}=-P_I\cdot_L P_J$, so its extension to $p_I=h_I P_I$ is
\[
-p_I\cdot_L p_J=h_Ih_Js_{IJ}=\tfrac12|w_I-w_J|^2.
\]
Every product of two disjoint chords therefore contributes one factor $h_I$ at each site. The determinant supplies another such factor. The same counting applies to $E^2$. It explains the two inverse powers needed to pass from $T(p_1,\ldots,p_4)$ to $T(P_1,\ldots,P_4)$ in either parity. With $T=T_\pm$, the resulting integrand is
\[
T(p_1,\ldots,p_4)G_{\mathbb C}(w_1,\ldots,w_4)
\prod_{I=1}^4\frac{d^2w_I}{h(w_I)}.
\]
Here, $p_I=p(w_I)$ and $G_{\mathbb C}$ is the connected correlator on the plane, with the four normal indices contracted against $T$. This change of variables applies directly where the insertions are distinct.
\\

\noindent
The orientation-preserving conformal maps of the sphere are the Möbius transformations $w\mapsto(a_gw+b_g)/(c_gw+d_g)$, with complex parameters satisfying $a_gd_g-b_gc_g=1$ and matrices identified under an overall minus sign. These maps form $\mathrm{PSL}(2,\mathbb C)$. Any two ordered triples of distinct positions are related by a unique such transformation. The invariant parameter of a fourth position is the complex cross ratio
\begin{equation}
z=\frac{(w_1-w_3)(w_2-w_4)}{(w_1-w_2)(w_3-w_4)}
\label{eq:cross-ratio-main}
\end{equation}
whose real and imaginary parts specify the two remaining shape parameters. Take $z\in\mathbb C\setminus\{0,1\}$ for separated sites. An insertion of dimension three at infinity means the limit $\lim_{R\to+\infty}R^6D_i(R)$ inside a correlator. Write $x_1=\infty$, $x_2=z$, $x_3=1$, and $x_4=0$ for the four reference positions, so the original positions are $w_I=g(x_I)$. The three images $w_1,w_3,w_4$ determine $g$, and $w_2$ then determines $z$. Thus, every ordered separated configuration occurs once. The integral covers the full complex $z$ plane, including configurations paired by tangent reflection. The labels retain their original order.

\subsubsection{Conformal Orbit Volume}

\noindent
At fixed $z$, the conformal orbit is the set of configurations obtained by applying all allowed Möbius maps to the four reference points. The integral over this set uses an invariant measure, called a Haar measure on the group. Invariance means that composing every map with a fixed group element leaves the measure unchanged. We determine its normalization from the Jacobian, the absolute determinant of the matrix of derivatives with respect to the real coordinates.
\\

\noindent
Put $\lambda_I=|g'(x_I)|$ for $I=2,3,4$ and $\lambda_1=|c_g|^{-2}$, the derivative magnitude of $g(1/u)$ at $u=0$ in the reciprocal coordinate $u=1/x$. This chart covers $c_g\ne0$ and finite images, which suffice in the ordinary integral. The invariant measure of the three images is $d\mu(g)=d^2w_1\,d^2w_3\,d^2w_4/|(w_1-w_3)(w_3-w_4)(w_4-w_1)|^2$. The product in its denominator equals $(\lambda_1\lambda_3\lambda_4)^2$, as follows from $|g(x)-g(x')|^2=|g'(x)g'(x')|\,|x-x'|^2$ by taking the first site to infinity. At fixed triple, $d^2w_2=\lambda_2^2d^2z$. Combining the four-position Jacobian, the degree-two test weight, and the dimension-three primary weight gives
\[
\prod_{I=1}^4 d^2w_I=d\mu(g)\,d^2z\prod_{I=1}^4\lambda_I^2,
\qquad
\lambda_I^2\,\lambda_I^2\,\lambda_I^{-3}\,h(w_I)^{-1}
=\frac{\lambda_I}{h(w_I)} .
\]
For the factor $\lambda_I^2$ from the test, one can work directly with the matrix representing a null vector. For a real four-vector $q$, define the Hermitian matrix
\[
\mathsf H(q)=
\begin{pmatrix}q^0-q^3&q^1+\ii q^2\\
q^1-\ii q^2&q^0+q^3\end{pmatrix},
\qquad
\mathsf H(p(x))=\begin{pmatrix}x\\1\end{pmatrix}
\begin{pmatrix}\bar x&1\end{pmatrix}.
\]
For $G=\left(\begin{smallmatrix}a_g&b_g\\c_g&d_g\end{smallmatrix}\right)$, the transformation $\mathsf H(q)\mapsto G\mathsf H(q)G^\dagger$ preserves $\det\mathsf H(q)=-q\cdot_L q$. It induces a Lorentz transformation $\Lambda_g$ connected to the identity, so it also preserves the oriented determinant $E$. Acting on the column $(x,1)^{\mathsf T}$ pulls out $c_gx+d_g$ and leaves $(g(x),1)^{\mathsf T}$. Consequently,
\[
p(g(x))=|c_gx+d_g|^{-2}\Lambda_g p(x)
=|g'(x)|\Lambda_g p(x).
\]
Homogeneity gives two powers of $|g'(x)|$ per site in the transformed test. At the first site, the same calculation uses $(1,u)^{\mathsf T}$ with $u=1/x$. Its value at zero gives the factor $|c_g|^{-2}$ for the vector and the square of that factor for the test. The reciprocal chart also explains the $R^6$ normalization of the dimension-three field at infinity, since the derivative of inversion has magnitude $R^{-2}$ at $x=R>0$.
\\

\noindent
The three images $(a,b,c)=(w_1,w_3,w_4)$ determine $g$. We compute the invariant measure in a chart covering almost every such triple. Write $g(x)=u+wx/(1+vx)$ with $u,v,w\in\mathbb C$, $v\notin\{0,-1\}$ and $w\ne0$, where the unindexed $w$ is a group parameter. Then,
\begin{align}
(a,b,c)&=\left(u+\frac wv,\ u+\frac{w}{1+v},\ u\right),\nonumber\\
\left|\det\frac{\partial(a,b,c)}{\partial(u,w,v)}\right|^2
&=\frac{|w|^2}{|v|^4|1+v|^4},\qquad
|a-b|^2|b-c|^2|c-a|^2
=\frac{|w|^6}{|v|^4|1+v|^4},\nonumber\\
d\mu(g)&=\frac{d^2a\,d^2b\,d^2c}{|a-b|^2|b-c|^2|c-a|^2}
=\frac{d^2u\,d^2w\,d^2v}{|w|^4}.
\end{align}
The Jacobian and the three distance factors together fix the overall normalization of the invariant measure. The squared modulus of the complex determinant is needed because $d^2w$ integrates two real coordinates.
\\

\noindent
To separate rotations from translations and dilations, write $g(x)=x_0+y\,k(x)$, with $x_0\in\mathbb C$, $y>0$ and $k\in\mathrm{PSU}(2)\simeq\mathrm{SO}(3)$. Here, $\mathrm{PSU}(2)$ consists of the unitary two-by-two matrices of determinant one, with opposite signs identified. Their action on the sphere gives the rotations in three dimensions. For $k(x)=\exp(\ii\varphi)(x-\bar v)/(1+vx)$, comparison with the preceding chart gives
\[
w=y(1+|v|^2)\exp(\ii\varphi),\qquad
u=x_0-y\bar v\exp(\ii\varphi),\qquad 0\le\varphi<2\pi.
\]
At fixed $v$, the planar polar-coordinate Jacobian for $w$ is $y(1+|v|^2)^2$, and the change from $u$ to $x_0$ is a translation. Consequently,
\begin{align}
d\mu&=\frac{d^2x_0\,dy}{y^3}\,
d\varphi\frac{d^2v}{(1+|v|^2)^2},\nonumber\\
\int_0^{2\pi}d\varphi\int_{\mathbb C}\frac{d^2v}{(1+|v|^2)^2}
&=4\pi^2\int_0^\infty\frac{r\,dr}{(1+r^2)^2}=2\pi^2 .
\end{align}
The measure in the first line factors into the volume measure of hyperbolic space with metric $(|dx_0|^2+dy^2)/y^2$ and the rotation measure. The first factor describes $H^3$, the three-dimensional hyperbolic upper half-space. The second line fixes the rotation volume directly from the three positions.
\\

\noindent
The factor relating this volume to the usual rotation volume $8\pi^2$ can also be obtained directly at the identity. For the rest of the calculation, we use the inverse decomposition. Write $g(q)=R((q-x_0)/y)$ with $R\in\mathrm{SO}(3)$. From this point on, $(x_0,y)$ are the translation and dilation parameters of $g^{-1}$, so they generally differ from those used for $g$ above. Write $(\theta_1,\theta_2,\theta_3)$ for the infinitesimal rotation angles, $t=(\theta_2-\ii\theta_1)/2$, and $y=1+\delta y$, $x_0=\delta x_0$. To first order, the matrix of $g$ and the three independent entries of its variation are
\[
\begin{pmatrix}1+\alpha_g&\beta_g\\ \gamma_g&1-\alpha_g\end{pmatrix},
\qquad
\alpha_g=\tfrac12(\ii\theta_3-\delta y),\qquad
\beta_g=t-\delta x_0,\qquad \gamma_g=-\bar t.
\]
The image coordinates $(1/w_1,w_3,w_4)$ therefore change by $(\gamma_g,\beta_g+2\alpha_g-\gamma_g,\beta_g)$. Taking the first change, the third change, and the second minus the third plus the first isolates $\gamma_g,\beta_g,2\alpha_g$ with a unit absolute Jacobian. The two real components of $\gamma_g$ contribute a factor $1/4$ from the first two rotation angles. The other four real variables contribute a unit factor. Invariance then extends the relation to the full orbit,
\begin{equation}
d\mu(g)=\frac14\,dR\,\frac{d^2x_0\,dy}{y^3},
\qquad
\int_{\mathrm{SO}(3)}dR=8\pi^2.
\label{eq:orbit-measure-rotation}
\end{equation}
The compact volume in $d\mu$ is therefore $8\pi^2/4=2\pi^2$, consistent with the explicit integral. The reciprocal coordinate is essential for taking the derivative at infinity.
\\

\noindent
The new hyperbolic point is $g^{-1}o$ in place of $go$, with $o=(0,1)$. Inversion preserves the measure because the left and right Haar measures of this group coincide. Write $g(x)=(a_gx+b_g)/(c_gx+d_g)$, with $a_gd_g-b_gc_g=1$. By the null-vector transformation derived above, each site contributes the residual factor $\lambda_I/h(w_I)$. Completing the square gives
\begin{align}
\frac{|g'(x)|}{h(gx)}
&=\frac{2}{|a_gx+b_g|^2+|c_gx+d_g|^2}
=\frac{2y}{y^2+|x-x_0|^2},\nonumber\\
A_g&=|a_g|^2+|c_g|^2,\qquad
y=\frac1{A_g},\qquad
x_0=-\frac{\overline{a_g}b_g+\overline{c_g}d_g}{A_g}.
\end{align}
To see why the constant term is $1/A_g$, write $B_g=\bar a_g b_g+\bar c_g d_g$ and $C_g=|b_g|^2+|d_g|^2$. The denominator is $A_g|x|^2+2\operatorname{Re}(\bar x B_g)+C_g$. On expanding, the terms proportional to $|a_g b_g|^2$ and $|c_g d_g|^2$ cancel in $A_gC_g-|B_g|^2$, leaving $|a_g d_g-b_g c_g|^2=1$. Hence, the denominator is $A_g|x-x_0|^2+1/A_g$.
\\

\noindent
Multiplying by $|x|^2$ and then taking $|x|\to+\infty$ gives $2y$ for the reciprocal-coordinate first insertion. For the three finite positions, the residual weights have numerators $2y$ and three distinct denominators. The position at infinity supplies $2y$ alone. Multiplication by the hyperbolic measure $d^2x_0\,dy/y^3$ leaves $16 y\,d^2x_0\,dy$ in the numerator. After the rotation integral, the orbit thus contributes
\begin{equation}
2^4(2\pi^2)D_{1111}^{H^3}
=16\pi^3\bar D_{1111}(z,\bar z),
\end{equation}
where the four subscripts $1111$ give the weights of the four boundary factors. The remaining integral is called a box integral. In this notation,
\begin{align}
D_{1111}^{H^3}
&=\int_0^\infty y\,dy\int_{\mathbb C}
\frac{d^2x}{(y^2+|x|^2)(y^2+|x-1|^2)(y^2+|x-z|^2)}\nonumber\\
&=\frac\pi2\int_{0}^{1}da\int_{0}^{1-a}db
\frac{1}{ab+a(1-a-b)|z|^2+b(1-a-b)|1-z|^2}
=\frac\pi2\bar D_{1111}(z,\bar z).
\label{eq:box-main}
\end{align}
The first integral has three denominators with different centers. Combining them into a single denominator lets us translate the integration variable to one common center. The required identity, called the Feynman-parameter identity, reads
\begin{equation}
\frac{1}{A_1A_2A_3}=2\int_0^1da\int_0^{1-a}db\,
\big[aA_1+bA_2+(1-a-b)A_3\big]^{-3},
\label{eq:feynman-identity-main}
\end{equation}
valid for $A_j>0$, $j=1,2,3$. To derive it, write $1/A_j=\int_0^\infty ds_j\,\exp(-s_j A_j)$ and multiply the three integrals. Set $s_1=\rho a$, $s_2=\rho b$, $s_3=\rho(1-a-b)$ with $\rho=s_1+s_2+s_3>0$. Each positive triple occurs once in $0<a<1$, $0<b<1-a$. The Jacobian is $\rho^2$, so with $U=aA_1+bA_2+(1-a-b)A_3$ the remaining scale integral is $\int_0^\infty d\rho\,\rho^2\exp(-\rho U)=2/U^3$ by two integrations by parts.
\\

\noindent
To apply the identity, set $c=1-a-b$ and let $A_1,A_2,A_3$ be the denominators at $0,1,z$ in that order. The square completes as
\[
a A_1+b A_2+c A_3=y^2+|x-b-cz|^2+Q,\qquad
Q=ab+ac|z|^2+bc|1-z|^2 .
\]
For distinct sites, $Q>0$ inside the parameter triangle. Translation by $b+cz$ leaves the full planar measure unchanged. In polar coordinates about that point, let $r$ denote the radial distance. For $Q>0$, the substitutions $v=r^2+y^2+Q$ and $w=y^2+Q$ give successively
\[
\begin{aligned}
2\pi\int_0^\infty\frac{r\,dr}{(r^2+y^2+Q)^3}
&=\pi\int_{y^2+Q}^\infty\frac{dv}{v^3}
=\frac{\pi}{2(y^2+Q)^2},\\
\int_0^\infty\frac{y\,dy}{(y^2+Q)^2}
&=\frac12\int_Q^\infty\frac{dw}{w^2}=\frac1{2Q}.
\end{aligned}
\]
At a corner of the parameter triangle, $Q$ vanishes linearly in the sum of the two small parameters. For example, as $a,b\to0^+$, take $c\geq1/2$ and use $Q\geq \min(|z|^2,|1-z|^2)(a+b)/2$. The area of the strip $r_0<a+b<r_0+dr_0$ is $r_0\,dr_0$ to first order for $0<r_0<1$, so its factor $r_0$ cancels the possible inverse power. The two other corners obey the same estimate by permutation. The radial integrals are therefore finite after integrating out the parameter. Together with the factor two in Eq.~\eqref{eq:feynman-identity-main}, the two radial factors yield the prefactor $\pi/2$ in Eq.~\eqref{eq:box-main}. The bar in $\bar D_{1111}$ denotes the dimensionless box function in this normalization.

\subsubsection{Dilogarithm from Parameter Integration}

\noindent
One more change of variables explains why the dilogarithm occurs. The two parameters $a$ and $b$ range over a triangle. First, fix $s=a+b$ and let $t$ specify the fraction of $s$ carried by $b$. Thus, substitute $a=s(1-t)$ and $b=st$ with $0<s,t<1$. The Jacobian is $s$, and the quadratic denominator becomes $Q=s[sA+(1-s)B]$, where $A=t(1-t)$ and $B=(1-t)|z|^2+t|1-z|^2$. Integrating over $s$ gives
\begin{equation}
\bar D_{1111}(z,\bar z)=\int_0^1
\frac{\ln(B/A)}{(t-z)(t-\bar z)}\,dt,
\qquad B-A=(t-z)(t-\bar z).
\label{eq:box-single-parameter}
\end{equation}
For nonreal $z$, the two simple poles give
\[
\frac{1}{(t-z)(t-\bar z)}=\frac{1}{z-\bar z}
\left(\frac1{t-z}-\frac1{t-\bar z}\right).
\]
At either pole $\zeta\in\{z,\bar z\}$, the numerator splits as $\ln B-\ln t-\ln(1-t)$. All three affine factors can be treated by one antiderivative. For real $d_0,d_1$ with $d_0+d_1t>0$ on $0<t<1$ and $d_0+d_1\zeta\ne0$, the antiderivative on this open interval uses the dilogarithm $\operatorname{Li}_2$. We define it by $\sum_{m=1}^{\infty}z^m/m^2$ for $|z|<1$ and continue it off the cut $[1,\infty)$. Termwise differentiation gives $\operatorname{Li}_2'(z)=-\ln(1-z)/z$ with value $1$ at $z=0$. Hence,
\begin{align*}
\int\frac{\ln(d_0+d_1t)}{t-\zeta}\,dt
&=\ln(d_0+d_1\zeta)\ln(t-\zeta)\\
&\quad-\operatorname{Li}_2\!\left(
\frac{-d_1(t-\zeta)}{d_0+d_1\zeta}\right)+\text{constant}.
\end{align*}
The branches are continued together along the integration segment so that the derivative gives the real logarithm of each positive factor for $0<t<1$. For $|\zeta|>1$, the geometric series $1/(t-\zeta)=-\sum_{m=0}^\infty t^m/\zeta^{m+1}$ converges uniformly on $[0,1]$. Differentiating $\int_0^1t^s\,dt=1/(s+1)$ at $s=m$ gives $\int_0^1 t^m\ln t\,dt=-1/(m+1)^2$. Thus, $\int_0^1\ln t\,dt/(t-\zeta)=\operatorname{Li}_2(1/\zeta)$, which extends to nonreal $\zeta$ by analytic continuation. The substitution $t\mapsto1-t$ gives $-\operatorname{Li}_2(1/(1-\zeta))$ for the $\ln(1-t)$ integral.
\\

\noindent
For the remaining term, $B(\zeta)=\zeta(1-\zeta)\ne0$ because $B-A$ vanishes at either pole. Since $B(t)$ is affine, $w(t)=1-B(t)/B(\zeta)$ is proportional to $t-\zeta$. The identity $d\operatorname{Li}_2(w)/dw=-\ln(1-w)/w$ then gives the endpoint expression
\[
\int_0^1\frac{\ln B(t)}{t-\zeta}\,dt
=\Big[\ln B(\zeta)\ln(t-\zeta)
-\operatorname{Li}_2\!\left(1-\frac{B(t)}{B(\zeta)}\right)\Big]_{t=0}^{t=1}.
\]
Here, the brackets denote the value at one minus the value at zero, with branches continued along the integration segment so that $\ln B(t)$ is real. When $B$ is constant, the dilogarithm vanishes, and the same expression holds. Combining the two pole contributions gives the dimensionless scalar box~\cite{Alday:2014tsa},
\begin{align}
\bar D_{1111}(z,\bar z)
&=\frac{1}{z-\bar z}\Big\{2\operatorname{Li}_2(z)
-2\operatorname{Li}_2(\bar z)
\nonumber\\
&\hspace{13mm}+\ln(z\bar z)
\big[\ln(1-z)-\ln(1-\bar z)\big]\Big\}
=\frac{4\ii\mathcal B_{\mathrm{BW}}(z)}{z-\bar z},
\nonumber\\
\mathcal B_{\mathrm{BW}}(z)
&=\operatorname{Im}\operatorname{Li}_2(z)
+\ln|z|\arg(1-z).
\label{eq:box-dilog-main}
\end{align}
For nonreal $z$, we use the principal logarithm with argument in $(-\pi,\pi)$, and $\arg(1-z)=\operatorname{Im}\ln(1-z)$ on the chosen local branch. The real, single-valued combination $\mathcal B_{\mathrm{BW}}$ is the Bloch--Wigner dilogarithm. The cancellation of the endpoint terms can be seen by keeping just their imaginary parts. Define
\[
\ell_0=\ln|z|,\quad \ell_1=\ln|1-z|,\quad
L=\ln(1-z)-\ln(-z),\quad \phi=\operatorname{Im}L .
\]
Write $D(z)=\mathcal B_{\mathrm{BW}}(z)$ in this calculation. Differentiating its definition cancels the terms proportional to $d\ln|z|$ and gives
\[
dD(z)=\ell_0\,d\arg(1-z)-\ell_1\,d\arg z.
\]
Substitution shows that $D(1-z)+D(z)$ and $D(1/z)+D(z)$ have zero differential on each open half-plane. The first sum tends to zero as $z$ approaches $1/2$ from either half-plane. The second vanishes at $z=\pm\ii$ since complex conjugation reverses the sign of $D$. Thus, both substitutions reverse its sign. Using $\arg(1-1/z)=\phi$ and $\arg(1-1/(1-z))=-\phi$, we find
\begin{align*}
\operatorname{Im}\operatorname{Li}_2(1/z)&=-D(z)+\ell_0\phi,\\
-\operatorname{Im}\operatorname{Li}_2(1/(1-z))&=-D(z)+\ell_1\phi .
\end{align*}
For the $\ln B$ integral, put $w_j=1-B(j)/B(z)$ for $j=0,1$. When $\operatorname{Re}z\ne1/2$, these arguments satisfy
\[
w_0=\frac{1-z-\bar z}{1-z},\qquad
w_1=\frac{z+\bar z-1}{z},\qquad
w_0=\frac{\bar w_1}{\bar w_1-1}.
\]
The map $w\mapsto w/(w-1)=1-1/(1-w)$ is a composition of three sign reversals. Conjugation contributes a fourth, so $D(w_0)=D(w_1)$. Since $\arg(1-w_j)=-\arg B(z)$ and $\ln|w_0/w_1|=\ell_0-\ell_1$, the imaginary part of $\operatorname{Li}_2(w_0)-\operatorname{Li}_2(w_1)$ is $(\ell_0-\ell_1)\arg B(z)$. This cancels the term $\operatorname{Re}L\,\arg B(z)$ from $\ln B(z)L$, leaving $(\ell_0+\ell_1)\phi$. For $\operatorname{Re}z=1/2$, the same answer follows directly from constant $B$. Subtracting the two $\ln A$ contributions leaves $2D(z)$ as the imaginary part at the pole $z$. Subtracting the complex conjugate pole contribution therefore gives the numerator $4\ii D(z)$.
\\

\noindent
For a real cross ratio $x\notin\{0,1\}$, both numerator and denominator of Eq.~\eqref{eq:box-dilog-main} vanish. Set $z=x+\ii y$ and take $y\to0^+$. The Bloch--Wigner function vanishes at $y=0$ on all three real intervals. Using $d\operatorname{Li}_2(z)/dz=-\ln(1-z)/z$ and $\partial_y\arg(1-z)|_{0^+}=-1/(1-x)$ gives
\[
\bar D_{1111}(x,x)=2\left.\partial_y\mathcal B_{\mathrm{BW}}(x+\ii y)\right|_{0^+}
=-2\left(\frac{\ln|1-x|}{x}+\frac{\ln|x|}{1-x}\right).
\]
Complex conjugation gives the same limit from below. At $x=1/2$, for example, the box is $8\ln2$, and the odd kernel vanishes because its oriented determinant is zero. In the parameter integral in Eq.~\eqref{eq:box-single-parameter}, the apparent pole at $t=x$ for $0<x<1$ is also removable, since $B=A+(t-x)^2$ gives $\lim_{t\to x}\ln(B/A)/(t-x)^2=1/[x(1-x)]$ from both sides.

\subsubsection{Normalization of Even and Odd Kernels}

\noindent
We must now evaluate the original weights at the reference positions $(\infty,z,1,0)$. Put $w_1=R$ and divide the determinant and each of the three distance products built from the homogeneous $p$ vectors by $R^2$. We call the resulting quantities stripped after taking $R\to+\infty$. In the determinant, only the second row has a nonzero entry $\operatorname{Im}z$ in the second spatial column for nonreal $z$. Its cofactor is $-1/2$ in the stated row order. Thus, the stripped determinant is $-\operatorname{Im}z/2=-(z-\bar z)/(4\ii)$, which also vanishes as required for real $z$.
\\

\noindent
Each chord involving the first site gives $1/2$ after division by $R^2$. The other chord gives half the squared distance between its finite endpoints. The three stripped products are therefore $1/4$, $|z|^2/4$ and $|1-z|^2/4$ in order. For $1122$, we need the difference $(|1-z|^2-|z|^2)/4=(1-z-\bar z)/4$. Combining these factors with the stripped determinant gives
\[
T_+^{1122}=-\frac{(z-\bar z)^2}{16},\qquad
T_-^{1122}=\frac{\ii}{16}(z-\bar z)(1-z-\bar z).
\]
The other two pair patterns in the odd test follow by replacing the last factor by four times the stripped differences $\mathcal A-\mathcal C$ and $\mathcal B-\mathcal A$. Multiplication by $16\pi^3\bar D_{1111}$ gives the raw orbit kernels. With the normalizations $-1/384$ and $1/(96\ii\pi)$, respectively, the resulting kernels are
\begin{equation}
\begin{aligned}
\mu_+^{i_1i_2i_3i_4}
&=\frac{\pi^3}{384}(z-\bar z)^2\bar D_{1111}
(\delta_{12}\delta_{34}+\delta_{13}\delta_{24}
+\delta_{14}\delta_{23}),\\
\mu_-^{i_1i_2i_3i_4}
&=\frac{\pi^2}{96}(z-\bar z)\bar D_{1111}
\big[(1-z-\bar z)\delta_{12}\delta_{34}\\
&\hspace{24mm}+(z+\bar z-|z|^2)\delta_{13}\delta_{24}
+( |z|^2-1)\delta_{14}\delta_{23}\big].
\end{aligned}
\label{eq:dkk-kernels-main}
\end{equation}
Both kernels agree with the displacement sum rules specialized to four ambient dimensions~\cite{Drukker:2025dfm}. The dimension factors in this comparison can be tracked by contracting the normal indices. For ambient integer dimension $d\geq4$ and codimension $m=d-2$, let $B_1,B_2,B_3$ be the three products of Kronecker deltas in the displayed order. Summing each of the four normal indices from $1$ to $m$ in the product of two tensors gives, for $i,j\in\{1,2,3\}$, $B_i\cdot B_i=m^2$ and $B_i\cdot B_j=m$ for $i\ne j$. An equal pairing leaves two freely summed indices, whereas unequal pairings force all four indices to agree.
\\

\noindent
The matrix of these inner products, called the Gram matrix, therefore multiplies the vector $(1,1,1)$ by $m(m+2)$ and each vector of zero component sum by $m(m-1)$. The three odd polynomials in Eq.~\eqref{eq:dkk-kernels-main} sum to zero, placing their coefficient vector in the second subspace. Thus, the normal-channel factors in this convention are $48m(m+2)=384$ and $48m(m-1)=96$ for $d=4$, with the common $48$ supplied by the displacement sum-rule convention.
\\

\noindent
The raw even sphere reduction has prefactor $-\pi^3(z-\bar z)^2\bar D_{1111}$ multiplying the three normal pairings. In contrast, the raw odd reduction has prefactor $\ii\pi^3(z-\bar z)\bar D_{1111}$ multiplying the odd bracket. Comparing them with Eq.~\eqref{eq:dkk-kernels-main} fixes the conversion factors at distinct points. Whenever the change of variables is an absolutely convergent ordinary integral, it identifies the corresponding moments with $-\mathcal J_+/384$ and $\mathcal J_-/(96\ii\pi)$. The change of variables becomes singular at a collision. To extend the normalization to the geometric Ward class, we evaluate a representative that carries the anomaly and has an absolutely convergent integral.
\\

\noindent
Could two smooth weights give the same kernel at distinct points but act differently on a pair contact? Within the polynomial class used here, equal kernels fix the weights even at collisions. To see this, consider the difference of two Lorentz-invariant polynomial tests that are homogeneous of degree two in each null vector and give the same separated kernel. At generic nonreal $z$, the orbit factor is strictly positive, so the difference vanishes at the reference positions. Homogeneity and Lorentz invariance extend the equality to all generic configurations, and continuity extends it to the rest. The tests agree up to polynomials that vanish on the null cone. Thus, their restrictions to the sphere agree as smooth functions, including all derivatives sampled by contact terms. This determines how the weight acts on a given contact term. Determining the coefficient of that term in the shape derivative is a separate question. A distribution supported on collapsed triples still requires the original smooth pairing because the coordinates $(g,z)$ degenerate at such triples.

\subsection{Convergent Integral in Hyperbolic Space}
\label{subsec:sphere-convergence}

\noindent
To use the conversion factor when points approach one another, we need a case in which both descriptions can be evaluated. We construct a reference functional whose variation is the normal-frame anomaly and whose weighted integral converges absolutely, even near collisions. The first property allows comparison with a physical defect through Eq.~\eqref{eq:ward-matching-sphere-main}. The second justifies changing variables to the separated positions in the reference integral. In this way, we fix the scale of the response, a procedure we call calibration. The extra radial coordinate below serves as an integration variable. We use the filling to compute the conversion between two normalizations. The physical defects themselves need no gravitational description.
\\

\noindent
For a small deformation of the round boundary surface, let $\mathfrak M\subset H^5$ be its perturbative minimal filling, reducing to $H^3$ at zero deformation. Here, $H^d$ is unit-radius $d$-dimensional hyperbolic space, whose conformal boundary is $S^{d-1}$. A minimal filling is a three-dimensional surface that spans the prescribed boundary and is stationary under interior variations of its volume. In geometric terms, its mean-curvature vector vanishes. We need only its expansion about the equator. The normal connection of this filling defines the source functional
\begin{equation}
W_{\mathrm{cal}}=\frac{\ii b_N}{2\pi}
\int_{\mathfrak M}\Omega_N\wedge d\Omega_N.
\label{eq:calibration-main}
\end{equation}
The three-form $\Omega_N\wedge d\Omega_N$ is the Abelian Chern--Simons form. Its gauge variation is an exterior derivative. Explicitly, Stokes' theorem gives
\begin{equation}
\delta W_{\mathrm{cal}}
=\frac{\ii b_N}{2\pi}\int_{\mathfrak M}d(\lambda_Nd\Omega_N)
=\frac{\ii b_N}{2\pi}\int_{\partial\mathfrak M}\lambda_NF_N,
\label{eq:calibration-descent-main}
\end{equation}
where the orientation is chosen so that $\partial\mathfrak M=\Sigma$. The curvature on the right is the restriction of the filling curvature. We identify its connection below with that of the bent surface at the order entering the cubic descent in Eq.~\eqref{eq:descent-convention}. The connection starts quadratically in the graph field. Consequently, the quartic integrand is $\Omega_N^{(2)}\wedge d\Omega_N^{(2)}$, and corrections to the linear filling solution enter only at higher degree. For each of the four boundary profiles, we solve a linear equation in the interior with that prescribed boundary value. This is a Dirichlet problem. All four solutions enter one integral evaluated at a common interior point. The four boundary positions remain independent.
\\

\noindent
Ambient conformal maps extend to isometries of the filling. A normal rotation induced by the map changes the action by the boundary expression above, which is local in the shape and the rotation angle. It cannot alter the transformation of the kernel at four distinct points. In the ball coordinates $(X,V^1,V^2)$, with $X\in B^3$ and $V^i$ the two graph heights, the relevant terms are
\begin{align}
\Omega_N^{(2)}&=\tfrac12\sum_{a=1}^3
(\partial_a V^1d\partial_a V^2-\partial_a V^2d\partial_a V^1),
\nonumber\\
W_{\rm cal}^{(4)}&=\frac{\ii b_N}{2\pi}\int_{\mathfrak M}
\Omega_N^{(2)}\wedge d\Omega_N^{(2)}.
\label{eq:calH3}
\end{align}
Here, the superscripts denote the degree in the boundary shape and $\partial_a=\partial/\partial X_a$ for $a=1,2,3$. The integral at fourth order can be evaluated on the unperturbed ball. To obtain the connection, start from the flat graph normals $N_i=(-\nabla_XV^i,\mathbf e_i)$, where $\mathbf e_i$ is the $i$th Cartesian unit vector of the height plane, $i=1,2$. Their inner products are $\delta_{ij}+C_{ij}$ with $C_{ij}=\nabla_XV^i\cdot\nabla_XV^j$. To second order, the orthonormal normals are $\widehat N_i=N_i-\tfrac12\sum_{j=1}^2 C_{ij}N_j$. Thus, to this order, $\widehat N_1\cdot d\widehat N_2=\nabla_XV^1\cdot d\nabla_XV^2-\tfrac12dC_{12}$, giving the antisymmetric expression above.
\\

\noindent
A common rescaling of the ambient metric leaves the normal connection unchanged. For a tangent vector $Y$, the additional derivative of a rescaled unit normal is proportional to $Y$ after subtracting the change of length. It has zero projection onto the other normal.
\\

\noindent
To derive the linear filling solution, take the ambient ball coordinates $(X,V^1,V^2)$, with $X\in B^3=\{X\in\mathbb R^3:|X|<1\}$ and $|V|^2=(V^1)^2+(V^2)^2$. Set $\sigma=(1-|X|^2)/2$. The hyperbolic metric induced on the graph is $(\sigma-|V|^2/2)^{-2}(\delta_{ab}+\sum_{i=1}^2\partial_aV^i\partial_bV^i)$, with $a,b=1,2,3$. On each interior ball $|X|<\rho$ with $0<\rho<1$, the quadratic term in the graph area is
\[
\mathrm{Area}_{\rho}^{(2)}[V]=\frac12\sum_{i=1}^2\int_{|X|<\rho}d^3X\,
\sigma^{-3}\left(|\nabla_X V^i|^2+\frac{3}{\sigma}(V^i)^2\right).
\]
The second term comes from expanding the ambient conformal factor in the three-dimensional volume element. For variations supported inside this ball, integration by parts gives the field equation without a boundary term. For either component $V$, it reads $\nabla_X\cdot(\sigma^{-3}\nabla_X V)=3\sigma^{-4}V$. Rescaling to the proper normal displacement $\Phi=V/\sigma$ and using $\nabla^2_{H^3}=\sigma^2\Delta_X+\sigma X\cdot\nabla_X$ gives
\[
\sigma\Delta_X(\sigma\Phi)+3X\cdot\nabla_X(\sigma\Phi)-3\sigma\Phi
=(\nabla^2_{H^3}-3)\Phi=0 .
\]
Here, one uses $\nabla_X\sigma=-X$, $\Delta_X\sigma=-3$ and $2\sigma+|X|^2=1$ to combine the terms without derivatives of $\Phi$. This is the linear normal-deformation or Jacobi equation. Here, $\nabla_X$ and $\Delta_X$ are the Cartesian gradient and Laplacian.
\\

\noindent
For a boundary point $n\in S^2$, introduce the positive function $\mathcal P_n(X)=(1-|X|^2)/|X-n|^2$. Put $L=|X-n|^2$ and observe that $2X\cdot(X-n)=L-2\sigma$. Differentiating $\ln(2\sigma)-\ln L$ in the three Cartesian directions gives
\begin{align*}
G:=\nabla_X\ln \mathcal P_n&=-\frac{X}{\sigma}-\frac{2(X-n)}{L},&
\Delta_X\ln \mathcal P_n&=-\frac{3}{\sigma}-\frac{|X|^2}{\sigma^2}-\frac{2}{L}.
\end{align*}
The identity for $X\cdot(X-n)$ cancels the $1/L$ terms in both hyperbolic derivatives,
\[
|\nabla_{H^3}\ln \mathcal P_n|^2=\sigma^2|G|^2=|X|^2+2\sigma=1,
\qquad
\nabla^2_{H^3}\ln \mathcal P_n=\sigma^2\Delta_X\ln \mathcal P_n+\sigma X\cdot G=-2.
\]
By the chain rule, $\nabla^2_{H^3}\mathcal P_n^s=s(s-2)\mathcal P_n^s$ for real $s$. Of the two roots $s=-1,3$ of $s(s-2)=3$, only $s=3$ makes $\sigma \mathcal P_n^s$ tend to zero as $X$ approaches any boundary point other than $n$. This choice solves the Jacobi equation and gives the required boundary dimension $\Delta_D=3$. Multiplying by $\sigma$ to recover $V$ and normalizing the boundary integral as derived below gives
\begin{equation}
V(X)=\int_{S^2} K(X,n)v(n)d\Omega_n,\qquad
K(X,n)=\frac{(1-|X|^2)^4}{8\pi |X-n|^6}.
\label{eq:ballK}
\end{equation}
Here, $v$ is the specified boundary value of that normal component. The source kernel in the integrand is $\sigma \mathcal P_n^3/(4\pi)$. Write $V_f$ for its graph solution with boundary profile $f$.
\\

\noindent
The constant and degree-one boundary profiles determine the normalization of the modes used for the rotation test. To compute their images, rotate $X$ to $(0,0,r)$ with $0\leq r<1$ and set $u=n_3$. Integrating the azimuthal angle gives $2\pi\,du$ in the sphere area, while $|X-n|^2=1+r^2-2ru$. For independent real parameters $s>|t|$, the elementary integral and its two derivatives are
\begin{align}
\int_{-1}^1\frac{du}{(s-tu)^2}&=\frac{2}{s^2-t^2},\nonumber\\
\int_{-1}^1\frac{du}{(s-tu)^3}&=\frac{2s}{(s^2-t^2)^2},
&\int_{-1}^1\frac{u\,du}{(s-tu)^3}&=\frac{2t}{(s^2-t^2)^2}.
\label{eq:filling-profile-normalization}
\end{align}
The second line follows by applying $-\tfrac12\partial_s$ and $\tfrac12\partial_t$ to the first. Substituting $s=1+r^2$ and $t=2r$ gives $s^2-t^2=(1-r^2)^2$. Multiplying by the prefactor $(1-r^2)^4/4$ from the graph kernel and the azimuthal integral yields $V_1=(1+r^2)/2$ and $V_{n_3}=r$. The two transverse coordinate profiles integrate to zero by azimuthal symmetry. Rotating the axis back gives $V_{n_A}(X)=X_A$ for each Cartesian component $A=1,2,3$.
\\

\noindent
Fix $n_0\in S^2$ and take $X=r n_0$ with $r\to1^-$. Outside any fixed cap about $n_0$, the positive kernel vanishes as $O((1-r)^4)$. Its total integral $V_1$ tends to one, so its weight concentrates inside every such cap. For a smooth boundary profile $f$, the integral therefore approaches $f(n_0)$. Uniqueness among graph fields smooth in the interior and continuous on the closed ball follows from the field equation. A difference with zero boundary value can attain a positive maximum only in the interior, where $\nabla_X V=0$ and $\Delta_XV\leq0$ contradict the positive term $3\sigma^{-4}V$ on the right of the divergence equation. Applying the same argument to its negative excludes a negative minimum.

\subsubsection{Boundary Slope and Induced Connection}

\noindent
The boundary estimate follows directly from this kernel. Write $K(X,n)$ for the factor multiplying $v(n)$ in Eq.~\eqref{eq:ballK} and set $y=1-|X|\in(0,1/2)$ and $\widehat X=X/|X|$. For insertion labels $j=1,2,3,4$, define $R_j=\max(y,|n_j-\widehat X|)$ and order the labels so that $R_1\le R_2\le R_3\le R_4$. The identity $|X-n_j|^2=y^2+(1-y)|n_j-\widehat X|^2$ gives
\begin{equation}
|\partial_X^kK(X,n_j)|\lesssim y^{4-k}R_j^{-6},
\qquad k=0,1,2.
\label{eq:calibrator-kernel-bound-main}
\end{equation}
Here, $\partial_X^k$ denotes any Cartesian derivative of total order $k$, and $\lesssim$ suppresses a finite constant independent of $y$ and the insertion positions. Each derivative of the numerator costs at most one inverse power of $y$. Each derivative of the denominator costs one inverse power of $|X-n_j|$, which is bounded by a constant times $y^{-1}$.
\\

\noindent
To control two derivatives of $V$ near the boundary, put $r=|X|$, $y=1-r\in(0,1/2)$, $\widehat X=X/r$ and $s=|n-\widehat X|$. At the evaluation point, subtract from $v(n)$ the function $v(\widehat X)+\nabla_{S^2}v(\widehat X)\cdot n$. This subtraction matches both the value and tangent gradient at $\widehat X$ and leaves a remainder bounded by a constant times $s^2$. Hold the chosen subtraction fixed when differentiating the kernel. Its extension is a sum of the explicit constant and linear solutions above, with uniformly bounded second derivatives. For the remainder, the kernel bound in Eq.~\eqref{eq:calibrator-kernel-bound-main} and the azimuthally integrated area $2\pi s\,ds$ give a bound proportional to
\[
y^2\int_0^2 \frac{s^3\,ds}{\max(y,s)^6}
=\frac14+y^2\int_y^2s^{-3}\,ds=\frac34-\frac{y^2}{8}.
\]
Thus, the Cartesian second derivatives remain bounded. The same filling determines which connection appears at its boundary. For the graph field with boundary profile $f$, the divergence equation reads in Cartesian coordinates
\begin{equation}
\sigma\Delta_{\mathbb R^3}V_f+3X\cdot\nabla_{\mathbb R^3}V_f-3V_f=0,
\qquad \left.\partial_r V_f\right|_{r=1}=f.
\label{eq:filling-boundary-slope}
\end{equation}
The bounded second derivatives ensure that the radial derivative has a limit. The Laplacian term therefore vanishes as $r\to1^-$, and the boundary equation gives $\partial_rV_f=f$ since $V_f|_{r=1}=f$. Taylor expansion gives $V_f(rn)=f(n)-(1-r)f(n)+O((1-r)^2)$. Combining this radial component with the tangential derivative of the boundary data gives the Cartesian slope $U_f=fn+\nabla_{S^2}f$, with the sphere gradient viewed as a tangent vector in $\mathbb R^3$.
For profiles $f,g$ in the two normal directions, the bilinear connection restricts to $(U_f\cdot dU_g-U_g\cdot dU_f)/2$ by the graph-frame expansion in Eq.~\eqref{eq:normal-frame-expansion-main}, now with three graph coordinates. The ambient conformal factor leaves this normal connection unchanged because its extra term in the derivative of a rescaled unit normal points along the tangent.
\\

\noindent
The boundary connection also involves a tangential derivative of the slope. To justify the order of limits, let $R_t$ be a one-parameter family of rotations of $\mathbb R^3$ with $R_0=\mathbf1$, and write $\mathcal L$ for the derivative at $t=0$ of $f(R_t n)$. By invariance of $K(X,n)$ under a common rotation and by changing the integration variable in Eq.~\eqref{eq:ballK},
\[
V_f(R_t X)=V_{f\circ R_t}(X),\qquad \mathcal L V_f=V_{\mathcal L f}.
\]
The kernel reproduces the boundary value for each smooth profile, including $\mathcal Lf$ and its further angular derivatives. The radial derivative commutes with rotations, so Eq.~\eqref{eq:filling-boundary-slope} also gives $\partial_r V_{\mathcal L f}\to\mathcal L f$ as $r\to1^-$. Infinitesimal rotations span the tangent plane at every point. Consequently, the gradient and its tangential derivatives converge to $U_f$ and its tangential derivatives. Since the curvature of the bilinear connection contains only products of these first slope derivatives, the same argument gives its boundary value.
\\

\noindent
We can now obtain the cubic variation directly under the integral. Let $f$ be a tilt profile of normal polarization 1 and $g$ a profile of polarization 2. The solutions in Eq.~\eqref{eq:ballK} give $\delta_f\Omega_N^{(2)}=d(\partial_a V_g/2)$ for $f=n_a$, with $a=1,2,3$ fixed and no sum over $a$. For the constant profile $f=1$, they instead give $\delta_f\Omega_N^{(2)}=d(X\cdot\nabla V_g/2-V_g)$. The boundary values of the corresponding parameters are $(n_a g+\nabla_{S^2,a}g)/2$ and $-g/2$, where $\nabla_{S^2,a}$ is the ambient Cartesian component of the tangent gradient. The variation of $\Omega_N^{(2)}\wedge d\Omega_N^{(2)}$ is consequently exact. Stokes' theorem gives the same normal boundary variation that enters the normal-current computation below.

\subsubsection{Contributions from Thin Boundary Layers}

\noindent
Convergence for each smooth boundary profile alone does not justify exchanging the order of integration. Four boundary points can approach the same interior point as it moves toward the boundary. We must therefore bound the product of all four kernels with the actual weight $T_-$, before integrating against individual profiles. In the determinant $E$, subtracting its first row from the other three gives $|E|\lesssim R_2R_3R_4^2$, because tangent-row differences are linear in distance and radial-row differences are quadratic. Each chord product in $T_-$ is bounded by $R_3^2R_4^2$, so $|T_-|\lesssim R_2R_3^3R_4^4$. The vertex $\Omega_N^{(2)}\wedge d\Omega_N^{(2)}$ differentiates its four kernels to orders $(1,2,2,2)$, and its differential-form integral introduces no additional hyperbolic volume factor.
\\

\noindent
To integrate these bounds, group boundary distances into shells $R_j\simeq2^{m_j}y$ with integers $0\le m_1\le m_2\le m_3\le m_4$. The symbol $\simeq$ means equality up to fixed factors independent of the shell. For an angular distance $\theta\in[0,\pi]$, the chord length is $\rho=2\sin(\theta/2)$, so the azimuthally integrated measure is $2\pi\sin\theta\,d\theta=2\pi\rho\,d\rho$. Each shell of chord radius comparable to $R_j$ thus has area bounded by a constant times $R_j^2$. The same bound holds for the innermost cap $\rho\le y$. For derivative orders $k_j$ given by any permutation of $(1,2,2,2)$, Eq.~\eqref{eq:calibrator-kernel-bound-main} supplies the product
\[
\prod_{j=1}^4\frac{y^{4-k_j}}{R_j^6}
=y^{16-7}\prod_{j=1}^4 R_j^{-6}.
\]
The four shell areas replace each exponent $-6$ by $-4$. With $y=1-|X|$ and reversed radial integration limits, the bulk radial measure is $(1-y)^2\,dy\le dy$. Multiplying by the test bound gives the following estimate per unit radial increment,
\begin{equation}
y^9\left(\prod_{j=1}^4R_j^{-4}\right)R_2R_3^3R_4^4
=y^9R_1^{-4}R_2^{-3}R_3^{-1}
\lesssim y\,2^{-4m_1-3m_2-m_3}.
\label{eq:calibrator-shell-bound-main}
\end{equation}
The shell indices satisfy
\[
0\le m_1\le m_2\le m_3\le m_4\le M(y),
\qquad M(y)=\left\lceil\frac{\ln(2/y)}{\ln 2}\right\rceil.
\]
The ceiling $\lceil t\rceil$ is the least integer greater than or equal to the real number $t$. This upper limit includes every shell with bounded chord distance. Dropping the first three ordering constraints bounds their sum by
\begin{equation}
\sum_{m_1,m_2,m_3=0}^{\infty}2^{-4m_1-3m_2-m_3}
=\frac1{(1-2^{-4})(1-2^{-3})(1-2^{-1})}.
\end{equation}
The fourth index has at most $M(y)+1$ possible values. Its sum costs at most a factor proportional to $1+|\ln y|$. After the finite bulk angular integral, the radial tail satisfies
\begin{equation}
\int_0^\varepsilon y(1+|\ln y|)\,dy
=\varepsilon^2\left(\frac34-\frac12\ln\varepsilon\right)
\longrightarrow0,
\qquad 0<\varepsilon<\frac12,\quad\varepsilon\to0^+.
\label{eq:calibrator-tail-bound-main}
\end{equation}
At any finite radial cutoff, the differentiated functional has a smooth kernel. Absolute convergence lets us integrate in either order by Fubini's theorem. This estimate shows that the entire omitted boundary layer contributes a vanishing amount. No extra term is concentrated there as the cutoff goes to zero. Hence, for this representative, the normalized smooth pairing equals the ordinary separated integral against $\mu_-$~\cite{Drukker:2025dfm}. We can transfer this normalization to another functional by comparing their cubic Ward identities, even if the separated integral for the second functional diverges.

\subsection{Calibration with Normal Current}
\label{subsec:sphere-normal-calibration}

\noindent
We now calculate the same normal rotation response entirely on the surface. Each pair of bends changes the normal connection and can insert a current. The inverse Laplacian relates the two pair centers. On a closed sphere, a constant has zero Laplacian, so an inverse requires a convention for the constant part. Recall the sphere average $\langle f\rangle_{S^2}=(4\pi)^{-1}\int_{S^2}d\Omega\,f$. The inverse Laplacian removes the constant mode and is fixed by $\Delta\Delta^{-1}f=f-\langle f\rangle_{S^2}$ and $\langle\Delta^{-1}f\rangle_{S^2}=0$. A superscript $(q)$ on a functional denotes its homogeneous term of degree $q$, including its Taylor factor $1/q!$. For a pure normal anomaly, the relevant functional is
\begin{equation}
W_{N,\mathrm{odd}}^{(4)}
=\frac{\ii b_N}{2\pi}\int_{S^2}
(\Delta^{-1}\nabla^a\Omega_{N,a}^{(2)})\,d\Omega_N^{(2)}.
\label{eq:normal-functional-main}
\end{equation}
The divergence $\nabla^a\Omega_{N,a}^{(2)}$ has zero sphere average, so the inverse Laplacian in Eq.~\eqref{eq:normal-functional-main} is defined. Under $\Omega_N^{(2)}\mapsto\Omega_N^{(2)}+d\lambda_N$, the scalar in parentheses shifts by $\lambda_N$ minus its constant mode. The constant drops out because $\int_{S^2}d\Omega_N^{(2)}=0$ near the equator. This reproduces the pure normal anomaly.
\\

\noindent
The inverse Laplacian excludes the constant harmonic. More explicitly, choose orthonormal spherical harmonics $Y_{\ell m}$ with $\ell=0,1,2,\ldots$, $m=-\ell,-\ell+1,\ldots,\ell$, and $\Delta Y_{\ell m}=-\ell(\ell+1)Y_{\ell m}$. For a zero-mean scalar $f$,
\begin{equation}
\Delta^{-1}f
=-\sum_{\ell=1}^{\infty}\sum_{m=-\ell}^{\ell}
\frac{f_{\ell m}}{\ell(\ell+1)}Y_{\ell m},\qquad
f_{\ell m}=\int_{S^2}d\Omega\,\overline{Y_{\ell m}}\,f.
\end{equation}
The argument $\nabla^a\Omega_{N,a}^{(2)}$ has zero mean by integration by parts on the closed sphere. Only finitely many harmonics occur after contraction with the polynomial test, so the calculation below does not require exchanging conditionally convergent harmonic sums.
\\

\noindent
The unit normal in direction $i$ changes at first order by $-v^i n-\nabla^av^i\,\partial_a n=-U_{v^i}$ in the equatorial $\mathbb R^3$. Its inner product with the reference normal pair vanishes. Orthonormality fixes the symmetric second-order correction to that pair, while the graph frame sets its antisymmetric part to zero. This gives the bilinear connection needed for the fourth derivative.
\\

\noindent
For profiles $f$ in normal direction 1 and $g$ in normal direction 2, let $A=A_bdx^b$ be their bilinear normal connection, $H=\nabla^bA_b$ its divergence, and $F=*dA$ its curvature scalar, where $*$ is the Hodge star of the oriented round metric. On a two-form, it extracts the scalar multiplying the oriented area form, so $dA=F\,d\Omega$. For a local tangent basis $e_c=\partial_c n$ on the embedded unit sphere, differentiation gives $\partial_b U_f=f e_b+(\nabla_b\nabla^c f)e_c$. The radial terms from differentiating $fn$ and $\nabla_{S^2}f$ cancel. Substituting in the boundary connection gives the same one-form as orthonormalizing the bent surface normals,
\begin{align}
A_b(f,g)&=\frac12\bigl[g\nabla_bf-f\nabla_bg
+\nabla^af\nabla_b\nabla_ag
-\nabla^ag\nabla_b\nabla_af\bigr],\nonumber\\
H(f,g)&=\nabla^bA_b
=\frac12\bigl[g\Delta f-f\Delta g
+\nabla f\cdot\nabla\Delta g-\nabla g\cdot\nabla\Delta f\bigr],\nonumber\\
F(f,g)&=*dA
=\epsilon^{ab}(\nabla_a\nabla_cf)(\nabla_b\nabla^cg),
\label{eq:sphere-current-bilinears-main}
\end{align}
with $a,b,c=1,2$ summed and $\epsilon^{12}=1/\sqrt{\det(g_{ab})}$ in a positive chart. The Hessian of $f$ is the symmetric matrix of second covariant derivatives $\nabla_a\nabla_b f$. In the divergence, the Hessian products cancel under $f\leftrightarrow g$, and the Ricci-gradient terms cancel because $\nabla^b\nabla_b\nabla_a f=\nabla_a\Delta f+\nabla_a f$ on the unit sphere. The divergence of $g\,df-f\,dg$ leaves $g\Delta f-f\Delta g$, as displayed in $H$. In $dA$, the curvature commutator instead cancels the term $-df\wedge dg$ from the first two terms of $A$, leaving the displayed Hessian contraction. A pure-trace Hessian contributes zero to $F$ because it contracts a symmetric tensor with the orientation tensor. Thus, the quartic functional is obtained by substituting $\Omega_N^{(2)}=A(v^1,v^2)$ into Eq.~\eqref{eq:normal-functional-main}.
\\

\noindent
To relate this result to a geometric tilt, we derive the gauge shift required by this calibration. For $f^i(n)=K_i\cdot n$, the sphere gradient is $K_i-(K_i\cdot n)n$, so the slope $U_{f^i}=f^i n+\nabla_{S^2}f^i$ equals the constant $K_i$. By antisymmetry of the bilinear one-form $A$, inserting one tilt into either of its two profiles gives
\begin{equation}
A(f^1,v^2)+A(v^1,f^2)=d\lambda_N^{(1)},\qquad
\lambda_N^{(1)}=\tfrac12\bigl(K_1\cdot U_{v^2}-K_2\cdot U_{v^1}\bigr).
\label{eq:normal-tilt-calibrator-main}
\end{equation}
The superscript $(1)$ denotes the part linear in the bend. The curvature insertion vanishes because $d^2\lambda_N^{(1)}=0$, while the inverse Laplacian of the divergence insertion gives $\lambda_N^{(1)}-\langle\lambda_N^{(1)}\rangle_{S^2}$. The constant term integrates to zero against $dA(v^1,v^2)$ on the closed sphere. Hence, the cubic variation of Eq.~\eqref{eq:normal-functional-main} is precisely $\ii b_N/(2\pi)$ times $\int_{S^2}\lambda_N^{(1)}dA(v^1,v^2)$ for every smooth pair of bends. In the filling, $V_{f^i}=K_i\cdot X$ has the same constant Cartesian slope, so the boundary descent in Eq.~\eqref{eq:calibration-descent-main} uses this same angle.

\subsubsection{Polynomial Test on Coincident Pairs}

\noindent
Although the inverse Laplacian acts on infinitely many harmonics, only finitely many can contribute to this measurement. This is because $T_-$ is a polynomial of degree at most two at each site. We first express it as a finite sum of products of one-site functions. Then, we apply the two current insertions to those products. For this expansion, introduce
\begin{align}
L_0(n)&=1,\qquad L_A(n)=n_A\quad(A=1,2,3),\nonumber\\
\eta_0&=1,\qquad \eta_A=-1\quad(A=1,2,3),\nonumber\\
f_{AB}(n)&=L_A(n)L_B(n).
\label{eq:normal-poly-basis}
\end{align}
The four insertion labels $j=1,2,3,4$ are distinct from the basis labels $A,B$, each ranging independently over $0,1,2,3$. In the determinant expansion, $\pi$ runs over permutations of $(0,1,2,3)$ with sign $+1$ for an even number of interchanges and $-1$ for an odd number relative to that order. Each product of two chords can be combined directly with the determinant. Explicitly, let $\mathrm{S}_4$ be the group of the 24 permutations just described. Then,
\begin{equation}
E=\sum_{\pi\in\mathrm{S}_4}\operatorname{sgn}(\pi)
\prod_{I=1}^4L_{\pi_I}(n_I),\qquad
s_{IJ}=\sum_{A=0}^3\eta_A L_A(n_I)L_A(n_J).
\label{eq:sphere-finite-expansion-main}
\end{equation}
In particular,
\begin{equation}
E s_{14}s_{23}=\sum_{\pi\in\mathrm{S}_4}\sum_{A,B=0}^3
\operatorname{sgn}(\pi)\eta_A\eta_B\,
f_{\pi_1 A}(n_1)f_{\pi_2 B}(n_2)f_{\pi_3 B}(n_3)f_{\pi_4 A}(n_4).
\label{eq:normal-poly-expansion}
\end{equation}
The other product follows by exchanging the chord indices at sites 3 and 4, keeping the determinant fixed. Each shape leg contains harmonics of degree at most two.
\\

\noindent
The needed sphere derivatives follow directly from the orthogonal projector $P_n=\mathbf 1-nn^{\mathsf T}$. If $\partial f$ and $\partial\partial f$ denote the Cartesian gradient and Hessian of a polynomial extension of $f$ away from $S^2$, then
\begin{align}
\nabla f&=P_n\partial f,
&
\nabla\nabla f
&=P_n(\partial\partial f)P_n-(n\cdot\partial f)P_n,
\nonumber\\
\Delta f&=\operatorname{tr}(P_n\partial\partial f)
-2n\cdot\partial f.
\label{eq:normal-poly-derivatives}
\end{align}
To obtain the second identity, differentiate $\nabla f=P_n\partial f$ along any tangent vector $v$ at $n^2=1$ and project again. The derivative of the projector is $-vn^{\mathsf T}-nv^{\mathsf T}$. $P_n$ kills the second term, and the first contributes $-(n\cdot\partial f)v$. Tracing over the two tangent directions gives the third identity. In particular, $\nabla_a\nabla_b L_A=-g_{ab}L_A$ and $\Delta L_A=-2L_A$ for $A=1,2,3$. Both derivatives of $L_0$ vanish. For two individual harmonics satisfying $\Delta f=-\lambda_f f$ and $\Delta g=-\lambda_g g$, Eq.~\eqref{eq:sphere-current-bilinears-main} simplifies to
\begin{align}
H(f,g)&=\tfrac12(\lambda_g-\lambda_f)
(fg-\nabla f\cdot\nabla g),\nonumber\\
F(f,g)&=\epsilon^{ab}(\nabla_a\nabla_cf)(\nabla_b\nabla^cg).
\label{eq:normal-poly-operators}
\end{align}
For a quadratic product $n_A n_B$ with $A,B>0$, separate the constant $\delta_{AB}/3$ from the degree-two harmonic $n_A n_B-\delta_{AB}/3$ before using this simplification. Equal harmonic degrees give zero in $H$, and a constant or degree-one harmonic in either slot gives zero in $F$.
\\

\noindent
Consider first the normal-index component $(1,1,2,2)$. Its test is $E(s_{14}s_{23}-s_{13}s_{24})$. In one of the four assignments arising from the two bilinear connections, $H$ acts on shape legs $1,3$ at a center $n$, and $F$ acts on legs $2,4$ at a center $m$. Writing $u=n\cdot m$, the two chord products give the finite sums
\begin{align}
K_{14|23}(u)
&=\sum_{\pi\in\mathrm{S}_4}\sum_{A=0}^3\sum_{B=0}^3
\operatorname{sgn}(\pi)\eta_A\eta_B\,
H(f_{\pi_1 A},f_{\pi_3 B})(n)\,
F(f_{\pi_2 B},f_{\pi_4 A})(m)
\nonumber\\
&=16u(3u^2-1),
\label{eq:normal-poly-KC}\\
K_{13|24}(u)
&=\sum_{\pi\in\mathrm{S}_4}\sum_{A=0}^3\sum_{B=0}^3
\operatorname{sgn}(\pi)\eta_A\eta_B\,
H(f_{\pi_1 A},f_{\pi_3 A})(n)\,
F(f_{\pi_2 B},f_{\pi_4 B})(m)
\nonumber\\
&=64u.
\label{eq:normal-poly-KB}
\end{align}
The identities $\nabla_a\nabla_b n_j=-g_{ab}n_j$ and $\nabla n_j\cdot\nabla n_k=\delta_{jk}-n_j n_k$ reduce the sum to elementary products. In particular, $\Delta L_A=-2L_A$ for $A=1,2,3$, whereas the derivatives of $L_0$ vanish. With $j,k,l,p,q$ Cartesian labels in $\{1,2,3\}$, some useful intermediate contractions are
\begin{align}
H(1,n_j)&=n_j,\nonumber\\
H(n_p,n_j n_q)&=6n_p n_j n_q-2\delta_{pj}n_q-2\delta_{pq}n_j-\delta_{jq}n_p,\nonumber\\
\sum_{k,l=1}^3\epsilon_{jkl}F(m_km_q,m_lm_p)
&=4m_j(\delta_{pq}-m_p m_q).
\label{eq:sphere-bilinear-entries}
\end{align}
For example, $\Delta(n_j n_q)=2\delta_{jq}-6n_j n_q$ gives the second line upon substitution in Eq.~\eqref{eq:sphere-current-bilinears-main}. The last line uses $\epsilon_{123}=1$ and the traceless parts of the two Hessians.
\\

\noindent
The sums simplify because $F$ depends only on the traceless parts of the Hessians. At $m=(0,0,1)$, only the tangential quadratic monomials in this basis have a nonzero traceless part of the Hessian. Writing $L_f=f_{xx}-f_{yy}$ and $M_f=f_{xy}$ for their Cartesian derivatives gives $F(f,g)=L_fM_g-M_fL_g$ there. The three polynomials $x^2,xy,y^2$ yield $(L_f,M_f)=(2,0),(0,1),(-2,0)$. Thus, the last sum in Eq.~\eqref{eq:sphere-bilinear-entries} gives $4$ when $j=3$ and $p=q\in\{1,2\}$, and vanishes in the other components. Rotating the axes gives the stated projector for arbitrary $m$.
\\

\noindent
In the first sum, both $A$ and $B$ must be positive for $F$ to survive. In either sum, $\pi_2,\pi_4$ must be nonzero. Take $\pi=(0,k,j,l)$ first. Its sign is $-\epsilon_{jkl}$, and exchanging the first and third slots supplies an identical contribution after relabeling the summed chord indices. For $P_{pq}(m)=\delta_{pq}-m_p m_q$, this yields
\begin{align*}
K_{14|23}(u)
&=-8\sum_{j,p,q=1}^3 m_j P_{pq}(m)\,H(n_p,n_j n_q),\\
K_{13|24}(u)
&=-16\sum_{j=1}^3 m_j\left[
\sum_{p=1}^3 H(n_p,n_jn_p)-H(1,n_j)\right].
\end{align*}
The last term comes from $A=0$ in the second sum, with the opposite sign of $\eta_A$. Using Eq.~\eqref{eq:sphere-bilinear-entries}, we have
\begin{align*}
\sum_{p=1}^3 H(n_p,n_j n_p)&=-3n_j,\\
\sum_{p,q=1}^3 m_p m_q H(n_p,n_j n_q)&=(6u^2-2)n_j-3u m_j .
\end{align*}
Subtracting the second line from the first and contracting with $m_j$ gives $2u-6u^3$. In the second sum, the corresponding contraction is $-4u$. This gives the two polynomials in Eqs.~\eqref{eq:normal-poly-KC} and~\eqref{eq:normal-poly-KB}. Their difference is
\begin{equation}
K(u)=K_{14|23}(u)-K_{13|24}(u)=48u^3-80u .
\label{eq:sphere-finite-contraction-main}
\end{equation}
Rotational invariance permits these sums to be evaluated at $n=(0,0,1)$ and $m=(\sqrt{1-u^2},0,u)$ using Eq.~\eqref{eq:normal-poly-derivatives}. The square roots cancel because the result is an invariant polynomial in $u$. The other assignments exchange which two legs enter each bilinear. Their individual chord contributions are
\begin{equation}
\begin{array}{cc|cc|c}
\text{legs in }H&\text{legs in }F
&E s_{14}s_{23}&E s_{13}s_{24}
&E(s_{14}s_{23}-s_{13}s_{24})\\ \hline
(1,3)&(2,4)&48u^3-16u&64u&48u^3-80u\\
(1,4)&(2,3)&-64u&-48u^3+16u&48u^3-80u\\
(2,3)&(1,4)&-64u&-48u^3+16u&48u^3-80u\\
(2,4)&(1,3)&48u^3-16u&64u&48u^3-80u
\end{array}
\label{eq:normal-poly-assignments}
\end{equation}
Thus, each assignment has the same combined polynomial, even though the two chord contributions need not agree separately.
\\

\noindent
The inverse Laplacian can now be applied without a coordinate-space Green function. The Legendre polynomials are defined for $\ell=0,1,2,\ldots$ by Rodrigues' formula
\begin{equation}
P_\ell(u)=\frac1{2^\ell\ell!}
\frac{d^\ell}{du^\ell}(u^2-1)^\ell,\qquad -1\le u\le1.
\end{equation}
In particular, $P_0=1$, $P_1=u$, $P_2=(3u^2-1)/2$, and $P_3=(5u^3-3u)/2$, with $P_\ell(1)=1$. A zonal harmonic is a spherical harmonic invariant under rotations about the axis $n$. As a function of $m$, it depends only on $u=n\cdot m$. The Legendre differential equation $[(1-u^2)P_\ell'(u)]'+\ell(\ell+1)P_\ell(u)=0$ therefore gives
\begin{equation}
\Delta_m P_\ell(n\cdot m)=-\ell(\ell+1)P_\ell(n\cdot m),
\qquad
K_{14|23}=\frac{64}{5}P_1+\frac{96}{5}P_3,
\qquad K_{13|24}=64P_1.
\label{eq:normal-poly-legendre}
\end{equation}
There is no $\ell=0$ term, so the inverse has no zero-mode ambiguity. Since $\Delta_n P_\ell(n\cdot m)=\Delta_m P_\ell(n\cdot m)$, with $\Delta_n f(u)=(1-u^2)f''(u)-2u f'(u)$, we can invert the Laplacian in either variable. The original functional acts on $H$ at $n$. Since the two Laplacians agree on these functions, we can also perform the contraction by applying $\Delta_m^{-1}$ and then evaluating at the common center $m=n$. Therefore,
\begin{align}
(\Delta^{-1}K_{14|23})(1)
&=-\frac{64}{5\cdot2}-\frac{96}{5\cdot12}=-8,
\nonumber\\
(\Delta^{-1}K_{13|24})(1)&=-\frac{64}{2}=-32,
\nonumber\\
\bigl[\Delta^{-1}(K_{14|23}-K_{13|24})\bigr](1)&=24.
\label{eq:normal-poly-inverse}
\end{align}
The remaining integral over the common center gives $4\pi$ with the unnormalized sphere area measure. Equivalently, subtracting the two Legendre series before inverting gives
\begin{align}
48u^3-80u&=-\frac{256}{5}P_1(u)+\frac{96}{5}P_3(u),
\nonumber\\
\left.\Delta^{-1}(48u^3-80u)\right|_{u=1}
&=\frac{128}{5}-\frac85=24.
\label{eq:normal-calibration-polynomial-main}
\end{align}
At $u=1$, both Legendre polynomials equal one, but the inverse Laplacian multiplies them by different numbers. The order matters. We invert the Laplacian first and only then take the coincident value.
\\

\noindent
The same number $24$ has a useful interpretation in position space. The inverse Laplacian propagates the response from the center of one coincident pair to the center of the other. Its Green function, the kernel of this inverse with the constant mode removed, is
\[
G_{S^2}(n,m)=\frac{1}{4\pi}\bigg[1+\ln\!\left(\frac{1-n\cdot m}{2}\right)\bigg],
\qquad n\ne m.
\]
To derive it, set $u=n\cdot m$. Away from $m=n$, the derivative of $(1-u^2)\partial_u\ln(1-u)$ is $-1$. Near $m=n$, let $\theta$ denote the angular distance between the points. Since $1-\cos\theta=\theta^2/2+O(\theta^4)$, the outward derivative of the kernel on a small circle is $1/(2\pi\theta)+O(\theta)$. Multiplication by the circumference $2\pi\sin\theta$ gives unit flux as $\theta\to0^+$. Thus, $\Delta_m G_{S^2}=\delta_{S^2}(n,m)-1/(4\pi)$. With $t=(1-u)/2$, the angular average of the logarithm is $\int_0^1\ln t\,dt=-1$, which fixes the additive constant.
\\

\noindent
For one assignment of the four legs, the bilinear terms in Eq.~\eqref{eq:normal-functional-main} give the integral of $G_{S^2}(n,m)H(n)F(m)$ over both centers. After contraction with the sphere test, $H(n)F(m)$ is replaced by $K(u)$. Holding $n$ fixed and integrating over the azimuth of $m$ gives
\[
\begin{aligned}
\int_{S^2}d\Omega_m\,G_{S^2}(n,m)K(n\cdot m)
&=\int_0^1 dt\,(1+\ln t)K(1-2t),\\
K(1-2t)&=-32-128t+576t^2-384t^3 .
\end{aligned}
\]
The polynomial has zero mean. For integers $j=0,1,2,3$, integrating by parts gives $\int_0^1t^j\ln t\,dt=-1/(j+1)^2$. Thus, the four terms give $32+32-64+24=24$. The logarithm at $t=0$ is integrable. In particular, evaluating the inverse at $u=1$ in Eq.~\eqref{eq:normal-poly-inverse} already includes the response at every angular separation of the two centers.
\\

\noindent
The overall multiplicity can be read directly from the fourth shape derivative. There are six normal-index assignments containing two indices equal to $1$ and two equal to $2$. Components with all four indices equal vanish for this normal-connection functional. For each assignment, the two shapes of each polarization can be distributed between the two bilinear connections in four ways, as displayed in Eq.~\eqref{eq:normal-poly-assignments}. Multiplying these factors by the coefficient of the quadratic current functional gives the raw normal pairing
\begin{equation}
\mathcal J_N
=6\times4\times24\times4\pi\times\frac{\ii b_N}{2\pi}
=1152\ii b_N.
\label{eq:normal-calibration-value-main}
\end{equation}
In particular, the normalized normal contribution is
\begin{equation}
\frac{\mathcal J_N}{96\ii\pi}=\frac{12b_N}{\pi}.
\label{eq:normal-poly-JN}
\end{equation}
This value includes the contributions supported on two coincident pairs, since we varied the two bilinear connections before performing the angular integrations. These factors arise from the actual fourth derivative, so we do not insert an additional $4!$ after the contraction.

\subsubsection{Normal Response to One Tilt}

\noindent
We can also obtain the same normalization from a single tilt. Eq.~\eqref{eq:single-sphere-tilt-main} replaces one of the four variations by the local change of frame. Hence, the calculation needs no inverse Laplacian. For a profile $g$ in direction 1 and profiles $h_1,h_2$ in direction 2, the coefficient after removing $\ii b_N/(4\pi)$ is
\[
(e_3\cdot U_{h_1})F(g,h_2)+(e_3\cdot U_{h_2})F(g,h_1).
\]
One factor comes from the linear angle in Eq.~\eqref{eq:normal-tilt-calibrator-main} and the other from the quadratic curvature. We can evaluate the curvature factor without choosing a local chart. For profiles $n^{\mathsf T}Qn$ and $n^{\mathsf T}Sn$ with real symmetric $3\times3$ matrices $Q,S$, the trace terms in their tangent Hessians drop out of $F$. The remaining terms are $2P_nQP_n$ and $2P_nSP_n$. Contraction of the common index leaves one projector $P_n=\mathbf1-nn^{\mathsf T}$ between the two matrices. Using the orientation tensor of the tangent plane gives
\[
\begin{aligned}
F(n^{\mathsf T}Qn,n^{\mathsf T}Sn)
&=4\sum_{i,j,k=1}^3\epsilon_{ijk}n_i(QP_n S)_{jk}\\
&=4\big[\chi(n;Q,S)-n\cdot(Qn\times Sn)\big].
\end{aligned}
\]
For $q=x^2-y^2$, we have $Qn=(x,-y,0)$. For $r=2xy$, the vector $Sn=(y,x,0)$ gives $\chi=2z$ and a triple product $z(x^2+y^2)$. For $h=x^2+y^2-2z^2$, the vector $Sn=(x,y,-2z)$ gives $\chi=0$ and a triple product $6xyz$. Thus, $F(q,r)=4z(1+z^2)$ and $F(q,h)=-12zr$. A degree-one leg has a pure-trace Hessian and gives zero curvature.
\\

\noindent
For a homogeneous polynomial $p$ of degree $d=0,1,2$, the projected gradient is $\partial p-d\,p\,n$, where $\partial p$ denotes the Cartesian gradient. Indeed, differentiating $p(\lambda n)=\lambda^d p(n)$ at $\lambda=1$ gives $n\cdot\partial p=d\,p(n)$. Consequently, $e_3\cdot U_p=\partial_z p+(1-d)zp$. In the three profile quartets, we obtain $e_3\cdot U_1=z$, $e_3\cdot U_h=-4z-zh$, and $e_3\cdot U_r=-zr$. At fixed $z$, the azimuthal average of $r^2$ is $(1-z^2)^2/2$. The resulting polynomials for the first two normal responses, divided by $\ii b_N$, are $4z^2(1+z^2)$ and $-14z^2-20z^4+18z^6$ before the final average $\tfrac12\int_{-1}^1 dz$. In particular, the second integrand comes from $-4z^2(4+h)(1+z^2)+12z^2r^2$. Integrating the powers of $z$ gives
\[
\mathbf d(W_{N,\mathrm{odd}}^{(4)})
=\ii b_N\left(\frac{32}{15},-\frac{128}{21},0\right).
\]
Its scalar product with $(16,-7,-24)$ is $1152\ii b_N/15$, so Eq.~\eqref{eq:normal-calibration-value-main} again fixes the overall factor $15$.
\\

\noindent
The one-tilt contraction can be evaluated using only two terms of the test. Write $a=n_2$, $b=n_3$, $c=n_4$ for the three remaining positions; let $e$ be the chosen unit tilt axis, and set $[p,q,r]=p\cdot(q\times r)$ for three Cartesian vectors. For the assignment in which $F$ acts on $a,c$, its Hessian contraction kills constants and linear profiles at either site. Thus, only terms quadratic in both $a$ and $c$ survive. These terms have even degree in $b$ as well, so the three remaining odd projections in the definition of $B$ vanish on them. The determinant is $E=[a,b,c]+[n_1,a,c]-[n_1,b,c]-[n_1,a,b]$. The chord difference is $a\cdot(c-b)+n_1\cdot(b-c)+(n_1\cdot c)(a\cdot b)-(n_1\cdot b)(a\cdot c)$. In their product, retain terms linear in $n_1$ and quadratic in both $a$ and $c$, then set $n_1=e$ for a unit tilt direction. The surviving terms are
\[
Q_0=[e,a,c](a\cdot c),\qquad
Q_2=[a,b,c]\big[(e\cdot c)(a\cdot b)-(e\cdot b)(a\cdot c)\big],
\]
where the subscript is the degree in $b$. Rotate the common evaluation point to $n=(0,0,1)$, so $e=(e_x,e_y,e_z)$ in the rotated axes. To evaluate the Hessian contraction, define $L_p=\partial_{p_x}^2-\partial_{p_y}^2$ and $M_p=\partial_{p_x}\partial_{p_y}$ for $p=a,c$. At the north pole, the trace terms drop out of $F$ by antisymmetry, leaving $L_aM_c-M_aL_c$. On a product $f(a)g(c)$, this is $(f_{xx}-f_{yy})g_{xy}-f_{xy}(g_{xx}-g_{yy})$. Application to the two polynomials gives
\[
(L_aM_c-M_aL_c)Q_0=8e_z,\qquad
(L_aM_c-M_aL_c)Q_2=4b_z(b_x e_x+b_y e_y+2b_z e_z).
\]
The two polynomials have degrees zero and two in $b$. Hence, $b\cdot\partial_b$ annihilates the first and doubles the second. For a polynomial $q(b)$, the last insertion is $e\cdot U_q=(e\cdot\partial_b q)+(e\cdot n)(q-b\cdot\partial_b q)$ at $b=n$, since the sphere gradient projects the Cartesian gradient to the tangent plane. The two terms therefore give $8e_z^2$ and $4|e|^2+4e_z^2$. Exchanging the two remaining legs of normal polarization 2 gives the same result, so the full density is $8+24(e\cdot n)^2$. Its sphere average is $16$ because $\langle(e\cdot n)^2\rangle_{S^2}=1/3$ for a unit vector. The multiplicity and measure in Eq.~\eqref{eq:single-sphere-tilt-main} now give $72\,[\ii b_N/(4\pi)]\,(4\pi)\,16=1152\ii b_N$, reproducing Eq.~\eqref{eq:normal-calibration-value-main}.

\subsection{Calibration with Tangent Stress Tensor}
\label{subsec:sphere-tangent-calibration}

\noindent
Two bends can also create an insertion of the stress tensor by changing the metric. A second pair probes the correlation between the two regions. To compare its sign with the normal-current result, we must identify which of the two propagation directions contributes a positive gravitational anomaly in our orientation. We choose the oriented stereographic coordinate $w=x+\ii y$ used for the planar kernel. The two chiralities distinguish opposite directions of propagation along the surface after continuation to real time. In the Euclidean chart, their stress tensors depend, away from insertions, only on $w$ (holomorphic) or only on $\bar w$ (antiholomorphic). The coefficients fixing the strengths of their two-point functions are called central charges. We assign them $c_h=c_R$ and $c_{\bar h}=c_L$, respectively. To fix the sign in the convention of Eq.~\eqref{eq:descent-convention}, we use a fermion whose current and stress tensor have the same chirality.
\\

\noindent
In this chart, set $\partial=(\partial_x-\ii\partial_y)/2$ and $\bar\partial=(\partial_x+\ii\partial_y)/2$. A unit-charge holomorphic fermion has current correlator $\langle j(w)j(0)\rangle=1/w^2$. For $A=A_wdw+A_{\bar w}d\bar w$, the coupling $\ii A_{\bar w}j/\pi$ produces the nonlocal quadratic term
\[
W_{\rm nl}=-\frac{1}{2\pi^2}\int_{\mathbb C^2} d^2w\,d^2w'\,
\frac{A_{\bar w}(w)A_{\bar w}(w')}{(w-w')^2}.
\]
Take smooth sources and gauge parameters of compact support in this chart. The distribution $\delta^{(2)}$ evaluates a test function at the origin. With $1/w^2$ defined distributionally as $-\partial(1/w)$, the Cauchy identity $\bar\partial(1/w)=\pi\delta^{(2)}(w)$ gives $\bar\partial(1/w^2)=-\pi\partial\delta^{(2)}(w)$. Under $A\mapsto A+d\lambda$, the two variations of the symmetric integral are equal. Writing $\bar\partial_w$ for the derivative in the first argument and integrating by parts gives
\[
\begin{aligned}
\delta W_{\rm nl}
&=\frac{1}{\pi^2}\int_{\mathbb C^2} d^2w\,d^2w'\,
\lambda(w) A_{\bar w}(w')\,\bar\partial_w\frac{1}{(w-w')^2}\\
&=-\frac1\pi\int_{\mathbb C} d^2w\,\lambda(w)\partial A_{\bar w}(w).
\end{aligned}
\]
In the second line, $\partial_w$ acts on the first argument of the delta function. Integrating over $w'$ first gives $\partial_w A_{\bar w}(w)$ with no further sign. A local term $W_{\rm loc}=-(2\pi)^{-1}\int_{\mathbb C} d^2w\,A_w A_{\bar w}$ varies by
\[
\delta W_{\rm loc}=\frac{1}{2\pi}\int_{\mathbb C}d^2w\,\lambda
(\partial A_{\bar w}+\bar\partial A_w).
\]
This cancels the symmetric combination of derivatives and leaves just the curl. Since $dw\wedge d\bar w=-2\ii\,d^2w$, we obtain
\[
\delta(W_{\rm nl}+W_{\rm loc})=
-\frac{1}{2\pi}\int_{\mathbb C} d^2w\,\lambda
(\partial A_{\bar w}-\bar\partial A_w)
=-\frac{\ii}{4\pi}\int_{\mathbb C}\lambda\,dA .
\]
Hence, the holomorphic fermion contributes $-1$ to the signed level $k_L-k_R$. The relative sign of the gauge and gravitational terms in the index polynomial fixes $b_T=(c_h-c_{\bar h})/24$ in the same orientation. Indeed, expanding the product of the Chern character and the spin genus gives the signed four-form
\[
I_4^{\rm hol}=-\left[\exp\left(\frac{dA}{2\pi}\right)
\left(1-\frac{p_1(T)}{24}+\cdots\right)\right]_4
=-\frac12\left(\frac{dA}{2\pi}\right)^2+\frac{e_T^2}{24}.
\]
The sign of the gauge term agrees with the variation just derived. A unit of holomorphic central charge contributes $+1/24$ to $b_T$, while the opposite chirality contributes $-1/24$. Thus, $c_h-c_{\bar h}=24b_T=-\kappa$ in this orientation.

\subsubsection{Metric Perturbation and Stress Two-Point Function}

\noindent
The induced metric is the Euclidean dot product of derivatives of $X(n)=(s n,v)$, with $s=(1-|v|^2)^{1/2}$. Since $n\cdot\partial_a n=0$, it equals $s^2 g_{ab}+\partial_a s\,\partial_b s+\sum_{i=1}^2\partial_a v^i\partial_b v^i$. The middle term begins at fourth order. With $g_{ab}$ the unit sphere metric and $a,b=1,2$, the quadratic perturbation is
\begin{equation}
h_{ab}=\sum_{i=1}^2\big(\nabla_av^i\nabla_bv^i-(v^i)^2g_{ab}\big).
\label{eq:metric-variation-main}
\end{equation}
At distinct points, the second metric derivative of $W$ is one quarter of the connected stress-tensor two-point function. Each metric-source insertion supplies a factor $1/2$. Since $h_{ab}=O(v^2)$, the nonlocal quartic term is the quadratic metric response
\begin{equation}
W_{T,\mathrm{nonlocal}}^{(4)}
=\frac18\int_{S^2}d\Omega_n\int_{S^2}d\Omega_m\,
h_{ab}(n)h_{cd}(m)
\langle T^{ab}(n)T^{cd}(m)\rangle_c,
\label{eq:stress-source-expansion-main}
\end{equation}
where $a,b,c,d=1,2$ are summed and the subscript $c$ means the connected correlator. The coefficient $1/8$ combines the quadratic Taylor factor $1/2$ with one metric-source factor $1/2$ at each insertion. The fourth-order metric perturbation multiplying a one-point function and local variations of the stress tensor contribute only local terms, which the sphere test annihilates. Thus, the odd quartic term is determined by the displayed separated stress-tensor two-point function.
\\

\noindent
The holomorphic stress tensor is normalized by $T(w)=-2\pi T_{ww}$ and $\langle T(w)T(0)\rangle=c_h/(2w^4)$, with the analogous antiholomorphic expression. For two pair centers with $u=n\cdot m$, the squared chord distance is $d^2=2(1-u)$. For $-1<u<1$, fix the first tangent vector along the shorter great circle oriented from $n$ to $m$. Writing $s=\sqrt{1-u^2}$, its tangent vectors at the two ends and the common second axis are
\[
e_1(n)=\frac{m-un}{s},\qquad e_1(m)=\frac{um-n}{s},\qquad
e_2(n)=e_2(m)=\frac{n\times m}{s}.
\]
The frames have the chosen orientation and are parallel transported along the circle. This means that their derivatives along the path have no tangent component. To identify the component multiplying the holomorphic stress correlation, use orthonormal Cartesian axes at a point. The coordinate vector $\partial_w$ has components $(1,-\ii)/2$ in flat coordinates. With $e_\pm=e_1\pm\ii e_2$, the bilinear dot products are $e_\pm\cdot e_\pm=0$ and $e_+\cdot e_-=2$. Thus, contracting $e_+^ae_+^b$ twice with $e_-/2$ gives one, while the same contraction with $e_-^ae_-^b$ gives zero. A pure trace also gives zero. In these axes, the traceless stress tensor therefore has coefficients $T_{ww}$ multiplying $e_+^ae_+^b$ and $T_{\bar w\bar w}$ multiplying $e_-^ae_-^b$, up to the metric conversion from the chart. Reflection interchanges the two products. Subtracting the reflected correlation and dividing by two gives the tangent-parity-odd stress kernel
\begin{align}
\langle T^{ab}(n)T^{cd}(m)\rangle_{c,\mathrm{odd}}
=\frac{c_h-c_{\bar h}}{16\pi^2d^4}
\big[&e_+^a(n)e_+^b(n)e_+^c(m)e_+^d(m)\nonumber\\
&-e_-^a(n)e_-^b(n)e_-^c(m)e_-^d(m)\big].
\label{eq:sphere-stress-helicity-main}
\end{align}
Indeed, $\langle T_{ww}T_{ww}\rangle=c_h/(8\pi^2w^4)$, and the odd projection supplies another factor $1/2$ after interchanging the two helicities. Rotate the stereographic chart so that $w_n=0$ and $w_m>0$ is real. The coordinate axes then follow the displayed frames at both ends. Each orthonormal stress insertion supplies a factor $h(w)^2$ for the metric $h(w)^{-2}|dw|^2$. Since $d^2=|w_n-w_m|^2/[h(w_n)h(w_m)]$, the coefficient in these frames is proportional to $d^{-4}$.
\\

\noindent
Here, helicity labels the sign of the rotation phase of a complex tensor component. This phase matters in the contraction. If we turn each first axis toward the second by an angle $\theta$, then $e_\pm'=\exp(\mp\ii\theta)e_\pm$. In the primed axes, the two coefficients in the stress kernel acquire the respective phases $\exp[\pm2\ii(\theta_n+\theta_m)]$. Even a common rotation through $\theta$ changes the first coefficient by $\exp(4\ii\theta)$. Parallel transport alone therefore leaves a phase to fix. Define $\partial_{I+}=e_+^a(n_I)\nabla_{I,a}$ for $I=1,2,3,4$. The relevant derivative is
{\tightaftersubstitution
\begin{equation}
H_+(u)=\left.\partial_{1+}\partial_{2+}\partial_{3+}\partial_{4+}
\big[E(s_{14}s_{23}-s_{13}s_{24})\big]
\right|_{n_1=n_2=n,\,n_3=n_4=m}
=-16\ii(1-u)^2.
\label{eq:sphere-stress-derivative-main}
\end{equation}}%
To obtain this expression directly, use $n=(0,0,1)$ and $m=(\sqrt{1-u^2},0,u)$, with $e_+(n)=(1,\ii,0)$ and $e_+(m)=(u,\ii,-\sqrt{1-u^2})$. Introduce four independent formal parameters $t_I$, $I=1,2,3,4$, and replace each $n_I$ by $n_I+t_Ie_+(n_I)$ in the determinant and chords. To see both coefficients, abbreviate $D=1-u$, $a=e_+(n)$ and $b=e_+(m)$. Subtract row one from row two and row three from row four in $E$. The two difference rows supply $t_2-t_1$ and $t_4-t_3$, respectively. The remaining scalar triple product is $a\cdot[(m-n)\times b]=2\ii D$. In each cross chord, the scalar products $a\cdot m=s$, $n\cdot b=-s$ and $a\cdot b=-D$ give
\[
s_{IJ}=D-st_I+st_J+Dt_It_J
=\begin{pmatrix}1&t_I\end{pmatrix}
\begin{pmatrix}D&s\\-s&D\end{pmatrix}
\begin{pmatrix}1\\t_J\end{pmatrix},
\quad I=1,2,\quad J=3,4 .
\]
The chord difference is the negative determinant of the matrix with entries $s_{IJ}$ in the indicated order. Factoring the determinant yields $(t_2-t_1)(t_4-t_3)$ times $-(D^2+s^2)=-2D$. Together, the two calculations give
\begin{align}
E&=2\ii(1-u)(t_2-t_1)(t_4-t_3),\nonumber\\
s_{14}s_{23}-s_{13}s_{24}
&=-2(1-u)(t_2-t_1)(t_4-t_3).
\label{eq:sphere-stress-factorization-main}
\end{align}
The product contains $(t_2-t_1)^2(t_4-t_3)^2$. Selecting the mixed term in each square supplies the factor $(-2)^2=4$. Thus, the coefficient at $t_1t_2t_3t_4$ is $-16\ii(1-u)^2$, proving Eq.~\eqref{eq:sphere-stress-derivative-main}. Only first derivatives at each site occur, so the linear displacements give exactly the required directional derivatives, and the negative complex direction gives the complex conjugate.
\\

\noindent
For each of the three unordered pairings of shape legs, the two assignments of the pair centers and the two symmetric derivatives at each metric insertion give $(1/8)\times2\times2\times2=1$ in Eq.~\eqref{eq:stress-source-expansion-main}. In the $12|34$ pairing, the explicit normal contraction is
\begin{align}
\sum_{i_1,\ldots,i_4=1}^2\delta_{12}\delta_{34}
(T_-)^{i_1i_2i_3i_4}
&=E\big[4(\mathcal C-\mathcal B)+2(\mathcal A-\mathcal C)
+2(\mathcal B-\mathcal A)\big]\nonumber\\
&=2E(\mathcal C-\mathcal B).
\label{eq:sphere-stress-normal-contraction-main}
\end{align}
Consequently, the three pairings supply the net factor six. The two helicities combine to give
\[
\frac{H_+(u)-\overline{H_+(u)}}{[2(1-u)]^2}=-8\ii .
\]
The ratio is constant even as $u\to1^-$, where the two pair centers meet. We still have to rule out an extra term supported exactly at $n=m$. The test vanishes to order eight at total coincidence. After taking the first four derivatives and restricting to two centers, every component vanishes at least as the fourth power of their separation. A two-dimensional singularity of degree $-4$ has local extension ambiguities through two derivatives of a delta function at the allowed engineering dimension. Indeed, the delta function has degree $-2$, and each derivative lowers that degree by one. Since a fourth-order zero survives after differentiation, the value and all first and second derivatives of the test vanish there. The contact ambiguity therefore drops out. For an invariant integrand, the first angular integral gives $4\pi$, and the second gives $2\pi\,du$ after integrating the azimuth. It follows that
\begin{align}
\mathcal J_T
&=6\frac{c_h-c_{\bar h}}{16\pi^2}\,8\pi^2
\int_{-1}^{1}du\,
\frac{H_+(u)-\overline{H_+(u)}}{4(1-u)^2}
\nonumber\\
&=-48\ii(c_h-c_{\bar h})=-1152\ii b_T.
\label{eq:tangent-calibration-value-main}
\end{align}
We use the same chirality convention, tangent orientation and complex coordinate in both calculations. The normal current gives $+1152\ii b_N$, and the tangent stress tensor gives $-1152\ii b_T$. For equal frame coefficients, these two contributions cancel.

\subsection{Even Response from Trace Anomaly}
\label{subsec:sphere-trace-calibration}

\noindent
The even measurement gives a shape and its mirror image equal weight through $T_+$. The two chiralities now contribute with the same sign. In particular, a theory with equal central charges can have a nonzero even response although its gravitational anomaly vanishes. The change in intrinsic curvature determines this response. Consider a decoupled nonchiral surface CFT with $c_L=c_R=c$ on a round unit four-sphere. Take $W=\ln Z$ such that $\delta_\sigma W=\gamma_c\int_{S^2}d^2x\sqrt{\det g}\,R\sigma$ with $\gamma_c=c/(24\pi)$. In the graph $X(n)=(\sqrt{1-v^2}\,n,v)$ over the equatorial unit $S^2$, the metric perturbation starts at $h_{ab}=\sum_{i=1}^2\nabla_a v^i\nabla_b v^i-v^2g_{ab}$. With $\mathrm{Area}[g]=\int_{S^2}d^2x\sqrt{\det g}$, the functional $W-\gamma_c\,\mathrm{Area}$ is stationary at the round sphere. On the sphere, a smooth change of coordinates (diffeomorphism) reduces the perturbation to a local rescaling $h_{ab}=2\sigma g_{ab}$ at this order. This means the sphere has no conformal moduli.
\\

\noindent
Here, a conformal modulus means a metric perturbation that remains after removing coordinate changes and local rescalings. To see why none remains, subtract the trace of the metric perturbation and write the traceless part generated by a small coordinate change $\xi$ as
\[
(L\xi)_{ab}=\nabla_a\xi_b+\nabla_b\xi_a-g_{ab}\nabla_c\xi^c .
\]
Write $h^0_{ab}=h_{ab}-g_{ab}h^c{}_c/2$. We seek a vector field $\xi$ that makes $t=h^0-L\xi$ orthogonal to every infinitesimal change $L\eta$. For each smooth vector field $\eta$, integration by parts gives
\[
\int_{S^2}d\Omega\,t^{ab}(L\eta)_{ab}
=2\int_{S^2}d\Omega\,t^{ab}\nabla_a\eta_b
=-2\int_{S^2}d\Omega\,(\nabla_a t^{ab})\eta_b .
\]
The desired condition is $\nabla^a t_{ab}=0$. On the unit sphere, commuting the two derivatives gives $\nabla^a\nabla_b\xi_a-\nabla_b\nabla^a\xi_a=\xi_b$, since the Ricci tensor equals the metric. Thus, the equation for $\xi$ is
\[
(\nabla^a\nabla_a+1)\xi_b=\nabla^a h^0_{ab}.
\]
To solve it, expand in the orthogonal eigenmodes of the vector Laplacian on the compact sphere. The integration identity with $t=L\eta$ shows that zero modes of the operator on the left are precisely the fields satisfying $L\eta=0$. For any such field, the same identity with $t=h^0$ shows that the source has zero projection on it. We can therefore divide by the eigenvalue on each remaining mode. The undetermined modes preserve angles and leave $L\xi$ unchanged.
\\

\noindent
In a conformal coordinate $w$, tracelessness gives $t_{w\bar w}=0$. The divergence equation reduces to $\bar\partial t_{ww}=0$ because the mixed connection coefficients vanish. Thus, $t_{ww}$ is holomorphic on the entire finite plane. In the reciprocal chart $u=1/w$, the tensor law gives $t_{ww}=(du/dw)^2t_{uu}=u^4t_{uu}$. Smoothness at $u=0$ implies that $t_{ww}$ decays at infinity. The decay and smoothness on every finite disk imply boundedness. A bounded function holomorphic on the whole complex plane is constant. Decay at infinity forces this constant to be zero. The complex conjugate component also vanishes, so the residual is zero. After subtracting the full coordinate change, the remaining trace can be absorbed in $\sigma$.
\\

\noindent
Since $R=2$ is constant, its variation under the coordinate change is $\xi^a\nabla_a R=0$. The absence of a gravitational anomaly for $c_L=c_R$ ensures that $W$ is unchanged under this coordinate change. Stationarity follows because the change of area under a local rescaling is $2\int_{S^2}d\Omega\,\sigma$, precisely the curvature integral at $R=2$. The linearized scalar curvature obeys $\delta R=2(-\Delta-2)\sigma$. Integration of the trace anomaly gives
\[
W^{(4)}=\gamma_c\,\mathrm{Area}^{(4)}
+\frac{\gamma_c}{4}\int_{S^2}d\Omega\,\delta R\,(-\Delta-2)^{-1}\delta R.
\]
Here, $\sigma$ is the infinitesimal Weyl factor in $g_{ab}\mapsto\exp(2\sigma)g_{ab}$, and the round scalar curvature is $R=2$. Along the path $g_t=\exp(2t\sigma)g$, $0\leq t\leq1$, the conformal transformation law reads $\sqrt{\det g_t}R[g_t]=\sqrt{\det g}(2-2t\Delta\sigma)$. Dividing by $\sqrt{\det g_t}$ and differentiating at $t=0$ gives $\delta R=-4\sigma-2\Delta\sigma$. Integration along the path, followed by integration by parts on the closed sphere, gives
\[
W[g_1]-W[g]=\gamma_c\int_0^1dt\int_{S^2}d\Omega\,\sigma(2-2t\Delta\sigma)
=\gamma_c\int_{S^2}d\Omega\,(2\sigma+|\nabla\sigma|^2).
\]
Write $g_\sigma=g_1$. The change in area is
\[
\mathrm{Area}[g_\sigma]-\mathrm{Area}[g]
=\int_{S^2}d\Omega\,(\exp(2\sigma)-1)
=\int_{S^2}d\Omega\,(2\sigma+2\sigma^2)+O(\sigma^3).
\]
Subtracting $\gamma_c$ times this change cancels the term linear in $\sigma$. Integrating the gradient term by parts gives the quadratic form $\gamma_c\int_{S^2}d\Omega\,\sigma(-\Delta-2)\sigma$. Since $\sigma$ starts at second order in the bend, this quadratic form first contributes at fourth order in the bend. Substituting $\sigma=\tfrac12(-\Delta-2)^{-1}\delta R$ on the subspace where the inverse exists gives the factor $\gamma_c/4$ above.
\\

\noindent
A harmonic of degree $\ell\in\{0,2,3,\ldots\}$ has inverse eigenvalue $[\ell(\ell+1)-2]^{-1}$. The degree-one modes are infinitesimal conformal coordinate transformations and lie in the kernel. To see why the inverse is unambiguous, take any of the three coordinate functions $n_A$ with $A=1,2,3$. On the closed sphere, integration by parts gives
\[
\int_{S^2}d\Omega\,n_A\delta R
=2\int_{S^2}d\Omega\,\sigma(-\Delta-2)n_A=0,
\]
because $\Delta n_A=-2n_A$. Thus, the curvature variation has no component along any excluded mode. Adding such a mode to the solution for $\sigma$ leaves the quadratic form unchanged.
\\

\noindent
To express the same response in terms of the heights, consider two orthonormal tangent vectors. For a surface in the unit sphere, the Gauss equation gives the intrinsic Gaussian curvature as one plus the sum of the determinants of its two second fundamental forms in this basis. The scalar curvature is twice the Gaussian curvature. For any symmetric $2\times2$ matrix $B$, twice its determinant equals $(\operatorname{tr}B)^2-\operatorname{tr}(B^2)$. The reference equator has zero second fundamental form. Each determinant is already quadratic in the entries, so to compute the change in intrinsic curvature at order two, we need only the first variations of those forms. They are the Hessians shifted by the round metric times the normal height, as in the tangent derivative of $U_f$ above. Hence,
\[
\delta R=\sum_{i=1}^2 r(v^i,v^i),\quad
r(f,g)=\operatorname{tr} B_f\operatorname{tr} B_g-B_f:B_g,\quad
B_{f,ab}=\nabla_a\nabla_b f+g_{ab}f .
\]
Here, $\operatorname{tr}B=g^{ab}B_{ab}$ and $B_f:B_g=g^{ac}g^{bd}B_{f,ab}B_{g,cd}$ with tangent indices running from 1 to 2. The sign of each second fundamental form cancels from the curvature.
\\

\noindent
The eighth-order zero of $E^2$ removes $\mathrm{Area}^{(4)}$, which contains at most four derivatives. Each normal pairing against the three tensors in $T_+$ gives $2(2+2)=8$ in codimension two. The two assignments of the centers, three pairings and two derivatives at each curvature insertion give $(\gamma_c/4)\times 2\times3\times 2^2\times8=48\gamma_c$. Using the basis in Eq.~\eqref{eq:normal-poly-basis}, the remaining angular factor from $E^2$ at $u=n\cdot m$ is
\[
H(u)=\sum_{\pi,\tau\in\mathrm{S}_4}\operatorname{sgn}(\pi\tau)
r(f_{\pi_1\tau_1},f_{\pi_2\tau_2})(n)\,
r(f_{\pi_3\tau_3},f_{\pi_4\tau_4})(m).
\]
The constant basis function $L_0$ makes this sum particularly simple. By the product rule,
\[
B_{f_{AB}}=(1-\mathbf 1_{A>0}-\mathbf 1_{B>0})L_A L_Bg
+dL_A\otimes dL_B+dL_B\otimes dL_A .
\]
Each indicator equals one when its index is positive and zero otherwise. Thus, $B_{f_{00}}=g$ and $B_{f_{0i}}=B_{f_{i0}}=0$ for $i=1,2,3$. Only permutations with zero in the same slot can contribute. The symmetry of $r$ and the exchange of the two centers give four equal contributions after contraction.
\\

\noindent
To evaluate one contribution, put the zero in the first slot. Let $i,j,k,p,q,s$ denote Cartesian indices from 1 to 3 and sum repeated indices. The remaining permutations yield
\begin{align*}
H(u)&=4\,U_{ip}(n)V_{ip}(m),\\
U_{ip}(n)&=r(1,f_{ip})(n)=2\delta_{ip}-4n_i n_p,\\
V_{ip}(m)&=\epsilon_{ijk}\epsilon_{pqs}r(f_{jq},f_{ks})(m).
\end{align*}
At $m=(0,0,1)$, in the orthonormal tangent basis, $B_{f_{11}}=\mathrm{diag}(2,0)$, $B_{f_{22}}=\mathrm{diag}(0,2)$ and $B_{f_{33}}=-\mathbf1$. The only nonzero off-diagonal basis pair has $B_{f_{12}}=B_{f_{21}}$ with both off-diagonal entries equal to one and diagonal entries equal to zero. This gives $V_{11}=V_{22}=2(-2-0)=-4$ and $V_{33}=2[4-(-2)]=12$. Rotational covariance gives $V_{ip}(m)=-4\delta_{ip}+16m_i m_p$ and hence
\[
H(u)=96-256u^2=\tfrac{32}{3}P_0(u)-\tfrac{512}{3}P_2(u).
\]
The two surviving harmonics have inverse eigenvalues $-1/2$ and $1/4$. The Green function is the integral kernel of $(-\Delta-2)^{-1}$ with the degree-one modes removed. At fixed $n$, the function $m\mapsto P_\ell(n\cdot m)$ has degree $\ell$. Acting with the inverse and evaluating at $m=n$ gives $P_\ell(1)/[\ell(\ell+1)-2]$ for $\ell=0,2$. Integration over $n\in S^2$ therefore contributes $4\pi/[\ell(\ell+1)-2]$ for each term. Thus, the unnormalized even pairing is
\[
\mathcal J_+=48\gamma_c(4\pi)\left[-\frac{16}{3}-\frac{128}{3}\right]
=-384c.
\]
For this theory, $d_1=0$ and the intrinsic Euler coefficient is $c$, which fixes the even-sphere normalization to $-1/384$.

\subsection{Relation between Sphere and Plane Measurements}

\noindent
We can now combine the two separate responses. Let $W_N^{[1]}$ denote the normal-current functional with $(b_T,b_N)=(0,1)$, and let $W_T^{[1]}$ denote the tangent stress functional with $(b_T,b_N)=(1,0)$. These are reference responses for small perturbations of the equator. Suppose that, for the defect of interest, the two frame rotations account for the projected tilt variation on the sphere as in Sec.~\ref{sec:geometry}. Then, subtracting $b_NW_N^{[1]}+b_TW_T^{[1]}$ from $W$ leaves zero cubic rotation anomaly in this channel. By Eq.~\eqref{eq:ward-matching-sphere-main}, the difference also has zero odd pairing. Linearity gives
\begin{align}
\mathcal J_-[W]
&=b_N\mathcal J_-[W_N^{[1]}]+b_T\mathcal J_-[W_T^{[1]}]
=1152\ii(b_N-b_T),\nonumber\\
a_-&=\frac{\mathcal J_-[W]}{96\ii\pi}
=\frac{12}{\pi}(b_N-b_T).
\label{eq:full-source-matching-main}
\end{align}
Dividing the sphere integral by $96\ii\pi$ normalizes the four-displacement sum rule~\cite{Drukker:2025dfm}. This divisor is the ratio $\ii\pi^3/(\pi^2/96)$ of the two odd kernel prefactors in the comparison with Eq.~\eqref{eq:dkk-kernels-main}. The hyperbolic calculation determines this ratio for a reference integral that converges at collisions and has a nonzero anomaly. The rotation identity in Eq.~\eqref{eq:ward-matching-sphere-main} then transfers the normalization to the full sphere response, including derivatives supported on two coincident pairs. The parity-even Weyl anomalies of the two functionals can differ because the rigid rotations used in this argument do not rescale lengths.
\\

\noindent
The normalization alone cannot tell us whether a calculation using only separated correlators gives the full answer. We use $M_\pm$ for the separated integrals after fixing three positions and taking a specified finite part, the constant term remaining after subtracting the singular terms. Subtraction of poles in such an integral does not specify the response to changing two sources at the same point. Determining that response requires the microscopic coupling to the shape. We illustrate this distinction below for a bulk fermion.
\\

\noindent
To combine the measurements explicitly, substitute Eq.~\eqref{eq:three-sphere-derivatives} into this result. Under the frame hypothesis, the measured derivatives give
\begin{equation}
b_N-b_T=\frac{240\mathscr D_1-105\mathscr D_2-360\mathscr D_3}{1152\ii},
\qquad a_-=\frac{12}{\pi}(b_N-b_T),
\label{eq:sm-a-cal}
\end{equation}
where $\mathscr D_1,\mathscr D_2,\mathscr D_3$ follow the order of the three profile quartets in that equation. We can also isolate the contribution of any other source to the measurement. In the same pure-bending source prescription, define the residual functional $W_{\mathrm{res}}=W-b_NW_N^{[1]}-b_TW_T^{[1]}$ and its sphere coefficient
\begin{equation}
a_-^{\mathrm{res}}=\frac{\mathcal J_-[W_{\mathrm{res}}]}{96\ii\pi},
\qquad
a_-=\frac{12}{\pi}(b_N-b_T)+a_-^{\mathrm{res}}.
\label{eq:residual-shape-anomaly-main}
\end{equation}
Linearity makes this decomposition exact. If the only extra variation arises from independent sources as in Eq.~\eqref{eq:relative-source-chain-rule}, substitute their projected cubic contribution for $\mathcal A^{-,+}_{3,f;122}$ in Eq.~\eqref{eq:single-sphere-tilt-main}. Multiplying the resulting pairing by $1/(96\ii\pi)$ gives $a_-^{\mathrm{res}}$. In particular, if the two frame rotations exhaust the projected variation, the residual vanishes.
\\

\noindent
We can compare the two shape measurements even when the frame coefficients are unknown. For this comparison, we assume that the same pair of frame coefficients exhausts the two projected variations on the plane and on the sphere. Let $C_1,C_2$ be the two planar tilt responses at wave number $k>0$ in Eq.~\eqref{eq:real-tilt-extraction}. Eliminating $b_N-b_T$ gives $a_-=48\mathcal P$, or explicitly
\[
\frac{240\mathscr D_1-105\mathscr D_2-360\mathscr D_3}{96\ii\pi}
=\frac{192}{k^5}\operatorname{Im}(C_2-C_1).
\]
Both sides are dimensionless and use the same fixed-source prescription and orientation. If the two sides disagree, the two frame rotations alone cannot account for both measurements in that prescription. Agreement establishes the relation for this choice of profiles. To establish that the two frame rotations explain the entire cubic variation, the identity must hold for every smooth profile.

\subsection{Curvature Coupling of D7-Brane}

\noindent
A string theory example illustrates the difference between the gravitational anomaly and the combination measured by bending. A D-brane is an object on which open strings can end. The number in D7 or D3 counts its spatial dimensions. In the probe approximation, we neglect its effect on the ambient metric. A single probe D7-brane provides an example in which a specific coupling to curvature fixes the two frame coefficients. The brane sweeps out an eight-dimensional worldvolume, the product of three-dimensional anti-de Sitter space, a spacetime with constant negative curvature, and a five-sphere. The surface defect lies at the conformal boundary of the first factor.
\\

\noindent
Set the worldvolume gauge field to zero, hold the internal sources fixed, and keep the external tangent and normal curvatures. The brane coupling contains $[p_1(N)-p_1(T)]/48$ for its normal and tangent bundles $N,T$~\cite{Cheung:1997az}. Indeed, the degree-four term of $[\widehat A(T)/\widehat A(N)]^{1/2}$ follows by expanding $\widehat A=1-p_1/24+\cdots$. Write $G_5$ for the Ramond--Ramond five-form in units in which a unit D3-brane carries one unit of flux, and define the signed flux $N_c=\int_{S^5}G_5$ with the chosen internal orientation~\cite{Buchbinder:2007ar}.
\\

\noindent
For the local descent calculation, extend the three external dimensions to an oriented four-manifold $X_4$. In the product orientation, the contribution to the exponent reduces to
\begin{equation}
\frac{2\pi\ii}{48}\int_{X_4\times S^5}
G_5\wedge[p_1(N)-p_1(T)]
=\frac{2\pi\ii N_c}{48}\int_{X_4}
[p_1(N_{\mathrm{ext}})-p_1(T_{\mathrm{ext}})] .
\label{eq:d7-flux-descent}
\end{equation}
Here, the subscript $\mathrm{ext}$ denotes the externally varied connections continued to $X_4$. Descent gives the normal and gravitational Chern--Simons terms on the three-dimensional probe~\cite{Jensen:2018rxu}. At its surface boundary, the relevant classes are $e(N\Sigma)^2$ and $e(T\Sigma)^2$, since the radial tangent line contributes zero to $p_1$. Choose the boundary orientation so that Eq.~\eqref{eq:d7-flux-descent} has the sign of the surface polynomial. The superscript $\mathrm{WZ}$ labels the contribution of the brane curvature coupling, a Wess--Zumino term. Then, $b_N^{\mathrm{WZ}}=-b_T^{\mathrm{WZ}}=N_c/48$, and the tangent coefficient gives $\kappa_{\mathrm{WZ}}=-24b_T^{\mathrm{WZ}}=N_c/2$. Hence, the D7 curvature term contributes $a_{-,\mathrm{WZ}}=N_c/(2\pi)=\kappa_{\mathrm{WZ}}/\pi$ to the projected response.
\\

\noindent
The D7 curvature term supplies half the gravitational anomaly of the chiral fermions at the D3/D7 intersection. The D3 contribution accounts for the other half. For $N_c>0$, open strings between the D3 stack and a single D7 give one complex chiral fermion in the fundamental representation of $\mathrm{U}(N_c)$~\cite{Buchbinder:2007ar}. Each of its $N_c$ color components contributes one unit to the gravitational anomaly in the chosen chirality.
\\

\noindent
To recover this count from the two brane curvature factors, let $E$ denote the six directions tangent only to the D7 and keep their curvature and the gauge curvatures zero. On the intersection, the tangent and normal bundles of the D3 restrict to $(T\Sigma\oplus N\Sigma,E)$, and those of the D7 to $(T\Sigma\oplus E,N\Sigma)$. The intersection index contains the product of their square-root genera~\cite{Cheung:1997az}. At degree four, the product adds their contributions, giving the localized fermion polynomial in the surface convention,
\[
I_4^{\mathrm{3\text{-}7}}=
\underbrace{\frac{N_c}{48}\bigl[e(N\Sigma)^2-e(T\Sigma)^2\bigr]}_{\mathrm{D7}}
+\underbrace{\left(-\frac{N_c}{48}\right)\bigl[e(N\Sigma)^2+e(T\Sigma)^2\bigr]}_{\mathrm{D3}}
=-\frac{N_c}{24}e(T\Sigma)^2 .
\]
The normal classes cancel, and the tangent coefficients add, giving $\kappa_{\mathrm{3\text{-}7}}=N_c$ for the localized fermions. The D3 factor shifts $b_N$ and $b_T$ equally, so the frame contribution $12(b_N-b_T)/\pi$ is $N_c/(2\pi)$ for either the D7 term or the intersection polynomial. Calculating the complete probe displacement response would test whether further terms contribute to its projected cubic variation.

\section{Surface Determinants and Finite Shape Dependence}
\label{app:4}

\noindent
The displacement vanishes on the plane in the intrinsic theories of Sec.~\ref{sec:intrinsic-main}. The chain rule for the geometric sources in Sec.~\ref{sec:body-local-sources-and-coincident-pairs} explains how two overlapping bends can still insert a current or a stress tensor. We calculate the resulting pair correlations and integrate the current identities of Sec.~\ref{sec:body-magnitude-and-phase-at-finite-amplitude} at finite amplitude. For the four couplings of the interacting model in Sec.~\ref{sec:interacting-disks-main}, the two chiral current levels have a common sum $K_N=195$, so the normalized magnitudes agree for every smooth graph of compact support. The difference $2b_N$ between the levels distinguishes the couplings through the phase of two suitably chosen bends, using a common local-frame convention.
\\

\noindent
In local coordinates $x=(x^1,x^2)$, write $\partial_a=\partial/\partial x^a$. Tangent indices $a,b,c,d$ and normal indices $i,j$ independently range over $\{1,2\}$ unless indicated otherwise. A repeated component index is summed over this range, with the Euclidean metric $\delta_{ab}$ on the plane. This symbol equals one for equal indices and zero otherwise. We choose $\epsilon^{12}=-\epsilon^{21}=1$ and $\epsilon^{11}=\epsilon^{22}=0$ for the planar orientation tensor. A disk label $s=1,2$ always designates a particular disk unless a sum is written. For a partition function divided by its planar value, we start its logarithm at zero and continue along the specified deformation as long as the quotient stays nonzero.
\\

\noindent
Let $Y[v]$ collect the metric and normal connection, and write $W[v]=\widehat W[Y[v]]$. To distinguish the four probes, give their profiles $f_i$ independent real amplitudes $t_i$ and put $v=\sum_{i=1}^4 t_i f_i$. Here, $i,j\in\{1,2,3,4\}$ label profiles, each with two normal components. For integers $1\leq r\leq4$, write $D^r$ for the $r$th directional derivative. In particular, $Y_{ij}=D^2Y[0](f_i,f_j)$ is the change in the sources produced jointly by profiles $i,j$. Since $DY[0]=0$, the coefficient of $t_1t_2t_3t_4$ is given by the following chain rule, with all derivatives of $\widehat W$ evaluated at $Y[0]$,
\[
\begin{aligned}
D^4 W[0](f_1,f_2,f_3,f_4)
&=D\widehat W\!\left[D^4Y[0](f_1,f_2,f_3,f_4)\right]\\
&\quad+D^2\widehat W[Y_{12},Y_{34}]
+D^2\widehat W[Y_{13},Y_{24}]\\
&\quad+D^2\widehat W[Y_{14},Y_{23}] .
\end{aligned}
\]
Each differentiation acts on one factor of $Y[v]-Y[0]$ in the Taylor expansion of $\widehat W$. A factor differentiated just once vanishes at $v=0$. Thus, either all four derivatives act on one factor, or each of two factors receives a pair of derivatives. The first probe has three choices of partner. For each choice, the two assignments of pairs to factors cancel the Taylor coefficient $1/2!$.
\\

\noindent
Place $f_1,f_2$ in the first disk and $f_3,f_4$ in the second. At every point of the surface, the profiles from at least one disk vanish in a neighborhood of that point. Since the sources depend only on the local heights and their derivatives, $D^4Y[0](f_1,f_2,f_3,f_4)$ and all cross-disk pairs vanish. Only $D^2\widehat W[Y_{12},Y_{34}]$ remains. This is a two-point correlation of the operators coupled to the sources. Any local subtraction in $W$ also requires all four profiles to meet and therefore drops out.

\subsection{Two Theories at Equal Gravitational Anomaly}

\noindent
We first compare two theories with the same number of fermions moving in each direction. In each theory, the complex fermions propagate only on the surface and couple minimally to its geometry. Minimal coupling means that geometry enters through the area element, the metric and the connections in the fermion kinetic operator, without extra interactions with curvature. Tangent chirality distinguishes the two propagation directions along the surface in real time. A normal weight $q_N$ is the charge under rotations of the normal frame, distinct from the monodromy twist used for the four-dimensional bulk fermions in Sec.~\ref{sec:monodromy-main}. In theory I, take two left movers of normal weights $+3/2,-3/2$ and two right movers of weights $+1/2,-1/2$. Theory II interchanges these normal weights between the two chiralities.
\\

\noindent
Within each tangent chirality, a normal reflection exchanges the two opposite weights. In the basis of weights $(q,-q)$, a rotation acts by $R_q(\lambda)=\operatorname{diag}(\exp(\ii q\lambda),\exp(-\ii q\lambda))$, where $\lambda$ is the rotation angle. The exchange matrix $S$ interchanges the two components and satisfies $S^2=1$ and $SR_q(\lambda)S^{-1}=R_q(-\lambda)$. Thus, the geometric normal reflection acts on these operators and preserves the local anomalous variation, since both $\lambda_N$ and $F_N$ change sign.
\\

\noindent
Under a normal rotation through $\lambda_N$, a fermion of weight $q_N$ picks up the phase $\exp(\ii q_N\lambda_N)$. To understand why half-integer weights are allowed, consider the subgroup of the ambient spin group preserving the two planes, $(\mathrm{Spin}(2)_T\times\mathrm{Spin}(2)_N)/\mathbb Z_2$. Here, $\mathrm{Spin}(2)$ covers the planar rotation group twice, so a spinor returns to itself after an angle $4\pi$. The quotient identifies the simultaneous central minus signs in its two factors. A $2\pi$ rotation acts by minus one on a tangent spinor and also on a half-integral normal weight. The simultaneous central element therefore acts trivially.
\\

\noindent
The geometric sources transform under $\mathrm{O}(2)$, and the fermions carry its double cover, with the central $2\pi$ normal rotation acting as fermion parity. The following response uses oriented normal bundles and this specified action of reflection. The fermion determinant is defined relative to a chosen frame. If a bulk term cancels its anomaly, we quote the surface contribution before that cancellation.
\\

\noindent
Each complex chiral fermion contributes one unit to its chiral central charge. Both theories therefore have $c_L=c_R=2$ and $\kappa=c_L-c_R=0$. To see what distinguishes them, consider the strength of the current that couples to normal rotations. In either chirality, its two-point function is proportional to the inverse square of the chiral separation. We call the coefficient the current level and normalize it to one for a complex fermion of unit charge.
\\

\noindent
For a fermion of normal weight $q_N$, each current insertion contributes one factor of $q_N$. The free-field contraction pairs the fermion at each point with its conjugate at the other. Each propagator gives one inverse power of the separation, so the coefficient of the double pole is $q_N^2$. Independent fields contribute additively. For the two left movers in $L$ and the two right movers in $R$, the signed level is $k_N=\sum_{\psi\in L}q_N(\psi)^2-\sum_{\psi\in R}q_N(\psi)^2$. The factor $2$ in $k_N=2b_N$ follows from the quadratic term $(q_N e_N)^2/2$ in $\exp(q_N e_N)$ for a left mover and the opposite sign for a right mover. Consequently,
\begin{equation}
\begin{aligned}
2b_{N,\mathrm I}
&=\left[\left(\frac32\right)^2+\left(-\frac32\right)^2\right]
-\left[\left(\frac12\right)^2+\left(-\frac12\right)^2\right]=4,
\\
b_{N,\mathrm I}&=2,\qquad b_{N,\mathrm{II}}=-2.
\end{aligned}
\label{eq:intrinsic-levels-main}
\end{equation}
Theories I and II thus agree on the sum of squared weights and the parity-even stress response. Interchanging the charges of the two chiralities reverses the normal anomaly without changing $\kappa$. This construction uses no monodromy parameter. Eq.~\eqref{eq:central} gives $a_{-,\mathrm I}=24/\pi$ and $a_{-,\mathrm{II}}=-24/\pi$.
\\

\noindent
Comparing the phases of these fermion determinants requires choosing a frame. For each background, the partition function takes values in a one-dimensional complex vector space. Choosing a basis in that space assigns a complex number to the partition function. Together, these spaces form a complex line bundle called the anomaly line. A frame rotation changes the numerical representative by the descent phase. A specified bulk extension supplies an element of the inverse determinant line, and its pairing with the surface determinant defines a complex number for that extension~\cite{Dai:1994kq}. Here, the shape observable uses the surface determinant in the chosen graph frame.

\subsubsection{Normal Charges at Fixed Current Levels}

\noindent
How large can $|a_-|$ become at fixed $\kappa$ and fixed displacement correlations at all distinct points? In this family, there is no upper bound. Changing the normal charges changes the current inserted by a pair of bends while leaving the number of fermions of each chirality fixed. For any integer $m$, take one left-moving pair with normal weights $\pm(m+1/2)$ and one right-moving pair with weights $\pm(m-1/2)$. The two chiral central charges remain $c_L=c_R=2$, while the difference of squared weights gives
\begin{equation}
b_N=(m+1/2)^2-(m-1/2)^2=2m,\qquad
\kappa=0,\qquad a_-=\frac{24m}{\pi}.
\label{eq:intrinsic-unbounded-family}
\end{equation}
The metric and normal connection have zero first shape variation on the plane. The chain rule at the beginning of this appendix shows that the linear displacement vanishes for every $m$, and all its correlators at distinct points also vanish. For independent sectors, the partition functions multiply. Their logarithms add, so every connected response, obtained by differentiating the logarithm, also adds. Tensoring each theory with the same independent defect of positive displacement norm keeps all connected, separated-displacement correlators equal. It adds the same constant to each $a_-$. The parity-even normal-current level equals the sum of squared weights over all four fermions, $2[(m+1/2)^2+(m-1/2)^2]=4m^2+1$.
\\

\noindent
Fixing the parity-even normal-current level as well gives a sharp constraint on the difference between two defects. For chirality $X=L,R$, let $N_X=c_X/2$ count the free pairs and put $J_X=\sum_{j=1}^{N_X}q_{Xj}^2$, where $\pm q_{Xj}$ are their opposite normal weights. Write $2q_{Xj}=2n+1$ with $n\in\mathbb Z$ for each $1\leq j\leq N_X$. Its square $4n(n+1)+1$ differs from one by a multiple of eight because one of the consecutive integers is even. Thus, $J_X-N_X/4\in2\mathbb Z$. Consequently, $b_N=J_L-J_R$ obeys $b_N-\kappa/8\in2\mathbb Z$ with $\kappa=2(N_L-N_R)$. At $\kappa=0$, Eq.~\eqref{eq:intrinsic-unbounded-family} realizes every allowed $a_-$ in this class already at $c_L=c_R=2$.
\\

\noindent
For two theories with identical $c_L,c_R$ and identical $J_L+J_R$, write $\Delta$ for the difference of their coefficients. Then, $\Delta J_R=-\Delta J_L$ and $\Delta J_L\in2\mathbb Z$, which imply
\[
\Delta b_N=2\Delta J_L\in4\mathbb Z,\qquad
\Delta a_-=\frac{12}{\pi}\Delta b_N\in\frac{48}{\pi}\mathbb Z .
\]
Theories I and II are the $m=+1$ and $m=-1$ members of Eq.~\eqref{eq:intrinsic-unbounded-family}. Their individual coefficients are $+24/\pi$ and $-24/\pi$, so their separation $|\Delta a_-|=48/\pi$ attains the smallest nonzero separation allowed at these fixed data.
\\

\noindent
If each chirality contains one pair of opposite weights, measuring the parity-even current strength restricts $a_-$ to a finite list. Let $k_X=2J_X$ for $X=L,R$ be the chiral current levels, normalized so that a complex unit-charge fermion contributes one. Their sum $K_N=k_L+k_R$ is parity even, and their difference is $2b_N$. Here, $c_L=c_R=2$, so $\kappa=0$. If $\pm q_L$ and $\pm q_R$ are the respective normal weights, $k_L=2q_L^2$ and $k_R=2q_R^2$. Consequently,
\begin{equation}
K_N+\frac{\pi a_-}{6}=(2q_L)^2,\qquad
K_N-\frac{\pi a_-}{6}=(2q_R)^2 .
\label{eq:intrinsic-level-square-test}
\end{equation}
A candidate is realized exactly when both right-hand sides can be chosen as squares of positive odd integers. Indeed, half their positive square roots give spin-compatible charges, and adding or subtracting the two equations recovers the measured level or the proposed anomaly. For any realizable $K_N$, zero response is therefore possible exactly when $K_N$ is an odd square. At $K_N=5$, the two squares must be $9$ and $1$, so $a_-=\pm24/\pi$ exhausts the possibilities. For every nonzero $m$ in Eq.~\eqref{eq:intrinsic-unbounded-family}, the measured $4m^2+1$ lies strictly between the squares of $2|m|$ and $2|m|+1$. Within this class, the measured current level therefore forces a nonzero odd response even without resolving the weights.
\\

\noindent
For example, at $K_N=25$, the two odd squares must add up to $50$. Their possible ordered pairs are $(49,1)$, $(25,25)$, and $(1,49)$. These give $a_-=144/\pi$, $0$, and $-144/\pi$, respectively. The three theories also agree on the full parity-even fourth shape derivative, except at total coincidence. To see this, note that the induced metric and normal connection both start at second order in a planar bend. At two distinct pair centers, the even quartic derivative therefore uses only the stress and normal-current two-point functions, whose even coefficients are $c_L+c_R=4$ and $K_N=25$. The mixed current--stress two-point function vanishes by conformal symmetry. Consequently, even measurements at separated pair centers can leave the magnitude and sign of $a_-$ undetermined. Eq.~\eqref{eq:intrinsic-even-odd-packets} gives a shape measurement of the extra current datum.

\subsection{Quartic Response and Finite Bends}

\noindent
To see how the difference of current levels enters the phase of a bent surface, we isolate the part of the normal connection that shifts under a change of frame. A local rotation adds the gradient of its angle to the connection. The anomaly fixes the change in phase under precisely this shift, so we need to separate the gradient part from the part that carries curvature. For a small bend of a plane, let $\Omega=\Omega_N^{(2)}$ denote the part of the connection quadratic in $v$ in Eq.~\eqref{eq:normal-graph}. We seek a scalar whose gradient has the same divergence as the connection. We solve the resulting Poisson equation by inverting the planar Laplacian.
\\

\noindent
For $\Delta=\partial_1^2+\partial_2^2$, define its inverse on nonzero momentum by multiplication by $-1/|k|^2$, $k\in\mathbb R^2\setminus\{0\}$. Equivalently, use the planar Green function $G_\Delta(x,y)=(2\pi)^{-1}\ln(|x-y|/L_0)$, where $L_0>0$ is an arbitrary reference length. To fix the sign and normalization, set $r=|x-y|$. Away from $r=0$, the radial Laplacian $r^{-1}\partial_r(r\partial_r)$ annihilates $\ln(r/L_0)$. The flux of its gradient through a circle about $y$ is $2\pi r\partial_r\ln(r/L_0)=2\pi$. Dividing by $2\pi$ leaves unit flux as $r\to0^+$, so the Laplacian of $G_\Delta$ is a unit point source. To see why the length $L_0$ cancels, let $H_\Omega=\sum_{a=1}^2\partial_a\Omega_a$ be the divergence of the compactly supported connection. The integral of $H_\Omega$ is a boundary flux and vanishes. Thus, for $x\ne0$, we can subtract a constant in $y$ from the Green function without changing its convolution,
\[
\int_{\mathbb R^2}d^2y\,G_\Delta(x,y) H_\Omega(y)
=\frac{1}{2\pi}\int_{\mathbb R^2}d^2y\,
\ln\!\left(\frac{|x-y|}{|x|}\right)H_\Omega(y).
\]
For bounded $y$ and $|x|\to+\infty$, the logarithm is $-x\cdot y/|x|^2+O(|x|^{-2})$. The convolution therefore vanishes at infinity, fixing the additive constant in the inverse Laplacian. A different additive constant would also drop out of the curvature pairing because $\int_\Sigma d\Omega=0$ for these profiles. We use the Fourier convention $f(x)=\int_{\mathbb R^2} d^2k\,\exp(\ii k\cdot x)\widetilde f(k)/(2\pi)^2$. The longitudinal scalar
\begin{equation}
\phi=\Delta^{-1}\sum_{a=1}^{2}\partial_a\Omega_a,
\qquad
\widetilde\phi(k)=-\frac{\ii k^a\widetilde\Omega_a(k)}{|k|^2}
\quad(k\ne 0),
\end{equation}
shifts by $\lambda$ under $\Omega\mapsto\Omega+d\lambda$, where $\lambda$ is the infinitesimal normal-frame angle with its irrelevant constant mode removed. Indeed, the divergence increases by $\Delta\lambda$, and applying $\Delta^{-1}$ recovers $\lambda$ on all nonzero modes. We write $W_{\mathrm{odd}}^{(4)}$ for the homogeneous quartic term, including the Taylor factor $1/4!$ of Eq.~\eqref{eq:shape-expansion}. Normal descent gives
\begin{equation}
W_{\mathrm{odd}}^{(4)}
=\frac{\ii b_N}{2\pi}\int_\Sigma\phi\,d\Omega
\label{eq:intrinsic-functional-main}
\end{equation}
in the consistent determinant convention. Its coefficient follows by integrating the normal-frame Ward identity. To see this directly, set $\Omega_\perp=\Omega-d\phi$ and interpolate along $\Omega_\tau=\Omega_\perp+\tau\,d\phi$ for real $0\leq\tau\leq1$. Every point on this path has curvature $d\Omega$, so Eq.~\eqref{eq:descent-convention} gives $dW[\Omega_\tau]/d\tau=(\ii b_N/2\pi)\int_\Sigma\phi\,d\Omega$. Integrating from zero to one determines $W[\Omega]-W[\Omega_\perp]$. The imaginary part of the continuum Abelian chiral determinant gives the same kernel~\cite{Bornyakov:1998xg}. Its two cross terms each pair the divergence of the connection with its curl through the inverse Laplacian, and integration by parts makes their contributions equal. Here, the descent convention for $W=\ln Z$ fixes their sign. At quartic order in a planar bend, the remaining functional of $\Omega_\perp$ has even tangent parity, as follows from its two-point kernel below.
\\

\noindent
Both induced sources start at order $v^2$, so their quadratic source response gives the nonlocal quartic shape functional. Responses involving three or more metric or connection insertions start at order $v^6$. They cannot contribute at the order under consideration. For the minimal coupling specified above, the current and stress-tensor two-point functions therefore determine the nonlocal odd quartic term up to local terms.
\\

\noindent
Could another quadratic term in the connection change the odd response without changing the frame anomaly? Write $\Omega=d\phi+*d\psi$ on the plane. The first term is a gradient, and the second is a gradient turned through a right angle. The scalar potentials $\phi$ and $\psi$ describe the longitudinal and transverse parts, respectively. Here, $*$ is the Hodge star fixed by the flat metric and $dx^1\wedge dx^2>0$. Explicitly, $*dx^1=dx^2$, $*dx^2=-dx^1$, and $*(dx^1\wedge dx^2)=1$.
\\

\noindent
A gauge-invariant quadratic functional can depend only on the transverse part, equivalently on the \mbox{curvature scalar $*d\Omega$}. This scalar changes sign under tangent reflection, so a rotationally invariant bilinear in it is parity even. An additional parity-odd kernel made from one momentum would require $\sum_{a,b=1}^2\epsilon^{ab}k_ak_b$, which vanishes identically for the antisymmetric orientation tensor with $\epsilon^{12}=1=-\epsilon^{21}$. The mixed flat current--stress two-point function vanishes because these two operators have different scaling dimensions and spins under the global conformal group. We use the flat vacuum with zero background charge. The left and right gravitational contributions cancel because $c_L=c_R$. These observations fix the full nonlocal odd term in Eq.~\eqref{eq:intrinsic-functional-main}.

\subsubsection{Determinant for Finite Graph Slopes}
\label{sec:normal-kernel}

\noindent
The quartic calculation determines the leading phase for small bends. To compare magnitudes and phases for finite bends, we now retain the full dependence of the two sources on the slopes. Consider a smooth graph of compact support. Let $g_{ab}=\delta_{ab}+\sum_{i=1}^2\partial_a v^i\partial_b v^i$ be its induced metric and $A=(N^{\mathsf T}dN)_{12}$ its full normal connection in the graph frame of Eq.~\eqref{eq:canonical-frames}. Take the plane vacuum with $c_L=c_R$, opposite normal weights within each chirality, and the consistent determinant convention of Eq.~\eqref{eq:descent-convention}. Define $*_g$ as the Hodge star of the oriented metric $g$ and $\Delta_g=\nabla^a\nabla_a$ as its scalar Laplacian, with $\nabla$ the Levi-Civita derivative, the unique metric-preserving connection with zero torsion (its connection coefficients are symmetric in their two lower indices). More explicitly, let $g^{ab}$ be the entries of the inverse metric and $J_g=\sqrt{\det g}$ the area density. Then,
\[
\nabla^a A_a=J_g^{-1}\sum_{a,b=1}^2\partial_a(J_g g^{ab}A_b),\qquad
\Delta_g u=J_g^{-1}\sum_{a,b=1}^2\partial_a(J_g g^{ab}\partial_b u)
\]
for any smooth scalar $u$. To obtain the longitudinal potential $\phi$ and the transverse potential $\psi$, solve
\begin{equation}
A=d\phi+*_g d\psi,\qquad
\Delta_g\phi=\nabla^a A_a,\qquad
\Delta_g\psi=*_g dA .
\label{eq:intrinsic-finite-hodge}
\end{equation}
Taking $d$ of the decomposition removes $d\phi$ and gives $dA=(\Delta_g\psi)\,\mathrm{vol}_g$. Taking the divergence removes $*_g d\psi$ because the antisymmetric tensor contracts the symmetric Hessian of $\psi$ to zero. Both the curl and divergence integrate to zero with the metric area element because $A$ vanishes outside the bend. The potentials can be chosen to vanish at infinity.
\\

\noindent
Adding the point at infinity turns the plane into a sphere. This fixes a possible ambiguity in Eq.~\eqref{eq:intrinsic-finite-hodge}. The difference between two solutions for the one-form has zero curl and zero divergence, the defining properties of a harmonic one-form here. Every closed loop on the sphere can shrink to a point, so zero curl implies the difference is a global gradient $du$. Zero divergence gives $\Delta_g u=0$, whence $\int_\Sigma du\wedge *_gdu=-\int_\Sigma u\Delta_g u\,\mathrm{vol}_g=0$. Thus, $du=0$. The two terms $d\phi$ and $*_g d\psi$ in the decomposition are called exact and coexact, respectively.
\\

\noindent
To follow a phase continuously, the determinant must stay nonzero. A zero would require a zero mode, a nonzero solution of the homogeneous chiral kinetic equation. In a local holomorphic frame, such a solution is holomorphic and has no poles. The relevant spin bundle in the vacuum on the compactified plane is a square root of the holomorphic cotangent bundle. The degree counts zeros minus poles of a meromorphic section, including multiplicities. Such a section is represented in local complex coordinates by functions that are holomorphic except for isolated poles and are related on overlapping patches by the bundle transition factors.
\\

\noindent
In the coordinate $w=1/z$ at infinity, $dz=-w^{-2}dw$ has one double pole and no zeros. Hence, the cotangent bundle has degree $-2$, so the spin bundle has degree $-1$. The normal connection has zero total flux, so twisting the spin bundle by the normal charge does not change its degree. A nonzero holomorphic section on the sphere has a nonnegative number of zeros equal to its bundle degree, counted with multiplicity. Thus, the twisted spin bundle has no holomorphic zero mode, and the conjugate statement holds for the opposite chirality. Consequently, the determinant stays nonzero as the bend is turned on.
\\

\noindent
Write $\mathcal W_g[A]=\ln (Z[g,A]/Z[g,0])$ on the branch continuous from $A=0$. For fixed $g$, regard $A$ as an independent real one-form. In a conformal coordinate $z=x^1+\ii x^2$, the metric is a positive multiple of $|dz|^2$. A holomorphic field satisfies $\partial_{\bar z}J=0$, where $2\partial_{\bar z}=\partial_1+\ii\partial_2$ and $2\partial_z=\partial_1-\ii\partial_2$. For an Abelian symmetry, all generators commute. In particular, a holomorphic Abelian current of level $k_h$ has only a double pole in its product with itself. For the normalized vacuum moments $C_n(z_1,\ldots,z_n)$, with $C_0=1$ and $C_1=0$, this gives, for integers $n\geq2$ and distinct $z_j\in\mathbb C$ with $1\leq j\leq n$,
\[
C_n(z_1,\ldots,z_n)
=\sum_{j=2}^n\frac{k_h}{(z_1-z_j)^2}
C_{n-2}(z_2,\ldots,\widehat z_j,\ldots,z_n).
\]
The hat means that the corresponding argument is omitted. To prove the recursion, subtract the right-hand side from the left—every pole in $z_1$ cancels. What remains is a holomorphic one-form in $z_1$ on the sphere, hence zero. Iteration gives all pairings, and the other chirality gives the conjugate kernel with its own level. Taking the logarithm removes disconnected pairings, leaving only the quadratic current response in the conformal contact prescription~\cite{Bornyakov:1998xg}. The finite-source Ward equation in Appendix~\ref{sec:intrinsic-wzw} will implement this statement directly for nonzero $A$.
\\

\noindent
For example, $C_3=0$ since every term contains $C_1$. Writing $B_{ij}=k_h/(z_i-z_j)^2$ for $1\leq i<j\leq4$, one obtains
\[
C_4=B_{12}B_{34}+B_{13}B_{24}+B_{14}B_{23}.
\]
The connected fourth moment subtracts exactly these three products of second moments. Equivalently, in $\ln(1+x)=x-x^2/2+\cdots$ near $x=0$, the square of the quadratic source term supplies the three subtractions. This explains why four shape derivatives can survive even though four connected current insertions vanish. Each current already couples to a pair of shape variations.
\\

\noindent
Let $\|B\|_g^2=\int_\Sigma B\wedge *_g B$ for a real one-form $B$. A change of frame affects only the phase, so the real quadratic part depends only on the transverse projection $P_\perp A=A-d\phi=*_g d\psi$. On the plane, its rotation-invariant, scale-independent kernel in momentum space must be proportional to $\delta_{ac}-k_a k_c/|k|^2$. Indeed, $d\phi$ has Fourier components $k_a k_c\widetilde A_c/|k|^2$, so subtracting $d\phi$ removes precisely the component parallel to $k\ne0$.
\\

\noindent
To determine the coefficient, take distinct points $x,y$ on the first axis at separation $r$. The real kernel for the two first components of the current is $-K_N/(4\pi^2r^2)$. In fact, the right-moving Green function is $1/[\pi(z-w)]$ and the connection couples through $A_{\bar z}=(A_1+\ii A_2)/2$. This Green function inverts $\partial_{\bar z}$ by the distributional identity $\partial_{\bar z}(1/z)=\pi\delta^{(2)}(z)$. Differentiating $A_{\bar z}$ with respect to $A_1$ gives $1/2$; the two factors of $\ii$ in the charged coupling give $-1$; and the left-moving contraction has the same real value. On the other hand,
\[
(P_\perp)_{11}(x,y)=\partial_{x^1}\partial_{y^1}G_\Delta(x,y)
=\frac{1}{2\pi r^2}
\qquad (x\ne y\text{ on the first axis}).
\]
The second derivative of $c\,\|P_\perp A\|^2$ equals $2cP_\perp$, so matching gives $c=-K_N/(4\pi)$. The imaginary part on a purely transverse field vanishes by the same parity argument used for $\Omega_\perp$. Integrating the descent along $*_g d\psi+t\,d\phi$ for $0\leq t\leq1$ supplies the remaining term. Together, these give
\begin{equation}
\mathcal W_g[A]=
-\frac{K_N}{4\pi}\int_\Sigma d\psi\wedge *_g d\psi
+\frac{\ii b_N}{2\pi}\int_\Sigma\phi\,dA .
\label{eq:intrinsic-finite-determinant}
\end{equation}
It remains to relate the planar calculation to the induced metric. The purely metric Weyl anomaly cancels in the ratio at fixed $g$, and the frame descent is independent of the Weyl factor. A source-dependent local trace anomaly must therefore be gauge invariant and of dimension two. The only candidate linear in the Abelian curvature is odd under $A\mapsto-A$ and cancels for opposite-weight pairs.
\\

\noindent
A Weyl rescaling multiplies the metric by $\exp(2\sigma)$, where $\sigma$ is a real function. In two dimensions, the area density gains this factor while the inverse metric gains its reciprocal. The Hodge star on one-forms is therefore invariant, so both the decomposition of $A$ and the two integrals in Eq.~\eqref{eq:intrinsic-finite-determinant} have the same value in the conformal coordinate and the induced metric. This argument uses the trivial normal bundle, the vacuum spin sector, and a common conformal prescription for local terms. On a surface with nonzero harmonic one-forms, the two Poisson equations leave holonomy data unspecified, namely the phases from parallel transport along noncontractible loops.
\\

\noindent
Scaling $v$ to $h v$ with real $h$ tending to zero from either side gives $g=\delta+O(h^2)$ and $A=h^2\Omega_N^{(2)}+O(h^4)$, so the imaginary term recovers Eq.~\eqref{eq:intrinsic-functional-main} at order $h^4$. At every finite amplitude, the three $K_N=25$ examples have identical $|Z[g,A]/Z[g,0]|$, although their $a_-$ are $144/\pi$, $0$, and $-144/\pi$. Their factors $Z[g,0]$ also agree after a common normalization, since their neutral kinetic operators and chiral multiplicities coincide. Here, $O(h^n)$ means bounded in magnitude by a constant times $|h|^n$ near zero, with $n$ the displayed power and the profile fixed.

\subsubsection{Pair Contacts in Position and Momentum Space}
\label{app:pair-contacts-in-position-and-momentum-space}

\noindent
The position dependence of the odd term tells us where the four probes of Sec.~\ref{sec:body-local-sources-and-coincident-pairs} must overlap. To exhibit this dependence in Eq.~\eqref{eq:intrinsic-functional-main}, use the divergence $H_\Omega$ defined above, write $F_\Omega(x)=*d\Omega(x)$ for the curl and let $G_\Delta(x,y)$ satisfy $\Delta_xG_\Delta(x,y)=\delta^{(2)}(x-y)$ with the stated zero-mode convention. The two-dimensional Dirac delta is defined by $\int_{\mathbb R^2} d^2x\,\delta^{(2)}(x-y)u(x)=u(y)$ for every smooth test function $u$ of compact support. Since the Green function is symmetric in $x,y$, we can transfer the inverse Laplacian from one factor in the integral to the other, giving
\begin{equation}
W_{\mathrm{odd}}^{(4)}
=\frac{\ii b_N}{2\pi}\int_{\mathbb R^2}d^2x\int_{\mathbb R^2}d^2y\,
H_\Omega(x)G_\Delta(x,y)F_\Omega(y).
\label{eq:intrinsic-pair-support-main}
\end{equation}
Both $H_\Omega$ and $F_\Omega$ are quadratic in the shape, so their second variations determine the entire fourth kernel. Differentiating $\partial_b v^i(x)$ with respect to $v^j(x_1)$ gives $\delta_{ij}\partial_b\delta^{(2)}(x-x_1)$. Applying this rule to both factors of the quadratic connection gives its vertex, the distribution coupling two variations to one connection insertion,
\begin{align}
B_a^{ij}(x;x_1,x_2)
&=\left.\frac{\delta^2\Omega_a(x)}
{\delta v^i(x_1)\delta v^j(x_2)}\right|_{v=0}\nonumber\\
&=\frac{\epsilon_{ij}}2\sum_{b=1}^2\Big[
\partial_b\delta^{(2)}(x-x_1)\,
\partial_a\partial_b\delta^{(2)}(x-x_2)
-(x_1\leftrightarrow x_2)\Big],
\label{eq:intrinsic-connection-vertex-main}
\end{align}
where $a,i,j=1,2$, $\epsilon_{12}=1$, and all displayed derivatives act on $x$. This vertex is symmetric under simultaneously exchanging the two normal indices and their insertion positions. Put $H_{IJ}(x)=\sum_{a=1}^2\partial_aB_a^{i_Ii_J}(x;x_I,x_J)$ and $F_{IJ}(x)=\sum_{a,b=1}^2\epsilon^{ab}\partial_aB_b^{i_Ii_J}(x;x_I,x_J)$ for distinct insertion labels $I,J\in\{1,2,3,4\}$. If $\{K,L\}$ is the complement of $\{I,J\}$ with $K<L$, direct differentiation yields
\begin{equation}
\mathcal G^{\mathrm{odd}}_{i_1i_2i_3i_4}
=\frac{\ii b_N}{2\pi}
\sum_{1\le I<J\le4}\int_{\mathbb R^2}d^2x\int_{\mathbb R^2}d^2y\,
H_{IJ}(x)G_\Delta(x,y)F_{KL}(y).
\label{eq:intrinsic-fourth-distribution-main}
\end{equation}
The sum has six terms because the pair attached to $H_\Omega$ is distinguished from the pair attached to $F_\Omega$. No extra factorial occurs because both within-pair differentiations are included in $B_a^{ij}$. The derivatives of the delta functions keep the same support as the delta functions themselves. Thus, the two vertices enforce two pair coincidences, while $G_\Delta$ couples their distinct centers. The word contact refers to the two points within each pair. The centers themselves can be arbitrarily far apart. Four variations with mutually disjoint supports therefore give zero, even though the smooth sphere pairing and the tilted-graph test are nonzero.
\\

\noindent
The signs of the derivatives can be seen by testing the first term of the vertex against $f(x_1)g(x_2)$. At fixed $x$, integration over $x_1,x_2\in\mathbb R^2$ gives
\[
\begin{aligned}
&\int_{\mathbb R^2}d^2x_1\int_{\mathbb R^2} d^2x_2\,
f(x_1)g(x_2)\partial_b\delta^{(2)}(x-x_1)
\partial_a\partial_b\delta^{(2)}(x-x_2)\\
&\hspace{20mm}=(\partial_b f)(x)(\partial_a\partial_b g)(x)
\qquad\text{for fixed }a,b\in\{1,2\}.
\end{aligned}
\]
There is no minus sign because the derivatives act on the external coordinate $x$. Transferring any one of them to an integration variable would introduce a minus sign, canceled by the sign from integration by parts.
\\

\noindent
To evaluate the contact distribution on smooth deformations, we vary the height in each normal direction independently. Let $f_1,f_2,g_1,g_2$ be smooth compactly supported scalar profiles on $\mathbb R^2$, and substitute $v^1=t_1f_1+t_2f_2$ and $v^2=u_1g_1+u_2g_2$, with four independent real amplitudes $t_1,t_2,u_1,u_2$. Define $\mathscr Q(f_1,f_2,g_1,g_2)$ as the coefficient of $t_1t_2u_1u_2$ in $W^{(4)}_{\mathrm{odd}}$, equivalently its mixed fourth derivative at zero amplitudes. For one profile of each normal polarization, define
\begin{align}
A_a(f,g)&=\frac12\sum_{b=1}^2
\big[(\partial_bf)(\partial_a\partial_bg)
-(\partial_bg)(\partial_a\partial_bf)\big],\nonumber\\
H(f,g)&=\sum_{a=1}^2\partial_a A_a(f,g)
=\frac12\sum_{b=1}^2
\big[(\partial_bf)(\partial_b\Delta g)
-(\partial_bg)(\partial_b\Delta f)\big],\nonumber\\
F(f,g)&=\sum_{a,b,c=1}^2\epsilon^{ab}
(\partial_a\partial_cf)(\partial_b\partial_cg).
\label{eq:intrinsic-polarized-vertices}
\end{align}
The Hessian of $f$ is the matrix of second derivatives $\partial_a\partial_b f$. The Hessian contractions in $H$ cancel under interchange of $f,g$, and antisymmetry of $\epsilon^{ab}$ removes third derivatives from $F=*dA$. Since the two sources are bilinear, direct expansion gives
\begin{equation}
\mathscr Q(f_1,f_2,g_1,g_2)
=\frac{\ii b_N}{2\pi}
\sum_{a,b=1}^2\int_{\mathbb R^2}d^2x\,
[\Delta^{-1}H(f_a,g_b)](x)
F(f_{3-a},g_{3-b})(x).
\label{eq:intrinsic-polarized-fourth}
\end{equation}
In this equation, $a$ and $b$ label the two profiles of each normal polarization. The four terms correspond to the four nonzero pair assignments of the $(1,1,2,2)$ component in Eq.~\eqref{eq:intrinsic-fourth-distribution-main}. No extra factorial is present because each of the four amplitudes is differentiated once.
\\

\noindent
The same expression also gives a direct momentum-space evaluation. For plane-wave inputs $f(x)=\exp(\ii p\cdot x)$ and $g(x)=\exp(\ii q\cdot x)$, with $p,q\in\mathbb R^2$, write $H(f,g)=h(p,q)\exp[\ii(p+q)\cdot x]$ and $F(f,g)=f_N(p,q)\exp[\ii(p+q)\cdot x]$. For example, $\partial_b\Delta g=-\ii q_b|q|^2g$ and $\partial_a\partial_c f=-p_a p_cf$. Combining the two orderings of $f,g$ in the divergence and contracting the two Hessians in the curl gives
\begin{equation}
h(p,q)=\frac12(p\cdot q)(|q|^2-|p|^2),
\qquad
f_N(p,q)=(p\cdot q)\sum_{c,d=1}^2\epsilon^{cd}p^cq^d.
\label{eq:intrinsic-fourier-vertices}
\end{equation}
Here, $c,d=1,2$ label Cartesian momentum components, and the subscript on $f_N$ distinguishes this momentum polynomial from the shape profiles. For incoming momenta $p_1,p_2$ on the two normal-1 legs and $q_1,q_2$ on the two normal-2 legs, remove the common factor $(2\pi)^2\delta^{(2)}(p_1+p_2+q_1+q_2)$ and denote the remaining coefficient by $\widehat{\mathscr Q}$. On configurations with $p_a+q_b\ne0$ for every $a,b\in\{1,2\}$, it is
\begin{equation}
\widehat{\mathscr Q}
=-\frac{\ii b_N}{2\pi}
\sum_{a,b=1}^2
\frac{h(p_a,q_b)f_N(p_{3-a},q_{3-b})}{|p_a+q_b|^2}.
\label{eq:intrinsic-fourier-fourth}
\end{equation}
For example, choose an inverse length $\mu>0$ and the momenta $p_1=\mu(1,0)$, $p_2=\mu(1,1)$, $q_1=\mu(0,1)$, and $q_2=\mu(-2,-2)$. The term with $(a,b)=(1,2)$ has $h(p_1,q_2)=-7\mu^4$, $f_N(p_2,q_1)=\mu^4$, and $|p_1+q_2|^2=5\mu^2$. The four summands including the inverse-Laplacian minus sign are $\mu^6(0,7/5,2/5,0)$ in the order $(a,b)=(1,1),(1,2),(2,1),(2,2)$, so
\begin{equation}
\widehat{\mathscr Q}=\frac{9\ii b_N\mu^6}{10\pi}.
\label{eq:intrinsic-fourier-example}
\end{equation}
Complex plane waves specify multilinear Fourier coefficients, and real deformations follow by including their complex conjugates. This nonzero Fourier response is compatible with a vanishing separated kernel because the Fourier coefficients retain the contact vertices. For smooth inputs, the apparent pole at zero pair momentum poses no integration problem. If $k=p_a+q_b$ tends to zero at fixed $p_a,p_{3-a}$, momentum conservation gives $p_{3-a}+q_{3-b}=-k$. The difference of squares in $h$ is $|k|^2-2p_a\cdot k$, and the antisymmetric product in $f_N$ is linear in $k$. Hence, the numerator is $O(|k|^2)$. The resulting ratio can approach different values along different directions. It remains bounded, so it is locally integrable in two dimensions.

\subsubsection{Two Disjoint Bends and Normal Current}
\label{app:two-disjoint-bends-and-normal-current}

\noindent
We can separate the two current insertions by moving the centers of the bends apart. This experiment needs two height controls in each disk. To insert one current, vary the two heights in that disk independently and take the coefficient of the product of their amplitudes. To measure the correlation of the currents, repeat the operation in the second disk and keep the term involving all four amplitudes.
\\

\noindent
Take disks $\mathbb D_s=\{x\in\mathbb R^2:|x-X_s|<L\}$ of radius $L>0$ with $X_2-X_1=(R,0)$ and $R>2L$. In the disk $s=1,2$, choose two smooth real profiles $f_s,g_s$ of compact support. Each has units of length. We call this pair of profiles a packet. With real dimensionless amplitudes $t_s,u_s$, set $v^1=t_1 f_1+t_2 f_2$ and $v^2=u_1 g_1+u_2 g_2$. The coefficient of $t_su_s$ in the connection component $\Omega_a$ of Eq.~\eqref{eq:normal-graph} is
\begin{equation}
A_{s,a}=\frac12\sum_{b=1}^2
\big[(\partial_bf_s)(\partial_a\partial_bg_s)
-(\partial_bg_s)(\partial_a\partial_bf_s)\big],
\qquad s,a\in\{1,2\}.
\label{eq:intrinsic-packet-connection}
\end{equation}
Write $U_{s,a}=\int_{\mathbb R^2}d^2x\,A_{s,a}(x)$. Define $\mathcal Q_{12}$ by differentiating Eq.~\eqref{eq:intrinsic-pair-support-main} once in each amplitude and setting all amplitudes to zero. It is the specialization of $\mathscr Q$ in Eq.~\eqref{eq:intrinsic-polarized-fourth} to the two disks. Each amplitude occurs to the first power, so the derivative equals the coefficient of $t_1u_1t_2u_2$. A local insertion cannot use a profile from each disk, so $A(f_1,g_2)$ and $A(f_2,g_1)$ vanish. Either disk can supply the divergence while the other supplies the curl. These two possibilities give
\[
\mathcal Q_{12}
=\frac{\ii b_N}{2\pi}\int_{\mathbb R^2} d^2x\,
\left[(\Delta^{-1}H_1) F_2^{(2)}
+(\Delta^{-1}H_2) F_1^{(2)}\right],
\]
where $H_s=H(f_s,g_s)$ and $F_s^{(2)}=F(f_s,g_s)$ are the scalar divergence and curl of the quadratic packet connection. We reserve $F_s$ without the superscript for the exact curvature two-form at finite amplitude. A local counterterm has zero mixed derivative for these supports.
\\

\noindent
On the plane, two integrations by parts put both derivatives on the logarithmic Green function specified above. Changing the reference length $L_0$ adds a constant to the logarithm. Differentiating once at each point removes that constant and gives a matrix of second derivatives, the mixed Hessian. With $r=x-y$ and $\widehat r=r/|r|$, we have $\partial_{x^a}\ln |r|=r_a/|r|^2$ and $\partial_{y^c}=-\partial_{r^c}$ on functions of $r$. At distinct points, we therefore find
\begin{equation}
\partial_{x^a}\partial_{y^c}G_\Delta(x,y)
=\frac{2\widehat r_a\widehat r_c-\delta_{ac}}{2\pi|r|^2},
\qquad a,c=1,2 .
\label{eq:intrinsic-separated-hessian}
\end{equation}
Writing $\mathsf G_{ac}=\partial_{x^a}\partial_{y^c}G_\Delta$, one can now read off the normal-current correlator measured by the two disks. Holding the metric flat and varying the connection as an independent source defines the consistent current. Its parity-odd two-point kernel at zero source is
\[
\Pi^{\rm odd}_{ad}(x,y)
=\left.\frac{\delta^2 W_{\rm odd}}{\delta\Omega_a(x)\delta\Omega_d(y)}\right|_{\Omega=0}
=\frac{\ii b_N}{2\pi}\sum_{c=1}^2
\big(\mathsf G_{ac}\epsilon^{cd}+\epsilon^{ca}\mathsf G_{cd}\big).
\]
The two terms arise because either source derivative can act on the divergence in Eq.~\eqref{eq:intrinsic-pair-support-main}. At distinct points, $\mathsf G$ is symmetric and traceless, so the two terms give the same matrix. Indeed, writing $\epsilon$ for the matrix with entries $\epsilon^{ab}$, the sum of matrices is $\mathsf G\epsilon-\epsilon\mathsf G$. A symmetric traceless two-by-two matrix anticommutes with $\epsilon$, so the sum is $2\mathsf G\epsilon$. At $x-y=(\pm R,0)$, its contraction is purely off diagonal, and $\Pi^{\rm odd}_{12}=\Pi^{\rm odd}_{21}=\ii b_N/(2\pi^2R^2)$. This fixes the sign and factor of two in the packet response.
\\

\noindent
The distinction between the kernel at distinct points and its value as a distribution is important here. One might try to use Eq.~\eqref{eq:intrinsic-separated-hessian} even at $r=0$ by leaving out a small circular disk and then shrinking its radius to zero. This limit, called a circular principal value and denoted by $\operatorname{pv}$, exists on smooth test functions because the angular average of $2\widehat r_a\widehat r_c-\delta_{ac}$ is zero. Indeed, subtracting the constant value of a test function at the origin leaves a difference of order $|r|$. After multiplication by $|r|^{-2}$, the remaining $|r|^{-1}$ singularity is integrable with the planar area measure. The principal value alone misses a point contribution. To find it, keep $y$ fixed and let $u(r)$ be a smooth function of compact support. Since $\partial_{y^c}G_\Delta=-\widehat r_c/(2\pi |r|)$, the definition of the distributional derivative gives
\[
\begin{aligned}
\langle\mathsf G_{ac},u\rangle
&=\lim_{\varepsilon\to0^+}\int_{|r|>\varepsilon}d^2r\,
\frac{\widehat r_c}{2\pi |r|}\,\partial_{r^a}u(r)\\
&=\left\langle\operatorname{pv}
\frac{2\widehat r_a\widehat r_c-\delta_{ac}}{2\pi |r|^2},u\right\rangle
-\frac{\delta_{ac}}{2}u(0).
\end{aligned}
\]
The boundary of the removed disk has outward normal $-\widehat r$ relative to the integration region. Its contribution is the negative angular average of $\widehat r_a\widehat r_c\,u(\varepsilon\widehat r)$, which explains both the sign and the factor $1/2$. In particular, $\sum_{a=1}^2\mathsf G_{aa}=-\delta^{(2)}(r)$, as required by the Green function equation.
\\

\noindent
For the real current response, the kernel of $P_\perp$ is $\delta_{ac}\delta^{(2)}(r)+\mathsf G_{ac}$. The point term just derived cancels half the identity kernel, leaving $\delta_{ac}\delta^{(2)}(r)/2$ in addition to the principal value. In the odd response, the point term in $\mathsf G$ is proportional to the identity matrix and cancels in $\mathsf G\epsilon-\epsilon\mathsf G$. This cancellation concerns the two current positions $x,y$. Each current still comes from two shape derivatives at a common point, so both pair contacts in the shape kernel remain.
\\

\noindent
The current two-point kernel obtained by differentiating this representative obeys the consistent Ward identity as a distribution. With $\mathsf G_{ac}=\partial_{x^a}\partial_{y^c}G_\Delta(x,y)$, the Green function equation implies $\sum_{a=1}^2\partial_{x^a}\mathsf G_{ac}=-\partial_{x^c}\delta^{(2)}(x-y)$. In the other term of the current kernel, $\sum_{c,a=1}^2\epsilon^{ca}\partial_{x^a}\mathsf G_{cd}=0$ because the two $x$ derivatives commute. Consequently,
\[
\sum_{a=1}^2\partial_{x^a}\Pi^{\rm odd}_{ad}(x,y)
=-\frac{\ii b_N}{2\pi}\sum_{c=1}^2\epsilon^{cd}
\partial_{x^c}\delta^{(2)}(x-y),\qquad d=1,2 .
\]
The sign is fixed by integrating the source variation $\delta\Omega_a=\partial_a\lambda$ by parts. Thus, the anomalous divergence has support only at $x=y$, even though the two-current kernel itself connects the separated packet centers.
\\

\noindent
Move the second disk farther away without changing the profile in either disk. For large $R$, the current correlation varies little across either disk. To leading order, replace $\Pi^{\rm odd}_{ad}$ by its value at the two centers and integrate the two connections separately. This gives
\begin{equation}
\mathcal Q_{12}
=\frac{\ii b_N}{2\pi^2 R^2}
\big(U_{1,1}U_{2,2}+U_{1,2}U_{2,1}\big)+O(R^{-3}),
\qquad R/L\to\infty .
\label{eq:intrinsic-packet-large-R}
\end{equation}
The error follows by Taylor expanding the kernel over disks of fixed radius as $R\to+\infty$, since its first spatial derivative is $O(R^{-3})$. To obtain a nonzero coefficient, choose a smooth radial bump $f_s$ about each center and set $g_s=-L\partial_s f_s$, with $s$ fixed in each disk. In the first disk, differentiate along the line of centers. In the second, differentiate perpendicular to that line. Thus, the first height in each disk depends only on radius and the second has opposite signs on opposite sides of a diameter.
\\

\noindent
Integration by parts in Eq.~\eqref{eq:normal-graph} gives $U_{s,a}=L\sum_{b=1}^2\int_{\mathbb R^2} d^2x\,(\partial_a\partial_b f_s)(\partial_s\partial_b f_s)$. For example, integrating the derivative $\partial_a$ off $\partial_a\partial_b g_s$ in the first term of Eq.~\eqref{eq:intrinsic-packet-connection} changes that term into a copy of the second. Their sum cancels the factor $1/2$, and $g_s=-L\partial_s f_s$ supplies the remaining sign. For $a\ne s$, reflecting the coordinate along axis $a$ about the disk center reverses the integrand. It preserves the disk, so the integral vanishes. For $a=s$, the integrand is a sum of squares and gives $U_{1,1},U_{2,2}>0$. Thus, only the first product in Eq.~\eqref{eq:intrinsic-packet-large-R} survives.
\\

\noindent
For these profiles, the large-distance formula holds for every separation $R>2L$. The reason is that the radial shape selects just one angular component of the current kernel. To identify it, write $\xi=x-X_s$ for the position relative to the disk center $X_s$. Rotational and reflection covariance of the radial profile and its directional derivative imply $A_{s,a}=u(|\xi|)\delta_{as}+w(|\xi|)\xi_a\xi_s$, with scalar functions $u,w$ belonging to that disk. Write $r=|\xi|$ and use a prime for differentiation in $r$. For $0<r<L$, we have $\sum_{a=1}^2\partial_a\xi_a=2$ and $\partial_a r=\xi_a/r$. Thus,
\begin{align}
H_s=\partial_a A_{s,a}
&=\xi_s\big[u'(r)/r+3w(r)+rw'(r)\big],\nonumber\\
F_s^{(2)}=\epsilon^{ab}\partial_a A_{s,b}
&=\epsilon^{as}\xi_a\big[u'(r)/r-w(r)\big].
\end{align}
Both expressions extend smoothly to the center for the smooth sources used here. Their only angular dependence is linear in $\xi/r$, which proves the first-harmonic selection in this measurement.
\\

\noindent
Let $h$ be a smooth harmonic function on the disk, so $\Delta h=0$. Its first angular harmonic, the part proportional to $\cos\theta$ and $\sin\theta$, is exactly $\xi\cdot\nabla h(X_s)$. This follows by expanding $h$ in regular disk harmonics $r^m\cos(m\theta)$ and $r^m\sin(m\theta)$ for integers $m\geq 0$, where $r=|\xi|$ and $0\leq\theta<2\pi$ is the polar angle. Indeed, the equation $\Delta h=0$ gives the radial equation $r^2 u_m''+r u_m'-m^2u_m=0$ for each angular coefficient $u_m$. For $m>0$, smoothness excludes $r^{-m}$ and leaves $r^m$. For $m=0$, it excludes $\ln r$ and leaves a constant. Only $m=1$ carries the first derivatives at the center.
\\

\noindent
Both source functions above are linear combinations of $\cos\theta$ and $\sin\theta$ at fixed $r$. Orthogonality on $[0,2\pi)$ therefore selects precisely $m=1$ from $h$. For example, in the divergence integral, the only part of $h$ that contributes is $\sum_{c=1}^2\xi_c\partial_c h(X_s)$. To compute its coefficient, integrate by parts once,
\[
\int_{\mathbb D_s}d^2x\,\xi_c\sum_{a=1}^2\partial_a A_{s,a}
=-\int_{\mathbb D_s}d^2x\sum_{a=1}^2\delta_{ac} A_{s,a}
=-U_{s,c},\qquad c=1,2.
\]
The boundary term vanishes since $A_{s,a}$ is supported inside the disk. For the curl, replacing $A_{s,a}$ by $\sum_{b=1}^2\epsilon^{ab}A_{s,b}$ gives the corresponding rotated moment. Together, the two identities read
\begin{align}
\int_{\mathbb D_s} d^2x\,(\partial_a A_{s,a}) h
&=-U_{s,a}\partial_a h(X_s),\nonumber\\
\int_{\mathbb D_s} d^2x\,(\epsilon^{ab}\partial_a A_{s,b}) h
&=-\epsilon^{ab} U_{s,b}\partial_a h(X_s),
\label{eq:intrinsic-packet-dipoles}
\end{align}
where repeated Cartesian indices run from one to two. For disjoint disks, $G_\Delta$ is harmonic in either argument throughout the other integration disk, and so are its derivatives with respect to the other argument. Applying Eq.~\eqref{eq:intrinsic-packet-dipoles} in each disk evaluates the mixed Hessian exactly at the two centers. For identical translated bumps $f$, the resulting measurable coefficient is
\begin{equation}
\mathcal Q_{12}
=\frac{\ii b_N L^2}{8\pi^2 R^2}
\left[\int_{\mathbb R^2}d^2x\,(\Delta f)^2\right]^2,
\qquad R>2L .
\label{eq:intrinsic-packets-exact}
\end{equation}
The factor in square brackets depends only on the chosen bump. To see the normalization, put
\[
K_{ac}=\sum_{b=1}^2\int_{\mathbb R^2}d^2x\,
(\partial_a\partial_b f)(\partial_c\partial_b f),
\qquad a,c=1,2 .
\]
Isotropy gives $K_{ac}=\delta_{ac}\operatorname{tr}K/2$. To evaluate the trace, transfer one $\partial_a$ to the second factor and then transfer a $\partial_b$ back to the first. Compact support removes the boundary terms, so
\[
\operatorname{tr}K
=\sum_{a,b=1}^2\int_{\mathbb R^2}d^2x\,(\partial_a\partial_b f)^2
=\sum_{a,b=1}^2\int_{\mathbb R^2}d^2x\,(\partial_b^2 f)(\partial_a^2 f)
=\int_{\mathbb R^2}d^2x\,(\Delta f)^2.
\]
Consequently, $U_{s,s}=L\operatorname{tr}K/2$. The two intrinsic theories give opposite signs for this imaginary part of the fourth variation. Each disk supplies a pair of coincident variations, while the two centers couple through the inverse Laplacian.
\\

\noindent
We can now ask what happens when we turn the derivative in either disk. A single combination of three angles determines the response. Let $\varphi$ be the angle of the line from the first center to the second, and let $\theta_s$ be the angle of the unit vector $e_s=(\cos\theta_s,\sin\theta_s)$ used in $g_s=-L\,e_s\cdot\nabla f_s$. All directions are represented by angles in $[0,2\pi)$ that increase from the first Cartesian axis toward the second. With $\mathcal E_f=\int_{\mathbb R^2}d^2x\,(\Delta f)^2$ for the common radial bump, isotropy gives $U_{s,a}=L\mathcal E_f(e_s)_a/2$ for either direction.
\\

\noindent
The tensor $2\widehat r_a\widehat r_c-\delta_{ac}$ in Eq.~\eqref{eq:intrinsic-separated-hessian} acts as a reflection about the line of centers, and contraction with $\epsilon^{cd}$ turns the second packet direction through $-\pi/2$. The angle of the reflected vector is $2\varphi-\theta_2+\pi/2$, so its scalar product with $e_1$ is $\cos(\theta_1+\theta_2-2\varphi-\pi/2)$. Thus, the imaginary part of Eq.~\eqref{eq:intrinsic-packets-exact} acquires the factor $\sin(\theta_1+\theta_2-2\varphi)$ for arbitrary directions at the same $R>2L$. The orthogonal directions used above give unity, while directing both derivatives along the line of centers makes the odd signal vanish.
\\

\noindent
The inverse-square law is exact in the separation for fixed packet shapes and radii. It describes the mixed fourth derivative at zero amplitudes. The profiles' reflection symmetry isolates the part that changes sign under a tangent reflection. For the orthogonal packet directions used in Eq.~\eqref{eq:intrinsic-packets-exact}, consider reflection across the line joining the centers. Both radial bumps and the longitudinal derivative in disk one are even. In contrast, the transverse derivative in disk two is odd. This reflection takes $u_2$ to $-u_2$ and leaves the other three amplitudes fixed. The coefficient of $t_1u_1t_2u_2$ in any tangent-parity-even functional must therefore vanish. Thus, Eq.~\eqref{eq:intrinsic-packets-exact} can be extracted from the full mixed response.
\\

\noindent
The contractions give the same conclusion directly. The quadratic metric perturbation is $h_{ab}^{(2)}=\sum_{i=1}^2(\partial_av^i)(\partial_bv^i)$, with tangent indices $a,b=1,2$ and normal index $i=1,2$. It contains no mixed factor $t_su_s$ within either disk, while all products involving profiles from distinct disks vanish by support. Thus, the quadratic stress-tensor response cannot contain $t_1u_1t_2u_2$. The nonlocal parity-even current response is proportional to $\int_{\mathbb R^2} d^2x\,F_\Omega\Delta^{-1}F_\Omega$, up to local terms, because its kernel is transverse. Its possible mixed contribution is proportional to
\begin{equation}
\int_{\mathbb R^2\times\mathbb R^2} d^2x\,d^2y\,F_1^{(2)}(x)G_\Delta(x,y)F_2^{(2)}(y)
=\epsilon^{ab}U_{1,b}\epsilon^{cd}U_{2,d}
\partial_{X_1^a}\partial_{X_2^c}G_\Delta(X_1,X_2)=0,
\label{eq:intrinsic-even-packet-zero}
\end{equation}
where $a,b,c,d\in\{1,2\}$ are summed, and the equality uses the exact first-harmonic projection. The first curl moment is along the second Cartesian axis and the second is along the first. At the same time, the mixed Hessian at $X_2-X_1=(R,0)$ is diagonal. Mixed current--stress terms vanish by the flat two-point selection rule, and local quartic terms have zero mixed derivative for disjoint disks. Consequently, the specified mixed derivative of the full quartic functional equals its imaginary parity-odd part.

\subsubsection{Anomalies from Partition Functions}

\noindent
In practice, we can extract the mixed coefficient by reversing each of the four heights independently. This gives sixteen shapes at each amplitude. Adding their logarithms with alternating signs removes any contribution that fails to change sign under even one of the four reversals. Let $\mathbf h=(t_1,u_1,t_2,u_2)$, and let $W(\mathbf h)$ be $\ln Z$ on the branch continuous at $\mathbf h=0$. All partition functions are compared in the same graph-induced frames and relative-determinant phase convention. For a positive dimensionless amplitude $h$, let $\boldsymbol\sigma=(\sigma_1,\ldots,\sigma_4)$ with each $\sigma_j=\pm1$ independently for $1\leq j\leq4$. The mixed derivative follows from a symmetric difference,
\begin{align}
\mathcal Q_{12}
&=\lim_{h\to0^+}\frac{1}{16h^4}
\sum_{\boldsymbol\sigma\in\{-1,+1\}^4}
\left(\prod_{j=1}^4\sigma_j\right)W(h\boldsymbol\sigma),
\nonumber\\
a_-&=\frac{96\pi R^2}{L^2\mathcal E_f^2}\,
\operatorname{Im}\mathcal Q_{12}
\qquad (b_T=0,\ R>2L).
\label{eq:intrinsic-extraction-main}
\end{align}
For an integer $n\geq0$, a single sign sum is $\frac12\sum_{\sigma\in\{-1,1\}}\sigma(\sigma h)^n=h^n[1-(-1)^n]/2$. Thus, each sum keeps just the terms odd in its corresponding amplitude. The lowest surviving monomial is $t_1u_1t_2u_2$, so dividing by $h^4$ gives its coefficient with no factorial. If $W$ has six continuous shape derivatives near zero amplitudes, the finite-$h$ expression differs from $\mathcal Q_{12}$ by $O(h^2)$, because every degree-five Taylor monomial is even in at least one amplitude and cancels. The second line uses Eq.~\eqref{eq:intrinsic-packets-exact} and the intrinsic relation $a_-=12b_N/\pi$ with the orientation specified in Sec.~\ref{sec:introduction}. This extraction uses the minimal induced coupling of the two determinant models.
\\

\noindent
Even with a tangent anomaly, we can isolate the normal anomaly by varying each height once in each disk. The mixed derivative selects a term linear in each of the two amplitudes in that disk. In each disk, the slopes of the two height profiles enter the metric through separate squares, whereas the leading normal connection couples the profiles through a mixed term. Consider the same minimal intrinsic coupling with arbitrary numbers of left and right fermions, keeping the normal weights in opposite pairs within each chirality. Even if $c_L\ne c_R$, the induced tangent metric on a planar graph is $g_{ab}=\delta_{ab}+\sum_{i=1}^2\partial_a v^i\partial_b v^i$. In disk $s$, the amplitudes $t_s$ and $u_s$ multiply distinct normal components, so $\partial_{t_s}\partial_{u_s}g_{ab}|_0=0$, whereas $\partial_{t_s}\partial_{u_s}\Omega_{N,a}|_0=A_{s,a}$ by Eq.~\eqref{eq:intrinsic-packet-connection}. The intrinsic tangent coframe chosen as the positive square root of the metric has the same vanishing mixed derivative. A local source vertex joining different disks vanishes by disjoint support.
\\

\noindent
Since the induced sources start at second order, the mixed fourth derivative can therefore involve only two normal-current insertions, one in each disk. The parity-even part of their correlator vanishes in this measurement by the reflection of the packet profiles described above. Hence, Eq.~\eqref{eq:intrinsic-packets-exact} still gives $b_N$ for this intrinsic class even with a tangent gravitational anomaly. Combining the packet measurement with the sphere coefficient in Eq.~\eqref{eq:central}, we obtain
\begin{equation}
b_N=\frac{8\pi^2 R^2}{L^2\mathcal E_f^2}\,
\operatorname{Im}\mathcal Q_{12},\qquad
\kappa=2\pi a_- -24b_N .
\label{eq:intrinsic-packet-tangent-recovery}
\end{equation}
Thus, the two shape measurements determine the two frame anomalies separately within this class. Applying the packet formula to a defect with an independent linear displacement would require evaluating its additional four-displacement contribution.
\\

\noindent
For an explicit compact shape, take $f(r)=f_0\exp[-1/(1-r^2/L^2)]$ for $0\leq r<L$ and $f(r)=0$ outside, with real amplitude $f_0$ of dimension length. Every derivative inside the disk is an exponential times at most a polynomial in $(1-r^2/L^2)^{-1}$ with smooth coefficients. Hence, all derivatives tend to zero as $r\to L^-$, and the profile is analytic in $r^2$ near the center, so its extension by zero is smooth on the entire plane. Although the closed support reaches the rim, all boundary terms still vanish. For $R>2L$, the flat Green function with source anywhere in either disk is harmonic on a neighborhood of the other closed disk. With $u=r^2/L^2\in[0,1)$ and $k=(1-u)^{-1}\in[1,\infty)$, differentiation gives
\[
\Delta f=\frac4{L^2}\frac{d}{du}\left(u\frac{df}{du}\right),
\qquad \frac{dk}{du}=k^2,\qquad
\frac{df}{du}=-f_0 k^2\exp(-k).
\]
Using $u=1-1/k$, we obtain $2\pi r\,dr=\pi L^2dk/k^2$ and $\Delta f=4f_0 \exp(-k)k^2(k^2-3k+1)/L^2$. Thus, the shape integral in Eq.~\eqref{eq:intrinsic-packets-exact} follows by radial integration,
\begin{align}
\mathcal E_f=\int_{\mathbb R^2}d^2x\,(\Delta f)^2
&=\frac{16\pi f_0^2}{L^2}\int_1^\infty
dk\,\exp(-2k)\,k^2(k^2-3k+1)^2\nonumber\\
&=\frac{70\pi f_0^2}{L^2}\exp(-2).
\label{eq:intrinsic-packet-radial}
\end{align}
Integration by parts yields a recurrence. The moments $I_j=\int_1^\infty dk\,k^j\exp(-2k)$ satisfy $I_0=\exp(-2)/2$ and $I_j=\exp(-2)/2+j I_{j-1}/2$ for integers $j\geq1$. The polynomial integral is $I_6-6I_5+11I_4-6I_3+I_2=35\exp(-2)/8$. With identical translated bumps and the two derivative profiles of Eq.~\eqref{eq:intrinsic-packets-exact}, the full mixed coefficient is $1225\ii b_N f_0^4\exp(-4)/(2L^2R^2)$ for every $R>2L$. Its length factors cancel, as required for four derivatives of $W$ with respect to dimensionless amplitudes.
\\

\noindent
The choice $f_0=\exp(1)L/\sqrt{35}$ in Eq.~\eqref{eq:intrinsic-packet-radial} gives a phase with unit leading coefficient for theories I and II in the measurement below. In each disk, take $f(r)=L\exp(-y)/\sqrt{35}$ for $0\leq r<L$, with $r$ the distance to its center and $y=r^2/(L^2-r^2)\in[0,\infty)$ a radial integration variable, and extend $f$ by zero for $r\geq L$. This is the preceding profile with $y=k-1$, where $k=(1-r^2/L^2)^{-1}$ inside the disk. The radial Laplacian gives $\Delta f=4\exp(-y)(1+y)^2(y^2-y-1)/(L\sqrt{35})$, and the area measure is $2\pi r\,dr=\pi L^2dy/(1+y)^2$. Consequently,
\[
\mathcal E_f=\frac{16\pi}{35}\int_0^\infty
dy\,\exp(-2y)(1+y)^2(y^2-y-1)^2=2\pi ,
\]
where each monomial $y^m$ integrates against $\exp(-2y)$ to $m!/2^{m+1}$ for nonnegative integer $m$. Repeated integration by parts supplies the factorial $m!=\prod_{j=1}^m j$, with $0!=1$. Eq.~\eqref{eq:intrinsic-packets-exact} now gives $\operatorname{Im}\mathcal Q_{12}=b_N L^2/(2R^2)$.
\\

\noindent
The same coefficient can be read directly from partition functions without taking their logarithms individually. At $R=4L$, form the ratio
\[
\mathscr Z(h)=
\prod_{\boldsymbol\sigma\in\{-1,+1\}^4}
Z(h\boldsymbol\sigma)^{\sigma_1\sigma_2\sigma_3\sigma_4}.
\]
Eight factors enter the numerator and eight enter the denominator, so $\mathscr Z(0)=1$ and a common normalization cancels. The common graph frames fix the phase to be continuous from zero at $h=0$. As $h\to0^+$, Eq.~\eqref{eq:intrinsic-extraction-main} gives $\arg\mathscr Z(h)=16h^4\operatorname{Im}\mathcal Q_{12}+O(h^6)=(b_N/2)h^4+O(h^6)$. Thus, theories I and II give $+h^4$ and $-h^4$, respectively, to leading order for the same pair of disjoint disks. A local change of graph frame by an angle $\chi[v]$ shifts $\operatorname{Im}W$ by $b_N\int_\Sigma\chi[v]\,dA/(2\pi)$. Its mixed derivative vanishes because a local integrand cannot involve profiles from both disjoint disks at the same point.

\subsubsection{Phase at Finite Amplitude}

\noindent
In the canonical graph frame, we can reduce the sixteen measurements to two and work at finite amplitude. We now restrict to balanced intrinsic determinants, meaning $c_L=c_R$. Keep both heights of the first disk fixed and reverse only the second height of the other disk. The two graphs are
\begin{equation}
v_\pm=\big(t_1 f_1+t_2 f_2,\ u_1 g_1\pm u_2 g_2\big).
\label{eq:two-graph-profiles}
\end{equation}
The two graphs are identical in the first disk. In the second disk, they differ only by $v^2\mapsto-v^2$. Since the two height derivatives always occur in pairs of equal normal index in $g_{ab}=\delta_{ab}+\sum_{i=1}^{2}\partial_a v^i\partial_b v^i$, the induced metric $g$ agrees everywhere. Write $S=\operatorname{diag}(1,-1)$ for the reflection of the second normal coordinate. In the second disk, the slope matrix $V$ becomes $VS$, and the normalization in Eq.~\eqref{eq:canonical-frames} obeys
\[
\big(\mathbf1+(VS)^{\mathsf T}(VS)\big)^{-1/2}
= S\big(\mathbf1+V^{\mathsf T}V\big)^{-1/2} S .
\]
Indeed, $S^{\mathsf T}=S=S^{-1}$, so the conjugation by $S$ changes the eigenvectors and preserves the positive eigenvalues. Inserting this expression in the frame gives
\[
N(VS)=\operatorname{diag}(\mathbf1,S)N(V)S,\qquad
N(VS)^{\mathsf T}dN(VS)=S N(V)^{\mathsf T}dN(V) S .
\] Conjugating the antisymmetric matrix $N^{\mathsf T}dN$ by $S$ reverses its off-diagonal component. Thus, the full connections are $\mathcal A_1\pm\mathcal A_2$, where $\mathcal A_s$ equals the connection of the plus graph in disk $s$ and vanishes outside it. These one-forms include all powers of the slopes, whereas $A_{s,a}$ in Eq.~\eqref{eq:intrinsic-packet-connection} is a Taylor coefficient.
\\

\noindent
What links the two disks when their connections have disjoint support? The phase couples the curvature in one disk to a potential sourced in the other. Outside its source disk, this potential solves the homogeneous Laplace equation. It can still vary across the second disk because its boundary values there follow from the solution on the whole surface. In the common metric, solve $\Delta_g\phi_s=\nabla^a\mathcal A_{s,a}$ with $\phi_s$ vanishing at infinity for $s=1,2$. Linearity gives the two longitudinal potentials $\phi_1\pm\phi_2$. Indeed, with $F_s=d\mathcal A_s$ the full curvature two-form in disk $s$, the phase integral is
\[
\int_\Sigma(\phi_1\pm\phi_2)(F_1\pm F_2)
=\int_\Sigma(\phi_1F_1+\phi_2F_2)
\pm\int_\Sigma(\phi_1F_2+\phi_2F_1).
\]
The first integral contains only products with equal disk labels. The second pairs the potential from one disk with the curvature in the other. Subtracting the two phases in Eq.~\eqref{eq:intrinsic-finite-determinant} cancels the first integral and doubles the second. Define $Z[v_\pm]$ in the same canonical frames and follow the logarithm continuously by scaling the four amplitudes from zero. The neutral determinants cancel at the common metric, giving
\begin{equation}
\begin{aligned}
\mathcal I_{12}&=\int_\Sigma\big(\phi_1\,d\mathcal A_2+\phi_2\,d\mathcal A_1\big),&
\operatorname{Im}\ln\frac{Z[v_+]}{Z[v_-]}&=\frac{b_N}{\pi}\,\mathcal I_{12},\\
a_-&=\frac{12}{\mathcal I_{12}}\operatorname{Im}\ln\frac{Z[v_+]}{Z[v_-]}
&&(b_T=0,\ \mathcal I_{12}\ne0).
\end{aligned}
\label{eq:two-graph-phase}
\end{equation}
The numerator is measurable from the two determinants, and the denominator is calculable from the shapes alone. For the orthogonal radial packets, tangent reflection across the line of centers exchanges the graphs. It preserves the real part of the logarithm, so this ratio is a pure phase. With all four amplitudes equal to $h$ as $h\to0^+$, Eq.~\eqref{eq:intrinsic-packets-exact} gives $\mathcal I_{12}=L^2\mathcal E_f^2h^4/(4\pi R^2)+O(h^6)$. For the normalized bump above at $R=4L$, this is $\pi h^4/16+O(h^6)$, so sufficiently small nonzero amplitudes have a nonzero denominator. At larger amplitudes, computing $\mathcal I_{12}$ from the two Poisson equations keeps Eq.~\eqref{eq:two-graph-phase} exact wherever that denominator is nonzero.
\\

\noindent
A comparison of two graphs assumes a prescription for assigning phases. To remove any contribution local to a single disk, repeat the comparison after flattening the first disk, as in Fig.~\ref{fig:disk-shapes}. This gives the two additional graphs $w_\pm=(t_2 f_2,\pm u_2 g_2)$. Divide the ratio for the two bends by the ratio for the second bend alone,
\begin{equation}
\mathscr R_{12}=\frac{Z[v_+]Z[w_-]}{Z[v_-]Z[w_+]} .
\label{eq:finite-connected-ratio}
\end{equation}
In the canonical frame, $w_+$ and $w_-$ have the same metric and opposite connections, so both $\phi$ and $\psi$ change sign and both quadratic terms stay fixed. Their determinants are therefore equal by Eq.~\eqref{eq:intrinsic-finite-determinant}. More generally, a common additive local counterterm in $W$ cancels point by point in $\ln\mathscr R_{12}$. In disk one, $v_+$ agrees with $v_-$ and $w_+$ agrees with $w_-$. In disk two, $v_+$ agrees with $w_+$ and $v_-$ agrees with $w_-$, and all four graphs agree outside the disks. The cancellation also covers a common smooth local rule for rotating the normal frame, since Eq.~\eqref{eq:descent-convention} changes $W$ by the integral of the frame angle times the local curvature. Each graph must use the same geometric coupling and the same rule for assigning its frame.
\\

\noindent
Several of the sixteen sign choices give the same measurement because the metric in each disk is insensitive to both signs and the connection depends only on their product. Set $t_1=u_1=t_2=u_2=h$ in Eq.~\eqref{eq:two-graph-profiles}. For a sign choice $\boldsymbol\sigma$, the two heights in disk $s=1,2$ are multiplied by the diagonal matrix $S_s=\operatorname{diag}(\sigma_{2s-1},\sigma_{2s})$. Conjugating the normal connection matrix by $S_s$ multiplies its off-diagonal entry by $\rho_s=\det S_s=\sigma_{2s-1}\sigma_{2s}$. Thus, the connection is $\rho_1\mathcal A_1+\rho_2\mathcal A_2$.
\\

\noindent
Reversing both $\rho_1$ and $\rho_2$ leaves Eq.~\eqref{eq:intrinsic-finite-determinant} unchanged because both potentials reverse with the source. For each prescribed product of the four signs, we can choose the first three signs freely, and the fourth is then fixed. In this prescription, each of the eight choices with $\rho_1\rho_2=1$ gives $Z[v_+]$, and each of the eight with $\rho_1\rho_2=-1$ gives $Z[v_-]$. Since $\rho_1\rho_2$ is also the exponent in $\mathscr Z(h)$, we obtain
\[
\mathscr Z(h)=\mathscr R_{12}^{\,8},\qquad
\ln\mathscr R_{12}
=\frac18\sum_{\boldsymbol\sigma\in\{-1,+1\}^4}
\rho_1\rho_2 W(h\boldsymbol\sigma)
=2h^4\mathcal Q_{12}+O(h^6).
\]
The product identity holds at finite amplitude. The logarithms follow the continuous branch from $h=0$, and only the last equality uses a small-amplitude expansion. A local term cancels in both products because its value in either disk is independent of both signs in the other disk. For the normalized orthogonal packets at $R=4L$, the phase of the four-graph quotient therefore begins at $b_N h^4/16$, one eighth of the phase of $\mathscr Z(h)$.
\\

\noindent
For the orthogonal directions chosen above, the quotient has unit magnitude. If we turn one of the derivative directions, the magnitude can also change. This gives a second measurement from the same four graphs. Using the common metric $g$ of $v_+$ and $v_-$, solve $\Delta_g\psi_s=*_g d\mathcal A_s$ with $\psi_s$ vanishing at infinity for $s=1,2$, and use the $\phi_s$ of Eq.~\eqref{eq:two-graph-phase}. For real one-forms $B,C$, the identity
\[
\|B+C\|_g^2-\|B-C\|_g^2=4\int_\Sigma B\wedge *_g C
\]
follows by expanding both squares and using the symmetry of the inner product. Setting $B=d\psi_1$ and $C=d\psi_2$, the two individual squared norms cancel. Only the overlap of the potentials survives, even though the original connections have disjoint supports. Combining this real part with the phase in Eq.~\eqref{eq:two-graph-phase}, we obtain
\begin{equation}
\mathcal H_{12}=\int_\Sigma d\psi_1\wedge *_g d\psi_2,\qquad
\ln\mathscr R_{12}=-\frac{K_N}{\pi}\mathcal H_{12}
+\frac{\ii b_N}{\pi}\mathcal I_{12}.
\label{eq:finite-complex-levels}
\end{equation}
Here, the logarithm follows the path from the undeformed plane, where $\mathscr R_{12}=1$. If both geometric factors are nonzero, its real part determines $K_N$, and its imaginary part determines $b_N$ and $a_-=12b_N/\pi$. The individual chiral levels are then $k_L=K_N/2+b_N$ and $k_R=K_N/2-b_N$. For example, take the first radial packet derivative along the line of centers and the second at angle $\pi/4$ to that line. The nonzero sine and cosine in Eq.~\eqref{eq:intrinsic-even-odd-packets} give nonzero leading terms in both geometric factors for sufficiently small nonzero common amplitude. In contrast, Eq.~\eqref{eq:finite-complex-levels} itself holds at finite amplitude.
\\

\noindent
We can reduce the calculation further. Since the two connections have disjoint supports, the longitudinal potential of the first disk suffices to compute both overlaps. Define
\begin{equation}
\mathcal D_{12}=\int_\Sigma d\phi_1\wedge *_g\mathcal A_2,\qquad
\mathcal P_{12}=\int_\Sigma d\phi_1\wedge\mathcal A_2 .
\label{eq:intrinsic-two-overlaps}
\end{equation}
The forms $\mathcal A_1$ and $\mathcal A_2$ have disjoint supports. Expanding their vanishing inner product into exact and coexact parts gives $\mathcal D_{12}=-\mathcal H_{12}$, since the mixed inner products of an exact and a coexact form integrate to zero. For the wedge product, $\int_\Sigma d\phi_1\wedge d\phi_2$ vanishes by Stokes' theorem, and $\int_\Sigma *_g d\psi_1\wedge *_g d\psi_2=\int_\Sigma d\psi_1\wedge d\psi_2$ vanishes for the same reason. The two surviving terms give
\[
0=\int_\Sigma\mathcal A_1\wedge\mathcal A_2
=\int_\Sigma(d\phi_1\wedge *_g d\psi_2-d\phi_2\wedge *_g d\psi_1)
=\mathcal P_{12}-\mathcal P_{21}.
\]
Here, the indices of $\mathcal P_{21}$ are interchanged relative to $\mathcal P_{12}$. Since $d(\phi_1\mathcal A_2)=d\phi_1\wedge\mathcal A_2+\phi_1F_2$, integration over the surface gives $\int_\Sigma\phi_1F_2=-\mathcal P_{12}$. Interchanging the disks gives $\int_\Sigma\phi_2F_1=-\mathcal P_{21}$. Integration by parts in Eq.~\eqref{eq:two-graph-phase} now gives $\mathcal I_{12}=-2\mathcal P_{12}$. Thus,
\begin{equation}
\pi\ln\mathscr R_{12}=K_N\mathcal D_{12}-2\ii b_N\mathcal P_{12}.
\label{eq:intrinsic-two-overlap-ratio}
\end{equation}
The connection in each disk vanishes in the other disk. Its longitudinal potential extends across both disks, allowing a local deformation to probe correlations over a finite distance.
\\

\noindent
To isolate the phase, measure lengths in units of the disk radius and take centers $X_1=(0,0)$ and $X_2=(R,0)$ with $R>2$. For a nonzero real smooth radial function $\chi$ supported inside the unit disk, choose the height in disk $s$ of the plus graph to be $\eta(\chi,\partial_s\chi)(x-X_s)$, with $\eta$ a real amplitude and no sum over $s$. This amounts to $t_s=\eta$ and $u_s=-\eta$ in the preceding convention.
\\

\noindent
Reflection in the line of centers preserves $g$ and $\mathcal A_1$ and reverses $\mathcal A_2$ as a pulled-back one-form. The unique solution for $\phi_1$ with zero value at infinity is even under this reflection. Denote the reflection by $\iota$ and its action on forms by $\iota^*$. Since $\iota$ preserves lengths and reverses orientation, it reverses the sense of the quarter turn represented by the Hodge star on one-forms. Thus, $\iota^*(*_g B)=-*_g(\iota^*B)$ for any one-form $B$. This extra sign cancels the sign from $\mathcal A_2$ in the first of the two integrands,
\[
\iota^*(d\phi_1\wedge *_g\mathcal A_2)=d\phi_1\wedge *_g\mathcal A_2,
\qquad
\iota^*(d\phi_1\wedge\mathcal A_2)=-d\phi_1\wedge\mathcal A_2.
\]
For an integrable two-form $\omega$, the change of orientation gives $\int_\Sigma\iota^*\omega=-\int_\Sigma\omega$. Hence, $\mathcal D_{12}=-\mathcal D_{12}=0$ for every amplitude, while the second identity allows a nonzero $\mathcal P_{12}$.
\\

\noindent
The sign of the phase follows from the leading moment as $\eta\to0$. Write $\chi_b=\partial_b\chi$, with additional subscripts denoting further derivatives, and evaluate $\chi$ relative to the center of each disk. Expanding the graph frame and integrating by parts, we find
\begin{align}
(\mathcal A_s)_a
&=\frac{\eta^2}{2}\sum_{b=1}^2
\big(\chi_b\chi_{abs}-\chi_{bs}\chi_{ab}\big)+O(\eta^4),\nonumber\\
\int_{\mathbb R^2} d^2x\,(\mathcal A_s)_a
&=-\eta^2\mathcal Q_\chi\delta_{as}+O(\eta^4),\qquad
\mathcal Q_\chi=\int_{\mathbb R^2} d^2x\sum_{b=1}^2\chi_{1b}^2
=\frac{\mathcal E_\chi}{2}>0 .
\label{eq:intrinsic-radial-moment}
\end{align}
Here, $\mathcal E_\chi=\int_{\mathbb R^2} d^2x\,(\Delta\chi)^2$, and the factor $1/2$ follows from radial symmetry. Indeed, integration by parts in $x^a$ turns the first product in the expansion into the negative of the second under the integral. The resulting matrix with indices $a,s=1,2$ is proportional to $\delta_{as}$ by rotational symmetry. Its trace, after removing the factor $-\eta^2$, is $\sum_{a,b=1}^2\int_{\mathbb R^2}d^2x\,\chi_{ab}^2=\mathcal E_\chi$, since two integrations by parts give $\int_{\mathbb R^2}d^2x\,\chi_{12}^2=\int_{\mathbb R^2}d^2x\,\chi_{11}\chi_{22}$.
\\

\noindent
For $x$ in the second disk, solve the divergence equation for $\phi_1$ to leading order using the flat Green function $G_0(x)=\ln|x|/(2\pi)$. The metric differs from the flat metric by $O(\eta^2)$, and the source already starts at $O(\eta^2)$. For $a=1,2$, this gives
\begin{align*}
\partial_a\phi_1(x)
&=\sum_{b=1}^2\int_{\mathbb D_1}d^2y\,
\partial_{x^a}G_0(x-y)\,\partial_{y^b}(\mathcal A_1)_b(y)+O_R(\eta^4)\\
&=\sum_{b=1}^2\int_{\mathbb D_1}d^2y\,
(\partial_a\partial_b G_0)(x-y)\,(\mathcal A_1)_b(y)+O_R(\eta^4).
\end{align*}
The sign from integration by parts cancels the sign from $\partial_{y^b}G_0(x-y)=-\partial_{x^b}G_0(x-y)$. The subscript on $O_R$ allows the bound to depend on the fixed separation $R$. Apply the divergence identity in Eq.~\eqref{eq:intrinsic-packet-dipoles} to the first line. For each such $x$, the test function $y\mapsto\partial_{x^a}G_0(x-y)$ is harmonic in disk one. Since the leading connection moment there points along axis one, we get
\[
\partial_a\phi_1(x)
=-\eta^2\mathcal Q_\chi\,(\partial_a\partial_1G_0)(x-X_1)
+O_R(\eta^4).
\]
In disk two, the leading potential is itself harmonic. To use the curl identity in Eq.~\eqref{eq:intrinsic-packet-dipoles}, write $\mathcal P_{12}=-\int_{\mathbb D_2}\phi_1\,d\mathcal A_2$. The leading connection moment now points along axis two, so $\epsilon^{12}=1$ selects the first derivative of the potential. Thus, the order-$\eta^4$ term in $\mathcal P_{12}$ is
\[
(-\eta^2\mathcal Q_\chi)^2\,\partial_1^2G_0(R,0)
=\frac{\eta^4\mathcal Q_\chi^2}{2\pi}\,
\frac{d^2}{dR^2}\ln R
=-\frac{\eta^4\mathcal Q_\chi^2}{2\pi R^2}.
\]
For every $R>2$, multiplying the $O_R(\eta^4)$ error in the gradient by the second connection gives an error of order $\eta^6$. Combining this result with reflection symmetry, we find
\begin{equation}
\mathcal P_{12}=-\frac{\eta^4\mathcal Q_\chi^2}{2\pi R^2}
+O_R(\eta^6),\qquad
|\mathscr R_{12}|=1,\qquad
\arg\mathscr R_{12}=-\frac{2b_N}{\pi}\mathcal P_{12}.
\label{eq:intrinsic-radial-phase}
\end{equation}
The last two identities hold at finite amplitude on the branch continuous from the plane. For every fixed $R>2$, sufficiently small nonzero $\eta$ gives a nonzero phase whenever $b_N\ne0$. In this geometry, the quotient measures the signed current imbalance independently of the sum of the two levels.

\subsubsection{Curvature Measurements and Phase Ambiguity}

\noindent
Suppose we know the metric and can measure the normal curvature in each disk. We can then calculate both geometric factors by solving just one scalar Poisson equation. Denote the disks by $\mathbb D_1,\mathbb D_2$ and use the canonical graph frame. Here, $F_s=d\mathcal A_s$ is the full curvature two-form, distinct from the quadratic curl scalar $F_s^{(2)}$. Stokes' theorem gives $\int_{\mathbb D_s}F_s=0$ separately for $s=1,2$. On the common metric of the two full graphs, solve $\Delta_g\psi_1=*_g F_1$ with $\psi_1$ vanishing at infinity.
\\

\noindent
This potential is harmonic throughout $\mathbb D_2$. There, define $\eta_1$ by $d\eta_1=-*_g d\psi_1$, integrating from any fixed point in $\mathbb D_2$. The integral is path independent since $d(*_g d\psi_1)=0$ there and $\mathbb D_2$ is simply connected, meaning that every closed path in it can shrink to a point without leaving the disk. One then needs only the two curvature pairings
\[
\mathcal H_{12}=-\int_{\mathbb D_2}\psi_1 F_2,\qquad
\mathcal I_{12}=2\int_{\mathbb D_2}\eta_1 F_2 .
\]
The first identity follows by integrating the definition of $\mathcal H_{12}$ by parts. For the second, $\mathcal A_1=0$ on $\mathbb D_2$ gives $d\phi_1=-*_g d\psi_1$, so $\phi_1-\eta_1$ is constant there. In the other cross term, transfer the Laplacian from $\psi_1$ to $\phi_2$ and use the divergence equation for $\phi_2$. This gives
\[
\begin{aligned}
\int_\Sigma\phi_2F_1
&=\int_\Sigma\psi_1(\Delta_g\phi_2)\,\mathrm{vol}_g
=-\int_{\mathbb D_2}\mathcal A_2\wedge *_g d\psi_1\\
&=\int_{\mathbb D_2}\mathcal A_2\wedge d\eta_1
=\int_{\mathbb D_2}\eta_1 F_2.
\end{aligned}
\]
The boundary term vanishes since $\mathcal A_2$ is supported in the interior of $\mathbb D_2$. The two cross terms are equal, accounting for the factor of two. The additive constant in either potential drops out because the second disk carries zero total flux.
\\

\noindent
For a direct integral evaluation of the finite two-disk measurement, use an oriented conformal coordinate $z$ on the compactified graph sphere with the point at infinity removed. Write $g=\exp(2\sigma)|dz|^2$, where $\sigma$ is its real conformal factor. Both $d(*_g d\psi_1)=F_1$ and the Hodge star on one-forms are independent of $\sigma$ in this coordinate. Let $w\in \mathbb D_1$, $z\in \mathbb D_2$, and choose a positive coordinate length $L_*$, a continuous choice of $\arg(z-w)$, and the kernel $\ln(|z-w|/L_*)/(2\pi)$ for the scalar Laplacian. Such an angle exists on $\mathbb D_1\times \mathbb D_2$ because this product can be continuously contracted to a point and the two disks are disjoint. For $z-w=r\exp(\ii\alpha)$, $r>0$, the star takes $dr/r$ to $d\alpha$. The planar identity $*_g d_z\ln|z-w|=d_z\arg(z-w)$ therefore gives
\[
\psi_1(z)=\frac1{2\pi}\int_{\mathbb D_1}\ln\!\frac{|z-w|}{L_*}\,F_1(w),\qquad
\eta_1(z)=-\frac1{2\pi}\int_{\mathbb D_1}\arg(z-w)\,F_1(w)
\]
up to constants. Substitution into the two curvature pairings above and Eq.~\eqref{eq:finite-complex-levels} yields
\[
\ln\mathscr R_{12}=\frac1{2\pi^2}\int_{\mathbb D_1\times \mathbb D_2}
\left[K_N\ln\!\frac{|z-w|}{L_*}-2\ii b_N\arg(z-w)\right]
F_1(w)\wedge F_2(z) .
\]
Both forms in the last integral are pulled back from their own disks, ordered with $\mathbb D_1$ first. The zero fluxes remove the reference length and the choice of angle branch. The real and imaginary kernels are smooth on the compact supports, so this calculation requires no coincident-point prescription once the four-graph quotient has been formed.
\\

\noindent
For a graph specified by its heights, the Cartesian coordinates of the original plane are often the easiest ones to use. We give an iterative procedure in those coordinates and bound its error in terms of the largest slope. Write $M=\sqrt{\det g}\,g^{-1}$ and let $a_s=(\mathcal A_{s,1},\mathcal A_{s,2})^{\mathsf T}$ be the component column of the canonical connection on disk $s$. The rotated column $b_s=(\mathcal A_{s,2},-\mathcal A_{s,1})^{\mathsf T}$ satisfies $F_s=(\nabla\cdot b_s)\,dx^1\wedge dx^2$, with $\nabla$ the flat Cartesian gradient here. Thus, $w=\nabla\psi_1$ solves $\nabla\cdot(Mw)=\nabla\cdot b_1$.
\\

\noindent
Let $P$ project a square-integrable vector field onto gradients by the Fourier multiplier $kk^{\mathsf T}/|k|^2$ for $k\in\mathbb R^2\setminus\{0\}$. Then, $Pw=w$ and $P(Mw)=P b_1$, since $Mw-b_1$ is divergence free. At each such momentum, $P$ retains the component parallel to $k$. The value at the isolated point $k=0$ does not affect the squared norm $\|u\|_2^2=\int_{\mathbb R^2}d^2x\,\sum_{a=1}^2 |u_a(x)|^2$.
\\

\noindent
At a given point, the largest singular value of $V$ is the maximum length of the image of a unit vector under $V$. Let $S$ be the supremum of that length over the graph. The eigenvalues of $g=\mathbf1+VV^{\mathsf T}$ then lie in $[1,1+S^2]$. For eigenvalues $\lambda_1,\lambda_2$ of $g$, the two eigenvalues of $M$ are $\sqrt{\lambda_2/\lambda_1}$ and $\sqrt{\lambda_1/\lambda_2}$. They are reciprocal and belong to $[\Lambda^{-1},\Lambda]$ with $\Lambda=\sqrt{1+S^2}$. Put $c=(\Lambda+\Lambda^{-1})/2$, $T u=P[(\mathbf1-M/c)u]$, and $\rho=(\Lambda-\Lambda^{-1})/(\Lambda+\Lambda^{-1})<1$. Since $Pw=w$, we have $Tw=w-c^{-1}P(Mw)=w-c^{-1}P b_1$. Equivalently, the projected equation is $w=c^{-1}P b_1+Tw$.
\\

\noindent
The choice of $c$ makes the two endpoints of the spectral bound for $M/c$ equidistant from one. Thus, the same estimate controls both principal directions of the metric. The projection $P$ is orthogonal in the flat $L^2$ norm and $\|\mathbf1-M/c\|\leq\rho$ pointwise. Each application of $T$ therefore reduces the norm by a factor of at most $\rho$. For every integer $n\geq0$, we obtain
\[
w_n=\frac1c\sum_{j=0}^n T^jP b_1,\qquad
\|w-w_n\|_2\leq E_n,\qquad
E_n=\frac{\rho^{n+1}\|b_1\|_2}{c(1-\rho)} .
\]
Here, $T^0$ is the identity. Substituting the projected equation into itself $n+1$ times yields $w-w_n=T^{n+1}w$. Its norm is bounded by $\rho^{n+1}\|w\|_2$, which tends to zero as the integer $n\to+\infty$. To obtain a bound using only the input, note that $\|T^j P b_1\|_2\leq\rho^j\|b_1\|_2$ for $j=0,1,2,\ldots$, so the estimate is the sum of a geometric tail starting at $j=n+1$.
\\

\noindent
The inner product is $\langle u,v\rangle=\int_{\mathbb R^2}d^2x\,\sum_{a=1}^2u_a(x)v_a(x)$ for real vector fields. To translate the two curvature pairings into this inner product, put $J=\left(\begin{smallmatrix}0&-1\\1&0\end{smallmatrix}\right)$. In Cartesian components, the Hodge star of a one-form with column $u$ has column $JMu$. Indeed, wedging the one-form with column $v$ on the left of the starred form gives the density $v^{\mathsf T}Mu$, as required by the star's definition. On disk two, we thus have $\nabla\eta_1=-JMw$ and $b_2=-Ja_2$. With $F_2=(\nabla\cdot b_2)\,dx^1\wedge dx^2$, integration by parts now gives
\[
\begin{aligned}
\mathcal H_{12}&=\langle b_2,\nabla\psi_1\rangle=\langle b_2,w\rangle,\\
\mathcal I_{12}&=-2\langle b_2,\nabla\eta_1\rangle
=-2\langle Ja_2,JMw\rangle=-2\langle Ma_2,w\rangle .
\end{aligned}
\]
In the second line, $J^{\mathsf T}J=\mathbf1$ and $M^{\mathsf T}=M$. Only the values on disk two are needed, since $a_2$ and $b_2$ vanish elsewhere. Replacing $w$ by $w_n$ in these expressions and applying the Cauchy--Schwarz inequality $|\langle u,v\rangle|\leq\|u\|_2\|v\|_2$ gives absolute errors at most $\|b_2\|_2 E_n$ and $2\|M a_2\|_2 E_n$, respectively. Every term uses only the graph slopes, their derivatives in the canonical connection, and the stated flat Fourier multiplier. If an estimated factor has magnitude larger than its error bound, the finite sum already determines its sign.
\\

\noindent
The number of terms needed depends on the slope. Substituting $\Lambda^2=1+S^2$ into the contraction factor gives
\[
\rho=\frac{\Lambda^2-1}{\Lambda^2+1}
=\frac{S^2}{2+S^2},\qquad
c(1-\rho)=\Lambda^{-1},\qquad
E_n=\Lambda\rho^{n+1}\|b_1\|_2 .
\]
For example, if $S\leq1$, then $\rho\leq 1/3$ and $\Lambda\leq\sqrt2$. With seven terms, $n=6$, the gradient error is at most $\sqrt2\,\|b_1\|_2/3^7$, less than $0.00065\,\|b_1\|_2$ for $\|b_1\|_2>0$. The bound compares the error with the size of the source. A small geometric overlap can require more terms to determine the sign of the signal.
\\

\noindent
A measurement on the final graphs alone cannot count how many complete turns the phase made as the bends grew. It determines only the phase modulo $2\pi$. To use this measurement without first following a continuous path, write $\Phi_{\rm pr}=\operatorname{Arg}\mathscr R_{12}\in(-\pi,\pi]$ for its principal phase and $\theta=\mathcal I_{12}/\pi$ for the real geometric integral computed from the two shapes. When $\mathcal H_{12}\ne0$ and $\theta\ne0$, Eq.~\eqref{eq:finite-complex-levels} gives
\[
K_N=-\frac{\pi\ln|\mathscr R_{12}|}{\mathcal H_{12}},\qquad
b_N=\frac{\Phi_{\rm pr}+2\pi m}{\theta},\qquad
|\Phi_{\rm pr}+2\pi m|\leq \frac{K_N|\theta|}{2},\qquad m\in\mathbb Z .
\]
The inequality follows from $k_L,k_R\geq0$ in a unitary theory. Adjacent choices of $m$ differ by $2\pi$ in the numerator, so $K_N|\theta|<2\pi$ guarantees a unique value for physically consistent data. In this range, $|b_N\theta|<\pi$ and the measured principal phase itself gives $m=0$. For a larger signal, one can list the allowed integers or follow the phase continuously from the plane. These statements concern the same fixed geometric coupling and the same local-frame rule used to form the quotient.

\subsubsection{Stress Response and Unitarity Bounds}

\noindent
To isolate the tangent anomaly, switch off the second height in both disks. The unused normal vector then stays constant, so the normal connection vanishes at every amplitude. The bends still change distances and therefore couple to the stress tensor. Use the same disjoint disks, radial bump $f$, and unit directions $e_s=(\cos\theta_s,\sin\theta_s)$, and take $v^1=t_1g_1+t_2g_2$, $v^2=0$, with $g_s=L e_s\cdot\nabla f_s$ for the translated bump $f_s$ in disk $s=1,2$. The overall sign of $g_s$ is immaterial here because each profile enters twice.
\\

\noindent
Within each disk, the metric perturbation is $t_s^2\partial_a g_s\partial_b g_s$, with $a,b=1,2$. Thus, $\mathcal S_{12}=\partial_{t_1}^2\partial_{t_2}^2W|_{t_1=t_2=0}$ receives a single two-center stress-tensor contraction. In the quadratic metric response of Eq.~\eqref{eq:stress-source-expansion-main}, its factor is $(1/8)\times2\times(2!)^2=1$ from the two assignments of the disks and the two repeated derivatives. Disjoint support removes local terms.
\\

\noindent
To see which components of the stress tensor are measured, write $z=x^1+\ii x^2$ and $2\partial_{\bar z}=\partial_1+\ii\partial_2$. At separated points on the plane, the stress tensor is symmetric and traceless. Thus, $T_{22}=-T_{11}$ and $T_{21}=T_{12}$. Changing coordinates gives
\[
T_{zz}=\tfrac14(T_{11}-2\ii T_{12}-T_{22})
=\tfrac12(T_{11}-\ii T_{12}),\qquad
T_{\bar z\bar z}=\tfrac12(T_{11}+\ii T_{12}).
\]
Putting $\tau_a=\partial_a g_s$ for $a=1,2$ in one disk, we obtain
\[
\begin{aligned}
\sum_{a,b=1}^2 \tau_a \tau_b T^{ab}
&=(\tau_1^2-\tau_2^2)T_{11}+2\tau_1\tau_2T_{12}\\
&=(\tau_1+\ii \tau_2)^2 T_{zz}+(\tau_1-\ii \tau_2)^2 T_{\bar z\bar z}.
\end{aligned}
\]
The mixed two-point function of the two chiral components is zero at distinct points because their conformal weights differ. The disjoint disks therefore probe two separate products of gradient squares. This calculation fixes which of the two complex phases multiplies each central charge.
\\

\noindent
For the holomorphic component, $\tau_1+\ii \tau_2=2\partial_{\bar z}g_s$. With $r,\psi$ the polar coordinates about a disk center, $0<r<L$ and $0\leq\psi<2\pi$, we have $g_s=L f'(r)\cos(\psi-\theta_s)$ and $2\partial_{\bar z}=\exp(\ii\psi)(\partial_r+\ii r^{-1}\partial_\psi)$. The radial and angular derivatives give $L\exp(\ii\psi)[f''\cos(\psi-\theta_s)-\ii(f'/r)\sin(\psi-\theta_s)]$. Expanding the sine and cosine, using $\Delta f=f''+f'/r$, yields
\[
2\partial_{\bar z}g_s=\frac{L}{2}\left[
\exp(\ii\theta_s)\Delta f+
\exp\big(\ii(2\psi-\theta_s)\big)(f''-f'/r)\right].
\]
Smoothness of the radial bump keeps $f'/r$ finite at the origin. The angular harmonics of the square have indices $0,2,4$. Write $\zeta_s$ for the complex position relative to the center of disk $s$. Differentiating the geometric series $\sum_{j=0}^\infty u^j=(1-u)^{-1}$ three times for $|u|<1$ and dividing by $3!$ gives the coefficients $\binom{m+3}{3}=(m+1)(m+2)(m+3)/6$. Thus, the stress kernel expands as
\[
\frac{1}{(z-w)^4}
=\frac{\exp(-4\ii\varphi)}{R^4}
\sum_{m=0}^\infty\binom{m+3}{3}
\left(\frac{\zeta_1-\zeta_2}{R\exp(\ii\varphi)}\right)^m .
\]
Convergence is uniform since $|\zeta_1-\zeta_2|/R\leq 2L/R<1$. For $m>0$, each monomial has a strictly positive angular index in at least one disk. The angular average of $\exp(\ii n\psi)$ over $0\leq\psi<2\pi$ is zero for every nonzero integer $n$ and one for $n=0$. Since the gradient square supplies only nonnegative indices, angular integration selects the constant term of each factor. It gives $L^2\exp(2\ii\theta_s)\mathcal E_f/4$ per disk. The antiholomorphic contraction is the complex conjugate with its own central charge. With $T(z)=-2\pi T_{zz}$ and $\langle T(z)T(w)\rangle=c_h/[2(z-w)^4]$, the factor multiplying the two radial integrals is $c_h/(8\pi^2)$ for the holomorphic polarization and $c_{\bar h}/(8\pi^2)$ for its conjugate. This agrees with Eq.~\eqref{eq:sphere-stress-helicity-main}. Putting $\Phi=2(\theta_1+\theta_2)-4\varphi$, one obtains the full mixed response
\begin{equation}
\mathcal S_{12}=\frac{L^4\mathcal E_f^2}{128\pi^2R^4}
\big[c_h\exp(\ii\Phi)+c_{\bar h}\exp(-\ii\Phi)\big],
\qquad R>2L .
\label{eq:intrinsic-tangent-packets}
\end{equation}
Here, $c_h$ and $c_{\bar h}$ are the holomorphic and antiholomorphic central charges, respectively, and $c_R$ and $c_L$ are used in our convention. With the centers on the first axis, $\theta_1=0$ and $\theta_2=\pi/4$ eliminate the even part and give an imaginary response proportional to $c_h-c_{\bar h}=-\kappa$. Its $R^{-4}$ dependence measures the tangent anomaly, while the $R^{-2}$ dependence of Eq.~\eqref{eq:intrinsic-packets-exact} measures the normal anomaly.
\\

\noindent
Only four partition functions are needed to measure this stress. For the specified profiles, the induced metric is even in $t_1$ and $t_2$ separately, and the normal connection vanishes. If $Z(t_1,t_2)$ is evaluated in the same graph frame and we take $h\to0^+$, the logarithm on its branch continuous from zero gives
\[
\frac{4}{h^4}\ln\frac{Z(h,h)Z(0,0)}{Z(h,0)Z(0,h)}
=\mathcal S_{12}+O(h^2).
\]
The logarithm cancels every term involving only one disk, and the mixed Taylor coefficient of $t_1^2t_2^2$ is $\mathcal S_{12}/4$. The error bound assumes six continuous shape derivatives, as in Eq.~\eqref{eq:intrinsic-extraction-main}. For the common normalized bump $\mathcal E_f=2\pi$, $R=4L$, and the respective directions that isolate the odd parts of the two measurements, one has $b_N=32\operatorname{Im}\mathcal Q_{12}$ and $\kappa=-8192\operatorname{Im}\mathcal S_{12}$. Indeed, $L^2\mathcal E_f^2/(8\pi^2R^2)=1/32$ in the current response, while $L^4\mathcal E_f^2/(128\pi^2 R^4)=1/8192$ in the stress response, with $\Phi=\pi/2$. The two planar measurements therefore predict the sphere coefficient of the minimally coupled intrinsic theory as $a_-=(384\operatorname{Im}\mathcal Q_{12}-4096\operatorname{Im}\mathcal S_{12})/\pi$.
\\

\noindent
We now restore both heights to measure the sum of the two current levels. This information is in the real part of the two-disk response, which measures $K_N$ in Eq.~\eqref{eq:intrinsic-level-square-test}. Use the orthogonal normal components of Eq.~\eqref{eq:intrinsic-packet-connection}, set $\delta=\theta_1+\theta_2-2\varphi$, and denote the full mixed derivative of $W$ by $\mathcal Q(\delta)$, with $\mathcal Q(\pi/2)=\mathcal Q_{12}$.
\\

\noindent
To fix the real sign, take a right mover of normal weight $q$. Under $\Omega\mapsto\Omega+d\lambda_N$, its field transforms by $\exp(\ii q\lambda_N)$, so its covariant chiral operator is $\partial_{\bar z}-\ii q\Omega_{\bar z}$. Here, $\partial_{\bar z}=(\partial_1+\ii\partial_2)/2$ and $\Omega_{\bar z}=(\Omega_1+\ii\Omega_2)/2$. For an invertible kinetic operator $D$, the identities $\delta\ln\det D=\operatorname{Tr}(D^{-1}\delta D)$ and $\delta D^{-1}=-D^{-1}(\delta D)D^{-1}$ follow from differentiating the determinant and $DD^{-1}=\mathbf1$. The trace sums internal indices and integrates the operator kernel's diagonal over the plane. Since $D$ is linear in the connection, the mixed derivative of its logarithmic determinant is $-\operatorname{Tr}[G(-\ii q A_{1,\bar z})G(-\ii q A_{2,\bar z})]$, with $G(z,w)=1/[\pi(z-w)]$. Since $G(w,z)=-G(z,w)$, this gives the kernel $-q^2/[\pi^2(z-w)^2]$ for the two connection insertions.
\\

\noindent
The angular decomposition of $A_{s,a}$ above gives harmonics $0$ and $2$ in $A_{s,\bar z}=(A_{s,1}+\ii A_{s,2})/2$. The holomorphic expansion in the disjoint disks therefore selects its constant harmonic in each disk, whose integral is $L\mathcal E_f\exp(\ii\theta_s)/4$. The left mover gives the conjugate angular factor. The combination of angular factors is $-k_R\exp(\ii\delta)-k_L\exp(-\ii\delta)$. Expanding the exponentials yields
\begin{equation}
\mathcal Q(\delta)=\frac{L^2\mathcal E_f^2}{16\pi^2R^2}
\big[-K_N\cos\delta+\ii(k_L-k_R)\sin\delta\big],
\qquad R>2L .
\label{eq:intrinsic-even-odd-packets}
\end{equation}
Thus, parallel packet directions along the line of centers measure $K_N$ through the real part. In contrast, the previously used orthogonal directions measure $k_L-k_R$ through the imaginary part. Local changes of source convention cannot couple the two disjoint disks.
\\

\noindent
A measurement of the sum $K_N$ limits the possible difference between the two current levels. The physical reason is that each level is nonnegative. For the free determinants, they are sums of squared charges. More generally, in a unitary intrinsic two-dimensional conformal theory with a conserved normal current, each chiral level is the squared norm of the state created by that chiral current in radial quantization~\cite{Karateev:2020axc}. In this description, a circle centered on an insertion plays the role of a time slice. The state created at the origin has its conjugate at infinity. With $z$ the chiral coordinate, the norm is $\lim_{|z|\to+\infty}z^2\langle J(z)J(0)\rangle=k_X$ for chirality $X=L,R$, and positivity requires $k_X\geq0$.
\\

\noindent
At distinct points, the chiral current two-point functions have the same inverse-square coordinate dependence as for a unit-charge fermion, with the two levels as their coefficients. At fixed sum, increasing the absolute difference lowers the smaller level. Positivity requires that level to remain nonnegative. Equivalently, $K_N-|k_L-k_R|=2\min(k_L,k_R)\geq0$, so $|k_L-k_R|\leq K_N$. If the frame descents exhaust the cubic tilt variation with the regular sources fixed, Eqs.~\eqref{eq:central} and~\eqref{eq:intrinsic-even-odd-packets} give
\begin{equation}
\left|\pi a_- -\frac{\kappa}{2}\right|\leq6K_N .
\label{eq:intrinsic-unitary-current-bound}
\end{equation}
Equality requires one chiral normal-current level to vanish and holds whenever it does. The sum of the intrinsic chiral central charges is also measurable from the real stress response at $\Phi=0$ in Eq.~\eqref{eq:intrinsic-tangent-packets}. Since $|\kappa|\leq c_L+c_R$, the two even responses alone give $|\pi a_-|\leq6K_N+(c_L+c_R)/2$. A purely left-moving charged intrinsic theory attains this last bound, as does its chirality reverse. These bounds concern an intrinsic sector with the minimal induced sources. For an independent common sector that also responds, extracting the intrinsic levels requires subtracting its contribution to the mixed derivatives.
\\

\noindent
For example, fix $\mathcal E_f=2\pi$ and $R=4L$ in both experiments. Use the same two angles $\theta_1=0$ and $\theta_2=\pi/4$ with $\varphi=0$. In the current measurement, $\delta=\pi/4$, while in the stress measurement, $\Phi=2\delta=\pi/2$. Eqs.~\eqref{eq:intrinsic-even-odd-packets} and~\eqref{eq:intrinsic-tangent-packets} then give
\[
64\sqrt2\,\mathcal Q(\pi/4)=-K_N+2\ii b_N,\qquad
8192\,\mathcal S_{12}=-\ii\kappa .
\]
The first experiment uses both normal directions in each disk. The second uses only one. Together, their imaginary parts determine both signed anomalies without changing the radii, separation or angular settings. For the current measurement, positivity also constrains the imaginary part directly, since $|\operatorname{Im}\mathcal Q(\pi/4)|\leq-\operatorname{Re}\mathcal Q(\pi/4)$ follows from $|2b_N|\leq K_N$.

\subsubsection{Pair Contacts on Spherical Defects}

\noindent
On the sphere, the weight $T_-$ vanishes when the four points coincide in two pairs. How can the correlation between the disks survive this measurement? An ordinary delta function samples the weight at coincidence and gives zero. A derivative of a delta function transfers a derivative to the weight by integration by parts, with a minus sign. With one derivative in each pair, the signs cancel and the contact probes a mixed derivative. This derivative can be nonzero even if bringing either pair together makes the weight vanish. For an explicit component, take the normal indices to be $(1,2,1,2)$ and choose
\begin{align}
n_1&=(0,0,1),& n_2&=(\sin u,0,\cos u),\nonumber\\
n_3&=(1,0,0),& n_4&=(\cos v,\sin v,0),
\qquad u,v\in\mathbb R.
\label{eq:intrinsic-double-diagonal-paths}
\end{align}
Here, $u,v$ are small angular parameters, distinct from the shape fields $v^i$. This component is $T_{-,1212}=E(\mathcal A-\mathcal C)$, and the displayed paths give
\begin{equation}
E=(\sin u+\cos u-1)\sin v,
\qquad
\left.\partial_u\partial_v T_{-,1212}\right|_{u=v=0}=-1.
\label{eq:intrinsic-double-diagonal-jet}
\end{equation}
Indeed, $\mathcal A=0$ and $\mathcal C=1$ at $u=v=0$, while $E$ begins with $uv$. In the product rule for $\partial_u\partial_v T_{-,1212}$, every term involving $E$ or one of its first derivatives vanishes there. Only $(\partial_u\partial_v E)(\mathcal A-\mathcal C)=1(0-1)$ survives. Varying either separation alone leaves the weight zero because the other pair still coincides. The mixed derivative measures the coefficient of $uv$ as both pairs separate. The nonzero derivative shows explicitly why the differentiated intrinsic contacts survive a test that vanishes pointwise at either pair coincidence. Eq.~\eqref{eq:intrinsic-polarized-fourth} evaluates such contacts on smooth planar profiles without multiplying derivatives of delta functions.
\\

\noindent
The distinct behavior on double and triple diagonals can also be checked locally on the sphere. Let $p,q\in S^2$ be distinct pair centers, and let $u\in T_pS^2$ and $v\in T_qS^2$ be small tangent vectors with a common size parameter $\varepsilon\to0^+$, so $|u|,|v|=O(\varepsilon)$. Expanding $n_2=p+u-|u|^2p/2+O(\varepsilon^3)$ and $n_4=q+v-|v|^2q/2+O(\varepsilon^3)$ around $n_1=p,n_3=q$ gives
\begin{equation}
T_{-,1212}
=-(1-p\cdot q)^2
\det\big(P_p,(0,u),P_q,(0,v)\big)+O(\varepsilon^3),
\qquad P_p=(1,p),\quad P_q=(1,q).
\label{eq:intrinsic-double-jet-general}
\end{equation}
Subtract row one from row two and row three from row four. The leading determinant then contains one power of each separation, so the remaining factor $\mathcal A-\mathcal C$ can be evaluated at $u=v=0$. The vectors inside the determinant are its ordered rows. Thus, the test has a quadratic zero on a generic double diagonal, and its mixed pair derivative is not forced to vanish. The explicit unit-sphere paths in Eq.~\eqref{eq:intrinsic-double-diagonal-paths} give $-1$ in Eq.~\eqref{eq:intrinsic-double-diagonal-jet}, whereas the triple-diagonal test uses the higher-order zero in Appendix~\ref{sec:all-collisions-main}.
\\

\noindent
To evaluate the full sphere observable, we use the induced spherical connection and the inverse sphere Laplacian. This procedure retains the derivatives at pair coincidence. This is precisely the normal-current functional evaluated in Eqs.~\eqref{eq:normal-calibration-polynomial-main} and~\eqref{eq:normal-calibration-value-main}. Its finite contraction gives
\begin{equation}
\mathcal J_{-,\mathrm I}=2304\ii,
\qquad \mathcal J_{-,\mathrm{II}}=-2304\ii,
\qquad
a_{-,\mathrm I}=-a_{-,\mathrm{II}}=\frac{24}{\pi}.
\label{eq:intrinsic-sphere-values-main}
\end{equation}
These values use $b_{N,\mathrm I}=2$ and $b_{N,\mathrm{II}}=-2$ with $b_T=0$. Thus, the entire odd sphere response in this example is carried by the fourth functional derivative of $W$ supported on coincident pairs. However, the separated four-displacement function is identically zero.
\\

\noindent
The intrinsic displacement operator vanishes at first order around the plane because neither induced source has a linear shape variation. Hence, the separated intrinsic four-point kernel vanishes in each theory. In contrast, the fourth functional derivative of $W$ need not vanish on coincident configurations. The planar tilt measurement of Eq.~\eqref{eq:real-tilt-extraction} gives $\mathcal P=(b_N-b_T)/(4\pi)$, so the difference in $b_N$ alone fixes its change. With $\Delta\mathcal P=\mathcal P_{\mathrm{II}}-\mathcal P_{\mathrm I}$ and the analogous convention for $\Delta a_-$ and $\Delta\kappa$, the two theories therefore satisfy
\begin{equation}
|\Delta\mathcal P|=\frac1\pi,\qquad
|\Delta a_-|=\frac{48}{\pi},\qquad
\Delta\kappa=0,
\end{equation}
while their separated four-displacement correlators agree identically. Tensoring with an independent common defect sector means taking a direct product. The product gives the factorization and additivity relations
\begin{align*}
Z_{\mathrm{tot}}&=Z_{\mathrm{intrinsic}}Z_{\mathrm{common}},\\
W_{\mathrm{tot}}&=W_{\mathrm{intrinsic}}+W_{\mathrm{common}}.
\end{align*}
For an explicit common sector, take two axial Dirac pairs with opposite left twists $\beta$ and $-\beta$, with $0<\beta<1/2$, and with the opposite twist for the right member of each pair. By Eqs.~\eqref{eq:C} and~\eqref{eq:axial-main}, their gravitational and odd shape anomalies cancel, while their displacement norm is $C_D=8\beta^2(1-\beta^2)/\pi^2>0$. Here, $C_D$ is the coefficient of $\delta_{ij}/|x|^6$ in the planar displacement two-point function, with normal indices $i,j=1,2$.
\\

\noindent
At fixed $\beta$, the common sector supplies the same separated connected correlators for every $m$ in Eq.~\eqref{eq:intrinsic-unbounded-family}. The product defects therefore retain $\kappa=0$ and $a_-=24m/\pi$ at a fixed positive $C_D$ and a fixed separated four-point function. Applying the same construction to the three examples with $K_N=25$ preserves equality of their normalized magnitudes at each finite graph deformation. Indeed, division by the planar value leaves the same spectator factor $|Z_{\rm common}[v]/Z_{\rm common}[0]|$ in each product.

\subsection{Interacting Surface Current Algebra}
\label{sec:intrinsic-wzw}

\noindent
To test the two-disk measurement in an interacting theory, we keep the surface dynamics fixed and vary only the action of normal-frame rotations on the fields. Different couplings can then preserve the sum of the left and right current strengths while changing their difference. The two-point functions fix the response quadratic in the current source. A finite bend also probes higher powers of that source. We therefore need to establish whether equal sums still guarantee equal magnitudes of the normalized partition functions for large bends.
\\

\noindent
We use the diagonal $\mathrm{SU}(2)_k$ Wess--Zumino--Witten (WZW) conformal field theory with positive integer level $k$~\cite{Witten:1983ar,Knizhnik:1984nr}. At each point of the surface, the field is a matrix. The action contains an ordinary gradient energy and an additional phase determined by extending the field through one extra dimension. The integer $k$ sets both the strength of the phase and the normalization of the current fluctuations. In this subsection, $g$ denotes the matrix field with values in $\mathrm{SU}(2)$, the group of two-by-two complex matrices satisfying $g^\dagger g=\mathbf1$ and $\det g=1$, and $h$ denotes the induced metric. The diagonal spectrum pairs each left representation with the same right representation, with allowed spins $j=n/2$ for integers $0\leq n\leq k$. With the trace taken in the two-dimensional matrix representation, the Euclidean action at zero external current source is
\begin{equation}
\begin{aligned}
S_k[g;h]&=
-\frac{k}{8\pi}\int_\Sigma d^2x\sqrt{\det h}\,h^{ab}
\operatorname{tr}(g^{-1}\partial_a g\,g^{-1}\partial_b g)
+2\pi\ii k\int_B\omega_3,\\
\omega_3&=\frac{1}{24\pi^2}\operatorname{tr}[(g^{-1}dg)^{\wedge3}].
\end{aligned}
\label{eq:surface-wzw-action}
\end{equation}
Here, $a,b=1,2$ are summed, and $B$ extends the oriented surface with $\partial B=\Sigma$ after compactifying the plane for fields constant at infinity. In the last integral, $g$ is extended into $B$, and the wedge cube is the exterior product of three matrix-valued one-forms. Such an extension exists on the compactified plane since $\mathrm{SU}(2)$ is a three-sphere and $\pi_2(S^3)=0$, meaning that every map of the two-sphere into this target can be continuously deformed to a constant. The normalization is $|\int_{\mathrm{SU}(2)}\omega_3|=1$. Indeed, at the identity the three orthonormal tangent directions of the unit sphere can be taken as $\ii\sigma_a$ for the Pauli matrices, with $a=1,2,3$ now an internal index,
\[
\sigma_1=\begin{pmatrix}0&1\\1&0\end{pmatrix},
\qquad
\sigma_2=\begin{pmatrix}0&-\ii\\\ii&0\end{pmatrix},
\qquad
\sigma_3=\begin{pmatrix}1&0\\0&-1\end{pmatrix}.
\]
Since $\sigma_1\sigma_2=\ii\sigma_3$ and $\sigma_3^2=\mathbf1$, the ordered triple $(\ii\sigma_1)(\ii\sigma_2)(\ii\sigma_3)$ has trace two. Anticommutation of distinct matrices cancels the permutation signs in the wedge product, giving six equal terms and hence $12$. Left invariance makes $\omega_3$ the invariant volume form divided by $2\pi^2$, the volume of the unit three-sphere, in this orientation. Gluing one extension to the orientation reverse of another makes a closed three-dimensional space. Its integral of $\omega_3$ counts the signed number of times the map covers the target sphere. Changing the extension therefore changes the action by $2\pi\ii k$ times an integer, leaving $\exp(-S_k)$ single-valued.
\\

\noindent
The sign of the three-form term fixes which current is holomorphic. Write $\vartheta=g^{-1}dg$ and $\xi=g^{-1}\delta g$. Differentiating $g^{-1}g=\mathbf1$ gives $d(g^{-1})=-g^{-1}(dg)g^{-1}$, and the same rule holds for a variation $\delta$. Writing $[X,Y]=XY-YX$ for the commutator, the identities $\delta\vartheta=d\xi+[\vartheta,\xi]$ and $d\vartheta=-\vartheta\wedge\vartheta$ give
\[
\delta\operatorname{tr}(\vartheta^{\wedge3})
=3d\operatorname{tr}(\xi\,\vartheta\wedge\vartheta).
\]
The commutator drops out of the trace, and $d(\vartheta\wedge\vartheta)=0$. Applying Stokes' theorem to the last term of Eq.~\eqref{eq:surface-wzw-action} and integrating the kinetic term by parts yields
\[
\delta S_k=\frac{k}{4\pi}\int_\Sigma
\operatorname{tr}\!\big[\xi\,(d*_h\vartheta-\ii\,d\vartheta)\big].
\]
Since $*_h dz=-\ii dz$ and $*_h d\bar z=\ii d\bar z$, the one-form $*_h\vartheta-\ii\vartheta$ equals $-2\ii\vartheta_z dz$. Its exterior derivative vanishes for a stationary field, so the equation of motion is $\partial_{\bar z}(g^{-1}\partial_zg)=0$. For the left current, the product rule gives $\partial_z(\partial_{\bar z}g\,g^{-1})=g[\partial_{\bar z}(g^{-1}\partial_zg)]g^{-1}$. Thus, $\partial_z(\partial_{\bar z}g\,g^{-1})=0$. The first current transforms under right multiplication and the second under left multiplication. Thus, the right current is holomorphic in our orientation, consistent with $c_h=c_R$ in Eq.~\eqref{eq:intrinsic-tangent-packets}.
\\

\noindent
The field admits independent left and right rotations $g\mapsto U_LgU_R^{-1}$. Changing the signs of both matrices leaves this transformation unchanged. Identifying the two pairs $(U_L,U_R)$ and $(-U_L,-U_R)$ gives the connected symmetry group $(\mathrm{SU}(2)_L\times\mathrm{SU}(2)_R)/\mathbb Z_2\simeq\mathrm{SO}(4)$~\cite{Yu:2021kzr}. Its action is faithful, meaning that only the identity of the quotient leaves every field fixed.
\\

\noindent
A primary field generates a family of states under the current algebra. Its descendants are obtained by applying negative current modes to the primary state. For every integer $k\geq1$, the diagonal spectrum contains the matrix primary $g$ of left and right spin $1/2$. The simultaneous central element $(-\mathbf1,-\mathbf1)$ acts trivially on every field of spins $(j,j)$ because its two factors $(-1)^{2j}$ multiply to one, and the currents carrying integer spin preserve this property on descendants. Conversely, the transformation of every matrix component of $g$ can be the identity only if $U_L M=M U_R$ for every matrix $M$. Taking $M=\mathbf1$ gives $U_L=U_R$, and commuting with every $M$ then requires this common element to be central.
\\

\noindent
By choosing the left and right bases independently, we can diagonalize the two rotation generators. Their exponentials then lie in the maximal torus, the subgroup of diagonal rotations. For a rotation through angle $\lambda$ taken modulo $2\pi$, write $U_X(\lambda)=\exp(\ii n_X\lambda\sigma_3)$, where $X=L,R$ and $\sigma_3=\operatorname{diag}(1,-1)$. To determine which real $n_X$ give a circle action, write the matrix in terms of $z_1,z_2\in\mathbb C$ as
\begin{equation}
\begin{aligned}
g&=\begin{pmatrix} z_1&z_2\\-\bar z_2&\bar z_1\end{pmatrix},
& |z_1|^2+|z_2|^2&=1,\\
(z_1,z_2)&\longmapsto
\big(\exp(\ii p\lambda)z_1,\exp(\ii q\lambda)z_2\big),
& (p,q)&=(n_L-n_R,n_L+n_R).
\end{aligned}
\label{eq:wzw-circle-weights}
\end{equation}
As the normal frame makes one full turn, the phases multiplying $z_1$ and $z_2$ advance by $2\pi p$ and $2\pi q$, respectively. Both entries return to their initial values for every $g$ precisely when $p$ and $q$ are integers. This is why we call $p,q$ winding numbers. Equivalently, $n_L$ and $n_R$ are either both integers or both half-odd-integers. In the second case, both lifts end at $-\mathbf1$, so the rotation closes in the quotient group.
\\

\noindent
We can also ask whether a smaller turn fixes every field. The angles with that property form the kernel of the action. A nontrivial normal circle acts faithfully if and only if $\gcd(|p|,|q|)=1$, since an angle is in its kernel precisely when both $p\lambda$ and $q\lambda$ are integer multiples of $2\pi$. This condition tests the action on all local WZW fields. Here, $\gcd$ is the greatest common divisor. If $d=\gcd(|p|,|q|)>0$, then the $d$ angles $2\pi j/d$ for integers $0\leq j<d$ act trivially. These exhaust the kernel because an integer linear combination of $p$ and $q$ equals $d$.

\subsubsection{Normal Charges and Current Levels}

\noindent
A turn that leaves every current fixed can still change the matrix field $g$. We can determine exactly when this happens by comparing their charges. Writing $J_X^a$ for the three chiral currents with $a=1,2,3$, the combinations $J_X^{\pm}=J_X^1\pm\ii J_X^2$ transform with absolute charges $|2n_X|$, while $J_X^3$ is neutral, for each chirality $X=L,R$. For a nontrivial circle, the number of angles fixing all currents is $\gcd(|p+q|,|p-q|)$. At the same time, the kernel on the matrix primary has order $d=\gcd(|p|,|q|)$. Write $p=d p'$ and $q=d q'$ with $\gcd(|p'|,|q'|)=1$. Every common divisor of $p'+q'$ and $p'-q'$ divides both $2p'$ and $2q'$, hence divides $2$. This proves that the kernel on the currents has order $2d$ when $p',q'$ are both odd and $d$ otherwise. For $(p,q)=(1,1)$, a half turn fixes all currents and sends $g$ to $-g$, so the normal circle acts faithfully on the primary.
\\

\noindent
The primaries of the diagonal bosonic theory have equal left and right conformal weights, and current modes of integer frequency give descendants whose conformal spin, the difference of the two conformal weights, changes by an integer. A full $2\pi$ turn of the geometric normal frame acts trivially on these local fields, including when the two lifted rotations close only modulo the diagonal center. A finite kernel on the WZW fields is compatible with this fixed geometric normalization. A normal reflection acts by $g\mapsto sgs^{-1}$ with $s=\left(\begin{smallmatrix}0&1\\-1&0\end{smallmatrix}\right)$. Conjugation reverses the rotation angle because $s\sigma_3s^{-1}=-\sigma_3$, and the reflection squares to the identity because $s^2=-\mathbf1$.
\\

\noindent
The model level $k$ fixes a reference normalization. The levels $k_L,k_R$ of the currents coupled to the bend also depend on the winding numbers. For $X=L,R$, the current $J_X^3$ for the generator $\sigma_3/2$ has two-point function $k/(2\zeta_X^2)$ at chiral separation $\zeta_X$, where $\zeta_R=z-w$ and $\zeta_L=\bar z-\bar w$ for distinct $z,w\in\mathbb C$. The normal generator multiplies this reference generator by $2n_X$. Each of the two current insertions supplies one such factor, giving $k_X=(2n_X)^2 k/2=2k n_X^2$. Inverting the winding relations gives $2n_L=p+q$ and $2n_R=q-p$. Consequently,
\[
k_L=\frac{k}{2}(p+q)^2,\qquad
k_R=\frac{k}{2}(q-p)^2 .
\]
The squared combinations $(p+q)^2$ and $(q-p)^2$ control the normal currents. To determine whether the stress response carries any further information about the choice of windings, we need the central charges. For each chirality, the Sugawara construction expresses the stress tensor as a quadratic function of the currents, $T=(k+2)^{-1}\sum_{a=1}^3{:}J^aJ^a{:}$, where the colons denote normal ordering, which removes singular contractions before two fields are brought together. The shift $2$ is the dual Coxeter number, the group factor arising when the currents in the quadratic expression are commuted. For generators $\sigma_a/2$, it follows from $\sum_{c,d=1}^3 \epsilon_{acd}\epsilon_{bcd}=2\delta_{ab}$ for $a,b=1,2,3$. Here, $\epsilon_{abc}$ is the completely antisymmetric three-index symbol with $\epsilon_{123}=1$.
\\

\noindent
One way to read off the central charge of this stress tensor is to act on the vacuum using the modes $J_m^a$ of the currents and $L_m$ of the stress tensor. In the chiral coordinate $\zeta\ne0$, the modes are the Laurent coefficients
\[
J^a(\zeta)=\sum_{m\in\mathbb Z}J_m^a\zeta^{-m-1},\qquad
T(\zeta)=\sum_{m\in\mathbb Z}L_m\zeta^{-m-2}.
\]
For the coefficient of $\zeta^0$ in the stress tensor, the two current indices $m,n\in\mathbb Z$ must satisfy $m+n=-2$. Normal ordering places every mode of nonnegative index on the right, where it annihilates the vacuum $|0\rangle$. The only surviving choice is $m=n=-1$, so $L_{-2}|0\rangle$ is proportional to $|Y\rangle=\sum_{a=1}^3 J_{-1}^a J_{-1}^a|0\rangle$.
\\

\noindent
To see why the proportionality factor contains $k+2$, we need both the simple and double poles. For $a,b=1,2,3$, the singular terms of the current product in one chiral coordinate are
\[
J^b(\zeta)J^a(w)\sim
\frac{k\delta_{ba}}{2(\zeta-w)^2}
+\frac{\ii\sum_{c=1}^3\epsilon_{bac}J^c(w)}{\zeta-w}.
\]
Here, $\sim$ retains the terms singular as $\zeta\to w$. The mode $J_m^b$ is the contour integral of $\zeta^m J^b(\zeta)$ around the origin divided by $2\pi\ii$. In the commutator of two modes, subtracting the two radial orders leaves a small contour around $w$. The double pole differentiates $\zeta^m$ to give $m w^{m-1}$, while the simple pole gives $w^m$. The remaining contour with weight $w^n$ gives
\[
[J_m^b,J_n^a]=\frac{k}{2}m\delta_{ba}\delta_{m+n,0}
+\ii\sum_{c=1}^3\epsilon_{bac}J_{m+n}^c,
\qquad m,n\in\mathbb Z.
\]
Acting on $|Y\rangle$, the mode $J_1^b$ produces two central terms of $k/2$ each. The zero mode from commuting past the second current kills the vacuum. The zero mode from the first current must still cross the second one, giving
\begin{align*}
J_1^b|Y\rangle
&=kJ_{-1}^b|0\rangle
+\ii\sum_{a,c=1}^3\epsilon_{bac}[J_0^c,J_{-1}^a]|0\rangle\\
&=kJ_{-1}^b|0\rangle
-\sum_{a,c,d=1}^3\epsilon_{bac}\epsilon_{cad}J_{-1}^d|0\rangle
=(k+2)J_{-1}^b|0\rangle .
\end{align*}
In the last step, $\epsilon_{cad}=-\epsilon_{dac}$ gives the positive shift. A dimension-one current obeys $[L_m,J_n^a]=-nJ_{m+n}^a$ for $m,n\in\mathbb Z$, so $J_1^b L_{-2}|0\rangle=J_{-1}^b|0\rangle$. Comparing the two actions fixes $L_{-2}|0\rangle=|Y\rangle/(k+2)$.
\\

\noindent
The coefficient of the fourth-order pole in the stress two-point function is the squared norm of this state. For each $a\in\{1,2,3\}$, commute $L_2$ past both current modes. Using $L_2|0\rangle=J_1^a|0\rangle=0$, we find
\[
L_2 J_{-1}^a J_{-1}^a|0\rangle
=\big(J_1^a J_{-1}^a+J_{-1}^a J_1^a\big)|0\rangle
=J_1^a J_{-1}^a|0\rangle .
\]
Taking the vacuum matrix element, we obtain
\[
\frac{c}{2}=\langle 0|L_2 L_{-2}|0\rangle
=\frac{1}{k+2}\sum_{a=1}^3
\langle 0|J_1^a J_{-1}^a|0\rangle
=\frac{3k}{2(k+2)}.
\]
For each fixed $a=1,2,3$, the double pole of the current gives $\langle0|[J_1^a,J_{-1}^a]|0\rangle=k/2$. Thus, all three terms have the same value. Both chiralities therefore have $c_L=c_R=3k/(k+2)$ and $\kappa=0$. With only the induced metric and normal connection as sources, their first variations vanish about the plane. At quartic order and distinct pair centers, the response therefore uses only their two-point functions. The stress--current correlator vanishes by conformal symmetry and the odd stress contribution is proportional to $c_L-c_R$. Thus, Eqs.~\eqref{eq:descent-convention} and~\eqref{eq:central} give
\begin{equation}
K_N=k_L+k_R=k(p^2+q^2),\qquad
b_N=\frac{k_L-k_R}{2}=k p q,\qquad
a_-=\frac{12k}{\pi}p q .
\label{eq:wzw-normal-shape}
\end{equation}
We can read the same coefficient $b_N$ directly from the phase term in the action. In this description, the product $pq$ arises because the two matrix entries rotate in two different real planes. At unit level, the Wess--Zumino term has anomaly $e(V)$ for the oriented real four-dimensional vector bundle $V$ of the target $\mathrm{SO}(4)$ symmetry~\cite{Thorngren:2021yso}. The coefficient of the Wess--Zumino term in Eq.~\eqref{eq:surface-wzw-action} multiplies this class by $k$, with the sign fixed by a positive left level. To specify this sign for the two diagonal rotations, take the left action $n_L=1,n_R=0$, for which the two complex weights are $(1,1)$, and the current gives $b_N=k$. We therefore orient $V$ by the ordered pair of complex coordinates $(z_1,z_2)$.
\\

\noindent
For an oriented two-plane bundle, the Euler class measures the obstruction to choosing a nowhere-zero section. In complex notation, it equals the first Chern class $c_1$, represented by the curvature divided by $2\pi$ in our real connection convention. A rotation of weight $p$ multiplies the connection and hence the curvature by $p$. Regarding the oriented normal plane as a complex line $\mathcal L$ with $c_1(\mathcal L)=e(N\Sigma)$, Eq.~\eqref{eq:wzw-circle-weights} splits $V$ into two planes of Euler classes $p\,c_1(\mathcal L)$ and $q\,c_1(\mathcal L)$. Multiplicativity of the Euler class then gives $k\,e(V)=kpq\,e(N\Sigma)^2$. Thus, the coefficient of the integral background anomaly is an integer even for a circle whose lift ends at $(-\mathbf1,-\mathbf1)$.
\\

\noindent
At $k=3$, the two choices $(n_L,n_R)=(1,0)$ and $(0,1)$ have $c_L=c_R=9/5$ and identical parity-even normal-current level $k_L+k_R=6$. They give $a_-=+36/\pi$ and $-36/\pi$, respectively, and saturate $|k_L-k_R|\leq k_L+k_R$ with opposite signs. Their linear displacement vanishes on the plane, so they have identical displacement correlators at four distinct points. For the normalized bends supported on disks of radius $L$ with center separation $R=4L$, their current levels give $\operatorname{Im}\mathcal Q_{12}=+3/32$ and $-3/32$ for the mixed fourth derivative defined in Eq.~\eqref{eq:intrinsic-extraction-main}. Thus, a pair-contact contribution exhausts the odd response in an interacting intrinsic conformal field theory. The two models use the same intrinsic interacting theory and differ only in which chiral current is coupled to the normal frame.

\subsubsection{Current Ward Identity at Finite Source}
\label{app:current-ward-identity-at-finite-source}

\noindent
A two-point function ordinarily fixes only the leading dependence on a source. To compare the partition functions for finite bends, we must determine whether higher connected current correlations can change the answer. The special feature of a normal rotation is that it probes one generator in each chirality. All rotations generated in this way commute, even though general rotations of the matrix field do not.
\\

\noindent
Let $Z_{p,q}[h,A]$ be the WZW vacuum functional on the compactified graph plane with induced metric $h$ and normal connection $A$, in the same minimal, consistent current-source prescription as in Eq.~\eqref{eq:intrinsic-finite-determinant}. The current coupled in each chirality is $j_X=2n_X J_X^3$. Its product with itself has a double pole $k_X/\zeta_X^2$ and no simple pole because the Cartan generator, here the diagonal generator of rotations, commutes with itself. At zero source, hold all but one of the current positions fixed. Subtracting the double poles of the moving current leaves a regular one-form of its chirality on the sphere. To see why this vanishes, use a complex plane coordinate. The coefficient of a holomorphic one-form is entire. It must decay at least as the inverse square of the distance to keep the form regular in the reciprocal coordinate at infinity. An entire function with this decay is zero. Complex conjugation gives the same conclusion for the other chirality. Repeating this subtraction with the remaining currents leaves only products of two-point functions. The higher connected current correlations at distinct points therefore vanish. We still have to fix the terms supported at coincidence.
\\

\noindent
At finite source, the same current algebra gives a linear Ward identity because the normal generator commutes with the source~\cite{Sevrin:1993sz}. The requirement that a change of frame produce the prescribed anomaly fixes the contact term quadratic in the source, as in Eq.~\eqref{eq:descent-convention}. Normal reflection sends $A$ to $-A$ and forbids a Weyl anomaly linear in $dA$.
\\

\noindent
We first compute the quadratic coefficient $Q_h[A]$ of $t^2$ in $\ln Z_{p,q}[h,tA]$. In an oriented conformal coordinate $z\in\mathbb C$ with $d^2z=d(\operatorname{Re}z)\,d(\operatorname{Im}z)$, set $u_\pm=\phi\pm\ii\psi$, using the potentials of Eq.~\eqref{eq:intrinsic-finite-hodge} at metric $h$. Then, $A_z=\partial_z u_-$ and $A_{\bar z}=\partial_{\bar z}u_+$. We use the bilinear pairing $(B,C)_h=\int_\Sigma B\wedge *_h C$, with no complex conjugation. The source insertion in the exponent is $-(\ii/\pi)\int_{\mathbb C}d^2z\,(A_{\bar z}j_R+A_zj_L)$. For the right mover, the identical insertions supply $1/2!$ from the exponential and $(-\ii/\pi)^2$ from the sources. The double pole then gives
\begin{align*}
-\frac{k_R}{2\pi^2}\int_{\mathbb C^2} d^2z\,d^2w\,
\frac{\partial_{\bar z}u_+(z)\,\partial_{\bar w}u_+(w)}{(z-w)^2}
&=\frac{k_R}{2\pi}\int_{\mathbb C} d^2z\,\partial_{\bar z}u_+\,\partial_z u_+\\
&=\frac{k_R}{8\pi}(du_+,du_+)_h .
\end{align*}
In the first step, we integrate by parts in $w$ using $\partial_{\bar w}(z-w)^{-2}=\pi\partial_z\delta^{(2)}(z-w)$. Indeed, $(z-w)^{-2}=-\partial_z(1/(z-w))$ and $\partial_{\bar w}(1/(z-w))=-\pi\delta^{(2)}(z-w)$ as distributions. Hence,
\[
\int_{\mathbb C}d^2w\,
\frac{\partial_{\bar w}u_+(w)}{(z-w)^2}
=-\pi\partial_z\int_{\mathbb C}d^2w\,u_+(w)\delta^{(2)}(z-w)
=-\pi\partial_z u_+(z).
\]
The potentials vanish at infinity, so there is no boundary contribution. In the second step, $4\partial_{\bar z}u_+\partial_z u_+=(\partial_1u_+)^2+(\partial_2u_+)^2$, and the conformal factor cancels in the one-form norm. The left mover gives the corresponding expression with $k_L$ and $u_-$.
\\

\noindent
A frame rotation changes only the phase of the partition function. Along the path $A=t\,d\lambda$ with $0\leq t\leq1$ and smooth compactly supported real $\lambda$, the curvature vanishes, so $Q_h[d\lambda]=0$. In that case, $u_\pm=\lambda$, and the sum of the two current contributions is $K_N(d\lambda,d\lambda)_h/(8\pi)$. To see why this fixes the full quadratic contact, recall that the components of a connection have inverse length dimension. The product of two components already has dimension two, which cancels the dimension of the area element. A derivative or curvature would require an additional length scale. At quadratic order, the only scalar contractions without derivatives are the metric contraction and the antisymmetric one. The latter vanishes because $A\wedge A=0$. Thus, a local quadratic correction in the common conformal prescription is a constant times $(A,A)_h$, and its value on all gradients fixes the constant to $-K_N/(8\pi)$. Including it gives
\begin{equation}
8\pi Q_h[A]=k_R(du_+,du_+)_h+k_L(du_-,du_-)_h-K_N(A,A)_h .
\label{eq:intrinsic-current-quadratic}
\end{equation}
The exact and coexact parts of $A$ are orthogonal, so $(A,A)_h=(d\phi,d\phi)_h+(d\psi,d\psi)_h$. Integration by parts gives $(d\phi,d\psi)_h=-\int_\Sigma\phi\,dA$. Expanding the two complex squares in Eq.~\eqref{eq:intrinsic-current-quadratic}, we find
\[
\begin{aligned}
8\pi Q_h[A]
&=-2K_N(d\psi,d\psi)_h+2\ii(k_R-k_L)(d\phi,d\psi)_h\\
&=-2K_N\int_\Sigma d\psi\wedge *_h d\psi
+4\ii b_N\int_\Sigma\phi\,dA.
\end{aligned}
\]
This reproduces both coefficients in Eq.~\eqref{eq:intrinsic-finite-determinant}. The terms quadratic in $d\phi$ cancel against the corresponding part of the local contact term. The mixed term has opposite signs for the two chiralities. Its coefficient therefore contains $k_R-k_L$, and the minus sign from integration by parts converts this difference to twice $b_N$.
\\

\noindent
For a finite source at fixed $h$, define $Z(t)=Z_{p,q}[h,tA]/Z_{p,q}[h,0]$ for $0\leq t\leq1$. To determine $Z(t)$ without assuming a power series converges, first keep the two chiral sources independent and temporarily omit their local quadratic contact. In a conformal plane coordinate $z$, write $s=-(\ii/\pi)A_{\bar z}$ so that the linear insertion in the exponent is $\int_{\mathbb C} d^2z\,s(z)j_R(z)$. Here, $Z_{\rm ch}(t)$ is the functional with both sources scaled by $t$, divided by its value at zero, and $\mathcal U_t(z)$ is its derivative with respect to the holomorphic current source evaluated at $ts$, before division by $Z_{\rm ch}(t)$. The local Cartan Ward identity has only its central term, since the Cartan current has zero Cartan charge and the other chirality commutes with it. Using $\partial_{\bar z}(z-w)^{-2}=-\pi\partial_z\delta^{(2)}(z-w)$ in this identity, we obtain
\[
\begin{aligned}
\partial_{\bar z}\mathcal U_t(z)
&=-\pi k_R\,t Z_{\rm ch}(t)\partial_z s(z),\\
\mathcal U_t(z)&=k_R\,t Z_{\rm ch}(t)
\int_{\mathbb C} d^2w\,\frac{s(w)}{(z-w)^2}.
\end{aligned}
\]
The kernel is the distribution $-\partial_z[1/(z-w)]$. Its integral with smooth compactly supported $s$ solves the equation and is regular as a one-form at infinity. Any homogeneous addition would be a global holomorphic one-form on the sphere and hence vanishes. For the other chirality, the coordinate kernel is conjugated, and the source is $s_L=-(\ii/\pi)A_z$. For a real one-form, $A_z=\overline{A_{\bar z}}$, so $s_L=-\bar s$ because both couplings carry the same factor $-\ii$. Denoting the unnormalized left-current insertion by $\mathcal V_t$, we obtain
\[
\mathcal V_t(z)= k_L\,t Z_{\rm ch}(t)
\int_{\mathbb C} d^2w\,\frac{s_L(w)}{(\bar z-\bar w)^2}.
\]
The two insertions contain the same functional $Z_{\rm ch}(t)$, which can itself have a phase. Thus, conjugating the right-moving kernel and changing the level gives the left-moving kernel, while conjugating the entire insertion would also change the source and the partition function. The chain rule now gives
\[
\frac{d Z_{\rm ch}}{dt}
=\int_{\mathbb C}d^2z\,\big[s(z)\mathcal U_t(z)+s_L(z)\mathcal V_t(z)\big].
\]
For example, inserting the right-current solution gives
\[
\int_{\mathbb C}d^2z\,s(z)\mathcal U_t(z)
=t Z_{\rm ch}(t)\,k_R\!
\int_{\mathbb C^2}d^2z\,d^2w\,
\frac{s(z)s(w)}{(z-w)^2}.
\]
The last integral, including the factor $k_R$, is twice the right-moving quadratic coefficient calculated above, since $s=-(\ii/\pi)A_{\bar z}$. For the left current, use $k_L$, $s_L$, and the conjugate denominator. The factor $1/2$ in the quadratic Taylor coefficient has disappeared because differentiation can act on either insertion. Restoring the local quadratic contact multiplies $Z_{\rm ch}$ by the exponential of $t^2$ times that contact, so its derivative supplies precisely the local part of the same two-current response.
\\

\noindent
In particular, one power of $t$ comes from the source in the Ward equation. The second factor of the source is unscaled because it comes from differentiating with respect to $t$. The zero-source second derivative is $2Q_h[A]$ by Eq.~\eqref{eq:intrinsic-current-quadratic}, so
\[
\frac{dZ(t)}{dt}=2t\,Q_h[A]Z(t),\qquad
Z(0)=1,\qquad Z(t)=\exp\!\big(t^2Q_h[A]\big).
\]
Indeed, the derivative of $\exp(-t^2 Q_h[A])Z(t)$ vanishes throughout $0\leq t\leq1$, so this product remains equal to its initial value, one. The exponential stays nonzero, so we obtain the logarithm by following it continuously from zero source. The quadratic dependence is exact in $A$. It still allows arbitrarily high powers of the height, since the metric and the connection themselves depend nonlinearly on the bend. The metric and connection can now be set equal to those of any one of the specified graphs. This step uses the absence of harmonic one-forms on the compactified graph and the vacuum boundary condition at infinity. On a surface with a handle, the solution of the homogeneous Ward equation can contain additional terms.

\subsubsection{Four Couplings with Equal Magnitudes}

\noindent
We can now construct the four couplings distinguished by the phase measurement of Sec.~\ref{sec:interacting-disks-main}. For a given graph, compute the potentials in Eq.~\eqref{eq:intrinsic-finite-hodge} once, using its metric $h$ and the compactly supported connection $A$ in its canonical frame. These potentials are the same for every choice of $p,q$. Since the compactified plane is a sphere, the vacuum has no harmonic one-form contribution. In Eq.~\eqref{eq:intrinsic-finite-determinant}, the real part depends on the windings through $K_N=k(p^2+q^2)$ and the imaginary part through $b_N=kpq$.
\\

\noindent
To preserve the magnitude, choose two integer points at the same distance from the origin in the $(p,q)$ plane. To change the phase response, choose products that differ. The two faithful actions $(1,8)$ and $(4,7)$ work because $1^2+8^2=4^2+7^2=65$, while $1\cdot8=8$ and $4\cdot7=28$. The two partition functions agree at $A=0$ since the metric and theory are the same. On the branch continuous from $A=0$, their logarithms therefore differ by
\begin{equation}
\ln\frac{Z_{4,7}[h,A]}{Z_{1,8}[h,A]}
=\frac{\ii k}{2\pi}(4\cdot 7-1\cdot 8)\int_\Sigma\phi\,dA
=\frac{10\ii k}{\pi}\int_\Sigma\phi\,dA .
\label{eq:wzw-finite-graph-ratio}
\end{equation}
The right-hand side is purely imaginary for every such graph, including at finite slope. To obtain the other two couplings, interchange the left and right actions. This reverses $p$, leaves $q$ fixed and hence reverses the phase response without changing the magnitude. At level $k=3$, all four couplings have $K_N=195$ and $\kappa=0$. They therefore give the same normalized partition-function magnitude on every smooth, compactly supported graph in the common prescription. Their individual levels and responses are
\begin{equation}
\begin{array}{c|rr|rr}
(p,q)&k_L&k_R&b_N&\pi a_-\\
\hline
(1,8)&243/2&147/2&24&288\\
(-1,8)&147/2&243/2&-24&-288\\
(4,7)&363/2&27/2&84&1008\\
(-4,7)&27/2&363/2&-84&-1008
\end{array}
\label{eq:intrinsic-wzw-four-levels}
\end{equation}
For instance, $(4,7)$ gives $2n_L=11$ and $2n_R=3$. At $k=3$, the levels are $3\cdot11^2/2$ and $3\cdot3^2/2$, with sum $195$ and difference $168$, so $b_N=84$.
\\

\noindent
For the two shapes in Eq.~\eqref{eq:two-graph-profiles}, the phase difference divided by the known $\mathcal I_{12}\ne0$ in Eq.~\eqref{eq:two-graph-phase} equals $b_N/\pi$, giving $\pm24/\pi$ and $\pm84/\pi$. In particular, the orthogonal deformations of Eq.~\eqref{eq:intrinsic-radial-phase} give four pure phases. For the same bends on the continuous branch and a nonzero reference phase,
\begin{equation}
\frac{\arg\mathscr R_{12}^{(4,7)}}{\arg\mathscr R_{12}^{(1,8)}}
=\frac{84}{24}=\frac72 .
\label{eq:intrinsic-wzw-phase-ratio}
\end{equation}
The superscript denotes the winding pair. For the normalized orthogonal packets at $R=4L$, the coefficient of $h^4$ in $\arg\mathscr R_{12}$ is $b_N/16$. At level three, the two positive values are $24/16=3/2$ and $84/16=21/4$, and reversing one winding changes the sign. Taking the amplitude sufficiently small and nonzero distinguishes the four phases even modulo $2\pi$, since the leading coefficients are different and each phase approaches zero continuously.

\subsubsection{Counting Allowed Responses}

\noindent
Suppose we know the magnitudes for every bend. How many distinct values of $a_-$ remain possible? At a fixed model level $k$, Eq.~\eqref{eq:intrinsic-finite-determinant} implies that the magnitudes on all such graphs depend on the normal coupling only through $K_N$. Conversely, the modulus of the four-graph quotient measures $K_N$ whenever $\mathcal H_{12}\ne0$. Set $m=K_N/k$. This must be a nonnegative integer since $m=p^2+q^2$.
\\

\noindent
For a faithful normal circle, we can find all compatible anomaly magnitudes by testing each nonnegative integer $u\leq\sqrt{m/2}$. Keep it if $v=\sqrt{m-u^2}$ is an integer and $\gcd(u,v)=1$. Each surviving unordered pair gives $|a_-|=12kuv/\pi$. Distinct pairs give different magnitudes because their common $m$ and the product $uv$ determine $u+v=\sqrt{m+2uv}$ and $v-u=\sqrt{m-2uv}$. For $m=65$, the differences $65-u^2$ for $u=0,\ldots,5$ are $65,64,61,56,49,40$. Only $64$ and $49$ are squares. This already rules out any additional anomaly magnitude for this measurement.
\\

\noindent
The prime factors of $m$ determine the number of possible responses without listing the pairs. For a faithful action with realizable $m>2$, let $r$ be the number of distinct prime divisors of $m$ that are $1$ modulo $4$. The count of primitive representations as two squares~\cite{CooperHirschhorn2007}, after identifying signs and exchanging the coordinates, gives
\[
\#\{\text{distinct }|a_-|\}=2^{r-1},\qquad
\#\{\text{distinct }a_-\}=2^r .
\]
Here, a primitive representation means that the two windings are coprime. For a faithful action, the allowed $m$ contain at most one factor of $2$ and no prime divisor that is $3$ modulo $4$. The exceptional values $m=1$ and $m=2$ give $a_-=0$ and $|a_-|=12k/\pi$, respectively. The smallest $m$ permitting two different magnitudes among faithful actions is $5\times13=65$, which accounts for the windings used above. Indeed, the two products $(1+2\ii)(2+3\ii)=-4+7\ii$ and $(1+2\ii)(2-3\ii)=8+\ii$ both have squared modulus $65$. The number of possible magnitudes grows without bound as the parity-even response $K_N$ varies at fixed model level $k$. However, each measurement leaves a finite list.
\\

\noindent
For a general homomorphism from the normal circle, meaning a map preserving the composition of rotations, keep every integer pair $0\leq u\leq v$ with $u^2+v^2=m$. If $d=\gcd(u,v)>1$, then $d^2\mid m$ (that is, $m/d^2$ is an integer) and $(u/d,v/d)$ is a faithful pair at the reduced norm $m/d^2$. Multiplying both primitive winding numbers by $d$ multiplies each current generator by $d$, so Eq.~\eqref{eq:wzw-normal-shape} scales both $K_N$ and $b_N$ by $d^2$. Equivalently, one can list the divisors $d>0$ with $d^2\mid m$, apply the faithful test to each reduced norm, and multiply its anomaly magnitudes by $d^2$.
\\

\noindent
The case $m=0$ is the trivial action and has $a_-=0$. The first ambiguity is already at $m=25$, where $(0,5)$ and $(3,4)$ give $|a_-|=0$ and $144k/\pi$. At $m=50$, the pairs $(1,7)$ and $(5,5)$ first give two distinct nonzero magnitudes, $84k/\pi$ and $300k/\pi$. Since $65$ is squarefree, meaning that no prime square divides it, every winding pair at $m=65$ is faithful and the four signed values above exhaust both classes.
\\

\noindent
Write $a\equiv b\pmod n$ when the two integers $a,b$ differ by a multiple of the positive integer $n$. To prove the count, write $z=p+\ii q$ in the Gaussian integers $\mathbb Z[\ii]$, the complex numbers with integer real and imaginary parts. The norm $z\bar z=m$ is multiplicative. If a prime $P\equiv3\pmod4$ divides $p^2+q^2$ and does not divide $q$, then the residue $pq^{-1}$ would square to $-1$, where $q^{-1}$ denotes the multiplicative inverse modulo $P$. Raising this congruence to the odd power $(P-1)/2$ would give $(pq^{-1})^{P-1}\equiv-1\pmod P$, contradicting the identity $a^{P-1}\equiv1\pmod P$ for every nonzero residue $a$ modulo $P$. To see this identity, multiplication by $a$ permutes the residues $1,\ldots,P-1$. Multiplying the residues before and after the permutation and canceling $(P-1)!$ modulo $P$ gives the claim. If $P$ divides $q$, it divides $p$ as well. Also, squares are $0$ or $1$ modulo $4$, so $4\mid m$ requires both windings to be even. Thus, for coprime windings, one must have
\[
m=2^{\delta}\prod_{j=1}^{r}P_j^{e_j},\qquad
\delta\in\{0,1\},\quad P_j\equiv1\pmod4,\quad e_j\geq1 ,
\]
where the $P_j$ are distinct primes and $e_j$ are positive integers for $1\leq j\leq r$. An empty product gives the two exceptional levels.
\\

\noindent
Unique factorization in $\mathbb Z[\ii]$ makes this condition sufficient as well~\cite{CooperHirschhorn2007}. Each $P_j$ splits into conjugate Gaussian primes $\pi_j,\bar\pi_j$, while $1+\ii$ has norm $2$. To construct $z$, take $(1+\ii)^\delta$ and, for each integer $1\leq j\leq r$, multiply by either $\pi_j^{e_j}$ or $\bar\pi_j^{e_j}$. Using both conjugate factors for the same $j$ would make $z$ divisible by the ordinary prime $P_j$, violating coprimality of its components. Conversely, the stated construction excludes every common rational prime factor. It gives all primitive $z$ up to multiplication by a unit $1,-1,\ii,-\ii$.
\\

\noindent
There are $2^r$ choices before conjugation. For $m>2$, conjugation interchanges the two choices at every prime and pairs them without a fixed choice. Units and conjugation together implement precisely changes of coordinate signs and interchange. The resulting $2^{r-1}$ unordered absolute pairs all have $0<u<v$, since a zero component would give the primitive norm $1$ and equal absolute components would give $2$. Each product realizes both anomaly signs because reversing one winding preserves $m$ and reverses $pq$.
\\

\noindent
If a finite kernel is allowed, fix a realizable integer $m>0$ and let $e_P$ denote the exponent of a prime $P$ dividing $m$. A prime $Q\equiv3\pmod4$ must have an even exponent, since it divides the norm through the common rational factor $Q^{e_Q/2}$ of $p+\ii q$. Any exponent of $2$ contributes the single factor $(1+\ii)^{e_2}$ up to a unit, taking $e_2=0$ for odd $m$. For each prime divisor $P\equiv1\pmod4$ of $m$, the possible factors are $\pi_P^j\bar\pi_P^{e_P-j}$ for integers $0\leq j\leq e_P$. Unique factorization then gives $D_m=\prod_{P\mid m,\ P\equiv1\ (4)}(1+e_P)$ representations up to units, with the empty product equal to one.
\\

\noindent
Conjugation pairs them except on a coordinate axis or diagonal, which give one fixed orbit for $m$ a square or twice a square, respectively. Write $A_m$ and $B_m$ for the indicators of these two conditions. Each is one if its condition holds and zero otherwise. The number of distinct magnitudes is $(D_m+A_m+B_m)/2$, because each conjugation-fixed orbit counts once and each other orbit has two members. Only the axis gives zero product, so the number of distinct signed coefficients is $D_m+B_m$. Below $65$, the only realizable norms with $D_m>2$ are $25$ and $50$, each with $D_m=3$. Indeed, two different primes congruent to one modulo four give at least $5\cdot13=65$, and a repeated such prime below $65$ can only be $5$, with $5^2$ dividing the norm. The axis representation for $25$ and the diagonal representation for $50$ explain the two thresholds above.

\subsubsection{Phase Calibration and Frame Dependence}

\noindent
A reference theory with known current levels lets us measure the two geometric integrals directly. Use the same four graphs for the unknown balanced surface theory and for the level-one diagonal theory with normal winding numbers $(p,q)=(1,1)$. Denote the continuously followed logarithms of their respective quotients in Eq.~\eqref{eq:finite-connected-ratio} by $\ell_{12}=\ln\mathscr R_{12}$ and $\ell_{12}^{\mathrm{ref}}$. Eq.~\eqref{eq:wzw-normal-shape} gives $K_N=2$ and $b_N=1$ for this reference. When both parts of $\ell_{12}^{\mathrm{ref}}$ are nonzero, Eq.~\eqref{eq:finite-complex-levels} makes the real-part ratio $K_N/2$ and the imaginary-part ratio $b_N$. Since $K_N=k_L+k_R$ and $2b_N=k_L-k_R$, adding and subtracting the two ratios gives
\begin{equation}
\begin{aligned}
k_L&=\frac{\operatorname{Re}\ell_{12}}{\operatorname{Re}\ell_{12}^{\mathrm{ref}}}
+\frac{\operatorname{Im}\ell_{12}}{\operatorname{Im}\ell_{12}^{\mathrm{ref}}},&
k_R&=\frac{\operatorname{Re}\ell_{12}}{\operatorname{Re}\ell_{12}^{\mathrm{ref}}}
-\frac{\operatorname{Im}\ell_{12}}{\operatorname{Im}\ell_{12}^{\mathrm{ref}}},\\
a_-&=\frac{12}{\pi}\frac{\operatorname{Im}\ell_{12}}{\operatorname{Im}\ell_{12}^{\mathrm{ref}}}.&&
\end{aligned}
\label{eq:finite-calibrated-levels}
\end{equation}
This calibration applies in the vacuum on the compactified plane when the theory is minimally coupled, and its current functional is quadratic. The metric-dependent part of the partition function cancels within each quotient. Thus, the reference theory and the theory being measured can have different central charges. Positivity of $k_L,k_R$ requires the absolute phase ratio to be at most the real-part ratio, and equality identifies a vanishing level in one chirality. For the two positive-winding level-three examples above, the real-part ratio is $195/2$ for both, while the phase ratios are $24$ and $84$. For example, a measurement of the phase ratio $84$ gives
\[
k_L=\frac{195}{2}+84=\frac{363}{2},\qquad
k_R=\frac{195}{2}-84=\frac{27}{2},\qquad
\pi a_-=12\cdot84=1008 .
\]
Reversing the sign of that ratio interchanges the two current levels. Thus, the phase selects which chirality carries the larger current response, even when the measured magnitude remains fixed.
\\

\noindent
Which choices of normal frame leave this comparison meaningful? Fix the minimal determinant prescription and rotate the normal frame on each graph $X$ by a smooth real angle $\chi_X$, chosen by the same rule in the measured and reference theories. The angle is lifted continuously from zero on the plane, and the normal curvature of that graph is $F_X$. Set $\epsilon_{v_+}=\epsilon_{w_-}=1$ and $\epsilon_{v_-}=\epsilon_{w_+}=-1$, the signs with which the four graphs enter the logarithm. Integrating the Abelian descent along $A_X\mapsto A_X+t\,d\chi_X$, $0\leq t\leq1$, keeps $F_X$ fixed and gives
\[
\operatorname{Im}\ell_{12}'=b_N\bigl(\mathcal I_{12}/\pi+\Gamma_{12}\bigr),
\qquad
\Gamma_{12}=\frac1{2\pi}
\sum_{X\in\{v_+,v_-,w_+,w_-\}}\epsilon_X\int_\Sigma \chi_X F_X .
\]
The prime denotes the rotated frame, and $\mathcal I_{12}$ is evaluated in the canonical graph frame. If the rule is local in the shape, the signed density in $\Gamma_{12}$ cancels point by point between graphs. A nonlocal rule can change the phase. For the reference with $b_N^{\rm ref}=1$, the same change gives $\operatorname{Im}(\ell_{12}^{\rm ref})'=\mathcal I_{12}/\pi+\Gamma_{12}$. Thus, the ratio of the continuously followed imaginary parts still gives $b_N$ whenever this reference value is nonzero.
\\

\noindent
A concrete frame choice shows why the last condition matters. On each graph, let $\phi_X$ be the longitudinal potential in Eq.~\eqref{eq:intrinsic-finite-hodge} with its value fixed at infinity and take $\chi_X=-t\phi_X$ for the same $t\in[0,1]$ on every graph. This choice depends on the entire shape through the inverse Laplacian. It replaces $\phi_X$ by $(1-t)\phi_X$. It leaves the curvature fixed, so the measured and reference phases both scale by $1-t$ on their continuous branches. At $t=1$, the connection is divergence free and both phases vanish. The chiral current levels and their anomaly difference retain their original values. The canonical choice $t=0$ with the oblique bends below gives a nonzero reference signal.
\\

\noindent
To explicitly normalize both signals, take the radial packet with $\mathcal E_f=2\pi$, disk radius $L$, and center separation $R=4L$ in Eq.~\eqref{eq:intrinsic-even-odd-packets}. Set all four dimensionless bend amplitudes to $h$ (here a real amplitude approaching $0^+$, independent of the metric notation) and orient the packet derivatives at angles $0$ and $\pi/4$ to the line of centers, so $\delta=\pi/4$. The two-disk logarithm keeps the cross term in the two induced connections. Each connection starts at order $h^2$, and reversing the second one doubles the mixed quartic coefficient in the logarithmic difference. The metric correction and the next term in either connection first contribute at order $h^6$. Substitution of the radius, separation, and angles therefore gives
\[
\ell_{12}=2h^4\mathcal Q(\pi/4)+O(h^6)
=\frac{h^4}{32\sqrt{2}}\big(-K_N+2\ii b_N\big)+O(h^6).
\]
The level-one reference has $\ell_{12}^{\mathrm{ref}}=h^4(-1+\ii)/(16\sqrt{2})+O(h^6)$, so both denominators in Eq.~\eqref{eq:finite-calibrated-levels} are nonzero for sufficiently small positive $h$. For the level-three embeddings $(1,8)$ and $(4,7)$, that equation returns $(k_L,k_R)=(243/2,147/2)$ and $(363/2,27/2)$, respectively. The expansion fixes the sign and normalization near the plane. The calibrated ratios apply at any amplitude for which both reference components are nonzero.
\\

\noindent
In the level-three theory, a measured $K_N=195$ selects exactly four values of $b_N$ for the compact normal rotations in Eq.~\eqref{eq:wzw-circle-weights}. Indeed, $p^2+q^2=65$, so the smaller absolute weight is an integer between zero and five. Subtracting its square from $65$ gives a square only for $65-1=8^2$ and $65-4^2=7^2$. Thus, $b_N=3pq$ has the four values $\pm24,\pm84$. A single endpoint comparison can distinguish these values even when the measured phase wraps. Set $u=\mathscr R_{12}^{\mathrm{ref}}/|\mathscr R_{12}^{\mathrm{ref}}|$. Exponentiating the real and imaginary parts of Eq.~\eqref{eq:finite-complex-levels} gives the four candidate complex numbers
\[
\mathscr R_{12}=|\mathscr R_{12}^{\mathrm{ref}}|^{195/2}\,u^{b_N},
\qquad b_N\in\{-84,-24,24,84\}.
\]
Both sides use identical bends, and each quotient cancels local terms within its own theory. Two candidates coincide precisely when $u^{b_N-b_N'}=1$. The distinct nonzero absolute differences are $48,60,108,168$, so all four anomaly values are distinguished exactly when none of these four powers of $u$ equals one. For example, the oblique packets above have $0<\operatorname{Arg}u<\pi/84$ at sufficiently small nonzero amplitude, which satisfies this test because for each $d\in\{48,60,108,168\}$ one has $0<d\operatorname{Arg}u<2\pi$. Matching the measured phase to the corresponding power of $u$ then gives $a_-=12b_N/\pi$ using only the two endpoint quotients.
\\

\noindent
To distinguish all four couplings, the measurement must resolve the closest pair of phases. Angles near opposite ends of the chosen branch can be close on the circle, so we include the gap across the cut when comparing the separations. For a fixed exact reference $u$ with $0<\vartheta=\operatorname{Arg}u<\pi/84$, the four candidate phases in increasing order are $-84\vartheta,-24\vartheta,24\vartheta,84\vartheta$. Their successive gaps on the circle are
\[
60\vartheta,\qquad 48\vartheta,\qquad 60\vartheta,\qquad
2\pi-168\vartheta .
\]
The last gap connects the largest angle back to the smallest across the branch cut. Let $d_{\min}$ be the smallest gap. If the angular error is strictly below $d_{\min}/2$, the measured phase is closer to its true candidate than to any other. Indeed, any competing phase is at least $d_{\min}$ from the true value, so its distance to the measurement exceeds $d_{\min}/2$. Here, the circular distance between angles $x,y$ is $\min_{m\in\mathbb Z}|x-y+2\pi m|$. For example, if $\vartheta=\pi/336$, the two inner phases are $\pm\pi/14$ and the outer phases are $\pm\pi/4$. The smallest gap is $\pi/7$, so an angular error strictly below $\pi/14$ suffices. For sufficiently small nonzero bends, the four responses remain distinct. Their phases approach one another as the amplitude decreases, so resolving the four couplings requires increasing precision.

\section{Angular Modes, Flux Transport and Anomaly Descent}
\label{app:5}

\noindent
To compare the force and the anomalous phase in Sec.~\ref{sec:monodromy-main}, we must use the same flux tube for both measurements. Matching the radial solutions inside and outside the smooth core before shrinking it selects the modes that carry the force in Sec.~\ref{sec:body-standard-angular-branch}. For one Weyl fermion of unit charge on the branch $|\alpha|<1/2$, its normalization gives $C=2\alpha^2(1-\alpha^2)/\pi^2$. We then compute the phase variation in two ways, by integrating the anomaly over the normal disk in Sec.~\ref{sec:body-smooth-flux-tube-and-anomaly-polynomial} and by summing angular modes in Sec.~\ref{sec:body-circle-spectrum-and-fixed-flavor-lift}. With the same reference source, both calculations give $b_N-b_T=\alpha^3/6$ for the chosen chirality. The linear terms shift the two frame coefficients equally and therefore cancel in the difference.

\subsection{Standard Angular Branch}
\label{app:standard-angular-branch}

\noindent
In four dimensions, a massless Dirac fermion splits into two Weyl fields of opposite chirality, exchanged by reflection. We study one complex Weyl field in Euclidean space with unit charge under a $\mathrm{U}(1)$ flavor symmetry. This internal symmetry rotates the field's phase at fixed spacetime position. The background connection $A$ specifies how to compare the phases at nearby points. Let $X^\mu$, $\mu=1,2,3,4$, be Cartesian coordinates with orientation $dX^1\wedge dX^2\wedge dX^3\wedge dX^4>0$. The Weyl field has flat-space action
\begin{equation}
S_E[\widetilde\psi,\psi;A]
=\int_{\mathbb R^4}d^4X\,
\widetilde\psi_{\dot{\mathfrak a}}
(\bar\sigma^\mu)^{\dot{\mathfrak a}\mathfrak b}
(\partial_\mu+\ii A_\mu)\psi_{\mathfrak b}.
\label{eq:weyl-action-main}
\end{equation}
Here, $\dot{\mathfrak a},\mathfrak b=1,2$ label spinor components and $\mu,\nu=1,2,3,4$ label spacetime directions. We sum repeated indices over these ranges and write $\partial_\mu=\partial/\partial X^\mu$. Grassmann variables anticommute, so exchanging two fermion fields introduces a minus sign. In the Euclidean functional integral, we integrate independently over the two-component Grassmann fields $\psi$ and $\widetilde\psi$. We impose no relation $\widetilde\psi=\psi^\dagger$ between these integration variables.
\\

\noindent
The Euclidean chiral matrices $\bar\sigma^\mu$ and their opposite-chirality partners $\sigma^\mu$ obey $\sigma^\mu\bar\sigma^\nu+\sigma^\nu\bar\sigma^\mu=2\delta^{\mu\nu}\mathbf1_2$, where $\mathbf1_2$ is the two-dimensional identity matrix. Exchanging the chiral blocks reverses the signed anomaly polynomial and the parity-odd responses. The background one-form is $A=\sum_{\mu=1}^4A_\mu dX^\mu$, and it is not integrated over. The action has no mass or fermion self-interaction, and its kinetic term fixes the bulk fermion scaling dimension to $3/2$. Indeed, under $X^\mu\mapsto L X^\mu$ with $L>0$, the volume gives $L^4$, one derivative gives $L^{-1}$ and two fields of dimension $\Delta_\psi$ give $L^{-2\Delta_\psi}$. Scale invariance requires $4-1-2\Delta_\psi=0$.
\\

\noindent
To fix the orientation of the chiral block explicitly, use the three Pauli matrices
\[
\boldsymbol{\tau}_1=\begin{pmatrix}0&1\\1&0\end{pmatrix},
\quad\boldsymbol{\tau}_2=\begin{pmatrix}0&-\ii\\\ii&0\end{pmatrix},
\quad\boldsymbol{\tau}_3=\begin{pmatrix}1&0\\0&-1\end{pmatrix}.
\]
Their order gives $\boldsymbol{\tau}_1\boldsymbol{\tau}_2=\ii\boldsymbol{\tau}_3$. In the ordered coordinates $(X^1,X^2,X^3,X^4)$, choose
\begin{equation}
\bar\sigma^\mu=(\mathbf1_2,\ii\boldsymbol{\tau}_3,\ii\boldsymbol{\tau}_1,\ii\boldsymbol{\tau}_2),\qquad
\sigma^\mu=(\mathbf1_2,-\ii\boldsymbol{\tau}_3,-\ii\boldsymbol{\tau}_1,-\ii\boldsymbol{\tau}_2).
\label{eq:weyl-pauli-basis}
\end{equation}
With $\gamma^\mu=\left(\begin{smallmatrix}0&\sigma^\mu\\ \bar\sigma^\mu&0\end{smallmatrix}\right)$, their product gives $\Gamma_5=-\gamma^1\gamma^2\gamma^3\gamma^4=\operatorname{diag}(\mathbf1_2,-\mathbf1_2)$. Chirality is the eigenvalue of $\Gamma_5$. The field $\psi$ occupies its positive block. For $d+\ii A$ and $W=\ln Z$, this choice gives the positive index polynomial in Eq.~\eqref{eq:weyl-index-density-main} in our descent convention~\cite{Bilal:2008qx}. It also fixes the tangent spins of the two defect modes that enter the odd correlator.
\\

\noindent
The fermion functional integral uses the weight $\exp(-S_E)$, with its anomalous phase regulated by the relative-source prescription specified below. On a curved background, replace $d^4X$ by $d^4X\sqrt{\det g}$, replace $\bar\sigma^\mu$ by $\sum_{\hat\nu=1}^4e_{\hat\nu}^{\ \mu}\bar\sigma^{\hat\nu}$, and replace $\partial_\mu$ by the torsion-free chiral spin covariant derivative $\nabla_\mu$. Here, $g_{\mu\nu}$ is the ambient metric, $e_{\hat\nu}^{\ \mu}$ is its inverse orthonormal frame, and the local frame index $\hat\nu$ runs over $1,2,3,4$. The spin covariant derivative accounts for the rotation of this frame from point to point. We use the connection determined uniquely by the metric with zero torsion, the Levi--Civita connection.
The planar surface is $\Sigma=\{X^3=X^4=0\}$, with tangent coordinates $x^a=X^a$, $a=1,2$, and positive tangent orientation $dx^1\wedge dx^2>0$. In the positive normal orientation $dX^3\wedge dX^4>0$, write $X^3+\ii X^4=r_\perp\exp(\ii\vartheta)$ with $r_\perp>0$ and $0\leq\vartheta<2\pi$.
\\

\noindent
The same angular phase can be put either in the derivative of the field or in its boundary condition. To determine the sign in each description, consider a circuit outside the tube. In a fixed nonrotating Cartesian spin frame, first take single-valued fields $\psi_{\rm bg}$ and the flat exterior connection $A_{\rm bg}=\alpha d\vartheta$, with $\alpha\in\mathbb R$. If $\gamma_\perp$ is a positively oriented circle linking the surface once, define its Wilson phase, the exponential of the oriented line integral of $A_{\rm bg}$, by
\begin{equation}
\mathcal H_A=\exp\!\left(\ii\oint_{\gamma_\perp}A_{\rm bg}\right)
=\exp(2\pi\ii\alpha).
\label{eq:flavor-holonomy-main}
\end{equation}
For the covariant derivative $d+\ii A$, a gauge change has $A\mapsto A+d\lambda$, $\psi\mapsto\exp(-\ii\lambda)\psi$, and $\widetilde\psi\mapsto\widetilde\psi\exp(\ii\lambda)$. An angular cut means choosing one interval of length $2\pi$ for $\vartheta$ and specifying how to identify its ends. On this interval, setting $\lambda=-\alpha\vartheta$ removes $A_{\rm bg}$ and gives
\begin{align}
\psi_{\rm tw}&=\exp(\ii\alpha\vartheta)\psi_{\rm bg},
&\widetilde\psi_{\rm tw}
&=\widetilde\psi_{\rm bg}\exp(-\ii\alpha\vartheta),\nonumber\\
\psi_{\rm tw}(\vartheta+2\pi)
&=\exp(2\pi\ii\alpha)\psi_{\rm tw}(\vartheta),
&\widetilde\psi_{\rm tw}(\vartheta+2\pi)
&=\widetilde\psi_{\rm tw}(\vartheta)\exp(-2\pi\ii\alpha).
\label{eq:twisted-weyl-condition-main}
\end{align}
Indeed, $(\partial_\vartheta+\ii\alpha)\psi_{\rm bg}=\exp(-\ii\alpha\vartheta)\partial_\vartheta\psi_{\rm tw}$. In particular, $\mathcal H_A$ is the phase used to join the two ends of the angular interval for $\psi_{\rm tw}$. Parallel transport answers a different question. Solving $(\partial_\vartheta+\ii\alpha)\psi_{\rm bg}=0$ around the same circle gives the inverse phase $\mathcal H_A^{-1}$. The field redefinition is multivalued around the puncture. We retain its anomalous determinant phase in the fixed background and inflow prescription.
\\

\noindent
A phase measurement alone cannot distinguish $\alpha$ from $\alpha+1$. We choose the standard branch $-1/2<\alpha<1/2$, centered on zero flux, and derive the exterior boundary condition by requiring regularity at the axis inside the tube. On a curved surface, we keep the regular flavor source fixed and add a smooth flux tube with a fixed proper radius. We introduce no localized fields or interactions tuned to survive as the radius shrinks. At $\alpha=0$, the defect is trivial. We therefore evaluate formulas that require a nonzero twist before continuing them to zero. The defect fermions are the coefficients in the expansion of the four-dimensional field near the surface and inherit their normalization from its bulk kinetic term.

\subsubsection{Angular Momentum and Scaling Dimension}

\noindent
In the original metric, a circle around the axis has circumference $2\pi r_\perp$. Dividing the metric by $r_\perp^2$ makes the circumference of each such circle $2\pi$, so we can use the same angular waves at every radius. This local change of length scale is called a Weyl rescaling. In the polar coordinates defined above, the flat ambient metric and the rescaled metric are
\begin{align*}
ds^2&=\sum_{a=1}^2(dx^a)^2+dr_\perp^2+r_\perp^2d\vartheta^2,\\
d\widehat s^2=\frac{ds^2}{r_\perp^2}
&=\frac{dr_\perp^2+\sum_{a=1}^2(dx^a)^2}{r_\perp^2}
+d\vartheta^2.
\end{align*}
The first term is the metric of unit-radius hyperbolic space $H^3$, the region $r_\perp>0$ with constant sectional curvature $-1$. The second is the metric on a unit circle $S^1$. The surface $r_\perp=0$ is now at infinite radial distance. For any fixed $R>0$, the distance $\int_\epsilon^R dr_\perp/r_\perp=\ln(R/\epsilon)$ diverges as $\epsilon\to0^+$. The complement of the planar defect is thus conformal to $H^3\times S^1$. The same conformal map describes scalar monodromy defects~\cite{Giombi:2021uae}.
\\

\noindent
Each angular wave acquires a phase from the flux and a second phase from the rotation of the axes used to describe the spinor around the circle. The spin structure fixes whether the components in a given frame return to themselves or to their negatives before we apply the flavor twist. In the rotating polar spin frame, Eq.~\eqref{eq:twisted-weyl-condition-main} acquires the additional minus sign of a full spin-frame rotation, so the angular spins are
\begin{equation}
\ell_m=m+\frac12+\alpha,\qquad m\in\mathbb Z.
\label{eq:angular-spectrum-main}
\end{equation}
Indeed, $\exp(2\pi\ii\ell_m)=-\exp(2\pi\ii\alpha)$ is the gluing condition for each polar-frame component. The shift by $1/2$ also has a direct interpretation in the fixed Cartesian frame. The spin-frame rotation multiplies the upper and lower components by $\exp(-\ii\vartheta/2)$ and $\exp(\ii\vartheta/2)$, respectively, as derived below. Consequently, a single polar harmonic has Cartesian angular dependence
\[
\exp(\ii\ell_m\vartheta)
\begin{pmatrix}\exp(-\ii\vartheta/2)&0\\0&\exp(\ii\vartheta/2)\end{pmatrix}
=\exp(\ii\alpha\vartheta)
\begin{pmatrix}\exp(\ii m\vartheta)&0\\
0&\exp[\ii(m+1)\vartheta]\end{pmatrix}.
\]
Removing the common twist leaves two ordinary integer harmonics separated by one unit. For the upper component, zero Cartesian winding requires $m=0$. For the lower component, it requires $m=-1$. At the center of a smooth core, a Cartesian component must approach the same value along every ray. A harmonic with nonzero winding takes different phases along different rays, so its amplitude must vanish there. Only these two sectors can supply a nonzero constant.
\\

\noindent
To see the scaling dimension directly, rescale the four-dimensional fermion as $\widehat\psi=r_\perp^{3/2}\psi$ and decompose it into angular factors $\exp(\ii\ell_m\vartheta)$. Each angular mode obeys a massive Dirac equation on $H^3$ with mass magnitude $|\ell_m|$. Let $\Delta_m$ denote the scaling dimension of the defect operator associated with this mode. In a radial orthonormal frame, the Dirac operator on $H^3$ has the form
\[
\mathcal D_{H^3}
=\gamma^{\hat r}(r_\perp\partial_{r_\perp}-1)
+r_\perp\sum_{a=1}^2\gamma^{\hat a}\partial_a .
\]
Here, $\hat a$ denotes the local tangent direction corresponding to $a=1,2$, while $\hat r,\hat\vartheta$ label the radial and angular unit vectors. For any smooth test spinor $h$, the conformal transformation of the massless three-dimensional Dirac operator gives
\[
\mathcal D_{H^3}h=r_\perp^2
\left(\gamma^{\hat r}\partial_{r_\perp}
+\sum_{a=1}^2\gamma^{\hat a}\partial_a\right)(r_\perp^{-1}h).
\]
The radial derivative acting on $r_\perp^{-1}$ produces the spin-connection term $-\gamma^{\hat r}h$. In the full equation, differentiating $\exp(\ii\ell_m\vartheta)$ contributes the additional matrix $\ii\ell_m\gamma^{\hat\vartheta}$.
\\

\noindent
At fixed momentum along the surface, each $\partial_a$ acting on a plane wave supplies a fixed momentum component times $\ii$. The factor of $r_\perp$ then suppresses the tangent derivatives as $r_\perp\to0^+$. The radial and angular terms determine the leading power. Multiplying the angular Dirac equation by $\gamma^{\hat r}$ therefore gives
\[
\left[r_\perp\partial_{r_\perp}-1
+\ii\ell_m\gamma^{\hat r}\gamma^{\hat\vartheta}\right]
\widehat\psi_m=O(r_\perp)\,\widehat\psi_m .
\]
The matrix $-\ii\gamma^{\hat r}\gamma^{\hat\vartheta}$ squares to one. For eigenvalue $s=\pm1$, insert $\widehat\psi_m\propto r_\perp^\delta$ in this equation as $r_\perp\to0^+$. The coefficient of the lowest power gives $\delta-1-s\ell_m=0$. Thus, the two eigenvalues give the two powers $r_\perp^{1+\ell_m}$ and $r_\perp^{1-\ell_m}$. Since $\psi=r_\perp^{-3/2}\widehat\psi$, a term of power $\delta$ in $\widehat\psi$ corresponds to a term of power $\delta-3/2$ in the original field. To relate this exponent to a measurable scaling dimension, denote the corresponding surface operator by $\mathcal O_m$. At fixed angle, its contribution to the original field is proportional to $r_\perp^{\delta-3/2}\mathcal O_m(x)$. Under $(x,r_\perp)\mapsto(Lx,Lr_\perp)$ for real $L>0$, the two factors together scale as
\[
L^{\delta-3/2}L^{-\Delta_m}=L^{-3/2}.
\]
The scaling dimension of the bulk fermion fixes the last power of $L$. Equating exponents gives $\Delta_m=\delta$. This gives $(\Delta_m-1)^2=\ell_m^2$. Such an equation for the leading exponent at a singular point of a differential equation is called its indicial equation. The smooth core selects the larger root,
\begin{equation}
\Delta_m=1+|\ell_m|,\qquad m\in\mathbb Z.
\label{eq:mode-dimension-main}
\end{equation}
For $0<|\ell_m|<1/2$, both radial powers give a finite norm near the axis in the original flat metric, so we must use the behavior inside the tube to select between them. The modes immediately above and below zero have the smallest absolute spins on their respective sides. Their spin difference is one, as required for a bilinear that couples to a normal displacement. Since $0<1/2+\alpha<1$, these modes have labels $m=0$ and $m=-1$, respectively. Let $A$ and $B$ denote the corresponding defect fermions. To distinguish the fermion $A$ from the gauge field, we write the background connection with a subscript whenever both occur. The normal spins and dimensions of these fermions are
\begin{equation}
\ell_A=\frac12+\alpha,\quad \ell_B=-\frac12+\alpha,
\qquad
\Delta_A=\frac32+\alpha,\quad
\Delta_B=\frac32-\alpha.
\label{eq:neighbor-modes-main}
\end{equation}
In the twisted Cartesian frame, the two leading fields can also be read directly from the Weyl equation. Set $z_\perp=X^3+\ii X^4$ and define $\partial_{z_\perp}=(\partial_3-\ii\partial_4)/2$ and $\partial_{\bar z_\perp}=(\partial_3+\ii\partial_4)/2$. At zero tangent momentum, Eq.~\eqref{eq:weyl-pauli-basis} gives
\[
\left(\bar\sigma^3\partial_3+\bar\sigma^4\partial_4\right)
\psi_{\rm tw}
=2\ii\begin{pmatrix}0&\partial_{z_\perp}\\
\partial_{\bar z_\perp}&0\end{pmatrix}
\psi_{\rm tw}=0 .
\]
The upper component obeys $\partial_{\bar z_\perp}\psi_{\rm tw,1}=0$ and is holomorphic, meaning that it depends analytically on $z_\perp$. The lower component obeys $\partial_{z_\perp}\psi_{\rm tw,2}=0$ and is antiholomorphic, with analytic dependence on $\bar z_\perp$. For any real exponent $u$, we use $z_\perp^u=r_\perp^u\exp(\ii u\vartheta)$ and $\bar z_\perp^u=r_\perp^u\exp(-\ii u\vartheta)$ on our cut. Their leading radial powers $r_\perp^{\Delta_A-3/2}$ and $r_\perp^{\Delta_B-3/2}$, together with the twist in Eq.~\eqref{eq:twisted-weyl-condition-main}, give $z_\perp^\alpha A_0(x)$ and $\bar z_\perp^{-\alpha}B_0(x)$, respectively, on the chosen angular cut. Here, $A_0$ and $B_0$ denote the two endpoint operators with their normalization inherited from the bulk field. Both powers acquire the same phase $\exp(2\pi\ii\alpha)$ around the defect.
\\

\noindent
Their tangent spins follow from the propagator numerator $\sigma^1x^1+\sigma^2x^2=\operatorname{diag}(\bar w,w)$ with $w=x^1+\ii x^2$. Tangent rotations are preserved by the flux tube. Hence, the upper and lower propagators retain angular factors $\bar w/|w|$ and $w/|w|$, corresponding to tangent spin $+1/2$ and $-1/2$, respectively. The tangent spins describe rotations within the surface. The labels $\ell_m$ describe rotations around it. We will use both to identify the force operator.

\subsubsection{Boundary Condition from Smooth Core Regularity}
\label{app:boundary-condition-from-smooth-core-regularity}

\noindent
To select the branch in Sec.~\ref{sec:body-standard-angular-branch}, we solve the radial problem before shrinking the core. Let $r_c>0$ be its radius. On the plane, take the smooth connection $A_{\rm tube}=\alpha\rho(r_\perp)d\vartheta$. The nondecreasing profile $\rho$ is smooth in $r_\perp^2/r_c^2$, vanishes near zero and equals one for $r_\perp\geq r_c$. The field strength is supported inside the core and its integral over each oriented normal disk containing the core is $2\pi\alpha$. At zero tangent momentum, the Dirac operator in an orthonormal polar frame is
\begin{equation}
\gamma^{\hat r}\left(\partial_{r_\perp}+\frac{1}{2r_\perp}\right)
+\frac{\gamma^{\hat\vartheta}}{r_\perp}
\left(\partial_\vartheta+\ii\alpha\rho\right).
\label{eq:polar-dirac-core-app}
\end{equation}
To derive the extra radial term, set $S(\vartheta)=\exp[-\vartheta\gamma^3\gamma^4/2]$ and write the Cartesian spinor as $S(\vartheta)$ times the polar spinor. Since $(\gamma^3\gamma^4)^2=-\mathbf1_4$, we have $S(2\pi)=-\mathbf1_4$. The matrix $S$ rotates $\gamma^3,\gamma^4$ into the radial and angular directions. Conjugating the operator back to constant matrices in the polar frame gives $\gamma^{\hat r}=\gamma^3$, $\gamma^{\hat\vartheta}=\gamma^4$, and
\[
\frac{\gamma^4}{r_\perp}S^{-1}\partial_\vartheta S
=-\frac{\gamma^4\gamma^3\gamma^4}{2r_\perp}
=\frac{\gamma^3}{2r_\perp}.
\]
This gives both the spin-connection term in Eq.~\eqref{eq:polar-dirac-core-app} and the minus sign under one full rotation.
\\

\noindent
Inside the tube, we keep the gauge potential and use single-valued Cartesian fields. Only the spin frame contributes to the boundary condition of the polar spinor, so its angular factor is $\exp(\ii k_m\vartheta)$ with $k_m=m+1/2$ for $m\in\mathbb Z$. In the differential equation, the angular derivative still includes the potential. Its effective angular momentum $k_m+\alpha\rho(r_\perp)$ varies from $k_m$ at the axis to $\ell_m$ at the rim. Multiplying the Dirac equation by $r_\perp\gamma^{\hat r}$ and denoting the eigenvalue of $-\ii\gamma^{\hat r}\gamma^{\hat\vartheta}$ by $s=\pm1$ gives
\begin{equation}
\left[r_\perp\partial_{r_\perp}+\frac12
-s\bigl(k_m+\alpha\rho(r_\perp)\bigr)\right]
\psi_{m,s}=0.
\label{eq:core-radial-main}
\end{equation}
Integrating the logarithmic radial derivative yields
\begin{equation}
\psi_{m,s}(r_\perp)
=c_{m,s}\,r_\perp^{s k_m-1/2}
\exp\left[s\alpha\int_0^{r_\perp}\frac{\rho(t)}{t}\,dt\right].
\label{eq:integrated-core-radial-app}
\end{equation}
Here, $c_{m,s}$ is independent of $r_\perp$, and the integral is finite at its lower endpoint because $\rho$ vanishes near zero. For a real number $y$, $\operatorname{sgn}(y)$ is $+1$, $0$ or $-1$ according as $y>0$, $y=0$ or $y<0$. Near the axis, the radial power is $s k_m-1/2$. Choosing $s=-\operatorname{sgn}(k_m)$ gives a singular power at most $-1$. Choosing $s=\operatorname{sgn}(k_m)$ gives the nonnegative integer $|k_m|-1/2$.
\\

\noindent
To follow the regular solution outside the core, split the integral at the rim. Beyond the rim, the profile equals one, so the integral becomes a constant plus $\ln(r_\perp/r_c)$. The spin selected at the axis now gives the exterior power $\operatorname{sgn}(k_m)(k_m+\alpha)-1/2$. On the standard branch, $|k_m|\geq1/2>|\alpha|$, so $k_m$ and $\ell_m=k_m+\alpha$ have the same sign. Only at this step do we replace $\operatorname{sgn}(k_m)\ell_m$ by $|\ell_m|$. If a mode crosses zero as we increase the flux, the sign fixed at the axis stays the same while the exterior sign reverses.
\\

\noindent
The flat-space expansion of a bulk fermion of dimension $3/2$ next to a defect operator of dimension $\Delta_m$ has the power $r_\perp^{\Delta_m-3/2}$. Substituting the regular exterior power gives $\Delta_m=1+|\ell_m|$. Squaring the amplitude adds one inverse power of the radius from the common radial prefactor. The polar area measure cancels this power. The two norm integrals are therefore proportional near zero to $\int_0^{r_0}r_\perp^{\pm2|\ell_m|}\,dr_\perp$ for a small fixed $r_0>0$. The power integral $\int_0^{r_0}r^u\,dr$ is finite precisely for $u>-1$ when $u$ is real. Thus, both powers have finite norm near zero for $0<|\ell_m|<1/2$. At $|\ell_m|=1/2$, the smaller power gives a logarithmic divergence. The additional regularity condition at finite $r_c$ selects the branch used here.
\\

\noindent
For example, take $\alpha=1/4$ and $m=-1$. The values $k_m=-1/2$ and $\ell_m=-1/4$ give the two exterior powers of the flat-space field $r_\perp^{-1/4}$ and $r_\perp^{-3/4}$. After inclusion of the transverse measure $r_\perp\,dr_\perp$, the corresponding norm integrals have powers $1/2$ and $-1/2$. Both converge at the origin. Inside the core, however, the component with $s=-1$ approaches a constant, whereas the component with $s=+1$ behaves as $r_\perp^{-1}$. Matching the regular component to the exterior selects $r_\perp^{-1/4}$, which corresponds to $\Delta_{-1}=3/2-1/4=5/4$. The other exterior power would give $\Delta_{-1}=3/4$. This example explains why local square integrability alone does not specify the spectrum.
\\

\noindent
A wave traveling along the surface couples the two spin components that obey separate equations at zero tangent momentum. To determine how much of the second exterior solution survives as the tube shrinks, rotate the momentum into the positive $X^1$ direction and denote its magnitude by $p_\parallel$. We hold $p_\parallel>0$ fixed as $r_c\to0^+$. In the Cartesian spin frame, the two components in angular sector $m$ have the form $u_m(r_\perp)\exp(\ii m\vartheta)$ and $v_m(r_\perp)\exp[\ii(m+1)\vartheta]$, with a common factor $\exp(\ii p_\parallel X^1)$. Eq.~\eqref{eq:weyl-pauli-basis} gives, with primes denoting derivatives in $r_\perp$,
\begin{align}
u_m'-\frac{m+\alpha\rho}{r_\perp}u_m&=-p_\parallel v_m,\nonumber\\
v_m'+\frac{m+1+\alpha\rho}{r_\perp}v_m&=-p_\parallel u_m .
\label{eq:coupled-core-weyl}
\end{align}
At zero momentum, the regular component $f$ is $u_m$ for $m\geq0$ and $v_m$ for $m<0$. Denote that solution by $f_0$ and the opposite component by $g$. To first order, multiply the equation for $g$ by $r_\perp f_0(r_\perp)$ and integrate outward from the axis. Indeed, at $p_\parallel=0$, the two first-order equations have opposite logarithmic slopes apart from their common $-1/2$ in Eq.~\eqref{eq:core-radial-main}. At nonzero momentum, using $f_0$ in the integrating factor gives the exact identities
\[
\frac{d}{dr_\perp}\left(\frac{f}{f_0}\right)
=-p_\parallel\frac{g}{f_0},\qquad
\frac{d}{dr_\perp}(r_\perp f_0g)=-p_\parallel r_\perp f_0 f .
\]
At the axis, choose $f/f_0\to1$ and $r_\perp f_0g\to0$ as $r_\perp\to0^+$. Inserting $f=f_0$ on the right of the second identity gives
\begin{equation}
\frac{g(r_\perp)}{f(r_\perp)}
=-\frac{p_\parallel}{r_\perp f_0(r_\perp)^2}
\int_0^{r_\perp}x f_0(x)^2\,dx
+O\big((p_\parallel r_\perp)^3\big).
\label{eq:component-mixing-core}
\end{equation}
Indeed, the first change to $f$ requires two insertions of $p_\parallel$ in the coupled equations. The next change to $g$ therefore requires three. The estimate applies inside the core for a fixed mode and a fixed rescaled profile.
\\

\noindent
We now match this regular solution to the exterior modes. Fix a smooth profile $\rho_0$ and take $\rho(r_\perp)=\rho_0(r_\perp/r_c)$, with no localized coupling tuned to survive as $r_c\to0^+$. Set $\nu_m=|\ell_m|>0$ for a fixed angular mode $m$. To see how the opposite spin enters, set $t=r_\perp/r_c\in(0,1]$ and $\mu_m(t)=\operatorname{sgn}(k_m)[k_m+\alpha\rho_0(t)]>0$ inside the core. At zero momentum, the two radial solutions in Eq.~\eqref{eq:core-radial-main}, normalized to one at $t=1$, are $t^{-1/2}\exp[\pm\int_1^t \mu_m(v)\,dv/v]$, with the plus sign for the regular component. At $t=1$, the magnitude of the leading term in Eq.~\eqref{eq:component-mixing-core} is $p_\parallel r_c$ times the dimensionless integral
\[
\int_0^1 dt\,\exp\!\left[-2\int_t^1 \frac{\mu_m(v)}{v}\,dv\right]\leq 1 .
\]
Denote this integral by $H_m$. Regularity removes the independent singular solution at the axis. The momentum coupling still drives a small component of the opposite spin. The induced component at the edge has $g/f=-p_\parallel r_c H_m+O((p_\parallel r_c)^3)$. We can now compute the size of the second exterior solution by matching both components.
\\

\noindent
The estimate used at the edge follows from a bound on the entire regular solution. For $0<r\leq r_c$, put $P(r)=f(r)/f_0(r)$ and $Q(r)=g(r)/f_0(r)$, with the axis values defined by continuity. The two identities above imply
\[
P(r)=1-p_\parallel\int_0^r Q(x)\,dx,\qquad
Q(r)=-p_\parallel\int_0^r
\frac{x f_0(x)^2}{r f_0(r)^2}\,P(x)\,dx .
\]
The ratio in the second integrand is
$\exp[-2\int_x^r\mu_m(y/r_c)\,dy/y]$ and lies between zero and one. This uses the fixed sign of $k_m+\alpha\rho$ from the axis to the rim. If $P_*(r)=\sup_{0\leq x\leq r}|P(x)|$, then $|Q(r)|\leq p_\parallel r P_*(r)$ and
\[
|P(r)-1|\leq \tfrac12 (p_\parallel r)^2P_*(r),\qquad
P_*(r)\leq \frac{1}{1-(p_\parallel r)^2/2}
\quad (p_\parallel r<1).
\]
In the last step, we used the supremum of the first bound, its least upper bound over the same radial interval. Thus, replacing $P(x)$ by one in $Q(r)$ produces an error of order $(p_\parallel r)^3$. Dividing by $P(r)=1+O((p_\parallel r)^2)$ to obtain $g/f$ keeps this error of the same order. This explains why matching the two components remains controlled as the core shrinks, even if the exterior field itself diverges near the defect.
\\

\noindent
For brevity, set $r=r_\perp$. For fixed $m$, the exterior system is
\[
f'-\frac{\nu_m-1/2}{r}f=-p_\parallel g,\qquad
g'+\frac{\nu_m+1/2}{r}g=-p_\parallel f .
\]
Write $a_m$ for the coefficient of $r^{\nu_m-1/2}$ in $f$ and $b_m$ for that of $r^{-\nu_m-1/2}$ in $g$. In the solution proportional to $a_m$, the second equation integrates to
\[
g_{\rm std}(r)=-\frac{p_\parallel a_m}{2\nu_m+1}
r^{\nu_m+1/2}\big[1+O((p_\parallel r)^2)\big].
\]
The solution proportional to $b_m$ has $g_{\rm alt}(r)=b_m r^{-\nu_m-1/2}[1+O((p_\parallel r)^2)]$ and the first equation now has integrating factor $r^{1/2-\nu_m}$. The alternate solution therefore has
\[
f_{\rm alt}(r)=
-\frac{p_\parallel b_m}{1-2\nu_m}
r^{1/2-\nu_m}\big[1+O((p_\parallel r)^2)\big],
\qquad \frac{f_{\rm alt}}{g_{\rm alt}}=O(p_\parallel r).
\]
This computation isolates the particular power in the exterior solution for $r\geq r_c$ and $p_\parallel r\ll1$. The homogeneous integration constant belongs to $a_m$. Since $2\nu_m$ is noninteger for nonzero twists on our branch, the two power series do not overlap, and no logarithmic solution is needed. To match the components at $r=r_c$, define the dimensionless momentum $\epsilon=p_\parallel r_c$ and the rescaled coefficient $d_m=b_m r_c^{-2\nu_m}$. The factor $r_c^{-2\nu_m}$ accounts for the difference between the two exponents, so $d_m$ and $a_m$ have the same units. After division by $r_c^{\nu_m-1/2}$, the coefficients of the two independent solutions enter as
\[
\begin{aligned}
\frac{f(r_c)}{r_c^{\nu_m-1/2}}
&=a_m[1+O(\epsilon^2)]
-d_m\left[\frac{\epsilon}{1-2\nu_m}+O(\epsilon^3)\right],\\
\frac{g(r_c)}{r_c^{\nu_m-1/2}}
&=d_m[1+O(\epsilon^2)]
-a_m\left[\frac{\epsilon}{2\nu_m+1}+O(\epsilon^3)\right].
\end{aligned}
\]
The core fixes $g(r_c)=[-\epsilon H_m+O(\epsilon^3)]f(r_c)$. Multiplying the first line by this factor and equating it to the second gives
\[
d_m[1+O(\epsilon^2)]
=a_m\left[\epsilon\left(\frac{1}{2\nu_m+1}-H_m\right)
+O(\epsilon^3)\right].
\]
For sufficiently small $\epsilon>0$, the bracket multiplying $d_m$ is nonzero. A solution with $a_m=0$ would then have $d_m=0$ as well. For a nontrivial solution, division by $a_m$ and restoration of the factor $r_c^{2\nu_m}$ give
\[
\frac{b_m}{a_m}
=p_\parallel r_c^{2\nu_m+1}
\left[\frac{1}{2\nu_m+1}-H_m+O((p_\parallel r_c)^2)\right].
\]
In particular,
\begin{equation}
\frac{b_m}{a_m}
=O\!\left(p_\parallel r_c^{2\nu_m+1}\right),
\qquad p_\parallel r_c\longrightarrow0^+,
\qquad 0<|\alpha|<\frac12.
\label{eq:finite-momentum-core-main}
\end{equation}
The bound is for fixed $m$, $\alpha$, and $\rho_0$. The leading coefficient of $b_m/a_m$ has a definite sign. If $\operatorname{sgn}(k_m)\alpha>0$, then $\mu_m(v)\leq\nu_m$ for $0<v\leq1$, with strict inequality near zero. Thus, the integrand defining $H_m$ is bounded below by $\exp[-2\nu_m\ln(1/t)]=t^{2\nu_m}$, with strict inequality on an interval. Integrating gives $H_m>1/(2\nu_m+1)$. For $\operatorname{sgn}(k_m)\alpha<0$, both inequalities reverse. Thus, for nonzero twist, the leading coefficient of $b_m/a_m$ has the opposite sign to $k_m\alpha$.
\\

\noindent
At zero tangent momentum, Eq.~\eqref{eq:core-radial-main} sets the opposite-spin component to zero. On the nonzero-twist branch, the indicial exponents differ by the noninteger $2\nu_m$. At $\alpha=0$, half-integral $\nu_m$ instead belongs to the exactly flux-free problem, where the regular solution has $b_m=0$ and no resonant continuation of this estimate is needed.
\\

\noindent
One can see the suppression directly in the wave function at a radius $r$ with $r_c\leq r$ and $p_\parallel r\ll1$. The coefficients $b_m$ and $a_m$ refer to different powers of length. Comparing the actual components at the same radius removes that dependence. The standard solution has $f_{\rm std}(r)=a_m r^{\nu_m-1/2}[1+O((p_\parallel r)^2)]$. Therefore,
\[
\frac{g_{\rm alt}(r)}{f_{\rm std}(r)}
=\frac{b_m}{a_m}\,r^{-2\nu_m}[1+O((p_\parallel r)^2)]
=O\!\left(p_\parallel r_c\left(\frac{r_c}{r}\right)^{2\nu_m}\right).
\]
For the mode $m=-1$ at $\alpha=1/4$, the factor multiplying $p_\parallel r_c$ in this bound is $\sqrt{r_c/r}$. At the rim, the alternate contribution can be of the same order as the induced component $g_{\rm std}$. At fixed observation radius $r$ and momentum $p_\parallel>0$, the alternate contribution relative to $f_{\rm std}$ vanishes as $r_c^{1+2\nu_m}$. The opposite spin in the standard solution thus persists at nonzero momentum even after the second solution decouples.
\\

\noindent
The order of limits matters here. For each angular mode, we have taken $r_c\to0^+$ at fixed finite $p_\parallel$. This determines the boundary condition used at separated points. When the wavelength along the surface is comparable to the tube radius, $p_\parallel r_c$ is of order one, and the bound gives no uniform control. These short wavelengths can leave local terms when the tube shrinks.
\\

\noindent
For the response to a bend, we therefore vary the smooth tube before taking its radius to zero. We renormalize the curved generating functional with the same reference subtraction and inflow prescription, keeping the terms from coincident source variations. Integrals over the normal disks below determine the local anomaly class independently of the profile and radius. A finite counterterm built only from the background sources contributes when all four positions coincide. Two variations at a single point can also create an operator whose correlations extend to other points. Appendix~\ref{sec:all-collisions-main} treats those contributions separately.

\subsubsection{Fermion Pairs in Displacement Operators}

\noindent
The normal translation Ward identity requires a dimension-three displacement of unit normal charge. A flavor-neutral bilinear, a product of a field and its conjugate, has unit absolute normal charge if its angular labels differ by one. Such a product of modes $m,m+1$ for $m\in\mathbb Z$ has dimension $2+|\ell_m|+|\ell_m+1|\geq3$. The sum $|\ell_m|+|\ell_m+1|$ is the distance traveled on the number line from $\ell_m$ to zero and then to $\ell_m+1$. It equals one only when zero lies between the two endpoints, or $-1\leq\ell_m\leq0$. On this branch, only $m=-1$ qualifies. A tangent derivative raises the dimension, so only $A^\dagger B$ and its conjugate $B^\dagger A$ can give the two circular displacements. Here, the dagger labels the conjugate defect insertion supplied by the independent Euclidean field $\widetilde\psi$.
\\

\noindent
The geometric sources preserve flavor charge, so the bilinears relevant to a neutral contact contain one fermion and one conjugate fermion. Let $\psi_m$ denote the coefficient of the polar harmonic $\exp(\ii\ell_m\vartheta)$; an angular-coordinate change $\vartheta\mapsto\vartheta+\lambda$ multiplies this coefficient by $\exp(-\ii\ell_m\lambda)$ in the transported polar spin frame. Hence, $\psi_m^\dagger\psi_n$ transforms by $\exp[\ii(\ell_m-\ell_n)\lambda]$, up to flavor phases that cancel between the two fields. In this convention, its circular charge is $m-n$ for $m,n\in\mathbb Z$, and tangent derivatives preserve that charge. Normal neutrality therefore requires $m=n$, and such a bilinear has dimension $2\Delta_m=2+2|\ell_m|$. On the open branch $0<|\alpha|<1/2$, this is an integer shifted by $+2\alpha$ or $-2\alpha$, and is therefore nonintegral. Tangent derivatives add integers and do not change that conclusion.
\\

\noindent
This statement also controls the low-dimensional composite spectrum relevant to collisions. Normal ordering removes contractions between the fields within a product. Every elementary mode has dimension at least $3/2-|\alpha|>1$, so a normal-ordered product of four or more fermions has dimension strictly greater than four. Tangent derivatives can only increase it.
\\

\noindent
For a local term $\partial^{k}\delta^{(2)}(x-y)\mathcal O(y)$ in the product of two dimension-three displacements, let the integer $k\geq0$ count the tangent derivatives on the delta function, with all tensor contractions suppressed. The delta function has scaling dimension two, so equality of dimensions on the two sides gives $6=(2+k)+\Delta_{\mathcal O}$ and hence $\Delta_{\mathcal O}=4-k$. A differentiated neutral pair contact has $k\geq1$ and hence requires an operator of integer dimension at most three. The neutral bilinear spectrum above and the composite bound exclude such nontrivial operators for a single Weyl species on the stated open branch. Identity contributions and the zero-twist limit are treated separately in Appendix~\ref{sec:all-collisions-main}.

\subsection{Displacement Normalization}
\label{sec:displacement-normalization}

\noindent
The coefficient of the allowed fermion bilinear measures how strongly the fields couple to a bend. We extract the normalization of the force two-point function from the free Dirac result, then derive it directly for one Weyl field in two ways. One calculation translates the flux tube, while the other measures the momentum flowing through a circle around it.
\\

\noindent
We normalize the circular displacements by $D_\pm=(D_1\pm\ii D_2)/\sqrt{2}$. The coordinate components $D_{\perp z}=(D_1-\ii D_2)/2$ and $D_{\perp\bar z}=(D_1+\ii D_2)/2$ differ from the unit circular components by $1/\sqrt2$, with $D_{\perp z}=D_-/\sqrt2$ and $D_{\perp\bar z}=D_+/\sqrt2$. The subscripts $\perp z,\perp\bar z$ refer to the complex normal coordinates, and $w=x^1+\ii x^2\ne0$ denotes the tangent separation.
\\

\noindent
Wick's rule for a free fermion replaces an expectation of four fields by the sum over pairings of two propagators, with one minus sign per interchange of fermions needed to bring the partners together. In the free Dirac propagator, the parameter $0\leq\xi\leq1$ weights the alternative singular angular mode~\cite{Bianchi:2021snj}. The regular core selects $\xi=0$ for $0<\alpha<1/2$, giving
\begin{align}
|w|^6\langle D_{\perp z}(w)D_{\perp\bar z}(0)\rangle_{\mathrm{Dirac}}
&=\frac{2\alpha(1+\alpha)\Gamma(2-\alpha)
\Gamma(1+\alpha)\sin(\pi\alpha)}{\pi^3}
\nonumber\\
&=\frac{2\alpha^2(1-\alpha^2)}{\pi^2}.
\label{eq:dirac-coordinate-main}
\end{align}
The propagator written with covariant derivative $\partial_\mu-\ii A^{\prime}_\mu$ agrees with our convention after setting $A^{\prime}=-A$~\cite{Bianchi:2021snj}. For the parity-even comparison, we choose $\beta\in[0,1)$ to be the representative of $\alpha$ modulo one. Replacing $(\beta,\xi)$ by $(1-\beta,1-\xi)$ preserves the Dirac displacement norm and the parity-even Weyl-anomaly coefficients. The regular signed branch uses $(\beta,\xi)=(\alpha,0)$ for $0<\alpha<1/2$ and $(\beta,\xi)=(1+\alpha,1)$ for $-1/2<\alpha<0$. Reflecting the twist exchanges the two singular-mode choices. For example, consider the factor $\beta(1-\beta)[\beta(1+\beta)+2\xi(1-2\beta)]$ in the Dirac displacement norm. For positive twist, $\xi=0$ immediately gives $\alpha^2(1-\alpha^2)$. For negative twist, $\xi=1$ gives
\[
\begin{aligned}
\beta(1+\beta)+2(1-2\beta)
&=(1-\beta)(2-\beta),\\
\beta(1-\beta)^2(2-\beta)
&=(1+\alpha)\alpha^2(1-\alpha)
=\alpha^2(1-\alpha^2).
\end{aligned}
\]
The two choices give the same norm at equal absolute twist. The branch substitution also applies to the free Dirac Weyl-anomaly coefficients~\cite{Bianchi:2021snj}. Dividing those parity-even coefficients by two gives the one-Weyl values in Sec.~\ref{sec:fourpoint-main}. Signed odd responses instead use Eqs.~\eqref{eq:flavor-holonomy-main} and \eqref{eq:twisted-weyl-condition-main} with the stated chirality.
\\

\noindent
To simplify the Dirac coefficient in Eq.~\eqref{eq:dirac-coordinate-main}, we use the defining integral, recurrence, and reflection formulas for the Euler gamma function,
\begin{align}
\Gamma(z)&=\int_0^\infty t^{z-1}\exp(-t)\,dt,
&&\operatorname{Re}z>0,\nonumber\\
\Gamma(z+1)&=z\Gamma(z),\qquad
\Gamma(z)\Gamma(1-z)=\frac{\pi}{\sin(\pi z)},
&&z\notin\mathbb Z.
\end{align}
We use $t^{z-1}=\exp[(z-1)\ln t]$ for $t>0$. Integration by parts with $d(-e^{-t})=e^{-t}\,dt$ gives the recurrence for $\operatorname{Re}z>0$. Solving it for $\Gamma(z)$ continues the function to all complex $z$ except simple poles at the nonpositive integers. Such a function is called meromorphic. The reflection identity is needed here only for real $0<z<1$. In the product of the defining integrals for $\Gamma(z)$ and $\Gamma(1-z)$, put the first variable equal to $ut$ and the second to $t$. The Jacobian $t$ cancels the net factor $t^{-1}$. Integrating $t$ first yields
\[
\Gamma(z)\Gamma(1-z)=\int_0^\infty\frac{u^{z-1}}{1+u}\,du.
\]
To evaluate this integral, take the argument of complex $u$ between $0$ and $2\pi$ and integrate around the cut on the positive real line, going out along its upper edge and back along its lower edge. The two circular arcs vanish as their radii tend to $0^+$ and $+\infty$ because $0<z<1$. The straight edges multiply the real integral by $1-e^{2\pi\ii z}$. The only enclosed pole is at $u=-1$, where the coefficient of $(u+1)^{-1}$ is $e^{\ii\pi(z-1)}$. By the residue theorem, the contour integral equals $2\pi\ii$ times this coefficient. Dividing by $1-e^{2\pi\ii z}$ gives the stated reflection identity. Analytic continuation extends it to all noninteger $z$. Together with $\Gamma(1)=1$ and the recurrence, it also shows that $\Gamma$ has no zeros.
\\

\noindent
In particular, $\Gamma(2-\alpha)=(1-\alpha)\Gamma(1-\alpha)$ and $\Gamma(1+\alpha)=\alpha\Gamma(\alpha)$. The reflection formula then cancels the remaining sine. Conversion to $D_\pm$ doubles the two-point function. A Dirac fermion contains two Weyl components, so restriction to one component halves it. These factors cancel, leaving
\begin{equation}
\langle D_+(w)D_-(0)\rangle_{\mathrm{Weyl}}
=\frac{C}{|w|^6},\qquad
C=\frac{2\alpha^2(1-\alpha^2)}{\pi^2}.
\label{eq:C}
\end{equation}
This comparison fixes the normalization of a single Weyl component in the circular basis.

\subsubsection{Force from Flux Tube Translation}

\noindent
To measure the force directly, translate the tube while keeping the bulk coordinates fixed. At each bulk point, the translated background equals the original field evaluated at a position shifted by $-v$, where $v$ is the normal translation. This shift accounts for the minus sign in the variation of the connection. Up to a gauge transformation, that change is $-\iota_v F$, where $F=dA$ and $\iota_v$ contracts the first index with $v$. Indeed, translating a one-form gives $-\mathcal L_v A_{\rm tube}=-\iota_vF-d(\iota_v A_{\rm tube})$ by Cartan's formula. Here, $\mathcal L_v$ denotes the Lie derivative, the infinitesimal change of a tensor under the flow of $v$. The second term is a gauge change. On the undeformed plane, $F$ has only a normal component and $F\wedge F=0$, so the consistent gauge anomaly vanishes there. Derivatives of the anomalous variation can matter when insertion points coincide.
\\

\noindent
The same insertion gives the response to a position-dependent height $v(x)$. A point in the tube lies on a normal line through a point $y$ of the surface, its footpoint. Write $n$ for its displacement from $y$ in the normal frame. To linear order, the ambient coordinates are $x^a=y^a-\partial_a v^i(y)n^i$ and $X_\perp^i=v^i(y)+n^i$, with $X_\perp=(X^3,X^4)$. Both $a$ and $i$ range over $1,2$, with $i$ summed in the first relation. Inverting gives $n^i=X_\perp^i-v^i(x)+O(v^2)$. The normal connection in the graph frame starts at second order. Thus, the first-order change comes from the pullback of the planar one-form under $X_\perp\mapsto X_\perp-v(x)$.
\\

\noindent
In components, the pullback also accounts for a possible derivative of the height. Let $V^\mu=(0,0,v^1(x),v^2(x))$ and write $A_\mu$ for the components of the planar tube connection in this calculation. At fixed ambient position, evaluating the connection at the displaced argument changes its components by $-V^\nu\partial_\nu A_\mu$. Transforming the differentials by $dX^\nu\mapsto dX^\nu-dV^\nu$ supplies a second term. Together they give
\[
\begin{aligned}
\delta A_\mu
&=-V^\nu\partial_\nu A_\mu-A_\nu\partial_\mu V^\nu\\
&=-V^\nu F_{\nu\mu}-\partial_\mu(V^\nu A_\nu),
\qquad F_{\nu\mu}=\partial_\nu A_\mu-\partial_\mu A_\nu .
\end{aligned}
\]
For a tangent index $\mu=1,2$, the planar field strength has $F_{\nu\mu}=0$, so all dependence on the first derivatives of $v$ is in the gauge term. This explains why the linear force at a separated point can be computed by translating each transverse disk as a whole.
\\

\noindent
The force couples to the transverse current with weight $F_{34}$. In polar coordinates, $dX^3\wedge dX^4=r_\perp\,dr_\perp\wedge d\vartheta$. Differentiating $\alpha\rho(r_\perp)\,d\vartheta$ therefore yields $F_{34}=\alpha\rho'(r_\perp)/r_\perp$ for $r_\perp>0$. The total weight follows from
\[
\int_{\mathbb R^2}dX^3dX^4\,F_{34}
=\alpha\int_0^{2\pi}d\vartheta
\int_0^\infty\rho'(r_\perp)\,dr_\perp
=2\pi\alpha ,
\]
since $\rho$ rises from zero to one. The local field strength grows as the tube narrows, but the integral stays fixed. To see what multiplies this flux, let $u_A,u_B$ be the leading radial profiles of the two displacement modes. Eq.~\eqref{eq:core-radial-main} gives $r_\perp\partial_{r_\perp}\ln u_{A,B}=\pm\alpha\rho(r_\perp)$ at zero tangent momentum. The sum vanishes, so $u_Au_B$ is constant and equals one by matching to the exterior powers $r_\perp^{\pm\alpha}$. At fixed tangent momentum, the same product controls the limit by Eq.~\eqref{eq:finite-momentum-core-main}.
\\

\noindent
To fix the order of the two fields, define $J^\mu=\widetilde\psi\bar\sigma^\mu\psi$. Translating the tube gives $\delta A_3=v^2 F_{34}$ and $\delta A_4=-v^1F_{34}$ up to a gauge change, with $v^1,v^2$ the shifts along $X^3,X^4$. The term $-\delta S_E$ consequently inserts $\ii F_{34}(v^1 J^4-v^2 J^3)$ in $W$. In the Cartesian basis of Eq.~\eqref{eq:weyl-pauli-basis},
\[
\frac{\bar\sigma^3+\ii\bar\sigma^4}{\sqrt2}
=\ii\sqrt2\begin{pmatrix}0&1\\0&0\end{pmatrix},
\qquad
\frac{\bar\sigma^3-\ii\bar\sigma^4}{\sqrt2}
=\ii\sqrt2\begin{pmatrix}0&0\\1&0\end{pmatrix}.
\]
In particular,
\[
\frac{\ii}{\sqrt2}\big(J^4\mp\ii J^3\big)
=\pm\frac{J^3\pm\ii J^4}{\sqrt2}.
\]
The circular components of the variation therefore couple to $(J^3+\ii J^4)/\sqrt2$ for $D_+$ and $-(J^3-\ii J^4)/\sqrt2$ for $D_-$. The first matrix pairs a conjugate upper component with a lower component. The second reverses their roles.
\\

\noindent
To see why only the two endpoint fields survive, let $m,n\in\mathbb Z$ label the upper and lower harmonics for $D_+$, respectively. In the single-valued Cartesian gauge, the angular average of their product is
\[
\frac1{2\pi}\int_0^{2\pi}
\exp[\ii(n+1-m)\vartheta]\,d\vartheta
=\begin{cases}1,&n=m-1,\\0,&n\ne m-1.\end{cases}
\]
At zero tangent momentum, regular upper components require $m\geq0$ and regular lower components require $n\leq-1$. Their only allowed pairing is $m=0$, $n=-1$. At fixed nonzero tangent momentum, the same angular selection applies, but a regular solution can also contain an induced component. By Eq.~\eqref{eq:component-mixing-core}, this component brings one extra power of $r_c$ at the rim.
\\

\noindent
For $m\geq1$, both sectors have the upper component as their regular zero-momentum solution. The lower component in sector $m-1$ is induced. For $m\leq-1$, both sectors have the lower component as their regular solution, and the upper component in sector $m$ is induced. Holding the exterior coefficients and tangent momenta fixed, we can read off the resulting powers of $r_c$ in the product at the rim,
\[
\begin{array}{ccl}
m\geq1 &\quad& (m+\alpha)+(m-1+\alpha)+1=2m+2\alpha,\\
m\leq-1 && (-m-1-\alpha)+(-m-\alpha)+1=-2m-2\alpha .
\end{array}
\]
Both powers are positive on the standard branch. For each fixed mode, the bounded rescaled core profiles preserve the suppression throughout the support of $d\rho$. With $t=r_\perp/r_c$, the measure $F_{34}\,dX^3dX^4=\alpha\rho_0'(t)\,dt\,d\vartheta$ contains no inverse power of $r_c$ to offset this suppression.
\\

\noindent
For the surviving pair, the exterior powers $r_\perp^{\alpha}$ and $r_\perp^{-\alpha}$ cancel. Inside the core, the identity $u_Au_B=1$ gives the same cancellation at zero momentum. At fixed finite momenta, each regular component differs from its zero-momentum profile by a relative correction of order $(p_\parallel r_c)^2$ for its own momentum, as follows from the bound on $P(r)$ and the matching at the rim. For $D_-$, conjugating the phase in the angular average yields the same selection. Integrating against $F_{34}$ therefore gives the separated operators in the bulk normalization,
\[
D_+=\ii\sqrt2\,(2\pi\alpha)A_0^\dagger B_0,\qquad
D_-=-\ii\sqrt2\,(2\pi\alpha)B_0^\dagger A_0 .
\]
The phases $+\ii$ and $-\ii$ multiply to one in the displacement two-point function. To finish the force calculation, we need the strength with which each of the two endpoint fields propagates along the surface. The radial powers of the upper and lower spinor components fix the orders of the Bessel functions in these propagators.

\subsubsection{Normalization of Both Endpoint Fields}
\label{app:normalization-of-both-endpoint-fields}

\noindent
To normalize the force in Sec.~\ref{sec:body-displacement-normalization}, we need the propagator of each endpoint field. For an insertion at one point, the propagator gives the amplitude at a second point. For the endpoint two-point function, the power of the separation along the surface fixes the scaling dimension. At the same time, the coefficient determines how to rescale the field to unit normalization. We compute it from a Green function, the integral kernel of the inverse of a differential operator. For a positive eigenvalue $\lambda$ of the scalar kinetic operator $P$, the relation $\lambda^{-1}=\int_0^\infty e^{-\tau\lambda}\,d\tau$ expresses that inverse in terms of the heat kernel, the kernel of $e^{-\tau P}$ at diffusion time $\tau>0$. For the fermion, one then applies a first-order differential operator, called the Weyl numerator, to the scalar kernel. We keep the two points separated along the surface, $w\ne0$, throughout this construction.
\\

\noindent
Each angular component of the scalar Green function has a characteristic radial power. To extract the surface correlation, we isolate one such component and remove the corresponding power of the bulk field at each end. Let $r,r'>0$ be its two normal radii, put $\mathscr L=|w|^2+r^2$, and remove the angular phase from this component. For the selected endpoint exponent $\nu=\alpha$ or $-\alpha$, the radial heat kernel, including the two flat tangent directions, is
\[
\mathscr K_\nu(\tau)=\frac{1}{(4\pi\tau)^2}
\exp\!\left[-\frac{\mathscr L+r'^2}{4\tau}\right]
I_\nu\!\left(\frac{rr'}{2\tau}\right),\qquad \tau>0 .
\]
For real order $\nu>-1/2$ and positive argument $y$, the ordinary and modified Bessel functions of the first kind are defined here by the convergent series
\[
\begin{pmatrix}J_\nu(y)\\I_\nu(y)\end{pmatrix}
=\sum_{h=0}^\infty
\frac{(y/2)^{2h+\nu}}{h!\,\Gamma(h+1+\nu)}
\begin{pmatrix}(-1)^h\\1\end{pmatrix}.
\]
All real powers of positive arguments use the real logarithm. The first term gives $I_\nu(y)\sim(y/2)^\nu/\Gamma(1+\nu)$ as $y\to0^+$, where $\sim$ means that the ratio tends to one. The order selects the radial behavior $r'^\nu$, including the negative exponent when the regular fermion core picks that component. The radial differential operator is $\partial_r^2+r^{-1}\partial_r-\nu^2/r^2$. Substitution of $y=rr'/(2\tau)$ into the modified Bessel equation $y^2 I_\nu''+y I_\nu'-(y^2+\nu^2)I_\nu=0$ verifies the radial heat equation, where primes denote derivatives in $y$.
\\

\noindent
The tangent heat kernel contributes the factor $1/(4\pi\tau)$. For radial momentum $p>0$, the radial modes are $J_\nu(pr)$; applying the radial operator to the series for $J_\nu(pr)$ yields $-p^2J_\nu(pr)$. Their heat-kernel integral~\cite{Olver:2010ouy} is
\[
\int_0^\infty p\,dp\,\exp(-\tau p^2)J_\nu(pr)J_\nu(pr')
=\frac{1}{2\tau}\exp\!\left[-\frac{r^2+r'^2}{4\tau}\right]
I_\nu\!\left(\frac{rr'}{2\tau}\right).
\]
For an explicit derivation, set $X=r^2/(4\tau)$ and $Y=r'^2/(4\tau)$. On the left, the term indexed by nonnegative integers $h,k$ contains the integral
\[
\int_0^\infty p^{1+2\nu+2h+2k}e^{-\tau p^2}\,dp
=\frac{\Gamma(1+\nu+h+k)}{2\tau^{1+\nu+h+k}},
\]
by the substitution $\tau p^2=v$. After removing the common factor $(XY)^{\nu/2}/(2\tau)$, the coefficient of $X^hY^k$ on the left is $(-1)^{h+k}$ times the left side of
\[
\frac{\Gamma(1+\nu+h+k)}
{h!\,k!\,\Gamma(1+\nu+h)\Gamma(1+\nu+k)}
=
\sum_{j=0}^{\min(h,k)}
\frac{1}{(h-j)!(k-j)!\,j!\,\Gamma(1+\nu+j)}.
\]
The series product $e^{-X-Y}I_\nu(2\sqrt{XY})$ gives the right side after extracting the same sign. To see the equality, multiply both sides by $h!\,\Gamma(1+\nu+k)$ and compare the coefficients of $z^k$ in $(1+z)^{h+k+\nu}=(1+z)^h(1+z)^{k+\nu}$ about $z=0$ for $|z|<1$. Here, the coefficient of degree $j$ in a power $(1+z)^c$ is $c(c-1)\cdots(c-j+1)/j!$ for integers $j\geq1$ and one for $j=0$. Replacing each series term by its absolute value gives the same comparison with $e^{X+Y}$ in place of $e^{-X-Y}$. This finite positive bound justifies the termwise integrations.
\\

\noindent
Dividing by $2\pi$ for the normalized angular harmonic gives the other factor $1/(4\pi\tau)$. Integrating in $\tau$ gives the inverse of the scalar kinetic operator. For fixed $w\ne0$, divide by $r'^\nu$ and take $r'\to0^+$ at fixed $r>0$. The leading Bessel term gives
\[
\frac{(r/4)^\nu}{16\pi^2\Gamma(1+\nu)}
\int_0^\infty \tau^{-2-\nu}
\exp\!\left(-\frac{\mathscr L}{4\tau}\right)d\tau
=\frac{r^\nu}{4\pi^2\mathscr L^{1+\nu}} .
\]
To see the cancellation of $\Gamma(1+\nu)$, set $v=\mathscr L/(4\tau)$. The integration limits reverse, and $d\tau=-\mathscr L\,dv/(4v^2)$. Thus, for $\nu>-1$,
\[
\int_0^\infty\tau^{-2-\nu}
\exp\!\left(-\frac{\mathscr L}{4\tau}\right)d\tau
=\left(\frac4{\mathscr L}\right)^{1+\nu}
\int_0^\infty v^\nu\exp(-v)\,dv
=\left(\frac4{\mathscr L}\right)^{1+\nu}\Gamma(1+\nu).
\]
Both endpoint orders obey this inequality. Removing the remaining factor $r^\nu$ and taking $r\to0^+$ leaves $|w|^{-2(1+\nu)}/(4\pi^2)$.
\\

\noindent
The same normalization follows if both radii approach zero together after the core has shrunk. For nonzero twist, one of the unscaled components diverges at the origin, so it is important to keep the powers outside the integral. Set $a=|w|^2+r^2+r'^2$, $y=rr'/a$ and change variables to $q=a/(4\tau)$. The scalar part becomes
\begin{equation}
\frac{1}{(rr')^\nu}\int_0^\infty \mathscr K_\nu(\tau)\,d\tau
=\frac{1}{4\pi^2a^{1+\nu}}
\int_0^\infty \exp(-q)y^{-\nu}I_\nu(2yq)\,dq .
\label{eq:simultaneous-radial-limit}
\end{equation}
For each $\nu\in\{\alpha,-\alpha\}$, we have $\nu>-1/2$. The Bessel integral representation writes $y^{-\nu}I_\nu(2yq)$ as $q^\nu/\Gamma(1+\nu)$ times the average of $\exp(2yqu)$ over $-1<u<1$ with weight proportional to $(1-u^2)^{\nu-1/2}$~\cite{Olver:2010ouy}. More explicitly, for $y,q>0$,
\[
y^{-\nu}I_\nu(2yq)=
\frac{q^\nu}{\Gamma(1+\nu)}
\frac{\displaystyle\int_{-1}^{1} e^{2yqu}(1-u^2)^{\nu-1/2}\,du}
{\displaystyle\int_{-1}^{1}(1-u^2)^{\nu-1/2}\,du}.
\]
The denominator is finite since $\nu-1/2>-1$. One can recover the defining series by expanding the exponential. Odd powers integrate to zero. For an integer $h\geq1$, integration of the derivative of $u^{2h-1}(1-u^2)^{\nu+1/2}$ shows that the weighted moment of order $2h$ is $(2h-1)/(2h+2\nu)$ times the moment of order $2h-2$. Starting with the normalized moment of order zero equal to one gives the coefficients above. At fixed $w\ne0$, $y\to0^+$ as $r,r'\to0^+$. Once $y<1/4$, the integrand is bounded by $q^\nu\exp(-q/2)/\Gamma(1+\nu)$. This bound is integrable, so the dominated convergence theorem lets us take the limit inside the integral. The limiting integrand $e^{-q}q^\nu/\Gamma(1+\nu)$ integrates to one, independently of how quickly either radius tends to zero.
\\

\noindent
The size of the correction at small radii follows from the same integral. For $w\ne0$ and positive radii, $0<2y<1$ because $a-2rr'=|w|^2+(r-r')^2>0$. Expanding $I_\nu$ in Eq.~\eqref{eq:simultaneous-radial-limit} and integrating the nonnegative terms separately gives
\[
\begin{aligned}
\int_0^\infty e^{-q} y^{-\nu}I_\nu(2yq)\,dq
&=\sum_{h=0}^{\infty}
\frac{\Gamma(1+\nu+2h)}{h!\,\Gamma(1+\nu+h)}\,y^{2h}\\
&=1+(2+\nu)y^2+O(y^4)\qquad (y\to0^+).
\end{aligned}
\]
The ratio of successive terms tends to $4y^2$ as the integer $h\to\infty$, so the series converges in this range. Set $\delta=(r^2+r'^2)/|w|^2$. Since $y\leq\delta/2$ and $a=|w|^2(1+\delta)$, the rescaled scalar kernel is
\[
\frac{1}{(rr')^\nu}\int_0^\infty\mathscr K_\nu(\tau)\,d\tau
=\frac{1-(1+\nu)\delta+O(\delta^2)}{4\pi^2|w|^{2+2\nu}}
\qquad(\delta\to0^+).
\]
The first correction thus comes entirely from the separation in the Gaussian factor. Here, $r,r'$ locate the two probes after the core has shrunk. The estimate concerns their distance from the surface and imposes no convergence rate on the core radius $r_c$.
\\

\noindent
The sign of the numerator is fixed by the operator that we invert. Outside the core, one works on the angular cut with the gauge potential removed. The scalar operator there is $-\sum_{\mu=1}^4\partial_\mu^2$, with the radial behavior selected above. The identity
\[
(\bar\sigma^\mu\partial_\mu)(-\sigma^\nu\partial_\nu)
=-\tfrac12(\bar\sigma^\mu\sigma^\nu+
\bar\sigma^\nu\sigma^\mu)\partial_\mu\partial_\nu
=-\mathbf1_2\sum_{\mu=1}^4\partial_\mu^2
\]
uses commuting derivatives and the chiral matrix relation. The minus sign is therefore necessary to recover the Weyl equation's delta source. The normal derivatives multiply off-diagonal matrices, leaving only tangent derivatives in each diagonal entry. For tangent separations bounded away from zero, the radial limit also commutes with these derivatives. In the representation of Eq.~\eqref{eq:simultaneous-radial-limit}, differentiating the power of $a$ gives a bounded prefactor on a compact set of such separations, and differentiating $\exp(2yqu)$ inserts at most one extra power of $q$. The resulting bound is a constant times $(1+q)q^\nu\exp(-q/2)$, which is still integrable over $0<q<\infty$.
\\

\noindent
The tangent part of the Weyl numerator differentiates the resulting power of $|w|$, producing $2(1+\nu)\bar w$ or $2(1+\nu)w$ over $4\pi^2|w|^{4+2\nu}$ for the upper or lower component. Thus, the fermion coefficient is $N_\nu=(1+\nu)/(2\pi^2)$, with opposite tangent phases on the two legs as in Eq.~\eqref{eq:mixed-column-normalization-main}. For example, the upper diagonal entry follows from
\[
-(\partial_{x^1}-\ii\partial_{x^2})
\frac{|w|^{-2-2\nu}}{4\pi^2}
=N_\nu\frac{\bar w}{|w|^{4+2\nu}} .
\]
The corresponding lower entry follows by changing the sign of $\ii\partial_{x^2}$, which interchanges $w$ and $\bar w$. The radial powers have already been divided out. In contracting $A_0^\dagger B_0$ with $B_0^\dagger A_0$, the fermionic minus sign in the reversed $A_0$ contraction cancels the sign from its odd propagator at $-w$. The factors $\bar w$ and $w$ multiply to $|w|^2$, and the two dimensions add to three. Hence,
\[
|w|^6\langle D_+(w)D_-(0)\rangle_{\rm Weyl}
=2(2\pi\alpha)^2 N_\alpha N_{-\alpha}
=\frac{2\alpha^2(1-\alpha^2)}{\pi^2}.
\]
We can now read off the origin of both factors in $C$. Each force insertion supplies one power of the flux, giving $\alpha^2$ in the two-point function. The two fermion propagators supply $(1+\alpha)(1-\alpha)=1-\alpha^2$. For negative $\alpha$, the reflected standard branch exchanges the two angular powers. The coefficient $C$ remains even in $\alpha$ and is positive for $0<|\alpha|<1/2$. With the Cartesian convention $\langle D_i(w)D_j(0)\rangle=C_D\delta_{ij}/|w|^6$, $i,j\in\{1,2\}$, one has $C_D=C$ for this one-Weyl theory and $C_D=2C$ for the axial Dirac pair defined below. The zero at $\alpha=0$ is consistent with the trivial defect having no displacement.

\subsubsection{Displacement from Stress Flux through Small Circles}

\noindent
A second way to measure the force uses momentum conservation. Enclose the tube with a small circle in the normal plane. The integral of the stress across this circle measures the outward flow of transverse momentum. In the twisted Cartesian frame, the symmetric Weyl stress tensor evaluated on solutions of the field equations is
\[
T_{\mu\nu}=\frac14\widetilde\psi
\bigl(\bar\sigma^\mu\overleftrightarrow{\partial_\nu}
+\bar\sigma^\nu\overleftrightarrow{\partial_\mu}\bigr)\psi,
\quad f\overleftrightarrow{\partial_\mu}g
=f\partial_\mu g-(\partial_\mu f)g .
\]
The spacetime indices $\mu,\nu$ range from $1$ to $4$, and repeated spacetime indices in contractions are summed over this range. Let $n^\mu=(0,0,\cos\vartheta,\sin\vartheta)$ be the outward unit normal to the circle and set $T_{r\pm}=n^\mu(T_{\mu3}\pm\ii T_{\mu4})/\sqrt2$. At separated insertions, only the angular average of each component contributes to the flux. For $T_{r+}$, the contributing endpoint product is $(\bar z_\perp^\alpha A_0^\dagger)(\bar z_\perp^{-\alpha}B_0)$. The radial derivative acting in both directions supplies $-2\alpha/r_\perp$, multiplied by $(\bar\sigma^3+\ii\bar\sigma^4)_{12}/\sqrt2=\ii\sqrt2$. The circular derivative $\sqrt2\partial_{\bar z_\perp}$ supplies $-2\sqrt2\alpha/\bar z_\perp$, multiplied by $(n^\mu\bar\sigma^\mu)_{12}=\ii\exp(-\ii\vartheta)$. Both terms therefore contribute equally. The conjugate product in $T_{r-}$ interchanges the powers and reverses the sign. A surface operator of dimension $\Delta$ appearing in the stress tensor of dimension four carries a power $r_\perp^{\Delta-4}$. With the circle measure, the power becomes $r_\perp^{\Delta-3}$. Every other pair with unit circular charge has $\Delta>3$, so its integrated contribution vanishes as the circle shrinks.
\\

\noindent
With the stress convention above, translating the core in $W=\ln Z$ inserts minus the outward flux. Indeed, an infinitesimal coordinate change of compact support in the smooth planar background gives $\partial_\mu T_{\mu I}=-\ii F_{I\mu}J^\mu$ for $I=3,4$ at separated insertions, whereas translating the core inserts $+\ii F_{I\mu}J^\mu$. After the core radius has been taken to zero, the two angular integrals are
\[
\begin{aligned}
-\lim_{r_\perp\to0^+}\int_0^{2\pi} r_\perp\,d\vartheta\,T_{r+}
&=2\pi\ii\sqrt2\,\alpha A_0^\dagger B_0,\\
-\lim_{r_\perp\to0^+}\int_0^{2\pi} r_\perp\,d\vartheta\,T_{r-}
&=-2\pi\ii\sqrt2\,\alpha B_0^\dagger A_0 .
\end{aligned}
\]
The bulk endpoint fields are related to the unit-normalized fields in Eq.~\eqref{eq:propagators-main} by $A_0=\sqrt{N_\alpha}\,A$ and $B_0=\sqrt{N_{-\alpha}}\,B$. Thus, the modulus squared of the coefficient of either unit-normalized bilinear is $2(2\pi\alpha)^2N_\alpha N_{-\alpha}=C$.

\subsection{Smooth Flux Tube and Anomaly Polynomial}
\label{sec:flux-descent}

\noindent
After measuring the local force, we can ask how much of the bulk system's anomalous phase is due to the tube itself. To isolate it, we subtract the anomaly at zero flux from the anomaly with the tube present, keeping the bulk background fixed. This relative anomaly excludes the contribution the bulk would have even without the surface.
\\

\noindent
The normal disk and its boundary circle give two ways to compute this difference. On the disk that cuts across the tube, we integrate the bulk index density, a polynomial in gauge and gravitational curvatures. On the boundary circle, we expand the field in angular waves and add the phases of the resulting three-dimensional fermions. The parts of these phases that change sign under orientation reversal express the three-dimensional parity anomaly. The disk calculation comes first because it fixes how the background field moves as the surface bends. We use that same transport rule in the circle calculation.
\\

\noindent
Attach a small disk perpendicular to the surface at each point of $\Sigma$. A single disk is called a fiber. The collection of disks is the normal disk bundle, and their centers trace out the original surface, called the zero section. In units of $2\pi$, we write the flavor curvature as $x_F+\alpha U$. Here, $x_F=F_{\mathrm{reg}}/(2\pi)$ is the smooth background held fixed while the surface moves. The second term follows the disks. To give each disk the same flux $\alpha$, we use a two-form $U$ with integral one over every oriented disk. It vanishes near the rim and is closed, meaning $dU=0$. Such a form is called a Thom form.
\\

\noindent
Let $\pi$ project that bundle onto $\Sigma$, let $\pi_*$ denote integration over its two-dimensional fibers, and let $\iota$ insert a surface point at the center of its disk. The pullback $\iota^*$ sets the normal coordinates and their differentials to zero. The pushforward $\pi_*$ keeps the coefficient of the oriented disk area element, integrates it over the disk, and leaves a form on the base of degree lower by two. We write products of forms using the antisymmetric exterior product $\wedge$, often omitting this symbol. The identities
\begin{equation}
\pi_*U=1,\qquad
\iota^*U=\mathsf n,\qquad
\pi_*U^j=\mathsf n^{\,j-1}\quad(j=1,2,\ldots),\qquad
\mathsf n=e(N\Sigma)
\label{eq:thom-identities-main}
\end{equation}
follow from the Thom self-intersection relation $U^2=\pi^*\mathsf n\,U$ and its zero-section restriction~\cite{Bott:1982xhp}. Here, the identity for $U^2$ is an equality of cohomology classes. Two closed forms give the same class if their difference is exact, that is, equal to $dV$ for a form $V$ called a primitive. We also require the primitive to have compact support along the fibers. Stokes' theorem then gives no term at the disk rim.
\\

\noindent
We reserve $\mathsf n=e(N\Sigma)$ for the normal Euler class, represented by $F_N/(2\pi)$. In a tubular neighborhood, the Thom form represents the Poincar\'e dual of the zero section. In concrete terms, the pullback $\pi^*$ extends a surface form $\zeta$ constantly along each fiber, and
\[
\pi_*(U\wedge\pi^*\zeta)=\left(\int_D U\right)\zeta=\zeta,
\]
where $D$ is the disk at the point in question. This identity makes integration against $U$ equivalent to restriction to the zero section in cohomology. Powers of forms such as $\mathsf n^2$ are understood on the auxiliary extensions used for descent, before restricting to two physical dimensions. We suppress this pullback on forms such as $x_F$ and $\mathsf n$ when forming products with $U$.
\\

\noindent
On the plane, we could use the same two normal axes in every disk. On a curved surface, the angular coordinate in each disk depends on the local choice of axes. The field strength must be independent of this choice. Use the normal connection $\Omega_N$ of Eq.~\eqref{eq:descent-convention} with $d\Omega_N=2\pi\mathsf n$, and choose the angular coordinate so that $d\vartheta-\Omega_N$ is invariant under simultaneous shifts $\vartheta\mapsto\vartheta+\lambda$ and $\Omega_N\mapsto\Omega_N+d\lambda$. Let $r_\perp$ measure proper distance along a normal geodesic. Use the same profile $\rho(r_\perp)$ as on the plane, now as a function of proper distance. We take $r_c$ small enough that the normal disks give nonsingular tubular coordinates for every nearby graph. With $A_{\rm reg}$ the regular flavor connection, the local smooth representative is
\begin{align}
A_{\rm tube}
&=A_{\rm reg}+\alpha\bigl[\Omega_N
+\rho(d\vartheta-\Omega_N)\bigr],\nonumber\\
\frac{dA_{\rm tube}}{2\pi}
&=x_F+\alpha\left[
\frac{d\rho\wedge(d\vartheta-\Omega_N)}{2\pi}
+(1-\rho)\mathsf n\right]
=x_F+\alpha U.
\label{eq:explicit-tube-main}
\end{align}
The term proportional to $\Omega_N$ can be derived from the geometry of the normal disks. Write the displacement from a disk center as $r_\perp(\cos\vartheta\,m_1+\sin\vartheta\,m_2)$ in its orthonormal frame $(m_1,m_2)$. A frame rotation sends $m_1+\ii m_2$ to $\exp(\ii\lambda)(m_1+\ii m_2)$. Keeping the displacement fixed then sends $\vartheta$ to $\vartheta+\lambda$. Since $\Omega_N=m_1\cdot dm_2$ gains $d\lambda$, the naive expression $\alpha\rho\,d\vartheta$ alone would gain $\alpha\rho\,d\lambda$. Its curvature would change by $\alpha\,d\rho\wedge d\lambda$ inside the tube. Adding $\alpha(1-\rho)\Omega_N$ makes the total change $\alpha\,d\lambda$ throughout the tube and removes this frame dependence of the curvature. This construction fixes the lift of the rotation to the flavor source for the chosen exterior connection.
\\

\noindent
At the rim, $\rho=1$ leaves $A_{\rm reg}+\alpha d\vartheta$. Removing the angular potential gives the prescribed monodromy. At the center, $\rho=0$ leaves $A_{\rm reg}+\alpha\Omega_N$. Thus, even when we switch off the regular field by setting $x_F=0$, bending the surface can induce a nonzero flavor curvature $\alpha\mathsf n$ at the center. The circle calculation must retain this curvature to describe the same tube.
\\

\noindent
For a closed oriented $\Sigma$, suppose that both the regular flavor connection and the smooth core connection are connections on ordinary unit-charge $\mathrm{U}(1)$ line bundles. The integral of each normalized curvature over $\Sigma$ is an integer. Subtracting the regular flux from the core flux then gives the necessary condition
\[
\int_\Sigma(x_F+\alpha\mathsf n)-\int_\Sigma x_F
=\alpha\int_\Sigma e(N\Sigma)
=\alpha\,(\Sigma\cdot\Sigma)\in\mathbb Z ,
\]
where $\Sigma\cdot\Sigma$ is the oriented self-intersection number, equivalently the Euler number of the normal bundle; thus, a nonzero self-intersection restricts the holonomy of a globally defined abelian surface operator~\cite{Gukov:2006jk}. The planar defect and the equatorial sphere used here have trivial normal bundles, so this condition leaves the twist continuous on the stated branch.
\\

\noindent
The explicit tube in Eq.~\eqref{eq:explicit-tube-main} also permits direct evaluation of every fiber integral. Define $\eta_N=(d\vartheta-\Omega_N)/(2\pi)$, so $d\eta_N=-\mathsf n$ and $\int_{S^1}\eta_N=1$ along a positively oriented normal circle. The curvature calculation gives
\begin{equation}
U=d\rho\wedge\eta_N+(1-\rho)\mathsf n,
\qquad dU=0,
\qquad \iota^*U=\mathsf n.
\label{eq:thom-profile-app}
\end{equation}
Only the term containing one radial differential contributes to integration over a two-dimensional fiber. Since $(d\rho\wedge\eta_N)^2=0$, the binomial expansion gives, for every integer $j\geq1$,
\begin{align}
U^j
&=(1-\rho)^j\mathsf n^j
+j(1-\rho)^{j-1}d\rho\wedge\eta_N\,\mathsf n^{j-1},\nonumber\\
\pi_*U^j
&=\left[j\int_0^1(1-\rho)^{j-1}d\rho\right]\mathsf n^{j-1}
=\mathsf n^{j-1}.
\label{eq:thom-profile-powers-app}
\end{align}
Since $d\eta_N=-\mathsf n$ away from the axis, the derivative of $d\rho\wedge\eta_N$ is $d\rho\wedge\mathsf n$, which cancels the derivative of $(1-\rho)\mathsf n$. At the axis, the first term vanishes identically, so no distribution is needed. In the fiber integral, the sign is fixed by the positive orientation $dr_\perp\wedge d\vartheta$ and the increase of $\rho$ from zero to one. The radial integral depends only on the endpoint values of $\rho$, so each result is independent of $r_c$. Keeping the profile smooth throughout gives meaning to the powers $U^2$ and $U^3$ without multiplying delta functions.
\\

\noindent
For the physical four-dimensional gauge variation, the relevant power is $j=2$. At a fixed base point, the disk area term in $U$ wedges with itself to zero. The horizontal term $(1-\rho)\mathsf n$ also squares to zero on a two-dimensional base. Only their cross term remains. Since two-forms commute under the wedge product, the two possible orders give equal contributions. Thus, on the physical tube,
\[
U\wedge U=2(1-\rho)\,d\rho\wedge\eta_N\wedge\mathsf n,
\qquad 2\int_0^1(1-\rho)\,d\rho=1 .
\]
A planar tube has $\mathsf n=0$, so it can have nonzero flux and still have $U\wedge U=0$. Bending the surface in two normal directions can make $\mathsf n$ locally nonzero, even if its integral over the entire surface vanishes. This is the part of the curvature sampled by a position-dependent rotation.
\\

\noindent
Two radial profiles $\rho$ and $\widetilde\rho$ with the stated core and exterior values give Thom representatives related by
\[
U_{\widetilde\rho}-U_\rho
=d\!\left[\frac{(\widetilde\rho-\rho)
(d\vartheta-\Omega_N)}{2\pi}\right].
\]
The primitive inside brackets is smooth and compactly supported in each normal fiber because $\widetilde\rho-\rho$ vanishes near the axis and outside the tube. Smoothness at the axis also holds for profiles that merely satisfy $\rho(0)=0$ and are smooth in $r_\perp^2$. Their difference is $O(r_\perp^2)$, and the one-form $r_\perp^2d\vartheta$ is smooth in Cartesian normal coordinates. Thus, radial-profile changes preserve the exterior connection and the relative anomaly class without a contribution from the boundary of the normal fiber.

\subsubsection{Anomaly Integration over Normal Disks}
\label{sec:flux-classes}

\noindent
The dimensions of the two spaces dictate the form of the calculation. In four dimensions, the anomaly polynomial is a six-form. Integrating over two transverse directions leaves a four-form, the degree needed for the anomaly of a two-dimensional surface. For the unit charge and chirality in Eq.~\eqref{eq:weyl-action-main}, the six-form comes from the spinor index density~\cite{Alvarez-Gaume:1983ihn}. On a closed even-dimensional spin manifold, the Dirac index counts the number of zero modes of one chirality minus that of the other. Its density is a local curvature formula whose integral gives this difference. In each case, descent removes the two extra degrees of freedom. Taking a local primitive lowers the degree by one. Its symmetry variation is a derivative, and the form inside that derivative gives the variation in the physical dimension.
\\

\noindent
Write $[\cdot]_6$ for projection onto differential-form degree six, and let $\widehat A(TM)=1-p_1(TM)/24+\cdots$ denote the characteristic form entering the spinor index. Here, $p_1(TM)$ is the first Pontryagin characteristic form of the ambient tangent bundle, and the omitted terms have degree at least eight. For a two-plane with normalized curvature $H$, the factor in $\widehat A$ is
\[
\frac{H/2}{\sinh(H/2)}=1-\frac{H^2}{24}+O(H^4),
\qquad \sinh v=\frac{e^v-e^{-v}}2.
\]
The quotient is a formal series obtained by canceling $H/2$ and inverting the remaining series with constant term one. For a direct sum of planes, we multiply the factors. Through degree four, only the sum of the individual corrections contributes, each with value $-H^2/24$. Since $x_F$ has degree two and $p_1$ has degree four, there are two ways to reach degree six. We can take three flavor factors from the exponential, or multiply one flavor factor by the curvature correction. The factorial in the cubic term gives the denominator six. Thus, the degree-six term is
\begin{equation}
I_6(x_F)=[\widehat A(TM)\exp(x_F)]_6
=\frac{x_F^3}{6}-\frac{x_F}{24}p_1(TM).
\label{eq:weyl-index-density-main}
\end{equation}
Products of characteristic forms mean wedge products. The opposite chirality changes the overall sign. The reference theory has zero defect flux but the same ambient metric, regular flavor connection, regulator, and inflow prescription. At fixed ambient sources, its generating functional is independent of the embedding, so subtracting it removes the common bulk contribution without changing shape derivatives.
\\

\noindent
To fix the gravitational contribution, we normalize the first Pontryagin form as
\begin{equation}
p_1(E)=-\frac{1}{8\pi^2}\operatorname{Tr}
(\mathcal R_E\wedge\mathcal R_E),
\end{equation}
where $\mathcal R_E$ is the curvature matrix of a real oriented bundle $E$, and the trace is taken in its real vector representation, summing the diagonal entries from $1$ to the rank of $E$, the number of independent frame vectors. For an oriented two-plane bundle, $p_1(E)=e(E)^2$. In an oriented orthonormal frame, the curvature matrix of the plane has off-diagonal entries $F_E,-F_E$ and vanishing diagonal entries. The trace of its square is $-2F_E\wedge F_E$. With $e(E)=F_E/(2\pi)$, the result follows. Let $N=N\Sigma$ and identify the zero section with the embedding $\iota:\Sigma\hookrightarrow M$. The splitting $TM|_\Sigma=T\Sigma\oplus N$ gives
\begin{equation}
\iota^*p_1(TM)=p_1(T\Sigma)+p_1(N)
=p_1(T\Sigma)+\mathsf n^2
\end{equation}
as an equality of characteristic classes.
\\

\noindent
To compare representatives, write $\Omega_0$ for the direct sum of the induced tangent and normal connections, $\Omega_1$ for the restricted ambient connection, and $K=\Omega_1-\Omega_0$ for their endomorphism-valued one-form difference. On the extension used for descent, let $\Omega_u=\Omega_0+uK$ and $\mathcal R_u=d\Omega_u+\Omega_u\wedge\Omega_u$ for $0\leq u\leq1$. Differentiating the curvature gives $\partial_u\mathcal R_u=D_uK$, where $D_u$ differentiates both the form and its frame indices. Explicitly,
\[
D_uK=dK+\Omega_u\wedge K+K\wedge\Omega_u,\qquad
D_u\mathcal R_u=d\mathcal R_u+\Omega_u\wedge\mathcal R_u
-\mathcal R_u\wedge\Omega_u=0 .
\]
The last equation, the Bianchi identity, follows by inserting $\mathcal R_u$ and using $d^2=0$. Inside a trace, the connection terms cancel by cyclicity, so
\[
\partial_u\operatorname{Tr}(\mathcal R_u\wedge\mathcal R_u)
=2\operatorname{Tr}(D_uK\wedge\mathcal R_u)
=2d\operatorname{Tr}(K\wedge\mathcal R_u).
\]
Integrating over $u$ gives the transgression form $\mathcal T_3$, the primitive of the change in the Pontryagin form,
\[
p_1(\Omega_1)-p_1(\Omega_0)=d\mathcal T_3,\qquad
\mathcal T_3=-\frac1{4\pi^2}\int_0^1
\operatorname{Tr}(K\wedge\mathcal R_u)\,du .
\]
In particular, the mixed gravitational term in the relative polynomial changes by $-\alpha\,d\mathcal T_3/24$ on passing from the split to the ambient representative. The corresponding primitive shifts by $-\alpha\mathcal T_3/24$. This accounts for the choice of representative before the coefficients $b_T,b_N$ are read from the two curvature squares.
\\

\noindent
We now work with the split representative and extend its curvatures from the surface by pullback. This choice is convenient because, up to exact terms, it avoids any dependence on the radial coordinate. In the relative density, the terms without $U$ cancel and the others are
\begin{equation}
I_6(x_F+\alpha U)-I_6(x_F)
=\frac{\alpha}{2}x_F^2U+\frac{\alpha^2}{2}x_FU^2
+\frac{\alpha^3}{6}U^3-\frac{\alpha}{24}U p_1(TM).
\end{equation}
The mixed flavor coefficient is $\alpha^2/2$ because there are three ways to choose the single regular curvature in the cubic polynomial. Integration over the disk replaces each $U^j$ by $\mathsf n^{j-1}$. Summing the three terms from the flavor cube gives a useful expression for the integrated difference,
\begin{equation}
I_4^{\rm rel}=\frac{(x_F+\alpha\mathsf n)^3-x_F^3}{6\mathsf n}
-\frac{\alpha}{24}\left[p_1(T\Sigma)+\mathsf n^2\right].
\label{eq:flux-thom}
\end{equation}
The fraction is shorthand for a polynomial. Every term in the difference of cubes contains a factor of $\mathsf n$. Cancel that factor before evaluating the result on a background with $\mathsf n=0$.
\\

\noindent
An alternative expression tracks the flavor source throughout the interpolation from the reference to the core. As the twist $t$ moves from $0$ to $\alpha$ along the real axis, differentiation with respect to $t$ inserts one Thom form. Applying Eq.~\eqref{eq:thom-profile-powers-app} gives
\[
\pi_*\frac{d}{dt} I_6(x_F+tU)
=\frac12(x_F+t\mathsf n)^2-\frac{\iota^*p_1(TM)}{24}.
\]
The square involves the flavor curvature at the core of the tube with twist $t$. Integrating this expression from zero to $\alpha$ gives the expanded form of Eq.~\eqref{eq:flux-thom},
\begin{align}
I_4^{\mathrm{rel}}
&=\pi_*\big[I_6(x_F+\alpha U)-I_6(x_F)\big]\nonumber\\
&=\frac{\alpha}{2}x_F^2+\frac{\alpha^2}{2}x_F\mathsf n
+\left(\frac{\alpha^3}{6}-\frac{\alpha}{24}\right)\mathsf n^2
-\frac{\alpha}{24}p_1(T\Sigma).
\label{eq:poly}
\end{align}
A four-form would vanish on the two-dimensional surface itself. We therefore evaluate these characteristic forms on the extensions used in anomaly descent. At $x_F=0$, Eq.~\eqref{eq:poly} identifies
\begin{equation}
\kappa=\alpha,\qquad
b_T=-\frac{\alpha}{24},\qquad
b_N=\frac{\alpha^3}{6}-\frac{\alpha}{24},\qquad
b_N-b_T=\frac{\alpha^3}{6}.
\label{eq:weyl-geometric-data-main}
\end{equation}
Why can $\kappa$ vary continuously? We compare the same four-dimensional system at two values of the flux. Here, $\kappa$ measures the change in the anomaly upon inserting the tube. In this setting, $\kappa$ can vary continuously with the flux without requiring an isolated two-dimensional theory with chiral central charge $\alpha$. The local calculation applies to every real twist on the stated branch, including irrational values. To define a defect on general backgrounds, one must also specify which background bundles are allowed and how the bulk supplies the boundary variation~\cite{Copetti:2026ncv}. The local polynomial alone leaves the existence and uniqueness of this global construction open.
\\

\noindent
The same argument extends to profiles beyond the radial family in Eq.~\eqref{eq:explicit-tube-main}. Fiber integration commutes with the exterior derivative here because the fibers have even dimension and the interpolating forms vanish at the fiber boundary. Let $U_t=U_0+t\,dV$ for $0\leq t\leq1$, where $V$ is a compactly supported one-form in the normal fibers, and every $U_t$ represents the same Thom class. With $x_t=x_F+\alpha U_t$, closedness of $x_t$ and $p_1(TM)$ gives
\begin{equation}
\frac{d}{dt}I_6(x_t)
=d\!\left[\alpha V\left(\frac{x_t^2}{2}
-\frac{p_1(TM)}{24}\right)\right].
\label{eq:flux-profile-transgression}
\end{equation}
Integrating over $t$ and then over the fibers changes $I_4^{\rm rel}$ by an exact form. The relative anomaly class is unchanged. The local formula for it can change by a total derivative. The form inside that derivative, obtained by integrating the expression in brackets, is called a transgression form. This argument presupposes a fixed lift of normal rotations, fixed inflow and no additional surface fields.

\subsubsection{Cancellation of Linear Flux Terms}

\noindent
The gravitational anomaly is linear in the flux. A tilt also rotates the normal frame, so the gravitational coefficient alone cannot tell us whether a linear term survives in the phase. In this example, the tilt response starts at third order. The cancellation follows from the common origin of the two terms linear in $\alpha$ in Eq.~\eqref{eq:poly}. Both come from the ambient curvature term $-\alpha\,\iota^*p_1(TM)/24$, whose tangent and normal parts have the same coefficient. Subtracting $b_T$ from $b_N$ removes both linear terms and leaves the cubic contribution from the flavor field. If the projected tilt variation is exhausted by the two frames, the geometric relation $a_-=12(b_N-b_T)/\pi=48\mathcal P$ predicts
\begin{equation}
a_-=\frac{2\alpha^3}{\pi},\qquad
\mathcal P=\frac{\alpha^3}{24\pi}
\label{eq:weyl-anomaly-main}
\end{equation}
in the normal-reflection-even channel. Two issues remain. First, the frame calculation gives the full $a_-$ only if no other change of the sources contributes in this projection. We settle this issue below by tilting a smooth tube on a sphere. Second, the fourth shape derivative samples coincident and distinct points. Sec.~\ref{sec:fourpoint-main} computes $M_-$ from distinct points, and Appendix~\ref{sec:all-collisions-main} determines what happens to the coincident contributions in this measurement.
\\

\noindent
For the example $\alpha=1/4$ considered in the mode calculation, $b_T=-1/96$ and $b_N=-1/128$. Both coefficients are negative, yet $b_N-b_T=1/384>0$. The projected frame contribution is therefore $1/(32\pi)$. For the smooth coupling, the direct calculation on the sphere below establishes that this contribution gives the full $a_-$. More generally, for $0<|\alpha|<1/2$, reducing the twist by a factor of two gives
\[
\frac{a_-(\alpha/2)}{a_-(\alpha)}=\frac18,\qquad
\frac{C(\alpha/2)}{C(\alpha)}
=\frac14\,\frac{1-\alpha^2/4}{1-\alpha^2}.
\]
At $\alpha=1/4$, the second ratio equals $21/80$. It tends to $1/4$ as $\alpha$ tends to zero through nonzero real values. The correction to this weak-flux value comes from the flux dependence of the endpoint normalizations $N_\alpha$ and $N_{-\alpha}$.
\\

\noindent
Two backgrounds that agree for a flat defect can give different curvatures after a bend. The distinction is already visible if we compare the center and the rim of the disk. Let $x_{\mathrm{mid}}=x_F+\alpha\mathsf n/2$ be the arithmetic mean of the regular flavor curvature $x_F$ and the core flavor curvature $x_F+\alpha\mathsf n$, in units of $2\pi$. To track both sources, restrict the relative polynomial to $x_F=\nu\mathsf n$, where $\nu$ is a real parameter for this local background-field calculation, and the zero-flux reference uses the same $x_F$. Define $B(\nu)$ as the coefficient of $\mathsf n^2$ on this restriction minus the coefficient of $p_1(T\Sigma)$. The ambient Pontryagin term contributes equally to these two coefficients, so integrating the flavor square gives
\[
B(\nu)=\frac12\int_0^\alpha (\nu+t)^2\,dt
=\frac{(\nu+\alpha)^3-\nu^3}{6}
=\frac{\alpha}{2}\left(\nu+\frac{\alpha}{2}\right)^2
+\frac{\alpha^3}{24}.
\]
On the plane, the normal curvature vanishes, so the flavor curvatures at the rim and center agree. When we bend the plane, we must specify which source stays fixed. The bend studied here holds $x_F=0$, so $x_{\mathrm{mid}}=\alpha\mathsf n/2$. The last expression then gives $B(0)=\alpha^3/8+\alpha^3/24=\alpha^3/6$, fixing both the sign and the normalization of Eq.~\eqref{eq:weyl-anomaly-main}. Holding $x_{\mathrm{mid}}=0$ during a bend selects $\nu=-\alpha/2$ and gives $B(-\alpha/2)=\alpha^3/24$ for that restriction of the polynomial. The displacement calculation in Sec.~\ref{sec:fourpoint-main} uses the first choice. Computing a shape response for a different choice would also require its curved-source vertices.

\subsubsection{Gauge Variation of Bent Tubes}

\noindent
We can see all three factors of flux directly in four dimensions. One comes from the change of gauge needed to rotate the normal axes. The other two come from the square of the field strength. Work locally in flat ambient space with zero regular flavor field, so the mixed gravitational term in Eq.~\eqref{eq:weyl-index-density-main} vanishes in a Cartesian ambient frame. Under a normal-frame change by $\lambda_N$, the simultaneous shifts of $\vartheta$ and $\Omega_N$ in Eq.~\eqref{eq:explicit-tube-main} leave $d\vartheta-\Omega_N$ invariant. They change $A_{\rm tube}$ by $\alpha\,d\lambda_N$. The rotating frame therefore acts on the specified tube by a flavor gauge transformation with parameter $\lambda_F=\alpha\lambda_N$.
\\

\noindent
The local chiral trace fixes the sign of the flavor term. Define $\mathcal D_4=\gamma^\mu(\partial_\mu+\ii A_\mu)$ on the two chiral blocks together and use the completely antisymmetric symbol $\epsilon^{\mu\nu\rho\sigma}$ with $\epsilon^{1234}=1$. In the local trace, each of $\mu,\nu,\rho,\sigma$ is a spacetime index from $1$ to $4$. We sum over each repeated index in a contraction. The Grassmann measure for $\psi\mapsto\exp(-\ii\lambda_F)\psi$ and $\widetilde\psi\mapsto\widetilde\psi\exp(\ii\lambda_F)$ has an infinitesimal Jacobian with sign $+\ii\lambda_F\Gamma_5$. This sign follows from the inverse determinant in the change of variables for anticommuting fields. The phases of the two integration measures have opposite signs, leaving the difference of their chiral projectors, $\Gamma_5$. In squaring $\mathcal D_4$, the symmetric part of the gamma product uses $\{\gamma^\mu,\gamma^\nu\}=2\delta^{\mu\nu}$, and the antisymmetric part selects half the commutator of the covariant derivatives, $\ii F_{\mu\nu}/2$. The resulting identities are
\[
\mathcal D_4^2=(\partial+\ii A)^2+
\frac{\ii}{2}\gamma^\mu\gamma^\nu F_{\mu\nu},
\qquad
\operatorname{tr}(\Gamma_5\gamma^\mu\gamma^\nu
\gamma^\rho\gamma^\sigma)=-4\epsilon^{\mu\nu\rho\sigma}.
\]
The trace with $\Gamma_5$ vanishes for products with fewer than four gamma matrices. At leading nonzero order, we therefore need two factors of the curvature term. For a positive proper time $\tau$, the flat Gaussian momentum integral is
\[
\int_{\mathbb R^4}\frac{d^4p}{(2\pi)^4}e^{-\tau |p|^2}
=\left(\frac{\sqrt{\pi/\tau}}{2\pi}\right)^4
=(4\pi\tau)^{-2}.
\]
This contributes $\tau^{-2}$, so terms of order higher than $\tau^2$ in the local expansion vanish as $\tau\to0^+$. Multiplying by $(\ii\tau/2)^2/2!$ from the exponential and by the trace above gives
\[
\lim_{\tau\to0^+}
\operatorname{tr}\left[\Gamma_5
\langle X|\exp(\tau\mathcal D_4^2)|X\rangle\right]d^4X
=\frac{\epsilon^{\mu\nu\rho\sigma}F_{\mu\nu}F_{\rho\sigma}}
{32\pi^2}\,d^4X
=\frac12\left(\frac{F}{2\pi}\right)^2 .
\]
At this point, we need to distinguish two definitions of the current. The trace above treats one current insertion as special by regulating it covariantly under gauge transformations. This gives the anomaly of the covariant current. Our observable is a variation of the phase of $Z$, so we need the current obtained by differentiating $W$ with respect to the background field. This is the consistent current. Its further functional derivatives commute, so none of the current insertions can be distinguished from the others. Varying the five-dimensional inflow action shows how this condition changes the coefficient.
\\

\noindent
To obtain the consistent anomaly of $W$, write $a_{\rm tube}=A_{\rm tube}/(2\pi)$ and $x_{\rm tube}=da_{\rm tube}$. The five-form $Q_5^{\rm tube}=a_{\rm tube}x_{\rm tube}^2/6$ has derivative $x_{\rm tube}^3/6$. The product rule gives $\delta(a_{\rm tube}x_{\rm tube}^2)=(\delta a_{\rm tube})x_{\rm tube}^2+2a_{\rm tube}\,d(\delta a_{\rm tube})x_{\rm tube}$. To remove the derivative from the variation, use
\[
a_{\rm tube}\,d(\delta a_{\rm tube})x_{\rm tube}
=(\delta a_{\rm tube})x_{\rm tube}^2
-d(a_{\rm tube}\,\delta a_{\rm tube}\,x_{\rm tube}),
\]
where $dx_{\rm tube}=0$ and moving $d$ past a one-form gives a minus sign. Thus,
\[
\delta Q_5^{\rm tube}
=\tfrac12\delta a_{\rm tube}\,x_{\rm tube}^2
-\tfrac13 d\big(a_{\rm tube}\,\delta a_{\rm tube}\,x_{\rm tube}\big).
\]
The first term gives the bulk inflow current, with the covariant anomaly coefficient $1/2$~\cite{Bardeen:1984pm,Harvey:2000yg}.
\\

\noindent
For a gauge variation $\delta a_{\rm tube}=d(\lambda_F/2\pi)$, the derivative in the second term is $\delta a_{\rm tube}\,x_{\rm tube}^2$ because $d\delta a_{\rm tube}=0$. Since the curvature is unchanged by the gauge variation, the two terms combine into
\[
\delta Q_5^{\rm tube}
=\left(\frac12-\frac13\right)d\!\left(\frac{\lambda_F}{2\pi}\right)
x_{\rm tube}^2
=d\!\left(\frac{\lambda_F}{2\pi}\frac{x_{\rm tube}^2}{6}\right).
\]
The bulk current alone would give the coefficient $1/2$. For the phase of the partition function, the boundary contribution reduces this coefficient to $1/6$. Multiplication by $2\pi\ii$ as in Eq.~\eqref{eq:descent-chain-main} gives the variation of the generating functional,
\begin{align}
(\delta W)_{\rm cubic\ flavor}
&=\frac{\ii}{6}\int_M \lambda_F x_{\rm tube}^2
=\frac{\ii\alpha^3}{6}\int_\Sigma\lambda_N\,\pi_*(U^2)
=\frac{\ii\alpha^3}{6}\int_\Sigma\lambda_N\,\mathsf n .
\label{eq:four-dimensional-tube-variation}
\end{align}
Here, $\lambda_N$ is pulled back from the surface throughout the support of $U$, and the normal fibers have the orientation in Eq.~\eqref{eq:thom-identities-main}. Two powers of $\alpha$ come from the two curvatures inside the tube and the third from the lifted gauge parameter. Comparing with $\ii b_N\int_\Sigma\lambda_N\mathsf n$ gives the cubic part of $b_N$ directly. The linear term in each of $b_N$ and $b_T$ is determined by the curved calculation in Eq.~\eqref{eq:poly} and cancels out in the flat-bending response.
\\

\noindent
A local calculation in the normal disk makes the factor of two in the curvature square visible. At a chosen base point, take a frame with $\Omega_N=0$ there and write $F_N=B_N\,dx^1\wedge dx^2$ in positive tangent coordinates, defining the local curvature component $B_N$. Indeed, choosing the first derivatives of the frame angle to cancel $\Omega_N$ at this point leaves $F_N$ unchanged because $d^2\lambda_N=0$. With $x_F=0$, Eq.~\eqref{eq:explicit-tube-main} then gives
\[
F_{\rm tube}=\alpha\rho'(r_\perp)\,dr_\perp\wedge d\vartheta
+\alpha(1-\rho)B_N\,dx^1\wedge dx^2 .
\]
Each summand wedges with itself to zero. In the square, exchanging the two different summands gives the same sign. Integrating over the normal disk at that point yields
\[
\begin{aligned}
\pi_*(F_{\rm tube}\wedge F_{\rm tube})
&=4\pi\alpha^2 F_N
\int_0^{r_c}(1-\rho)\rho'(r_\perp)\,dr_\perp\\
&=2\pi\alpha^2 F_N .
\end{aligned}
\]
The integral equals $1/2$ by the two endpoint values of $\rho$. Thus, even for a narrow core, the term containing the normal curvature along the surface cannot be discarded. Its product with the concentrated radial flux has a finite disk integral.
\\

\noindent
We can arrange for the gauge transformation to vanish far from the surface. Combine the frame change with a gauge transformation outside the core to give $\lambda_F=\alpha\chi(r_\perp)\lambda_N$. The smooth function $\chi$ equals one on the support of $U$ and zero sufficiently far from the tube. Thus, the frame change acts as before wherever the flux is present and leaves the phase convention fixed at transverse infinity. Since $x_{\rm tube}=0$ and the ambient curvature vanishes in the interpolation region under the assumptions above, the anomaly in Eq.~\eqref{eq:four-dimensional-tube-variation} contributes nothing there or at transverse infinity.

\subsubsection{Rotation Identity at Finite Core Radius}
\label{app:rotation-identity-at-finite-core-radius}

\noindent
The tube in Sec.~\ref{sec:body-smooth-flux-tube-and-anomaly-polynomial} has a proper radius $r_c$, an explicit length scale. We can nevertheless measure its response on the round sphere at fixed $r_c$, because the argument uses a rigid rotation. On the round $S^4$, we use the representative that preserves ambient diffeomorphisms and local Lorentz symmetry. The ambient Levi--Civita Pontryagin density vanishes pointwise. Indeed, the curvature two-forms in an orthonormal coframe $e^a$, the one-forms dual to an orthonormal frame, on the unit sphere with ambient frame labels $a,b\in\{1,2,3,4\}$ are $R^a{}_b=e^a\wedge e^b$, so each term of $\operatorname{tr}(R\wedge R)$ has repeated one-forms. Passing from this connection to the split connection used in Eq.~\eqref{eq:poly} changes the representative by the exterior derivative of a transgression form. This explains why the individual linear terms in that polynomial need not appear in the variation calculated on the round sphere.
\\

\noindent
Denote the relative generating functional by $W_{r_c}$ and the smooth flavor curvature at zero regular source by $F_{\rm tube}=dA_{\rm tube}=2\pi\alpha U$. A rigid rotation transports the normal disks isometrically. In particular, it preserves the proper distance entering $\rho$, including the region where the field strength varies most rapidly. Restoring the graph frame acts on the tube by $\lambda_F=\alpha\lambda_N$ throughout the support of $U$. Since the exterior is flat as a flavor connection, any smooth continuation of this parameter there gives the same variation. The consistent Ward identity therefore gives
\begin{equation}
\delta_f W_{r_c}
=\frac{\ii}{24\pi^2}\int_{S^4}
\lambda_F F_{\rm tube}\wedge F_{\rm tube}
=\frac{\ii\alpha^3}{12\pi}\int_\Sigma\lambda_N F_N .
\label{eq:round-core-ward}
\end{equation}
Here, $\delta_f$ is the tilt of Eq.~\eqref{eq:sphere-nonlinear-rotation-main}, and the last equality uses $\pi_*U^2=\mathsf n$. This calculation only uses the rotation of a smooth background. In particular, it does not require conformal invariance at the finite length scale $r_c$.
\\

\noindent
The factor of $1/(12\pi)$ can also be read off before making a small deformation. Substituting $F_{\rm tube}=2\pi\alpha U$ gives $\lambda_F F_{\rm tube}^2=4\pi^2\alpha^3\lambda_N U^2$. The fiber integral changes $U^2$ into $F_N/(2\pi)$. At the equator, $\lambda_N$ starts at first order in the deformation and $F_N$ starts at second order, so the required contribution to $\delta_f W_{r_c}$ is cubic.
\\

\noindent
Even when $r_c$ is nonzero, proper rotations of the equator imply that the part of the two-point function even under normal reflection is proportional to $\delta_{ij}$ times a scalar distribution in $n\cdot m$. Here, $i,j=1,2$ label the two normals, and $n,m\in S^2$ are unit vectors locating the two insertions on the equator. Its contribution through the quadratic variation of the heights has zero odd projection, by the argument leading to Eq.~\eqref{eq:ward-matching-sphere-main}.
\\

\noindent
The coefficient of $\ii\int_\Sigma\lambda_N F_N/(2\pi)$ in this variation is $\alpha^3/6$. The rotation identity in Eq.~\eqref{eq:ward-matching-sphere-main} and the normal calibration in Eq.~\eqref{eq:normal-calibration-value-main} give
\begin{equation}
\mathcal J_-(r_c)=1152\ii\,\frac{\alpha^3}{6}
=192\ii\alpha^3,\qquad
a_-=\lim_{r_c\to0^+}\frac{\mathcal J_-(r_c)}{96\ii\pi}
=\frac{2\alpha^3}{\pi}.
\label{eq:round-core-pairing}
\end{equation}
We differentiate and pair the four profiles while the core is smooth, subtract divergent local terms covariantly and then take the conformal limit. The result $\mathcal J_-(r_c)=192\ii\alpha^3$ already holds at every radius for which the tube is defined. The conversion to $a_-$ uses the conformal normalization of the limiting pairing. This order retains all coincident variations of the source. The separate calculation in Secs.~\ref{sec:fourpoint-main} and~\ref{sec:contact-main} explains how much of this answer can be recovered from noncoincident displacements.

\subsubsection{Inflow at Tube Boundaries}

\noindent
The field strength of the tube vanishes near the rim when the regular source is off. Why keep the rim in the calculation? A circle near the rim still encloses the entire flux, so the angular potential can have a nonzero integral even where its curvature vanishes. In the presence of a regular source, the nonzero line integral of the angular potential around the rim enters the anomaly through Stokes' theorem. We must therefore retain the contribution from the boundary circle. Work on a patch where the normal disk bundle is a product of the patch and a disk, pull the regular flavor connection back from the base, and write $a=A_{\rm reg}/(2\pi)$, $\widehat\omega=\Omega_N/(2\pi)$, and $\eta_N=d\vartheta/(2\pi)-\widehat\omega$. Then, $da=x_F$, $d\widehat\omega=\mathsf n$, and $\int_{\partial D}\eta_N=1$ for a positively oriented disk fiber $D$. In these variables, Eq.~\eqref{eq:explicit-tube-main} gives
\[
\frac{A_{\rm tube}}{2\pi}=a+\alpha\widehat\omega+\alpha\rho\eta_N,
\qquad x_{\rm tube}=x_F+\alpha(1-\rho)\mathsf n
+\alpha\,d\rho\wedge\eta_N .
\]
The relative five-form $Q_5=[(A_{\rm tube}/2\pi)x_{\rm tube}^2-a x_F^2]/6$ is a local primitive of the difference of the cubic polynomials. For its disk integral, one curvature factor must provide $d\rho\wedge\eta_N$. The other curvature factor integrates to $x_F+\alpha\mathsf n/2$ against $d\rho$, and the connection contributes $a+\alpha\widehat\omega$ because $\eta_N\wedge\eta_N=0$. On the outer circle, the curvature is already $x_F$, but the connection still has angular integral $\alpha$.
\\

\noindent
The two choices of the curvature carrying $d\rho\wedge\eta_N$ turn $1/6$ into $1/3$ in the disk term. In detail, $\int_0^1[x_F+\alpha(1-\rho)\mathsf n]\,d\rho=x_F+\alpha\mathsf n/2$. For a two-dimensional fiber, Stokes' theorem adds the outward boundary contribution to the derivative of the disk integral. This gives
\begin{equation}
\begin{aligned}
\pi_* Q_5&=\frac{\alpha}{3}(a+\alpha\widehat\omega)
(x_F+\tfrac{\alpha}{2}\mathsf n),
\qquad \int_{\partial D}Q_5=\frac{\alpha}{6}x_F^2,\\
\pi_*dQ_5&=d(\pi_*Q_5)+\int_{\partial D}Q_5
=\frac{\alpha}{2}x_F^2+\frac{\alpha^2}{2}x_F\mathsf n
+\frac{\alpha^3}{6}\mathsf n^2 .
\end{aligned}
\label{eq:fiber-stokes-flavor-main}
\end{equation}
The outer circle supplies one third of the pure flavor coefficient. Both terms involving $\mathsf n$ come from the disk, where the same connection determines the core flavor curvature and the interpolation to the exterior. At $x_F=0$, choose a local gauge with $a=0$. The boundary term then vanishes, and the disk primitive $\alpha^3\widehat\omega\mathsf n/6$ yields the normal-frame variation in Eq.~\eqref{eq:four-dimensional-tube-variation}. The distinction between a surface variation and the current supplied by inflow also arises for smooth axion strings~\cite{Harvey:2000yg}.

\subsection{Circle Spectrum and Fixed Flavor Lift}
\label{sec:flux-angular}

\noindent
We have integrated over the disk. We now recover the same relative anomaly from the waves on its boundary. For each angular wave, the remaining three coordinates describe a massive fermion on $H^3$. The part of its determinant phase that changes sign under orientation reversal is its parity anomaly. To add these contributions, we must first identify which curvature each wave feels. On the standard branch, their signed masses in units of the inverse circle radius are $\ell_m=m+1/2+\alpha$~\cite{Diatlyk:2026xqh}. In the quasiperiodic gauge, the twist is placed in the fermion boundary condition, and the mode coefficient of $\exp(\ii\ell_m\vartheta)$ transforms by $\exp(-\ii\ell_m\lambda)$ when $\vartheta\mapsto\vartheta+\lambda$, with $m\in\mathbb Z$. Since $\Omega_N\mapsto\Omega_N+d\lambda$, this transformation requires $+\ii\ell_m\Omega_N$ in its covariant derivative. Its normalized curvature is therefore $x_F+\ell_m\mathsf n$. A basis with untwisted half-integer weights describes the identical curvature as
\[
x_F+\ell_m\mathsf n
=(x_F+\alpha\mathsf n)+(m+1/2)\mathsf n.
\]
In the first basis, $\alpha$ appears in the angular weight. In the second, the term $\alpha\mathsf n$ appears in the flavor curvature. It is precisely the curvature induced at the center of the disk in Eq.~\eqref{eq:explicit-tube-main}. Specifying how a rotation of the normal axes acts on the flavor field fixes its lift. With this lift, setting $x_F=0$ still leaves $\alpha\mathsf n$ in the half-integer basis. Dropping it would change which source moves with the surface.

\subsubsection{Sign of Single-Mode Contribution}

\noindent
The contribution of a massive angular mode changes sign when its mass changes sign. We determine the coefficient of the Abelian Chern--Simons term, the local integral $\int_{H^3}\mathscr A\wedge d\mathscr A$ of the mode connection $\mathscr A$. Reversing orientation changes the sign of this integral. Throughout the local three-dimensional calculation, $a,b,c$ take values $1,2,\hat r$, repeated frame indices are summed, and $\epsilon^{abc}$ is completely antisymmetric. The sign function $\operatorname{sgn}(u)$ equals $+1$ for $u>0$ and $-1$ for $u<0$. In the oriented three-dimensional frame $(1,2,\hat r)$, multiply the four-dimensional operator on the left by $-\ii\gamma^{\hat\vartheta}$. On the Weyl block, this gives the mass $\ell_m$ and the matrices $\Gamma^a=-\ii\gamma^{\hat\vartheta}\gamma^a|_\psi$ for $a=1,2,\hat r$. In particular,
\[
\Gamma^1\Gamma^2\Gamma^{\hat r}=-\ii\mathbf1_2,\qquad
\operatorname{tr}(\Gamma^a\Gamma^b\Gamma^c)
=-2\ii\epsilon^{abc},\qquad \epsilon^{12\hat r}=1 .
\]
The mass-dependent part of the Chern--Simons coefficient can be extracted in a flat local calculation. Write $\mathscr A$ for the mode connection with $d\mathscr A/(2\pi)=x_F+\ell_m\mathsf n$. Its constant-mass propagator in the local momentum calculation is $G(p)=(\ell_m-\ii p_a\Gamma^a)/(p^2+\ell_m^2)$.
\\

\noindent
With Fourier phase $\exp(\ii k\cdot x)$, define the quadratic kernel by
\[
W_{\rm quad}[\mathscr A]=
\frac12\int_{\mathbb R^3}\frac{d^3k}{(2\pi)^3}\,
\mathscr A_a(-k)\Pi^{ab}(k)\mathscr A_b(k).
\]
Here, $p,k\in\mathbb R^3$ denote loop and external momenta, respectively. A quadratic kernel is the coefficient of two sources in $W$. For an invertible matrix $M$, $d\ln\det M=\operatorname{tr}(M^{-1}dM)$ and $dM^{-1}=-M^{-1}(dM)M^{-1}$. For a regulated operator with a linear coupling to $\mathscr A$, the two current insertions supply $\ii^2=-1$, canceling the minus sign from the second derivative of the logarithmic determinant. In the trace of $G(p)\Gamma^aG(p+k)\Gamma^b$, the terms with three gamma matrices give
\[
-2\ell_m\left[\epsilon^{cab}p_c
+\epsilon^{acb}(p+k)_c\right]
=2\ell_m\epsilon^{abc}k_c
\]
in the numerator. Hence, to first order in $k$,
\[
\Pi^{ab}_{\rm odd}(k)
=2\ell_m\epsilon^{abc}k_c
\int_{\mathbb R^3}\frac{d^3p}{(2\pi)^3}\frac{1}{(p^2+\ell_m^2)^2}
=\frac{\operatorname{sgn}(\ell_m)}{4\pi}\epsilon^{abc}k_c .
\]
The numerator already contains one factor of $k$. To obtain the term linear in $k$, we can therefore evaluate both denominators at $k=0$. Spherical coordinates and the changes of variables $|p|=|\ell_m|t$ and $t=\tan u$ give
\[
\frac{4\pi}{(2\pi)^3|\ell_m|}
\int_0^\infty\frac{t^2\,dt}{(1+t^2)^2}
=\frac{1}{2\pi^2|\ell_m|}\int_0^{\pi/2}\sin^2u\,du
=\frac{1}{8\pi|\ell_m|}.
\]
In configuration space, $\mathscr A\wedge d\mathscr A$ has coefficient $\epsilon^{acb}\mathscr A_a\partial_c\mathscr A_b$ in the oriented volume element. The Fourier derivative gives $\ii k_c$, and $\epsilon^{acb}=-\epsilon^{abc}$. Including the factor $1/2$ in $W_{\rm quad}$ therefore gives the local term $\ii\operatorname{sgn}(\ell_m)\int_{H^3}\mathscr A\wedge d\mathscr A/(8\pi)$. This extraction concerns the term with a single derivative of the connection. It does not assume that the full determinant on $H^3$ admits a low-momentum approximation.
\\

\noindent
For a smooth gauge parameter $\lambda$ supported away from all boundaries except the lower radial cutoff, $\delta\mathscr A=d\lambda$ gives $\delta(\mathscr A\wedge d\mathscr A)=d(\lambda\,d\mathscr A)$—the outward normal of the regulated half-space at its lower radial cutoff points toward decreasing $r_\perp$. The orientation induced on that boundary is therefore opposite to $dx^1\wedge dx^2$. By Stokes' theorem, the surface variation in our orientation is $-\ii\operatorname{sgn}(\ell_m)\int_\Sigma\lambda\,d\mathscr A/(8\pi)$.
\\

\noindent
The unit chiral polynomial in Eq.~\eqref{eq:chiral-index-sign-main} gives $+\ii\int_\Sigma\lambda\,d\mathscr A/(4\pi)$. The relative weight is consequently $-\operatorname{sgn}(\ell_m)/2$. The same weight multiplies the gravitational term of the chiral index, since the jump at a mass crossing is the anomaly of one complex chiral mode. The matching to the smooth tube specifies the mass-independent local choice. Before summing, the quadratic polynomial of a mode is
\[
\frac12(x_F+\ell_m\mathsf n)^2-\frac{p_1(T\Sigma)}{24}
=\left(\frac{x_F^2}{2}-\frac{p_1(T\Sigma)}{24}\right)
+\ell_m x_F\mathsf n+\frac{\ell_m^2}{2}\mathsf n^2 .
\]
Only three weighted sums are needed.

\subsubsection{Relative Spectral Sums}

\noindent
The three powers of angular momentum appear for a simple reason. The pure flavor and gravitational terms are independent of the angular weight. The mixed term contains one factor of $\ell_m$, and the normal curvature squared contains two. For $j=0,1,2$, define the spectral sum $S_j$ and its relative contribution $L_j$ by
\begin{equation}
\begin{aligned}
S_j(\alpha)&=
\left.\sum_{m\in\mathbb Z}\operatorname{sgn}(\ell_m)
\ell_m^j|\ell_m|^{-\omega}\right|_{\omega=0}^{\mathrm{cont}},
\\
L_j(\alpha)&=-\frac12\big[S_j(\alpha)-S_j(0)\big].
\end{aligned}
\label{eq:angular-finiteparts-main}
\end{equation}
Here, $\omega$ is a complex regulator, $\operatorname{sgn}(u)$ is $+1$ or $-1$ according to the sign of the nonzero real number $u$, and the superscript $\mathrm{cont}$ means analytic continuation from $\operatorname{Re}\omega>j+1$ to $\omega=0$. No mode has $\ell_m=0$ on this branch. The modulus of a summand is $|\ell_m|^{j-\operatorname{Re}\omega}$, which explains the domain of absolute convergence. For every positive $v$, we take $v^{-u}=\exp(-u\ln v)$ with the real logarithm.
\\

\noindent
On the open branch, any symmetric cutoff on the mode labels $-n-1,\ldots,n$ for integer $n\geq0$ includes equal numbers of positive and negative masses. How can the signed sum $S_0$ be nonzero? A regulator based on the mass magnitude can give unequal weights to the two members of a pair. To see where this difference enters, pair $m=n$ with $m=-n-1$ for $n=0,1,\ldots$. With $b_\alpha=1/2+\alpha$, the two magnitudes are $n+b_\alpha$ and $n+1-b_\alpha$. If we set $\omega=0$ in each pair before regulating the sum, the two signs cancel identically. To retain the mass dependence until after summation, temporarily weight a mode of magnitude $v>0$ by $\exp(-yv)$ at a dimensionless $y>0$. Summing the geometric series gives
\[
\begin{aligned}
E_\alpha(y)&=\sum_{n=0}^{\infty}
\left[\exp[-y(n+b_\alpha)]-\exp[-y(n+1-b_\alpha)]\right]\\
&=\frac{\exp(-yb_\alpha)-\exp[-y(1-b_\alpha)]}{1-\exp(-y)}
=-\frac{\sinh(\alpha y)}{\sinh(y/2)}.
\end{aligned}
\]
The regulator weights the masses by their magnitudes. For $\alpha>0$, the positive mass in each pair is larger in magnitude by $2\alpha$, so it receives less weight. At small positive $y$, each fixed pair contributes only $O(y)$, but the number of pairs with appreciable weight grows as $1/y$. This explains why taking the limit in each pair misses the finite contribution. In the exact expression, the numerator and denominator of the ratio of hyperbolic sines start with $\alpha y$ and $y/2$, respectively. Including the overall minus sign, the sum tends to $-2\alpha$. This asymmetry develops without a mass crossing zero on the standard branch.
\\

\noindent
The exponential weight also shows where the subtraction matters in the other two moments. Define
\[
\begin{aligned}
P_\alpha(y)&=\sum_{n=0}^{\infty}
\left[\exp[-y(n+b_\alpha)]+\exp[-y(n+1-b_\alpha)]\right]\\
&=\frac{\cosh(\alpha y)}{\sinh(y/2)},
\qquad \cosh u=\frac{e^u+e^{-u}}2 .
\end{aligned}
\]
For $y>0$, each derivative with respect to $y$ brings down a minus sign and increases the magnitude of the mode. The series and its first two derivatives converge uniformly for $y$ bounded below by a positive constant. The exponential versions of the $j=1$ and $j=2$ sums are therefore $-P_\alpha'(y)$ and $E_\alpha''(y)$, respectively. The first adds the two branches because $\operatorname{sgn}(\ell_m)\ell_m=|\ell_m|$, and the second subtracts them because $\operatorname{sgn}(\ell_m)\ell_m^2$ retains the sign of $\ell_m$. Near $y=0^+$, dividing the power series gives
\[
\begin{aligned}
P_\alpha(y)&=\frac2y+\left(\alpha^2-\frac1{12}\right)y+O(y^3),\\
E_\alpha(y)&=-2\alpha+
\left(\frac{\alpha}{12}-\frac{\alpha^3}{3}\right)y^2+O(y^4).
\end{aligned}
\]
Thus, $-P_\alpha'(y)$ contains the divergent term $2/y^2$ at every twist. Subtracting the same expression at $\alpha=0$ cancels this term and leaves $-\alpha^2$ in the limit. The second derivative of $E_\alpha$ tends to $\alpha/6-2\alpha^3/3$. These are sums over the spectrum before multiplication by the boundary weight $-1/2$. We next derive the corresponding values in the prescribed analytic regulator.
\\

\noindent
Define the Hurwitz zeta function by $\zeta(u,b)=\sum_{n=0}^\infty(n+b)^{-u}$ for $b>0$ and $\operatorname{Re}u>1$, and continue it meromorphically in $u$, meaning analytically apart from isolated poles. Since $b_\alpha=1/2+\alpha\in(0,1)$, the positive modes $m=n$ have magnitudes $n+b_\alpha$ and the negative modes $m=-n-1$ have magnitudes $n+1-b_\alpha$, with $n=0,1,\ldots$. The minus sign from $\operatorname{sgn}(\ell_m)$ and the factor $(-1)^j$ from $\ell_m^j$ both occur on the negative branch. Consequently,
\[
S_j(\alpha;\omega)
=\zeta(\omega-j,b_\alpha)
-(-1)^j\zeta(\omega-j,1-b_\alpha),
\]
where $S_j(\alpha;\omega)$ denotes the regulated sum before continuation. The continued zeta functions have their possible poles at $\omega=j+1$, so they are regular at $\omega=0$ for all three required values of $j$. Thus, the finite part here is an ordinary value of the continued function and requires no pole subtraction. Evaluating it gives
\begin{equation}
S_j(\alpha)=\zeta(-j,b_\alpha)-(-1)^j\zeta(-j,1-b_\alpha).
\end{equation}
Each zeta function has a pole with residue 1, meaning the coefficient of $(\omega-j-1)^{-1}$ is 1.
\\

\noindent
It is also possible to subtract the reference at the same regulator value before continuing. With $b=b_\alpha$, this gives
\begin{align}
L_j(\alpha;\omega)=-\frac12\Big[&
\zeta(\omega-j,b)-(-1)^j\zeta(\omega-j,1-b)\nonumber\\
&-\big(1-(-1)^j\big)\zeta(\omega-j,1/2)\Big],
\qquad j=0,1,2.
\label{eq:relative-spectral-continuation-app}
\end{align}
Its candidate pole at $\omega=j+1$ has residue $-\tfrac12[1-(-1)^j-(1-(-1)^j)]=0$. Since the Hurwitz zeta function has no other finite poles, this relative combination is holomorphic (complex differentiable) at every finite $\omega$ for fixed $b\in(0,1)$. Hence, subtracting the trivial holonomy before or after meromorphic continuation gives the same $L_j(\alpha)=L_j(\alpha;0)$ in the specified source convention.
\\

\noindent
To compute the continued values, introduce the Bernoulli polynomials $B_k$ for nonnegative integer $k$ through the power series in a complex variable $\tau$
\begin{equation}
\frac{\tau\exp(b\tau)}{\exp\tau-1}
=\sum_{k=0}^{\infty}B_k(b)\frac{\tau^k}{k!},
\qquad |\tau|<2\pi,
\end{equation}
with the value at $\tau=0$ understood by continuity. In particular,
\begin{align}
B_1(b)&=b-\tfrac12,\nonumber\\
B_2(b)&=b^2-b+\tfrac16,\nonumber\\
B_3(b)&=b^3-\tfrac32b^2+\tfrac12b.
\end{align}
Replacing $\tau$ by $-\tau$ in the generating function gives $B_n(1-b)=(-1)^n B_n(b)$ for every integer $n\geq0$. The Mellin transform integrates a function of $y>0$ against the power $y^{u-1}$. For $b>0$ and $\operatorname{Re}u>1$, it gives
\[
\Gamma(u)\zeta(u,b)
=\int_0^\infty y^{u-1}\frac{\exp[(1-b)y]}{\exp(y)-1}\,dy .
\]
Indeed, the fraction equals $\sum_{n=0}^{\infty}e^{-(n+b)y}$. In each integral, set $v=(n+b)y$ to get $\Gamma(u)(n+b)^{-u}$. The series of integrals converges absolutely when $\operatorname{Re}u>1$. To continue the result, split the integral at $y=1$. The upper part converges for every complex $u$ because of the exponential decay. On the lower part, use
\[
\frac{\exp[(1-b)y]}{\exp(y)-1}
=\sum_{n=0}^{j+1}\frac{B_n(1-b)}{n!}\,y^{n-1}
+O(y^{j+1})\qquad (y\to0^+).
\]
Integrating each displayed power with the Mellin weight gives $1/(u+n-1)$, initially for $\operatorname{Re}u>1-n$. The remainder is integrable for $\operatorname{Re}u>-j-1$, so its integral is analytic near $u=-j$. Only the term $n=j+1$ can have a pole there. Repeating this procedure with arbitrarily many subtracted terms extends the product to any finite $u$.
\\

\noindent
For any integer $j\geq0$, the recurrence gives
\[
\Gamma(u)=\frac{\Gamma(u+j+1)}
{\displaystyle\prod_{n=0}^j(u+n)},\qquad
\lim_{u\to-j}(u+j)\Gamma(u)=\frac{(-1)^j}{j!}.
\]
Here, $u$ tends to $-j$ in the complex plane through points distinct from $-j$. Dividing the two possible pole coefficients and using the reflection property of $B_{j+1}$ yields
\[
\zeta(-j,b)=(-1)^j j!\,\frac{B_{j+1}(1-b)}{(j+1)!}
=-\frac{B_{j+1}(b)}{j+1}.
\]
At $u=1$, the term $n=0$ instead gives residue $B_0(1-b)/\Gamma(1)=1$. Since $\Gamma$ has no zeros, this is the only remaining pole. Applying the values at nonpositive integers to the two angular branches gives
\begin{align*}
S_j(\alpha)&=-\frac{2B_{j+1}(b)}{j+1},\\
L_j(\alpha)&=\frac{B_{j+1}(b)-B_{j+1}(1/2)}{j+1},
\qquad j=0,1,2.
\end{align*}
For $j=1$, the sign factor in the sum converts $\ell_m$ to $|\ell_m|$. The two angular branches now add, and $B_2(1-b)=B_2(b)$ gives $S_1=-B_2(b)$. For $j=0$ and $j=2$, the branches subtract, but the odd Bernoulli polynomials also change sign under $b\mapsto1-b$. Substituting $b=1/2+\alpha$ into the three polynomials gives $B_1(b)=\alpha$, $B_2(b)=\alpha^2-1/12$, and $B_3(b)=\alpha^3-\alpha/4$. Consequently,
\[
S_0(\alpha)=-2\alpha,\qquad S_1(\alpha)=-\alpha^2+\frac1{12},\qquad
S_2(\alpha)=-\frac{2\alpha^3}{3}+\frac{\alpha}{6}.
\]
Subtracting the corresponding values at $\alpha=0$ and multiplying by $-1/2$ yields
\begin{equation}
L_0=\alpha,\qquad L_1=\frac{\alpha^2}{2},\qquad
L_2=\frac{\alpha^3}{3}-\frac{\alpha}{12}.
\end{equation}
Substituting these sums into the three terms of the quadratic polynomial yields
\[
I_4^{\mathrm{rel}}
=\frac{L_0}{2}x_F^2+L_1x_F\mathsf n
+\frac{L_2}{2}\mathsf n^2-\frac{L_0}{24}p_1(T\Sigma),
\]
which reproduces the disk integral in Eq.~\eqref{eq:poly} term by term. The linear term in $L_2/2$ is $-\alpha/24$. Subtracting the tangent coefficient adds $L_0/24=\alpha/24$. Thus, the angular calculation gives the same difference $b_N-b_T=\alpha^3/6$ before any further finite term is added.

\subsubsection{Reference Source Transport}
\label{app:reference-source-transport}

\noindent
When we change the angular basis in Sec.~\ref{sec:body-circle-spectrum-and-fixed-flavor-lift}, we must express both the flux tube and the reference in the new basis. This matters here because the zero-flux reference itself depends on the flavor source. Let $\mathscr I_4(\alpha;x_F)$ denote the unsubtracted formal mode polynomial in the stated analytic regulator. The three sums give
\begin{align}
\mathscr I_4(\alpha;x_F)
&=-\frac12\left[
S_0(\alpha)\left(\frac{x_F^2}{2}-\frac{p_1(T\Sigma)}{24}\right)
+S_1(\alpha)x_F\mathsf n
+\frac{S_2(\alpha)}{2}\mathsf n^2\right],\nonumber\\
\mathscr I_4(0;x_F)&=-\frac{x_F\mathsf n}{24},\qquad
I_4^{\rm rel}=\mathscr I_4(\alpha;x_F)-\mathscr I_4(0;x_F).
\label{eq:absolute-mode-polynomial-app}
\end{align}
The nonzero middle expression is a feature of this unsubtracted spectral representative and is removed in the relative defect functional. Define $\widetilde x_F=x_F+\alpha\mathsf n$ for the source in the basis with untwisted half-integer angular weights. A change of basis in the same relative functional requires
\begin{align}
I_4^{\rm rel}
&=\mathscr I_4(\alpha;\widetilde x_F-\alpha\mathsf n)
-\mathscr I_4(0;\widetilde x_F-\alpha\mathsf n),\nonumber\\
\mathscr I_4(0;\widetilde x_F-\alpha\mathsf n)
&=-\frac{\widetilde x_F\mathsf n}{24}
+\frac{\alpha\mathsf n^2}{24}.
\label{eq:transported-reference-app}
\end{align}
Subtracting $\mathscr I_4(0;\widetilde x_F)$ instead would leave the additional term $\alpha\mathsf n^2/24$. The extra term arises because the two systems being compared would then have different regular sources. Transporting both terms in the difference prevents this extra linear normal anomaly and preserves Eq.~\eqref{eq:flux-thom}.
\\

\noindent
A regulator obtained directly from four dimensions can differ from a modewise zeta prescription by local Chern--Simons terms. Hence, their matching is part of the inflow convention~\cite{Corvilain:2017luj}. Here, the smooth-tube polynomial fixes that convention, and the displayed angular sums reproduce it. Additional localized sectors, or a different bulk inflow term whose boundary variation supplies an anomaly, define different anomalous monodromy defects~\cite{Copetti:2026ncv}.

\subsubsection{Integer Flux and Angular Spectrum}

\noindent
The separated mode calculation uses the signed branch $|\alpha|<1/2$. At $\alpha=1/2$, the mode $m=-1$ becomes massless. At $\alpha=-1/2$, the mode $m=0$ becomes massless. In each case, the two exterior indicial powers, the exponents of the radial solutions near the core, coincide for that mode. The massive-mode sign formula and the larger-root description therefore require a separate treatment there.
\\

\noindent
The smooth-flux polynomial in Eq.~\eqref{eq:poly} follows by fiber integration for any local flux amplitude. Adding one unit of flux preserves the exterior planar phase $\exp(2\pi\ii\alpha)$. However, it changes the degree of the flavor gauge transformation on a linking circle. To see the obstruction, shrink the linking circle to its center. For a smooth gauge transformation on the disk, the winding is an integer that varies continuously during the contraction. At the center, the loop is constant, and its winding is zero. A winding-one transformation can therefore relate the exterior connections but cannot extend smoothly across the disk. Integer flux transport in an anomalous theory can accordingly change the defect anomaly~\cite{Copetti:2026ncv}.
\\

\noindent
The change can be calculated while keeping the same regular curvature $x_F$ and the same zero-flux reference. Let $P(s;x_F)$ denote the local relative polynomial of the chosen smooth tube with real flux $s$. The derivative used to obtain Eq.~\eqref{eq:poly} gives $\partial_sP=(x_F+s\mathsf n)^2/2-[p_1(T\Sigma)+\mathsf n^2]/24$. To integrate from $\alpha$ to $\alpha+1$, put $s=\alpha+1/2+v$. On $-1/2\leq v\leq1/2$, the linear term in $v$ integrates to zero and the quadratic term contributes $\mathsf n^2/24$ because $\int_{-1/2}^{1/2}v^2\,dv=1/12$. This contribution cancels the normal part of the ambient gravitational term, leaving
\begin{equation}
P(\alpha+1;x_F)-P(\alpha;x_F)
=\frac12\big[x_F+(\alpha+\tfrac12)\mathsf n\big]^2
-\frac{p_1(T\Sigma)}{24}.
\label{eq:unit-flux-index}
\end{equation}
Expressed in terms of the initial core source $x_{\rm core}=x_F+\alpha\mathsf n$, the first term is $(x_{\rm core}+\mathsf n/2)^2/2$. By Eq.~\eqref{eq:chiral-index-sign-main}, the difference has precisely the local anomaly polynomial of one complex left mover with unit flavor charge and normal weight $1/2$ in this basis. For $q$ positive integer units, summing the successive differences gives the weights $j+1/2$ relative to $x_{\rm core}$, with $j=0,\ldots,q-1$, and changes the gravitational coefficient by $\Delta\kappa=q$. Reversing the path reverses the polynomial difference.
\\

\noindent
The normal weight in Eq.~\eqref{eq:unit-flux-index} also follows before expanding in the curvatures. By Eq.~\eqref{eq:thom-identities-main}, the series for the compactly supported difference gives
\[
\pi_*[\exp(sU)-1]
=\sum_{j=1}^\infty\frac{s^j\mathsf n^{j-1}}{j!}
=\frac{\exp(s\mathsf n)-1}{\mathsf n},\qquad s\in\mathbb R .
\] The quotient means its Taylor series, with value $s$ at $\mathsf n=0$. Multiplicativity gives $\widehat A(TM)|_\Sigma=\widehat A(T\Sigma)\widehat A(N\Sigma)$, where $\widehat A(N\Sigma)=(\mathsf n/2)/\sinh(\mathsf n/2)$ for an oriented real plane. Factoring $e^{(\alpha+1/2)\mathsf n}$ out of the numerator leaves $2\sinh(\mathsf n/2)$, so the normal factor for one additional unit of flux reduces to
\[
\widehat A(N\Sigma)\,
\frac{\exp[(\alpha+1)\mathsf n]-\exp(\alpha\mathsf n)}{\mathsf n}
=\exp[(\alpha+\tfrac12)\mathsf n].
\]
Multiplying by $\widehat A(T\Sigma)\exp(x_F)$ and selecting degree four reproduces the unit-flux polynomial. This expression also gives a finite limit on a trivial normal bundle.
\\

\noindent
For a noncritical flux $s\in\mathbb R\setminus(\mathbb Z+1/2)$, write $s=\bar s+q$ with $-1/2<\bar s<1/2$ and $q\in\mathbb Z$. In the convergent sums of Eq.~\eqref{eq:angular-finiteparts-main}, the mass $m+1/2+s$ equals $(m+q)+1/2+\bar s$. The relabeling $m\mapsto m+q$ preserves every term, including the curvature coupled to that mode, at the same $x_F$. Analytic continuation preserves this equality, so the angular sum returns $P(\bar s;x_F)$ in every such interval. The smooth core instead carries the specified flux $s$ through the entire disk. For example, the angular sums agree at $s=-1/4$ and $3/4$, while Eq.~\eqref{eq:unit-flux-index} gives the difference of the smooth-core polynomials as $(x_F+\mathsf n/4)^2/2-p_1(T\Sigma)/24$.
\\

\noindent
The two fluxes in this example show directly which boundary information is lost by relabeling the exterior harmonics. At zero tangent momentum, compare the same exterior angular spin $\ell_m=1/4$. For flux $-1/4$, it comes from $m=0$ with $k_m=1/2$. For flux $3/4$, it comes from $m=-1$ with $k_m=-1/2$. In Eq.~\eqref{eq:integrated-core-radial-app}, smoothness at the axis selects the sign of $k_m$. The two exterior powers are consequently
\[
\begin{aligned}
\operatorname{sgn}(1/2)\,\tfrac14-\tfrac12&=-\tfrac14,\\
\operatorname{sgn}(-1/2)\,\tfrac14-\tfrac12&=-\tfrac34 .
\end{aligned}
\]
The first exterior component is upper and the second is lower. Both have locally finite transverse norm near the puncture. The common angular spectrum alone cannot identify which component was regular at the center before the core was removed.
\\

\noindent
The difference for either sign of $q$ follows by integrating the flux derivative of Eq.~\eqref{eq:flux-thom} from $\bar s$ to $s$. With $t_0=(s+\bar s)/2$ the midpoint, the first centered moment vanishes and $\int_{\bar s}^s(t-t_0)^2\,dt=q^3/12$, including for negative $q$. Therefore,
\[
P(s;x_F)-P(\bar s;x_F)
=q\left[\frac{(x_F+t_0\mathsf n)^2}{2}
-\frac{p_1(T\Sigma)}{24}
+\frac{q^2-1}{24}\mathsf n^2\right].
\]
For $q=1$, the last term vanishes, and the expression reduces to Eq.~\eqref{eq:unit-flux-index}.
\\

\noindent
For each $h\in\mathbb Z$, as $s$ increases across $h+1/2$, $\bar s$ runs to $1/2$ from below and restarts at $-1/2$ from above. The right limit minus the left limit of the angular polynomial is $P(-1/2;x_F)-P(1/2;x_F)=-x_F^2/2+p_1(T\Sigma)/24$. Exactly one mass, that of $m=-h-1$, changes from negative to positive, so its parity-anomaly weight changes by $-1$. Its angular weight vanishes at the crossing, leaving this polynomial precisely. The smooth-core polynomial is continuous there, and its difference from the angular polynomial jumps by the opposite amount. These one-sided limits only involve massive modes away from the crossing.

\subsubsection{Normalizable Modes on Noncompact Transverse Planes}

\noindent
Does increasing the relative gravitational anomaly by one unit trap an additional fermion near the tube? The spectral crossing on the boundary circle alone cannot establish that a state is localized. The index calculation probes only a disk containing the core, whereas a transverse zero mode on the full normal plane must also be square integrable at infinity~\cite{Aharonov:1978gb}. To count modes on the entire normal plane, let $\beta$ be the flux in units of $2\pi$ and replace $\alpha$ by $\beta$ in Eq.~\eqref{eq:integrated-core-radial-app}. With the regular core spin $s=\operatorname{sgn}(k_m)$, write $k_m=s(j+1/2)$, where $j=0,1,\ldots$. The exterior norm is proportional to $\int_{r_c}^\infty r_\perp^{2j+1+2s\beta}\,dr_\perp$. Since a power integral at infinity converges only for an exponent below $-1$, convergence requires $2j+1+2s\beta<-1$, or $s\beta<-(j+1)$, so every allowed mode has spin opposite to the flux, and there is one mode for each nonnegative integer $j<|\beta|-1$.
Thus, the number is $\max(0,\lceil|\beta|\rceil-1)$, where $\lceil y\rceil$ is the least integer greater than or equal to $y$. For integer $|\beta|\geq1$ and $j=|\beta|-1$ with $s=-\operatorname{sgn}\beta$, the norm diverges as $\int_{r_c}^\infty dr_\perp/r_\perp$, which explains the strict inequality even at integer flux.
For example, at both $\beta=-1/4$ and $\beta=3/4$, the upper bound on $j$ is negative. Even the lowest candidate $j=0$ thus fails the condition at infinity. Neither tube supports a normalizable transverse zero mode, although the relative gravitational anomaly changes by $\Delta\kappa=1$ between their smooth extensions. The full displacement coefficient outside $|\alpha|<1/2$ still requires independent boundary-condition and contact data.

\subsection{Axial Dirac Pairs and Additivity}

\noindent
So far, we have selected the part of the Weyl response even under normal reflection by contracting normal indices with Kronecker deltas. A single Weyl theory need not have that reflection symmetry. Pairing two species allows us to impose the symmetry on the defect itself. At vanishing regular flavor source, a left Weyl fermion of twist $\alpha$ paired with a right Weyl fermion of twist $-\alpha$ defines an axial Dirac defect with the full normal $\mathrm{O}(2)$ symmetry. A normal reflection reverses the linking orientation and exchanges the two chiralities, thereby preserving the pair.
\\

\noindent
Write $\chi=+1$ for the Weyl chirality used in Eq.~\eqref{eq:poly} and $\chi=-1$ for its opposite. Both $\chi$ and $\alpha$ reverse in the second member of an axial pair. The signed contributions $\chi\alpha$ and $\chi\alpha^3$ are therefore equal for its two members, while even quantities add without a sign. Using $M_+=\alpha^4/2$ for one Weyl fermion as derived in Sec.~\ref{sec:fourpoint-main}, the pair has
\begin{equation}
\kappa_{\mathrm{axial}}=2\alpha,\qquad
a_{-,\mathrm{axial}}=\frac{4\alpha^3}{\pi},\qquad
M_{+,\mathrm{axial}}=\alpha^4.
\label{eq:axial-main}
\end{equation}
Independent species have factorized partition functions, so their contributions to $W=\ln Z$ and to every connected shape derivative add. For $N$ Weyl species, with $N$ a positive integer, fixed flavor charges $q_j$, twists $\alpha_j=q_j\alpha$, and chiralities $\chi_j\in\{+1,-1\}$ for $j=1,\ldots,N$, this gives
\begin{equation}
\kappa=\alpha\sum_{j=1}^N\chi_jq_j,\qquad
a_-=\frac{2\alpha^3}{\pi}\sum_{j=1}^N\chi_jq_j^3,
\qquad |q_j\alpha|<\frac12\quad(j=1,\ldots,N).
\label{eq:multiplet}
\end{equation}
The gravitational anomaly counts the signed first powers of the charges. The odd shape response counts their signed cubes. Fixing the first sum leaves room to change the second, because the two sums multiply independent terms in the four-dimensional anomaly polynomial. The explicit examples below also control the parity-even data. Appendix~\ref{sec:flux-comparison} evaluates the difference of anomaly polynomials and gives a compactly supported graph that detects it.
\\

\noindent
One can also ask whether two different flavor sources produce a response together that neither produces alone. Such a contribution is a mixed flavor anomaly. Let the independent Weyl fields carry integer charges $q_{jA}$ under $r$ commuting $\mathrm{U}(1)$ symmetries, meaning that their phase changes can be made in any order. Here, $r$ is a positive integer, with $A=1,\ldots,r$ and $j=1,\ldots,N$. For a vector $\boldsymbol t$ of dimensionless holonomies, a unit charge under the $A$th symmetry gains the phase $\exp(2\pi\ii t_A)$, so the twist of species $j$ is $\alpha_j=\sum_{A=1}^r q_{jA}t_A$. Keep the regular sources and their lifts fixed and choose $\boldsymbol t$ so that $|\alpha_j|<1/2$ for every species.
\\

\noindent
Define the mixed cubic flavor coefficient $k_{ABC}=\sum_{j=1}^N\chi_j q_{jA}q_{jB}q_{jC}$ for $A,B,C=1,\ldots,r$. Summing the one-Weyl response gives the cubic polynomial
\[
a_-(\boldsymbol t)=\frac{2}{\pi}
\sum_{A,B,C=1}^r k_{ABC}\,t_A t_B t_C .
\]
A finite difference measures one coefficient without a fit. Let $\boldsymbol{e}_A$ be the unit vector along flavor direction $A$ and define $(\Delta_{\boldsymbol h}f)(\boldsymbol t)=f(\boldsymbol t+\boldsymbol h)-f(\boldsymbol t)$. For any step $\varepsilon>0$ that keeps every sampled twist on the branch, expanding the cubic gives
\begin{equation}
k_{ABC}=\frac{\pi}{12\varepsilon^3}
\big(\Delta_{\varepsilon\boldsymbol{e}_A}
\Delta_{\varepsilon\boldsymbol{e}_B}
\Delta_{\varepsilon\boldsymbol{e}_C}\,a_-\big)(\boldsymbol 0).
\label{eq:mixed-flavor-shape}
\end{equation}
For fixed labels $A,B,C\in\{1,\ldots,r\}$, the expression in parentheses is explicitly
\[
\sum_{d_1,d_2,d_3=0}^1(-1)^{3-d_1-d_2-d_3}
a_-\!\left(\varepsilon(d_1\boldsymbol e_A+d_2\boldsymbol e_B
+d_3\boldsymbol e_C)\right).
\]
Each $d_i$ for $i=1,2,3$ independently takes the two values $0,1$. A sufficient step-size condition is
$\varepsilon\max_{1\leq j\leq N}(|q_{jA}|+|q_{jB}|+|q_{jC}|)<1/2$.
Any monomial missing one of the three $d_i$ cancels upon summing over that variable. A cubic can survive only by supplying one factor of each. Thus, each difference selects one of the three factors in the cubic, and the six possible assignments have the same coefficient by symmetry of $k_{ABC}$. This also gives the correct factor when two or three labels coincide. The identity concerns measurements on the specified free defects at different background holonomies.
\\

\noindent
An example needs only two flavor sources, with holonomies $u,v$. Take two left Weyl fields of charges $(1,1)$ and $(1,-1)$ and two right Weyl fields each of charge $(1,0)$. The twists are $u+v,u-v,u,u$, respectively, and $|u|+|v|<1/2$ puts all four on the regular branch. The signed linear sum vanishes for every $(u,v)$, so $\kappa=0$. The signed cubic sum is $(u+v)^3+(u-v)^3-2u^3=6uv^2$, which gives $a_-(u,v)=12uv^2/\pi$. Thus, either holonomy alone gives zero odd anomaly, while switching on both detects the mixed coefficient $k_{122}=2$.
\\

\noindent
For a direct measurement of this coefficient, take $0<\varepsilon<1/6$, so even the largest twist $3\varepsilon$ lies on the open branch. With $A=1$ and $B=C=2$, the repeated difference samples three values of $v$ at each of $u=0$ and $u=\varepsilon$. All samples at $u=0$ vanish. The other three give
\[
\begin{aligned}
a_-(\varepsilon,2\varepsilon)-2a_-(\varepsilon,\varepsilon)
+a_-(\varepsilon,0)
&=\frac{12}{\pi}\varepsilon\big[(2\varepsilon)^2-2\varepsilon^2\big]\\
&=\frac{24}{\pi}\varepsilon^3 .
\end{aligned}
\]
Multiplying by $\pi/(12\varepsilon^3)$ in Eq.~\eqref{eq:mixed-flavor-shape} gives $k_{122}=2$ independently of the step size in this interval.
\\

\noindent
For this two-flavor example, write $x_1=F_{1,\mathrm{reg}}/(2\pi)$ and $x_2=F_{2,\mathrm{reg}}/(2\pi)$ for the two normalized regular curvatures. Summing the single-Weyl index densities gives $I_6=[(x_1+x_2)^3+(x_1-x_2)^3-2x_1^3]/6=x_1x_2^2$. The mixed gravitational term cancels because the signed charge sum vanishes for each flavor separately. In the same tube and reference prescription as Eq.~\eqref{eq:poly}, the two curvatures shift by $uU$ and $vU$, respectively. Expanding the product and using $\pi_*U=1$, $\pi_*U^2=\mathsf n$, and $\pi_*U^3=\mathsf n^2$ therefore gives
\[
\begin{aligned}
I_4^{\mathrm{rel}}&=\pi_*\big[(x_1+uU)(x_2+vU)^2-x_1x_2^2\big]\\
&=u x_2^2+2v x_1x_2
+(v^2x_1+2uvx_2)\mathsf n+uv^2\mathsf n^2 .
\end{aligned}
\]
At $x_1=x_2=0$, the measured difference of frame coefficients is $b_N-b_T=uv^2$. Eq.~\eqref{eq:central} therefore gives $a_-=12uv^2/\pi$, in agreement with the sum of the four fermion responses. We have determined this coefficient by bending the entire smooth tube. We next ask which part of it is accessible if the four force insertions are kept at distinct points.

\section{Four-Point Contractions and Regulated Integrals}
\label{app:6}

\noindent
For the Weyl fermion in Sec.~\ref{sec:fourpoint-main}, the odd correlation starts at fifth order in the twist at generic fixed positions. Yet, its weighted integral starts at third order. Two limits enter this comparison. We can expand in the twist while excluding a fixed neighborhood of each collision, or remove the short-distance regulator at fixed twist using the prescribed finite part and only then expand. Near $z=0$, the magnitude of $2\alpha\ln|z|$ can be large even at weak twist, so the two procedures probe different separations. We derive the connected correlation in Sec.~\ref{sec:body-endpoint-fields-and-connected-correlation} from fermion pairings, retaining the regulator of Sec.~\ref{sec:body-charge-sums-and-collision-prescription} through the charge sum and angular integration. Taking the finite part at fixed nonzero twist before expanding supplies a radial factor proportional to $1/\alpha$ at small twist, giving $M_-=2\alpha^3/\pi$. The collision analysis in Appendix~\ref{sec:all-collisions-main} explains why this value also gives the full sphere response.
\\

\noindent
Throughout this appendix, $\alpha$ is real, $-1/2<\alpha<1/2$, and $s=2\alpha$. We use the chirality of Eq.~\eqref{eq:weyl-pauli-basis} unless stated otherwise. For $r>0$ and $\lambda\in\mathbb C$, we define $r^\lambda=\exp(\lambda\ln r)$ with real $\ln r$. This convention lets us use complex exponents in the integrals and return to the real interval of twists for physical results.

\subsection{Endpoint Propagators and Connected Wick Cycles}

\noindent
Each displacement for the Weyl fermion of Sec.~\ref{sec:monodromy-main} contains two fermion fields, so four probes measure an expectation value of eight fields. For free fermions, Wick's rule expresses this expectation value as a sum over pairings. Each pair contributes a propagator, or two-point function, and each interchange of fermions needed to form the pairs contributes a minus sign. We begin by determining how the propagators depend on the length and direction of the separation.
\\

\noindent
A conformal primary is a local field that transforms under a conformal map by the scale factor and rotation at its insertion point, without mixing with derivatives of other fields. We write $w=x^1+\ii x^2$ for the difference of two tangent positions, with $x^1,x^2\in\mathbb R$. The holomorphic and antiholomorphic weights $h,\bar h$ specify the powers of the complex coordinate $w$ and its conjugate $\bar w$ in the propagator. Their sum is the scaling dimension $\Delta$, and their difference is the tangent spin $j$. Thus, $h=(\Delta+j)/2$ and $\bar h=(\Delta-j)/2$. The unit-normalized two-point propagator at $w=\rho\exp(\ii\varphi)$, with $\rho>0$ and $0\leq\varphi<2\pi$, is $w^{-2h}\bar w^{-2\bar h}=\rho^{-2\Delta}\exp(-2\ii j\varphi)$. The powers use conjugate arguments $\varphi$ and $-\varphi$. A dilation $w\mapsto\lambda w$ with $\lambda>0$ changes the propagator by $\lambda^{-2\Delta}$. A rotation through $\delta\varphi$ changes it by $\exp(-2\ii j\,\delta\varphi)$. For the half-integral spins below, $2j$ is an integer, and the product of the two powers returns to itself after a complete turn.
\\

\noindent
The displacement involves the two angular modes on either side of zero transverse spin. We call them the endpoint modes $A$ and $B$. In the chiral block of Eq.~\eqref{eq:weyl-pauli-basis}, the normal-spin matrix is $-\ii\gamma^3\gamma^4|_\psi=\boldsymbol{\tau}_3$. Regularity in Eq.~\eqref{eq:core-radial-main} assigns $A$ to the upper component and $B$ to the lower component because $k_0=+1/2$ and $k_{-1}=-1/2$. At zero flux, the tangent numerator of their bulk propagator is $\sigma^1 x^1+\sigma^2 x^2=\operatorname{diag}(\bar w,w)$. Its respective phases are $\exp(-\ii\varphi)$ and $\exp(\ii\varphi)$, giving $j_A=1/2$ and $j_B=-1/2$. The radial flux preserves tangent rotations, so these spins persist on the standard branch. In the notation of Sec.~\ref{sec:monodromy-main}, their unit-normalized fields are $A=A_0/\sqrt{N_\alpha}$ and $B=B_0/\sqrt{N_{-\alpha}}$, where $N_\nu=(1+\nu)/(2\pi^2)$ for $\nu\in\{\alpha,-\alpha\}$. Substituting $\Delta_A=3/2+\alpha$ and $\Delta_B=3/2-\alpha$ from Eq.~\eqref{eq:neighbor-modes-main} gives
\[
(h_A,\bar h_A)=(1+\alpha/2,1/2+\alpha/2),\qquad
(h_B,\bar h_B)=(1/2-\alpha/2,1-\alpha/2).
\]
With $S_A(w)=\langle A(w)A^\dagger(0)\rangle$ and likewise for $B$, the propagators are
\begin{equation}
S_A(w)=\rho^{-3-s}\exp(-\ii\varphi),\qquad
S_B(w)=\rho^{-3+s}\exp(+\ii\varphi),\qquad s=2\alpha.
\label{eq:propagators-main}
\end{equation}
Reversing the separation adds $\pi$ to $\varphi$ and changes the sign of each propagator. The modes are independent Gaussian fields. Thus, we pair $A$ only with $A^\dagger$ and $B$ only with $B^\dagger$, and all higher correlators follow from these two propagators. For $s\ne0$, the displacements in this normalization are
\[
D_+=\ii\,\operatorname{sgn}(\alpha)\sqrt C\, A^\dagger B,\qquad
D_-=-\ii\,\operatorname{sgn}(\alpha)\sqrt C\, B^\dagger A .
\]
Here, $\operatorname{sgn}(\alpha)=\alpha/|\alpha|$ for $\alpha\ne0$. Substitution of the two normalization factors gives
\[
\sqrt{2}\,(2\pi\alpha)\sqrt{N_\alpha N_{-\alpha}}
=\frac{\sqrt2\,\alpha}{\pi}\sqrt{1-\alpha^2}
=\operatorname{sgn}(\alpha)\sqrt C,\qquad
C=\frac{2\alpha^2(1-\alpha^2)}{\pi^2}.
\]
For nonzero twist, we take the positive real square roots of $C$ and $N_{\pm\alpha}$. The coefficients of the conjugate bilinears have product $C$ as in Eq.~\eqref{eq:C}. The dagger denotes the conjugate insertion in the Euclidean correlation function. Anticommutation and translation invariance give
\[
\begin{aligned}
\langle A^\dagger(w)A(0)\rangle&=-S_A(-w)=S_A(w),\\
\langle B(w)B^\dagger(0)\rangle&=S_B(w),\\
\langle D_+(w)D_-(0)\rangle&=C S_A(w)S_B(w)=C/|w|^6 .
\end{aligned}
\]
The tangent phases cancel because the two fermion spins are opposite. The dimensions add to three, so each displacement transforms as a tangent scalar of dimension three. Its circular label $+$ or $-$ records how it transforms under a rotation of the two normal axes. The two-point function is unchanged by $\alpha\mapsto-\alpha$ because $C$ depends only on $\alpha^2$. In a four-point function, the $A$ and $B$ lines can have different lengths, so their opposite shifts in the radial powers no longer need to cancel.

\subsubsection{Wick Contractions and Cross Ratios}
\label{app:wick-contractions-and-cross-ratios}

\noindent
On the plane, $D_\pm=(D_1\pm\ii D_2)/\sqrt 2$, where the subscripts $1,2$ refer to the two normal directions. The subscripts on $A_I,B_I$ below instead label sites, so $A_I=A(x_I)$ and $B_I=B(x_I)$ for $I\in\{1,2,3,4\}$. For four distinct tangent positions $x_I\in\mathbb C$, place plus charges at $x_1,x_4$ and minus charges at $x_2,x_3$. For each field, there are two ways to connect the plus sites to the minus sites. Exchanging the two partners reverses the sign. A $2\times2$ determinant collects these two possibilities, and the independent fields give the product
\begin{align}
&\langle D_+(x_1)D_-(x_2)D_-(x_3)D_+(x_4)\rangle\nonumber\\
&\quad=C^2\big(S_{A,21}S_{A,34}-S_{A,24}S_{A,31}\big)
\big(S_{B,12}S_{B,43}-S_{B,13}S_{B,42}\big),
\label{eq:wick-det-main}
\end{align}
where $S_{A,IJ}=S_A(x_I-x_J)$ for distinct $I,J\in\{1,2,3,4\}$, and likewise for $B$. At the two plus sites, $D_+\propto A^\dagger B$ supplies the conjugate $A$ field and the ordinary $B$ field. Thus, the $A$ propagators in the first determinant run from sites $2,3$ to sites $1,4$, and the $B$ propagators in the second determinant run in the reverse direction. In the original product, the fields appear in the order
\[
(A_1^\dagger,B_1,B_2^\dagger,A_2,B_3^\dagger,A_3,A_4^\dagger,B_4).
\]
For each $A$ field in turn, count the $B$ fields to its left. The first is already in place. The other three must pass two, three and three fields, respectively. Grouping the fields while preserving the order within each group therefore takes $2+3+3=8$ adjacent interchanges. This even number preserves the overall sign. In a group of four anticommuting fields, also called Grassmann variables, the first field can pair with the second, third or fourth. Bringing its partner beside it takes zero, one or two interchanges. The pairing signs are therefore $+,-,+$ for $(12)(34),(13)(24),(14)(23)$, respectively. In both groups, the last choice pairs fields of equal charge and gives zero. In each surviving pairing, one pair has its conjugate field on the left. Restoring the order used to define the propagator introduces an additional minus sign. The two averages are
\[
\begin{aligned}
\langle A_1^\dagger A_2 A_3 A_4^\dagger\rangle
&=-S_{A,21}S_{A,34}+S_{A,31}S_{A,24},\\
\langle B_1 B_2^\dagger B_3^\dagger B_4\rangle
&=-S_{B,12}S_{B,43}+S_{B,13}S_{B,42}.
\end{aligned}
\]
For instance, $\langle A_1^\dagger A_2\rangle=-S_{A,21}$ follows by exchanging the two fields. Each average is the negative of its determinant in Eq.~\eqref{eq:wick-det-main}, so their product has a positive overall sign. With $x_{IJ}=x_I-x_J$ for $1\leq I,J\leq4$, multiplying the diagonal terms in both determinants gives
\[
C^2S_{A,21}S_{B,12}S_{A,34}S_{B,43}
=\frac{C^2}{|x_{12}|^6 |x_{34}|^6}.
\]
The two reversed lines each supply a minus sign. Multiplying the two off-diagonal terms gives $C^2/(|x_{13}|^6 |x_{24}|^6)$ by the same sign count.
\\

\noindent
When both fields connect the same pairs of sites, the response factors into two separate two-point functions. To see how the logarithm of the partition function removes precisely these products, attach an independent formal variable $t_I$ to the probe at each site $I=1,2,3,4$. With $t=(t_1,t_2,t_3,t_4)$, consider
\[
\mathcal Z(t)=\left\langle\prod_{I=1}^4
\big[1+t_I D_{q_I}(x_I)\big]\right\rangle,\qquad
(q_1,q_2,q_3,q_4)=(+,-,-,+).
\]
The normalized expectation gives $\mathcal Z(0)=1$. Since we need exactly one derivative at each site, higher powers of the same variable cannot contribute. Normal rotations give zero expectation to any product with nonzero total charge, so $\mathcal Z-1$ starts at second order. Write $\mathcal C_{IJ}=\langle D_{q_I}(x_I)D_{q_J}(x_J)\rangle$ for $1\leq I<J\leq4$ and $\mathcal C_{1234}$ for the full four-point function in Eq.~\eqref{eq:wick-det-main}. The coefficient of $t_1t_2t_3t_4$ in $\ln\mathcal Z$ is
\[
\mathcal C_{1234}
-\mathcal C_{12}\mathcal C_{34}
-\mathcal C_{13}\mathcal C_{24}.
\]
Indeed, the quadratic term $-(\mathcal Z-1)^2/2$ in the logarithm counts either order of the two factors, canceling the $1/2$. The third partition would require $\mathcal C_{14}$ and $\mathcal C_{23}$, which both vanish because they pair equal charges. All higher terms in the logarithm are at least sixth order in the four variables.
\\

\noindent
In each surviving term, the $A$ and $B$ pairings differ. Following the lines alternately takes us through all four sites and back to the starting point. This is a connected Wick cycle. For example, the lines $S_{A,21},S_{B,13},S_{A,34},S_{B,42}$ visit the sites in the order $2,1,3,4,2$. With the relative signs fixed by the two determinants, their sum is
\begin{equation}
-C^2\bigl[
S_{A,21}S_{A,34}S_{B,13}S_{B,42}
+S_{A,24}S_{A,31}S_{B,12}S_{B,43}
\bigr].
\end{equation}
The minus sign results from taking a diagonal contraction in one determinant and an off-diagonal one in the other. To separate the dependence on the overall scale from the relative arrangement of the four sites, introduce the complex cross ratio for this ordering,
\begin{equation}
z=\frac{(x_1-x_3)(x_2-x_4)}{(x_1-x_2)(x_3-x_4)},
\qquad \bar z=z^*,
\label{eq:cross-ratio-definition-main}
\end{equation}
where the star denotes complex conjugation in Euclidean signature. To see why one complex number suffices, use the fractional linear map
\[
f(w)=\frac{(x_1-x_3)(w-x_4)}{(x_1-w)(x_3-x_4)} .
\]
This is a M\"obius transformation, a map of the form $(aw+b)/(cw+d)$ with $a,b,c,d\in\mathbb C$ and $ad-bc\ne0$ acting on the plane with its point at infinity. It places $x_1,x_3,x_4$ at $\infty,1,0$, respectively, and $f(x_2)=z$. Each difference transforms as
\[
f(w)-f(v)=\frac{(ad-bc)(w-v)}{(cw+d)(cv+d)} .
\]
For finite $w,v$ away from the pole, each difference acquires one factor $ad-bc$ and a denominator for each endpoint. In Eq.~\eqref{eq:cross-ratio-definition-main}, the numerator and denominator each contain two differences with the same four endpoints. All extra factors therefore cancel, leaving $z$ unchanged. A site at infinity can be included by continuity. The remaining two real parameters describe the relative distances and orientation of the four probes. In this frame, reflection across the real axis leaves the three reference sites fixed and conjugates the coordinate of the fourth. Thus, we can compare a configuration with its mirror image by conjugating the cross ratio.
\\

\noindent
Since $D_\pm$ are scalars under tangent rotations, the primary transformation factors involve only the absolute values of the derivatives of $f$. The factor at infinity follows from the transformation of a dimension-three field under inversion $w\mapsto 1/w$, whose derivative has modulus $|w|^{-2}$. Thus, $|w|^6D_\pm(w)$ has a finite limit inside correlators with the other insertions fixed and distinct.
\\

\noindent
To recover a measurement at the original four positions, define $\Lambda=x_{13}x_{14}/x_{34}$. Then, $f'(w)=\Lambda/(x_1-w)^2$ and $f(w)$ has leading term $\Lambda/(x_1-w)$ at its pole. The factors for the four fields combine to
\[
\left(\lim_{w\to x_1}\frac{|f'(w)|^3}{|f(w)|^6}\right)
\prod_{I=2}^4|f'(x_I)|^3
=|\Lambda|^{-3}
\frac{|\Lambda|^9}{|x_{12}x_{13}x_{14}|^6}
=\frac{1}{|x_{12}|^6 |x_{34}|^6}.
\]
The limit is independent of the direction of approach in the tangent plane. Write $G(z)$ for the connected four-point function in the ordered frame $(\infty,z,1,0)$. At the original positions $x_1,x_2,x_3,x_4$, the measured function is $G(z)/(|x_{12}|^6|x_{34}|^6)$ for the indicated charge order. A common dilation of the four sites therefore gives power $-12$, as required by four insertions of dimension three.
\\

\noindent
We evaluate the correlator directly in this frame by taking $(x_1,x_2,x_3,x_4)=(L,z,1,0)$, multiplying by $L^6$, and sending the real parameter $L$ to $+\infty$. In this limit, the cross ratio approaches the second insertion position. Denote the two bracketed determinants in Eq.~\eqref{eq:wick-det-main} by $\mathfrak A_L,\mathfrak B_L$ in that order. Their limits are
\[
\lim_{L\to+\infty} L^{3+s}\mathfrak A_L=S_A(z)-1,\qquad
\lim_{L\to+\infty} L^{3-s}\mathfrak B_L=S_B(z)-1 .
\]
For the first determinant, $S_{A,21}$ and $S_{A,31}$ both approach $-L^{-3-s}$ to leading order. For the second, $S_{B,12}$ and $S_{B,13}$ both approach $L^{-3+s}$, and $S_{B,43}=-1$. Keeping the disconnected terms for one step, the product with the displacement normalization becomes
\begin{align}
C^2\big[S_A(z)-1\big]\big[S_B(z)-1\big]
&=C^2(1+r^{-6})-C^2\big[S_A(z)+S_B(z)\big],
\label{eq:frame-wick-subtraction}
\end{align}
where $z=r\exp(\ii\theta)$ with $r=|z|>0$ and $0\leq\theta<2\pi$, and $S_A(z)S_B(z)=r^{-6}$. The first term on the right is exactly the sum of the two disconnected pairings. To determine the sign of the remaining terms, consider the first crossed product. Its four factors obey
\[
S_{A,21}\sim-L^{-3-s},\quad S_{A,34}=1,\quad
S_{B,13}\sim L^{-3+s},\quad S_{B,42}=-S_B(z),
\]
so the first crossed term, including the normalization $-L^6C^2$, tends to $-C^2S_B(z)$. The second tends to $-C^2S_A(z)$. With $D_\pm(\infty)=\lim_{L\to+\infty}L^6D_\pm(L)$, their sum is
\begin{align}
G(z)&=\langle D_+(\infty)D_-(z)D_-(1)D_+(0)\rangle_c\nonumber\\
&=-C^2r^{-3}\big[r^{-s}\exp(-\ii\theta)
+r^s\exp(+\ii\theta)\big],
\qquad z=r\exp(\ii\theta),\quad r>0.
\label{eq:G}
\end{align}
Here, $z\in\mathbb C\setminus\{0,1\}$ is the cross ratio, and $0\leq\theta<2\pi$. Using $\cosh u=(\exp(u)+\exp(-u))/2$ and $\sinh u=(\exp(u)-\exp(-u))/2$ gives the equivalent form
\begin{equation}
G(z)=-2C^2r^{-3}
\big[\cosh(s\ln r)\cos\theta
+\ii\sinh(s\ln r)\sin\theta\big].
\label{eq:G-real-imag-main}
\end{equation}
Reflect the four positions across the real axis. This sends $z$ to $\bar z$, reversing $\sin\theta$ and preserving $\cos\theta$. The difference between the original and reflected measurements therefore isolates twice the imaginary term. For $\alpha\neq0$, this term vanishes on the real axis and on the unit circle, and is nonzero elsewhere. Reversing all four normal charges leaves this connected function unchanged on the selected branch, as follows directly from the four fermion sign reversals. For instance, $G(2\ii)=-\ii C^2(2^s-2^{-s})/8$. Reflecting the tangent coordinate, or reversing the chirality, changes the sign of this purely imaginary value.
\\

\noindent
The moving probe at $z$ can approach any of the three fixed probes. As $|z|\to0^+$ or $|z|\to+\infty$, the moving minus charge approaches a plus charge. The connected amplitude contains powers $r^{-3\pm s}$ from the two ways to join the pair.
\\

\noindent
As $z\to1$ from any direction with $z\ne1$, the colliding charges are both negative. They cannot contract with one another, and the separated expression has limit $\lim_{z\to1}G(z)=-2C^2$. Each disconnected pairing tends to $C^2$, so the sum of connected and disconnected pieces tends to zero. This cancellation has a direct origin in fermion antisymmetry. The two rows of the $A$ determinant become equal, as do the two columns of the $B$ determinant. In fact, both determinants vanish linearly. Write $z=1+\xi$ with $\xi=u+\ii v$ and real $u,v$. Since $\ln|1+\xi|=u+O(|\xi|^2)$ and $\arg(1+\xi)=v+O(|\xi|^2)$ on the branch near one, we find
\[
\begin{aligned}
S_A(1+\xi)-1&=-(3+s)u-\ii v+O(|\xi|^2),\\
S_B(1+\xi)-1&=-(3-s)u+\ii v+O(|\xi|^2).
\end{aligned}
\]
Before subtracting the disconnected terms, the product in Eq.~\eqref{eq:frame-wick-subtraction} is therefore
\[
C^2\big[(9-s^2)u^2+v^2-2\ii s u v\big]+O(|\xi|^3).
\]
The full ordinary correlator thus falls quadratically to zero as the two equal charges meet. A term proportional to $\delta^{(2)}(\xi)$ vanishes at every nonzero separation and cannot be inferred from this limit. Two overlapping bends can detect such a term, as shown by the equal-charge pair operator in Sec.~\ref{sec:contact-main}.

\subsubsection{Determining Signed Twists at Separated Points}

\noindent
For a single Weyl fermion with nonzero twist, one can extract the signed twist from the complex phase alone. We need a point where both the real and imaginary parts are nonzero. Set $z=1+\ii$, so $r=\sqrt{2}$ and $\theta=\pi/4$, and let $t=\chi\alpha$, where $\chi=+1$ for the chirality used in Eq.~\eqref{eq:G} and $\chi=-1$ reverses the imaginary part. Eq.~\eqref{eq:G-real-imag-main} gives $\operatorname{Re}G=-C^2\cosh(t\ln2)/2$ and $\operatorname{Im}G=-C^2\sinh(t\ln2)/2$. For $0<|\alpha|<1/2$, their ratio cancels the displacement normalization and yields
\begin{equation}
\rho_G=\frac{\operatorname{Im}G(1+\ii)}{\operatorname{Re}G(1+\ii)}
=\tanh(t\ln2),\qquad
t=\frac{1}{2\ln2}\ln\frac{1+\rho_G}{1-\rho_G},
\qquad |\rho_G|<\frac13 .
\label{eq:single-weyl-phase}
\end{equation}
The hyperbolic tangent is $\tanh u=\sinh u/\cosh u$ for real $u$. To invert the ratio, write $\rho_G=(2^{2t}-1)/(2^{2t}+1)$. Then, $2^{2t}=(1+\rho_G)/(1-\rho_G)$. The bound follows from $\tanh(\ln2/2)=1/3$. In the specified smooth-flux coupling with its regular source fixed, this one measurement determines $\kappa=t$ and $a_-=2t^3/\pi$. For example, $t=1/4$ gives $\rho_G=(\sqrt2-1)/(\sqrt2+1)=3-2\sqrt2$. The opposite signed twist reverses this ratio but leaves the real part unchanged. At zero twist, the correlator vanishes, and the ratio is undefined. This nonlinear inference presumes one Weyl species and a fixed orientation for measuring the phase.
\\

\noindent
The ratio also explains how to choose the four positions. At an arbitrary $z=r\exp(\ii\theta)$ with $r>0$, $r\ne1$ and $\sin\theta\cos\theta\ne0$, form
\[
P(r,\theta)=\frac{\cos\theta\,\operatorname{Im}G(z)}
{\sin\theta\,\operatorname{Re}G(z)}
=\tanh(2t\ln r).
\]
The prefactor removes the known angular dependence. Taking the logarithm of $(1+P)/(1-P)=\exp(4t\ln r)$ then gives the signed twist. For a small additive error $\delta P$ in the ratio, at fixed $r,\theta$ and $|P+\delta P|<1$, the inferred change is
\[
\delta t=\frac{\delta P}{2\ln r\,(1-P^2)}
+O\!\left((\delta P)^2\right)
\qquad (\delta P\to0).
\]
This follows by differentiating the two logarithms. A real inverse exists for $|P+\delta P|<1$. To lie on the prescribed branch $|t+\delta t|<1/2$, the inferred value must also satisfy $|P+\delta P|<\tanh(|\ln r|)$, since $\tanh$ is odd and strictly increasing. Close to $r=1$, both the signal $P$ and its derivative with respect to $t$ tend to zero. Near either coordinate axis, one measured component is small. The choice $z=1+\ii$ avoids both degeneracies. At weak twist, the common factor $C^2$ still tends to zero, so an accurate ratio requires resolving two small signals.
\\

\noindent
For several independent Weyl species, one measured phase combines all their contributions. Three configurations suffice to decide whether every visible species has the same signed twist. A species is visible here if its twist is nonzero. Write $G_{\mathrm{tot}}$ for the sum of the connected charge correlators of these species. Set $t_j=\chi_j\alpha_j$ and $w_j=C(\alpha_j)^2$ for its nonzero twists, with $j=1,\ldots,n$ and $n\geq1$ the number of visible species. Each chirality $\chi_j$ is $+1$ or $-1$, and $0<|\alpha_j|<1/2$. At $z=\exp(y+\ii\pi/4)$ with $y$ real, combine the two measured components as
\[
\begin{aligned}
\mathcal A(y)&=-\frac{\exp(3y)}{\sqrt{2}}
[\operatorname{Re}G_{\mathrm{tot}}(z)+\operatorname{Im}G_{\mathrm{tot}}(z)]\\
&=\sum_{j=1}^n w_j[\cosh(2t_jy)+\sinh(2t_jy)]
=\sum_{j=1}^n w_j\exp(2t_jy).
\end{aligned}
\]
The angle makes the sine and cosine both equal to $1/\sqrt{2}$. This gives the same positive weight $w_j$ to both hyperbolic functions and hence to their sum. Take a real spacing $h>0$ between the three values of $y$, independent of the conformal weights. With $x_j=\exp(2ht_j)$ for $1\leq j\leq n$, we find
\begin{equation}
\mathcal A(0)\mathcal A(2h)-\mathcal A(h)^2
=\sum_{1\leq j<k\leq n} w_jw_k(x_j-x_k)^2\geq0 .
\label{eq:common-twist-test}
\end{equation}
To see why this test works, expand the two terms on the left as $\sum_{j,k=1}^{n}w_jw_kx_k^2$ and $\sum_{j,k=1}^{n}w_jw_kx_jx_k$. The diagonal cancels, and pairing $(j,k)$ with $(k,j)$ gives $x_j^2+x_k^2-2x_jx_k$. Divide by $\mathcal A(0)^2$ and assign probability $w_j/\mathcal A(0)$ to $x_j$. The result is the variance of $x_j$, its mean squared distance from the weighted mean. Since $h>0$ makes $t_j\mapsto x_j$ strictly increasing, equality holds precisely when all visible species have the same $t_j$. A strict inequality detects at least two distinct signed twists, even if opposite contributions cancel in the odd projection.
\\

\noindent
For example, take $t_1=t$, $t_2=-t$ and $0<|t|<1/2$. Their odd correlators cancel at every configuration. Nevertheless, the right side of Eq.~\eqref{eq:common-twist-test} equals
\[
C(t)^4\big[\exp(2ht)-\exp(-2ht)\big]^2
=4C(t)^4\sinh^2(2ht)>0 .
\]
The three configurations thus reveal a spread of twists using the even part that survives cancellation.
\\

\noindent
We can quantify that spread without solving for the individual twists. Set $p_j=w_j/\mathcal A(0)$ for $j=1,\ldots,n$, $\bar t=\sum_{j=1}^n p_j t_j$ and $V_t=\sum_{j=1}^n p_j(t_j-\bar t)^2$. The same pairing of indices gives $V_t=\sum_{1\leq j<k\leq n}p_jp_k(t_j-t_k)^2$. Since $|t_j|<1/2$, the derivative of $\exp(2ht)$ stays between $2h\exp(-h)$ and $2h\exp(h)$ on every interval joining two twists. By the mean value theorem, multiplying these bounds by $|t_j-t_k|$ bounds $|x_j-x_k|$ from below and above. Squaring and summing in Eq.~\eqref{eq:common-twist-test} gives
\[
\exp(-2h)V_t
\leq \frac{\mathcal A(0)\mathcal A(2h)-\mathcal A(h)^2}
{4h^2\mathcal A(0)^2}
\leq \exp(2h)V_t .
\]
For any $h>0$, this bounds the weighted variance using three configurations. As $h\to0^+$ at fixed twists, the bounds agree and the middle expression tends to $V_t$. With finite precision, taking $h$ very small requires subtracting nearly equal numbers. The finite-spacing bounds retain their meaning even when this limiting measurement is impractical.
\\

\noindent
When the measured variance is zero and $\mathcal A(0)>0$, write $t$ for the common signed twist. The same three measurements give $\mathcal A(y)=nC(t)^2\exp(2ty)$ at $y=0,h,2h$. Hence,
\[
t=\frac{1}{2h}\ln\frac{\mathcal A(h)}{\mathcal A(0)},
\qquad
n=\frac{\mathcal A(0)}{C(t)^2}.
\]
The first ratio is independent of the absolute normalization. The multiplicity $n$ counts only nonzero twists and requires the normalization of Eq.~\eqref{eq:C}. Taking $h=(\ln2)/2$ places the middle measurement at $z=1+\ii$, where Eq.~\eqref{eq:single-weyl-phase} also recovers $t$. The two anomalies are $\kappa=nt$ and $a_-=2nt^3/\pi$. If the measured $\mathcal A(0)$ is zero, positivity implies the set of visible species is empty, and these data contain no information about the number of untwisted species.

\subsection{Charge Contraction and Crossing-Invariant Finite Part}
\label{sec:crossing-prescription}

\noindent
To compare the four-point function with the sphere measurement, we must combine the different charge assignments and integrate over the position $z$. Two features of this integral require care. Relabeling the probes changes $z$, so the weights and the area element must transform together. Near a collision, the odd integral diverges, so we must specify how close the moving probe can come to each fixed probe before combining the results. We begin with the factor common to both weights. The scalar box function in Eq.~\eqref{eq:box-main} is expressed through the Bloch--Wigner dilogarithm in the normalization of Eq.~\eqref{eq:box-dilog-main},
\begin{equation}
\mathcal B_{\mathrm{BW}}(z)
=\operatorname{Im}\operatorname{Li}_2(z)+\ln|z|\arg(1-z),
\qquad
(z-\bar z)\bar D_{1111}=4\ii\mathcal B_{\mathrm{BW}}(z).
\end{equation}
Here, $\operatorname{Li}_2(z)=\sum_{n=1}^\infty z^n/n^2$ for $|z|<1$ is the dilogarithm, continued by $\operatorname{Li}_2(z)=-\int_0^z\ln(1-u)\,du/u$ on the plane cut along $[1,\infty)$ using the principal logarithm. We take $\ln u=\ln|u|+\ii\arg u$ for nonzero $u$ away from the negative real axis, with $-\pi<\arg u<\pi$. In the integral, the path from $0$ to $z$ lies in the cut plane. At $u=0$, the ratio $-\ln(1-u)/u$ is defined by its limit, which is one. Expanding $-\ln(1-u)=\sum_{n=1}^\infty u^n/n$ and integrating each power divided by $u$ gives $z^n/n^2$. Hence, the continuation agrees with the series on their common domain. The angle $\arg(1-z)$ is the imaginary part of the same logarithm. Together, the two terms in $\mathcal B_{\mathrm{BW}}$ give a single-valued real function. It changes sign under complex conjugation and tends to zero at $0,1,\infty$. On the real axis away from collisions, we evaluate the scalar box in Eq.~\eqref{eq:box-dilog-main} by continuity.
\\

\noindent
To see why the cut disappears from $\mathcal B_{\mathrm{BW}}$, let $x>1$ and take $z=x\pm\ii\epsilon$ with real $\epsilon\to0^+$. Then, $\arg(1-z)\to\mp\pi$. On either side of the cut, the derivative of the imaginary part of $\operatorname{Li}_2$ is $\pm\pi/x$. The imaginary part tends to zero at $x=1$ because $\operatorname{Li}_2(1)=\sum_{n=1}^\infty 1/n^2$ is real and the logarithmic singularity of the derivative is integrable. The boundary values are therefore $\pm\pi\ln x$, which cancel the terms $\mp\pi\ln x$ from the argument. This cancellation allows an angular integral to cross the cut.
\\

\noindent
The signs under permutations of the points follow from a differential identity. Put $u=\ln|z|$, $v_0=\ln|1-z|$, $\phi=\arg z$ and $\psi=\arg(1-z)$ on a local branch. From $d\operatorname{Li}_2(z)=-\ln(1-z)\,d\ln z$, one obtains
\[
d\mathcal B_{\mathrm{BW}}(z)
=-v_0\,d\phi-\psi\,du+d(u\psi)
=u\,d\psi-v_0\,d\phi .
\]
The map $z\mapsto1-z$ exchanges the two pairs $(u,\phi)$ and $(v_0,\psi)$. Under $z\mapsto1/z$, the transformed logarithms are $-u,v_0-u$ and the transformed argument differentials are $-d\phi,d\psi-d\phi$. Both maps therefore reverse the sign of the differential. The differential determines the function up to a constant. Evaluating at any real point away from the collisions sets this constant to zero, since both the original and transformed arguments are real there. Composing the three steps $z\mapsto1-z\mapsto1/(1-z)\mapsto1-1/(1-z)$ gives the same sign reversal for $z\mapsto z/(z-1)$.

\subsubsection{Reduction of Six Charge Assignments}

\noindent
Write $G_{q_1q_2q_3q_4}(z)=\langle D_{q_1}(\infty)D_{q_2}(z)D_{q_3}(1)D_{q_4}(0)\rangle_c$, with $I\in\{1,2,3,4\}$ and each $q_I\in\{+,-\}$. Under a normal rotation, the phases of plus and minus insertions cancel in pairs. Invariance requires two charges of each sign. Choosing the two plus sites out of four leaves six assignments, of which Eq.~\eqref{eq:G} gives $G_{+--+}$.
\\

\noindent
To contract with Eq.~\eqref{eq:dkk-kernels-main}, denote the coefficients of $\delta_{12}\delta_{34}$, $\delta_{13}\delta_{24}$ and $\delta_{14}\delta_{23}$ inside the odd bracket by $P_1,P_2,P_3$, respectively. These symbols are local to this calculation and distinct from the Legendre polynomials of a real argument used on the sphere. The three polynomials in $z,\bar z$ are $P_1=1-z-\bar z$, $P_2=z+\bar z-|z|^2$, and $P_3=|z|^2-1$, so that $P_1+P_2+P_3=0$. In the two-dimensional normal space, define $e_\pm=(1,\pm\ii)/\sqrt2$. The tensor contraction uses the bilinear continuation of the real metric, so the circular components for $I,J\in\{1,2,3,4\}$ satisfy
\[
g^{\rm circ}_{q_Iq_J}=\sum_{i=1}^2(e_{q_I})^i(e_{q_J})^i,\qquad
e_+\cdot e_-=\tfrac12(1+1)=1,\qquad
e_\pm\cdot e_\pm=\tfrac12(1-1)=0 .
\]
No complex conjugation acts on the second vector. Consequently, $g^{\rm circ}_{+-}=g^{\rm circ}_{-+}=1$ and $g^{\rm circ}_{++}=g^{\rm circ}_{--}=0$. The circular metric is its own inverse. To obtain the same contraction directly, we invert the definition of $D_\pm$ and contract two Cartesian components,
\[
D_i=\sum_{q\in\{+,-\}}(e_{-q})^iD_q,\qquad
\sum_{i=1}^2(e_{-q})^i(e_{-q'})^i
=g^{\rm circ}_{-q,-q'}=g^{\rm circ}_{q,q'} .
\]
Here, $i=1,2$ labels a Cartesian component in the first equation, and $-q$ denotes the opposite sign of $q$. In the second equation, $q,q'$ each take either sign. For each Cartesian metric in a pairing, the sum therefore contributes one when the charges differ and zero when they agree. Taking one assignment from each charge-reversal pair gives
\begin{equation}
\begin{array}{c|ccc}
(q_1q_2q_3q_4)&P_1&P_2&P_3\\ \hline
++--&0&1&1\\
+-+-&1&0&1\\
+--+&1&1&0
\end{array}
\label{eq:circular-contraction-main}
\end{equation}
For the row $+--+$, the pairings $(12)(34)$ and $(13)(24)$ match opposite charges on both lines. The pairing $(14)(23)$ joins equal charges and contributes zero. The row therefore has weight $P_1+P_2=-P_3$. Thus, the three weights in the displayed order are $-P_1$, $-P_2$, and $-P_3$, respectively. Reversing every charge reverses four fermion propagators in each connected Wick cycle, so their four minus signs cancel and the reversed component has the same value. The complete contraction is therefore
\begin{equation}
-2\big[P_1G_{++--}+P_2G_{+-+-}+P_3G_{+--+}\big].
\label{eq:sm-wick-contract}
\end{equation}
In the even channel, each charge assignment has two nonzero metric pairings with unit weight. Summing over the reversed charges gives $4(G_{++--}+G_{+-+-}+G_{+--+})$ before crossing.
\\

\noindent
We already know $G_{+--+}$ for every $z$. To use it for the two other rows, relabel the sites and map their tangent coordinates $w$ so that the plus probes again sit at $\infty$ and $0$. This use of permutation symmetry and a change of coordinates is called crossing. For $G_{+-+-}$, the map $w\mapsto1-w$ sends the two plus insertions to infinity and zero, with $z'=1-z$. For $G_{++--}$, the map $w\mapsto(w-z)/(1-z)$ again sends the plus insertions to infinity and zero, now with $z'=z/(z-1)$. Under an affine map $w\mapsto aw+b$, with $a,b\in\mathbb C$ and $a\ne0$, four finite dimension-three tangent scalars give the factor $|a|^{12}$ when the original correlator is expressed in the new coordinates. Taking one point to infinity multiplies this by $\lim_{L\to+\infty}L^6/|aL+b|^6=|a|^{-6}$. The second map therefore contributes $|a|^6=v^{-3}$, where $v=|1-z|^2$. Both maps preserve tangent orientation, so the crossed correlator retains its complex phase. The resulting identities are
\begin{align}
G_{+-+-}(z)&=G_{+--+}(1-z),&
P_3(1-z)&=-P_2(z),\nonumber\\
G_{++--}(z)&=v^{-3}G_{+--+}\!\left(\frac{z}{z-1}\right),&
P_3\!\left(\frac{z}{z-1}\right)&=-\frac{P_1(z)}{v},\nonumber\\
d^2\!\left(\frac{z}{z-1}\right)&=v^{-2}d^2z,&
\mathcal B_{\mathrm{BW}}(1-z)&=-\mathcal B_{\mathrm{BW}}(z),\nonumber\\
\mathcal B_{\mathrm{BW}}\!\left(\frac{z}{z-1}\right)
&=-\mathcal B_{\mathrm{BW}}(z).
\label{eq:crossing-factors-main}
\end{align}
For clarity, set $\zeta=z/(z-1)$. The relations $\zeta-\bar\zeta=-(z-\bar z)/v$ and $|\zeta|^2=|z|^2/v$ follow by multiplying by the conjugate denominator. With $\mathcal B=\mathcal B_{\mathrm{BW}}$ in the next two displays, the second change of variables gives
\[
\begin{aligned}
&d^2z\,\mathcal B(z)P_1(z)G_{++--}(z)\\
&\quad=v^2d^2\zeta\,[-\mathcal B(\zeta)]
[-vP_3(\zeta)]\,v^{-3}G(\zeta)\\
&\quad=d^2\zeta\,\mathcal B(\zeta)P_3(\zeta)G(\zeta).
\end{aligned}
\]
The area measure, polynomial and correlator supply $v^2$, $v$ and $v^{-3}$, respectively. The minus sign of the polynomial cancels the sign of the Bloch--Wigner function. The three odd integrands therefore give identical integrals whenever the domain and regulator respect these relabelings. The overall multiplicity in the odd contraction is $(-2)\times3=-6$. For the even contraction, write $(z-\bar z)^2\bar D_{1111}=4\ii(z-\bar z)\mathcal B(z)$. Then, $z-\bar z=-v(\zeta-\bar\zeta)$ supplies the factor $-v$ that came from $P_1$ in the odd case. Explicitly,
\[
\begin{aligned}
&d^2z\,(z-\bar z)\mathcal B(z)G_{++--}(z)\\
&\quad=v^2d^2\zeta\,[-v(\zeta-\bar\zeta)]
[-\mathcal B(\zeta)]v^{-3}G(\zeta)\\
&\quad=d^2\zeta\,(\zeta-\bar\zeta)\mathcal B(\zeta)G(\zeta).
\end{aligned}
\]
For the other map $\zeta=1-z$, the area factor is one and both $z-\bar z$ and $\mathcal B(z)$ change sign. Thus, all three even integrals agree. Counting the two allowed metric pairings, the two simultaneous choices of charge orientation and the three representatives gives $2\times2\times3=12$.
\\

\noindent
The area factor can be derived using two real coordinates. The map $\zeta=z/(z-1)$ has derivative $d\zeta/dz=-1/(z-1)^2$. With $d\zeta/dz=a_0+\ii b_0$ for real $a_0,b_0$, its differential on the real plane has matrix $\left(\begin{smallmatrix}a_0&-b_0\\ b_0&a_0\end{smallmatrix}\right)$. The determinant, or factor multiplying area, is $a_0^2+b_0^2=|d\zeta/dz|^2=v^{-2}$. The two powers of $v$ in the inverse transformation are essential to cancel the correlator factor. The maps act on configurations with three distinct fixed points. Appendix~\ref{sec:all-collisions-main} treats the collisions that have no support in this frame.

\subsubsection{Regulating Three Collision Limits}
\label{app:regulating-three-collision-limits}

\noindent
A regulator temporarily suppresses the integrand near collisions. Two descriptions of the same four probes, related by a relabeling, must assign the same suppression to a given configuration. This requirement, called crossing invariance, guides the choice of regulator in Sec.~\ref{sec:body-charge-sums-and-collision-prescription}. Removing disks of equal coordinate radius around the three collision points generally violates it. For example, inversion maps the interior of a small circle about zero to the exterior of a large circle. Generally, it shifts the center of a circle about one. To preserve crossing, we multiply the integrand by a positive function raised to an adjustable power. We choose
\begin{align}
H(z)&=\frac{|z|\,|1-z|}
{(1+|z|^2+|1-z|^2)^{3/2}},\nonumber\\
\FP\int_{\mathbb C}\mathcal I(z)\,d^2z
&=\operatorname{CT}_{\eta=0}
\int_{\mathbb C}H(z)^\eta\mathcal I(z)\,d^2z.
\label{eq:finitepart-main}
\end{align}
The integral is over $z\in\mathbb C\setminus\{0,1\}$, with the endpoints $0,1,\infty$ understood as improper limits. We use $H^\eta=\exp(\eta\ln H)$ with $\eta\in\mathbb C$ and real $\ln H$ at every noncollision point. The function $\mathcal I(z)$ excludes the planar area measure
\[
d^2z=d(\operatorname{Re}z)\,d(\operatorname{Im}z).
\]
This endpoint regulator is distinct from the angular-mode regulator $\omega$ in Appendix~\ref{sec:flux-angular}. Each continuation is performed independently at fixed $\alpha$ before considering the zero-twist limit.
\\

\noindent
To extract the finite part $\FP$, we evaluate the integral where it converges and use analytic continuation in $\eta$ to reach a neighborhood of zero. The continued function is complex differentiable except at isolated poles. Near a pole, its expansion contains finitely many inverse powers in addition to the ordinary power series. We retain the constant term. If the continued integral has Laurent series $\sum_{k=-k_0}^\infty a_k\eta^k$ for $0<|\eta|<\eta_0$ with some $\eta_0>0$, finite integer $k_0\geq0$, and $k=-k_0,-k_0+1,\ldots$, then $\operatorname{CT}_{\eta=0}$ selects $a_0$.
\\

\noindent
As a simple example, the ordinary integral of $r^{\eta-\lambda-1}$ over $0<r<1$ for a fixed real $\lambda>0$ equals $1/(\eta-\lambda)$ for $\operatorname{Re}\eta>\lambda$. The continued function has a pole at $\eta=\lambda$ but is regular near zero, where
\[
\frac{1}{\eta-\lambda}
=-\frac{1}{\lambda}\sum_{k=0}^{\infty}
\left(\frac{\eta}{\lambda}\right)^k,
\qquad |\eta|<\lambda .
\]
Its finite part is $-1/\lambda$. To obtain the same answer with a lower cutoff $0<\epsilon<1$, integrate at $\eta=0$ from $\epsilon$ to one. This gives $(\epsilon^{-\lambda}-1)/\lambda$. Removing the divergent term $\epsilon^{-\lambda}/\lambda$ leaves $-1/\lambda$, even though the integrand is positive. Whenever the continued function is regular at zero, its finite part is its value there.
\\

\noindent
The prescription in Eq.~\eqref{eq:finitepart-main} fixes the moment of the separated correlator before any relabeling. The shape variation still determines the physical terms at exact coincidence. To see why crossing preserves our prescription, observe that
\[
H(1-z)=H\!\left(\frac{z}{z-1}\right)=H(z).
\]
Indeed, write $a=|z|$ and $b=|1-z|$. The map $z\mapsto1-z$ interchanges $a,b$, while $z\mapsto z/(z-1)$ replaces $(a,b)$ by $(a/b,1/b)$. Thus, $(1,a,b)$ changes only by a permutation and a common rescaling. The function $H$ is the product of these three entries divided by the cube of their Euclidean norm. It is positive away from $0,1,\infty$ and vanishes linearly in local coordinates at those points. The bounds below imply absolute convergence of the dilogarithmic moments for $\operatorname{Re}\eta>|s|$. A common sufficient domain for these moments and the more singular logarithmic integrals in Sec.~\ref{sec:contact-main} is $\operatorname{Re}\eta>2+|s|$. We first apply crossing in this domain and then continue to $\eta=0$.
\\

\noindent
After crossing reduces the calculation to a single charge ordering, angular integration isolates the harmonics that contribute. The angular harmonics $\cos(n\theta)$ and $\sin(n\theta)$ for integers $n\geq1$ are orthogonal, meaning that products of different harmonics average to zero over a circle. A regulator that depends on the angle can spoil this cancellation. We therefore show that a radial regulator preserves the finite part of the reduced odd integral. Put $r_<=\min(|z|,|z|^{-1})$ and $c=2^{-3/2}$. For $z=r\exp(\ii\theta)$ with $r\to0^+$ and $0\leq\theta<2\pi$, the two angle-dependent factors in Eq.~\eqref{eq:finitepart-main} are
\[
\begin{aligned}
|1-z|&=(1-2r\cos\theta+r^2)^{1/2}=1-r\cos\theta+O(r^2),\\
(1+r^2+|1-z|^2)^{-3/2}
&=c\big[1+\tfrac32r\cos\theta+O(r^2)\big].
\end{aligned}
\]
Multiplying them by $r$ gives the uniform expansion
{\tightaftersubstitution
\begin{equation}
H(z)=\frac{r}{2^{3/2}}
\left[1+\frac12r\cos\theta+O(r^2)\right].
\label{eq:regulator-endpoint-expansion}
\end{equation}}%
Inversion leaves $H$ fixed, so the same expansion holds at infinity with $r$ replaced by $1/r$ and $\theta$ by $-\theta$. In particular, $H=c r_<(1+O(r_<))$ at either end.
\\

\noindent
For fixed $s$ with $0<|s|<1$, the absolute radial density of the odd integrand in Eq.~\eqref{eq:project} is $O(r_<^{-1-|s|}(1+|\ln r_<|))$ per $dr_<\,d\theta$ at either end. At zero, this follows by multiplying the radial area factor $r$, the bounded polynomial $r^2-1$, the bound $O(r^{-3-|s|})$ on $G$, and the leading $O(r(1+|\ln r|))$ behavior of the dilogarithm in Eq.~\eqref{eq:BW-series-main}. At infinity, use $t=1/r$. In the same order, the four factors scale as $t^{-3}$, $t^{-2}$, $t^{3-|s|}$ and $t(1+|\ln t|)$ per $dt\,d\theta$. The powers again sum to $-1-|s|$. At the third endpoint $z=1$, the reduced correlator has a finite limit. This establishes the stated convergence domain for the odd moment.
\\

\noindent
The two regulators differ in their angular dependence and in their leading normalization $c^\eta$ at either end. We treat these effects separately. Denote the odd integral without its overall prefactor by $I_-^{H}(\eta)$ for the regulator $H^\eta$ and by $I_-^{\mathrm{rad}}(\eta)$ for $r_<^\eta$. Where both integrals converge, write
\[
I_-^{H}(\eta)=c^\eta I_-^{\mathrm{rad}}(\eta)+\eta \mathcal{E}_{\mathrm{reg}}(\eta).
\]
In the integral for $\mathcal{E}_{\mathrm{reg}}$, set $\ell(z)=\ln[H(z)/(c r_<)]$. Integrating the derivative of $\exp(t\eta\ell)$ over $0\leq t\leq1$ gives
\[
\frac{H^\eta-(c r_<)^\eta}{\eta}
=(c r_<)^\eta\,\ell(z)\int_0^1\exp\big[t\eta\ell(z)\big]\,dt .
\]
By Eq.~\eqref{eq:regulator-endpoint-expansion}, $\ell(z)=O(r_<)$ as $r_<\to0^+$. Consequently, the factor on the left is $O(r_<^{\operatorname{Re}\eta+1})$ at either end, uniformly for $\eta$ on compact sets, with its value at zero defined by continuity. Thus, the radial bound for $\mathcal{E}_{\mathrm{reg}}$ is integrable for $\operatorname{Re}\eta>|s|-1$.
\\

\noindent
Near $z=1$, set $\rho=|1-z|$ and take a disk with radius smaller than $1/2$. The reduced correlator is smooth, and the dilogarithm is bounded there. Since $H$ vanishes linearly while $r_<$ tends to one, the ratio $H/(c r_<)$ is bounded above and below by positive constants times $\rho$. On compact subsets of $\operatorname{Re}\eta>|s|-1$, the difference quotient, including the radial area factor, is bounded by a constant times
\[
\rho^{1+\min(0,\operatorname{Re}\eta)}(1+|\ln\rho|).
\]
Indeed, the integral over $t$ in the difference quotient involves powers $\rho^{t\operatorname{Re}\eta}$ with $0\leq t\leq1$. The smallest exponent occurs at one of the two endpoints. This bound is integrable at $\rho=0$ throughout the indicated half-plane. Differentiating with respect to $\eta$ introduces only powers of logarithms. With any fixed margin in the condition $\operatorname{Re}\eta>|s|-1$, these logarithms still give integrable estimates. Hence, $\mathcal{E}_{\mathrm{reg}}$ is holomorphic throughout this half-plane, in particular complex differentiable in a neighborhood of zero. Thus, $\eta\mathcal E_{\rm reg}(\eta)$ contributes no constant term.
\\

\noindent
It remains to decide whether the normalization $c^\eta$ changes the answer. A pole can combine with a positive power of $\eta$ to make a constant. For example, let $J(\eta)$ have at most a double pole, with coefficients $a_{-2},a_{-1},a_0$ of $\eta^{-2},\eta^{-1},1$, respectively. Multiplying by the Taylor series of $\exp(\eta\ln c)$ gives
\[
\operatorname{CT}_{\eta=0}\big[c^\eta J(\eta)\big]
=a_0+a_{-1}\ln c+\tfrac12 a_{-2}(\ln c)^2 .
\]
Thus, the value $c^0=1$ suffices only after possible pole contributions have been addressed. In Eq.~\eqref{eq:odd-regulated-radial-main} below, the radial integral is regular at zero for fixed $0<|s|<1$, so the two extra terms vanish. This proves equality of the two finite parts.
\\

\noindent
The possible poles also appear in the endpoint expansion. After extracting $r_<^\eta$, the difference of the two regulators starts with $\exp[-(3/2)\eta\ln 2]-1=O(\eta)$. Products with the kernel and the free correlator give radial integrals of $r_<^{\eta+n\pm s-1}(\ln r_<)^p$ for integers $n=0,1,2,\ldots$ and $p\in\{0,1\}$. Their simple or double poles at $\eta=-n\mp s$ miss zero for $0<|s|<1$. Hence, no pole cancels the explicit zero of the regulator difference. At $s=0$, the two shifted radial powers coincide. At the branch boundaries $s=\pm1$, a shifted power can also produce a pole at zero. The argument does not extend to those points. For the trivial defect, we take $s\to0$ through either sign of real twist after continuation at fixed nonzero twist.
\\

\noindent
The same reasoning tells us how much freedom we have in choosing the regulator. 
Let $g$ be a real crossing-invariant function smooth on the compactified cross-ratio plane, and replace $H$ by $H\exp(g)$. 
Crossing permutes $0,1,\infty$, so $g$ has the same endpoint value $g_0$ at all three points. 
At the two singular ends of the reduced integral, $g-g_0=O(r_<)$, and the factor $[\exp(\eta g)-\exp(\eta g_0)]/\eta$ gains the same power of $r_<$ as the difference quotient above. 
The integral of this difference quotient against $H^\eta\mathcal I$ is therefore regular at $\eta=0$ for fixed $0<|s|<1$. 
The remaining constant factor $\exp(\eta g_0)$ multiplies a function regular there, so it leaves the continued value unchanged. 
This comparison holds at the same fixed curved-source prescription.

\subsection{Odd Dilogarithmic Moment}
\label{sec:radial-cutoff}

\noindent
We can now evaluate the odd moment in two steps. The angular integral selects a single harmonic of the weight. The radial integral determines how much that harmonic contributes from each distance. Let $G_{i_1i_2i_3i_4}(z)$, with each $i_I\in\{1,2\}$ for $I=1,2,3,4$, denote the Cartesian connected correlator in the same ordered frame $(\infty,z,1,0)$. For either parity, the separated moment is
\[
M_\pm=\FP\int_{\mathbb C} d^2z\,
\sum_{i_1,\ldots,i_4=1}^{2}
\mu_\pm^{i_1i_2i_3i_4}(z,\bar z)\,
G_{i_1i_2i_3i_4}(z).
\]
Here, $\mu_\pm$ are the kernels of Eq.~\eqref{eq:dkk-kernels-main}. In the odd case, the contraction in Eq.~\eqref{eq:sm-wick-contract} and the relabelings in Eq.~\eqref{eq:crossing-factors-main} give
\begin{equation}
M_-=-\frac{\pi^2}{16}\FP\int_{\mathbb C}d^2z\,
4\ii\mathcal B_{\mathrm{BW}}(z)(|z|^2-1)G(z).
\label{eq:project}
\end{equation}
The prefactor is $-6$ times $\pi^2/96$, including the circular-index sum and crossing multiplicity. For $0<r<1$, the convergent series $\operatorname{Li}_2(z)=\sum_{n=1}^\infty z^n/n^2$ and $\ln(1-z)=-\sum_{n=1}^\infty z^n/n$ give
\begin{equation}
\mathcal B_{\mathrm{BW}}(r,\theta)
=\sum_{n=1}^\infty r_<^n
\left(\frac1{n^2}-\frac{\ln r_<}{n}\right)\sin(n\theta),
\qquad r_<=\min(r,r^{-1}),
\label{eq:BW-series-main}
\end{equation}
where $n=1,2,\ldots$. The same expression for $r>1$ follows from $\mathcal B_{\mathrm{BW}}(1/z)=-\mathcal B_{\mathrm{BW}}(z)$ together with the sign change of $\sin(n\theta)$ under $\theta\mapsto-\theta$. In fact, the series converges absolutely and uniformly even as $r\to1$ from either side. Put $q=-n\ln r_<\geq0$. The coefficient of $\sin(n\theta)$ is $(1+q)\exp(-q)/n^2$, which is at most $1/n^2$. Thus, at every fixed radius, the series can be integrated term by term in angle, including the limiting value at the collision angle. Radial integration still requires a separate convergence argument because $G$ grows near zero.
\\

\noindent
For the angular projection below, use $r_<^\eta$ after crossing reduction and before continuation to zero. Its independence of $\theta$ makes Fourier orthogonality exact in the convergent half-plane $\operatorname{Re}\eta>|\operatorname{Re}s|$. The original factor $H^\eta$ mixes harmonics at nonzero $\eta$, so equality is needed only for the continued constant terms. For positive integers $n$ and $m$, twice the product of the sine functions is $\cos((n-m)\theta)-\cos((n+m)\theta)$. Each cosine integrates to zero over a period unless its frequency vanishes. With the Kronecker symbol $\delta_{nm}$ equal to one for $n=m$ and zero otherwise, this gives
\begin{equation}
\int_0^{2\pi}\sin(n\theta)\sin(m\theta)\,d\theta
=\pi\delta_{nm},\qquad n,m=1,2,3,\ldots .
\end{equation}
Thus, only the first sine harmonic overlaps the imaginary part of Eq.~\eqref{eq:G-real-imag-main}. In particular, $\int_0^{2\pi}\mathcal B_{\mathrm{BW}}\sin\theta\,d\theta=\pi r_<(1-\ln r_<)$, while the cosine overlap is zero. In the product $4\ii\mathcal B_{\mathrm{BW}}G$, the imaginary term of $G$ carries the factor $-\ii C^2r^{-3}(r^s-r^{-s})\sin\theta$. The two factors of $\ii$ therefore give a positive coefficient $4C^2$ after the minus sign is included. If $I_-$ denotes the integral in Eq.~\eqref{eq:project} without its prefactor, this gives
{\tightaftersubstitution
\begin{equation}
I_-=4\pi C^2\FP\int_0^\infty
dr\,r^{-2}(r^2-1)(r^s-r^{-s})r_<(1-\ln r_<).
\end{equation}}%
The substitution $r\mapsto1/r$ maps the outer region $1<r<\infty$ to $0<r<1$. In detail, let $t=1/r$ and reverse the transformed limits. In the measure, the three factors combine as
\[
\frac{dt}{t^2}\,t^2(t^{-2}-1)(t^{-s}-t^s)
=dt\,t^{-2}(t^2-1)(t^s-t^{-s}) .
\]
The angular coefficient $r_<(1-\ln r_<)$ and the regulator are unchanged by this substitution. Thus, the two radial intervals contribute equally. We call this change of variables folding the radial integral. After folding, both collision limits at zero and infinity enter at the lower endpoint. Keeping a common regulator for the two powers of $r$ as specified below, we find
\begin{equation}
\begin{aligned}
I_-&=8\pi C^2\big[F(s)-F(-s)\big],\\
F(s)&=\int_0^1dr\,(r-r^{-1})r^s(1-\ln r)\\
&=\frac1{2+s}+\frac1{(2+s)^2}-\frac1s-\frac1{s^2}.
\end{aligned}
\label{eq:F-main}
\end{equation}
The defining integral of $F(s)$ converges for $\operatorname{Re}s>0$ and defines its other values by analytic continuation. These integrals are Mellin transforms, which weight a function by a power of its radial variable. Splitting at $r=1$ separates the two endpoints. Differentiating the elementary power integral gives
\begin{equation}
\int_0^1r^{\lambda-1}(\ln r)^p\,dr
=\frac{d^p}{d\lambda^p}\frac1\lambda
=\frac{(-1)^p p!}{\lambda^{p+1}},
\qquad \operatorname{Re}\lambda>0,\quad p=0,1,2,\ldots .
\label{eq:mellin-elementary}
\end{equation}
To justify differentiation in this identity, set $u=-\ln r$, so $dr/r=-du$. The endpoints $r\to0^+$ and $r=1$ correspond to $u\to+\infty$ and $u=0$. Thus,
\[
\int_0^1 r^{\lambda-1}(\ln r)^p\,dr
=(-1)^p\int_0^\infty u^p\exp(-\lambda u)\,du .
\]
On any region $\operatorname{Re}\lambda\geq\delta>0$, the integrand is bounded in absolute value by $u^p\exp(-\delta u)$, which has a finite integral. This permits differentiation under the integral. Here, $p!=\prod_{j=1}^{p}j$ for positive integers $p$, with the empty product $0!=1$. The rational function on the right gives the meromorphic continuation, an extension analytic except at poles. A logarithm raises the order of a pole without moving it. Taking $p=0,1$ with $\lambda=2+s,s$ gives the four terms in Eq.~\eqref{eq:F-main}.
\\

\noindent
The integral for $F(s)$ requires $\operatorname{Re}s>0$, while the one for $F(-s)$ requires $\operatorname{Re}s<0$. No value of $s$ meets both conditions. Multiplication by $r^\eta$ on the folded interval adds $\eta$ to each exponent, so both integrals converge together for sufficiently large $\operatorname{Re}\eta$. This gives
\begin{align}
I_-^{\mathrm{rad}}(\eta)
&=8\pi C^2\big[F(s+\eta)-F(-s+\eta)\big],
\qquad \operatorname{Re}\eta>|\operatorname{Re}s|,\nonumber\\
I_-&=\operatorname{CT}_{\eta=0}I_-^{H}(\eta)
=\operatorname{CT}_{\eta=0}I_-^{\mathrm{rad}}(\eta).
\label{eq:odd-regulated-radial-main}
\end{align}
Both terms in the first line are ordinary convergent integrals in the displayed half-plane. Their difference is a rational function whose possible poles are $\eta=\pm s$ and $\eta=-2\pm s$. Its continuation around these poles is single-valued and fixes a unique value at $\eta=0$, with no independent finite subtraction constant. For fixed $0<|s|<1$, no pole lies at zero, so the constant term is its value there, giving
{\tightaftersubstitution
\[
F(s)-F(-s)
=-\frac2s-\frac{2s}{4-s^2}-\frac{8s}{(4-s^2)^2}
=-\frac{32}{s(4-s^2)^2}.
\]}%
In the first equality, the double poles $-1/s^2$ and $1/(-s)^2$ cancel. The fractions from $1/(2\pm s)$ differ by $-2s/(4-s^2)$, and those from $1/(2\pm s)^2$ differ by $-8s/(4-s^2)^2$. With common denominator $s(4-s^2)^2$, the numerator becomes
\[
-2(4-s^2)^2-2s^2(4-s^2)-8s^2=-32.
\]
It follows that $I_-=-256\pi C^2/[s(4-s^2)^2]$. Substitution into $M_-=-(\pi^2/16)I_-$ yields
\begin{equation}
M_-=\frac{16\pi^3C^2}{s(4-s^2)^2}
=\frac{2\alpha^3}{\pi}.
\label{eq:odd-moment-main}
\end{equation}
To see the power of the twist directly, use $C=s^2(4-s^2)/(8\pi^2)$ from Eq.~\eqref{eq:C}. Squaring $C$ gives four powers of $s$ and cancels the factor $(4-s^2)^2$ in the denominator. The radial integral supplies $1/s$, leaving $M_-=s^3/(4\pi)=2\alpha^3/\pi$. This calculation determines the finite part from separated data. Identifying it with the full geometric coefficient $a_-$ for the standard smooth-flux coupling requires a separate analysis of which contact terms survive the measurement, given in Appendix~\ref{sec:all-collisions-main}.

\subsubsection{Radial Cutoff and Endpoint Subtraction}
\label{app:radial-cutoff-and-endpoint-subtraction}

\noindent
Suppose the probes resolve only configurations in the annulus $\epsilon<|z|<1/\epsilon$, with $0<\epsilon<1$. Folding the annulus imposes a lower radial cutoff $\epsilon$. To recover the finite part as $\epsilon\to0^+$, hold $s$ real and fixed with $0<|s|<1$. The $-1/r$ term in the folded integrand produces the powers $r^{s-1}$ and $r^{-s-1}$, each multiplied by $1-\ln r$. For $0<s<1$, the first exponent exceeds $-1$ and the second lies below $-1$. The logarithm leaves this integrability test unchanged, so only the second term gives a divergent integral at the origin. For $-1<s<0$, the roles reverse.
\\

\noindent
Why include both terms in the subtraction? At finite $\epsilon$, the cutoff also omits the integral of the convergent term over $0<r<\epsilon$. This integral tends to zero as $\epsilon\to0^+$, but restoring it improves the accuracy at finite cutoff. Treating both powers together also makes the change of sign under $s\mapsto-s$ explicit. With the logarithmic factors included, the subtraction reads
\begin{align}
F(s)-F(-s)
=\lim_{\epsilon\to0^+}\Bigg\{&
\int_\epsilon^1dr\,(r-r^{-1})(r^s-r^{-s})(1-\ln r)
\nonumber\\
&-\epsilon^s\left[\frac{1-\ln\epsilon}{s}+\frac1{s^2}\right]
+\epsilon^{-s}\left[-\frac{1-\ln\epsilon}{s}+\frac1{s^2}\right]
\Bigg\}.
\label{eq:odd-cutoff-main}
\end{align}
To see the signs and the size of the remainder, define the primitive for $0<r\leq1$ and complex $t\ne0$ by
\begin{equation}
\mathcal Q_t(r)=r^t\left[\frac{1-\ln r}{t}+\frac1{t^2}\right],
\qquad
\frac{d\mathcal Q_t(r)}{dr}=r^{t-1}(1-\ln r).
\label{eq:cutoff-primitive}
\end{equation}
The four powers in the folded integrand give the primitive $\mathcal Q_{2+s}-\mathcal Q_s-\mathcal Q_{2-s}+\mathcal Q_{-s}$. Hence, for $0<\epsilon<1$, the subtracted cutoff integral is exactly
\begin{align}
&\int_\epsilon^1dr\,(r-r^{-1})(r^s-r^{-s})(1-\ln r)
-\mathcal Q_s(\epsilon)+\mathcal Q_{-s}(\epsilon)
\nonumber\\
&\hspace{12mm}=F(s)-F(-s)
+\mathcal Q_{2-s}(\epsilon)-\mathcal Q_{2+s}(\epsilon).
\label{eq:cutoff-remainder}
\end{align}
The combination $-\mathcal Q_s(\epsilon)+\mathcal Q_{-s}(\epsilon)$ cancels the lower endpoint contributions of both powers. For fixed real $0<|s|<1$, the smaller of the two remaining exponents $2-s$ and $2+s$ is $2-|s|$. Thus, the two remainder terms vanish as $O(\epsilon^{2-|s|}(1+|\ln\epsilon|))$. For $0<s<1$, the leading term of the unsubtracted integral is $-\mathcal Q_{-s}(\epsilon)=\epsilon^{-s}[(1-\ln\epsilon)/s-1/s^2]$. Multiplication by $\epsilon^s/\ln(1/\epsilon)$ therefore gives $1/s$ as $\epsilon\to0^+$ with $s$ held fixed. Replacing $s$ by $-s$ reverses the sign of the folded integrand.
\\

\noindent
The endpoint terms can alternatively be integrated by continuation. The remaining integral is ordinarily convergent for $|\operatorname{Re}s|<2$, and the two continued endpoint integrals combine to $-2/s$ after their double poles cancel. Hence,
\begin{equation}
F(s)-F(-s)
=\int_0^1dr\,r(r^s-r^{-s})(1-\ln r)-\frac{2}{s}.
\label{eq:odd-subtraction-main}
\end{equation}
For $0<s<1$, the integral in Eq.~\eqref{eq:odd-cutoff-main} is positive at every finite cutoff and diverges as the cutoff tends to zero. The subtractions leave a negative constant, just as in the power integral after Eq.~\eqref{eq:finitepart-main}. The overall prefactor of the moment is negative, so this constant gives a positive $M_-$. To see the pole directly, the two powers from $-1/r$ contribute
\[
-\left(\frac{1}{s}+\frac{1}{s^2}\right)
+\left(\frac{1}{-s}+\frac{1}{(-s)^2}\right)
=-\frac{2}{s}.
\]
The double poles are even under $s\mapsto-s$ and cancel in the difference. The surviving simple pole supplies the endpoint contribution responsible for the cubic small-twist result.
\\

\noindent
The annulus is convenient once we have reduced the integral to a single charge ordering. If we apply the cutoff to each ordering separately, we need a region preserved by crossing. For sufficiently small positive $\epsilon$, retain $\mathcal D_\epsilon=\{z\in\mathbb C\setminus\{0,1\}:H(z)>2^{-3/2}\epsilon\}$ and call the resulting odd moment $M_-^{H,\epsilon}$, including the original kernel normalization. Both crossing maps preserve this domain, so Eq.~\eqref{eq:crossing-factors-main} gives exactly the reduced integral in Eq.~\eqref{eq:project} over $\mathcal D_\epsilon$ at each cutoff. As $\epsilon\to0^+$ at fixed real $0<|s|<1$, the measured integral and the explicit endpoint subtraction give
\[
M_-^{H,\epsilon}
+\frac{\pi^3 C^2}{2}
[\mathcal Q_s(\epsilon)-\mathcal Q_{-s}(\epsilon)]
= M_-+O_s\!\left(C^2\epsilon^{1-|s|}(1+|\ln\epsilon|)\right).
\]
Here, the constant in the error bound can depend on $s$. The signs follow by multiplying the bracket in Eq.~\eqref{eq:odd-cutoff-main} by the folded moment prefactor $-\pi^3C^2/2$. This construction uses the same excisions in all three charge orderings.
\\

\noindent
To see how the cutoff changes with direction, let $r_\epsilon(\theta)$ be the small positive radius solving $H(r_\epsilon\exp(\ii\theta))=c\epsilon$. By Eq.~\eqref{eq:regulator-endpoint-expansion}, the radial derivative of $H$ at zero is $c>0$, so a unique small solution exists for each angle. Substitution of $r_\epsilon=\epsilon+a(\theta)\epsilon^2+O(\epsilon^3)$ gives
\[
\epsilon=\epsilon+\big[a(\theta)+\tfrac12\cos\theta\big]\epsilon^2
+O(\epsilon^3).
\]
Thus, $r_\epsilon(\theta)=\epsilon-\tfrac12\epsilon^2\cos\theta+O(\epsilon^3)$ uniformly in angle. Inversion gives the same result in the coordinate $1/z$ near infinity. Replacing either boundary by the circle of radius $\epsilon$ moves a radial interval of width $O(\epsilon^2)$ on which the absolute density per $dr\,d\theta$ is $O_s(C^2\epsilon^{-1-|s|}(1+|\ln\epsilon|))$. The omitted neighborhood of $z=1$ has area $O(\epsilon^2)$ and the reduced integrand there is bounded. On the compact complement of these three neighborhoods, $H$ stays positive, so the cutoff eventually retains every point there. The absolute estimate for the difference from the annular cutoff is therefore $O_s(C^2\epsilon^{1-|s|}(1+|\ln\epsilon|))$. After subtracting the endpoint primitives, the annular remainder in Eq.~\eqref{eq:cutoff-remainder} is already of order $C^2\epsilon^{2-|s|}(1+|\ln\epsilon|)$ in the moment.
\\

\noindent
The absolute estimate counts every shift of the boundary as an error of the same sign. In the integral itself, the shifts partly cancel, improving the bound by one power of $\epsilon$. To leading order, the boundary moves inward on one side by the same amount it moves outward on the other. The leading angular weight $\sin^2\theta$ is identical on those sides. To compute the surviving correction, write $x=\cos\theta$ and expand the defining equation one order further,
\[
\begin{aligned}
\frac{H(z)}{c}
&=r\frac{(1-2rx+r^2)^{1/2}}{(1-rx+r^2)^{3/2}}
=r+\frac{x}{2}r^2-\left(1+\frac{x^2}{8}\right)r^3+O(r^4),\\
\delta(\theta)&=r_\epsilon(\theta)-\epsilon
=-\frac{x}{2}\epsilon^2+
\left(1+\frac{5x^2}{8}\right)\epsilon^3+O(\epsilon^4).
\end{aligned}
\]
In the second line, the term $xr^2/2$ contributes $-x^2\epsilon^3/2$ on substituting the quadratic approximation to $r_\epsilon$. Canceling this term and the explicit cubic term gives $1+5x^2/8$.
\\

\noindent
For comparison, denote the odd moment restricted to the annulus $\epsilon<|z|<1/\epsilon$ in the reduced integral of Eq.~\eqref{eq:project} by $M_-^{(\epsilon)}$. Both regions are invariant under conjugation, so the imaginary part of the integrand integrates to zero. Under $z\mapsto1/\bar z$, the polar angle is unchanged, and the two ends contribute equally. Including this factor of two, the real density per $dr\,d\theta$ for $0<r<1$ is
\[
\begin{aligned}
\mathcal I_{\rm fold}(r,\theta)
&=\frac{\pi^2C^2}{2}\big[\mathcal U_s(r,\theta)-\mathcal U_{-s}(r,\theta)\big],\\
\mathcal U_p(r,\theta)&=(1-r^2)r^{p-2}\sin\theta\,\mathcal B_{\mathrm{BW}}(r,\theta),
\qquad p\in\{s,-s\}.
\end{aligned}
\]
In fact, the factor $-\pi^2/16$ in Eq.~\eqref{eq:project} multiplies $4\ii$ from the kernel and $-\ii C^2$ from the odd part of $G$. Folding doubles the result, and changing $r^2-1$ to $1-r^2$ absorbs the minus sign. Put $L_r=1-\ln r$. The first two harmonics of Eq.~\eqref{eq:BW-series-main} give
\[
\mathcal U_p(r,\theta)=r^{p-1}\sin^2\theta
\big[L_r+r x(L_r-\tfrac12)\big]+O_s(r^{p+1}L_r).
\]
Indeed, the second harmonic has coefficient $r^2(1/4-\ln r/2)$, and $\sin(2\theta)=2x\sin\theta$. The sum of all higher harmonics in the dilogarithm is bounded by a constant times $r^3L_r$ near zero, uniformly in angle.
\\

\noindent
Set $L_\epsilon=1-\ln\epsilon$, the value of $L_r$ at $r=\epsilon$. To compare the two domains, integrate the density over the signed interval from $\epsilon$ to $\epsilon+\delta(\theta)$. A negative $\delta(\theta)$ reverses the integration limits, so the sign records whether the domain gains or loses area. For the first harmonic, we keep both its value at $\epsilon$ and its linear change across the interval. The second harmonic already carries an extra power of $r$, so its value at $\epsilon$ suffices. This gives
\[
\begin{aligned}
&\int_\epsilon^{\epsilon+\delta(\theta)}\mathcal U_p(r,\theta)\,dr\\
&\quad=\sin^2\theta\left\{
\delta(\theta)\epsilon^{p-1}L_\epsilon
+\delta(\theta)x\epsilon^p(L_\epsilon-\tfrac12)\right.\\
&\qquad\left.+
\frac{\delta(\theta)^2}{2}\epsilon^{p-2}
[(p-1)L_\epsilon-1]\right\}
+O_s(\epsilon^{p+3}L_\epsilon).
\end{aligned}
\]
For example, the second derivative of $r^{p-1}L_r$ on this short interval is $O_s(\epsilon^{p-3}L_\epsilon)$. Multiplying by $|\delta(\theta)|^3=O(\epsilon^6)$ gives the displayed error. The term of order $\epsilon^{p+1}L_\epsilon$ integrates to zero because $\int_0^{2\pi}\sin^2\theta\cos\theta\,d\theta=0$. At order $\epsilon^{p+2}$, substituting the expansion of $\delta(\theta)$ leaves a coefficient proportional to $\sin^2\theta$. Dividing out this common angular factor gives the sum
\[
\begin{aligned}
&\left(1+\frac{5x^2}{8}\right)L_\epsilon
-\frac{x^2}{2}(L_\epsilon-\tfrac12)
+\frac{x^2}{8}[(p-1)L_\epsilon-1]\\
&\qquad=L_\epsilon+\frac{x^2}{8}(pL_\epsilon+1).
\end{aligned}
\]
Since $\int_0^{2\pi}\sin^2\theta\,d\theta=\pi$ and $\int_0^{2\pi}\sin^2\theta\cos^2\theta\,d\theta=\pi/4$, define
\[
T_p(\epsilon)=\epsilon^{2+p}
\left[\left(1+\frac{p}{32}\right)L_\epsilon+\frac1{32}\right],
\qquad p\in\{s,-s\}.
\]
The integrated interval contributes $\pi T_p(\epsilon)$ at the retained order. The crossing-invariant domain removes this signed interval from the annulus. Near $z=1$, its additional excision contributes only $O_s(C^2\epsilon^3)$ because $|z|^2-1=O(\epsilon)$ there and the other two factors are bounded. Thus, for fixed real $0<|s|<1$ as $\epsilon\to0^+$,
\begin{equation}
\begin{aligned}
M_-^{H,\epsilon}-M_-^{(\epsilon)}
&=\frac{\pi^3 C^2}{2}
[T_{-s}(\epsilon)-T_s(\epsilon)]\\
&\quad+O_s\big(C^2\epsilon^{3-|s|}L_\epsilon\big).
\end{aligned}
\label{eq:odd-cutoff-boundary-shift}
\end{equation}
For $s>0$, the term with exponent $2-s$ dominates the difference at sufficiently small $\epsilon$ and has a positive coefficient. For $s<0$, the sign reverses. The cancellation of the preceding order requires the angular average and would be missed by taking absolute values before integration.
\\

\noindent
To use this result at a finite cutoff, set $A_C=\pi^3C^2/2$ and keep the arguments $\epsilon$ of $\mathcal Q_p$ and $T_p$ implicit in the next display. Multiplying Eq.~\eqref{eq:cutoff-remainder} by $-A_C$ and adding the change of domain yields
\[
\begin{aligned}
M_-^{H,\epsilon}+A_C(\mathcal Q_s-\mathcal Q_{-s})
&= M_-+A_C\big[T_{-s}-T_s-\mathcal Q_{2-s}+\mathcal Q_{2+s}\big]\\
&\quad+O_s(C^2\epsilon^{3-|s|}L_\epsilon).
\end{aligned}
\]
With only the singular endpoint terms subtracted, both cutoffs therefore recover $M_-$ with error $O_s(C^2\epsilon^{2-|s|}L_\epsilon)$. Subtracting the known bracket on the right improves the accuracy of the crossing-invariant measurement by another power of $\epsilon$. The estimates hold for each fixed $0<|s|<1$. A simultaneous limit of weak twist and improving resolution requires separate analysis.

\subsubsection{Weak Twist and Finite Resolution}
\label{app:weak-twist-and-finite-resolution}

\noindent
The different powers of the twist in Sec.~\ref{sec:body-odd-moment-and-order-of-limits} reflect two orders of limits. The radial functions depend on $s\ln r$, which can grow large near a collision even at very small twist. To distinguish the fifth-order signal at fixed positions from the third-order integrated response, we first hold all four positions fixed and form the part that changes sign under tangent reflection,
\begin{align}
G_{\mathrm{odd}}(z)
&\equiv\frac{G(z)-G(\bar z)}2
=-2\ii C^2r^{-3}\sinh(s\ln r)\sin\theta\nonumber\\
&=-\frac{16\ii\alpha^5}{\pi^4r^3}\ln r\sin\theta
+O(\alpha^7),\qquad \alpha\to0\text{ at fixed }z.
\label{eq:pointwise-small-twist-main}
\end{align}
The leading powers follow separately from
\[
C^2=\frac{4\alpha^4}{\pi^4}(1-\alpha^2)^2,\qquad
\sinh(s\ln r)=2\alpha\ln r+O\!\left(\alpha^3|\ln r|^3\right)
\]
at fixed $r>0$ as $\alpha\to0$ through either sign. At separated points on the real axis or on $|z|=1$, the odd part vanishes exactly. Everywhere else, the product $\ln r\sin\theta$ is nonzero. On any fixed compact set away from the collisions, $\ln r$ stays bounded. We can therefore choose one error bound for the expansion throughout that set. The full integral also includes $r\leq\exp(-1/|s|)$ and $r\geq\exp(1/|s|)$, where $|s\ln r|\geq1$. A bound valid at fixed positions cannot justify termwise integration over these regions.
\\

\noindent
The same effect appears in the regulated formula. For fixed $\operatorname{Re}\eta>0$, expanding at small real $s$ gives $F(\eta+s)-F(\eta-s)=2sF'(\eta)+O(s^3)$, where the prime denotes differentiation. If we first continue to $\eta=0$ at fixed $s\ne0$, we obtain the endpoint pole $-2/s$ in Eq.~\eqref{eq:odd-subtraction-main}.
\\

\noindent
The order of the limits can be seen directly in the two singular terms of $F$. Write $F(\lambda)=F_{\rm reg}(\lambda)-1/\lambda-1/\lambda^2$, with $F_{\rm reg}(\lambda)=1/(2+\lambda)+1/(2+\lambda)^2$. The singular part of the regulated difference is
\[
\left(-\frac{1}{\eta+s}+\frac{1}{\eta-s}\right)
+\left(-\frac{1}{(\eta+s)^2}+\frac{1}{(\eta-s)^2}\right)
=\frac{2s}{\eta^2-s^2}+\frac{4\eta s}{(\eta^2-s^2)^2}.
\]
For fixed $\eta\ne0$, the Taylor series of this expression about $s=0$ converges for $|s|<|\eta|$. Each coefficient in that series has only negative powers of $\eta$, so its constant term at $\eta=0$ vanishes. Expanding the two geometric denominators gives the full series
\[
\sum_{k=0}^{\infty}\left[
\frac{2}{\eta^{2k+2}}+\frac{4(k+1)}{\eta^{2k+3}}\right]s^{2k+1},
\qquad |s|<|\eta|.
\]
At fixed $s\ne0$, the constant term at $\eta=0$ of the unexpanded rational expression is $-2/s$. In the rational expression, the second term vanishes with the regulator at fixed nonzero twist. The first term survives because its denominator then contains the square of the twist. At the same time, its numerator contains only one power. The interval of validity of the small-$s$ expansion shrinks to zero as the regulator is removed. This explains why integrating a fixed-order expansion of the separated answer misses the leading anomaly.
\\

\noindent
To display the effect on an observable, define
\[
\mathcal M(s,\eta)=-\frac{\pi^3 C^2}{2}
\big[F(\eta+s)-F(\eta-s)\big],\qquad
C=\frac{s^2(4-s^2)}{8\pi^2}.
\]
This is the regulated odd moment after reduction to the radial integral. Both procedures give zero at zero twist, so we divide by $s^3$ to ask which procedure recovers the cubic coefficient. For fixed nonzero $s$ on the regular branch, Eq.~\eqref{eq:odd-moment-main} gives the first line below. For fixed real $\eta>0$ and $|s|<\eta$, the difference of the two $F$ terms is $O(s)$ and $C^2=O(s^4)$, giving the second line,
\[
\begin{aligned}
\lim_{s\to0}\operatorname{CT}_{\eta=0}
\frac{\mathcal M(s,\eta)}{s^3}&=\frac{1}{4\pi},\\
\operatorname{CT}_{\eta=0}\left[
\lim_{s\to0}\frac{\mathcal M(s,\eta)}{s^3}\right]&=0 .
\end{aligned}
\]
In both lines, $s$ tends to zero through nonzero real twists. In the second line, the inner limit is identically zero for positive $\eta$ and continues as the zero function. The missing coefficient arises entirely from the two poles approaching the origin as $s\to0$.
\\

\noindent
To interpret these limits in a measurement, consider the annular moment $M_-^{(\epsilon)}$ before subtraction. Take $0<s=2\alpha<1$ and $0<\epsilon<1$. In the folded integral of Eq.~\eqref{eq:odd-cutoff-main}, set $u=-\ln r$ and $L=\ln(1/\epsilon)$. The product $x=sL$ is the largest value of $|s\ln r|$ accessible at this resolution. With the normalization of Eq.~\eqref{eq:odd-moment-main}, we obtain
\begin{align}
-\frac{M_-^{(\epsilon)}}{\pi^3C^2}
&=\int_0^L(1-\exp(-2u))(1+u)\sinh(su)\,du\nonumber\\
&=\frac{x\cosh x-\sinh x}{s^2}
+\frac{\cosh x-1}{s}-B(s,L),\nonumber\\
B(s,L)&=\int_0^L\exp(-2u)(1+u)\sinh(su)\,du .
\label{eq:finite-resolution-weyl}
\end{align}
To obtain the second line, separate the factor $1-\exp(-2u)$ into its two terms. The first leads to the ordinary integrals
\[
\begin{aligned}
\int_0^L \sinh(su)\,du&=\frac{\cosh x-1}{s},\\
\int_0^L u\sinh(su)\,du
&=\frac{L\cosh(sL)}{s}-\frac1s\int_0^L\cosh(su)\,du
=\frac{x\cosh x-\sinh x}{s^2}.
\end{aligned}
\]
The second line follows by integrating by parts. For the exponentially damped term, we need only a uniform estimate. For $u\geq0$, integrating $\cosh v\leq\exp(su)$ over $0\leq v\leq su$ gives $0\leq\sinh(su)\leq su\exp(su)$. Since $2-s>1$, we obtain
\[
0\leq B(s,L)\leq s\int_0^\infty u(1+u)\exp(-u)\,du=3s
\qquad (0<s<1).
\]
This bound is independent of the cutoff. As $s\to0^+$ at fixed $L>0$, the integrand in the first line of Eq.~\eqref{eq:finite-resolution-weyl} is of order $s$ on a bounded interval. Since $C^2/s^4\to1/(4\pi^4)$, we obtain $M_-^{(\epsilon)}=O(s^5)$, as for the separated correlator.
\\

\noindent
To see what happens when the resolution varies with the twist, first let $L=x/s$ with $x>0$ fixed. The term proportional to $s^{-2}$ dominates the $s^{-1}$ term and the bounded remainder. Hence,
\[
\lim_{s\to0^+}\frac{M_-^{(\exp(-x/s))}}{s^2}
=-\frac{x\cosh x-\sinh x}{4\pi}.
\]
A slower increase of $L$ can reproduce cubic scaling with a cutoff-dependent coefficient. Take $L=\ell s^{-2/3}$ with fixed $\ell>0$, so $x=\ell s^{1/3}$. The expansions $x\cosh x-\sinh x=x^3/3+O(x^5)$ and $\cosh x-1=x^2/2+O(x^4)$ give
\[
-\frac{M_-^{(\epsilon)}}{\pi^3C^2}
=\frac{\ell^3}{3s}+O_\ell(s^{-1/3}),
\qquad
\lim_{s\to0^+}\frac{M_-^{(\exp(-\ell s^{-2/3}))}}{M_-}
=-\frac{\ell^3}{3},
\]
where the second relation uses $M_-=s^3/(4\pi)$. In this example, the unsubtracted result scales as the cube of the twist. Yet, its coefficient depends on $\ell$ and its sign is opposite to the anomaly. To recover the anomaly coefficient, the endpoint subtraction is essential. Reversing $s$ reverses both moments at the same cutoff.
\\

\noindent
Could a different weight recover the cubic response using only well-separated probes? Consider a weighted sum of values or derivatives of the odd correlator with weights and positions independent of the twist. Such a linear measurement cannot recover the cubic coefficient for all small twists if the probes stay a fixed distance from all collisions. Let $K$ be a compact subset of the cross-ratio plane away from $0,1,\infty$, and let $\mathscr L$ be a fixed linear test supported in $K$ that is continuous on smooth correlators. Such a test is a finite-order distribution, so its action is bounded by a constant times the maximum of finitely many coordinate derivatives on a compact neighborhood of $K$. On that neighborhood, $r$ stays bounded and bounded away from zero. Differentiating Eq.~\eqref{eq:G-real-imag-main} any fixed number of times therefore preserves the $O(|\alpha|^5)$ estimate for $G_{\mathrm{odd}}$, since $C^2=O(\alpha^4)$ and the differentiated odd factor still carries one power of $\alpha$. Thus, $\mathscr L[G_{\mathrm{odd}}]=O(|\alpha|^5)$ cannot yield the cubic response $a_-=2\alpha^3/\pi$ for all small twists. Indeed, dividing the measured value by $\alpha^3$ yields a quantity that tends to zero as $\alpha\to0$, whereas dividing the anomaly by $\alpha^3$ gives $2/\pi$.
\\

\noindent
This obstruction persists at fixed $\kappa=0$. Three axial Dirac pairs with twists $(t,t,-2t)$ give $\mathscr L[G_{\mathrm{odd}}]=O(|t|^5)$ and $a_-=-24t^3/\pi$ for $|t|<1/4$. Indeed, the linear combination $t+t-2t$ vanishes, while Eq.~\eqref{eq:axial-main} gives $(4/\pi)[t^3+t^3+(-2t)^3]=-24t^3/\pi$. The restriction to linear measurements is essential. For one Weyl field at nonzero twist, the phase ratio in Eq.~\eqref{eq:single-weyl-phase} divides the imaginary part by the real part. Both carry the same factor $C^2$, which cancels in the ratio. Inverting the ratio gives the signed twist, which we can then cube. At zero twist, both parts vanish, and the ratio is undefined. Reconstructing the free spectrum in Appendix~\ref{sec:spectrum-main} likewise uses nonlinear operations on separated data.
\\

\noindent
The endpoint pole and the convergent remainder can be kept separate throughout the calculation. The elementary integrals in Eq.~\eqref{eq:odd-subtraction-main} give
\begin{align}
\int_0^1dr\,r(r^s-r^{-s})(1-\ln r)
&=-\frac{2s(8-s^2)}{(4-s^2)^2},\nonumber\\
M_-&=\frac{\pi^3C^2}{s}
+\frac{\pi^3C^2s(8-s^2)}{(4-s^2)^2}\nonumber\\
&=\frac{s^3(4-s^2)^2+s^5(8-s^2)}{64\pi}
=\frac{s^3}{4\pi}.
\label{eq:small-twist-endpoint-split-main}
\end{align}
The first term in the second line comes from the analytically continued endpoint. It starts at $O(s^3)$, while the second term is the convergent remainder and starts at $O(s^5)$. Their fifth- and seventh-order terms cancel exactly, leaving the cubic answer. The endpoint term is already fixed by continuing the separated integral. A microscopic contact term arises differently, when a second bend changes the operator inserted by the first. We calculate the latter effect in Sec.~\ref{sec:contact-main}.
\\

\noindent
For example, take $\alpha=1/4$, the same twist used for the contact calculation at the end of Sec.~\ref{sec:contact-main}. Then, $s=1/2$ and $C=15/(128\pi^2)$. In Eq.~\eqref{eq:odd-subtraction-main}, the endpoint term is $-4$, and the convergent remainder is $-124/225$. Their sum is $-1024/225$. Restoring the factor $-\pi^3C^2/2$ gives
\[
M_-=\frac{1}{32\pi}\left(\frac{225}{256}+\frac{31}{256}\right)
=\frac{1}{32\pi}.
\]
The two fractions describe the split in this subtraction prescription. Keeping just the convergent remainder would retain only $31/256$ of the answer. A direct integral at a finite annular cutoff without the subtraction even has the opposite sign, since the integrand on the first line of Eq.~\eqref{eq:finite-resolution-weyl} is positive for $0<u<L$.

\subsubsection{Divergence for Several Species}

\noindent
For a finite collection of independent Weyl species, opposite-signed twists of equal magnitude cancel in the odd correlator. Among the species left after cancellation, the largest absolute twist gives the most singular radial power. This lets us decide whether subtraction is necessary before performing the integral. Let $N\geq1$ be the integer number of species, with twists $|\alpha_j|<1/2$ and chiralities $\chi_j\in\{-1,1\}$ for $1\leq j\leq N$. For each distinct nonzero absolute twist $\beta$ in this set, define
\[
\nu_\beta
=\sum_{\substack{1\leq j\leq N\\|\alpha_j|=\beta}}
\chi_j\operatorname{sgn}(\alpha_j),\qquad 0<\beta<1/2 .
\]
The integer $\nu_\beta$ counts species with $\chi_j\alpha_j=\beta$ minus those with $\chi_j\alpha_j=-\beta$. Only nonzero counts contribute to the odd correlator. If any survive, write $\beta_*$ for the largest such $\beta$. Let $M_-^{(\epsilon)}$ be the unrenormalized odd moment of the crossing-reduced representative integrated over $\epsilon<|z|<1/\epsilon$, with $0<\epsilon<1$. After folding this annulus as in Eq.~\eqref{eq:F-main}, we obtain a radial integral. For one positive signed twist $\beta$, the integrand is asymptotic to $r^{-1-2\beta}\ln(1/r)$ times $-\pi^3 C(\beta)^2/2$ as $r\to0^+$. Integrating this power and retaining the largest surviving exponent gives
\begin{equation}
\lim_{\epsilon\to0^+}
\frac{\epsilon^{2\beta_*} M_-^{(\epsilon)}}{\ln(1/\epsilon)}
=-\frac{\pi^3}{4\beta_*}\,\nu_{\beta_*}C(\beta_*)^2 .
\label{eq:largest-twist-endpoint}
\end{equation}
For each $\beta<\beta_*$, the rescaled term carries the vanishing factor $\epsilon^{2(\beta_*-\beta)}$. At $\beta=\beta_*$, the logarithmic coefficient of $-\mathcal Q_{-2\beta}(\epsilon)$ is $\epsilon^{-2\beta}/(2\beta)$, giving the factor $1/(4\beta_*)$ in the limit. Since $\nu_{\beta_*}\ne0$ and $C(\beta_*)>0$, the right-hand side is nonzero. The same limit holds with the crossing-invariant domain $\mathcal D_\epsilon$, since Eq.~\eqref{eq:odd-cutoff-boundary-shift} gives a vanishing difference between the two cutoffs for each species.
\\

\noindent
One can also see the divergence without the crossing substitution. As $z\to0$ from any direction, $P_1\to1$, $P_3\to-1$, and $z/(z-1)=-z+O(z^2)$. The leading spin-one harmonic changes sign at $-z$, so the singular contributions $P_1G_{++--}$ and $P_3G_{+--+}$ have the same sign at leading order, while $P_2G_{+-+-}$ is bounded. The first sine harmonic of the kernel then yields a factor $\sin^2\theta$ in the odd angular projection. Its positive angular integral retains the leading divergence. In this finite free family, the ordinary integral of the projected odd response converges only when that response vanishes identically. Cancellation of the signed cubic sum makes the prescribed finite part zero even when a power divergence survives, as occurs for the charge assignment in Appendix~\ref{sec:quintet-main}.

\subsection{Even Moment and Logarithmic Odd Identity}

\noindent
The even integral involves the same four-point function but samples the angular dependence differently. The odd weight selected the first sine harmonic of the dilogarithm. The even weight includes an additional factor $z-\bar z$, proportional at fixed radius to the sine of the angle. The real part of the correlator supplies a cosine of the same angle. The product of sine and cosine is half the sine of twice the angle, so this measurement selects the second harmonic. Combining the circular charges and using the three equivalent orderings gives
\begin{equation}
M_+=\frac{\pi^3}{32}\FP\int_{\mathbb C}d^2z\,
(z-\bar z)^2\bar D_{1111}(z,\bar z)G(z).
\label{eq:even-projection-main}
\end{equation}
On the standard branch $|s|<1$, this separated even integral is absolutely convergent. To estimate the density per $dr\,d\theta$, use $|z-\bar z|\leq2r$ and $|(z-\bar z)\bar D_{1111}|=4|\mathcal B_{\mathrm{BW}}|$. The area measure contributes one more power of $r$. Up to a constant, the density is bounded by
\[
r^2\,r^{-3}(r^s+r^{-s})\,r_< (1+|\ln r_<|).
\]
As $r\to0^+$, this is $O(r^{-|s|}(1+|\ln r|))$. As $r\to+\infty$, it is $O(r^{-2+|s|}(1+\ln r))$. The extra power supplied by $z-\bar z$ thus makes the dominant short-distance term integrable. The kernel is locally integrable at $z=1$, where $G$ is smooth, and the Bloch--Wigner function vanishes continuously. Hence, the finite-part prescription equals the ordinary integral in this channel and permits angular integration first.
\\

\noindent
The factor $\pi^3/32$ comes from the weight $\pi^3/384$ in Eq.~\eqref{eq:dkk-kernels-main} times the multiplicity $12$. In the original four-dimensional normalization, this is $12\pi^3/[48(4-2)4]$. Substitution of $(z-\bar z)\bar D_{1111}=4\ii\mathcal B_{\mathrm{BW}}$ leaves one extra factor $z-\bar z=2\ii r\sin\theta$, while the real part of $G$ supplies a cosine. More explicitly,
\[
\begin{aligned}
(z-\bar z)^2\bar D_{1111}\operatorname{Re}G
&=8 C^2 r^{-2}(r^s+r^{-s})\,
\mathcal B_{\mathrm{BW}}(z)\sin\theta\cos\theta,\\
\int_0^{2\pi}\!\sin\theta\cos\theta\sin(n\theta)\,d\theta
&=\tfrac12\int_0^{2\pi}\!\sin(2\theta)\sin(n\theta)\,d\theta
=\frac{\pi}{2}\delta_{n2}.
\end{aligned}
\]
Here, $n$ is any positive integer. The sine in the even kernel selects the second harmonic through $\sin\theta\cos\theta$. Its coefficient carries a second power of $r_<$, further improving convergence after the angular average. The term from the imaginary part of $G$ is proportional to $\mathcal B_{\mathrm{BW}}\sin^2\theta$. It vanishes under angular integration because it is odd under $\theta\mapsto2\pi-\theta$. Including the area measure $d^2z=r\,dr\,d\theta$, the surviving contribution is
\begin{equation}
M_+=\frac{\pi^4C^2}{8}\int_0^\infty\frac{dr}{r}\,
(r^s+r^{-s})r_<^2
\left(\frac14-\frac12\ln r_<\right).
\label{eq:even-unfolded-radial-main}
\end{equation}
In the exterior region, $t=1/r$ gives $dr/r=-dt/t$, exchanges $r^s$ and $r^{-s}$, and sets $r_<=t$. Reversing the integration limits therefore makes the exterior contribution equal to the interior one.
After folding the outer radial region into the unit disk, we obtain
\[
M_+=\frac{\pi^4C^2}{4}
\sum_{\sigma\in\{-1,+1\}}\int_0^1
r^{1+\sigma s}\left(\frac14-\frac12\ln r\right)dr.
\]
Both terms converge for $|\operatorname{Re}s|<2$, which contains the entire standard branch. Applying Eq.~\eqref{eq:mellin-elementary} at $\lambda=2+\sigma s$ with $p=0$ and $p=1$ gives
\begin{align}
M_+
&=\frac{\pi^4C^2}{4}\sum_{\sigma=\pm1}
\left[\frac1{4(2+\sigma s)}
+\frac1{2(2+\sigma s)^2}\right]\nonumber\\
&=\frac{2\pi^4C^2}{(4-s^2)^2}
=\frac{\alpha^4}{2}.
\label{eq:even-moment-main}
\end{align}
The finite sum in its first line reduces explicitly to
{\tightaftersubstitution
\begin{equation}
\sum_{\sigma\in\{-1,+1\}}
\left[\frac1{4(2+\sigma s)}+\frac1{2(2+\sigma s)^2}\right]
=\frac1{4-s^2}+\frac{4+s^2}{(4-s^2)^2}
=\frac8{(4-s^2)^2}.
\label{eq:even-rational-sum-main}
\end{equation}}%
Substitution of $C=s^2(4-s^2)/(8\pi^2)$ then gives $M_+=s^4/32$, and $s=2\alpha$ yields the last equality in Eq.~\eqref{eq:even-moment-main}. The wider strip $|\operatorname{Re}s|<2$ concerns the angularly projected radial integral, while we used absolute convergence of the original two-dimensional integral only on the physical branch $|s|<1$.
\\

\noindent
For one Weyl field, we can also obtain the odd moment from this convergent even integral if we know the signed twist. This works because the sum of the two radial powers in the even integral becomes their difference under differentiation. Keep $0<|s|<1$ with the chirality in Eq.~\eqref{eq:G}, and write $U_s(r)=r^s+r^{-s}$. The identity $s(r^s-r^{-s})=rU_s'(r)$ converts the odd integrand in Eq.~\eqref{eq:F-main} into a radial derivative. With the common radial regulator of Eq.~\eqref{eq:odd-regulated-radial-main}, integrate by parts against $V(r)=(r^2-1)(1-\ln r)$. The boundary term at $r=1$ vanishes because $V(1)=0$, and the regulator suppresses the boundary at $r=0$ before continuation. The derivative is $V'(r)=r(1-2\ln r)+1/r$. In detail,
\[
\begin{aligned}
\int_0^1 r^\eta V(r)U_s'(r)\,dr
&=[r^\eta V(r)U_s(r)]_0^1\\
&\quad-\int_0^1
\big[r^\eta V'(r)+\eta r^{\eta-1}V(r)\big]U_s(r)\,dr .
\end{aligned}
\]
For $\operatorname{Re}\eta>|s|$, the boundary value as $r\to0^+$ is zero since $r^{\operatorname{Re}\eta-|s|}(1+|\ln r|)\to0$. The left side equals $s[F(\eta+s)-F(\eta-s)]$, and the $V$ term on the right involves the sum of the same two functions. Substituting $V'$ gives
\[
\begin{aligned}
s\,[F(\eta+s)-F(\eta-s)]
={}&-\int_0^1 dr\, r^{1+\eta}(1-2\ln r)U_s(r)\\
&-\frac{1}{\eta+s}-\frac{1}{\eta-s}
-\eta\,[F(\eta+s)+F(\eta-s)] .
\end{aligned}
\]
The two simple fractions come from the $1/r$ in $V'(r)$ and sum to zero at $\eta=0$. Neither $F(\eta+s)$ nor $F(\eta-s)$ has a pole there at fixed $0<|s|<1$, so the last term also vanishes. The first integral is absolutely convergent about $\eta=0$, since its least endpoint power is $r^{1-|s|+\operatorname{Re}\eta}$. We therefore set $\eta=0$ in that integral and apply the prefactor $-\pi^3C^2/2$. The surviving integral contains exactly the even radial kernel. Factoring $1/4$ out of $1/4-(\ln r)/2$ in the folded expression for $M_+$ gives the coefficient $\pi^4C^2/16$. Comparing the two prefactors now gives
\[
sM_- =\frac{\pi^3C^2}{2}
\int_0^1 dr\,r(1-2\ln r)(r^s+r^{-s})
=\frac8\pi M_+ .
\]
The ordinary integral is positive for real $0<|s|<1$, so the prescribed odd moment has the sign of $s$ for this chirality. Inserting $M_+=\alpha^4/2$ yields $M_-=2\alpha^3/\pi$ directly. This relation uses the common radial exponents of the two Wick cycles of a single Weyl field. The identification of $M_-$ with the full displacement anomaly still requires the contact analysis in Appendix~\ref{sec:all-collisions-main}.

\subsubsection{Comparison with Trace Anomaly}

\noindent
A second way to measure the even response is to rescale lengths on a curved surface. Three geometric quantities distinguish the surface's curvature, its bending in the bulk, and the bulk's curvature. We specify their normalizations before comparing with $M_+$. Let $\gamma_{ab}$ be the induced metric on the curved surface, $R_\Sigma$ its scalar curvature, and $K^i_{ab}$ the component of its second fundamental form in the orthonormal normal direction $i$, defined by projecting the second ambient covariant derivative of the embedding onto that normal direction. Tangent indices $a,b,c,d$ and normal indices $i$ take values in $\{1,2\}$, and repeated tangent indices are contracted using $\gamma^{ab}$. Define
\begin{equation}
\widehat K^i_{ab}=K^i_{ab}
-\frac12\gamma_{ab}\gamma^{cd}K^i_{cd},
\qquad
\mathcal W_\Sigma
=\gamma^{ac}\gamma^{bd}\mathcal W_{abcd},
\label{eq:even-geometric-invariants-main}
\end{equation}
where $\mathcal W_{abcd}$ is the ambient Weyl tensor evaluated on four tangent vectors. This operation is called pullback. In terms of the embedding $X$ and the Weyl tensor $\mathcal W_{\mu\nu\rho\lambda}$, the trace-free part of the ambient Riemann curvature tensor, it reads
\[
\mathcal W_{abcd}
=\sum_{\mu,\nu,\rho,\lambda=1}^{4}
\mathcal W_{\mu\nu\rho\lambda}(X)
\partial_a X^\mu\partial_b X^\nu\partial_c X^\rho\partial_d X^\lambda .
\]
Since $\gamma^{ab}\gamma_{ab}=2$, the factor $1/2$ in $\widehat K^i_{ab}$ removes precisely the trace of the bending tensor. The intrinsic curvature term has a topological interpretation. For a closed, oriented surface, $\sqrt{\gamma}\,R_\Sigma\,d^2x/(4\pi)$ integrates to the Euler characteristic, which equals 2 minus twice the number of handles on a connected surface.
\\

\noindent
A local rescaling of the metric is called a Weyl variation. Here, the term refers to a change in geometry and applies to any field content. In a conformal theory, the response of the generating functional to this rescaling is the trace anomaly. In the convention $W=\ln Z$, the defect-localized parity-even variation under $\delta_\sigma g_{\mu\nu}=2\sigma g_{\mu\nu}$ is
\begin{equation}
\left.\delta_\sigma W\right|_{\Sigma,\mathrm{even}}
=\frac{1}{24\pi}\int_\Sigma d^2x\,\sqrt{\gamma}\,\sigma
\left[bR_\Sigma+d_1\sum_{i=1}^2
\widehat K^i_{ab}\widehat K_i^{ab}
-d_2\mathcal W_\Sigma\right].
\label{eq:even-anomaly-convention-main}
\end{equation}
Here, $\sigma$ is the smooth infinitesimal Weyl parameter, $g_{\mu\nu}$ is the ambient metric with $\mu,\nu\in\{1,2,3,4\}$, and $\gamma=\det(\gamma_{ab})$. The common bulk variation has been omitted, and the formula specifies the three parity-even geometric coefficients with regular flavor sources absent. This normalization gives $b=c$ for a decoupled nonchiral two-dimensional CFT with $c_L=c_R=c$.
\\

\noindent
In the free Dirac theory, we now use $\beta\in[0,1)$ as the representative of $\alpha$ modulo one, as in Sec.~\ref{sec:monodromy-main}. The singular-mode weight $0\leq\xi\leq1$ specifies how much of the alternative angular solution near the defect enters the propagator~\cite{Bianchi:2021snj}. The explicit dependence is
\[
\begin{aligned}
b_{\mathrm D}&=\beta^2[2-\beta^2-2\xi(3-2\beta)]+\xi,\\
d_{1,\mathrm D}=d_{2,\mathrm D}
&=3\beta(1-\beta)[\beta(1+\beta)+2\xi(1-2\beta)] .
\end{aligned}
\]
Here, the subscript $\mathrm D$ denotes the full Dirac fermion. The regular branch uses $(\beta,\xi)=(\alpha,0)$ for $0\leq\alpha<1/2$, with zero twist understood by continuity. For $-1/2<\alpha<0$, substitute $\xi=1$ first and factor the polynomials as
\[
\begin{aligned}
b_{\mathrm D}
&=1-4\beta^2+4\beta^3-\beta^4
=2(1-\beta)^2-(1-\beta)^4,\\
d_{1,\mathrm D}
&=3\beta(1-\beta)(2-3\beta+\beta^2)
=3(1-\beta)^2[1-(1-\beta)^2].
\end{aligned}
\]
For this choice, $\beta=1+\alpha$ implies $1-\beta=-\alpha$. This gives $b_{\mathrm D}=2\alpha^2-\alpha^4$ and $d_{1,\mathrm D}=d_{2,\mathrm D}=3(\alpha^2-\alpha^4)$ in both cases. The two chiral components contribute equally to these parity-even quantities. Dividing by two gives
\begin{equation}
b=\frac{\alpha^2(2-\alpha^2)}{2},\qquad
d_1=d_2=\frac{3\alpha^2(1-\alpha^2)}{2}.
\label{eq:even-data-main}
\end{equation}
The equality $d_1=d_2$ holds for this free family even though the two coefficients multiply different curvatures in Eq.~\eqref{eq:even-anomaly-convention-main}. To separate their effects, bend the surface while keeping the ambient metric flat. The ambient Weyl tensor then vanishes at every point, so its contraction $\mathcal W_\Sigma$ vanishes for every choice of tangent plane. This removes the term proportional to $d_2$ even on a curved surface. The squared norm of the trace-free bending tensor, which multiplies $d_1$, can still be nonzero. Consider a patch of a circular cylinder of radius $R>0$ in a flat three-dimensional subspace of the bulk. At any point, choose orthonormal tangent directions along the circle and the cylinder axis. For a suitable choice of the first normal, the two curvature matrices are $\operatorname{diag}(1/R,0)$ and zero. Subtracting half the trace gives $\operatorname{diag}(1/(2R),-1/(2R))$ and zero. Thus,
\[
\sum_{i=1}^2\widehat K^i_{ab}\widehat K_i^{ab}=\frac{1}{2R^2},
\qquad R_\Sigma=\mathcal W_\Sigma=0.
\]
The cylinder can be unrolled locally without stretching, so its intrinsic metric is flat. On a round two-sphere of the same radius in the same subspace, the curvature matrix in a suitable radial normal direction is $(1/R)\mathbf1$, and the other matrix vanishes. Its trace-free bending tensor vanishes, and $R_\Sigma=2/R^2$. For a constant rescaling parameter $\sigma$, its area $4\pi R^2$ gives $\left.\delta_\sigma W\right|_{\Sigma,\mathrm{even}}=b\sigma/3$. The cylindrical and spherical geometries therefore isolate $d_1$ and $b$, respectively.
\\

\noindent
For the free field, we can now compare these two curvature coefficients with the even four-point moment. We use the same angular branch as in the propagators, so the subtraction gives
\[
b-\frac23d_1
=\frac{\alpha^2(2-\alpha^2)}2-\alpha^2(1-\alpha^2)
=\frac{\alpha^4}{2}=M_+.
\]
Thus, the direct four-point integral reproduces the curvature combination $b-2d_1/3$ selected by the even displacement sum rule~\cite{Drukker:2025dfm}. The unsubscripted Euler coefficient $b$ is distinct from the rotation-anomaly coefficients $b_T,b_N$.

\subsubsection{Vanishing Logarithmic Projection}
\label{app:vanishing-logarithmic-projection}

\noindent
The logarithmic measurement in Sec.~\ref{sec:body-even-moment-and-logarithmic-odd-identity} illustrates why a nonzero odd signal need not survive every weighted average. Applied to the separated correlator that produced the cubic moment $M_-$, the logarithmic weight of the parity-odd displacement Ward identity~\cite{Drukker:2025dfm} gives zero because the two radial powers contribute equal and opposite finite parts. For alternating circular charges, define
\begin{equation}
\left.R^-\right|_{\mathrm{sep}}=-\frac{\ii\pi}{6}\FP\int_{\mathbb C}d^2z\,
\ln\left|\frac{z}{(z-1)^2}\right|(z-\bar z)G_{+-+-}(z).
\label{eq:log-odd-projection-main}
\end{equation}
To evaluate it, put $w=1-z=r\exp(\ii\theta)$, now with $r=|1-z|>0$ and $0\leq\theta<2\pi$, and use the first crossing relation in Eq.~\eqref{eq:crossing-factors-main}. The logarithmic weight becomes $L(w)=\ln|1-w|-2\ln|w|$, while $z-\bar z=-2\ii r\sin\theta$ and $d^2z=r\,dr\,d\theta$. The real part of $G(w)$ multiplies $L(w)\sin\theta\cos\theta$ and integrates to zero under $\theta\mapsto2\pi-\theta$. For the angular average, we use the radial regulator $r_<^\eta$ with $r_<=\min(r,1/r)$, where the radius is now measured from $z=1$. We justify the equality of constant terms below. The angular integral is
\begin{align}
\mathcal L(r)&\equiv\int_0^{2\pi}d\theta\,\sin^2\theta\,
L\!\left(r\exp(\ii\theta)\right)\nonumber\\
&=\pi\begin{cases}
r^2/4-2\ln r,&0<r<1,\\
1/4,&r=1,\\
r^{-2}/4-\ln r,&r>1.
\end{cases}
\label{eq:log-odd-angular-average-main}
\end{align}
For $0<r<1$, the series $\ln|1-r\exp(\ii\theta)|=-\sum_{n=1}^{\infty}r^n\cos(n\theta)/n$ contributes only its second harmonic because $\int_0^{2\pi}\sin^2\theta\cos(n\theta)\,d\theta=-(\pi/2)\delta_{n2}$ for every positive integer $n$. For $r>1$, the factorization $|1-w|=r|1-r^{-1}\exp(-\ii\theta)|$ adds $\ln r$ to the logarithm and replaces $r$ by $1/r$ in the cosine series. The two expressions tend to $\pi/4$ for the angular integral as $r\to1$ from either side. Indeed, $|1-w|^2=(1-r)^2+4r\sin^2(\theta/2)$, so the logarithmic singularity near $r=1$ is bounded in absolute value by a constant plus $|\ln|\sin(\theta/2)||$, integrable over a period. With the radial regulator, the odd part of $G(w)$ contributes a sine. Keeping the factors of $\ii$ and the radial measure explicit gives
\[
\begin{aligned}
&r\,dr\,d\theta\,(z-\bar z)\,G_{\mathrm{odd}}(w)\\
&\quad=r\,dr\,d\theta\,(-2\ii r\sin\theta)
\big[-\ii C^2 r^{-3}(r^s-r^{-s})\sin\theta\big]\\
&\quad=-2C^2\frac{dr}{r}\,d\theta\,(r^s-r^{-s})\sin^2\theta .
\end{aligned}
\]
Multiplying by the logarithmic weight and $-\ii\pi/6$ then yields
\begin{equation}
\left.R^-\right|_{\mathrm{sep}}
=\frac{\ii\pi C^2}{3}\FP\int_0^\infty\frac{dr}{r}\,
(r^s-r^{-s})\mathcal L(r).
\label{eq:log-odd-radial-prefactor-main}
\end{equation}
Inversion exchanges $r^s$ and $r^{-s}$. Since $|1-1/\bar w|=|1-w|/r$, the weight satisfies $L(w)-L(1/\bar w)=-3\ln r$. Its angular average in Eq.~\eqref{eq:log-odd-angular-average-main} gives $\mathcal L(r)-\mathcal L(1/r)=-3\pi\ln r$. The angular terms in $r^2/4$ cancel between the inner region at $r<1$ and the outer region at $1/r$, leaving only a logarithm.
\\

\noindent
To justify taking the radial finite part, we must also compare the two regulators. Before projection, the radial density is bounded at both ends by a constant times $r_<^{-1-|s|}(1+|\ln r_<|)$ per $dr_<\,d\theta$. The difference quotient of the regulators gains a power of $r_<$ as in Eq.~\eqref{eq:regulator-endpoint-expansion}. At $w=1$, the logarithmic singularity remains integrable, even with an additional logarithm from the regulator. The radial expression below is regular at $\eta=0$ for $0<|s|<1$. Thus, we can again replace $H^\eta$ by $r_<^\eta$ for the constant term. Folding the two radial regions therefore gives the exact regulated expression
\begin{align}
\left.R^-\right|_{\mathrm{sep}}
&=-\ii\pi^2C^2\operatorname{CT}_{\eta=0}
\int_0^1dr\,r^{\eta-1}(r^s-r^{-s})\ln r\nonumber\\
&=-\ii\pi^2C^2\operatorname{CT}_{\eta=0}
\left[-\frac1{(\eta+s)^2}+\frac1{(\eta-s)^2}\right]=0.
\label{eq:log-odd-exact-continuation-main}
\end{align}
The two logarithmic integrals converge for $\operatorname{Re}\eta>|\operatorname{Re}s|$.
Setting $p=1$ and $\lambda=\eta\pm s$ in Eq.~\eqref{eq:mellin-elementary} gives the two squared denominators.
The folded logarithmic weight contains no constant term alongside $\ln r$.
Consequently, there is no simple pole of the form $1/(\eta\pm s)$ that leaves a contribution proportional to $1/s$.
For $0<|s|<1$, neither rational term has a pole at $\eta=0$, and their values cancel exactly.
The trivial defect at $s=0$ has $C=0$ and is obtained separately.
In the dilogarithmic moment, the constant alongside $\ln r$ produced the simple pole and hence the cubic response.
The Ward constraint $R^-=0$ applies to the full fourth shape derivative, including collision terms~\cite{Drukker:2025dfm}.
We have calculated the separated term. In Sec.~\ref{sec:contact-main}, we determine what the overlapping probes add.

\section{Translation Identities and Pair Contact Calculations}
\label{app:7}
\label{sec:wardcheck}

\noindent
Consider the Weyl fermion with a smooth flux tube in Sec.~\ref{sec:contact-main} and take $0<|\alpha|<1/2$. For the alternating charges, distinct points contribute $2\alpha^2 C$ to the logarithmic measurement $R^0_{\mathsf B}$, whereas symmetry requires a total of $-4C$. The pair contact must therefore contribute $-4C-2\alpha^2 C=-(4+2\alpha^2)C$. Since $C>0$, the two contributions have opposite signs. The contact outweighs the positive contribution from distinct points and reverses the sign of the response.
\\

\noindent
To identify the operator in Sec.~\ref{sec:body-force-variation-under-translation}, we first insert the displacement produced by one bend. We then implement the second variation by a rigid translation of the plane. We differentiate the product of the two mixed propagators once with respect to this translation. The two terms in Eq.~\eqref{eq:r0-translation-raising} arise because the derivative can act on either factor. Integrating the resulting pair contact in radial order supplies the missing term in Sec.~\ref{sec:body-logarithmic-weight-from-radial-ordering}. Its weight is $-1/2$, so the contact contributes $-N_B/2$, where $N_B$ is the norm of the operator created by two coincident bends. The difference between the required total and the contribution from distinct points thus fixes $N_B=(8+4\alpha^2)C$. The two disjoint disks of Sec.~\ref{sec:body-pair-measurement-with-two-disks} measure the same norm independently. Analyzing the possible collisions explains why the sphere measurement in Sec.~\ref{sec:body-collision-terms-on-sphere} receives no contact correction for this Weyl fermion.
\\

\noindent
For the flux tube studied here, the first bend inserts the displacement $D_r$. When the second bend acts at the same point, the variation of $D_r$ contains a local operator $B_{rs}$ multiplying a delta function. We call this a pair contact. The indices $r,s,t,u$ each take the values $1,2$ in an orthonormal normal frame and specify the directions of the bends. Two overlapping pairs can therefore measure $\langle B_{rs}B_{tu}\rangle_c$ in addition to $\langle D_r D_s D_t D_u\rangle_c$ at distinct points. The subscript $c$ selects the connected part.
\\

\noindent
To distinguish the two signals, shrink both regions while keeping their centers fixed. For two disks of radius $\ell$, four independent integrations give a factor of order $\ell^8$ if the four-point kernel is bounded. A delta function in each disk reduces the number of independent positions to two. Their combined area factor is of order $\ell^4$. After division by $\ell^4$, the contribution of the bounded kernel tends to zero, while the pair correlation can remain finite. We choose the normal directions below so that all propagators in the separated kernel run between the disks and stay smooth within each one.
\\

\noindent
We study the single Weyl fermion in Sec.~\ref{sec:monodromy-main} with $0<|\alpha|<1/2$, using the same prescription for bending the flux tube and with no additional fields on the defect. Two measurements on this same system give the pair contact different weights. A Ward identity, which expresses a symmetry as a relation among correlation functions, requires a negative result in one component of a logarithmically weighted integral. At distinct points, we obtain a positive contribution. We identify the missing term by translating the flux tube relative to two external probes. We then show how to measure its strength with two disks and why it drops out of the sphere integral of Sec.~\ref{sec:sphere-main}.

\subsection{Logarithmic Ward Tensor}

\noindent
The distances of two bends from a common origin enter this measurement through the logarithm of their ratio. We first write the integral and evaluate it by symmetry. Appendix~\ref{sec:ward-pair-reduction} derives the logarithmic weight and explains how to account for coincident insertions. On the reference plane, write $z=x^1+\ii x^2$ in units of the distance between the points sent to $0$ and $1$ in the conformal frame. We integrate over $d^2z=dx^1dx^2$ with $x^1,x^2\in\mathbb R$. For a normal index $u\in\{1,2\}$, define an insertion at infinity by
\[
D_u(\infty)=\lim_{R\to+\infty}R^6D_u(R\widehat e),
\qquad R>0,\qquad \widehat e\in\mathbb R^2,\quad |\widehat e|=1 .
\]
This is a limit inside correlation functions, with the other finite sites held fixed. Inversion about the unit circle sends $R\widehat e$ to $\widehat e/R$ and accounts for the factor $R^{2\Delta_D}$ with $\Delta_D=3$. The direction $\widehat e$ drops out because the displacement is a scalar under rotations along the plane. Its vector index refers to rotations perpendicular to that plane.
\\

\noindent
Hold two displacements at zero and infinity and integrate the other two against shape profiles. We call the fixed insertions \emph{hard} and the integrated ones \emph{soft}. For the separated part of the response, we use the conformal frame of Eq.~\eqref{eq:G} and define
\begin{equation}
R^j_{rstu}\big|_{\mathrm{sep}}
=\pi\FP\int_{\mathbb C}d^2z\, f_j(z)\ln|z|\,
\langle D_u(\infty)D_r(z)D_s(1)D_t(0)\rangle_c ,
\end{equation}
where $j\in\{0,1,2\}$ labels the profiles $f_0=1$, $f_1=\operatorname{Re}z$, and $f_2=|z|^2$. The lower labels $r,s,t,u\in\{1,2\}$ are real normal indices, and their circular components use the basis $\{+,-\}$. The symbol $\FP$ denotes the finite-part prescription of Eq.~\eqref{eq:finitepart-main}, and the subscript $c$ selects the connected correlator. To obtain the full tensor $R^j$, we must also evaluate the terms at coincident positions before fixing the conformal frame.
\\

\noindent
We first compute the separated integral with the weight $H(z)^\eta$, where $H$ is positive on $\mathbb C\setminus\{0,1\}$ and $H^\eta=\exp(\eta\ln H)$ uses the real logarithm. A sufficient domain of absolute convergence for all three weights is $\operatorname{Re}\eta>1+2|\alpha|$. The finite part is the coefficient of $\eta^0$ after continuation to $\eta=0$ at fixed nonzero $\alpha$.
\\

\noindent
A translation moves the entire plane by a constant. A special conformal transformation is an inversion, a translation and a second inversion. Its infinitesimal normal displacement grows quadratically with distance from the origin. To form the commutator, apply the translation and the special conformal transformation in both orders and subtract the results. The fact that one profile is constant and the other is quadratic determines which contacts the commutator detects. In the normalization of Eq.~\eqref{eq:C}, the commutator of a normal translation and a normal special conformal transformation requires~\cite{Drukker:2025dfm,Girault:2025kzt}
\begin{equation}
R^0_{rstu}
=-3C\delta_{rs}\delta_{tu}
+C(\delta_{rt}\delta_{su}-\delta_{ru}\delta_{st}).
\label{eq:ward-tensor-main}
\end{equation}
The first term comes from a change of scale. Its factor of three is the scaling dimension of the displacement. The last two terms come from rotating the two components of the force into each other. To see why both operations occur, consider the commutator in ambient coordinates. We use $[A,B]=AB-BA$.
\\

\noindent
For Cartesian coordinates $X^\mu$ with $\mu=1,\ldots,4$, put $X_\perp^r=X^{r+2}$, $\partial_{\perp r}=\partial/\partial X_\perp^r$, $X^2=\sum_{\mu=1}^4(X^\mu)^2$, and $\mathfrak d=\sum_{\mu=1}^4X^\mu\partial_\mu$. For $r,s=1,2$, the normal translation and special-conformal vector fields are $p_r=\partial_{\perp r}$ and $k_s=X^2\partial_{\perp s}-2X_\perp^s\mathfrak d$. On the plane, their normal profiles are $1$ and $|x|^2$ in directions $r$ and $s$, respectively. Differentiating the two coefficients of $k_s$ gives
\[
\tfrac12[p_r,k_s]=m_{rs}-\delta_{rs}\mathfrak d,\qquad
m_{rs}=X_\perp^r\partial_{\perp s}-X_\perp^s\partial_{\perp r}.
\]
The commutator in Eq.~\eqref{eq:radial-commutator-main} acts on $D_t(0)$ through these two transformations, both of which preserve the plane. At the origin, neither moves the insertion. The dilation still acts on the operator through its scaling dimension three. A normal rotation acts on the covariant component as $m_{rs}D_t(0)=\delta_{rt}D_s(0)-\delta_{st}D_r(0)$, since $\partial_{\perp t}(m_{rs})^{\perp j}=\delta_{rt}\delta_{sj}-\delta_{st}\delta_{rj}$ for $j=1,2$. Pairing with $D_u(\infty)$ and using $\langle D_u(\infty)D_j(0)\rangle=C\delta_{uj}$ gives each coefficient in Eq.~\eqref{eq:ward-tensor-main}.

\subsubsection{Three Charge Orderings}
\label{sec:ward-log-components}

\noindent
In the circular basis, $D_+$ and $D_-$ acquire phases $\exp(\ii\lambda)$ and $\exp(-\ii\lambda)$ under a normal rotation by $\lambda$. An invariant four-point function must have two of each charge so that the phases cancel for every $\lambda$. Pairing each arrangement with the one obtained by reversing all charges leaves three representatives,
\[
\begin{array}{c|ccc}
&\mathsf A&\mathsf B&\mathsf H\\ \hline
(r,s,t,u)&(+,+,-,-)&(+,-,+,-)&(+,-,-,+).
\end{array}
\]
Each column lists four fixed labels, with no sum. The orderings differ in which site has the same charge as $D_r(z)$. The matching sites for $\mathsf A$, $\mathsf B$ and $\mathsf H$ are $1$ (index $s$), $0$ (index $t$) and infinity (index $u$), respectively. We write $R^j_{\mathsf X}$ for the component with the ordering $\mathsf X\in\{\mathsf A,\mathsf B,\mathsf H\}$ in this table. Reversing every charge gives the same values. On the open branch $0<|\alpha|<1/2$, set $s_0=2\alpha$ and define
\[
a(s_0)=\frac1{2+s_0}+\frac1{2-s_0}
=\frac4{4-s_0^2}.
\]
Let $G_{\mathsf X}$ denote the connected correlator at distinct points in ordering $\mathsf X$. In the charge notation of Appendix~\ref{sec:crossing-prescription}, the sites are ordered as $(u,r,s,t)$, since the point at infinity is written first. For example, ordering $\mathsf A$ reads $-++-$ in that notation. Charge reversal, the map $z\mapsto1-z$, and the exchange of the hard points give
\begin{align*}
G_{\mathsf A}(z)&=G(z),&
G_{\mathsf B}(z)&=G(1-z),&
G_{\mathsf H}(z)&=|z|^{-6}G_{\mathsf B}(1/z).
\end{align*}
Here, $G$ is the function in Eq.~\eqref{eq:G}. With $w=\rho\exp(\ii\varphi)$, $\rho>0$ and $0\leq\varphi<2\pi$, its real part is
\[
\operatorname{Re}G(w)
=-C^2\sum_{\epsilon=\pm1}\rho^{-3+\epsilon s_0}\cos\varphi .
\]
Here and below, a sign sum over $\epsilon=\pm1$ contains one term for $\epsilon=1$ and one for $\epsilon=-1$. The imaginary part is odd under $\varphi\mapsto-\varphi$. Each of the three weights is invariant under complex conjugation, so the imaginary term integrates to zero. This cancellation uses the symmetry of the regulated integral.
\\

\noindent
Although $\cos\varphi$ averages to zero on its own, a second factor of $\cos\varphi$ from the regulator could give a nonzero average. We therefore retain the regulator's angular dependence until we have evaluated its contribution. Use $w=z$ for $\mathsf A$ and $w=1-z$ for $\mathsf B$. For $\mathsf H$, we first use inversion to return to $\mathsf B$. Put $\tau=\min(\rho,\rho^{-1})$ and $c=2^{-3/2}$. Crossing gives $H(w)=H(1-w)=H(1/w)$, with $H$ defined in Eq.~\eqref{eq:finitepart-main}. As $\rho\to0^+$, the two factors depending on the angle are
\[
\frac{H(w)}{c\rho}
=\frac{(1-2\rho\cos\varphi+\rho^2)^{1/2}}
{(1-\rho\cos\varphi+\rho^2)^{3/2}}
=1+\tfrac12\rho\cos\varphi+O(\rho^2).
\]
For $\rho\to+\infty$, inversion replaces $\rho$ by $\rho^{-1}$ and $\varphi$ by $-\varphi$. Raising to the regulator power therefore gives at either end
\begin{equation}
H(w)^\eta=(c\tau)^\eta
\left[1+\tfrac12\eta\,\tau\cos\varphi+O(|\eta|\tau^2)\right]
\qquad(\tau\to0^+,\ |\eta|\ \text{small}).
\label{eq:log-regulator-matching-main}
\end{equation}
In the three required moments, the most singular radial density before angular integration is proportional to $\tau^{-2+q}\ln\tau$ with $q=\pm s_0$. It occurs for $G_{\mathsf A}\ln|z|$ at $w=0$ and for $G_{\mathsf B}|z|^2\ln|z|$ at $w=\infty$, including the planar area measure. Near zero, the factor $\rho^{-3+q}$ multiplies $\rho\,d\rho$, while at infinity, the quadratic profile gives a factor of order $\rho^2$. Inverting the latter radial integral gives $\tau^{-2-q}d\tau$ and interchanges the two signs of $q$.
\\

\noindent
Terms one power less singular give convergent integrals when multiplied by the linear angular correction. For the leading density, that correction instead gives a multiple of $\eta\int_0^1\tau^{\eta+q-1}\ln\tau\,d\tau=-\eta/(\eta+q)^2$ after continuation. It vanishes at $\eta=0$ for either sign of the nonzero twist.
\\

\noindent
The quadratic remainder in Eq.~\eqref{eq:log-regulator-matching-main} is integrable there since $|q|<1$, and the logarithmic singularity at $w=1$ is locally integrable as well. Thus, we can replace $H(w)^\eta$ by $(c\tau)^\eta$ when extracting the finite part. At each end, the exponents in the radial integrals differ from integers by $\pm s_0$. As a result, the continued integrals have no pole at $\eta=0$, and $c^\eta$ can be replaced by one. For $\mathsf A$, the remaining radial weight in $R^0$ is independent of the angle, and $\int_0^{2\pi}\cos\varphi\,d\varphi=0$. This settles the first component.

\subsubsection{Fourier Coefficients and Radial Integrals}

\noindent
In ordering $\mathsf B$, the singularity of $G(1-z)$ lies at $z=1$, while $\ln|z|$ measures distance from $z=0$. Choosing the singularity as the polar origin lets us extract the required angular dependence from the logarithm. Write $w=1-z$ and $L_\rho=\ln\max(1,\rho)$. Inside the unit circle, we expand the analytic branch of $\ln(1-w)$ with value zero at $w=0$ and take its real part. Outside that circle, we first write $\ln|1-w|=\ln\rho+\ln|1-1/w|$. The two series combine into
\[
\ln|1-w|=L_\rho-\sum_{n=1}^{\infty}
\frac{\tau^n}{n}\cos(n\varphi),
\qquad \rho\ne1 .
\]
Define $F_j(\rho)=\pi^{-1}\int_0^{2\pi}\cos\varphi\,f_j(1-w)\ln|1-w|\,d\varphi$. For integers $n,m\geq1$, the identity $2\cos(n\varphi)\cos(m\varphi)=\cos[(n-m)\varphi]+\cos[(n+m)\varphi]$ gives
\[
\int_0^{2\pi}\cos(n\varphi)\cos(m\varphi)\,d\varphi
=\pi\delta_{nm}.
\]
A harmonic of order $n$ is an angular mode with $n$ cycles around the circle. The first cosine harmonic alone therefore gives
\begin{equation}
\int_0^{2\pi}\cos\varphi\,\ln|1-\rho\exp(\ii\varphi)|\,d\varphi
=-\pi\tau.
\label{eq:log-first-harmonic-main}
\end{equation}
For $f_1(1-w)=1-\rho\cos\varphi$ and $f_2(1-w)=1+\rho^2-2\rho\cos\varphi$, we also need the average of $\cos^2\varphi$ times the series. Using $2\cos^2\varphi=1+\cos(2\varphi)$, we find
\[
\frac{1}{\pi}\int_0^{2\pi}\cos^2\varphi\,\ln|1-w|\,d\varphi
= L_\rho-\frac{\tau^2}{4}.
\]
Only the constant and the second harmonic contribute to this average. Consequently,
\begin{align*}
F_0&=-\tau,\qquad
F_1=-\tau-\rho L_\rho+\tfrac14\rho\tau^2,\\
F_2&=-(1+\rho^2)\tau-2\rho L_\rho+\tfrac12\rho\tau^2 .
\end{align*}
At $\rho=1$, the logarithmic singularity is integrable in the angle. Hence, a value assigned at this radius leaves the radial integral unchanged.
\\

\noindent
The Wick factor and area measure now give
\[
\left.R^j_{\mathsf B}\right|_{\rm sep}
=-\pi^2 C^2\sum_{\epsilon=\pm1}
\FP\int_0^\infty \rho^{-2+\epsilon s_0}F_j(\rho)\,d\rho.
\]
For $j=0$, we find
\begin{align}
R^0_{\mathsf B}\big|_{\mathrm{sep}}
&=\pi^2C^2\sum_{\epsilon=\pm1}
\left[\FP\int_0^1\rho^{-1+\epsilon s_0}d\rho
+\FP\int_1^\infty\rho^{-3+\epsilon s_0}d\rho\right]\nonumber\\
&=\pi^2C^2\sum_{\epsilon=\pm1}
\left[\frac1{\epsilon s_0}+\frac1{2-\epsilon s_0}\right]
=\pi^2C^2a(s_0).
\label{eq:log-radial-main}
\end{align}
For a complex exponent $q$, the integrals over $(0,1)$ and $(1,\infty)$ converge initially for $\operatorname{Re}q>0$ and $\operatorname{Re}q<0$, respectively. Evaluating the primitive $\rho^q/q$ in each of these domains and continuing the two answers gives, for $q\ne0$,
\[
\FP\int_0^1\rho^{q-1}d\rho=\frac1q,
\qquad
\FP\int_1^\infty\rho^{q-1}d\rho=-\frac1q.
\]
These formulas are values obtained by continuation. For example, with the regulator retained, the two intervals give $1/(\eta+q)$ and $1/(\eta-q)$ in the common domain $\operatorname{Re}\eta>|\operatorname{Re}q|$. Their sum is $2\eta/(\eta^2-q^2)$, which tends to zero as $\eta\to0$ at fixed $q\ne0$. Differentiating this sum with respect to $q$ inserts $\ln\rho$ in both integrals and still gives zero at $\eta=0$. In Eq.~\eqref{eq:log-radial-main}, the inner intervals at opposite values of $q$ give $1/s_0$ and $-1/s_0$. This explicit cancellation explains why $R^0_{\mathsf B}$ is finite even though one of the two powers gives a divergent integral at the origin.
\\

\noindent
The conformal inversion $z\mapsto1/z$ exchanges the fixed insertions at $0$ and $\infty$. The corresponding crossing relation is $G_{\mathsf H}(z)=|z|^{-6}G_{\mathsf B}(1/z)$. With $\zeta=1/z$, the area element changes by $d^2z=|\zeta|^{-4}d^2\zeta$, while $|z|^{-6}=|\zeta|^6$ and $\ln|z|=-\ln|\zeta|$. Their product gives
\begin{equation}
R^0_{\mathsf H}\big|_{\mathrm{sep}}
=-\pi\FP\int_{\mathbb C}d^2\zeta\,
|\zeta|^2\ln|\zeta|\,G_{\mathsf B}(\zeta)
=-R^2_{\mathsf B}\big|_{\mathrm{sep}}.
\label{eq:log-inversion-main}
\end{equation}
To evaluate the last integral, write
\[
-F_2(\rho)=
\begin{cases}
\rho+\rho^3/2,&\rho<1,\\
\rho+1/(2\rho)+2\rho\ln\rho,&\rho>1 .
\end{cases}
\]
With $q=\epsilon s_0$, the two pieces proportional to $\rho$ cancel, since they give $1/q$ and $-1/q$. The remaining powers give $1/[2(2+q)]$ and $1/[2(2-q)]$. Differentiating $-1/q$ gives the logarithmic integral on the outer interval, $\FP\int_1^\infty\rho^{q-1}\ln\rho\,d\rho=1/q^2$. Therefore,
\[
\frac{\left.R^2_{\mathsf B}\right|_{\rm sep}}{\pi^2 C^2}
=\sum_{q=\pm s_0}
\left[\frac1{2(2+q)}+\frac1{2(2-q)}+\frac2{q^2}\right]
=a(s_0)+\frac4{s_0^2}.
\]
In the sum, $q$ takes precisely the two values $s_0$ and $-s_0$. The term $4/s_0^2$ lowers the leading twist power of this moment from four to two.
\\

\noindent
The weight $f_1$ gives a third useful integral. Since $F_1=[F_2+(1-\rho^2)F_0]/2$ and $\rho^2$ interchanges the contributions of the two ends under radial inversion and $q\mapsto-q$, the integral with $(1-\rho^2)F_0$ vanishes after summing over the two signs. More explicitly, the two endpoint integrals with $\rho^2 F_0$ contribute $1/(2+q)-1/q$ after including the overall minus sign. Their sum is $a(s_0)$, just as for $F_0$. Hence,
\[
\left.R^1_{\mathsf B}\right|_{\rm sep}
=\pi^2 C^2\left[\frac12a(s_0)+\frac2{s_0^2}\right]=C.
\]
In $\mathsf A$, the extra factor $\rho\cos\varphi$ leaves a radial integral proportional to $\FP\int_0^\infty\rho^{q-1}\ln\rho\,d\rho$. It vanishes by differentiating $1/q-1/q=0$. Inversion sends $|\zeta|^2 f_1(1/\zeta)$ to $f_1(\zeta)$ and changes the sign of the logarithm, giving $\left.R^1_{\mathsf H}\right|_{\rm sep}=-C$.
\\

\noindent
Substituting $s_0=2\alpha$, $a(s_0)=1/(1-\alpha^2)$ and $\pi^2 C=2\alpha^2(1-\alpha^2)$ gives the separated values in the order $(\mathsf A,\mathsf B,\mathsf H)$,
\[
\left.R^0\right|_{\rm sep}=(0,2\alpha^2C,-2C),\qquad
\left.R^1\right|_{\rm sep}=(0,C,-C).
\]
For example, $\pi^2 C^2a(s_0)=2\alpha^2 C$, while $4\pi^2 C^2/s_0^2=2(1-\alpha^2)C$. The sum is $2C$ and enters with a minus sign in $R^0_{\mathsf H}$. This is also why the linear profile gives half this magnitude in $\mathsf B$.
\\

\noindent
To compare with the rotation and dilation terms in Eq.~\eqref{eq:ward-tensor-main}, contract the real metric with the circular vectors $p_\pm=(1,\pm\ii)/\sqrt2$. The contraction is bilinear because each insertion is a linear combination of operators. Thus, $\delta_{++}=\delta_{--}=(1+\ii^2)/2=0$ and $\delta_{+-}=\delta_{-+}=(1-\ii^2)/2=1$. For each ordering, the three products of metric components then give
\[
\begin{array}{c|ccc|r}
&\delta_{rs}\delta_{tu}&\delta_{rt}\delta_{su}&
\delta_{ru}\delta_{st}& R^0/C\\ \hline
\mathsf A&0&1&1&0\\
\mathsf B&1&0&1&-4\\
\mathsf H&1&1&0&-2
\end{array}
\]
For instance, in ordering $\mathsf B$, the pair $(r,t)$ has two positive charges. The middle contraction vanishes, leaving $-3C-C=-4C$. Subtracting the separated values from the required ones gives
\[
\left.R^0\right|_{\rm contact}
=(0,-4C,-2C)-(0,2\alpha^2C,-2C)
=\big(0,-(4+2\alpha^2)C,0\big).
\]
The entire difference lies in $\mathsf B$. In this ordering, the moving insertion and the one at the origin both have charge $+1$. A local change of the force at the origin would therefore carry charge $+2$. We can look for this operator directly, without using the value required by the Ward identity.

\subsection{Mixed Bulk--Defect Propagator under Translation}
\label{sec:ward-translated}

\noindent
A rigid translation of the plane changes a defect field's position relative to a fixed bulk fermion. Since the plane keeps its shape, we can equivalently hold it fixed and move the bulk probe the same distance in the opposite direction. The two-point function of these fields is called the mixed bulk--defect propagator. Its shape derivative under translation therefore reduces to an ordinary spatial derivative. This relation lets us identify the fields inserted by a variation of the displacement itself.
\\

\noindent
Write the normal coordinates of a bulk point as $X_\perp^i=X^{i+2}$ for $i=1,2$, consistently with the ambient coordinate ordering in Sec.~\ref{sec:geometry}. Use $z_\perp=X_\perp^1+\ii X_\perp^2$, $w\in\mathbb C$ for the tangent separation from a defect insertion, and $\mathscr L=|z_\perp|^2+|w|^2>0$ for their squared distance. The four-point cross ratio remains $z$. For the two sequences of outward angular modes, define $w_{\rm t}=\bar w$ and $\nu=\alpha+n$ on the $A^\dagger$ leg, and $w_{\rm t}=w$ and $\nu=-\alpha+n$ on the $B$ leg. With a unit-normalized defect fermion, both propagators take the form
\begin{equation}
U_\nu(z_\perp,w)
=\sqrt{\frac{1+\nu}{2\pi^2}}\,
\frac{z_\perp^\nu}{\mathscr L^{\,2+\nu}}
\begin{pmatrix}w_{\rm t}\\ z_\perp\end{pmatrix},
\qquad \nu=\pm\alpha+n,\quad n\in\mathbb Z_{\geq0}.
\label{eq:mixed-propagator-main}
\end{equation}
The two fields in the displacement occupy the $n=0$ endpoints of their respective sequences. A transverse derivative connects adjacent modes, so we also need the $n=1$ term in each sequence, whose exponent exceeds the endpoint exponent by one. For the $A^\dagger$ leg, the bulk probe is $\psi$ and the first column of $\sigma^\mu X_\mu$ is $(\bar w,-\ii z_\perp)^{\mathsf T}$ in the Cartesian basis of Eq.~\eqref{eq:weyl-pauli-basis}. For the $B$ leg, the bulk probe is $\widetilde\psi$ and the second row is $(-\ii z_\perp,w)$, up to the common sign from reversing the separation. Multiplying the normal numerator by $\ii$ and putting it second gives $(\bar w,z_\perp)$ for the first leg and $(w,z_\perp)$ for the second. This fixed rephasing is independent of the angular exponent.
\\

\noindent
The two probes have opposite flavor charges, so the normal factors at their endpoints are $z_\perp^{\alpha}$ and $z_\perp^{-\alpha}$, respectively. In both sequences, the normal numerator is holomorphic in $z_\perp$. Each mixed propagator scales as $(\text{length})^{-3-\nu}$, since the bulk fermion dimension $3/2$ and defect dimension $3/2+\nu$ add to $3+\nu$. For $z_\perp=\rho\exp(\ii\vartheta)$, $\rho>0$, choose $0<\vartheta<2\pi$ in a chart with its cut on the positive real axis. Then, $z_\perp^\nu=\exp[\nu(\ln\rho+\ii\vartheta)]$. Continuing through a full turn produces $\exp(2\pi\ii\nu)=\exp(\pm2\pi\ii\alpha)$, independent of $n$.
\\

\noindent
A rigid normal translation of the plane by $a\in\mathbb R^2$, identified with $(0,0,a^1,a^2)$ in the ambient space, replaces a bulk coordinate $X$ by $X-a$ when the defect insertion is kept at its original tangent coordinate. We work in local charts outside the region swept by the angular cut, with the flat potential gauged away. Parallel transport of the charged probes fixes their phases as the plane moves. In a general gauge, the derivatives below are covariant derivatives. The neutral composite and its norm are independent of the choice of local phase basis for the charged fields.

\subsubsection{Normalization of Adjacent Angular Modes}

\noindent
The sign of the endpoint exponent fixes the boundary condition of the radial Green function. It hence affects the relative normalization of adjacent modes. The two sequences start at $\alpha$ and $-\alpha$ and increase in integer steps, so $\nu>-1/2$ throughout. To trace the effect of the boundary condition, we first examine the scalar radial mode of the free propagator before applying the Weyl numerator~\cite{Bianchi:2021snj}. The special functions in the radial construction are the modified Bessel functions $I_\nu,K_\nu$ and the ordinary order-zero Bessel function $J_0$. For positive $u$ and the real orders used here, their defining representations are
\begin{align}
I_\nu(u)&=\sum_{j=0}^{\infty}
\frac{(u/2)^{2j+\nu}}{j!\Gamma(j+\nu+1)},\nonumber\\
K_\nu(u)&=\frac12(u/2)^{-\nu}
\int_0^\infty t^{\nu-1}
\exp\left(-t-\frac{u^2}{4t}\right)dt,\nonumber\\
J_0(u)&=\frac1{2\pi}\int_0^{2\pi}
\exp(\ii u\cos\vartheta)\,d\vartheta .
\end{align}
The angular average also gives $J_0(0)=1$ by continuity. The sum index $j$ takes nonnegative integer values independently of the angular level $n$. The power series uses $0!=1$ and $j!=1\cdot2\cdots j$ for $j\geq1$. The functions $I_\nu$ and $K_\nu$ solve $u^2f''+uf'-(u^2+\nu^2)f=0$. $K_\nu$ decays at large positive argument, while the selected $I_\nu$ power fixes the boundary behavior at small radius. When $\nu<0$, the exterior radial power diverges at the axis. This is the exterior mode selected by the regular interior, as derived in Sec.~\ref{sec:monodromy-main}. The gamma function is defined in Appendix~\ref{sec:displacement-normalization}.
\\

\noindent
Let $\rho'>0$ be the distance of the source from the plane and $\rho=|z_\perp|>\rho'$. Fourier transformation along the plane gives a tangent momentum $\boldsymbol p\in\mathbb R^2$ of magnitude $p=|\boldsymbol p|$. We solve the radial equation for $p>0$ and take the lower endpoint of the momentum integral as an improper limit. For this mode, the Green function obeys
\[
\left[-\partial_\rho^2-\rho^{-1}\partial_\rho+
\frac{\nu^2}{\rho^2}+p^2\right]g_\nu(\rho,\rho')
=\frac{\delta(\rho-\rho')}{\rho}.
\]
For $\rho\ne\rho'$, the equation is homogeneous. The inner solution must satisfy the prescribed boundary condition, and the outer one must decay. A jump in $g_\nu$ itself would produce a derivative of the delta function in the differential equation. The source contains only an undifferentiated delta function, so the two solutions must agree at $\rho=\rho'$. With $\rho_< =\min(\rho,\rho')$ and $\rho_> =\max(\rho,\rho')$, these conditions imply
\[
g_\nu(\rho,\rho')=c_\nu I_\nu(p\rho_<)K_\nu(p\rho_>).
\]
To determine the coefficient $c_\nu$, define the Wronskian of the two radial solutions as the determinant
\[
\mathcal W_\nu(u)=I_\nu(u)K_\nu'(u)-I_\nu'(u)K_\nu(u),
\]
where a prime denotes differentiation with respect to the argument $u$. Substitution of the radial equation yields $\mathcal W_\nu'=-\mathcal W_\nu/u$. Hence, $u\mathcal W_\nu$ is constant. In the large positive $u$ limit at fixed $\nu$, the leading forms $I_\nu(u)\sim\exp(u)/\sqrt{2\pi u}$ and $K_\nu(u)\sim\sqrt{\pi/(2u)}\exp(-u)$ give $I_\nu'/I_\nu\to1$ and $K_\nu'/K_\nu\to-1$~\cite{Olver:2010ouy}. Thus, $u\mathcal W_\nu=-1$.
\\

\noindent
The first two radial terms combine into $-\partial_\rho(\rho\partial_\rho g_\nu)$ after multiplication by $\rho$. On integrating from $\rho'-\epsilon$ to $\rho'+\epsilon$ for $0<\epsilon<\rho'$ and taking $\epsilon\to0^+$, the bounded terms give zero. The delta function integrates to one. Thus,
\[
[\rho\partial_\rho g_\nu]_{\rho'-}^{\rho'+}
=c_\nu p\rho'\mathcal W_\nu(p\rho')=-c_\nu=-1 .
\]
The bracket means the value just outside the source radius minus the value just inside it. The coefficient is therefore $c_\nu=1$ for all the orders considered here.
\\

\noindent
Strip off the source power and phase and let $\rho'\to0^+$ at fixed $\rho>0$ and $w\in\mathbb C$. The factor from the normal angular Fourier series is $1/(2\pi)$. In the tangent directions, the polar momentum measure gives
\[
\int_0^{2\pi}\frac{p\,dp\,d\varphi}{(2\pi)^2}
\exp(\ii p|w|\cos\varphi)
=\frac{p\,dp}{2\pi}J_0(p|w|).
\]
Using $I_\nu(u)\sim(u/2)^\nu/\Gamma(1+\nu)$ for the source factor, we obtain
\begin{equation}
K^{\rm sc}_\nu
=\frac{(z_\perp/\rho)^\nu}{4\pi^2\,2^\nu\Gamma(1+\nu)}
\int_0^\infty p^{1+\nu} J_0(p|w|)K_\nu(p\rho)\,dp .
\label{eq:r0-mixed-spinor}
\end{equation}
At fixed $\rho>0$, one can take the source limit inside this integral. Near $p=0$, the bound $K_\nu(p\rho)=O(p^{-|\nu|})$ for $\nu\ne0$ gives a power $p^{1+\nu-|\nu|}$ in the integrand. The exponent exceeds $-1$ because $\nu>-1/2$ for every mode used here. At large $p$, the decay for $\rho'<\rho/2$ is bounded by a polynomial times $\exp(-p\rho/2)$. The required integral is
\[
\int_0^\infty dp\,p^{1+\nu}J_0(p|w|)K_\nu(p\rho)
=\frac{2^\nu\Gamma(1+\nu)\rho^\nu}{\mathscr L^{1+\nu}}.
\]
This Bessel integral holds for $\rho>0$, $|w|\geq0$, and $\nu>-1$. To derive it, insert the displayed integral representation of $K_\nu(p\rho)$ and use the two-dimensional Gaussian Fourier integral
\begin{equation}
\int_0^\infty p\,J_0(p|w|)\exp(-ap^2)\,dp
=\frac1{2a}\exp\left(-\frac{|w|^2}{4a}\right),\qquad a>0.
\end{equation}
Indeed, the Cartesian integral of $\exp(-a|\boldsymbol p|^2+\ii\boldsymbol p\cdot\boldsymbol w)$ over $\mathbb R^2$, where $\boldsymbol w=(\operatorname{Re}w,\operatorname{Im}w)$, factors into two Gaussian integrals. Their product is $(\pi/a)\exp(-|w|^2/(4a))$. In polar coordinates, the same integral gives $2\pi$ times the left-hand side. The interchange of the $p$ and $t$ integrals is justified by $|J_0(p|w|)|\leq1$. Dropping this Bessel factor gives an absolute bound proportional to $\int_0^\infty t^\nu\exp(-t)\,dt$, finite for $\nu>-1$. With $a=\rho^2/(4t)$, the remaining integral is
\begin{equation}
\frac{(\rho/2)^{-\nu}}{\rho^2}
\int_0^\infty t^\nu
\exp\left(-\frac{\mathscr L}{\rho^2}t\right)dt
=\frac{2^\nu\Gamma(1+\nu)\rho^\nu}{\mathscr L^{1+\nu}},
\end{equation}
which also makes the convergence requirement $\nu>-1$ explicit. The phase $(z_\perp/\rho)^\nu$ restores the holomorphic power $z_\perp^\nu$.
\\

\noindent
Define $\partial_{\parallel}=\partial_w$ on the $A^\dagger$ leg and $\partial_{\parallel}=\partial_{\bar w}$ on the $B$ leg, so that $\partial_{\parallel}\mathscr L=w_{\rm t}$. In this spinor basis, the scalar endpoint kernel and the rephased Weyl propagator obey
\begin{align}
K^{\mathrm{sc}}_\nu(z_\perp,w)
&=\frac{z_\perp^\nu}{4\pi^2\mathscr L^{1+\nu}},\nonumber\\
-2\begin{pmatrix}\partial_{\parallel}\\\partial_{\bar z_\perp}\end{pmatrix}
K^{\mathrm{sc}}_\nu
&=N_\nu\frac{z_\perp^\nu}{\mathscr L^{2+\nu}}
\begin{pmatrix}w_{\rm t}\\z_\perp\end{pmatrix},
\qquad N_\nu=\frac{1+\nu}{2\pi^2}.
\label{eq:mixed-column-normalization-main}
\end{align}
For $w=x^1+\ii x^2$, the Wirtinger derivatives, which differentiate a coordinate and its complex conjugate as independent variables, are $\partial_w=(\partial_{x^1}-\ii\partial_{x^2})/2$ and $\partial_{\bar z_\perp}=(\partial_{X_\perp^1}+\ii\partial_{X_\perp^2})/2$. The conjugate derivative is $\partial_{\bar w}=(\partial_{x^1}+\ii\partial_{x^2})/2$. These derivatives obey $\partial_w\mathscr L=\bar w$, $\partial_{\bar w}\mathscr L=w$, $\partial_{\bar z_\perp}\mathscr L=z_\perp$, and $\partial_{\bar z_\perp}z_\perp^\nu=0$ on the fixed branch.
\\

\noindent
Taking $\rho\to0^+$ at fixed $w\ne0$ and stripping $z_\perp^\nu$, we obtain a fermion two-point function with coefficient $N_\nu$. Dividing the column by $\sqrt{N_\nu}$ therefore produces Eq.~\eqref{eq:mixed-propagator-main}. This relative normalization between adjacent modes is needed because the translation coefficient compares two different unit-normalized defect operators.

\subsubsection{Local Operator from Repeated Translation}
\label{app:local-operator-from-repeated-translation}

\noindent
Both numerator entries in Eq.~\eqref{eq:mixed-propagator-main} are holomorphic in $z_\perp$. Only the denominator depends on $\bar z_\perp$. Using $\partial_{\bar z_\perp}\mathscr L=z_\perp$, we obtain
\[
\partial_{\bar z_\perp}U_\nu
=-(2+\nu)\sqrt{\frac{1+\nu}{2\pi^2}}\,
\frac{z_\perp^{\nu+1}}{\mathscr L^{3+\nu}}
\begin{pmatrix}w_{\rm t}\\z_\perp\end{pmatrix}.
\]
The unit circular vector $(1,\ii)/\sqrt2$ acts by $(\partial_{X_\perp^1}+\ii\partial_{X_\perp^2})/\sqrt2=\sqrt2\,\partial_{\bar z_\perp}$. The derivative raises the power of $z_\perp$ in the prefactor and the power of $\mathscr L$ in the denominator by one each. The column is unchanged. Only the normalization still needs to be matched. Comparing the preceding expression with $U_{\nu+1}$, we find
\begin{equation}
\begin{aligned}
\sqrt2\,\partial_{\bar z_\perp}U_\nu
&=-d_\nu U_{\nu+1},\\
d_\nu&=\sqrt2(2+\nu)
\sqrt{\frac{1+\nu}{2+\nu}}
=\sqrt{2(1+\nu)(2+\nu)}.
\end{aligned}
\label{eq:raising-main}
\end{equation}
A derivative in the $+$ direction raises the exponent of a single field from $\nu$ to $\nu+1$. To follow its action on the two fermion fields in a displacement, hold two charged probes at distinct bulk points $X,Y$ off the plane and form $\mathcal P=\psi(X)\widetilde\psi(Y)$ with fixed spinor components. On the plane displaced by $a=(a^1,a^2)$, insert $D_+$ at tangent coordinate zero and write $F(a)=\langle D_+(0)\mathcal P\rangle_{a,c}$. Here, the subscript $c$ removes the product of the separate averages of the insertion and the probe pair. Translating back to the original plane sends $X$ to $X-a$ and $Y$ to $Y-a$ in the normal directions, with the phases transported as above. For $Z=X,Y$, set $\partial_+^Z=\sqrt2\,\partial_{\bar z_\perp^Z}$ and let $\partial_+^a=(\partial_{a^1}+\ii\partial_{a^2})/\sqrt2$. The chain rule gives
\[
\left.\partial_+^a F(a)\right|_{a=0}
=-(\partial_+^X+\partial_+^Y)F(0).
\]
The minus signs arise because the probes are held fixed while the surface moves.
\\

\noindent
We can compute the same derivative by holding the probes fixed and varying the surface directly. Differentiate the insertion and the statistical weight separately as in Eq.~\eqref{eq:profile-chain}. The translation profile is constant, so the second derivative of the microscopic coupling is integrated against $1$. In particular, $\int_{\mathbb R^2}d^2x\,\delta^{(2)}(x)B_{++}(0)=B_{++}(0)$. For a derivative of the delta function in the relative coordinate, integration by parts transfers the derivative to the constant profile, yielding zero. In the same local phase convention, we obtain
\[
\begin{aligned}
\left.\partial_+^a F(a)\right|_{a=0}
&=\langle B_{++}(0)\mathcal P\rangle_c\\
&\quad+\int_{\mathbb R^2}d^2x\,
\langle D_+(x)D_+(0)\mathcal P\rangle_{c,\mathrm{sep}} .
\end{aligned}
\]
The integral on the right vanishes because no contraction can pair all the fermions. Each $D_+$ supplies one $A^\dagger$ and one $B$. The two modes are distinct, and neither appears with its conjugate in the other $D_+$. Even if both external probes contract with these fields, two of the four fields remain unpaired. Only the correlation of the local operator $B_{++}$ with the probes survives. The constant translation profile cannot detect derivatives of a delta function. The charge-two spectral bound in Appendix~\ref{sec:all-collisions-main} excludes them on $0<|\alpha|<1/2$ for the present microscopic coupling.
\\

\noindent
Let $U^X_\alpha$ and $U^Y_{-\alpha}$ denote the two columns with their respective spinor conventions, and let $X,Y$ denote the bulk coordinates. The first shape variation has already inserted $D_+$ in $F(a)$. For the second variation, we differentiate this correlation once with respect to the translation. Both probes move relative to the plane, so the product rule gives two terms. In each term, only one of the two columns changes. Up to the common ordering of the external fermion indices, we obtain
\begin{equation}
\begin{aligned}
-(\partial_+^X+\partial_+^Y)
(U^X_\alpha\otimes U^Y_{-\alpha})
&=d_\alpha U^X_{\alpha+1}\otimes U^Y_{-\alpha}\\
&\quad+d_{-\alpha}U^X_\alpha\otimes U^Y_{1-\alpha}.
\end{aligned}
\label{eq:r0-translation-raising}
\end{equation}
The two summands have different angular dependence on the two bulk points. For example, use the first entry of each column and write the normal angles of $X,Y$ as $\vartheta_X,\vartheta_Y\in(0,2\pi)$. Dividing by the common phase $\exp[\ii\alpha(\vartheta_X-\vartheta_Y)]$ leaves $\exp(\ii\vartheta_X)$ in the first summand and $\exp(\ii\vartheta_Y)$ in the second. Multiplying by $\exp(-\ii\vartheta_X)$ and averaging both angles with measure $d\vartheta_Xd\vartheta_Y/(2\pi)^2$ isolates the first coefficient. Interchanging the angles isolates the second. This argument works for nonzero tangent separations, where the first entries of both columns are available.
\\

\noindent
To identify the two replacements explicitly, use the unit-normalized angular modes of Eq.~\eqref{eq:angular-spectrum-main} and write $A=\psi_0$, $B=\psi_{-1}$, $A_1=\psi_1$, and $B_1=\psi_{-2}$. Here, $B$ and $B_1$ denote individual fermion fields, while $B_{++}$ is the local operator created by two shape variations. The outgoing neighbors have dimensions $\Delta_{A_1}=5/2+\alpha$ and $\Delta_{B_1}=5/2-\alpha$, and their tangent spins equal those of $A$ and $B$, respectively. In the phase convention of Sec.~\ref{sec:fourpoint-main}, the displacement is $D_+=\zeta_\alpha\sqrt C\,A^\dagger B$, where $\zeta_\alpha=\ii\operatorname{sgn}(\alpha)$. Translating the defect keeps $\alpha$ fixed, so both terms in Eq.~\eqref{eq:r0-translation-raising} inherit the same factor $\zeta_\alpha$. Including it in each raised bilinear gives
\begin{align}
\mathcal O_1&=\zeta_\alpha A_1^\dagger B,\qquad
\mathcal O_2=\zeta_\alpha A^\dagger B_1,\nonumber\\
B_{++}&=\sqrt C\left(d_\alpha\mathcal O_1+
d_{-\alpha}\mathcal O_2\right),
\qquad B_{--}=B_{++}^\dagger .
\end{align}
Each replacement raises the dimension and normal charge by one, so the bilinears have dimension four, normal charge two, and tangent spin zero. In particular, $\ell_{A_1}-\ell_B=\ell_A-\ell_{B_1}=2$, which fixes which outgoing mode accompanies each $d_\nu$.
\\

\noindent
Their distinct raised modes make the cross contraction vanish. In contrast, each diagonal contraction is the product of two fermion propagators whose dimensions add to four and whose tangent spins cancel. The minus sign from reversing the conjugate fermion contraction cancels the oddness of its propagator under $w\mapsto-w$, so both diagonal coefficients are positive. Thus, $\langle\mathcal O_a(w)\mathcal O_b^\dagger(0)\rangle=\delta_{ab}/|w|^8$ for $a,b\in\{1,2\}$, which index the two bilinears. The phase cancels because $\zeta_\alpha\bar\zeta_\alpha=1$. The two squared raising coefficients consequently add without an interference term,
\begin{align}
\langle B_{++}(w)B_{--}(0)\rangle
&=\frac{N_B}{|w|^8},\nonumber\\
N_B&=2C\big[(1+\alpha)(2+\alpha)+(1-\alpha)(2-\alpha)\big]
=(8+4\alpha^2)C.
\label{eq:contactnorm}
\end{align}
The number $N_B$ measures the strength of the correlation between two local changes of the force. Its value is positive. Comparing with the missing contribution in ordering $\mathsf B$, we find that the logarithmic integral must assign this correlation the weight $-1/2$. We now derive that weight from the measurement itself.
\\

\noindent
First, fix the counting of coincident derivatives. The local term quadratic in the height is $\frac12\int_{\mathbb R^2}d^2x\,v^r(x)v^s(x)B_{rs}(x)$, summed over $r,s\in\{1,2\}$. The symmetry $B_{rs}=B_{sr}$ follows from commutativity of the two shape derivatives. For fixed $r,s=1,2$ and $x,y\in\mathbb R^2$, this gives
\[
\begin{aligned}
&\frac{\delta^2}{\delta v^r(x)\,\delta v^s(y)}
\left[\frac12\sum_{i,j=1}^2\int_{\mathbb R^2}
d^2w\,v^i(w)v^j(w)B_{ij}(w)\right]\\
&\hspace{8mm}=\frac12\big[B_{rs}(x)+B_{sr}(x)\big]\delta^{(2)}(x-y)
=B_{rs}(x)\delta^{(2)}(x-y).
\end{aligned}
\]
Here, the vertices inside the quadratic term are evaluated on the undeformed plane. Thus, the two assignments of the derivatives cancel the factor $1/2$, even for equal indices. The connected fourth variation consequently contains one $\langle B_{rs}(x)B_{tu}(y)\rangle_c$ for each unordered partition into two pairs, with the corresponding pair delta functions. This convention fixes the combinatorial factor in the radial contact calculation. The coefficients $d_\alpha$ and $d_{-\alpha}$ are already determined by the translated propagators. At the same time, the logarithmic Ward identity constrains only their squared sum through $N_B$. In particular, the channel $(++|--)$ contributes
\begin{equation}
\delta^{(2)}(x_1-x_2)\delta^{(2)}(x_3-x_4)
\frac{(8+4\alpha^2)C}{|x_1-x_3|^8},
\qquad x_1\ne x_3 .
\label{eq:r0-micro-norm}
\end{equation}
The two delta functions each supply two powers of inverse length. The total power is twelve, as required for four dimension-three operators.

\subsection{Radial Ordering and Contact Weight}
\label{sec:ward-pair-reduction}

\noindent
The weight $\ln|z|$ in Sec.~\ref{sec:body-logarithmic-weight-from-radial-ordering} diverges at zero and at infinity, exactly where a moving insertion can meet a fixed one. An ordinary delta function acts on a smooth weight by evaluating it at the contact. Direct evaluation of the logarithm there would be undefined. We therefore return to the two integration domains whose difference produces the logarithm and let the contact act on the original profiles. With the hard insertions fixed at the origin and infinity, we integrate the two soft insertions at $x,y\in\mathbb C$ against the translation profile $1$ and the special-conformal profile $|y|^2$, respectively. Let $Q_{>,<}$ be this integrated fourth variation over $|x|>1$, $|y|<1$, and let $Q_{<,>}$ use $|x|<1$, $|y|>1$. The unit circle fixes an arbitrary reference length.
\\

\noindent
In the coordinate $\ln r_{\parallel}$ for $r_{\parallel}>0$, rescaling the radius amounts to a translation. The circle at $r_{\parallel}=1$ separates negative from positive values of this coordinate. The two integration domains therefore put the two transformations in opposite orders. In the normalization of Eq.~\eqref{eq:ward-tensor-main}, their commutator gives
\begin{equation}
R^0=\frac12\big(Q_{>,<}-Q_{<,>}\big).
\label{eq:radial-commutator-main}
\end{equation}
For separated points, put $y=Y\exp(\ii\varphi)$ and $x=Yz\exp(\ii\varphi)$, with $Y>0$ and $0\leq\varphi<2\pi$. Here, $Y=|y|$ is a positive radial coordinate, and $z=x/y\in\mathbb C$. At fixed $y$, the map $z\mapsto x=yz$ rotates and rescales area by $Y^2$. Multiplication by $d^2y=Y\,dY\,d\varphi$ gives $d^2x\,d^2y=Y^3dY\,d\varphi\,d^2z$. To see the scale weight of the correlator, denote its four-site function by $G_{urst}(x_1,x_2,x_3,x_4)$ before taking any point to infinity. Dilation of all four positions contributes $Y^{-12}$. After removing the common rotation, the factor from the insertion at infinity gives
\[
\begin{aligned}
\lim_{R\to+\infty} R^6Y^{-12}G_{urst}(R/Y,z,1,0)
&=Y^{-6}\lim_{L\to+\infty} L^6G_{urst}(L,z,1,0),
\end{aligned}
\]
where $L=R/Y>0$ and $Y$ is fixed. Thus, the correlator with hard points at zero and infinity has scale weight $Y^{-6}$. Multiplication by the special-conformal profile $|y|^2=Y^2$ consequently leaves
\begin{equation}
(Y^3dY\,d\varphi\,d^2z)Y^{-6}Y^2
=d\varphi\,\frac{dY}{Y}\,d^2z.
\label{eq:radial-measure-main}
\end{equation}
The extra six powers of $Y$ come from normalizing the insertion at infinity. The measure $dY/Y$ assigns equal weight to any two intervals with the same ratio of endpoints. To find the endpoints, substitute $|x|=Y|z|$ and $|y|=Y$ into the two radial orderings. The domains become
\[
\begin{array}{lll}
Q_{>,<}:& |z|>1,& |z|^{-1}<Y<1,\\
Q_{<,>}:& |z|<1,& 1<Y<|z|^{-1}.
\end{array}
\]
The first domain gives $\int_{|z|^{-1}}^1dY/Y=\ln|z|$. The second gives $\int_1^{|z|^{-1}}dY/Y=-\ln|z|$ and enters with a minus sign. Thus, Eq.~\eqref{eq:radial-commutator-main} generates the same weight $\ln|z|$ throughout the plane. The angular integral $2\pi$ and the factor $1/2$ give the coefficient $\pi$ in $R^0$. For the separated term, these changes of variables hold first for $\operatorname{Re}\eta>1+2|\alpha|$ in Eq.~\eqref{eq:finitepart-main}. Continuing the resulting integral to $\eta=0$ fixes its finite part.
\\

\noindent
For a local vertex, we retain the two original domains until the delta functions have acted. For example, when $x=0$, the variable $z=x/y$ can vanish identically on the support of the distribution. Evaluating $\ln|z|$ there would be undefined.
\\

\noindent
For distributions, the radial cut can be defined by a smooth test before taking the second hard point to infinity. Choose a smooth real function $\chi(t)$ that is zero for all sufficiently negative $t$ and one for all sufficiently positive $t$. Replace the difference of the two domain indicators by
\begin{equation}
S_\chi(x,y)=\chi(\ln|x|)-\chi(\ln|y|),
\qquad
\int_{\mathbb R}[\chi(t+a)-\chi(t)]dt=a,
\qquad a\in\mathbb R.
\label{eq:smooth-radial-switch-main}
\end{equation}
Here, $\chi$ is a smooth approximation to the radial step. Its derivative has compact support in $\mathbb R$. Thus, we can differentiate the integral under the integral sign, obtaining $\int_{\mathbb R}\chi'(t+a)\,dt=\chi(+\infty)-\chi(-\infty)=1$. The integral vanishes at $a=0$, which fixes it to $a$ for every real shift. With $t=\ln Y$ and $a=\ln|z|$, it gives exactly the separated logarithmic weight already derived. The functions extend smoothly to $0$ and $\infty$ because they are constant near these points.
\\

\noindent
Keep the hard points at $0$ and $R\widehat e$, where $\widehat e$ is a unit tangent vector and $R$ lies beyond the transition region of $\chi$, until after pairing the contact distributions. A triple contact involving both soft insertions and the hard origin lies in a neighborhood where $S_\chi$ is identically zero, and the same holds for a triple contact at the second hard point. Every derivative of the test consequently vanishes on these supports, so differentiated triple contacts contribute zero without using the separate sphere-test argument. A triple or total contact containing both distinct hard points has empty support.
\\

\noindent
A single pair contact would leave a three-point function of one local operator and two displacements. For the present model, the only candidate is the charge-two operator or its conjugate. Its three-point function vanishes because neither displacement contains the raised mode needed for a contraction. We give the full argument from the spectrum in Appendix~\ref{sec:all-collisions-main}.
\\

\noindent
In ordering $\mathsf B$, each moving insertion can meet a fixed insertion of the same charge. The translation acts at the origin, and the special conformal transformation acts at $R\widehat e$. Only $Q_{<,>}$ includes these positions, so the switch has value $S_\chi(0,R\widehat e)=-1$. The limit $R\to+\infty$ is taken after the two-pair delta functions have acted. Its normalized value is
\[
\lim_{R\to+\infty}R^6\,R^2\,\frac{N_B}{R^8}=N_B.
\]
The first factor normalizes $D(\infty)$. The second is the quadratic height at distance $R$, and the last is the two-point function of the dimension-four pair operators. Their powers of $R$ cancel exactly.
\\

\noindent
In ordering $\mathsf H$, the equal-charge pairing is reversed. The quadratic profile now acts at the origin, where it vanishes. In the inverted tangent chart $\widehat y=y/|y|^2$, a normal shape source transforms as $\widehat v(\widehat y)=|\widehat y|^2v(y)$ at linear order. Thus, the translation profile becomes $|\widehat y|^2$ and the special-conformal profile becomes $1$, which also explains their respective zero and finite values at infinity.
\\

\noindent
In ordering $\mathsf A$, the two moving charges have the same sign. A contact between them would put both at the same radius, which neither integration domain allows. The smooth switch gives the same conclusion, since $S_\chi(x,x)=0$. The charge-two vertex contains no derivative of a delta function, so only the values of this switch are needed. For $\mathsf B$, the switch value $-1$ multiplies the factor $1/2$ in Eq.~\eqref{eq:radial-commutator-main}. Thus, the contact contributes $-N_B/2$, and the full answer is
\begin{equation}
R^0_{\mathsf B}
=2\alpha^2C-\frac{N_B}{2}
=2\alpha^2C-(4+2\alpha^2)C=-4C.
\label{eq:contact-completion-main}
\end{equation}
In real normal components, the correction and its projector are
\begin{align}
\Delta R^0_{rstu}&=-\frac{N_B}{2}\Pi^{(2)}_{rt,su},\nonumber\\
\Pi^{(2)}_{rt,su}
&=\frac12\big(\delta_{rs}\delta_{tu}+\delta_{ru}\delta_{st}
-\delta_{rt}\delta_{su}\big).
\end{align}
For any symmetric normal tensor $v_{su}$, this projector gives, for $r,t\in\{1,2\}$,
\[
\sum_{s=1}^2\sum_{u=1}^2 \Pi^{(2)}_{rt,su}v_{su}
=\tfrac12\left(v_{rt}+v_{tr}-\delta_{rt}\sum_{s=1}^2 v_{ss}\right)
=v_{rt}-\tfrac12\delta_{rt}\operatorname{tr}v .
\]
Its trace vanishes because $\sum_{r=1}^2\delta_{rr}=2$, and a second application leaves this traceless part unchanged. It therefore retains precisely the symmetric traceless, or normal-charge-two, sector. Its circular components in $(\mathsf A,\mathsf B,\mathsf H)$ are $(0,1,0)$, in agreement with the explicit contact support.
\\

\noindent
This calculation has a simple extension that makes the role of the two profiles explicit. Replace the soft profiles $1$ and $|y|^2$ in the radial difference by smooth scalar profiles $F(x)$ and $G(y)$ in directions $r$ and $s$, respectively. For a profile $F$ smooth in the inverted chart as a normal displacement, write
\[
F_\infty=\lim_{R\to+\infty}R^{-2}F(R\widehat e),
\]
and define $G_\infty$ in the same way. These limits are the transformed profiles evaluated at the inverted origin. With the hard indices $t,u$ fixed, denote the contribution of the two pair vertices to the half-difference by $\Delta R_{rstu}[F,G]$. The two possible assignments give
\begin{equation}
\begin{aligned}
\Delta R_{rstu}[F,G]=\frac{N_B}{2}
\big[&F_\infty G(0)\,\Pi^{(2)}_{ru,st}\\
&-F(0)G_\infty\,\Pi^{(2)}_{rt,su}\big].
\end{aligned}
\label{eq:radial-endpoint-profiles}
\end{equation}
Indeed, on $x=R\widehat e$, $y=0$, the switch is $+1$ and the hard normalization times the pair kernel is $R^6 N_B/R^8=N_B/R^2$. The factor $R^{-2}$ converts the first profile to $F_\infty$. On $x=0$, $y=R\widehat e$, the switch is $-1$ and the second profile supplies $G_\infty$. Only the endpoint values enter because neither delta function is differentiated. This formula concerns the pair contribution alone, so it also applies when a symmetry does not fix the full integral for arbitrary profiles.

\subsubsection{Linear and Quadratic Profiles}
\label{app:linear-and-quadratic-profiles}

\noindent
The linear weight $f_1$ corresponds to two rotations, each mixing a normal coordinate with a tangent coordinate. For each $a,r\in\{1,2\}$, let $m_{a,\perp r}=X^a\partial_{\perp r}-X_\perp^r\partial_a$, with $X^a=x^a$ on the plane. The normal profile on the plane is $x^a$ in direction $r$. Summing the products of the two linear profiles gives $x\cdot y=Y^2\operatorname{Re}z$ in the coordinates of Eq.~\eqref{eq:radial-measure-main}. The same scale integration now yields $f_1(z)\ln|z|$. Each profile is zero at the hard origin and remains linear in the inverted chart at infinity. Both evaluations of the undifferentiated double-pair contact therefore vanish. For fixed $a$, the first rotation acts on the coefficient $X^a$ of the second by $m_{a,\perp r}X^a=-X_\perp^r$. The terms proportional to $\partial_a$ cancel upon antisymmetrizing $r$ and $s$. Hence,
\[
\tfrac12\sum_{a=1}^2[m_{a,\perp r},m_{a,\perp s}]
=\tfrac12\sum_{a=1}^2
\big(-X_\perp^r\partial_{\perp s}+X_\perp^s\partial_{\perp r}\big)
=-m_{rs} .
\]
Acting on $D_t(0)$ gives the same three entries $(0,C,-C)$ after pairing with $D_u(\infty)$. Equivalently, for $F(x)=x^a$ and $G(y)=y^a$ with fixed $a=1,2$, each bracketed term in Eq.~\eqref{eq:radial-endpoint-profiles} vanishes separately. The linear measurement therefore receives no correction from $N_B$.
\\

\noindent
For $f_2$, the quadratic profile belongs to the first soft insertion, producing $|x|^2=Y^2|z|^2$. Inversion interchanges the hard points, exchanges the constant and quadratic profiles, and changes the sign of the radial ordering. This gives $R^2_{rstu}=-R^0_{rsut}$ including the contact term. To reconstruct the real components directly, write the tensor as
\[
a_1\delta_{rs}\delta_{tu}
+a_2\delta_{rt}\delta_{su}
+a_3\delta_{ru}\delta_{st}.
\]
The basis coefficients $a_1,a_2,a_3$ depend on the chosen profile $j\in\{0,1,2\}$. For fixed $j$, the circular entries $(R^j_{\mathsf A},R^j_{\mathsf B},R^j_{\mathsf H})$ are $(a_2+a_3,a_1+a_3,a_1+a_2)$. Adding the last two and subtracting the first gives $2a_1$. The complete inversion is
\[
\begin{pmatrix}a_1\\a_2\\a_3\end{pmatrix}
=\frac12
\begin{pmatrix}-1&1&1\\1&-1&1\\1&1&-1\end{pmatrix}
\begin{pmatrix}R^j_{\mathsf A}\\R^j_{\mathsf B}\\R^j_{\mathsf H}\end{pmatrix}.
\]
For $j=2$, exchanging the hard charges sends $\mathsf A$ to itself and interchanges $\mathsf B$ and $\mathsf H$. For $F(x)=|x|^2$ and $G(y)=1$, Eq.~\eqref{eq:radial-endpoint-profiles} gives $+N_B\Pi^{(2)}_{ru,st}/2$. Its only nonzero entry in these three orderings is $\mathsf H$. The separated and full results are consequently
\[
\left.R^2\right|_{\rm sep}=(0,2C,-2\alpha^2 C),\qquad
R^2=(0,2C,-2\alpha^2 C+N_B/2)=(0,2C,4C).
\]
The same pair of operators thus appears in two radial measurements with opposite signs and disappears in the linear measurement. Applying this inversion to the measured components yields
\begin{equation}
\begin{aligned}
R^0_{rstu}&=-3C\delta_{rs}\delta_{tu}
+C(\delta_{rt}\delta_{su}-\delta_{ru}\delta_{st}),\\
R^1_{rstu}&=-C(\delta_{rt}\delta_{su}-\delta_{ru}\delta_{st}),\\
R^2_{rstu}&=3C\delta_{rs}\delta_{tu}
+C(\delta_{rt}\delta_{su}-\delta_{ru}\delta_{st}).
\end{aligned}
\label{eq:r0-complete}
\end{equation}
These are the logarithmic displacement Ward identities in our normalizations~\cite{Drukker:2025dfm}. The three components suffice because charge neutrality and simultaneous charge reversal restrict this response to the three normal-reflection-even tensors.

\subsection{Leading Response from Vacuum Polarization}
\label{sec:weakflux}

\noindent
At weak flux, the full logarithmic response $R^0_{\mathsf B}=-4C$ starts at order $\alpha^2$, while the connected four-point function at fixed distinct points starts at order $\alpha^4$. Varying the shape before shrinking the flux tube reveals the origin of the lower power. Each applied gauge field carries one factor of $\alpha$ and depends nonlinearly on the shape. Four shape derivatives can therefore act on just two gauge fields. The relevant bulk quantity is the two-current correlator, which describes vacuum polarization, the linear response of the current to an applied field.
\\

\noindent
For a smooth flavor connection $A$, two derivatives of the logarithm of the vacuum Weyl determinant give this correlator. For distinct bulk points $X,Y$, write $\xi=X-Y$ and $S(\xi)=\sigma\!\cdot\!\xi/(2\pi^2|\xi|^4)$ for the free Weyl propagator, where $\sigma\!\cdot\!\xi=\sum_{\mu=1}^4\sigma^\mu\xi^\mu$ in the basis of Eq.~\eqref{eq:weyl-pauli-basis}. This normalization follows by applying $-\sigma\!\cdot\!\partial$ to the Green function $1/(4\pi^2|\xi|^2)$ of the negative four-dimensional Laplacian. In the second derivative of $W=\ln\det[\bar\sigma\!\cdot\!(\partial+\ii A)]$, the sign from differentiating the inverse Dirac operator cancels the two factors of $\ii$ from the source. With $\partial_\mu=\partial/\partial\xi^\mu$ and $\partial^2=\sum_{\mu=1}^4\partial_\mu^2$, the result at $A=0$ is
\[
\operatorname{tr}\!\left[\bar\sigma^\mu S(\xi)\bar\sigma^\nu S(-\xi)\right]
=\frac{\delta_{\mu\nu}-2\xi_\mu\xi_\nu/|\xi|^2}{2\pi^4|\xi|^6}
=\frac{(\delta_{\mu\nu}\partial^2-\partial_\mu\partial_\nu)|\xi|^{-4}}{24\pi^4}.
\]
Here, $\mu,\nu=1,\ldots,4$ are free component indices, and $\operatorname{tr}$ is the two-component spinor trace. To evaluate this trace, use the identity $\sigma^\lambda\bar\sigma^\nu+\sigma^\nu\bar\sigma^\lambda=2\delta_{\lambda\nu}\mathbf1_2$ for $\lambda,\nu\in\{1,2,3,4\}$. It gives
\[
(\sigma\!\cdot\!\xi)\bar\sigma^\nu(\sigma\!\cdot\!\xi)
=2\xi_\nu(\sigma\!\cdot\!\xi)-|\xi|^2\sigma^\nu .
\]
Multiplying by $\bar\sigma^\mu$ and using $\operatorname{tr}(\bar\sigma^\mu\sigma^\nu)=2\delta_{\mu\nu}$ gives $2(2\xi_\mu\xi_\nu-\delta_{\mu\nu}|\xi|^2)$ before the minus sign in $S(-\xi)=-S(\xi)$. The derivative form follows from two identities. In four dimensions, we have $\partial^2|\xi|^{-4}=8|\xi|^{-6}$ and $\partial_\mu\partial_\nu|\xi|^{-4}=-4\delta_{\mu\nu}|\xi|^{-6}+24\xi_\mu\xi_\nu|\xi|^{-8}$. The kernel is transverse, meaning that its divergence in either current index vanishes at separated points. For example, contracting with $\partial_\mu$ gives
\[
\sum_{\mu=1}^4\partial_\mu
\big(\delta_{\mu\nu}\partial^2-\partial_\mu\partial_\nu\big)|\xi|^{-4}
=(\partial_\nu\partial^2-\partial^2\partial_\nu)|\xi|^{-4}=0 .
\]
This cancellation implements current conservation at this order. In particular, gradients of a smooth gauge parameter cannot affect this separated response.
\\

\noindent
Set $F_{\mu\nu}=\partial_\mu A_\nu-\partial_\nu A_\mu$. In the contractions below, repeated ambient indices $\mu,\nu,\lambda$ are summed from $1$ to $4$, and repeated tangent and normal indices $a,b$ and $i$ run separately from $1$ to $2$. For the scalar kernel $|\xi|^{-4}$, we can write the two derivatives in terms of $X$ and $Y$ by using $\partial_{\xi^\mu}=\partial_{X^\mu}=-\partial_{Y^\mu}$. Integrating by parts once at each point then leaves
\[
\begin{aligned}
&-\partial_\lambda A_\mu(X)\partial_\lambda A_\mu(Y)
+\partial_\nu A_\mu(X)\partial_\mu A_\nu(Y)\\
&\qquad=-\tfrac12 F_{\mu\nu}(X)F_{\mu\nu}(Y)
\end{aligned}
\]
multiplying $|X-Y|^{-4}$. Each derivative acts on the field at its own point. Including the factor $1/2$ in the quadratic Taylor coefficient gives the nonlocal part of $W$ at this order,
\[
-\frac{1}{96\pi^4}\int_{\mathbb R^4\times\mathbb R^4}d^4X\,d^4Y\,
\frac{F_{\mu\nu}(X)F_{\mu\nu}(Y)}{|X-Y|^4}.
\]
The displayed expression specifies the kernel off $X=Y$. The radial integral of $|\xi|^{-4}$ at the origin in four dimensions scales as $\int_0^\epsilon d\rho/\rho$ for any $\epsilon>0$. It therefore requires a local subtraction. We subtract the smooth test value at $\xi=0$ inside a small ball and absorb the resulting scale dependence into an integral of $F_{\mu\nu}F_{\mu\nu}$ at one point. We retain the part connecting two separated regions on the surface.
\\

\noindent
Take the core radius $r_c\to0^+$ at fixed nonzero distance between the regions. In this limit, $F$ approaches $2\pi\alpha$ times the Poincar\'e-dual two-form $U_\Sigma$, defined by $\int_M U_\Sigma\wedge\eta=\int_\Sigma\iota^*\eta$ for every compactly supported smooth two-form $\eta$ and embedding $\iota:\Sigma\hookrightarrow M=\mathbb R^4$. The symbol $\iota^*$ means evaluation of a form on the tangent directions of the embedded surface. In Cartesian components, $U_\Sigma$ carries the Hodge dual of the oriented area bivector $J^{\mu\nu}=\epsilon^{ab}\partial_aX^\mu\partial_bX^\nu$, with $\epsilon^{12}=1=-\epsilon^{21}$ and $X(x)=(x,v(x))$. The Hodge dual sends an oriented area element to that of its oriented perpendicular plane. In the ambient orientation $\epsilon_{1234}=1$, this gives
\[
(U_\Sigma)_{\mu\nu}(P)
=\frac12\sum_{\beta,\gamma=1}^4\epsilon_{\mu\nu\beta\gamma}
\int_{\mathbb R^2}d^2x\,J^{\beta\gamma}(x)
\delta^{(4)}\big(P-X(x)\big),\qquad P\in\mathbb R^4.
\]
Here, both alternating symbols are completely antisymmetric and have zero entries when indices coincide. For a plane, $J^{12}=1$ and $J^{21}=-1$, so $(U_\Sigma)_{34}=\delta(P^3)\delta(P^4)$, as required for a unit normal flux. The Euclidean Hodge dual preserves the bivector inner product. Thus, the two field strengths contribute $(2\pi\alpha)^2J_x^{\mu\nu}J_y^{\mu\nu}$ at distinct surface points. For the two tangent vectors at each point, the bivector contraction is the determinant of their matrix of mutual inner products. Indeed, put $T_a(x)=\partial_a X(x)$ and $M_{ab}(x,y)=T_a(x)\cdot T_b(y)$ for $a,b\in\{1,2\}$. The contraction of the two alternating symbols gives $M_{11}M_{22}-M_{12}M_{21}$ after the factor $1/2$ from the area inner product. Since $M_{ab}=\delta_{ab}+\sum_{i=1}^2\partial_a v^i(x)\partial_b v^i(y)$, writing $(V_x)_{ai}=\partial_a v^i(x)$ gives
\[
\tfrac12 J_x^{\mu\nu}J_y^{\mu\nu}
=\det(\mathbf1_2+V_x V_y^{\mathsf T})
=1+\operatorname{tr}(V_x V_y^{\mathsf T})+\det V_x\det V_y .
\]
The last step uses the two-dimensional determinant formula. This factor of $1/2$ in the bivector inner product gives $L=-2(2\pi\alpha)^2/(96\pi^4)=-\alpha^2/(12\pi^2)$ in
\begin{equation}
W_{[2]}=L\int d^2x\,d^2y\,
\frac{1+\partial_a v^i(x)\partial_a v^i(y)
+\det(\partial v_x)\det(\partial v_y)}
{( |x-y|^2+|v(x)-v(y)|^2 )^2} .
\label{eq:weakflux-bi}
\end{equation}
The notation $[2]$ includes the power $\alpha^2$, and $\partial v_x=V_x$. In Eq.~\eqref{eq:weakflux-bi} and its expansion, the integrals over $x,y$ run over $\mathbb R^2\times\mathbb R^2$, with the value for the undeformed plane understood to be subtracted when taking differences of $W$. Coincidence subtractions in this formula are local in the embedding, and all tests below place the two hard shape insertions at distinct points. Tangent and normal indices $a,i=1,2$ are separately summed. At quadratic order in the shape, set $h=|x-y|$ and use $\partial_{x^a} h^{-4}=-4(x^a-y^a)h^{-6}$. Integrating the gradient term in Eq.~\eqref{eq:weakflux-bi} by parts gives
\[
\begin{aligned}
\int d^2x\,d^2y\, h^{-4}\partial_a v^i(x)\partial_a v^i(y)
&=\int d^2x\,d^2y\,v(x)\cdot v(y)\,
\nabla_x\cdot\nabla_y h^{-4}\\
&=-16\int d^2x\,d^2y\,\frac{v(x)\cdot v(y)}{h^6},
\end{aligned}
\]
up to terms at $x=y$. Expansion of the denominator adds $-2h^{-6}|v(x)-v(y)|^2$. The mixed term is $4\,v(x)\cdot v(y)/h^6$, and each remaining square can contribute to the second variation only at coincident insertion points. Two shape derivatives of the resulting term give $C_{[2]}=-24L=2\alpha^2/\pi^2$, reproducing the leading displacement norm in Eq.~\eqref{eq:C}.
\\

\noindent
Put $h=|x-y|>0$, $K_j=h^{-j}$ for $j\in\{4,6,8\}$, $V_x=\partial v(x)$, and $d=v(x)-v(y)$. Here, $d^2=\sum_{i=1}^2(d^i)^2$ and $V_x:V_y=\sum_{a=1}^2\sum_{i=1}^2(V_x)_{ai}(V_y)_{ai}$. Expanding $(h^2+d^2)^{-2}=K_4-2K_6d^2+3K_8(d^2)^2+O(v^6)$ and collecting terms of fourth order gives
\begin{equation}
W_{[2],4}=L\int d^2x\,d^2y\,
\big[ K_4\det V_x\det V_y-2K_6 (V_x:V_y)d^2+3K_8(d^2)^2\big].
\label{eq:weakflux-four}
\end{equation}
Here, $W_{[2],4}$ is the homogeneous quartic part of $W_{[2]}$, so evaluating its fourth derivative on four identical profiles supplies $4!$. Each field factor in this expression is evaluated at $x$ or $y$. At this order, all four derivatives have support on at most two surface points.

\subsubsection{Circular Polarizations at Two Points}

\noindent
To select $B_{++}$ in one disk and $B_{--}$ in the other, take $v=a p_+ f+b p_- g$ with $p_\pm=(1,\pm\ii)/\sqrt2$, dimensionless amplitudes $a,b$, and smooth profiles $f,g$ of length dimension one supported in disjoint disks. The circular polarization vectors satisfy $p_\pm\cdot p_\pm=0$ and $p_+\cdot p_-=1$ using the complex bilinear extension of the real normal metric. For $x$ in the first disk and $y$ in the second, the two terms quadratic in just one height vanish because $p_\pm\cdot p_\pm=0$. Only the mixed term $-2ab f(x)g(y)$ remains in the squared normal separation. Its sign reflects using complex profiles to select a component of the response. In either disk, the bend points in just one normal direction, so the slope matrix has rank at most one and its determinant vanishes. Write $K_j=|x-y|^{-j}$ for $j=6,8$. Expanding Eq.~\eqref{eq:weakflux-bi} to order $a^2b^2$ and including the reverse assignment of the disks gives the coefficient
\[
2L\int d^2x\,d^2y\,
\big[K_6\,\nabla_x(f^2)\cdot\nabla_y(g^2)+12K_8 f^2g^2\big]
=-48L\int d^2x\,d^2y\,K_8 f^2g^2 .
\]
In this formula, $f=f(x)$ and $g=g(y)$, so the support restricts $x$ to the first disk and $y$ to the second. Two integrations by parts use $\nabla_x\cdot\nabla_y K_6=-36K_8$ at distinct centers. Taking two derivatives in each amplitude gives the factor $(2!)^2$, so $(N_B)_{[2]}=-192L=8C_{[2]}$, in agreement with Eq.~\eqref{eq:contactnorm}.
\\

\noindent
We can retain independent soft profiles $f(x),g(y)$ at the two centers while keeping the other two shape insertions fixed. This also determines whether derivatives of either profile survive. Set $K_6=|x-y|^{-6}$. The determinant vanishes for the two parallel polarizations at each center. Integrating the gradients of the hard insertions by parts, the term with $V_x:V_y$ contains
\[
\begin{aligned}
&\partial_x\!\cdot\!\partial_y(K_6 f g)
-\partial_x\!\cdot(K_6 f\nabla_y g)\\
&\quad-\partial_y\!\cdot(K_6 g\nabla_x f)
+K_6\nabla_x f\!\cdot\!\nabla_y g
=(\partial_x\!\cdot\!\partial_y K_6)fg .
\end{aligned}
\]
For a radial power with $j\in\{4,6,8\}$ in two tangent dimensions, $\Delta_x h^{-j}=j^2h^{-j-2}$ away from $h=0$, and $\partial_x\!\cdot\!\partial_y=-\Delta_x$ on functions of $x-y$. Hence, $\partial_x\!\cdot\!\partial_y K_6=-36K_8$. The two-pair kernel is therefore $2L[4(-36)+48]K_8 f g=8 C_{[2]} K_8 f g$, with no derivatives on either profile. The coefficient agrees with the leading power of $(8+4\alpha^2)C$.

\subsubsection{General Normal Polarizations}

\noindent
For the radial cut, put the second hard insertion at $R\widehat e_1$, where $R>1$ lies outside the transition region and $\widehat e_1$ is the unit vector along the first tangent direction. The two hard points already occupy the two centers of Eq.~\eqref{eq:weakflux-four}. Replacing the sharp radial step by a smooth step constant near both centers therefore gives the same contact contribution. For this calculation only, write $A=(r\cdot s)(t\cdot u)$, $B=(r\cdot u)(s\cdot t)$ and $D=(r\cdot t)(s\cdot u)$, treating normal polarizations as vectors. The cut kills quartic terms with both soft insertions at the same hard point. For the assignment of a constant soft source $f(x)r=r$ at the origin and a quadratic soft source $g(y)s=|y|^2s$ at $R\widehat e_1$, integrating the derivatives on each hard test function by parts gives the kernel
\begin{equation}
2L\big[4A\,\partial_x\!\cdot\!\partial_y(K_6g)
-4B\,\partial_x\!\cdot(K_6\nabla_y g)
+24(A+B+D)K_8g\big]_{x=0,\ y=R\widehat e_1}.
\label{eq:weakflux-k}
\end{equation}
To see the combinatorial factors, temporarily denote the two hard profiles by $h_x$ and $h_y$. Write $v(x)=f r+h_x t$ and $v(y)=g s+h_y u$ and retain terms linear in each of $f,g,h_x,h_y$. The mixed part of $d^2$ is $-2v(x)\cdot v(y)$, so the gradient term carries the prefactor $(-2)(-2)=4$. With $\nabla_x f=0$, it produces
\[
4 K_6 f\big[A g\,\nabla_x h_x\cdot\nabla_y h_y
+B h_y\,\nabla_x h_x\cdot\nabla_y g\big].
\]
The first term contracts the hard polarizations with each other and the soft polarizations with each other, giving $A$. The second contracts the hard polarization at $x$ with the soft polarization at $y$ and vice versa, giving $B$. The signs in Eq.~\eqref{eq:weakflux-k} come from moving two derivatives off the hard profiles in the first term and one in the second. The quartic distance factor $(d^2)^2$ gives eight copies of each of the three contractions, which accounts for the factor $3\times8=24$.
\\

\noindent
The factor two interchanges the integration sites in Eq.~\eqref{eq:weakflux-four}. The determinant term vanishes since $\nabla f=0$. At the chosen points, $\partial_x\cdot\partial_y K_6=-36 K_8$. Also, $\nabla_x K_6=-6(x-y)K_8$ and $\nabla_y g=2y$ give $\nabla_x K_6\cdot\nabla_y g=12 R^2 K_8$. The coefficient of $A$ is therefore $4(-36+12)+24=-72$, and that of $B$ is $-4(12)+24=-24$. Eq.~\eqref{eq:weakflux-k} thus gives $2L(-72A-24B+24D)/R^6$. For the reversed radial assignment, the quadratic soft source and its first derivative vanish at the origin, so the answer is zero. Including the radial sign and the conventional $R^6$ for the operator at infinity yields the independently computed tensor
\begin{equation}
R^0_{rstu}\big|_{[2],\,\text{bulk}}
=-\tfrac12 R^6\frac{2L(-72A-24B+24D)}{R^6}
=C_{[2]}(-3A-B+D).
\label{eq:weakflux-ward}
\end{equation}
In particular, the alternating component is $-4 C_{[2]}$. This is the response of the weak-field functional with the radial cut retained. Other polarizations of a finite-$\alpha$ separated integral can contain double endpoint poles in $2\alpha$, so separating or expanding the correlator before the integral need not commute with its small-flux limit.
\\

\noindent
The microscopic second variation fixes $N_B$. The order in which the two transformations act fixes the weight $-1/2$. Any smooth switch in Eq.~\eqref{eq:smooth-radial-switch-main} gives these same weights for the contact and the separated integral. This statement uses the same geometric sources and renormalized monodromy coupling throughout. Changing how the flux follows a curved surface, adding fields on the defect, or varying a previously fixed source requires recomputing the corresponding local operators.

\subsection{Pair Norm from Two Disks}

\noindent
Two disjoint disks provide a measurement of $N_B$ independent of the commutator. Bend each disk twice, with two $+$ insertions in the first and two $-$ insertions in the second. With this choice, every fermion contraction at distinct points remains smooth within each disk. Yet, the two $+$ insertions can create $B_{++}$ and the two $-$ insertions can create $B_{--}$. We can isolate the contact by subtracting the smooth contribution, by oscillating the bend, or by shrinking the disks.
\\

\noindent
Choose two centers $X,Y\in\mathbb R^2$ with $R=|X-Y|>2\ell$, where $\ell>0$ is the disk radius. In dimensionless tangent coordinates $u,v\in\mathbb R^2$, write $\mathbb D=\{u:|u|<1\}$. Let $f$ be a real smooth function of the radius alone, with compact support in $\mathbb D$ and $\int_{\mathbb D}d^2u\,f(u)^2=1$, and put $f_Z(x)=f((x-Z)/\ell)$ for $Z=X,Y$. In the fixed normal frame, differentiating along $p_\pm$ inserts $D_\pm$ by a complex linear combination of real deformations. Define the normalized response and the geometric factor by
\begin{align}
\mathcal B_\ell(R)
&=\ell^{-4}\mathcal G_4[p_+f_X,p_+f_X,p_-f_Y,p_-f_Y],\nonumber\\
J_\ell(R)
&=\int_{\mathbb D\times\mathbb D}d^2u\,d^2v\,
\frac{f(u)^2f(v)^2}{|X-Y+\ell(u-v)|^8}.
\label{eq:disk-contact-measurement}
\end{align}
A Wick line represents a contraction of two elementary fermion fields. In this charge assignment, the two ends of any such line lie at least $R-2\ell$ apart, even when both insertions in the first disk coincide. The separated kernel therefore remains bounded. Denote its ordinary integral with the same four profiles and normalization by $\mathcal B_\ell^{\rm sep}(R)$, computed from the two connected cross terms of Eq.~\eqref{eq:wick-det-main} after relabeling the charges.
\\

\noindent
A single pair vertex contains a raised mode absent from the two remaining displacements, and a triple collision cannot lie inside either two-insertion disk. The two undifferentiated pair delta functions consequently give the entire difference. In the first disk, the delta function evaluates both profiles at a single point $x$, giving $f_X(x)^2$. In the second disk, it gives $f_Y(y)^2$ at $y$. Hence,
\[
\begin{aligned}
\mathcal B_\ell(R)-\mathcal B_\ell^{\rm sep}(R)
&=\frac{N_B}{\ell^4}\int_{\mathbb R^2\times\mathbb R^2}
\frac{f_X(x)^2 f_Y(y)^2}{|x-y|^8}\,d^2x\,d^2y\\
&=N_B J_\ell(R).
\end{aligned}
\]
The substitutions $x=X+\ell u$ and $y=Y+\ell v$ give a factor $\ell^2$ per disk. They cancel the entire prefactor $\ell^{-4}$ and give the finite-separation extraction
\begin{equation}
N_B=\frac{\mathcal B_\ell(R)-\mathcal B_\ell^{\rm sep}(R)}{J_\ell(R)},
\qquad 0<2\ell<R.
\label{eq:disk-contact-subtraction}
\end{equation}
To see explicitly why the division is well defined, use $|u-v|\leq2$ and the triangle inequality to bound the distance between the two integration points. Since $\int_{\mathbb D} f^2\,d^2u=1$, the geometric factor obeys
\[
\frac{1}{(R+2\ell)^8}\leq J_\ell(R)
\leq\frac{1}{(R-2\ell)^8}.
\]
The lower bound is strictly positive, and the upper bound is finite for disjoint closed disks. At fixed $R>0$, both bounds approach $R^{-8}$ as $\ell\to0^+$. This gives a direct interpretation of the factor $R^8$ in the small-disk measurement below.

\subsubsection{Oscillating Profiles at Fixed Radius}

\noindent
Even if the separated correlator is unknown, we can suppress its contribution at fixed disk radius by making the profile change sign over progressively shorter distances. With a cosine modulation alone, a contact near a node would contribute little even if its coefficient were large. We therefore repeat the measurement with a sine modulation in the first disk and keep the second disk unchanged throughout. At each node of the cosine, the sine has unit magnitude. For any smooth real profile $F$ compactly supported in the first disk, put $\mathcal B(F)=\ell^{-4}\mathcal G_4[p_+F,p_+F,p_-f_Y,p_-f_Y]$. Choose a unit tangent vector $e$ and a positive dimensionless wave number $k$. For $u=(x-X)/\ell$, take $F_c(x)=f_X(x)\cos(k e\cdot u)$ and $F_s(x)=f_X(x)\sin(k e\cdot u)$.
\\

\noindent
At a double-pair contact, the two first-disk points coincide, so $F_c(x)^2+F_s(x)^2=f_X(x)^2$. The contact term in $\mathcal B(F_c)+\mathcal B(F_s)$ is therefore exactly $N_BJ_\ell(R)$ for every $k$. For two independent positions $u_1,u_2$ in the first disk, the same trigonometric identity gives $\cos[k e\cdot(u_1-u_2)]$. Its sign oscillates rapidly at large $k$, suppressing the integral of the smooth kernel. Repeated integration by parts along $e$ in $u_1$ gives
\[
N_B=\lim_{k\to+\infty}
\frac{\mathcal B(F_c)+\mathcal B(F_s)}{J_\ell(R)},
\qquad R>2\ell>0 .
\]
At fixed radius and separation, the error is $O(k^{-m})$ for every positive integer $m$. Each integration by parts introduces a factor of $1/k$ and differentiates a smooth product of profiles and propagators. The profiles vanish near the boundary, so no boundary term remains.
\\

\noindent
To make the error bound explicit, denote the smooth connected Wick kernel with normal charges $++--$ by $K_{++--}$. In scaled variables, the positions are $X+\ell u_1,X+\ell u_2,Y+\ell v_1,Y+\ell v_2$, and all its Wick lines have length at least $R-2\ell$. Set $A_{\rm osc}=\ell^4 f(u_1)f(u_2)f(v_1)f(v_2)K_{++--}$ at these positions and $d\mu=d^2u_1d^2u_2d^2v_1d^2v_2$ on $\mathbb D^4$. The factor $\ell^4$ is the product of the four planar Jacobians and the normalization $\ell^{-4}$. The phase $\phi=e\cdot(u_1-u_2)$ obeys $e\cdot\nabla_{u_1}\phi=1$. Hence, for each sign $\sigma=\pm1$ and integer $m\geq1$,
\[
(e\cdot\nabla_{u_1})^m\exp(\ii\sigma k\phi)
=(\ii\sigma k)^m\exp(\ii\sigma k\phi).
\]
Dividing by the factor on the right and transferring all $m$ derivatives to $A_{\rm osc}$ gives
\[
\left|\mathcal B(F_c)+\mathcal B(F_s)-N_BJ_\ell(R)\right|
\leq k^{-m}\int_{\mathbb D^4}d\mu\,
\left|(e\cdot\nabla_{u_1})^m A_{\rm osc}\right| ,
\qquad m=1,2,\ldots .
\]
The integral is finite for every fixed $m$. Its value depends on the profiles, the twist, and the separation. We evaluate all shape derivatives at zero amplitude before increasing $k$. For a model defined by a smooth finite core, the conformal limit used here is taken first at fixed $k$, so the packet oscillation length $\ell/k$ exceeds the core radius in that limit.
\\

\noindent
Each circular response in the last two extractions can be reconstructed using real bends. For $F=f_X,F_c$, or $F_s$, take the first disk along $n(\theta)=(\cos\theta,\sin\theta)$, $0\leq\theta<2\pi$, and the second along $n(0)$. For real amplitudes $a,b$ with dimensions of length, measure the fourth derivative at the undeformed plane,
\[
Q_F(\theta)=\left.\ell^{-4}\partial_a^2\partial_b^2
W[a\,n(\theta)F+b\,n(0)f_Y]\right|_{a=b=0}.
\]
Since $n(\theta)=[\exp(-\ii\theta)p_++\exp(\ii\theta)p_-]/\sqrt2$, the two first-disk derivatives carry only harmonics $0,\pm2$. In the $-2$ harmonic, both of them insert $D_+$, and charge neutrality then selects two $D_-$ insertions in the other disk. The four factors of $1/\sqrt2$ give the coefficient $\mathcal B(F)/4$. Using real shape profiles here does not require taking only the real part of $W$. The measured phase and magnitude together specify its complex value on the branch continuous from the plane.
\\

\noindent
Write $Q_F(\theta)=\sum_{n=-1}^1q_n\exp(2\ii n\theta)$, so $q_{-1}=\mathcal B(F)/4$. At $\theta_j=\pi j/3$ for $j=0,1,2$, the geometric sum $\sum_{j=0}^2\exp[2\ii(n+1)\theta_j]$ is three for $n=-1$ and zero for $n=0,1$. Indeed, the ratio of successive terms in the last two cases is a nontrivial cube root of unity. Thus, $\mathcal B(F)=(4/3)\sum_{j=0}^2\exp(2\ii\theta_j)Q_F(\theta_j)$ isolates the desired response, including its normalization.
\\

\noindent
For real heights $a,b$, write $W_\theta(a,b)=W[a\,n(\theta)F+b\,n(0)f_Y]$. Choose a positive length $h$ and coefficients $c_{-1}=c_1=1$, $c_0=-2$. Taking a centered difference in each height expresses $Q_F(\theta)$ in terms of partition functions at finite heights,
\[
Q_F(\theta)
=\lim_{h\to0^+}\frac{1}{\ell^4 h^4}
\sum_{j,k=-1}^1 c_j c_k W_\theta(jh,kh).
\]
The radius, separation and profiles are held fixed in this limit. To see the normalization, note that the zeroth and first moments of the coefficients vanish, while $\sum_{j=-1}^1c_j j^2=2$. In the two-variable Taylor expansion, every term of total degree below four is therefore removed. At degree four, only $a^2b^2$ survives, and the coefficient acquires a factor $2\cdot2$, canceling the two Taylor factorials. In particular, any term depending on just one disk cancels already at finite $h$, as in Eq.~\eqref{eq:two-control-subtraction}. The centered difference also cancels a term proportional to $ab$, which is possible here because each disk couples linearly to the displacement. A contribution coupling two coincident pairs in different disks depends quadratically on both heights and survives.

\subsubsection{Limit of Shrinking Disks}
\label{app:limit-of-shrinking-disks}

\noindent
Shrinking the disks as in Sec.~\ref{sec:body-pair-measurement-with-two-disks} separates the same two signals with a single fixed profile in scaled coordinates. The area factors alone now suppress the contribution from distinct points. When the two $+$ insertions meet at $X$ and the two $-$ insertions meet at $Y$, each determinant in Eq.~\eqref{eq:wick-det-main} has equal rows or columns. Subtracting the two disconnected contractions then leaves the value $-2C^2/R^{12}$ for the smooth connected kernel. Its four integration areas give $\mathcal B_\ell^{\rm sep}(R)=O(C^2\ell^4/R^{12})$ after normalizing by $\ell^{-4}$, as $\ell/R\to0^+$ at fixed $\alpha$.
\\

\noindent
Write $\mu_2=\int_{\mathbb D}d^2u\,|u|^2 f(u)^2$ for the dimensionless second moment. In the measure $f(u)^2 f(v)^2d^2u\,d^2v$, the covariance of $u-v$ is $\mu_2\delta_{ab}$ in tangent components $a,b=1,2$, and its odd moments vanish. To compute the first correction, put $d=X-Y$, let $w=u-v$, and denote the mean under this measure by $\mathbb E$. Taylor expansion in the shift $\ell w$ gives
\[
J_\ell(R)=R^{-8}+\frac{\ell^2}{2}
\sum_{a,b=1}^2\mathbb E[w^aw^b]\,\partial_{d^a}\partial_{d^b}R^{-8}
+O(\ell^4R^{-12}).
\]
The covariance selects the two-dimensional Laplacian, for which $(\partial_R^2+R^{-1}\partial_R)R^{-8}=(72-8)R^{-10}$. Together with the separated estimate, this gives
\begin{equation}
R^8\mathcal B_\ell(R)=N_B\left[1+32\mu_2(\ell/R)^2\right]
+O\!\left((N_B+C^2)(\ell/R)^4\right).
\label{eq:disk-contact-limit}
\end{equation}
The intercept is $N_B$, since the separated term carries four more powers of $\ell$ than the contact term.
\\

\noindent
For the denominator in Eq.~\eqref{eq:disk-contact-measurement}, identify a tangent vector with a complex number and orient $X-Y$ along the positive real axis. Put $\xi=\ell/R$ and use the probability measure $f(u)^2f(v)^2d^2u\,d^2v$. The distribution of $u-v$ is rotation invariant, so averaging $|1+\xi(u-v)|^{-8}$ leaves only equal holomorphic and antiholomorphic powers. To see the coefficients, expand $(1+w)^{-4}=\sum_{n=0}^{\infty}(-1)^n\binom{n+3}{3}w^n$ and its conjugate at $w=\xi(u-v)$. Here, $\binom{j}{k}=j!/[k!(j-k)!]$ for integers $0\leq k\leq j$, with $0!=1$. Absolute convergence is uniform on the packet support since $|w|\leq2\xi<1$. If $\mu_{2k}=\int_{\mathbb D}d^2u\,|u|^{2k}f(u)^2$ for integer $k\geq0$, then $\mu_0=1$ and
\[
R^8J_\ell(R)=
\sum_{n=0}^{\infty}\binom{n+3}{3}^{\!2}\xi^{2n}
\sum_{k=0}^n\binom nk^{\!2}\mu_{2k}\mu_{2(n-k)} .
\]
For the inner sum, expand the two factors $(u-v)^n$ and $(\bar u-\bar v)^n$ independently. The term with $k$ powers of $u$ and $j$ powers of $\bar u$, where $j,k=0,\ldots,n$, carries angular phase $\exp[\ii(k-j)(\theta_u-\theta_v)]$. Integrating the independent polar angles $\theta_u,\theta_v$ from $0$ to $2\pi$ kills every term with $j\ne k$. For $j=k$, the two binomial coefficients multiply to $\binom nk^2$, and the signs cancel. The radial averages then yield $\mu_{2k}\mu_{2(n-k)}$. The coefficients at orders zero, two, and four are $1$, $32\mu_2$, and $100(2\mu_4+4\mu_2^2)$, respectively.
\\

\noindent
The first contribution from separated points occurs at fourth order in $\ell/R$ for a profile of nonzero mean. To identify it, define $m_f=\int_{\mathbb D}d^2u\,f(u)$. Subtracting the exact geometric factor from the normalized disk response gives
\[
R^8\big[\mathcal B_\ell(R)-N_BJ_\ell(R)\big]
=-2C^2m_f^4(\ell/R)^4+O\big(C^2(\ell/R)^6\big).
\]
Indeed, the constant term of the smooth Wick kernel multiplies four integrals of $f$, and the linear term integrates to zero by radial symmetry. The corresponding fourth-order coefficient of $R^8J_\ell(R)$ is $200\mu_4+400\mu_2^2$. Thus, the coefficient of $(\ell/R)^4$ in $R^8\mathcal B_\ell(R)$ is $N_B(200\mu_4+400\mu_2^2)-2C^2m_f^4$. The intercept $N_B$ enters the logarithmic translation Ward identity with weight $-1/2$ in Eq.~\eqref{eq:contact-completion-main}.
\\

\noindent
The fourth-order correction from distinct points is proportional to $m_f^4$. We can remove it by bending the center and an outer ring in opposite directions. Choose a real radial $f$ with $m_f=0$ and $\int_{\mathbb D} f^2\,d^2u=1$. For example, take any nonzero smooth radial $g$ supported strictly inside $\mathbb D$ and set
\[
f(u)=\frac{\Delta_u g(u)}
{\left[\int_{\mathbb D}d^2v\,(\Delta_v g(v))^2\right]^{1/2}},
\qquad \Delta_u=\partial_{u^1}^2+\partial_{u^2}^2 .
\]
The integral of the Laplacian is a boundary flux and vanishes by compact support. The denominator is positive, since a compactly supported harmonic function is zero. The positive and negative parts of $f$ thus cancel in its mean, while each local pair still samples $f^2$.
\\

\noindent
To quantify the improvement, divide all positions by $R$, translate the second center to zero and write $e=(X-Y)/R$. For fixed offsets $u_1,u_2,v_1,v_2$ in $\mathbb D$, set
\[
\mathcal K(\xi)=K_{++--}
(e+\xi u_1,e+\xi u_2,\xi v_1,\xi v_2),\qquad \xi=\ell/R .
\]
In the integral, these four offsets vary independently. Homogeneity of the four displacements gives a factor $R^{-12}$ in the original units. Combining this with the four area elements and $\ell^{-4}$ yields
\[
R^8\mathcal B_\ell^{\rm sep}(R)
=\xi^4\int_{\mathbb D^4}d\mu\,
f(u_1)f(u_2)f(v_1)f(v_2)\,\mathcal K(\xi),
\]
where $d\mu$ is the product of the four planar area elements. For any fixed $0<\xi_0<1/2$ and $0\leq\xi\leq\xi_0$, all lines between disks have length at least $1-2\xi_0$. The first eight derivatives of $\mathcal K$ with respect to $\xi$ are therefore uniformly bounded over the support, at fixed twist.
\\

\noindent
Why does removing the mean suppress so many powers of $\xi$? The separated term samples one copy of the profile at each of four independently integrated positions. A coincident pair samples the square of the profile. For any nonzero real profile, this square has positive integral even when the profile has zero mean. In the Taylor coefficient of integer order $0\leq n\leq7$ at $\xi=0$, each derivative supplies one component of one of the four offsets $u_1,u_2,v_1,v_2$. The coefficient is therefore a polynomial of total degree $n$ in these vectors. Any term independent of one vector integrates to zero by $m_f=0$, and any term linear in one vector integrates to zero by radial symmetry. A surviving monomial must therefore have degree at least two in each vector, requiring $n\geq8$. The Taylor remainder after degree seven is bounded by a constant times $C^2\xi^8$ for fixed twist. Including the prefactor $\xi^4$ and the positive lower bound on $R^8J_\ell(R)$ gives
\begin{equation}
\frac{\mathcal B_\ell(R)}{J_\ell(R)}
=N_B+O\!\left(C^2(\ell/R)^{12}\right)
\qquad (\ell/R\to0^+,\ m_f=0).
\label{eq:disk-zero-mean}
\end{equation}
The division by the full geometric factor matters. Multiplying by $R^8$ alone would retain the quadratic correction in Eq.~\eqref{eq:disk-contact-limit}. This estimate uses the smoothness of the separated kernel in the specified charge assignment and the absence of differentiated pair vertices.
\\

\noindent
We can also determine the sign of the leading error. Keep $m_f=0$ and define the signed second moment
\[
m_{f,2}=\int_{\mathbb D}|u|^2f(u)\,d^2u .
\]
This moment contains one power of $f$. The moment $\mu_2$ in the geometric factor contains two. For the Laplacian profile above, two integrations by parts move $\Delta_u$ onto $|u|^2$ and give
\[
m_{f,2}=\frac{4\int_{\mathbb D}g(u)\,d^2u}
{\big[\int_{\mathbb D}(\Delta_u g)^2\,d^2u\big]^{1/2}} .
\]
Thus, any nonnegative nonzero bump $g$ gives $m_{f,2}>0$. To compute the coefficient multiplying $m_{f,2}^4$, rotate the line of centers onto the positive real axis. Represent the offsets $\xi u_i,\xi v_j$ by complex numbers $a_i,b_j$ for $i,j=1,2$. Each separation from the second disk to the first is $1+a_i-b_j$ in units of $R$.
\\

\noindent
For a complex coordinate $w$ close to $1$, Eq.~\eqref{eq:propagators-main} gives
\[
S_A(w)=w^{-(2+\alpha)}\bar w^{-(1+\alpha)},\qquad
S_B(w)=w^{-(1-\alpha)}\bar w^{-(2-\alpha)} .
\]
The powers are defined by the logarithm that vanishes at $1$. In one connected contraction, the two $A$ lines join equal labels $i=j$, and the two $B$ lines join unequal labels. Reversing the two $A$ lines to use the same direction for all four separations gives two minus signs. The other contraction exchanges $b_1$ and $b_2$ and integrates to the same value. For real exponents $p,q$, define
\[
L_{p,q}(a,b)=
\big[(1+a_1-b_1)(1+a_2-b_2)\big]^{-p}
\big[(1+a_1-b_2)(1+a_2-b_1)\big]^{-q},
\]
where $a=(a_1,a_2)$ and $b=(b_1,b_2)$. The first contraction, including its connected sign, is
\[
-C^2 L_{2+\alpha,1-\alpha}(a,b)\,
L_{1+\alpha,2-\alpha}(\bar a,\bar b).
\]
Radial integration forces each offset and its complex conjugate to occur equally often. Indeed, an unmatched power has a nonconstant angular phase and integrates to zero. At degree eight, each of the four offsets must occur exactly once together with its conjugate. This gives $\xi^8 m_{f,2}^4$ times the product of two ordinary Taylor coefficients.
\\

\noindent
Let $\mathcal L(p,q)$ denote the coefficient of $a_1a_2b_1b_2$ in $L_{p,q}$. Each variable occurs in two factors, one with exponent $-p$ and one with exponent $-q$. For a single line of exponent $-r$ with $r=p$ or $q$, the expansion starts as
\[
(1+a_i-b_j)^{-r}
=1-r a_i+r b_j+\tfrac12r(r+1)(a_i-b_j)^2+\cdots .
\]
If the two ends contributed independently, their product would supply $-r^2$ for $a_i b_j$. The actual coefficient is $-r(r+1)$, giving an extra $-r$. There are two $a$ variables, so the total sign of each assignment is positive. Independent choices at the four ends give $(p+q)^4$. Using one extra factor on any one of the four lines adds $(2p+2q)(p+q)^2$, since the two unused ends are free. Two extra factors must use disjoint lines. The two possibilities contribute $p^2$ and $q^2$. Consequently,
\[
\begin{aligned}
\mathcal L(p,q)&=(p+q)^4+2(p+q)^3+p^2+q^2,\\
\mathcal L(2+\alpha,1-\alpha)&=140+2\alpha+2\alpha^2,\\
\mathcal L(1+\alpha,2-\alpha)&=140-2\alpha+2\alpha^2 .
\end{aligned}
\]
The product of the last two lines is $19600+556\alpha^2+4\alpha^4$. Odd degrees vanish under simultaneous reversal of the offsets. The lines stay away from zero, so the next integrated term has degree at least ten. Restoring the prefactor $\xi^4$, counting the two contractions and using $R^8J_\ell(R)=1+O(\xi^2)$ gives
\begin{equation}
\begin{aligned}
\frac{\mathcal B_\ell(R)}{J_\ell(R)}-N_B
&=-2 C^2 m_{f,2}^4
(19600+556\alpha^2+4\alpha^4)\,\xi^{12}
+O(C^2\xi^{14}) ,
\end{aligned}
\label{eq:zero-mean-leading-error}
\end{equation}
where $\xi=\ell/R\to0^+$ at fixed profile and twist. The integrated result is real because complex conjugation reflects all offsets across the line of centers and leaves the profiles unchanged. For $0<|\alpha|<1/2$ and $m_{f,2}\ne0$, the ratio therefore approaches $N_B$ from below. This also holds for profiles in which the twelfth power in Eq.~\eqref{eq:disk-zero-mean} is attained.
\\

\noindent
For an explicit profile with known normalization, choose a dimensionless radius $0<\sigma<1$ inside the unit disk. For $r=|u|<\sigma$, put
\[
t=\frac{r^2}{\sigma^2-r^2},\qquad
f(u)=A_\sigma(1+t)^3(2t-3)\exp(-t),
\qquad A_\sigma=\frac{2}{\sigma\sqrt{97\pi}},
\]
and set $f(u)=0$ for $r\geq\sigma$. The profile is smooth at the center because it depends smoothly on $r^2$. As $r\to\sigma^-$, $t$ tends to $+\infty$, and every derivative is a sum of polynomial factors times $\exp(-t)$, with bounded powers of $r$. All derivatives therefore join continuously to zero. The central bend and the outer ring have opposite signs, with the change at $t=3/2$, or $r=\sigma\sqrt{3/5}$.
\\

\noindent
The substitution $r^2=\sigma^2t/(1+t)$ gives $2\pi r\,dr=\pi\sigma^2\,dt/(1+t)^2$. For each nonnegative integer $j$ and $c>0$, integration by parts gives $\int_0^\infty t^j\exp(-ct)\,dt=j!/c^{j+1}$. Thus,
\[
\begin{aligned}
\frac{m_f}{\pi\sigma^2 A_\sigma}
&=\int_0^\infty(2t^2-t-3)\exp(-t)\,dt=4-1-3=0,\\
\frac{m_{f,2}}{\pi\sigma^4 A_\sigma}
&=\int_0^\infty(2t^2-3t)\exp(-t)\,dt=4-3=1 .
\end{aligned}
\]
For the squared profile, the polynomial is
\[
(1+t)^4(2t-3)^2
=9+24t+10t^2-20t^3-15t^4+4t^5+4t^6 .
\]
Integrating it against $\exp(-2t)$ gives $97/4$, so $\int_{\mathbb D}f^2\,d^2u=\pi\sigma^2 A_\sigma^2(97/4)=1$. In particular, $m_{f,2}=2\sigma^3\sqrt{\pi/97}$. By Eq.~\eqref{eq:zero-mean-leading-error}, the leading error is
\[
-\frac{32\pi^2 C^2}{97^2}
(19600+556\alpha^2+4\alpha^4)
\left(\frac{\sigma\ell}{R}\right)^{12}.
\]
The length in the numerator is the actual support radius of each bend. The normalization keeps the contribution of the two local pairs fixed after division by $J_\ell(R)$.
\\

\noindent
To see the cancellation as the integration radius increases, put $x=r/\sigma$ and let $I(x)$ be the integral of $f$ up to radius $\sigma x$ divided by $\pi\sigma^2 A_\sigma$. For $0\leq x<1$, the upper limit in the variable $t$ is $T(x)=x^2/(1-x^2)$. The first integral above gives
\[
I(x)=\int_0^{T(x)} (2t^2-t-3)\exp(-t)\,dt
=-T(x)\big[2T(x)+3\big]\exp[-T(x)].
\]
Differentiating the last expression with respect to $T$ recovers the integrand. As $x\to1^-$, the exponential dominates both powers of $T$, so $I(1)=0$ by continuity. Fig.~\ref{fig:zero-mean-bend} shows how the outer ring cancels the center's contribution. For the local pair, the corresponding integral of $f^2$ increases throughout both regions and reaches one.
\\

\noindent
For one regular Weyl species with nonzero twist, the intercept and the planar two-point norm obey an exact consistency relation. Set $r_B=N_B/C$. Eq.~\eqref{eq:contactnorm} gives $\alpha^2=(r_B-8)/4$. Substitution into Eqs.~\eqref{eq:C} and~\eqref{eq:odd-moment-main} yields
\[
8\pi^2 C=(r_B-8)(12-r_B),\qquad
|a_-|=\frac{(r_B-8)^{3/2}}{4\pi},\qquad 8<r_B<9 .
\]
Every $r_B$ in this interval occurs at the two opposite twists $\alpha=\pm\sqrt{r_B-8}/2$. Thus, the two measurements constrain the same one-parameter family and determine the anomaly magnitude. Resolving its sign requires an orientation-sensitive measurement. The ratio is undefined for the trivial defect because $C$ vanishes there.

\subsection{Collision Terms in Sphere Pairings}
\label{sec:all-collisions-main}

\noindent
The logarithmic integral assigns the pair operator weight $-1/2$. What weight does the same operator receive in the sphere integral of Sec.~\ref{sec:body-collision-terms-on-sphere}? To answer this, we must distinguish the coefficient fixed by the microscopic theory from the weight sampled by each contact. An ordinary delta function samples the weight at coincidence, whereas its derivative samples its slope (or a higher derivative). We must therefore identify the allowed local operators and determine how rapidly the sphere weights vanish as the points approach one another.
\\

\noindent
We start from Eq.~\eqref{eq:profile-partitions} before integrating the four sites against profiles. Write $\mathcal V[v]$ for the exponent of the regulated integrand, now shifted by its value at $v=0$. Use $I,J,K,L\in\{1,2,3,4\}$ for distinct derivative labels, even when the physical positions coincide. With $i_I\in\{1,2\}$ denoting the normal component at site $I$, the first functional derivative is $\mathcal V_I=D_{i_I}(x_I)$. A higher vertex $\mathcal V_{IJ}$ or $\mathcal V_{IJK}$ denotes the derivative with respect to the corresponding labeled heights before integrating against profiles. The subtraction at $v=0$ leaves these vertices unchanged. The generating functional satisfies
\begin{equation}
W[v]-W[0]=\ln\big\langle\exp\mathcal V[v]\big\rangle_0
=\sum_{m=1}^\infty\frac{1}{m!}\big\langle\mathcal V[v]^m\big\rangle_{0,c},
\label{eq:shape-partition-contact-main}
\end{equation}
where $0$ denotes the undeformed regulated theory and $c$ denotes a cumulant, the connected part obtained by subtracting products of lower moments. Equivalently, $\langle Y^m\rangle_{0,c}$ is the $m$th derivative of $\ln\langle\exp(tY)\rangle_0$ at $t=0$ for a formal real parameter $t$ and observable $Y$. To obtain the fourth response, only $m=1,2,3,4$ are needed.
For instance, the double-pair term comes from $\langle \mathcal V[v]^2\rangle_c/2!$ in the cumulant expansion. Taking its quadratic part in each factor, we obtain $1/[2!(2!)^2]=1/8$. The $4!$ assignments of the four derivatives fall into three pairings. For each pairing, we can exchange the two factors and reverse the order within either pair independently. These three binary choices give eight copies, canceling the factor of one eighth.
\\

\noindent
The three sums in Eq.~\eqref{eq:profile-partitions} run over the six unordered pairs, three partitions into two pairs, and four unordered triples of the four labeled sites, respectively, with the unused labels forming the complement. Each partition occurs once because the functional derivatives are labeled, so no extra factorial multiplies a double-pair contribution. The vertices $\mathcal V_{IJK}$ and $\mathcal V_{1234}$ include the further variations of the lower vertices, and therefore the identity also accounts for repeated changes of the microscopic displacement operator. In the local renormalized limit, each $\mathcal V_{I_1\cdots I_q}$ with $1\leq q\leq4$ and distinct $I_1,\ldots,I_q\in\{1,2,3,4\}$ is supported on its diagonal $x_{I_1}=\cdots=x_{I_q}$, leaving precisely the pair, double-pair, triple, and total supports analyzed below.
\\

\noindent
To decide which terms survive, we use the local operators obtained by bending and renormalizing the smooth tube of Sec.~\ref{sec:monodromy-main}. Knowing only the phase around the plane and its angular spectrum would leave the coupling to a curved surface unspecified. For this coupling and $0<|\alpha|<1/2$, a pair contact containing $m$ tangent derivatives of a two-dimensional delta function, with integer $m\geq0$, has the form $\partial^m\delta^{(2)}\,\mathcal O$. Two displacements have total dimension six, while $\partial^m\delta^{(2)}$ has dimension $2+m$, so the scaling dimension of the local vertex is $\Delta_{\mathcal O}=4-m$. Here, $\partial^m$ denotes the total tangent-derivative order, with its tangent indices contracted against the local operator or source profiles.
\\

\noindent
In bulk stress-tensor sum rules, an improvement of the stress tensor, meaning a conserved addition built from second derivatives of a dimension-two bulk scalar, can generate a contact at coincident stress insertions~\cite{Diatlyk:2026xqh}. The free Weyl theory has no such scalar. The undifferentiated pair of displacements considered here instead selects a dimension-four operator, and its normal charge is fixed by that of the pair.

\subsubsection{Extension to Coincidence for Opposite Charges}

\noindent
For an opposite-charge displacement pair, $\mathcal O$ has zero normal charge and is neutral under the background flavor symmetry, since shape sources are flavor singlets. A flavor-neutral bilinear has one field and one conjugate field. Its normal charge is the difference of their angular spins. To obtain charge zero, the two spins must agree and hence have the same angular label $n\in\mathbb Z$. Writing $\ell_n=n+1/2+\alpha$, each field has dimension $1+|\ell_n|$. Tangent derivatives raise the sum of their dimensions by an integer $k\geq0$. Explicitly,
\[
\Delta_{\mathcal O}=2+2|\ell_n|+k=
\begin{cases}
3+2n+2\alpha+k,& n\geq0,\\
1-2n-2\alpha+k,& n\leq-1 .
\end{cases}
\]
Since $0<|2\alpha|<1$, neither branch can equal the integer $4-m$.
\\

\noindent
An identity insertion has zero connected correlator with the two remaining displacements, so an identity pair vertex cannot contribute away from total coincidence. Local counterterms depending only on the shape and multiplying the identity instead produce fully local fourth variations and are covered by the total-diagonal argument below. Every elementary defect fermion has dimension at least $3/2-|\alpha|$, so a neutral operator with four or more fermions has dimension at least $6-4|\alpha|>4$. These conditions exclude an additional contact vertex at an opposite-charge pair.
\\

\noindent
We still need a prescription for integrating the singularity at two nearby points. To see why it leaves no adjustable local term here, work in position space. At an isolated opposite-charge coincidence, a connected Wick cycle has at most one singular propagator. By Eq.~\eqref{eq:propagators-main}, its dependence on the separation $u=\rho(\cos\theta,\sin\theta)$, $\rho>0$ and $0\leq\theta<2\pi$, is $\rho^{-3+\lambda}\exp(\ii\varepsilon\theta)$, with $\lambda=\pm2\alpha$ and $\varepsilon=\pm1$ fixed by the mode. Let $f(u)$ include the smooth test and the other propagators, and set $f_\varepsilon(\rho)=\int_0^{2\pi}d\theta\,\exp(\ii\varepsilon\theta)f(u)$. The constant Taylor term integrates to zero. In the linear term, the angular factors obey
\[
\begin{aligned}
\int_0^{2\pi}d\theta\,\exp(\ii\varepsilon\theta)\cos\theta&=\pi,\\
\int_0^{2\pi}d\theta\,\exp(\ii\varepsilon\theta)\sin\theta&=\ii\varepsilon\pi .
\end{aligned}
\]
Thus, $f_\varepsilon(0)=0$ and $f'_\varepsilon(0)=\pi(\partial_{u^1}+\ii\varepsilon\partial_{u^2})f(0)$. The angular selection of this derivative is why the radial subtraction below involves the slope of the test.
\\

\noindent
On a disk of radius $R>0$ containing no other collision, the radial measure $\rho\,d\rho$ and the linear factor $\rho$ give $\int_0^R\rho^{\lambda-1}d\rho=R^\lambda/\lambda$ for $\operatorname{Re}\lambda>0$. For a complex exponent, we use $\rho^\lambda=\exp(\lambda\ln\rho)$, with the real logarithm on $\rho>0$. Continuing the linear term in $\lambda$ now gives
\begin{equation}
\FP\int_0^R\rho^{\lambda-2}f_\varepsilon(\rho)\,d\rho
=\int_0^R\rho^{\lambda-2}
[f_\varepsilon(\rho)-\rho f'_\varepsilon(0)]\,d\rho
+\frac{R^\lambda}{\lambda}f'_\varepsilon(0).
\label{eq:isolated-pair-extension-main}
\end{equation}
The subtracted integrand is $O(\rho^\lambda)$ and is integrable on the full open branch. A change of the homogeneous extension of this propagator would require a delta derivative of order $1-\lambda$, since an order-$k$ derivative of the planar delta function has degree $-2-k$. For $0<|\lambda|<1$, the required order is nonintegral. Since derivatives of a delta function have integer order, the homogeneous extension through the isolated-pair collision is unique~\cite{Nikolov:2013nba}.
\\

\noindent
This uniqueness gives a way to compute the contribution of a Wick line using an ordinary integral for either sign of $\lambda$. Write $S_{\lambda,\varepsilon}$ for the extension of $|u|^{-3+\lambda}\exp(\ii\varepsilon\theta)$, $\partial_\varepsilon=\partial_{u^1}+\ii\varepsilon\partial_{u^2}$, and $\Delta_u=\partial_{u^1}^2+\partial_{u^2}^2$. For $u\ne0$, one has $\Delta_u|u|^\lambda=\lambda^2|u|^{\lambda-2}$ and $\partial_\varepsilon|u|^{\lambda-2}=(\lambda-2)|u|^{\lambda-3}\exp(\ii\varepsilon\theta)$. The locally integrable function $|u|^\lambda$ therefore gives a homogeneous extension by differentiation. Moving the three derivatives onto a smooth test function $f$ of compact support gives
\begin{equation}
\big\langle S_{\lambda,\varepsilon},f\big\rangle
=-\frac{1}{\lambda^2(\lambda-2)}
\int_{\mathbb R^2}|u|^\lambda\,
\partial_\varepsilon\Delta_u f(u)\,d^2u,
\qquad 0<|\lambda|<1 .
\label{eq:wick-line-smearing}
\end{equation}
The integral converges absolutely because its radial measure scales as $\rho^{1+\lambda}d\rho$ at the origin. With support in an isolated collision disk, the test can include all the smooth factors from the remainder of the Wick cycle.
\\

\noindent
The equivalence of the two isolated-pair prescriptions follows first in the strip $1<\operatorname{Re}\lambda<2$, where $|u|^{-3+\lambda}$ is locally integrable in two dimensions. Integrating by parts on $|u|>\epsilon$ and taking $\epsilon\to0^+$ gives the derivative formula in Eq.~\eqref{eq:wick-line-smearing}, since the largest boundary term is $O(\epsilon^{\operatorname{Re}\lambda-1})$. Subtracting the linear Taylor term of the angular average as in Eq.~\eqref{eq:isolated-pair-extension-main} continues the same pairing to $-1<\operatorname{Re}\lambda<1$ away from zero.
\\

\noindent
Its simple pole also follows directly from $|u|^\lambda=1+\lambda\ln|u|+O(\lambda^2)$ as a distribution. The flux of $\nabla\ln|u|$ through a circle centered at zero is $2\pi$, giving $\Delta_u\ln|u|=2\pi\delta^{(2)}(u)$. Consequently,
\[
\lim_{\lambda\to0}\lambda S_{\lambda,\varepsilon}
=-\pi\partial_\varepsilon\delta^{(2)}(u).
\]
The limit is taken through nonzero complex $\lambda$ after pairing with a test function. On a smooth test function $f$, this gives $+\pi\partial_\varepsilon f(0)$, the coefficient of the pole in the radial subtraction. The residue describes the continuation of a single propagator in its exponent. The physical zero-twist displacement vanishes once we include the twist-dependent normalization.
\\

\noindent
When two opposite-charge pairs collide at distinct centers, the regulator in Eq.~\eqref{eq:finitepart-main} must reproduce the Wick contraction at both centers simultaneously. Choose disjoint coordinate disks for sites $1,2$ and $3,4$, put $x_{IJ}=x_I-x_J$, and set $u=x_{12}$, $v=x_{34}$ in the same complex chart. The crossed coordinate $\zeta=1/z=uv/(x_{13}x_{24})$ gives
\[
H(z)=|u|\,|v|\,h,\qquad
h=\frac{|1-\zeta|}
{|x_{13}x_{24}|(1+|\zeta|^2+|1-\zeta|^2)^{3/2}} .
\]
The cross distances stay nonzero, so $h$ is smooth and positive near $u=v=0$. In each connected cycle of Eq.~\eqref{eq:wick-det-main}, the singular factors are propagators in the independent variables $u$ and $v$. At the same time, the lines joining the two disks are smooth. For each singular line, Eq.~\eqref{eq:isolated-pair-extension-main} with $\lambda$ replaced by $\lambda+\eta$ is holomorphic near $\eta=0$ because $0<|\lambda|<1$. We can therefore pair the two singular factors with the test function successively, first in $u$ and then in $v$. Taking the regulator exponents to zero independently gives the same result as setting both equal to $\eta$ and taking $\eta$ to zero. No pole can multiply the terms of positive order in $\eta$ from $h^\eta$, so only $h^0=1$ remains. Thus, the common regulator at two distinct centers gives the product of the two single-pair extensions, with no additional double-pair term from the Wick contractions.

\subsubsection{Dimension-Four Operator for Equal Charges}

\noindent
An equal-charge pair can produce the dimension-four bilinears just constructed. For a charge-two bilinear, its two angular spins differ by two, and the triangle inequality gives
\[
\Delta_{\mathcal O}=2+|\ell|+|\ell+2|\geq4,
\qquad \ell\in\mathbb Z+\frac12+\alpha.
\]
Combining this bound with $\Delta_{\mathcal O}=4-m$ forces $m=0$. Equality requires $-2\leq\ell\leq0$. Since $0<1/2+\alpha<1$, the only allowed values are $\ell=-3/2+\alpha$ and $\ell=-1/2+\alpha$. The associated pairs of mode labels are $(-2,0)$ and $(-1,1)$, giving precisely $\mathcal O_2$ and $\mathcal O_1$.
\\

\noindent
A single such vertex has a zero separated three-point function with the two remaining displacements. Its raised angular mode is absent from both displacements. Equivalently, the two remaining bilinears have the same ordering, either $A^\dagger B$ or $B^\dagger A$. They cannot contract with each other, while the contact bilinear has only two legs to absorb the four external fermions. The first nonzero contribution is therefore the double-pair term
\[
\delta^{(2)}(x_1-x_2)\delta^{(2)}(x_3-x_4)
\frac{N_B}{|x_1-x_3|^8},
\qquad x_1\ne x_3,
\]
and its permutations. In the logarithmic measurement, the two delta functions evaluate the profiles at different ends of the radial interval, as in Eq.~\eqref{eq:radial-endpoint-profiles}. We now compute what the same delta functions sample on the sphere.
\\

\noindent
In Eq.~\eqref{eq:lift}, contract the four slots with $p_+,p_+,p_-,p_-$, respectively. The bilinear products $p_+\cdot p_+=p_-\cdot p_-=0$ and $p_+\cdot p_-=1$ give
\[
T_-^{++--}=E(\mathcal B-\mathcal C),\qquad
T_+^{++--}=2E^2 .
\]
The reversed charge assignment gives the same two expressions. This matters because contraction with the inverse circular metric interchanges $+$ and $-$ in every slot. Let $n_1=p$ and $n_3=q$ be two distinct points on the unit sphere, and set $u=n_2-p$ and $v=n_4-q$ in $\mathbb R^3$. Write $s=1-p\cdot q$. Subtract the third row of the determinant from the fourth, then the first row from each of the second and third. Expanding along the first column gives
\[
E=u\cdot\big[(q-p)\times v\big].
\]
For the chord difference, inserting $n_2=p+u$ and $n_4=q+v$ gives the exact identity
\[
\begin{aligned}
\mathcal B-\mathcal C
&=s(s-p\cdot v-u\cdot q-u\cdot v)
-(s-p\cdot v)(s-u\cdot q)\\
&=-s\,u\cdot v-(p\cdot v)(u\cdot q).
\end{aligned}
\]
Each factor in $T_-^{++--}$ is linear in each relative vector when the other is held fixed. Thus, both sphere weights in this channel are $O(|u|^2|v|^2)$. The delta functions set $u=v=0$ before the remaining integration over distinct $p,q$, so the entire pair contribution vanishes. Any ambiguity at $p=q$ is a total coincidence, treated below.
\\

\noindent
The key step was to evaluate the weight at coincidence. A derivative of a delta function would probe a derivative of the weight there. The intrinsic contacts in Eq.~\eqref{eq:intrinsic-fourth-distribution-main} give just such a contribution through Eq.~\eqref{eq:intrinsic-double-diagonal-jet}.

\subsubsection{Three or Four Coincident Points}

\noindent
If three insertions meet, the fourth probes the resulting local operator through a two-point function. The three displacements have total dimension nine and the two delta functions have total dimension four. A contact with $m\geq0$ tangent derivatives therefore contains an operator of dimension $5-m$. Away from total coincidence, conformal two-point selection requires this operator to belong to the displacement conformal family, namely the displacement primary or one of its tangent derivatives. A tangent derivative of a primary operator is called a descendant. Counting the primary itself at $k=0$, an operator in this family with integer derivative order $k\geq0$ has dimension $3+k$. Hence, $5-m=3+k$, so $m+k=2$ and $m\leq2$. Integration by parts can move derivatives between the local vertex, the remaining two-point function, and the test. However, the total available order remains $m+k=2$.
\\

\noindent
The required vanishing is a statement about derivatives before restricting to the triple diagonal. Fix the common center $p$ of the first three sites and the remaining point $q\ne p$, and use local two-component tangent coordinates $u,v$ for the second and third sites near $p$. Subtracting the first row from the second and third rows of $E$ gives one factor from each relative displacement, so $E=O(\varepsilon^2)$ when $|u|,|v|=O(\varepsilon)$ as $\varepsilon\to0^+$. Every chord product in the bracket of $T_-$ contains a chord joining two of the first three sites, and that chord is $O(\varepsilon^2)$. Therefore,
\begin{equation}
T_-(p,n(u),n(v),q)=O(\varepsilon^4),
\qquad
\left.\partial_u^\mu\partial_v^\nu T_-\right|_{u=v=0}=0
\quad\text{for }|\mu|+|\nu|\leq3,
\label{eq:triple-diagonal-vanishing-main}
\end{equation}
where $\mu,\nu\in\mathbb Z_{\geq0}^2$ are derivative multi-indices with $\partial_u^\mu=\partial_{u^1}^{\mu_1}\partial_{u^2}^{\mu_2}$ and $|\mu|=\mu_1+\mu_2$, and similarly for $v,\nu$. These zero derivatives vanish as functions of both surviving centers, so tangent derivatives along the diagonal cannot restore a contribution. In particular, they annihilate every triple contact with the total derivative bound $m+k=2$. On the total diagonal, its order-eight zero removes the local terms with at most six derivatives, as counted in Sec.~\ref{sec:sphere-main}.
\\

\noindent
For a separated contraction, the common distance scale $\rho$ still has to be integrated as $\rho\to0^+$. For three points approaching one another with all three internal separations comparable to $\rho$, the two short lines in a connected cycle are one $A$ and one $B$ propagator. Their exponents in Eq.~\eqref{eq:propagators-main} add to $-6$, so the four-dimensional relative measure and the test give $O(\rho^{3-6+4})\,d\rho$. At a total collision with comparable separations, the four lines scale as $\rho^{-12}$ and the six-dimensional relative measure gives $O(\rho^{5-12+8})\,d\rho$ after testing. Both radial densities are $O(\rho)\,d\rho$. The twist cancels before radial integration.
This classification uses the unitary free spectrum and the specified standard geometric coupling, with local vertices generated by shape variations. It does not impose the same spectrum on a defect with additional localized degrees of freedom or a different curved coupling.
\\

\noindent
When four points approach one another in stages, three can form a tight group well before the fourth reaches them. Estimating the integral then requires tracking the size of this group separately from its distance to the fourth point. For a total collision, choose a smooth partition of the relative coordinates according to which distances are comparable, and take $R$ to be an outer separation comparable to the cluster diameter. If a triple has diameter of order $tR$ with $0<t\ll1$, its four internal relative coordinates supply $(tR)^3R\,dt$ and the two coordinates locating the fourth point supply $R\,dR$, up to bounded angular factors. The two lines internal to the triple contribute $(tR)^{-6}$ and the two lines to the fourth point contribute $R^{-6}$ when the normalized triple has comparable separations. The test itself is $O(R^8t^4)$.
\\

\noindent
To see the two powers of scale separately, center a tangent chart at one member of the triple and subtract its row in $E$ from the other three. The two tangent columns start at order $R$ and the radial column at order $R^2$. At the same time, the two remaining triple rows each gain a factor $t$. Every chord product contributes $O(R^4t^2)$ because one chord lies inside the triple. Thus, the tested integrals over the two cluster sizes obey the bound
\[
R^5 t^3\,(Rt)^{-6}R^{-6}\,R^8t^4\,dR\,dt
= R\,dR\,t\,dt .
\]
If the fourth point stays a fixed distance away, only the triple-size integral remains, with the same integrable power.
\\

\noindent
A closer pair within this triple is treated in the dimensionless relative coordinate obtained by dividing its separation by $tR$. If the two sites share a Wick line, Eq.~\eqref{eq:isolated-pair-extension-main} evaluates that line on the smooth remaining factors. The homogeneous propagator gives exactly its original scaling power in $tR$. If they do not share a line, the remaining integral is already smooth at the pair. The bounds for the divided test $T_-/(R^8t^4)$ and its derivatives in the normalized pair coordinate follow from the same row differences and chord factors, so the pair evaluation preserves the displayed size bound.
\\

\noindent
When no triple is smaller than $R$, there can instead be one closer pair or two disjoint closer pairs. Rescaling all separations by $R$ gives a smooth test after division by $R^8$, and the normalized pair centers stay apart in the two-pair case. One then uses the single homogeneous extension or its tensor product at those centers, as above, leaving $R^5R^{-12}R^8\,dR=R\,dR$. This accounts for the nested limits after the prescribed pair subtractions.
\\

\noindent
One can also track the common regulator in these limits. Write $d_{IJ}=|x_I-x_J|$ in a planar chart and set $P_1=d_{12}d_{34}$, $P_2=d_{13}d_{24}$, $P_3=d_{14}d_{23}$. Since $|z|=P_2/P_1$ and $|1-z|=P_3/P_1$ in the chart used above,
\[
H(z)=\frac{P_1P_2P_3}{(P_1^2+P_2^2+P_3^2)^{3/2}} .
\]
For a total collision with comparable distances, all three products are of order $R^2$ as $R\to0^+$. For a smaller triple with comparable internal distances, each is of order $tR^2$ as $t\to0^+$. These common scales cancel in $H$. A still-closer pair contributes its normalized distance to just one product, and disjoint pairs contribute both distances to the same product. Thus, $H^\eta$ shifts the pair exponents as above, with a smooth positive base for the remaining factor. No additional pole in the complex parameter $\eta$ at zero arises from either common scale.

\subsubsection{Even and Odd Sphere Responses}

\noindent
The collision analysis also applies to the even test $T_+$ for this monodromy coupling. Its factor $E^2$ vanishes on every undifferentiated double pair, has a fourth-order zero on a triple diagonal, and has an eighth-order zero on the total diagonal. These zeros annihilate the same allowed contact vertices, and multiplication by the smooth sphere measure or a smooth change of normal frame cannot lower their orders. The separated even integral in Eq.~\eqref{eq:even-projection-main} is absolutely convergent on $|\alpha|<1/2$, so the ordinary conformal reduction in Sec.~\ref{sec:sphere-main} and the absence of contact contributions give
\begin{equation}
-\frac{\mathcal J_+}{384}=M_+=\frac{\alpha^4}{2}.
\label{eq:monodromy-even-sphere-main}
\end{equation}
This identification concerns the projected even sphere response of the specified free model. A different defect requires its own partial-coincidence analysis before a separated even moment can be identified with its full sphere pairing.
\\

\noindent
For the odd sphere response, the preceding analysis leaves only the Wick contractions at distinct points, integrated with the stated continuation. The separated moment in Eq.~\eqref{eq:odd-moment-main} agrees with the full geometric result $a_-=2\alpha^3/\pi$ found independently in Eq.~\eqref{eq:round-core-pairing}. For the flux tube, each pair contact samples the sphere weight at coincidence, which is zero. For the fermions confined to the surface in Sec.~\ref{sec:intrinsic-main}, derivatives of the pair delta functions sample nonzero derivatives of the same weight. Those contacts carry the entire odd response. Thus, the microscopic coupling determines whether the separated measurement gives the full anomaly.
\\

\noindent
At $\alpha=0$, the nonintegrality argument is no longer applicable. However, the chosen monodromy defect becomes the identity insertion and its displacement response vanishes. The result at that point is the continuous limit of the evaluated nonzero-twist formulas. The endpoints $|\alpha|=1/2$, where the spectrum changes, are not included.
\\

\noindent
For a concrete example, consider a single Weyl fermion with $\alpha=1/4$. Adding two untwisted species gives point B in Fig.~\ref{fig:fixed} without changing the response. The two frame coefficients are $b_T=-1/96$ and $b_N=-1/128$. Their difference is $1/384$, which gives $\mathcal J_-=3\ii$ and $a_-=1/(32\pi)$. The separate correlator calculation gives
\[
C=\frac{15}{128\pi^2},\qquad
M_+=\frac{1}{512},\qquad
M_-=\frac{1}{32\pi},\qquad
N_B=\frac{33}{4}C .
\]
At this twist, the two transitions in Eq.~\eqref{eq:raising-main} contribute $d_{1/4}^2=2(5/4)(9/4)=45/8$ and $d_{-1/4}^2=2(3/4)(7/4)=21/8$. Their sum is $33/4$, giving the stated $N_B/C$. In the sphere measurement, the undifferentiated pair vertex multiplies zero, giving $a_-=M_-$. In the alternating logarithmic component, the same vertex contributes $-N_B/2$. Adding this to the separated value $2\alpha^2 C$ gives $C/8-33C/8=-4C$. Thus, two different weights applied to the same four displacements can include different parts of the response.

\section{Moment Bounds and Signed Twist Reconstruction}
\label{app:8}

\noindent
An integrated response constrains the twists of individual fields but need not determine them. The example in Sec.~\ref{sec:examples-main} illustrates this distinction by distributing a quarter turn among three fields. We derive the bounds on the cubic response at fixed lower moments in Sec.~\ref{sec:body-bounds-from-gravitational-and-parity-even-data} and determine how parity-even data restrict it at $\kappa=0$ in Sec.~\ref{sec:body-nonzero-odd-response-at-zero-gravitational-anomaly}. Given a bound on the number of independent Weyl fields, the reconstruction in Sec.~\ref{sec:body-signed-twists-from-separated-measurements} uses exact correlations at finitely many positions to recover the net signed multiplicity at each nonzero absolute twist. When the number of fields is unknown, the displacement norm still controls the error in estimating the cubic response. We conclude by proving the minimum stated in Sec.~\ref{sec:separated-quintet-main}. Five independent axial pairs can give $\kappa=a_-=0$ while retaining a nonzero odd signal at $z=2\ii$ that distinguishes opposite twists. With fewer pairs, the two cancellations eliminate the odd signal at every separation.
\\

\noindent
To make this comparison precise, take $N\geq1$ independent Weyl fields in the same bulk theory and keep their coupling to geometry fixed. For each field $j=1,\ldots,N$, let $\chi_j\in\{-1,+1\}$ specify its chirality. Its twist $\alpha_j\in(-1/2,1/2)$ is the fraction of a full turn in the phase $\exp(2\pi\ii\alpha_j)$ acquired when circling the defect. The partition functions multiply, so their logarithms add. Consequently, both the anomaly coefficients and the connected correlators add. The one-field formulas give
\[
\kappa=\sum_{j=1}^{N}\chi_j\alpha_j,\qquad
\frac{\pi}{2}a_-=\sum_{j=1}^{N}\chi_j\alpha_j^3 .
\]
Consider three fields of positive chirality. In going from $(0,0,1/4)$ to $(1/12,1/12,1/12)$, only the phases acquired around the defect change. The first two fields already propagate in the bulk at zero twist, although they then contribute nothing to either sum. Sharing the quarter turn equally preserves the linear sum and multiplies the cubic sum by $3(1/3)^3=1/9$. More generally, knowing the total twist leaves open how much of it each field carries. We first find the range of $a_-$ at fixed $\kappa$. We then ask what parity-even measurements tell us about the missing cubic sum. Finally, we vary the positions of four separated insertions to recover the signed twist contributions that survive cancellation.
\\

\noindent
Most of the comparisons below use axial Dirac pairs. In each pair, both the twist and the chirality reverse between the two Weyl components. Write $\alpha_j$ for the left twist of pair $j$. For each positive odd integer $m$, the two signed contributions add to $\alpha_j^m-(-\alpha_j)^m=2\alpha_j^m$. Consider $n\geq1$ pairs, with $n$ an integer and $|\alpha_j|<1/2$ for each $j=1,\ldots,n$. Define the power sums $\tau_m=\sum_{j=1}^n\alpha_j^m$ for positive integers $m$. Eqs.~\eqref{eq:axial-main} and~\eqref{eq:even-data-main} give
\begin{equation}
\begin{aligned}
\kappa&=2\tau_1,& a_-&=\frac4\pi\tau_3,\\
b&=2\tau_2-\tau_4,& d_1=d_2&=3(\tau_2-\tau_4).
\end{aligned}
\label{eq:axial-power-map}
\end{equation}
The factors of two from the two chiralities are already included. Reading these equations in reverse, a measurement of $\kappa$ gives $\tau_1=\kappa/2$. The two even coefficients give $\tau_2=b-d_1/3$ and $\tau_4=b-2d_1/3$. Thus, we know the first, second and fourth power sums. The question is whether the same measurements also determine the missing third power sum $\tau_3$ and, hence, $a_-$. Four pairs are particularly revealing because this is the smallest number for which an ambiguity survives at nonzero $\kappa$.
\\

\noindent
For four pairs, some consequences of the measurements follow directly from positivity. The sums of squared deviations of the twists and of their squares are
\[
\sum_{j=1}^4(\alpha_j-\tau_1/4)^2=\tau_2-\tau_1^2/4,\qquad
\sum_{j=1}^4(\alpha_j^2-\tau_2/4)^2=\tau_4-\tau_2^2/4 .
\]
Thus, $\tau_1^2\leq4\tau_2$ and $\tau_2^2\leq4\tau_4$. If any twist is nonzero, the open branch also requires $\tau_4<\tau_2/4$, since every nonzero entry obeys $\alpha_j^4<\alpha_j^2/4$. At $\tau_1^2=4\tau_2$, every term of the first sum must vanish. For compatible data, this forces $\alpha_j=\kappa/8$ for all four pairs and hence $a_-=\kappa^3/(32\pi)$. Away from this equality, the first sum measures how far the twists spread about their mean. Determining the odd response also requires understanding which signed arrangements of that spread are possible.

\subsection{Fixed Nonzero Gravitational Anomaly}
\label{sec:fixed-kappa-main}

\noindent
We can perform the three-field comparison in two ways. The integrated response is $a_-$. To measure the response at a single configuration of four distinct points, choose the cross ratio $z=2\ii$. For one Weyl fermion of chirality $\chi=+1$, define
\begin{equation}
J(\alpha)=-\operatorname{Im}G(2\ii)
=\frac{C(\alpha)^2}{4}\sinh(2\alpha\ln2)
=\frac{\alpha^4(1-\alpha^2)^2}{\pi^4}\sinh(2\alpha\ln2).
\label{eq:J}
\end{equation}
Here, $\operatorname{Im}$ denotes the imaginary part, and $\ln$ is the natural logarithm. For real $u$, the hyperbolic sine and cosine are
\[
\sinh u=\frac{e^u-e^{-u}}2,\qquad
\cosh u=\frac{e^u+e^{-u}}2 .
\]
Equivalently, $J=[G(-2\ii)-G(2\ii)]/(2\ii)$ compares two reflected configurations. The similar symbols $J$ and $\mathcal J_-$ refer to different measurements. In $J$, all four points are distinct. In the sphere integral $\mathcal J_-$, two insertions can coincide at one point and the other two at another, so a correlation between pairs can contribute. A species of chirality $\chi$ contributes $\chi J(\alpha)$. It is odd in the signed twist because $C$ is even and the hyperbolic sine is odd. The factor $1/4$ follows by substituting $r=2$ and $\theta=\pi/2$ into Eq.~\eqref{eq:G-real-imag-main}, for which $2r^{-3}=1/4$.
\\

\noindent
At this cross ratio, Eq.~\eqref{eq:pointwise-small-twist-main} gives $J(\alpha)=(2\ln 2/\pi^4)\alpha^5+O(\alpha^7)$. The two-point normalization contributes four powers of $\alpha$, and the hyperbolic sine contributes the fifth. Indeed, $\sinh u=u+u^3/6+O(u^5)$ as $u\to0$. Here, $O(\alpha^7)$ denotes a remainder bounded in magnitude by a constant times $|\alpha|^7$ near $\alpha=0$ from either side. For independent sectors, $J$ adds because $G$ is connected.
\\

\noindent
Redistributing the total twist requires independent control over the phases. For example, one can couple the fields to separate flavor backgrounds. Another option is a diagonal flavor holonomy, a matrix whose independently adjustable diagonal entries are the phases acquired in one circuit. With just one flux parameter $\alpha$ and fixed charges $q_j$ for $j=1,\ldots,N$, the twists in Eq.~\eqref{eq:multiplet} would all be $q_j\alpha$. Their nonzero ratios would remain fixed throughout the regular branch. Consider three independent Weyl fermions of chirality $\chi=+1$ with twists
\begin{equation}
\boldsymbol\alpha(t)=\left(t,t,\frac14-2t\right),
\qquad 0\leq t\leq\frac18 .
\label{eq:figure-family-main}
\end{equation}
The twists sum to $t+t+(1/4-2t)=1/4$ throughout the interval, so their gravitational anomaly is identically $\kappa=1/4$. Each twist lies in the standard branch, with each zero-twist component at an endpoint interpreted as a trivial defect. Additivity gives
\begin{align}
a_-^{(3)}(t)&=\frac2\pi
\left[2t^3+\left(\frac14-2t\right)^3\right],\nonumber\\
J^{(3)}(t)&=2J(t)+J\left(\frac14-2t\right).
\label{eq:figure-curves-main}
\end{align}
Point A has $t=1/12$ and three equal twists. Point B has $t=0$ and twists $(0,0,1/4)$. Their cubic sums are $3(1/12)^3=1/576$ and $(1/4)^3=1/64$, respectively. Consequently,
\begin{equation}
a_{-,\mathrm A}=\frac{1}{288\pi},\qquad
a_{-,\mathrm B}=\frac{1}{32\pi},\qquad
\frac{a_{-,\mathrm B}}{a_{-,\mathrm A}}=9.
\end{equation}
For the separated response, set $u=(\ln2)/6$. The arguments of the two hyperbolic sines are $u$ and $3u$. Canceling $e^u-e^{-u}$ in their ratio and taking the ratio of the two normalizations gives
\[
\frac{\sinh(3u)}{\sinh u}=e^{2u}+1+e^{-2u},\qquad
\frac{C(1/4)}{C(1/12)}=9\frac{15/16}{143/144}=\frac{1215}{143}.
\]
Since three identical fields contribute at A and only one contributes at B, Eqs.~\eqref{eq:C} and \eqref{eq:J} give
\begin{equation}
R_J\equiv\frac{J_{\mathrm B}^{(3)}}{J_{\mathrm A}^{(3)}}
=\frac13\left(\frac{1215}{143}\right)^2
\bigl(1+2^{1/3}+2^{-1/3}\bigr).
\label{eq:figure-ratio-main}
\end{equation}
The last factor can also be written as $1+2\cosh(2u)$, since $e^{2u}=2^{1/3}$.
\\

\noindent
To obtain the two plotted ordinates directly, use the horizontal variable $x=12t$, with $0\leq x\leq3/2$. The three twists are then $x/12,x/12,(3-2x)/12$. Define $F(u)=u^4(1-u^2/144)^2\sinh(u\ln 2/6)$ for $0\leq u\leq3$. Substitution of $\alpha=u/12$ into Eq.~\eqref{eq:J} gives $J(u/12)=F(u)/(12^4\pi^4)$. The factors common to the numerator and its value at B cancel, giving
\[
\frac{a_-^{(3)}(x/12)}{a_{-,\mathrm B}}
=\frac{2x^3+(3-2x)^3}{27},\qquad
\frac{J^{(3)}(x/12)}{J_{\mathrm B}^{(3)}}
=\frac{2F(x)+F(3-2x)}{F(3)} .
\]
At A, the two normalized ordinates are
\[
\frac{a_{-,\mathrm A}}{a_{-,\mathrm B}}=\frac19,\qquad
\frac{J_{\mathrm A}^{(3)}}{J_{\mathrm B}^{(3)}}=
\frac{3J(1/12)}{J(1/4)}=\frac{1}{R_J}\simeq0.01361 .
\]
Thus, distributing the flux evenly leaves about $11.1\%$ of the integrated response and only $1.36\%$ of the separated response.
\\

\noindent
Despite their different dependence on the twist, both measurements reach their minimum at A. This is because the three twists have a fixed sum, and the contribution of each species is strictly convex on $0\leq\alpha\leq1/4$. For the integrated response, the slope of the cubic increases with the twist on this interval. For the separated response, the factor $\alpha^4(1-\alpha^2)^2$ is increasing and has second derivative $4\alpha^2(3-15\alpha^2+14\alpha^4)>0$ for $0<\alpha\leq1/4$. Multiplying by $\sinh(2\alpha\ln2)$ preserves strict convexity because both factors are positive, increasing, and convex there. For either response $f$, strict convexity places its graph above its tangent at the mean $\bar\alpha=1/12$ except at the point of contact. Integrating the increasing derivative $f'$ from $\bar\alpha$ to each twist gives
\[
\sum_{j=1}^3f(\alpha_j)
\geq 3f(\bar\alpha)+f'(\bar\alpha)\sum_{j=1}^3(\alpha_j-\bar\alpha)
=3f(\bar\alpha).
\]
The linear corrections cancel because the three deviations from the mean sum to zero. Each twist away from the mean puts its contribution strictly above the tangent, so equality requires three equal twists, namely $x=1$.
\\

\noindent
For the family in Eq.~\eqref{eq:figure-curves-main}, Fig.~\ref{fig:fixed} shows that the normalized separated response lies below the normalized anomaly everywhere except at B. To see the ordering, divide Eq.~\eqref{eq:J} by $\alpha^3$ for $0<\alpha\leq1/4$, which gives $J(\alpha)/\alpha^3=\alpha(1-\alpha^2)^2\sinh(2\alpha\ln2)/\pi^4$. Both factors $\alpha(1-\alpha^2)^2$ and $\sinh(2\alpha\ln2)$ are positive and increasing there, since the derivative of the first is $(1-\alpha^2)(1-5\alpha^2)>0$. Thus, $J(\alpha)/J(1/4)<(4\alpha)^3$ for each $0<\alpha<1/4$, and summing over the nonzero twists gives the strict ordering for $t>0$. At $t=1/8$, the twists are $1/8,1/8,0$. The normalized anomaly is $2(1/2)^3=1/4$ and the normalized separated response is $2J(1/8)/J(1/4)=441/[6400\cosh((\ln2)/4)]$.

\subsubsection{Response Sign for Four Axial Pairs}
\label{app:response-sign-for-four-axial-pairs}

\noindent
Can the odd response change sign at fixed gravitational anomaly? Even with a positive linear sum, one negative twist can outweigh several smaller positive twists in the cubic sum. Cubing multiplies each signed twist by its squared magnitude, giving the larger twist more weight. The bound $|\alpha_j|<1/2$ limits the range over which such a sign change is possible. For four axial Dirac pairs, take $n=4$ in Eq.~\eqref{eq:axial-power-map}. For $0<|\kappa|<4$, we obtain
\begin{equation}
\operatorname{sgn}(a_-)=\operatorname{sgn}(\kappa)
\text{ for every realization}\quad\Longleftrightarrow\quad
|\kappa|\geq\kappa_{\mathrm{sign}},\qquad
\kappa_{\mathrm{sign}}=3^{2/3}-1 .
\label{eq:four-dirac-sign-threshold}
\end{equation}
To see where the threshold comes from, set $K=|\kappa|$ and $x_j=2\operatorname{sgn}(\kappa)\alpha_j$ for $j=1,2,3,4$. Here, $\operatorname{sgn}(u)$ is $1$, $0$ or $-1$ according as a real $u$ is positive, zero or negative. Then, $\sum_{j=1}^4x_j=K$ and $U=\sum_{j=1}^4x_j^3=2\pi\operatorname{sgn}(\kappa)a_-$.
\\

\noindent
We seek the largest $K$ compatible with a zero or oppositely signed response. If $U\leq0$, at least one coordinate is negative and at most three are positive. Let $I_\pm=\{j\in\{1,2,3,4\}:\ \pm x_j>0\}$. Write $P_+=\sum_{j\in I_+}x_j$, $P_-=\sum_{j\in I_-}|x_j|$, and $m_-=\max_{j\in I_-}|x_j|$. Convexity of the cube on nonnegative numbers gives the first inequality below by averaging the positive entries, padded with zeros to make three. The next two use $U\leq0$ and $|x_j|\leq m_-$ on the negative entries, respectively, giving
\[
P_+^3\leq9\sum_{j\in I_+} x_j^3
\leq9\sum_{j\in I_-}|x_j|^3
\leq9m_-^2P_- .
\]
To make the constraint on the total twist explicit, divide the sum of the magnitudes of the negative entries by its largest term. The ratio $y=P_-/m_-$ is at least one. Taking a cube root of the preceding bound and using $P_-=m_-y$ gives
\[
\begin{aligned}
P_+&\leq(9m_-^2P_-)^{1/3}=m_-\,3^{2/3}y^{1/3},\\
K&=P_+-P_-\leq m_-\bigl(3^{2/3}y^{1/3}-y\bigr).
\end{aligned}
\]
For $y\geq1$, the derivative of the expression in parentheses is $3^{-1/3}y^{-2/3}-1<0$. Its largest value occurs at $y=1$, so $K\leq m_-(3^{2/3}-1)$. Thus, a nonpositive $U$ requires $K<\kappa_{\mathrm{sign}}$ on the open branch, where $m_-<1$. Equality at $K=\kappa_{\mathrm{sign}}$ on the closed slice requires one entry $-1$ and three equal entries $3^{-1/3}$.
\\

\noindent
For every $0<K<\kappa_{\mathrm{sign}}$, set $h=K/\kappa_{\mathrm{sign}}$. The quartet $(h/3^{1/3},h/3^{1/3},h/3^{1/3},-h)$ has sum $K$, cubic sum zero, and all four coordinates in $(-1,1)$. Negative $U$ also occurs at the same $K$. Indeed, taking $x_4=-1+\epsilon$ and $x_1=x_2=x_3=(K+1-\epsilon)/3$ gives $U\to(K+1)^3/9-1<0$ as $\epsilon\to0^+$, while the equal quartet gives $U=K^3/16>0$. This proves both directions of Eq.~\eqref{eq:four-dirac-sign-threshold} for either sign of $\kappa$.

\subsubsection{Full Range at Fixed Gravitational Anomaly}

\noindent
We next determine how large or small the cubic sum $U$ can be for each fixed $K$. Temporarily allow $|x_j|=1$, so the set of quartets with sum $K$ is closed and bounded. The continuous function $U$ then has a minimum $U_{\min}$ and a maximum $U_{\max}$. The physical range excludes any twist of magnitude $1/2$, so we must check whether these bounds can actually be reached.
\\

\noindent
Every boundary quartet can at least be approached from the interior. Move each entry a fraction $\lambda$ of the way toward the mean, setting $x_j(\lambda)=(1-\lambda)x_j+\lambda K/4$ for $j=1,\ldots,4$ and $0<\lambda\leq1$. The sum stays fixed, and $K/4<1$ places all four entries strictly inside $(-1,1)$. As $\lambda\to0^+$, we recover the original quartet. Thus, $U_{\min}$ and $U_{\max}$ are the greatest lower bound and least upper bound on the physical range, also called its infimum and supremum.
\\

\noindent
Both extrema follow from a two-coordinate variation. For two coordinates $u,v$ with sum $s$, their cubic contribution is
\[
u^3+v^3=\tfrac14s^3+\tfrac34s(u-v)^2.
\]
At each extremum, consider a realization on the closed slice that minimizes $\sum_{j=1}^4x_j^2$. A pair $(u,-u)$ with $u\ne0$ is then excluded, since replacing it by $(0,0)$ preserves $U$ and reduces that squared norm. For two interior coordinates, vary $(u,v)$ to $(u+\eta,v-\eta)$ for real $\eta$ of either sign close to zero. The sum is unchanged and
\[
\Delta U=3(u^2-v^2)\eta+3(u+v)\eta^2
=3s\big[(u-v)\eta+\eta^2\big].
\]
If $u\ne v$ and $s\ne0$, the linear term makes both signs of $\Delta U$ possible, ruling out an extremum. Thus, all interior coordinates must be equal. At a minimum, a coordinate equal to $1$ could be averaged with a smaller coordinate, reducing $U$ because their sum is positive. At most, averaging $-1$ with a larger coordinate increases $U$ because their sum is negative. The only exception to strict improvement is the pair $(1,-1)$, which our choice of representative excludes.
\\

\noindent
Since $K>0$, two coordinates at $-1$ are impossible. The minimum candidates are the equal quartet, with $U_0=K^3/16$, and a quartet with one $-1$ and three entries $(K+1)/3$, with $U_1=(K+1)^3/9-1$ feasible for $K\leq2$. Their difference is $U_1-U_0=(7K-8)(K+4)^2/144$. Thus, the minimum passes from the boundary to the equal quartet at $K=8/7$. It changes sign earlier, at $U_1=0$, or $K=3^{2/3}-1$. These thresholds answer different questions. At $K=3^{2/3}-1$, all physical responses already have the sign of $\kappa$. Only at $K=8/7$ does the lower bound on $U$ first become attainable without placing a twist at the excluded endpoint.
\\

\noindent
At a maximum, let $j$ count the coordinates at $1$. If two equal interior entries are positive, separating them increases their cubic contribution, so for $j<3$, the remaining common entry $(K-j)/(4-j)$ must be nonpositive. This excludes $j=0$ because $K/4>0$, and $j=4$ would give $K=4$. Thus, the maximum candidates have values $V_j=j+(K-j)^3/(4-j)^2$ for $j=1,2,3$, retaining only the feasible quartets. The common value $v_j=(K-j)/(4-j)$ must lie in $[-1,1]$. The condition $v_j\leq0$ for $j<3$ requires $K\leq j$, and $v_j\geq-1$ requires $K\geq2j-4$. The first candidate covers $0<K\leq1$, the second $0<K\leq2$, and the third $2\leq K<4$. On the overlap of the first two candidates, $V_2-V_1=(K-4)^2(5K-2)/36$, while $V_2=V_3$ at $K=2$. This gives
\[
\begin{aligned}
U_{\min}&=\begin{cases}
(K+1)^3/9-1,&0<K<8/7,\\
K^3/16,&8/7\leq K<4,
\end{cases}\\[3pt]
U_{\max}&=\begin{cases}
1+(K-1)^3/9,&0<K\leq2/5,\\
2+(K-2)^3/4,&2/5<K\leq2,\\
3+(K-3)^3,&2<K<4 .
\end{cases}
\end{aligned}
\]
To read these bounds as a range of responses, use $a_-=\operatorname{sgn}(\kappa)U/(2\pi)$. In particular, if $\kappa<0$, the lower bound on $U$ becomes an upper bound on $a_-$. The straight line between any two allowed quartets preserves their common sum and stays within the twist bounds. As we move along this line, $U$ varies continuously. Every value strictly between the two limits therefore occurs. An interior extremum at $K>0$ requires four equal coordinates. Indeed, stationarity under pair transfers gives equal squared coordinates, and two zeros could replace any opposite pair with the same extremal value. Stationarity at the resulting interior point would then force all four coordinates to vanish. Thus, the upper limit is always excluded. In contrast, the lower limit is included exactly when $K\geq8/7$, where the equal quartet attains it.
\\

\noindent
For example, at $\kappa=1$, we have $K=1$, $U_{\min}=-1/9$ and $U_{\max}=7/4$. Dividing by $2\pi$ gives the open interval
\[
-\frac1{18\pi}<a_-<\frac7{8\pi}.
\]
To see the sign change within this interval, take the two scaled quartets
\[
(x_1,x_2,x_3,x_4)=\frac14(1,1,1,1)
\quad\text{or}\quad
\frac1{20}(13,13,13,-19).
\]
Both sums are one. Their cubic sums are $1/16$ and $(3\cdot13^3-19^3)/20^3=-67/2000$, respectively. In the second quartet, the single negative twist outweighs the three positive twists only after cubing. Interpolating linearly between the two quartets therefore produces a defect with $a_-=0$ at this same nonzero $\kappa$.
\\

\noindent
At $\kappa=0$, use $x_j=2\alpha_j$, so $U=2\pi a_-$ without a sign convention at zero. The same pair argument yields the upper extremizing quartet $(1,-1/3,-1/3,-1/3)$ with $U=8/9$, and reversing its signs gives the minimum. Every nonzero interior quartet of zero sum has a pair with positive sum, since the sum of all six pair sums is zero and they can all vanish only for the zero quartet. Spreading that pair increases $U$, so the upper endpoint is excluded, and reversal excludes the lower endpoint as well. Thus, measuring only $\kappa=0$ allows precisely $-4/(9\pi)<a_-<4/(9\pi)$ for four regular axial pairs. Fixing the additional even measurements below further restricts this interval.

\subsection{Matched Gravitational and Parity-Even Data}
\label{sec:matched-data-main}

\noindent
The coefficients $b$ and $d_1$ involve only even powers of the twists, so reversing the signs of any subset preserves both measurements. Reversing all twists also reverses the gravitational anomaly. To keep a nonzero $\kappa$ fixed while changing $a_-$, we must instead find a subset whose linear contributions cancel but whose cubic contributions survive.
\\

\noindent
Start with two choices of twists in the same theory of independent axial pairs. Require the absolute twists to agree, counting repeated values separately. After relabeling the pairs to match their magnitudes, let $F\subseteq\{1,\ldots,n\}$ contain the indices of the nonzero twists whose signs differ. For each $j\in F$, the changes in the first and third power sums are $-2\alpha_j$ and $-2\alpha_j^3$. By Eq.~\eqref{eq:axial-main}, we need $\sum_{j\in F}\alpha_j=0$ to preserve $\kappa$ and $\sum_{j\in F}\alpha_j^3\ne0$ to change $a_-$.
\\

\noindent
At least three entries must change sign. One nonzero twist cannot have zero sum, and two twists with zero sum also have zero cubic sum. Three flipped twists $u,v,-(u+v)$ with $u,v>0$ and $u+v<1/2$ give the cubic sum $u^3+v^3-(u+v)^3=-3uv(u+v)$. These three entries contribute zero to $\kappa$, so a fourth, unchanged twist is needed for a common nonzero $\kappa$. This proves that four pairs are necessary when all absolute twists agree. We take $u=v=t$ and use $2t$ for the unchanged twist. With the regular flavor sources fixed at zero, the entries specify the left twists of four massless Dirac fields in a common linking orientation, with opposite twists for their right components. The two defect choices are
\begin{equation}
\boldsymbol\alpha_{\mathrm I}=t(1,1,-2,2),\qquad
\boldsymbol\alpha_{\mathrm{II}}=t(-1,-1,2,2),
\qquad 0<t<\frac14 .
\end{equation}
The bound on $t$ puts all four twists on the standard branch. The two rows specify different diagonal flavor holonomies of the same bulk fields in the same curved source prescription. Both rows have the same absolute twists, including multiplicities, $\{t,t,2t,2t\}$, and the same signed sum $2t$. Their gravitational anomaly is therefore $\kappa=2\sum_{j=1}^4\alpha_j=4t$, including both Weyl contributions in each axial pair. Any additive coefficient that is even in each twist agrees between the two rows. In particular,
\[
\sum_{j=1}^4\alpha_j^2=2t^2+2(2t)^2=10t^2,\qquad
\sum_{j=1}^4\alpha_j^4=2t^4+2(2t)^4=34t^4.
\]
For one axial pair, doubling Eq.~\eqref{eq:even-data-main} gives $b=2\alpha^2-\alpha^4$ and $d_1=d_2=3\alpha^2-3\alpha^4$. The Cartesian norm $C_D$ is the coefficient multiplying $\delta_{ij}/|w|^6$ in the two-point function of the full displacement. Here, $w\ne0$ is the complex separation on the plane and $\delta_{ij}$ is one for $i=j$ and zero otherwise, with $i,j\in\{1,2\}$ denoting normal directions. The choice $D_\pm=(D_1\pm\ii D_2)/\sqrt{2}$ gives the same coefficient in the $+,-$ correlator. Thus, one axial pair has $C_D=2C(\alpha)=4\alpha^2(1-\alpha^2)/\pi^2$ and $M_+=\alpha^4$. Substituting the two power sums gives the common quantities
\begin{align}
b&=20t^2-34t^4,&
d_1=d_2&=30t^2-102t^4,\nonumber\\
C_D&=\frac{40t^2-136t^4}{\pi^2},&
M_+&=34t^4.
\label{eq:matched-even-main}
\end{align}
The unchanged pair contributes $(2t)^3=8t^3$ to both cubic sums. The three flipped pairs contribute $-6t^3$ in row I and $+6t^3$ in row II. Thus, Eq.~\eqref{eq:axial-main} gives
\[
a_{-,\mathrm I}=\frac{4}{\pi}(8-6)t^3=\frac{8t^3}{\pi},
\qquad
a_{-,\mathrm{II}}=\frac{4}{\pi}(8+6)t^3=\frac{56t^3}{\pi}.
\]
Their ratio is seven for every $0<t<1/4$. The common nonzero value of $\kappa$ fixes the tangent anomaly, so the entire difference measures the change in the normal anomaly.
\\

\noindent
We can now drop the requirement that all absolute twists agree. Even if we fix only $\kappa,b,d_1$ with $\kappa\ne0$, four pairs are still necessary for an ambiguity. To see why, take at most four pairs, filling unused slots with zero twists, and consider their product $e_4=\alpha_1\alpha_2\alpha_3\alpha_4$. The axial-pair coefficients give $\tau_1=\kappa/2$, $\tau_2=b-d_1/3$, and $\tau_4=b-2d_1/3$. The product $e_4$ is the constant term of the polynomial whose roots are the four twists. Its other coefficients also involve the elementary symmetric products $e_k$ of the four twists, with $e_0=1$. For $k=1,\ldots,4$, these are sums of products of $k$ distinct entries,
\[
e_k=\sum_{1\leq j_1<\cdots<j_k\leq4}\prod_{\ell=1}^{k}\alpha_{j_\ell}.
\]
Each term arises from choosing the twist term in exactly $k$ of the four factors below. For a real auxiliary variable $s$ with $|s|<2$, the two identities
\[
\begin{aligned}
L(s)&=\prod_{j=1}^4(1+s\alpha_j)=\sum_{k=0}^4e_ks^k,\\
\frac{sL'(s)}{L(s)}&=\sum_{j=1}^4\frac{s\alpha_j}{1+s\alpha_j}
=\sum_{m=1}^\infty(-1)^{m-1}\tau_ms^m
\end{aligned}
\]
follow by expanding the product and differentiating its logarithm. The last equality uses $1/(1+x)=\sum_{m=0}^{\infty}(-x)^m$ for $|x|<1$, which applies because $|s\alpha_j|<1$ for every $j=1,\ldots,4$. Multiplying the second line by $L(s)$ and comparing coefficients of $s^k$ gives Newton's identities
\[
k e_k=\sum_{m=1}^{k}(-1)^{m-1}\tau_m e_{k-m},\qquad k=1,\ldots,4 .
\]
This derivation uses no division by a twist, so an untwisted pair causes no singularity.
\\

\noindent
In the polynomial $\prod_{j=1}^4(z-\alpha_j)=z^4-\tau_1z^3+e_2z^2-e_3z+e_4$, one has $2e_2=\tau_1^2-\tau_2$ and $3e_3=\tau_3-\tau_1\tau_2+e_2\tau_1$. Evaluating the polynomial at each twist and summing gives $\tau_4-\tau_1\tau_3+e_2\tau_2-e_3\tau_1+4e_4=0$. Replacing $e_3$ first gives
\[
12e_4=4\tau_1\tau_3-3\tau_4-\tau_1^2\tau_2
+e_2(\tau_1^2-3\tau_2).
\]
Substitution of $2e_2=\tau_1^2-\tau_2$ then yields
\begin{equation}
8\tau_1\tau_3
=6\tau_4-\tau_1^4+6\tau_1^2\tau_2-3\tau_2^2+24e_4 .
\label{eq:four-dirac-product}
\end{equation}
For at most three pairs, one of the four slots is zero, so $e_4=0$. At nonzero $\kappa=2\tau_1$, division by $8\tau_1$ then determines $\tau_3$, hence $a_-$, from the three measured coefficients. For four pairs with the same nonzero $\kappa$, the difference at fixed $b,d_1$ is $\Delta a_-=12\Delta e_4/(\pi\tau_1)$, where $\Delta$ denotes the second defect minus the first. The two quadruples above have products $-4t^4$ and $4t^4$ with $\tau_1=2t$, reproducing $\Delta a_-=48t^3/\pi$. At $\kappa=0$, the cubic moment drops out of Eq.~\eqref{eq:four-dirac-product}, which permits the three-pair example in Appendix~\ref{sec:zero-kappa-main}.
\\

\noindent
Write $G_\alpha(z)$ for the single-Weyl connected charge correlator in Eq.~\eqref{eq:G} at signed twist $\alpha$. Reversing $\alpha$ preserves its real part and reverses its imaginary part, while the two members of an axial pair contribute equally. The two matched defects therefore have the same parity-even projection of this separated correlator,
\begin{equation}
\operatorname{Re}G_{\mathrm I}(z)
=\operatorname{Re}G_{\mathrm{II}}(z)
=4\operatorname{Re}\bigl[G_t(z)+G_{2t}(z)\bigr],
\qquad z\in\mathbb C\setminus\{0,1\}.
\label{eq:matched-separated-even}
\end{equation}
Their odd measurements at $z=2\ii$ instead give
\begin{align}
J_{\mathrm I}&=4J(t),&
J_{\mathrm{II}}&=4\bigl[J(2t)-J(t)\bigr],\nonumber\\
\frac{J_{\mathrm{II}}}{J_{\mathrm I}}
&=32\left(\frac{1-4t^2}{1-t^2}\right)^2
\cosh(2t\ln2)-1.
\label{eq:matched-separated-odd}
\end{align}
The last expression follows by canceling the two-point factors in Eq.~\eqref{eq:J} and using $\sinh(2x)=2\sinh(x)\cosh(x)$. At the twist $t=1/12$ used in Tab.~\ref{tab:matched}, the rational factor inside the square is $140/143$. Expressing the hyperbolic cosine in powers of two gives
\[
\left.\frac{J_{\mathrm{II}}}{J_{\mathrm I}}\right|_{t=1/12}
=16\left(\frac{140}{143}\right)^2
(2^{1/6}+2^{-1/6})-1 .
\]
This exceeds the anomaly ratio seven because $2^{1/6}+2^{-1/6}>2$ and $140/143>1/2$. The anomaly measures the third power sum. The separated response begins with the fifth power sum and contains higher powers at finite twist. The two defects therefore agree on the gravitational anomaly, the listed parity-even data and the parity-even four-point projection. Both odd measurements separate them by different factors.
\\

\noindent
The planar tilt coefficient $\mathcal P$ in Eq.~\eqref{eq:projector-main} satisfies $\mathcal P=a_-/48$ for these couplings. At the values in Tab.~\ref{tab:matched},
\begin{equation}
a_{-,\mathrm{II}}-a_{-,\mathrm I}=\frac1{36\pi},
\qquad
\mathcal P_{\mathrm{II}}-\mathcal P_{\mathrm I}
=\frac1{1728\pi}.
\end{equation}
For arbitrary $t$ in this comparison, subtracting the two axial polynomials at $x_F=0$ gives
\[
I_{4,\mathrm{II}}^{\mathrm{rel}}-I_{4,\mathrm I}^{\mathrm{rel}}
=\frac{14t^3-2t^3}{3}\,\mathsf n^2
=4t^3\mathsf n^2.
\]
At $t=1/12$, this is $\mathsf n^2/432$. The ambient Pontryagin term, including its tangent component, cancels because its coefficient depends only on the equal linear sums. Subtracting row I from row II gives $\Delta b_T=0$ and $\Delta b_N=4t^3$, isolating the normal-rotation anomaly. Substitution into Eq.~\eqref{eq:central} gives $\Delta a_-=48t^3/\pi$, which becomes $1/(36\pi)$ at the tabulated value of $t$. Points B and A of the three-Weyl comparison give the same polynomial difference. However, their even data were not matched.

\subsubsection{Normal Rotation at Fixed Gravitational Anomaly}
\label{sec:flux-comparison}

\noindent
The two defects differ in their response to a rotation of the normal frame. The geometric origin of this difference becomes clear when we separate the ambient curvature from the normal-bundle curvature. For a single Weyl species of the reference chirality, the term linear in $\alpha$ is $-\alpha\iota^*p_1(TM)/24$ at $x_F=0$. The remaining coefficient of $\mathsf n^2$ is $b_N-b_T=\alpha^3/6$. This gives $M_-(\alpha)=12(b_N-b_T)/\pi$ for the reference chirality. Reversing the chirality changes both signs. In the comparison between B and A of Fig.~\ref{fig:fixed}, the equal linear twist sums multiply the same ambient curvature. These terms therefore cancel even on a curved background. The unequal cubic sums leave
\begin{equation}
I_{4,B}^{\rm rel}-I_{4,A}^{\rm rel}
=\frac{1}{6}\left[\left(\frac14\right)^3
-3\left(\frac1{12}\right)^3\right]\mathsf n^2
=\frac{\mathsf n^2}{432}\qquad(x_F=0).
\end{equation}
The same difference occurs in Tab.~\ref{tab:matched} at $t=1/12$. For a local normal rotation $\delta_\lambda\Omega_N=d\lambda$ at fixed flavor lift, the difference between B and A (equivalently, II and I) is
\begin{equation}
\delta_\lambda(\ln Z_B-\ln Z_A)
=\frac{\ii{}}{864\pi}\int_\Sigma\lambda F_N
\end{equation}
in the convention of Eq.~\eqref{eq:descent-convention}. This calculation uses a background normal connection. To see how a bend can generate such a rotation, choose graph coordinates $(x,y,v^1,v^2)$ measured in units of one reference length and use the slopes $V_{ai}=\partial_a v^i$ of Eq.~\eqref{eq:canonical-frames}, with $a\in\{x,y\}$ and $i\in\{1,2\}$. For a tilt with only $K_{x1}$ nonzero, Eqs.~\eqref{eq:normal-graph} and~\eqref{eq:compensators} give
\[
\lambda_N=\tfrac12 K_{x1}V_{x2}+O(K_{x1}V^3),
\qquad F_N^{(2)}=\sum_{a\in\{x,y\}}dV_{a1}\wedge dV_{a2}.
\]
Here, the sign corresponds to restoring the canonical frame.
\\

\noindent
To exhibit a bend that measures the difference, take $v^1=\varepsilon f$ and $v^2=\varepsilon g$, where $f,g$ are smooth real functions that vanish outside a bounded disk in $\mathbb R^2$. Here, $\varepsilon>0$ is a small dimensionless amplitude. Subscripts $x,y$ denote the corresponding partial derivatives. The leading angle is $K_{x1}\varepsilon g_x/2$ and $F_N^{(2)}=\varepsilon^2(df_x\wedge dg_x+df_y\wedge dg_y)$. The first contribution to their product is an exact form, meaning an exterior derivative, because $g_x\,df_x\wedge dg_x=-d(g_x^2df_x/2)$, and its integral vanishes by compact support. For the remaining contribution, define $h=g_{xx}g_{yy}-g_{xy}^2$ and integrate once with respect to $x$ or $y$ to obtain
\begin{align}
\int_{\mathbb R^2}g_x\,df_y\wedge dg_y
&=\int_{\mathbb R^2}g_x(f_{xy}g_{yy}-f_{yy}g_{xy})\,dx\,dy\nonumber\\
&=-\int_{\mathbb R^2}f_y(g_{xx}g_{yy}-g_{xy}^2)\,dx\,dy
=-\int_{\mathbb R^2}f_yh\,dx\,dy.
\label{eq:flux-graph-integration}
\end{align}
Indeed, the derivative of $g_xg_{yy}$ with respect to $x$ and the derivative of $g_xg_{xy}$ with respect to $y$ both contain the same third derivative $g_xg_{xyy}$, which cancels. We need only arrange for $h$ to vary in the $y$ direction and then choose $f$ to make the integral positive. For a concrete choice, take $g=(x^2+y^3)\zeta(x,y)$, where $\zeta$ is smooth, is one near the origin and vanishes outside a disk. For instance, with $\rho=x^2+y^2$, define $\psi(s)=e^{-1/s}$ for $s>0$ and $\psi(s)=0$ for $s\leq0$. Then, $\zeta=\psi(4-\rho)/[\psi(4-\rho)+\psi(\rho-1)]$ equals one for $\rho\leq1$ and zero for $\rho\geq4$. At every $\rho$, at least one of $4-\rho$ and $\rho-1$ is positive, so the denominator never vanishes. The exponential decays faster than every power of $s$ as $s\to0^+$, so all right derivatives of $\psi$ there vanish, matching the left derivatives.
\\

\noindent
Inside $\rho<1$, we obtain $g_{xx}=2$, $g_{xy}=0$ and $g_{yy}=6y$. Hence, $h=12y$, so $\partial_yh$ is nonzero. Setting $f=\partial_yh$ preserves smooth compact support. A final integration by parts gives $-\int_{\mathbb R^2}h\,\partial_y^2h\,dx\,dy=\int_{\mathbb R^2}(\partial_yh)^2dx\,dy>0$. The resulting signed curvature integral per unit tilt is
\[
\left.\frac{\partial}{\partial K_{x1}}\int_\Sigma\lambda_N F_N
\right|_{K=0}
=\frac{\varepsilon^3}{2}\int_{\mathbb R^2}(\partial_yh)^2\,dx\,dy
+O(\varepsilon^5).
\]
Here, $\varepsilon\to0^+$ with $f,g$ fixed. The error begins at order five because the angle begins at order one in the slopes and the curvature at order two, with their respective corrections two orders higher. This computation concerns the specified normal frame and descent representative. The sphere integral fixes the normalization of the odd Ward class separately. A pointwise density in an arbitrary frame, or a contact extension of a different kernel, requires its own prescription.

\subsubsection{Extremal Responses with Identical Even Data}

\noindent
In the example with ratio seven, both odd responses are positive. We can go further and make one vanish while keeping the measured gravitational and even anomalies equal. Keep the first three twists in each row and replace the fourth twist $2t$ in both rows by an independently chosen $\alpha_\star$, with $0<\alpha_\star<1/2$ and $0<t<1/4$. These four phases specify a diagonal flavor holonomy. Every absolute twist is still equal between the two rows. Hence, their parity-even coefficients and the real parts of their separated correlators agree. The flipped triple has zero linear sum and cubic sum $\mp6t^3$, while the unchanged fourth twist contributes $\alpha_\star^3$ to both cubic sums. Thus,
\begin{align}
\kappa_{\mathrm I}=\kappa_{\mathrm{II}}&=2\alpha_\star,\nonumber\\
a_{-,\mathrm I}&=\frac4\pi(\alpha_\star^3-6t^3),
&a_{-,\mathrm{II}}&=\frac4\pi(\alpha_\star^3+6t^3).
\label{eq:matched-spectator}
\end{align}
The choice $\alpha_\star=2t$ recovers the factor of seven. For $\alpha_\star=\sqrt[3]{6}\,t$, all four twists still lie on the standard branch, and the first response is zero while the second is $48t^3/\pi$. The common $\kappa=2\sqrt[3]{6}\,t$ is positive. In the first defect, $b_N=b_T=-\kappa/24$, so both frame anomalies are present, and their contributions to the shape response cancel.
\\

\noindent
For the cancellation in Eq.~\eqref{eq:matched-spectator}, take $\alpha_\star=1/4$ and $t=1/(4\sqrt[3]{6})$. Both rows have a linear twist sum $1/4$. Their cubic sums are $1/64\mp6t^3$, hence zero and $1/32$, respectively. The single-pair polynomial gives $b_T=-\kappa/24$ and $b_N-b_T=\tfrac13\sum_{j=1}^4\alpha_j^3$, so
\[
\begin{aligned}
\kappa_{\mathrm I}=\kappa_{\mathrm{II}}&=\tfrac12,
& b_{T,\mathrm I}=b_{T,\mathrm{II}}&=-\tfrac1{48},\\
b_{N,\mathrm I}&=-\tfrac1{48},
& b_{N,\mathrm{II}}&=-\tfrac1{48}+\tfrac1{96}=-\tfrac1{96}.
\end{aligned}
\]
Substitution into Eq.~\eqref{eq:central} gives $a_{-,\mathrm I}=0$ and $a_{-,\mathrm{II}}=1/(8\pi)$. Each coefficient here refers to the relative defect polynomial at vanishing regular flavor curvature.
\\

\noindent
For the values of $\kappa,b,d_1$ in this family, the two rows in Eq.~\eqref{eq:matched-spectator} attain the smallest and largest possible values of $a_-$. It is important here to allow all four twists to vary while keeping $\tau_1,\tau_2,\tau_4$ fixed. Holding one entry fixed in the construction could in principle have hidden a wider range. We show that the measurements themselves force that entry to occur among the four twists. For the data of the two rows, set $\alpha_\star=\tau_1$ and $Q=\tau_2-\alpha_\star^2=6t^2$. It follows that $\tau_4=\alpha_\star^4+18t^4=\alpha_\star^4+Q^2/2$. To see how those data select an individual twist, let $P(z)=\prod_{j=1}^4(z-\alpha_j)$ as above. The leading two powers cancel at $z=\tau_1$, giving $P(\tau_1)=e_2\tau_1^2-e_3\tau_1+e_4$. Substituting the Newton identities used in Eq.~\eqref{eq:four-dirac-product} eliminates the cubic sum and gives
\[
4P(\tau_1)=3e_2\tau_1^2+(\tau_1^2-e_2)\tau_2-\tau_4 .
\]
Equivalently, the Newton identity
\[
\tau_4=\alpha_\star^4-4\alpha_\star^2e_2+2e_2^2+4\alpha_\star e_3-4e_4
\]
shows directly that adding $4P(\alpha_\star)$ cancels $e_3$ and $e_4$. With $e_2=-Q/2$ and $\tau_2=\tau_1^2+Q$, we obtain
\[
4\prod_{j=1}^4(\alpha_\star-\alpha_j)
=\alpha_\star^4+\tfrac12 Q^2-\tau_4=0 .
\]
Thus, the measured data force one twist to equal $\alpha_\star$, even if no individual twist is held fixed in advance. The three remaining twists sum to zero and have squared norm $6t^2$.
\\

\noindent
The intersection of this plane with the sphere of squared radius $6t^2$ is a circle. An orthonormal basis of the plane is $(2,-1,-1)/\sqrt6$ and $(0,-1,1)/\sqrt2$. Multiplying the two basis vectors by $\sqrt6\,t\cos\theta$ and $\sqrt6\,t\sin\theta$ and adding them gives $u_j=2t\cos(\theta+2\pi j/3)$ for $j=0,1,2$ and $0\leq\theta<2\pi$. The triple has $\sum_{0\leq i<j\leq2}u_i u_j=-3t^2$. On squaring, the cross terms sum to $2u_0u_1u_2\sum_{j=0}^2 u_j=0$, which gives
\[
\sum_{0\leq i<j\leq2}u_i^2u_j^2=9t^4,\qquad
\sum_{j=0}^2 u_j^4=(6t^2)^2-2(9t^4)=18t^4.
\]
Every point on the circle therefore preserves $\tau_4$. Each twist obeys $|u_j|\leq2t<1/2$, and summing $4\cos^3 x=3\cos x+\cos(3x)$ gives $\sum_{j=0}^2u_j^3=6t^3\cos(3\theta)$. The single-pair anomaly therefore gives both the response and its sharp range,
\begin{equation}
\begin{aligned}
a_-(\theta)&=\frac4\pi\bigl[\alpha_\star^3+6t^3\cos(3\theta)\bigr],\\
\left|\frac{\pi}{4}a_- -\left(\frac{\kappa}{2}\right)^3\right|
&\leq \frac{1}{\sqrt{6}}
\left(b-\frac{d_1}{3}-\frac{\kappa^2}{4}\right)^{3/2}.
\end{aligned}
\label{eq:sharp-four-dirac-main}
\end{equation}
The second line expresses the endpoints directly in measured coefficients by using $6t^3=Q^{3/2}/\sqrt{6}$ and $\alpha_\star=\kappa/2$. It applies to the data satisfying $\tau_4=\alpha_\star^4+Q^2/2$ on the branch specified above. Every value in this closed interval occurs at the same $\kappa,b,d_1$, and hence at the same $d_2,C_D,M_+$. The latter three all depend only on $\tau_2$ and $\tau_4$. At $\alpha_\star=2t$, the ratio seven is the largest possible ratio between two responses at these data. At $\alpha_\star=\sqrt[3]{6}\,t$, the interval extends from zero to $48t^3/\pi$. For both choices, the two endpoints have identical absolute twists and thus also agree on the full parity-even projection of the separated charge correlator.
\\

\noindent
The two defects remain distinguishable at the single cross ratio $z=2\ii$, even when the integrated anomaly of the first defect vanishes. To see the sign without performing a four-point integral, write $c_\star=\sqrt[3]{6}$ and set $\alpha_\star=c_\star t$. For a single Weyl field with twist $0<x<1/2$, Eqs.~\eqref{eq:C} and~\eqref{eq:J} give
\[
j(x)\equiv\frac{J(x)}{x^3}
=\frac{[x(1-x^2)]^2}{\pi^4}\,\frac{\sinh(2x\ln2)}{x}.
\]
Both factors that depend on $x$ are positive and strictly increasing for $0<x<1/2$. Indeed, the derivative of $x(1-x^2)$ is $1-3x^2>0$, and the series for $\sinh(2x\ln2)/x$ has positive coefficients in $x^2$. Since $t,c_\star t<2t$ and $2t^3+(c_\star t)^3=(2t)^3$, multiplying $j(t)<j(2t)$ and $j(c_\star t)<j(2t)$ by $2t^3$ and $(c_\star t)^3$, respectively, gives $2J(t)+J(c_\star t)<J(2t)$. By the oddness of $J$ and additivity over the axial pairs, the two measured values are
\begin{align}
J_{\mathrm I}&=2[2J(t)-J(2t)+J(c_\star t)]<0,\nonumber\\
J_{\mathrm{II}}&=2[J(2t)-2J(t)+J(c_\star t)]>0 .
\label{eq:matched-pointwise-sign}
\end{align}
These strict signs hold throughout $0<t<1/4$. In particular, the cancellation $b_N=b_T$ in the first defect removes the integrated anomaly while leaving a measurable difference between the correlator at $2\ii$ and its reflection at $-2\ii$.

\subsubsection{Allowed Intervals for General Measurements}

\noindent
The preceding example fills a single interval. For other data, two responses can both be allowed even though no quartet realizes an intermediate value. We can find these gaps by testing each proposed response in turn. Given $\kappa,b,d_1$, set $\tau_1=\kappa/2$, $\tau_2=b-d_1/3$, $\tau_4=b-2d_1/3$ and let $c=\tau_3=\pi a_-/4$ vary. For each real $c$, form the monic polynomial $P_c(z)=\sum_{k=0}^4(-1)^k e_k z^{4-k}$ of the four twists in a complex variable $z$. Monic means that the leading coefficient is one. Starting at $e_0=1$, its coefficients follow from $k e_k=\sum_{j=1}^k(-1)^{j-1}e_{k-j}\tau_j$ for $k=1,2,3,4$. Explicitly,
\begin{equation}
\begin{aligned}
e_1&=\tau_1,\quad e_2=(e_1^2-\tau_2)/2,\quad
e_3=(c-e_1\tau_2+e_1e_2)/3,\\
e_4&=(e_1 c-e_2\tau_2+e_1e_3-\tau_4)/4,\\
P_c(z)&=z^4-e_1z^3+e_2 z^2-e_3z+e_4
=P_0(z)+c(e_1-z)/3 .
\end{aligned}
\label{eq:four-dirac-feasibility}
\end{equation}
A root $\beta$ has multiplicity $k$ if $(z-\beta)^k$ is the highest power dividing $P_c$. This records $k$ axial pairs with the same left twist. The candidate is realized exactly when all four roots, counted with multiplicity, are real and belong to $(-1/2,1/2)$. This follows in both directions because the roots determine the four power sums through the same identities. If we measure $a_-$ as well, this fixes $c$, and the roots give the four twists up to permutation.
\\

\noindent
As $c$ varies, a candidate can fail in two ways. A pair of roots can leave the real axis, or a real root can reach the boundary of the twist interval. To find the entire allowed range of $c$, we test these conditions separately. First, we convert the reality of the four twists into a condition on three squared quantities. This gives a cubic equation with nonnegative roots. Second, we use the original quartic to exclude any real twist outside the open interval.
\\

\noindent
To determine whether all four roots are real, subtract the mean $m=\tau_1/4$ and set $\xi_j=\alpha_j-m$ for $j=1,\ldots,4$. The four deviations have sum $\tau_1-4m=0$. Define $S=\sum_{j=1}^4\xi_j^2$ and $U=\sum_{j=1}^4\xi_j^3$. Expanding $(m+\xi_j)^k$ for $k=2,3,4$ and summing over $j=1,\ldots,4$ removes the term linear in $\xi_j$ at every order. The remaining terms give
\[
\begin{aligned}
\tau_2&=4m^2+S,\\
c&=4m^3+3mS+U,\\
\tau_4&=4m^4+6m^2 S+4mU+\sum_{j=1}^4\xi_j^4 .
\end{aligned}
\]
Thus, $S=\tau_2-4m^2$ is known, and $U=c-3mS-4m^3$ depends linearly on the quantity we wish to infer. Write $E=\tau_4-4mU-6m^2S-4m^4-S^2/4$. As we now show, subtracting $S^2/4$ isolates the products of squares of the three pair sums
\[
u=\xi_1+\xi_2,\qquad v=\xi_1+\xi_3,\qquad w=\xi_1+\xi_4 .
\]
For example, $u+v+w=3\xi_1+\xi_2+\xi_3+\xi_4=2\xi_1$. Subtracting this expression from twice each pair sum gives the inverse transformation
\begin{equation}
(\xi_1,\xi_2,\xi_3,\xi_4)
=\tfrac12(u+v+w,\ u-v-w,\ -u+v-w,\ -u-v+w).
\label{eq:quartet-inverse}
\end{equation}
In the sum of a given power over these four sign patterns, a monomial survives precisely when its three exponents are all even or all odd. For example, the cubic retains only $uvw$ with coefficient $4\cdot 6/2^3=3$. For the fourth power, the mixed terms have coefficient $4\cdot 6/2^4=3/2$. Hence,
\[
\begin{aligned}
S&=u^2+v^2+w^2,\qquad U=3uvw,\\
\sum_{j=1}^4\xi_j^4
&=\tfrac14(u^4+v^4+w^4)+\tfrac32(u^2v^2+v^2w^2+w^2u^2)\\
&=S^2/4+u^2v^2+v^2w^2+w^2u^2.
\end{aligned}
\]
The numbers $u^2,v^2,w^2$ have sum $S$, pairwise product sum $E$, and product $R=U^2/9$. In particular, a real quartet requires three nonnegative roots of $X^3-SX^2+EX-R$. Conversely, suppose the cubic has three nonnegative roots. Their product fixes $|uvw|=|U|/3$. If $U\ne0$, choosing the sign of just one square root lets us impose $uvw=U/3$. If $U=0$, at least one root is zero, so the condition holds for every choice of signs. Substituting into Eq.~\eqref{eq:quartet-inverse} and adding $m$ then recovers a real quartet with precisely the required moments.
\\

\noindent
A cubic is a polynomial of degree three and a quartic has degree four. To test the cubic without first solving for its roots $X_0,X_1,X_2$, use the discriminant $\Delta=\prod_{0\leq i<j\leq2}(X_i-X_j)^2$. It vanishes exactly when two or more roots coincide. Write $L_\ell=\sum_{j=0}^2X_j^\ell$ for $\ell=1,\ldots,4$ and set $L_0=3$. For $\ell=3,4$, multiply the cubic equation at each root $X_j$ by $X_j^{\ell-3}$ and sum over $j=0,1,2$. This gives $L_\ell=S L_{\ell-1}-E L_{\ell-2}+R L_{\ell-3}$. Thus,
\[
\begin{aligned}
L_1&=S,&L_2&=S^2-2E,\\
L_3&=S^3-3SE+3R,& L_4&=S^4-4S^2E+2E^2+4SR .
\end{aligned}
\]
The matrix $V_{ij}=X_j^i$ for $i,j=0,1,2$ has first row $(1,1,1)$. Subtracting its first column from each of the others and expanding along the first row gives $\det V=(X_1-X_0)(X_2-X_0)(X_2-X_1)$. Consequently,
\[
\begin{aligned}
\Delta &=\det(VV^{\mathsf T})=\det[L_{i+j}]_{0\leq i,j\leq2}\\
&=3(L_2L_4-L_3^2)-L_1(L_1L_4-L_2L_3)
+L_2(L_1L_3-L_2^2).
\end{aligned}
\]
Substitution gives the middle line of the following combined test for real twists inside the branch,
\begin{equation}
\begin{aligned}
S&\geq0,\qquad E\geq0,\\
\Delta(c)&=S^2E^2-4E^3-4S^3R+18SER-27R^2\geq0,\\
\sigma^k P_c^{(k)}(\sigma/2)&>0,
\qquad \sigma\in\{-1,+1\},\quad k=0,1,2,3 .
\end{aligned}
\label{eq:general-four-pair-bands}
\end{equation}
For a real cubic, one real root and a nonreal conjugate pair give a negative discriminant. Indeed, if the three roots are $r,a+\ii b_0,a-\ii b_0$ with real $r,a,b_0$ and $b_0\ne0$, their squared differences multiply to $-4b_0^2[(r-a)^2+b_0^2]^2<0$. A repeated root of a real cubic must itself be real. Thus, $\Delta\geq0$ gives three real roots counted with multiplicity, and $S,E,R\geq0$ excludes any negative root because the cubic is strictly negative for $X<0$. To reconstruct the three nonnegative roots explicitly, put $D=\sqrt{S^2-3E}$. For $D>0$, substituting $X=(S+2D\cos\theta)/3$ in the cubic and using $4\cos^3\theta-3\cos\theta=\cos(3\theta)$ gives
\[
X_j=\frac{S+2D\cos(\theta-2\pi j/3)}{3},\quad
\theta=\frac13\arccos\!\left(\frac{2S^3-9SE+27R}{2D^3}\right),\quad j=0,1,2.
\]
Here, $\arccos$ is the inverse of cosine restricted to $[0,\pi]$. The argument lies in $[-1,1]$ since expansion gives
\[
4D^6-(2S^3-9SE+27R)^2=27\Delta(c)\geq0 .
\]
At $D=0$, the three real roots coincide at $S/3$ because $2D^2$ is the sum of their three squared pairwise differences. With $u,v,w$ chosen as above, take $\alpha_j=m+\xi_j$ for $j=1,\ldots,4$ from Eq.~\eqref{eq:quartet-inverse}. Any permissible choice of signs or ordering yields the same unordered quartet because its monic polynomial $P_c$ is fixed.
\\

\noindent
The last line of Eq.~\eqref{eq:general-four-pair-bands} enforces $|\alpha_j|<1/2$. For $\sigma=\pm1$ and real $y\geq0$, expand the polynomial outward from the corresponding endpoint,
\[
P_c\big(\sigma(1/2+y)\big)=y^4+
\sum_{k=0}^3\frac{\sigma^k P_c^{(k)}(\sigma/2)}{k!}y^k
=\prod_{j=1}^4(y+1/2-\sigma\alpha_j).
\]
Here, $0!=1$ and $k!=\prod_{\ell=1}^k\ell$ for each positive integer $k$. The symbol $P_c^{(k)}$ denotes the $k$th derivative with $P_c^{(0)}=P_c$, and the inequalities make every coefficient of $P_c(1/2+y)$ and $P_c(-1/2-y)$ positive. Neither polynomial has a zero for $y\geq0$. Conversely, when all twists are in the open branch, their linear factors give strictly positive coefficients in both expansions.
\\

\noindent
At fixed $\kappa,b,d_1$, $E$ is affine in $c$ (a constant plus a constant times $c$), and $R$ is quadratic. The leading term of $\Delta(c)$ is $-c^4/3$, so $\Delta(c)\geq0$ gives at most two closed intervals, including isolated points. Eq.~\eqref{eq:four-dirac-feasibility} gives $P_c(z)=P_0(z)+c(\tau_1-z)/3$, so all remaining inequalities in Eq.~\eqref{eq:general-four-pair-bands} are affine in $c$.
\\

\noindent
In particular, for $\sigma=\pm1$, the two endpoint conditions that can depend on $c$ use
\[
\begin{aligned}
P_c(\sigma/2)&=P_0(\sigma/2)+(2\tau_1-\sigma)c/6,\\
\sigma P_c'(\sigma/2)&=\sigma P_0'(\sigma/2)-\sigma c/3 .
\end{aligned}
\]
The two derivative inequalities give $3P_0'(-1/2)<c<3P_0'(1/2)$. For $2\tau_1=\sigma$, the value condition at that endpoint reduces to $P_0(\sigma/2)>0$, independently of $c$. The second and third derivatives are always independent of $c$. Each nonconstant affine inequality keeps the points on one side of a single threshold. Their intersection is an interval, a point or the empty set. Consequently, these restrictions can shorten or remove the intervals selected by the discriminant. However, only the discriminant can produce a gap between two allowed values.
\\

\noindent
To determine the intervals from given measurements, first test the constraints that do not involve $c$, including $S\geq0$. If any fails, no choice of odd response can reproduce the data. Sort the distinct real zeros of $\Delta$ together with the zeros of the nonconstant affine constraints. We give an explicit formula for the real zeros of the quartic in $c$ below. Between consecutive zeros, all signs are fixed, so test the midpoint against Eq.~\eqref{eq:general-four-pair-bands} and test each zero separately against the same inequalities. The negative quartic tails exclude the exterior intervals. Multiplying the retained points and intervals by $4/\pi$ gives every realizable $a_-$, with a repeated twist admitted in the open branch and a twist at $\pm1/2$ excluded.
\\

\noindent
Both intervals occur even when the gravitational anomaly is nonzero. For $0<t<1/(2\sqrt{37})$, take $\kappa=2t$, $\tau_2=37t^2$, and $\tau_4=669t^4$. Every real realization obeys $|\alpha_j|\leq\sqrt{37}\,t<1/2$, so the branch introduces no further restriction. In terms of $x=\pi a_-/(4t^3)$, the two intervals are $[r_1,r_2]$ and $[r_3,r_4]$, where $r_1<r_2<r_3<r_4$ are the four zeros of $\Delta(t^3x)$. These zeros lie respectively in $(-99,-98)$, $(-98,-97)$, $(4,5)$, and $(93,94)$, as follows from the polynomial signs below. Thus, the same nonzero $\kappa$ and parity-even measurements force an odd response, permit both signs, and exclude an open interval containing zero.

\subsubsection{Endpoints of Allowed Intervals}
\label{app:endpoints-of-allowed-intervals}

\noindent
An allowed interval in Sec.~\ref{sec:body-bounds-from-gravitational-and-parity-even-data} can end when two twists meet or when a twist reaches the edge of the branch. The linear constraints in $c$ locate the branch edges. To find where two twists meet, we need the real roots of $\Delta(c)=0$ in Eq.~\eqref{eq:general-four-pair-bands}. Write $-3\Delta(c)=c^4+A c^3+B c^2+C c+F$ and set $y=c+A/4$ to cancel the cubic term. The shifted polynomial is $y^4+p y^2+q y+r$, with
\[
p=B-3A^2/8,\qquad q=C-AB/2+A^3/8,\qquad
r=F-AC/4+A^2B/16-3A^4/256.
\]
If $q=0$, take the real nonnegative values $y^2=(-p\pm\sqrt{p^2-4r})/2$ and both signs of $y$. For $q\ne0$, the absence of a cubic term suggests trying two monic quadratic factors with opposite linear coefficients. Write them as $y^2+s y+L$ and $y^2-s y+M$. Matching powers of $y$ gives
\[
L+M=p+s^2,\qquad s(M-L)=q,\qquad LM=r .
\]
Since $q\ne0$, we have $s\ne0$, and we can choose $s>0$ by interchanging the factors. With $z=s^2$, the identity $4LM=(L+M)^2-(M-L)^2$ becomes
\[
4r=(p+z)^2-q^2/z,\qquad
z^3+2p z^2+(p^2-4r)z-q^2=0.
\]
The cubic is negative at zero and positive for sufficiently large $z$, so its largest real root is positive. Taking this root and $s=\sqrt z$, we recover $L$ and $M$ from their sum and difference. This gives
\[
y^4+p y^2+q y+r
=\left(y^2+s y+\frac{p+z-q/s}{2}\right)
\left(y^2-s y+\frac{p+z+q/s}{2}\right).
\]
Applying the quadratic formula to each factor gives the real quartic roots $c=y-A/4$ for
\[
y=\frac{-s\pm\sqrt{-2p-z+2q/s}}{2}
\quad\text{or}\quad
y=\frac{s\pm\sqrt{-2p-z-2q/s}}{2},
\]
retaining zero radicands and discarding negative ones.
\\

\noindent
To evaluate $z$, write its cubic as $z^3+a z^2+b_0 z+d=0$ with $a=2p$, $b_0=p^2-4r$ and $d=-q^2$. Define $G_0=a^2-3b_0$, $H_0=-2a^3+9ab_0-27d$ and $\Delta_0=H_0^2-4G_0^3$. On shifting $3z+a=w$, the cubic becomes $w^3-3G_0w=H_0$. The sum of two cube roots with product $G_0$ solves this equation for $\Delta_0>0$, and the cosine triple-angle identity gives its largest real root for $\Delta_0\leq0$. Explicitly,
\[
3z+a=
\begin{cases}
\sqrt[3]{(H_0+\sqrt{\Delta_0})/2}+\sqrt[3]{(H_0-\sqrt{\Delta_0})/2}, & \Delta_0>0,\\[2pt]
2\sqrt{G_0}\cos\!\bigl[\tfrac13\arccos(H_0/(2G_0^{3/2}))\bigr],&
\Delta_0\leq0,\ G_0>0,\\[2pt]
0,&\Delta_0=G_0=0 .
\end{cases}
\]
All square roots in this construction are nonnegative, and the cube roots are real. In the first case, denote the two cube roots by $r_+$ and $r_-$. Then, $r_+^3+r_-^3=H_0$ and $(r_+r_-)^3=(H_0^2-\Delta_0)/4=G_0^3$. Expanding $(r_++r_-)^3$ verifies the equation for $w$. In the second case, the angle $\phi$ inside the cosine lies in $[0,\pi/3]$, so $\cos\phi$ is at least as large as $\cos(\phi\pm 2\pi/3)$. At $\Delta_0=0$ and $G_0>0$, the cosine expression selects the larger root even when its multiplicity is two. The case $\Delta_0=G_0=0$ gives a triple root. Applying the pointwise test of Eq.~\eqref{eq:general-four-pair-bands} to each candidate preserves an isolated allowed value. It excludes a root on the boundary of the open branch.
\\

\noindent
The discriminant $\Delta(c)$ of the cubic in $X=u^2,v^2,w^2$ is also the discriminant of the twist quartic $P_c$. Indeed, $u^2-v^2=(\xi_2-\xi_3)(\xi_1-\xi_4)$, and the two cyclic differences of $u^2,v^2,w^2$ supply the other four twist differences. Squaring their product gives $\Delta=\prod_{1\leq i<j\leq4}(\alpha_i-\alpha_j)^2$. With $E\geq0$ and $S\geq0$, a zero of the cubic discriminant allows repeated nonnegative roots. This explains why at most two intervals can occur. The polynomial $\Delta(c)$ is negative for large $|c|$, so any interval on which it is nonnegative needs a zero at each end. An isolated point of this nonnegative set requires a zero of multiplicity at least two. A quartic has only four zeros counting multiplicity, and the remaining linear constraints can only shorten or remove these intervals.
\\

\noindent
For the two intervals at $\kappa=2t$ above, the dimensionless variable $x=c/t^3$ gives $S/t^2=147/4$, $U/t^3=x-221/8$ and $E/t^4=5523/16-x$. Substitution into the discriminant gives
\[
-3\Delta(t^3x)/t^{12}
=x^4+98x^3-9165x^2-859450x+3790525.
\]
Let $f(x)$ denote the polynomial on the right. Its shift $y=x+49/2$ gives $(p,q,r)=(-25533/2,-292716,292237737/16)$ in the preceding two quadratic factors. They give the four endpoints exactly, with their ordering fixed by direct substitution of the following integers in $f$,
\[
\begin{array}{c|rrrrrrr}
x&-99&-98&-97&4&5&93&94\\\hline
\operatorname{sgn}f(x)&+&-&+&+&-&-&+
\end{array}
\]
The four sign changes isolate four distinct roots and exhaust the degree of $f$. Between the first and second roots and between the third and fourth, $\Delta>0$ and $E>0$. Numerically, the two intervals in $x$ are approximately $[-98.3560,-97.4212]$ and $[4.2287,93.5485]$. All four endpoints satisfy the physical branch bound and so are included. To convert either interval to an interval of $a_-$, multiply by $4t^3/\pi$. The strict signs at $x=-98,0,7$ persist for a sufficiently small change in the three measured coefficients, establishing the separation into two bands on an open set of nonzero-gravitational-anomaly data.
\\

\noindent
To construct the twists themselves, set $z=t v$ in Eq.~\eqref{eq:four-dirac-feasibility}. For these data, $e_2=-18t^2$, $e_3=(x-55)t^3/3$ and $e_4=(x-16)t^4/3$, so
\[
\frac{P_{t^3x}(t v)}{t^4}
=v^4-v^3-18v^2-\frac{x-55}{3}v+\frac{x-16}{3}.
\]
For example, $x=16$ lies in the positive interval. One twist is zero, and the others are $t$ times the three roots of $v^3-v^2-18v+13$. At $v=-5,0,1,5$, this cubic takes the values $-47,13,-5,23$, respectively. Each consecutive pair brackets a root. All three twists lie on the open branch because $5t<1/2$. This construction also illustrates why excluding a zero response is different from excluding a zero twist.

\subsubsection{Additional Constraint from Pair Norm}

\noindent
We can narrow the intervals by measuring how strongly two coincident bends couple to the defect. Let $N_{\rm tot}$ be the pair norm measured by Eq.~\eqref{eq:disk-contact-limit} for the four axial pairs with the same geometric coupling as in Sec.~\ref{sec:contact-main}. Their connected generating functionals add, and each axial pair contains two Weyl species with the same $C$ and $N_B$. With $\tau_6=\sum_{j=1}^4\alpha_j^6$, Eqs.~\eqref{eq:C} and~\eqref{eq:contactnorm} therefore give
\begin{equation}
N_{\rm tot}=2\sum_{j=1}^4(8+4\alpha_j^2)C(\alpha_j)
=\frac{16}{\pi^2}(2\tau_2-\tau_4-\tau_6).
\label{eq:four-pair-even-contact}
\end{equation}
Thus, the two-disk measurement determines the sixth power sum once $b$ and $d_1$ fix $\tau_2$ and $\tau_4$.
\\

\noindent
Once $\tau_2$ and $\tau_4$ are known, the measured norm fixes $\tau_6$. The sixth power sum determines the distance of $c$ from $\tau_1^3$, leaving at most two candidates. To compute them, write $V=\tau_2+\tau_1^2$ and let $T_*$ be the sixth power sum of the four roots of the auxiliary polynomial $P_{\tau_1^3}$. For any candidate $c$, multiply the root equation $P_c(\alpha_j)=0$ separately by $\alpha_j$ and $\alpha_j^2$ and sum over $j=1,\ldots,4$. This gives
\[
\begin{aligned}
\tau_5&=e_1\tau_4-e_2c+e_3\tau_2-e_4\tau_1,\\
\tau_6&=e_1\tau_5-e_2\tau_4+e_3c-e_4\tau_2\\
&=(e_1^2-e_2)\tau_4-e_1e_2 c
+e_3(e_1\tau_2+c)-e_4 V .
\end{aligned}
\]
Among the four nonleading polynomial coefficients, only $e_3$ and $e_4$ depend on $c$. Their derivatives in Eq.~\eqref{eq:four-dirac-feasibility} are $1/3$ and $e_1/3$, respectively. Differentiation at fixed $\tau_1,\tau_2,\tau_4$ therefore yields
\[
\frac{d\tau_6}{dc}
=-e_1e_2+\frac{e_1\tau_2+c}{3}+e_3-\frac{e_1V}{3}
=\frac23(c-\tau_1^3).
\]
Since the sixth power sum is a polynomial in $c$, we can integrate this identity between $c=\tau_1^3$ and any candidate value, even across an interval where some roots are nonreal. At the reference value, Eq.~\eqref{eq:four-dirac-feasibility} gives
\[
\left.e_3\right|_{c=\tau_1^3}=\tau_1 e_2,\qquad
\left.e_4\right|_{c=\tau_1^3}
=\frac{\tau_1^4+2e_2^2-\tau_4}{4}.
\]
In the expression for $\tau_6$ above, the two terms $-e_1e_2 c$ and $e_3c$ then cancel. The remaining terms are $(\tau_1^2-e_2)\tau_4+\tau_1^2e_2\tau_2-e_4V$. Replacing $e_2$ by $(\tau_1^2-\tau_2)/2$ gives $T_*$. Integration yields $\tau_6=T_*+(c-\tau_1^3)^2/3$, so the two candidate values follow from
\begin{equation}
\begin{aligned}
T_*&=\frac34 V\tau_4-\frac18 V^3
+\frac14\tau_1^4(3\tau_2-\tau_1^2),\\
c&=\tau_1^3\pm\sqrt{3(\tau_6-T_*)},\qquad a_-=4c/\pi .
\end{aligned}
\label{eq:contact-two-cubic-candidates}
\end{equation}
For realized data, $\tau_6\geq T_*$ follows from the square, even if the auxiliary polynomial has complex roots. For each resulting $c$, Eq.~\eqref{eq:general-four-pair-bands} tests whether all four roots of $P_c$ are real and belong to the open branch. Each accepted root multiset gives the twists up to permutation.
\\

\noindent
The two rows in Eq.~\eqref{eq:matched-spectator} have the same absolute twists and thus the same $N_{\rm tot}$, while their cubic sums are $\tau_1^3\pm6t^3$. In this case, $\tau_6-T_*=(6t^3)^2/3=12t^6$, so the square root retains precisely the size of the shift and loses its sign. Both candidates can therefore survive at nonzero $\kappa$, even when one has $a_-=0$.
\\

\noindent
For an example in which only one candidate survives, return to the two intervals with $\tau_1=t$, $\tau_2=37t^2$, $\tau_4=669t^4$ and $0<t<1/(2\sqrt{37})$. Suppose that the measured norm gives $\tau_6=12310t^6$. Dividing each term in $T_*$ by $t^6$ gives
\[
\frac{T_*}{t^6}
=\frac34\cdot38\cdot669-\frac{38^3}{8}+\frac{3\cdot37-1}{4}
=12235 .
\]
Hence, $c/t^3=1\pm\sqrt{3(12310-12235)}=1\pm15$. The negative solution $-14$ lies in the gap between the two intervals. The positive solution $16$ is realized by the three roots of $v^3-v^2-18v+13=0$ multiplied by $t$ and one zero twist. To recover the measured sixth power sum from those roots, write $p_j=\tau_j/t^j$ for $j=1,\ldots,6$. Multiplying the cubic by $v^{j-3}$ and summing over the three roots gives $p_j=p_{j-1}+18p_{j-2}-13p_{j-3}$ for $j=4,5,6$. With $p_2=37$, $p_3=16$ and $p_4=669$, we get
\[
\begin{aligned}
p_5&=669+18\cdot16-13\cdot37=476,\\
p_6&=476+18\cdot669-13\cdot16=12310 .
\end{aligned}
\]
Thus, the pair norm gives the distance of $c$ from $\tau_1^3$, and the real-root condition selects the sign of the offset in this example.
\\

\noindent
To see how the disk radius affects the inferred candidates, keep $\tau_1,\tau_2,\tau_4$ fixed and suppose we use the small-disk estimate for the pair norm without subtracting the separated contribution. Let $L>2\ell$ denote the center separation, $\ell>0$ the radius and $\eta=\ell/L$. Use the same radial profile $f$ of zero mean and nonzero signed second moment $m_{f,2}$ in each disk. Denote the ratio $\mathcal B_\ell(L)/J_\ell(L)$ of the full multiplet by $\widehat N$. Since there are two Weyl fields in each pair, summing Eq.~\eqref{eq:zero-mean-leading-error} gives
\[
\begin{aligned}
N_{\rm tot}-\widehat N &= A_f\eta^{12}+O(\eta^{14}),\\
A_f&=4m_{f,2}^4\sum_{j=1}^4 C(\alpha_j)^2
\big(19600+556\alpha_j^2+4\alpha_j^4\big).
\end{aligned}
\]
For any fixed quartet with at least one nonzero twist, $A_f>0$. In Eq.~\eqref{eq:four-pair-even-contact}, a smaller norm gives a larger sixth power sum. More explicitly, the estimate $\widehat\tau_6=2\tau_2-\tau_4-\pi^2\widehat N/16$ obeys
\[
\widehat\tau_6-\tau_6=\frac{\pi^2}{16}(N_{\rm tot}-\widehat N).
\]
This relation transfers the disk-measurement error to the input of the square root in Eq.~\eqref{eq:contact-two-cubic-candidates}.
\\

\noindent
Write $d_c=|c-\tau_1^3|$ and $\widehat d_c=\sqrt{3(\widehat\tau_6-T_*)}$. The two candidate cubic sums are centered at $\tau_1^3$ with estimated distances $\widehat d_c$. Subtracting the squares gives
\[
\widehat d_c^2-d_c^2
=\frac{3\pi^2}{16}A_f\eta^{12}+O(\eta^{14}).
\]
For fixed $d_c>0$, dividing by $\widehat d_c+d_c$, which tends to $2d_c$, leaves an error of order $\eta^{12}$. At $d_c=0$ with $A_f>0$, taking the square root gives
\[
\widehat d_c=\frac{\pi\sqrt{3A_f}}{4}\,\eta^6
\big[1+O(\eta^2)\big],\qquad \eta\to0^+ .
\]
If all four twists vanish, the exact and estimated norms both vanish. For a nontrivial example, the twists $(t,u,-u,0)$ with $0<u<t<1/2$ obey $\tau_1=t$ and $c=t^3$. 
The exact candidates coincide here. A finite radius splits the two inferred candidates by $2\widehat d_c$. 
Both pass the branch test for sufficiently small positive radii. Indeed, at zero radius, all four roots of the twist polynomial are simple and strictly inside the prescribed interval. 
Choose four disjoint subintervals inside this interval, each bracketing one root. 
The values of the polynomial have opposite signs at the ends of each subinterval. 
Small changes in the coefficients preserve these signs, so each subinterval still contains a real root for either candidate. 
Here, the two apparent solutions come entirely from the finite disk radius. 
With the exact separated contribution available, the subtraction in Eq.~\eqref{eq:disk-contact-subtraction} removes it at every $L>2\ell$.

\subsection{Nonzero Response at Zero Gravitational Anomaly}
\label{sec:zero-kappa-main}

\noindent
For one Weyl species of fixed chirality $\chi\in\{+1,-1\}$, Eq.~\eqref{eq:multiplet} gives $\kappa=\chi\alpha$ and $a_-=2\chi\alpha^3/\pi$. Consequently, $\kappa=0$ forces $\alpha=0$ and $a_-=0$ in that single-species model. With several species, the linear terms can cancel without each twist vanishing. The simplest example with axial pairs needs three pairs, since two twists with zero sum are opposites and their cubes cancel too. Take three axial Dirac pairs with twists $(\alpha_1,\alpha_2,\alpha_3)=(t,t,-2t)$ and $0<|t|<1/4$. Their linear sum is zero, while their cubic sum is $t^3+t^3+(-2t)^3=-6t^3$. The axial-pair polynomial and Eq.~\eqref{eq:axial-main} give
\begin{align}
\kappa&=2\sum_{j=1}^3\alpha_j=0,
&b_T&=0,
&b_N&=\frac13\sum_{j=1}^3\alpha_j^3=-2t^3,\nonumber\\
\mathcal P&=-\frac{t^3}{2\pi},
&&
&a_-&=\frac4\pi\sum_{j=1}^3\alpha_j^3
=-\frac{24t^3}{\pi}.
\label{eq:zero}
\end{align}
For positive $t$, the separated response is $J_{\mathrm{tot}}=2[2J(t)-J(2t)]$. The factor two counts the Weyl fermions in each axial pair. The function $C(\alpha)$ is strictly increasing for $0<\alpha<1/2$, since $C'(\alpha)=4\alpha(1-2\alpha^2)/\pi^2>0$. Also, $\sinh(2x)=2\sinh x\cosh x>2\sinh x$ for $x>0$. With $x=2t\ln2$, Eq.~\eqref{eq:J} gives the explicit ratio
\[
\frac{J(2t)}{J(t)}
=\left[\frac{C(2t)}{C(t)}\right]^2
2\cosh(2t\ln2)>2,
\qquad 0<t<\frac14.
\]
These two inequalities imply $J(2t)>2J(t)$ for $0<t<1/4$. Thus, the separated response is nonzero at exactly $\kappa=0$, without sampling any coincident insertion. Reversing all twists preserves the even data and reverses both signed odd quantities. This is a direct fixed-bulk example of the independence of gravitational anomaly and parity-odd shape response.
\\

\noindent
What do $\kappa=0$ and $a_-\ne0$ imply for probes at four distinct points? In these examples, the answer depends on whether the fermions propagate along the surface or throughout the bulk. The two free intrinsic examples of Sec.~\ref{sec:intrinsic-main} with $a_-=\pm24/\pi$ contain two-dimensional surface fermions. The metric and normal connection first change at quadratic order in the heights. A single variation on each of four disjoint patches therefore gives zero. Two variations on the same patch can insert a current, and the correlation of two such insertions carries the entire odd response.
\\

\noindent
For the four-dimensional bulk fermions in the present monodromy multiplet, moving the flux tube inserts a force already at first order. Four disjoint probes can thus sample a force correlation. The inequality above shows that its odd part survives the sum over species, alongside $a_-=-24t^3/\pi$. In both constructions, the tangent anomalies cancel among nontrivial sectors while the normal anomaly survives.

\subsubsection{Even Data Requiring Nonzero Odd Response}

\noindent
At $\kappa=0$, reversing all twists preserves both the linear constraint and the even measurements, but reverses the odd response. The even data alone therefore cannot select the sign of a nonzero response. Can they rule out $a_-=0$? Consider four independent axial Dirac pairs. Assume that at least one quartet of left twists on the open standard branch satisfies the linear constraint and reproduces the measured even coefficients. Eq.~\eqref{eq:even-data-envelope} below tests this assumption.
\\

\noindent
A zero response is possible if and only if some compatible quartet consists of two opposite pairs. In other words, up to permutation, the four twists must then be $u,-u,v,-v$ with $0\leq u,v<1/2$. Zeros and repeated magnitudes are allowed. If no such quartet reproduces the data, every compatible quartet has $a_-\ne0$.
\\

\noindent
To prove the criterion, we impose the linear and cubic cancellations simultaneously. As in Appendix~\ref{sec:matched-data-main}, write $\tau_m=\sum_{j=1}^4\alpha_j^m$ for $m=1,2,\ldots$, so $\tau_2=b-d_1/3$, $\tau_4=b-2d_1/3$ and $\tau_3=\pi a_-/4$. Because $\tau_1=0$, the polynomial with these four twists as its roots is
\begin{equation}
P_c(z)=z^4-\frac{\tau_2}{2}z^2-\frac{c}{3}z
+\frac{\tau_2^2-2\tau_4}{8},\qquad c=\tau_3 .
\label{eq:zero-kappa-quartic}
\end{equation}
Expanding the symmetric products gives the coefficients in Eq.~\eqref{eq:four-dirac-feasibility}. A defect with $a_-=0$ has $c=0$, so only even powers of $z$ survive. Every nonzero root then comes with its negative at the same multiplicity, and a zero root has even multiplicity. Conversely, two opposite pairs cancel in both odd sums. Setting $y=z^2$ gives
\[
y^2-\frac{\tau_2}{2}y+\frac{\tau_2^2-2\tau_4}{8}=0,\qquad
\left(y-\frac{\tau_2}{4}\right)^2=\frac14\left(\tau_4-\frac{\tau_2^2}4\right).
\]
Taking both signs of the square root of each solution gives the twists $\pm\sqrt{y_+},\pm\sqrt{y_-}$, where
\[
y_\pm=\frac{\tau_2}{4}
\mathbin{\pm}\frac12\sqrt{\tau_4-\frac{\tau_2^2}{4}} .
\]
The square root is real because $(\sum_{j=1}^4\alpha_j^2)^2\leq4\sum_{j=1}^4\alpha_j^4$. The two solutions have a nonnegative sum, so they are both nonnegative if and only if their product is nonnegative. Reading the product from the constant term of the quadratic, we find that both $y_\pm$ are nonnegative precisely when $2\tau_4\leq\tau_2^2$. They then also give twists inside the open branch. Indeed, for any realized $c$, $P_c(1/2)$ and $P_c(-1/2)$ are positive since all four roots are strictly between these two arguments. Their average equals $P_0(1/2)=(1/4-y_-)(1/4-y_+)>0$. Since $y_-\leq\tau_2/4<1/4$, it follows that $y_+<1/4$ as well.
\\

\noindent
Thus, for realizable even data at $\kappa=0$, the strict inequality $2\tau_4>\tau_2^2$ forces a nonzero response. At equality, $y_-=0$, so a quartet with two zero twists and the opposite pair $\pm\sqrt{y_+}$ gives $a_-=0$. For $2\tau_4\leq\tau_2^2$, the criterion guarantees that at least one compatible quartet gives zero. It does not assert that all compatible quartets do.
\\

\noindent
On a flat defect, two measurements suffice to extract $\tau_2$ and $\tau_4$. One probes entanglement across a sphere and the other measures correlations between local displacements. Let $s_{\mathrm{EE}}$ be the coefficient of $\ln(R/\epsilon)$ in the vacuum entanglement entropy of a spatial ball of radius $R$ centered on the defect, after subtracting the entropy of the same ball without the defect. Use the same static frame and ultraviolet cutoff $\epsilon$ in both terms. The cutoff is the shortest resolved length, with $\epsilon/R\to0^+$ at fixed $R>0$. For a ball centered on a two-dimensional defect in an integer number $d\geq3$ of bulk dimensions, the logarithmic coefficient is $\big[b-(d-3)d_2/(d-1)\big]/3$~\cite{Jensen:2018rxu}. At $d=4$, this gives $3s_{\mathrm{EE}}=b-d_2/3$.
\\

\noindent
On the regular Dirac branch, the displacement norm and the curvature coefficients are $C_D=4\alpha^2(1-\alpha^2)/\pi^2$ and $d_1=3\alpha^2(1-\alpha^2)=d_2$~\cite{Bianchi:2021snj}. Thus, the Cartesian displacement two-point coefficient satisfies $d_1=3\pi^2 C_D/4$ in our normalization. The same relations hold for each axial pair because its two Weyl contributions depend only on the absolute twist. Additivity gives the same identities for the four pairs. Substitution into $\tau_2=b-d_1/3$ and $\tau_4=b-2d_1/3$ yields
\[
\tau_2=3s_{\mathrm{EE}},\qquad
\tau_4=3s_{\mathrm{EE}}-\frac{\pi^2}{4}C_D .
\]
Thus, a centered-ball entropy and a displacement two-point function supply the even data for the test below.
\\

\noindent
A second way to obtain $S=\tau_2$ uses the bulk stress tensor on the planar defect. Let $B_{\mathrm{stress}}$ denote the coefficient of the parity-even bulk stress-tensor sum rule, normalized so that the centered-ball entropy coefficient is $B_{\mathrm{stress}}/3$ in these theories~\cite{Diatlyk:2026xqh}. For the regular Weyl branch, no dimension-two bulk scalar can supply an improvement contact term in this sum rule. Such a term can arise when adding an identically conserved derivative of a local operator to the stress tensor changes its correlators at coincident points. For a twist $|\alpha|<1/2$ and integer $m$, the mode of spin $\ell_m=m+1/2+\alpha$ has weight $-|\ell_m|/2$, and the sum is defined relative to the trivial defect at $\alpha=0$. To perform the subtraction, introduce a damping parameter $u>0$ to suppress large $|\ell_m|$. Positive spins have $m=k$ and negative spins have $m=-1-k$ for $k=0,1,\ldots$. The two absolute values are $k+1/2\pm\alpha$. Summing the two geometric series gives
\[
\Xi_\alpha(u)=\sum_{m\in\mathbb Z}\exp(-u|\ell_m|)
=\frac{\exp[-u(1/2+\alpha)]+\exp[-u(1/2-\alpha)]}{1-\exp(-u)}.
\]
Factoring $\exp(-u/2)$ from the numerator and denominator gives
\[
\Xi_\alpha(u)=\frac{\cosh(\alpha u)}{\sinh(u/2)},\qquad
\Xi_\alpha(u)-\Xi_0(u)=\alpha^2 u+O(u^3).
\]
To obtain the last equality, expand both numerator and denominator as $u\to0^+$,
\[
\cosh(\alpha u)-1=\alpha^2u^2/2+O(u^4),\qquad
\sinh(u/2)=u/2+O(u^3).
\]
The ratio therefore has a convergent power series at zero after extending its value by continuity. Differentiating the subtracted sum gives $B_{\mathrm{stress}}^{\mathrm{Weyl}}=\tfrac12\lim_{u\to0^+}\partial_u(\Xi_\alpha-\Xi_0)=\alpha^2/2$. An axial pair therefore contributes $\alpha^2$, and summing over the four pairs gives $B_{\mathrm{stress}}=S$. Thus, the entropy and the bulk stress measurement furnish independent determinations of the same input to the test.
\\

\noindent
When $2\tau_4\leq\tau_2^2$, the four twists $\pm\sqrt{y_+},\pm\sqrt{y_-}$ reproduce both even power sums and have a vanishing cubic sum. When $2\tau_4>\tau_2^2$, one squared twist in this construction is negative, and the quartic at $c=0$ has no realization by four real twists. Thus, for admissible four-pair data at $\kappa=0$,
\begin{equation}
a_-\ne0\ \text{for every defect with the measured data}
\quad\Longleftrightarrow\quad
2\tau_4>\tau_2^2 .
\label{eq:compulsory-odd-anomaly}
\end{equation}
Reversing all four twists preserves $b,d_1$ and $\kappa=0$ while changing the sign of $a_-$. Consequently, the strict inequality detects an odd response from parity-even data alone, with both signs realized. When equality holds, $y_-=0$ and the zero-anomaly realization includes two untwisted pairs.

\subsubsection{Range of Magnitude at Fixed Even Data}

\noindent
When the algebraic upper bound on the fourth power sum is attained, the even data also fix the magnitude of the odd anomaly. At zero mean, Eq.~\eqref{eq:quartet-inverse} reads
\[
(\alpha_1,\alpha_2,\alpha_3,\alpha_4)
=\tfrac12(u+v+w,\ u-v-w,\ -u+v-w,\ -u-v+w),
\]
since the inverse is $u=\alpha_1+\alpha_2$, $v=\alpha_1+\alpha_3$, $w=\alpha_1+\alpha_4$. Expanding the powers gives $\tau_2=u^2+v^2+w^2$, $\tau_3=3uvw$, and $\tau_4=\tau_2^2/4+u^2v^2+v^2w^2+w^2u^2$. The inequality $u^2v^2+v^2w^2+w^2u^2\leq\tau_2^2/3$ follows by adding the three nonnegative squares $(u^2-v^2)^2$, $(v^2-w^2)^2$, and $(w^2-u^2)^2$. Equality holds precisely at $u^2=v^2=w^2$. For $\tau_2>0$, the fourth standardized moment of the four twists is $(\tau_4/4)/(\tau_2/4)^2$, so the inequality recovers its sharp four-observation bound~\cite{Dalen1987}. In the present model, saturation also fixes the cubic product, giving
\begin{equation}
\tau_4\leq\frac{7}{12}\tau_2^2,\qquad
\tau_4=\frac{7}{12}\tau_2^2
\quad\Longrightarrow\quad
|a_-|=\frac{4\tau_2^{3/2}}{\pi\sqrt{3}} .
\label{eq:even-fixed-anomaly-magnitude}
\end{equation}
For example, the twists $(t,t,t,-3t)$ with $0<t<1/6$ have $\tau_2=12t^2$ and $\tau_4=84t^4$ and attain equality. At precisely these measured data, the only allowed anomaly values are $-96t^3/\pi$ and $+96t^3/\pi$, attained by this quadruple and its reflection. The allowed set here consists of two isolated values, whereas the data in Eq.~\eqref{eq:sharp-four-dirac-main} realize a continuous interval.
\\

\noindent
For $\tau_2>0$, the mean twist is zero, and the variance (the mean of the squared deviations) is $\tau_2/4$. Dividing each twist by the standard deviation $\sqrt{\tau_2/4}$ and averaging its third and fourth powers gives the standardized moments $2\tau_3/\tau_2^{3/2}$ and $4\tau_4/\tau_2^2$, respectively. The relations for unrestricted four-observation samples give the algebraic bounds on these quantities~\cite{DeBartolo2026}.
\\

\noindent
We must also respect the limit on each twist. To keep track of that restriction, we derive the bounds directly in terms of $u^2,v^2,w^2$. Write $S=\tau_2$, $E=\tau_4-S^2/4$, and $D=\sqrt{S^2-3E}$. The nonnegative numbers $u^2,v^2,w^2$ have sum $S$, pairwise product sum $E$, and product $R=(\tau_3/3)^2=(\pi a_-/12)^2$. Thus, they are the three roots of $K(z)=R$ for $K(z)=z^3-Sz^2+Ez$. The even measurements fix the entire cubic curve. Varying $|a_-|$ moves the horizontal line of height $R$ up or down.
\\

\noindent
The derivative $K^{\prime}(z)=3z^2-2Sz+E$ vanishes at the stationary points $(S-D)/3$ and $(S+D)/3$. The horizontal line of height $R$ meets the cubic at three real roots, counted with multiplicity, precisely when $R$ lies between the two stationary values. Since $K(z)<0$ for $z<0$, the additional condition $R\geq0$ makes all three roots nonnegative. At either stationary point $z_*$, we have $E=2Sz_*-3z_*^2$, so $K(z_*)=z_*^2(S-2z_*)$. For $D>0$, the second derivative $K^{\prime\prime}(z)=6z-2S$ equals $-2D$ at $(S-D)/3$ and $2D$ at $(S+D)/3$. These are the local maximum and minimum, respectively. For $D=0$, the two values coincide, and the cubic must have a triple root. Substituting the two heights and imposing the open twist branch gives the full range
\begin{equation}
\begin{aligned}
\max\!\left\{0,\frac{(S+D)^2(S-2D)}{27}\right\}
&\leq \left(\frac{\pi a_-}{12}\right)^2
\leq \frac{(S-D)^2(S+2D)}{27},\\
|a_-|&<\frac{24}{\pi}P_0(1/2),
\end{aligned}
\label{eq:complete-zero-kappa-range}
\end{equation}
where $P_0$ is the quartic in Eq.~\eqref{eq:zero-kappa-quartic} at $c=0$. To check the strict bound, note that $S<1$ for all admissible measurements. If two real twists were at least $1/2$, their squared sum would be at least $1/2$, and the other two, whose sum is at most $-1$, would contribute at least another $1/2$. The same argument excludes two twists at or below $-1/2$. Thus, once the twists are real, $P_c(1/2)>0$ and $P_c(-1/2)>0$ are necessary and sufficient to place all four in the open branch. Using $P_c(\pm1/2)=P_0(1/2)\mp c/6$ and $c=\pi a_-/4$ gives the second line.
\\

\noindent
Conversely, every magnitude satisfying Eq.~\eqref{eq:complete-zero-kappa-range} is attained. To construct the corresponding twists, take square roots of the three nonnegative roots of $K(z)=R$ and substitute them for $u,v,w$ in the zero-sum quadruple above. Their signs realize both choices of $a_-$ whenever $R>0$. For admissible data, the lower bound is always attained. At the same time, an upper endpoint set by the strict inequality can only be approached. In particular, when $2\tau_4>\tau_2^2$, the first line gives the finite minimum magnitude forced by the measured even data.

\subsubsection{Domain of Even Measurements}
\label{app:domain-of-even-measurements}

\noindent
Before applying the test in Sec.~\ref{sec:body-nonzero-odd-response-at-zero-gravitational-anomaly}, we must check whether any quartet on the open branch reproduces the two even measurements. Set $x=|u|$, $y=|v|$, $z=|w|$ and permute them so that $x\geq y\geq z$. The four twists and their negatives contain all eight sign choices in $(\pm u\pm v\pm w)/2$. Thus, the largest absolute twist is $(x+y+z)/2$, and the open branch is exactly $x+y+z<1$. At fixed $S=x^2+y^2+z^2$, the smallest fourth power sum is $S^2/4$, attained at $(\sqrt S,0,0)$. Let $T_{\max}(S)$ denote the supremum of $\tau_4$, and set $h=(1-S)/2$ and $\rho=\sqrt{(3S-1)/2}$, with $\rho$ used only for $S\geq1/3$. The full domain is $0\leq S<1$, with upper envelope
\begin{equation}
T_{\max}(S)=\frac{S^2}{4}+
\begin{cases}
S^2/3, & 0\leq S<1/3,\\[2pt]
h^2-2(1+\rho)^2(1-2\rho)/27,
& 1/3\leq S<1/2,\\[2pt]
h^2,   & 1/2\leq S<1 .
\end{cases}
\label{eq:even-data-envelope}
\end{equation}
Every $\tau_4$ between $S^2/4$ and $T_{\max}(S)$ occurs, with the upper endpoint included precisely for $S<1/3$. In particular, $S=0$ allows only the untwisted defect.
\\

\noindent
For the upper envelope in Eq.~\eqref{eq:even-data-envelope}, let $p_1=x^2$, $p_2=y^2$ and $p_3=z^2$ with $p_1\geq p_2\geq p_3\geq0$. Moving the three numbers $p_j$, $j=1,2,3$, along a straight line toward their common mean $S/3$ reduces $\sum_{j=1}^3p_j^2$ until they are equal. Indeed, this sum is $S^2/3+\sum_{j=1}^3(p_j-S/3)^2$, and each deviation shrinks by the same factor. Thus, a maximizer of $E$ with $x+y+z<1$ must have all three $p_j$ equal. This is possible precisely for $S<1/3$ on the open branch, since three equal coordinates have $x+y+z=3\sqrt{S/3}=\sqrt{3S}$. At equality, $E=(S^2-x^4-y^4-z^4)/2=S^2/3$, and the largest absolute twist is $\sqrt{3S}/2$.
\\

\noindent
For $S\geq1/3$, the maximum on the closed branch therefore occurs at $x+y+z=1$. On this face, $xy+yz+zx=h$, so $E=h^2-2xyz$. The minimizing triple for $xyz$ has $x=y=(1+\rho)/3$ for $1/3\leq S<1/2$, while $z=0$ is possible for $1/2\leq S<1$.
\\

\noindent
On the boundary $x+y+z=1$, a zero coordinate requires $x+y=1$ and $S=x^2+y^2\geq1/2$. For every $1/2\leq S<1$, the pair $x,y=(1\pm\sqrt{2S-1})/2$ realizes this choice. For $1/3<S<1/2$, the coordinates are positive and the gradients of their sum and squared sum are independent. This constrained set is closed and bounded, so a product minimum exists. At an extremum, every first-order variation preserving both constraints leaves the product stationary. Equivalently, the gradient of $xyz$ is a linear combination of the gradients of the two constraints. The coefficients of this combination are the Lagrange multipliers. In components, this gives $yz=\lambda+2\mu x$, $zx=\lambda+2\mu y$ and $xy=\lambda+2\mu z$ for real $\lambda,\mu$. Subtraction yields $(x-y)(z+2\mu)=0$ and its two cyclic permutations, so at least two coordinates coincide.
\\

\noindent
If the two equal coordinates have value $r$, the third must be $1-2r$. The condition $2r^2+(1-2r)^2=S$ gives $6r^2-4r+1-S=0$. Hence, $r=(1\pm\rho)/3$, and the third is $(1\mp2\rho)/3$. The product for the repeated larger coordinate is smaller by $4\rho^3/27$ than the other product. At $S=1/3$, the boundary consists solely of $x=y=z=1/3$, which gives the same limiting expression.
\\

\noindent
Finally, a continuous path at fixed $S$ connects any maximizer on the closed branch to the minimum. Transfer squared length from the smaller coordinates $p_2,p_3$ into $p_1$, one at a time. For $j=2,3$, a transfer $\delta>0$ from $p_j$ to $p_1\geq p_j>0$ strictly lowers $\sqrt{p_1+\delta}+\sqrt{p_j-\delta}$ for $0<\delta\leq p_j$, as follows by differentiation in the interior and continuity at the endpoint. Thus, the path enters the open branch immediately and reaches $(\sqrt S,0,0)$ in $(x,y,z)$. At the same time, $p_1^2+p_j^2$ increases by $2\delta(p_1-p_j)+2\delta^2>0$. Thus, $\tau_4=S^2/4+(S^2-\sum_{i=1}^3 p_i^2)/2$ decreases continuously and attains each intervening value. In the middle branch of Eq.~\eqref{eq:even-data-envelope}, evaluating $\tau_4-S^2/2$ at $x=y$ gives $z^2(4x^2-z^2)/4>0$. Above that branch, the supremum of the same difference is $(1-2S)/4\leq0$.
\\

\noindent
Fig.~\ref{fig:even-domain} plots $Q=4\tau_4/S^2$ for $0<S<1$. To draw the upper boundary, divide Eq.~\eqref{eq:even-data-envelope} by $S^2/4$ and write $Q_{\rm sup}=4T_{\max}(S)/S^2$. Substituting $S=(1+2\rho^2)/3$ in the middle interval gives its height relative to the horizontal threshold,
\[
Q_{\rm sup}-2=
\begin{cases}
1/3, &0<S<1/3,\\[2pt]
(1-2\rho)^2(1+4\rho)/(27S^2), &1/3\leq S<1/2,\\[2pt]
(1-2S)/S^2, &1/2\leq S<1 .
\end{cases}
\]
Thus, the hatched region has positive height precisely for $0<S<1/2$. Its upper edge is attained only for $S<1/3$, where $x=y=z$ gives $Q=7/3$. The point $(S,Q)=(1/2,2)$ requires a twist of magnitude $1/2$ and is excluded.
\\

\noindent
The gray region admits a realization with two opposite twist pairs. Setting $c=0$ in Eq.~\eqref{eq:zero-kappa-quartic} gives their squared magnitudes $y_\pm=S(1\pm\sqrt{Q-1})/4$. The four twists are then $\sqrt{y_+},-\sqrt{y_+},\sqrt{y_-},-\sqrt{y_-}$. On the lower line $Q=1$, both pairs have magnitude $\sqrt S/2$ for every $0<S<1$. On the line $Q=2$, two twists vanish, and the others have magnitude $\sqrt{S/2}$, so this line is attained precisely for $0<S<1/2$. For $1/2\leq S<1$, imposing $y_+<1/4$ gives $Q<1+[(1-S)/S]^2$. Equality traces the descending dashed boundary.

\subsubsection{Threshold in Terms of Entropy and Displacement}

\noindent
We can now apply both tests directly to measurements. First, measure the centered-ball entropy coefficient $s_{\mathrm{EE}}$ and the Cartesian displacement two-point coefficient $C_D$. They give $S=3s_{\mathrm{EE}}$ and $\tau_4=S-\pi^2 C_D/4$. At fixed $S$, Eq.~\eqref{eq:even-data-envelope} first requires $4[S-T_{\max}(S)]\leq\pi^2 C_D\leq4S-S^2$, with the first inequality strict for $S\geq1/3$. For measurements in this range, the quantity that controls whether zero is allowed in Eq.~\eqref{eq:compulsory-odd-anomaly} is
\[
2\tau_4-S^2=2S-S^2-\frac{\pi^2}{2}C_D
=\frac12\big[6s_{\mathrm{EE}}(2-3s_{\mathrm{EE}})-\pi^2 C_D\big].
\]
Its positivity excludes a vanishing odd response. Explicitly,
\begin{equation}
a_-\ne0\ \text{for every compatible defect}
\quad\Longleftrightarrow\quad
\pi^2 C_D<6s_{\mathrm{EE}}(2-3s_{\mathrm{EE}}).
\label{eq:observable-odd-threshold}
\end{equation}
Such measurements occur only for $0<s_{\mathrm{EE}}<1/6$. When the two sides of the inequality are equal, the same measured data admit a defect with $a_-=0$. In terms of the bulk stress observable, the same criterion reads $\pi^2 C_D<2B_{\mathrm{stress}}(2-B_{\mathrm{stress}})$.
\\

\noindent
The distance from this threshold also fixes the smallest compatible magnitude of the odd response. In the following minimization, we vary over all four real twists in $(-1/2,1/2)$ with sum zero and the given two even measurements. At fixed $0<S<1/2$, let $\delta=6s_{\mathrm{EE}}(2-3s_{\mathrm{EE}})-\pi^2C_D=4\tau_4-2S^2$ and take admissible data with $\delta>0$. At the lower endpoint of Eq.~\eqref{eq:complete-zero-kappa-range}, the cubic $K(z)-R$ has a repeated root at $(S+D)/3$. Thus, one attaining choice has $u=v=r\geq0$ and $w=2t\geq0$, giving the four twists $(r+t,-r+t,-t,-t)$ up to permutation. Their power sums give $S=2r^2+4t^2$, $\delta=8t^2(S-6t^2)$, and $\tau_3=6r^2t$. Explicitly, $\tau_4=2r^4+12r^2t^2+4t^4$, so $4\tau_4-2S^2=16t^2(r^2-t^2)$. Eliminating $r^2$ leaves $48t^4-8St^2+\delta=0$. The third squared coordinate $4t^2$ is at most the repeated root $r^2$, which selects the smaller solution for $t^2$. Consequently,
\begin{equation}
\begin{aligned}
t^2&=\frac{\delta}{4(S+\sqrt{S^2-3\delta})},\qquad
\min|a_-|=\frac{12}{\pi}(S-4t^2)t,\\
\min|a_-|&=\frac{3}{\pi}\sqrt{2S\delta}\,
\big[1+O(\delta/S^2)\big],
\qquad \delta/S^2\to0^+ .
\end{aligned}
\label{eq:odd-threshold-onset}
\end{equation}
For the smaller root, rationalizing $(S-\sqrt{S^2-3\delta})/12$ gives the first expression in Eq.~\eqref{eq:odd-threshold-onset}. In particular, $t^2=\delta/(8S)+O(\delta^2/S^3)$. At the threshold, the two equal twists vanish, and the other two are opposite. Along the minimizing family, varying $t$ first changes the cubic sum linearly and the even excess $\delta$ quadratically. This gives the square-root onset in Eq.~\eqref{eq:odd-threshold-onset}.
\\

\noindent
As an example with distinct nonzero endpoints, the twists $(5,-3,-1,-1)/12$ give $S=1/4$ and $\tau_4=59/1728$. Substitution gives $E=1/54$ and $D=1/12$. For each $j=1,\ldots,4$, the other three twists sum to $-\alpha_j$, so their squared sum is at least $\alpha_j^2/3$. Thus, every realization has $|\alpha_j|\leq\sqrt{3S}/2=\sqrt{3}/4<1/2$, and the branch does not restrict the interval. The choices $36(u^2,v^2,w^2)=(1,4,4)$ and $(2,2,5)$ attain its lower and upper endpoints, respectively. Including both signs, the even data give exactly
\[
\frac{2}{9\pi}\leq |a_-|\leq\frac{\sqrt{5}}{9\pi}.
\]
The even data exclude a neighborhood of zero while allowing both signs.

\subsubsection{Determining Magnitude from Three Even Measurements}

\noindent
At $\kappa=0$, the quartic in Eq.~\eqref{eq:zero-kappa-quartic} converts the sixth power sum measured by Eq.~\eqref{eq:four-pair-even-contact} into the square of the cubic sum. Multiplying $P_{\tau_3}(\alpha_j)=0$ by $\alpha_j^2$ and summing over $j=1,\dots,4$ gives
\[
0=\tau_6-\frac{\tau_2\tau_4}{2}-\frac{\tau_3^2}{3}
+\frac{(\tau_2^2-2\tau_4)\tau_2}{8}.
\]
Solving for the sixth power sum yields $\tau_6=3\tau_2\tau_4/4-\tau_2^3/8+\tau_3^2/3$. Substitution into Eq.~\eqref{eq:four-pair-even-contact} and use of $a_-=4\tau_3/\pi$ yield
\begin{equation}
a_-^2+3N_{\rm tot}
=\frac{48}{\pi^2}\left(2\tau_2-\tau_4
-\frac34\tau_2\tau_4+\frac18\tau_2^3\right).
\label{eq:four-pair-magnitude-contact}
\end{equation}
This fixes $|a_-|$ for every realized zero-sum quartet on the regular branch, including untwisted pairs by continuity. Moreover, $P_{-c}(z)=P_c(-z)$ by Eq.~\eqref{eq:zero-kappa-quartic}. The two choices of sign for $c$ therefore give precisely the same twists with all signs reversed. This is the only ambiguity in the unordered twists left by the three even measurements.
\\

\noindent
For the interval above, $\tau_2=1/4$ and $\tau_4=59/1728$ give $\pi^2(a_-^2+3N_{\rm tot})=12757/576$. Substituting its lower and upper magnitudes, $2/(9\pi)$ and $\sqrt{5}/(9\pi)$, gives $\pi^2 N_{\rm tot}=114557/15552$ and $114493/15552$, respectively. The contact norms therefore differ by $1/(243\pi^2)$ at precisely the same $b$ and $d_1$. At either measured norm, the opposite signs of $a_-$ correspond to the two reflected root multisets.

\subsection{Recovery of Net Signed Twist Spectrum}
\label{sec:spectrum-main}

\noindent
So far, we have asked which twists are compatible with a few measured coefficients. We now keep the four displacement operators at distinct points and vary their relative positions. Each absolute twist contributes a characteristic dependence on separation. Two species with the same absolute twist can, however, cancel exactly. We can recover only the net contribution at each absolute twist. With exact data and a known upper bound on the number of species, finitely many configurations suffice. Without such a bound, the even two-point norm still controls the error in estimating the cubic anomaly.
\\

\noindent
Consider $N\geq1$ independent Weyl species with twists $\alpha_j\in(-1/2,1/2)$ and chiralities $\chi_j\in\{+1,-1\}$, for $j=1,\ldots,N$. For $\chi_j=+1$, the propagators in Eq.~\eqref{eq:propagators-main} give the sign convention in Eq.~\eqref{eq:G-real-imag-main}. The connected correlators add to $G_{\mathrm{tot}}$. For every real $y$, the cross ratio $z=\ii\exp(y)$ describes four distinct insertions. Define
\begin{equation}
Y(y)=-\frac12\exp(3y)\operatorname{Im}
G_{\mathrm{tot}}(\ii\exp y).
\label{eq:Y-main}
\end{equation}
Group the species by their distinct nonzero absolute twists $\beta\in(0,1/2)$. In Eq.~\eqref{eq:G-real-imag-main}, reversing either chirality or twist reverses the imaginary part. Reversing both leaves it unchanged. At each $\beta$, count the species for which chirality and twist have the same sign and subtract those for which the signs differ. This difference is the signed multiplicity
\begin{equation}
\nu_\beta=\sum_{\substack{1\leq j\leq N\\|\alpha_j|=\beta}}
\chi_j\,\operatorname{sgn}(\alpha_j).
\end{equation}
Let $\mathcal S$ be the finite set of these distinct values for which $\nu_\beta\ne0$. All signed moments below are sums over $\mathcal S$. Substituting $r=\exp(y)$ and $\theta=\pi/2$ in Eq.~\eqref{eq:G-real-imag-main} cancels its factor $\exp(-3y)$ against the definition of $Y$, giving
\begin{equation}
Y(y)=\sum_{\beta\in\mathcal S} \nu_\beta C(\beta)^2\sinh(2\beta y).
\label{eq:finite-sinh-main}
\end{equation}
For instance, two species of the same chirality and opposite twists cancel in $Y$. At the same time, an axial pair contributes twice the signal of its left member. Likewise, two positive contributions and one negative contribution at the same $\beta$ are indistinguishable from one positive contribution. A species at zero twist contributes nothing. Thus, $Y$ can determine the products $\chi_j\operatorname{sgn}(\alpha_j)$ only through their sums at each $\beta$. Flavor labels and the individual assignments of chirality and twist orientation are lost.

\subsubsection{Recovery from Odd Derivatives}
\label{sec:odd-derivatives}

\noindent
In this reconstruction, $K=|\mathcal S|$ denotes the number of distinct absolute twists that survive the signed sum, so $0\leq K\leq N$. If $K=0$, then $Y$ vanishes identically. Suppose first that $K>0$ is known. Associate to each surviving twist a number $x_\beta=(2\beta)^2\in(0,1)$, called a node, and a signed weight $w_\beta=2\beta C(\beta)^2\nu_\beta\ne0$. The first derivative of $\sinh(2\beta y)$ at $y=0$ gives $2\beta$. Each additional pair of derivatives multiplies this by the same factor $x_\beta$. Thus, the successive odd derivatives of $Y$ at $y=0$, corresponding to $z=\ii$, give the sums of weighted powers called moments
\begin{equation}
m_k=Y^{(2k+1)}(0)=\sum_{\beta\in\mathcal S} w_\beta x_\beta^k,
\qquad k=0,1,2,\ldots .
\label{eq:twist-derivative-moments}
\end{equation}
For a single surviving twist, the first two moments are $m_0=w_\beta$ and $m_1=w_\beta x_\beta$. Their ratio gives $x_\beta=m_1/m_0$ because $w_\beta\ne0$. For several twists, the same ratio mixes different values of $x_\beta$. It can even have a zero denominator because the weights have signs. The first $2K$ moments, through derivative order $4K-1$, suffice to recover all nodes and weights. To see why, suppose we knew a polynomial vanishing at every node. Multiplying each term of the moment sum by this polynomial evaluated at its node would give zero. Expanding the polynomial would express this zero as a linear combination of consecutive moments. This relation is called a linear recurrence. The polynomial method for exponential sums~\cite{PottsTasche2010} finds the recurrence directly from the data.
\\

\noindent
Order the twists as $\beta_1<\cdots<\beta_K$ and write $x_a=x_{\beta_a}$, $w_a=w_{\beta_a}$. Form the $K\times K$ matrix $H_{ij}=m_{i+j}$ for $0\leq i,j<K$. Such a matrix is called a Hankel matrix because its entries are constant along each antidiagonal. The Vandermonde matrix $V_{ia}=x_a^i$, with $0\leq i<K$ and $1\leq a\leq K$, has one column of powers for each node. Substitution in Eq.~\eqref{eq:twist-derivative-moments} gives
\begin{equation}
H=V\operatorname{diag}(w_a)V^{\mathsf T},\qquad
\det H=\left(\prod_{a=1}^K w_a\right)
\prod_{1\leq a<b\leq K}(x_b-x_a)^2\ne0 .
\end{equation}
Here, $\mathsf T$ denotes transpose and $\operatorname{diag}(w_a)$ has entries $w_1,\ldots,w_K$ on its diagonal and zeros elsewhere. To compute $\det V$, view it as a polynomial in $x_K$ of degree at most $K-1$. For $K>1$, it vanishes at $x_K=x_a$ for each $a=1,\ldots,K-1$, since two columns then agree. The coefficient of $x_K^{K-1}$ is the determinant for the first $K-1$ nodes. Iterating, starting with determinant one for $K=1$, gives $\det V=\prod_{1\leq a<b\leq K}(x_b-x_a)$, with the empty product equal to one. Every weight and every node difference is nonzero. This establishes invertibility even when $H$ has both positive and negative eigenvalues.
\\

\noindent
Our goal is to find a polynomial that vanishes at every unknown node using only measured moments. Multiplying each term in a moment by such a polynomial would give zero. Each power of the node shifts the moment index, so this condition becomes a linear equation in the polynomial coefficients. Set $P(X)=X^K+\sum_{j=0}^{K-1}p_jX^j$ and determine the coefficients of this monic polynomial by solving
\begin{equation}
\sum_{j=0}^{K-1}H_{ij}p_j=-m_{i+K},\qquad i=0,\ldots,K-1.
\end{equation}
In terms of the unknown nodes, the same equations read
\begin{equation}
0=m_{i+K}+\sum_{j=0}^{K-1}p_jm_{i+j}
=\sum_{a=1}^K w_ax_a^iP(x_a),\qquad i=0,\ldots,K-1.
\end{equation}
Invertibility of $V$ implies $w_aP(x_a)=0$ at every node. Thus, the $K$ roots of $P$ are precisely $x_1,\ldots,x_K$, and the recurrence then holds for every $i\geq0$. The first $K$ moments give the remaining unknowns through
\begin{equation}
\sum_{a=1}^K V_{ia} w_a=m_i,\qquad
\beta_a=\frac{\sqrt{x_a}}{2},\qquad
\nu_{\beta_a}=\frac{w_a}{2\beta_a C(\beta_a)^2}.
\end{equation}
The first equation has row indices $0\leq i<K$, and the other two apply for $a=1,\ldots,K$. The roots give the absolute twists, and the weights give the net signed multiplicities.
\\

\noindent
If we know only an upper bound $N$ on the number of Weyl species, we first have to count the surviving twists. We do this by counting the independent columns of a larger matrix, a number called its rank. Form $H^{(N)}_{ij}=m_{i+j}$ for integers $0\leq i,j<N$ using the moments up to $m_{2N-2}$. Its factorization uses an $N\times K$ Vandermonde matrix with full column rank, since its first $K$ rows already distinguish the nodes. Its transpose maps onto the $K$-dimensional weight space, the diagonal weights are invertible there, and the Vandermonde matrix maps this space injectively into $\mathbb R^N$. Thus, $K=\operatorname{rank} H^{(N)}$, including rank zero for a completely canceled spectrum. If $K=N$, one also needs $m_{2N-1}$ for the right-hand side of the recurrence equations. A smaller leading minor alone can vanish through cancellations between signed weights.
\\

\noindent
If no upper bound is known, we can still establish uniqueness given exact values throughout an open interval. Indeed, subtract two candidate sums and group equal exponential rates to obtain $\sum_{j=1}^L c_j e^{\lambda_j y}=0$ on that interval for some finite number $L$ of distinct rates. If $L>0$, take derivatives of orders $k=0,\ldots,L-1$ at an interior point $y_0$. Then, $\sum_{j=1}^L\lambda_j^k c_j e^{\lambda_j y_0}=0$ for all these orders. The Vandermonde determinant is nonzero for distinct rates, so every $c_j$ vanishes.
\\

\noindent
Uniqueness with exact data does not guarantee accuracy with noisy data. Nearly equal twists generate poorly conditioned Vandermonde matrices. Their columns are almost equal, so a small error in a moment can cause a large change in the inferred weights.

\subsubsection{Explicit Inversion with Two Distinct Twists}
\label{sec:spectrum-two-nodes}

\noindent
The case $K=2$ makes the role of signed weights explicit. Let the two nodes be $0<x_1<x_2<1$, and let their nonzero weights be $w_1,w_2$. The four measured odd derivatives are $m_0=Y'(0)$, $m_1=Y^{(3)}(0)$, $m_2=Y^{(5)}(0)$, and $m_3=Y^{(7)}(0)$, with
\begin{equation}
m_k=w_1x_1^k+w_2x_2^k,\qquad k=0,1,2,3.
\end{equation}
The determinant of the two-dimensional Hankel matrix is
\begin{equation}
\mathcal D=m_0m_2-m_1^2=w_1w_2(x_2-x_1)^2\ne0.
\end{equation}
Here, $\mathcal D$ denotes a scalar determinant and is unrelated to the displacement operator $D_i$. In particular, the two-by-two matrix stays invertible even when the zeroth moment $m_0$ vanishes by cancellation. Solving its two linear equations gives
\begin{equation}
p_0=\frac{m_1m_3-m_2^2}{\mathcal D},\qquad
p_1=\frac{m_1m_2-m_0m_3}{\mathcal D},\qquad
P(X)=X^2+p_1X+p_0.
\end{equation}
The recovered roots and weights are
\begin{align}
x_{1,2}&=\frac{-p_1\mp\sqrt{p_1^2-4p_0}}{2},\nonumber\\
w_1&=\frac{x_2m_0-m_1}{x_2-x_1},\qquad
w_2=\frac{m_1-x_1m_0}{x_2-x_1}.
\end{align}
Exact data from the two-twist model give a positive discriminant and roots in $(0,1)$. The recovered twists are $\beta_a=\sqrt{x_a}/2$ and the multiplicities are $\nu_{\beta_a}=w_a/[2\beta_a C(\beta_a)^2]$ for $a=1,2$. The denominator $x_2-x_1$ in both weights illustrates why small errors matter when the twists nearly coincide.
\\

\noindent
For an example with contributions of both signs, take the three axial pairs $(t,t,-2t)$ at $t=1/6$. The positive absolute twists are $1/6$ and $1/3$, with multiplicities $4$ and $-2$ after counting both Weyl fields in each pair. Eq.~\eqref{eq:C} gives $C(1/6)=35/(648\pi^2)$ and $C(1/3)=128/(648\pi^2)$. For the common scale $A=4/(3\cdot648^2\pi^4)$, the measured moments are
\[
\frac{m_k}{A}=1225\left(\frac19\right)^k
-16384\left(\frac49\right)^k.
\]
To run the inversion from the data, the first four values can be recorded as
\[
\frac{1}{A}(m_0,9m_1,81m_2,729m_3)
=(-15159,-64311,-260919,-1047351).
\]
Substitution into the determinant formulas yields $p_0=4/81$ and $p_1=-5/9$. Thus, $P(X)=(X-1/9)(X-4/9)$ and the weights are $1225A$ and $-16384A$. Dividing by $2\beta C(\beta)^2$ recovers the two signed multiplicities. Their linear contributions $4/6$ and $-2/3$ cancel, whereas the odd anomaly is $(2/\pi)[4/6^3-2/3^3]=-1/(9\pi)$.

\subsubsection{Recovery from Finite Samples}
\label{app:recovery-from-finite-samples}

\noindent
In practice, it is easier to compare the correlator across several configurations, as in Sec.~\ref{sec:body-signed-twists-from-separated-measurements}, than to measure the high derivatives in Eq.~\eqref{eq:twist-derivative-moments}. We can obtain a new sequence of moments directly from equally spaced samples in $y$. Fix a spacing $h>0$ and put $s_n=Y(nh)$ for integer $n$. The data at positive indices correspond to $z=\ii\exp(nh)$. Eq.~\eqref{eq:finite-sinh-main} gives $s_0=0$ and $s_{-n}=-s_n$. For a single twist, set $u=2\beta h$. For each integer $k\geq0$, expand $\exp(u)\cosh^k u$ by the binomial theorem and take half the difference of its values at $u$ and $-u$. This gives
\[
\sinh u\,\cosh^k u
=2^{-k}\sum_{j=0}^k \binom{k}{j}\sinh[(k+1-2j)u].
\]
Here, $\binom{k}{j}=k!/[j!(k-j)!]$ counts the ways to choose $j$ factors of $e^{-u}$ among the $k$ factors of $2\cosh u=e^u+e^{-u}$. Multiplying by $\nu_\beta C(\beta)^2$ and summing over $\mathcal S$ gives another system of moments for $k\geq0$,
\begin{equation}
\begin{aligned}
\widetilde m_k
&=2^{-k}\sum_{j=0}^k \binom{k}{j}s_{k+1-2j}
=\sum_{\beta\in\mathcal S}\widetilde w_\beta\widetilde x_\beta^k,\\
\widetilde x_\beta&=\cosh(2\beta h),\qquad
\widetilde w_\beta=\nu_\beta C(\beta)^2\sinh(2\beta h).
\end{aligned}
\label{eq:finite-sample-twist-moments}
\end{equation}
The nodes are distinct in $(1,\cosh h)$ because $\cosh$ increases on the positive axis. For each moment, the largest sample index in absolute value is $k+1$. The zero sample vanishes, and the samples at negative indices follow by changing the sign. For known $K>0$, $s_1,\ldots,s_{2K}$ give $\widetilde m_0,\ldots,\widetilde m_{2K-1}$, so the same Hankel and Vandermonde systems recover all nodes and weights.
\\

\noindent
To invert $\widetilde x_\beta=\cosh u$, solve $r^2-2\widetilde x_\beta r+1=0$ for $r=e^u$. Only the larger root has $r>1$. Thus, the physical twist follows from $2\beta h=\ln(\widetilde x_\beta+\sqrt{\widetilde x_\beta^2-1})$, and division by $C(\beta)^2\sinh(2\beta h)$ gives $\nu_\beta$. If we know only that $K\leq N$, at most $2N$ samples with indices $n=1,\ldots,2N$ suffice, since the rank test also applies to $\widetilde m_k$.
\\

\noindent
For two twists, oddness of $Y$ reduces the first four combinations to
\[
(\widetilde m_0,\widetilde m_1,\widetilde m_2,\widetilde m_3)
=\left(s_1,\ \frac{s_2}{2},\ \frac{s_3+s_1}{4},\
\frac{s_4+2s_2}{8}\right).
\]
The inversion in Appendix~\ref{sec:spectrum-two-nodes} applies to these moments with the nodes $\widetilde x_1,\widetilde x_2$. The determinant $\widetilde w_1\widetilde w_2(\widetilde x_2-\widetilde x_1)^2$ stays nonzero even if $s_1=0$. The inverse hyperbolic cosine used here is $\operatorname{arcosh}(x)=\ln(x+\sqrt{x^2-1})$ for $x\geq1$, with values in $[0,\infty)$.
\\

\noindent
For an example using only separated values, take $K=2$ and $h=3\ln 2$, so the four measurements use $z=\ii\,8^n$ for $n=1,2,3,4$. In units of $B_0=15/(648^2\pi^4)$, suppose the data and the corresponding moments are
\[
\begin{aligned}
(s_1,2s_2,4s_3,8s_4)/B_0
&=(-3851,-33591,-274407,-2216103),\\
(\widetilde m_0,4\widetilde m_1,16\widetilde m_2,64\widetilde m_3)/B_0
&=(-3851,-33591,-289811,-2484831).
\end{aligned}
\]
For instance, $16\widetilde m_2=4s_3+4s_1$. The $2\times2$ determinant is $\widetilde m_0\widetilde m_2-\widetilde m_1^2=-768320B_0^2$. Solving for the polynomial that generates the moment recurrence gives
\[
X^2-\frac{27}{8}X+\frac{85}{32}
=\left(X-\frac54\right)\left(X-\frac{17}{8}\right).
\]
For these two nodes, the larger solutions for $e^{2\beta h}$ are $2$ and $4$. Their logarithms divided by $2h$ give $\beta=1/6$ and $1/3$. The weight equations become
\[
\widetilde w_1+\widetilde w_2=-3851B_0,\qquad
\tfrac54\widetilde w_1+\tfrac{17}{8}\widetilde w_2
=-\tfrac{33591}{4}B_0.
\]
Subtracting $5/4$ times the first equation from the second gives $\widetilde w_2=-4096B_0$, hence $\widetilde w_1=245B_0$. At the two twists, $\sinh(2\beta h)$ equals $3/4$ and $15/8$, respectively. Using $C(1/6)=35/(648\pi^2)$ and $C(1/3)=128/(648\pi^2)$, we obtain
\[
\nu_{1/6}=\frac{245\cdot15}{35^2(3/4)}=4,\qquad
\nu_{1/3}=\frac{-4096\cdot15}{128^2(15/8)}=-2 .
\]
These are the signed multiplicities of the preceding derivative example. The change of measurement replaces the nodes and weights, while preserving the twists and their signed counts.
\\

\noindent
These steps also test whether exact samples can come from at most $N$ regular free Weyl species. For positive inferred rank $K$, the leading $K\times K$ sampled moment matrix must be invertible. The candidate sampled nodes must be distinct and lie in $(1,\cosh h)$. Every recovered $\nu_\beta$ must be a nonzero integer with $\sum_{\beta\in\mathcal S}|\nu_\beta|\leq N$. Substitute those integers and twists into Eq.~\eqref{eq:finite-sinh-main} at all $2N$ sample positions, including any positions unused when $K<N$. At rank zero, all $2N$ samples must vanish. These conditions are also sufficient. For each node, one can take $|\nu_\beta|$ species of positive chirality with twist $\operatorname{sgn}(\nu_\beta)\beta$. Species with zero twist can supply any unused slots.
\\

\noindent
Even when we do not know how many species are present, a few samples can reveal that some absolute twists contribute with a positive sign and others with a negative sign. For an integer $d\geq1$, form the real symmetric $d\times d$ matrix $H_{\rm samp}$ with entries $\widetilde m_{i+j}$, $0\leq i,j<d$, from the first $2d-1$ samples. Its positive and negative eigenvalue counts separately lower-bound the numbers of distinct absolute twists with $\nu_\beta>0$ and $\nu_\beta<0$, respectively. The Vandermonde factorization gives equality in both counts once $d\geq K$. In particular, three exact samples suffice to certify both signs whenever $4\det H_{\rm samp}=s_1(s_3+s_1)-s_2^2<0$ for $d=2$. The three axial pairs with twists $(t,t,-2t)$ at $0<t<1/4$ have $\nu_t=4$ and $\nu_{2t}=-2$, so this determinant is negative at every $h>0$.
\\

\noindent
To prove the bounds on the two counts, take a real vector $v=(v_0,\ldots,v_{d-1})$ and form the polynomial $P_v(X)=\sum_{i=0}^{d-1}v_i X^i$. The quadratic form is
\[
v^{\mathsf T}H_{\rm samp}v=
\sum_{\beta\in\mathcal S}\widetilde w_\beta P_v(\widetilde x_\beta)^2.
\]
A subspace of dimension greater than the number of positive weights contains a nonzero vector whose polynomial vanishes at every node with positive weight. The form on that vector is nonpositive, which bounds the dimension of the span of all eigenvectors with positive eigenvalues. Reversing the weights proves the negative count. For $d\geq K>0$, polynomials of degree at most $K-1$ can interpolate arbitrary values at all $K$ nodes. Taking the values to vanish on the nodes of one sign gives the full count for the other.
\\

\noindent
For samples of finite precision, let $\epsilon\geq0$ bound the absolute error of each rescaled value $s_n=Y(nh)$ used to construct the matrix. The binomial coefficients in Eq.~\eqref{eq:finite-sample-twist-moments}, including the factor $2^{-k}$, sum to 1, so each sampled moment has an absolute error of at most $\epsilon$. If $E$ is the symmetric error matrix, every real unit vector $v$ satisfies
\[
|v^{\mathsf T}Ev|\leq\epsilon\left(\sum_{i=0}^{d-1}|v_i|\right)^2\leq d\epsilon .
\]
The first bound uses $|E_{ij}|\leq\epsilon$ for $0\leq i,j<d$, and the second is the Cauchy--Schwarz inequality with $\sum_{i=0}^{d-1}v_i^2=1$. For a symmetric $d\times d$ matrix $A$, order its eigenvalues from largest to smallest. The minimum--maximum characterization states that
\[
\lambda_k(A)=
\max_{\substack{L\subseteq\mathbb R^d\ \mathrm{linear}\\\dim L=k}}
\ \min_{\substack{v\in L\\ v^{\mathsf T}v=1}}v^{\mathsf T}Av,
\qquad k=1,\ldots,d .
\]
Indeed, the first $k$ orthonormal eigenvectors span a subspace attaining $\lambda_k$, and any $k$-dimensional subspace contains a unit vector orthogonal to the first $k-1$ eigenvectors. Since the bound on $v^{\mathsf T}Ev$ holds before each optimization, every eigenvalue shifts by at most $d\epsilon$. Counting measured eigenvalues above $d\epsilon$ and below $-d\epsilon$ separately gives certified lower bounds on the two counts. A bound on the error of the correlator must first be multiplied by $\exp(3nh)/2$ as in Eq.~\eqref{eq:Y-main}.
\\

\noindent
For a numerical illustration, suppose that the first three measured samples have the central values of the example with $h=3\ln2$. Here, $d=2$ and the matrix built from these measurements is
\[
\frac{\widehat H_{\rm samp}}{B_0}
=\begin{pmatrix}
-3851 & -33591/4\\
-33591/4&-289811/16
\end{pmatrix}.
\]
For a trial eigenvalue $z$ of this rescaled matrix, subtracting the trace times $z$ from $z^2$ and adding the determinant gives the characteristic polynomial
\[
p(z)=z^2+\frac{351427}{16}z-768320 .
\]
Since $p(34)=-163053/8$ and $p(-34)=-12111571/8$, both points lie between its two real roots. One measured eigenvalue therefore exceeds $34B_0$, and the other lies below $-34B_0$. If each rescaled sample has absolute error at most $17B_0$, the eigenvalue error is at most $2\cdot17B_0$. Both signs are then certain even without the fourth sample or a bound on the number of species. This conclusion concerns the signs of the surviving multiplicities. The sign of their weighted cubic sum is a separate question.

\subsubsection{Anomalies from Moments}

\noindent
For these finitely many free fermions with their specified coupling to geometry, the reconstructed twists and multiplicities give both anomaly coefficients,
\begin{equation}
\kappa=\sum_{\beta\in\mathcal S}\nu_\beta\beta,
\qquad
a_-=\frac2\pi\sum_{\beta\in\mathcal S}\nu_\beta\beta^3.
\label{eq:reconstructed-anomaly-traces}
\end{equation}
These formulas follow by regrouping the species sums in Eq.~\eqref{eq:multiplet} according to absolute twist. If we need only these two sums, we can bypass the step of finding individual twists. Instead, we build a matrix that advances the moment index by one. For $K>0$, let $\boldsymbol m=(m_0,\ldots,m_{K-1})^{\mathsf T}$, let $\boldsymbol{e}=(1,0,\ldots,0)^{\mathsf T}$ have $K$ entries, and form the shifted matrix $(H_{\mathrm{shift}})_{ij}=m_{i+j+1}$ for $0\leq i,j<K$. Solve $H \mathsf X_H=H_{\mathrm{shift}}$ for the $K\times K$ matrix $\mathsf X_H$. In the factorization of $H$, each summand is multiplied by its node when the moment index increases by one. In matrix form,
\[
H=V\operatorname{diag}(w_\beta)V^{\mathsf T},
\qquad
H_{\mathrm{shift}}=V\operatorname{diag}(w_\beta x_\beta)V^{\mathsf T}.
\]
Multiplying by $H^{-1}$ on the left and canceling the diagonal weights gives
\[
\mathsf X_H=V^{-\mathsf T}\operatorname{diag}(x_\beta)V^{\mathsf T},
\qquad V^{-\mathsf T}=(V^{\mathsf T})^{-1}.
\]
For each diagonal matrix here, the nodes are ordered by increasing $\beta\in\mathcal S$. The last equation says that $\mathsf X_H$ acts like multiplication by $x_\beta$ in the basis that diagonalizes it. A function of this matrix is obtained by applying the scalar function to each diagonal entry in that basis,
\[
f(\mathsf X_H)=V^{-\mathsf T}\operatorname{diag}\bigl(f(x_\beta)\bigr)V^{\mathsf T}.
\]
Since $V^{\mathsf T}\boldsymbol{e}$ has every entry equal to one and $\boldsymbol m^{\mathsf T}=\boldsymbol{e}^{\mathsf T}H$, it follows that
\begin{equation}
\boldsymbol m^{\mathsf T}f(\mathsf X_H)\boldsymbol{e}
=\sum_{\beta\in\mathcal S} w_\beta f(x_\beta)
\label{eq:twist-matrix-function}
\end{equation}
for every function $f$ analytic near the nodes. Choosing $f$ to compensate for the two-point normalization in the weights lets us evaluate both traces.
\\

\noindent
For $x=x_\beta$, Eq.~\eqref{eq:C} gives $C(\beta)=x(4-x)/(8\pi^2)$. With $I_K$ denoting the identity matrix, one further linear solve gives
\begin{equation}
\begin{aligned}
\mathsf X_H^2(4I_K-\mathsf X_H)^2\boldsymbol v&=\boldsymbol{e},\\
\kappa&=32\pi^4\boldsymbol m^{\mathsf T}\boldsymbol v,\qquad
a_-=16\pi^3\boldsymbol m^{\mathsf T}\mathsf X_H\boldsymbol v .
\end{aligned}
\label{eq:direct-anomaly-moments}
\end{equation}
Indeed, $32\pi^4w_\beta/[x_\beta^2(4-x_\beta)^2]=\nu_\beta\beta$, and the factor $x_\beta/(2\pi)$ converts this to $2\nu_\beta\beta^3/\pi$. Every $x_\beta$ lies strictly between zero and one, so both factors in the linear system are invertible. The entries of both moment matrices use only $m_0,\ldots,m_{2K-1}$.
\\

\noindent
For two twists, the matrix calculation can be performed by hand. With $p_0,p_1$ from Appendix~\ref{sec:spectrum-two-nodes}, the columns of $H_{\mathrm{shift}}$ are $(m_1,m_2)^{\mathsf T}$ and $(m_2,m_3)^{\mathsf T}$. The first is the second column of $H$. The recurrence writes the second as $-p_0$ times the first column of $H$ minus $p_1$ times its second column. Thus,
\[
\mathsf X_H=\begin{pmatrix}0&-p_0\\1&-p_1\end{pmatrix},
\qquad
\mathsf X_H^2=-p_1\mathsf X_H-p_0 I_2 .
\]
Writing the components of $\boldsymbol v$ as $v_0,v_1$, the two contractions in Eq.~\eqref{eq:direct-anomaly-moments} reduce to
\[
\boldsymbol m^{\mathsf T}\boldsymbol v=m_0v_0+m_1v_1,\qquad
\boldsymbol m^{\mathsf T}\mathsf X_H\boldsymbol v
=m_1v_0+m_2v_1 .
\]
The second identity uses $-p_0m_0-p_1m_1=m_2$. Each contraction therefore needs only a pair of measured moments once the linear system has been solved.
\\

\noindent
There is a scalar form of the matrix evaluation in Eq.~\eqref{eq:direct-anomaly-moments}. For a complex argument $v$ outside the spectrum of $\mathsf X_H$, namely the set of its eigenvalues $\{x_\beta:\beta\in\mathcal S\}$, define $\mathcal U(v)=\boldsymbol m^{\mathsf T}(v I_K-\mathsf X_H)^{-1}\boldsymbol{e}$. Eq.~\eqref{eq:twist-matrix-function} gives $\mathcal U(v)=\sum_{\beta\in\mathcal S} w_\beta/(v-x_\beta)$. Both $v=0$ and $v=4$ are regular, and $\mathcal U'(v)=-\sum_{\beta\in\mathcal S}w_\beta/(v-x_\beta)^2$, where the prime denotes differentiation in $v$. Partial fractions of $1/[x^2(4-x)^2]$ and $1/[x(4-x)^2]$ then give
\begin{equation}
\begin{aligned}
\kappa/\pi^4&=\mathcal U(4)-\mathcal U(0)
-2\mathcal U'(0)-2\mathcal U'(4),\\
a_-/\pi^3&=\mathcal U(4)-\mathcal U(0)-4\mathcal U'(4).
\end{aligned}
\label{eq:scalar-anomaly-moments}
\end{equation}
For example, the second combination weights a node $x$ by $1/(4-x)+1/x+4/(4-x)^2=16/[x(4-x)^2]$. The first weights it by $32/[x^2(4-x)^2]$. To obtain this last factor, multiply by the common denominator $x^2(4-x)^2$. The two simple poles supply $4x(4-x)$ and the two double poles supply $2[(4-x)^2+x^2]$. Their sum is $32$, independent of $x$. This reproduces the weights in Eq.~\eqref{eq:direct-anomaly-moments}, including for signed multiplicities.
\\

\noindent
For any finite $K>0$, a ratio of determinants gives the two traces directly from the measured moments. Define $A(v)=vH-H_{\mathrm{shift}}$, $d(v)=\det A(v)$ and the bordered determinant
\[
n(v)=-\det\!\begin{pmatrix}
A(v)&\boldsymbol m\\ \boldsymbol m^{\mathsf T}&0
\end{pmatrix}.
\]
The identities $H\boldsymbol e=\boldsymbol m$ and $H\mathsf X_H=H_{\mathrm{shift}}$ give $\mathcal U(v)=\boldsymbol m^{\mathsf T} A(v)^{-1}\boldsymbol m$. Subtracting $\boldsymbol m^{\mathsf T}A(v)^{-1}$ times the first $K$ rows from the last row leaves $(0,\ldots,0,-\mathcal U(v))$. Expansion along that row gives $\mathcal U=n/d$ and hence $\mathcal U'=(n'd-nd')/d^2$. Since $d(v)=\det(H)\prod_{\beta\in\mathcal S}(v-x_\beta)$ and $0<x_\beta<1$, the substitutions $v=0,4$ in Eq.~\eqref{eq:scalar-anomaly-moments} are regular even when the signed weights sum to zero.
\\

\noindent
We can also evaluate the two traces from the $2K$ separated values in Eq.~\eqref{eq:finite-sample-twist-moments}. The nodes are now $\cosh(2\beta h)$. Construct $\widetilde{\boldsymbol m}$ and $\widetilde{\mathsf X_H}$ by replacing each moment with its sampled counterpart. For $1<u<\cosh h$, set $B_h(u)=\ln(u+\sqrt{u^2-1})/(2h)$ and $F_h(u)=B_h(u)/[C(B_h(u))^2\sqrt{u^2-1}]$. At a sampled node $u=\cosh(2\beta h)$, these obey $B_h(u)=\beta$ and $\widetilde w_\beta F_h(u)=\nu_\beta\beta$. Thus, the two measured traces are
\[
\kappa=\widetilde{\boldsymbol m}^{\mathsf T}F_h(\widetilde{\mathsf X_H})\boldsymbol{e},
\qquad
a_-=\frac{2}{\pi}\widetilde{\boldsymbol m}^{\mathsf T}
B_h(\widetilde{\mathsf X_H})^2F_h(\widetilde{\mathsf X_H})\boldsymbol{e} .
\]
The matrix square root and logarithm use the branches real on this positive spectrum. For $K=0$, both traces vanish, and no matrix is required. These formulas apply to the stated finite Weyl family with its prescribed curved coupling.

\subsubsection{Error Bounds from Displacement Norm}

\noindent
Can an arbitrarily small odd signal at fixed separations conceal a finite anomaly? The cubic response and the separated correlator start at different powers of a small twist. To keep the former fixed while suppressing the latter, take $n$ identical copies of the three axial pairs with twists $(t,t,-2t)$, where $n\geq1$ is an integer, $t=t_0n^{-1/3}$, and $0<t_0<1/4$. The exponent $-1/3$ ensures that $nt^3=t_0^3$, while the extra factor $t^2$ in $nt^5=(nt^3)t^2$ tends to zero. The linear anomalies cancel within each copy, and Eq.~\eqref{eq:zero} gives $\kappa=0$ and $a_-=-24t_0^3/\pi$ for every $n$.
\\

\noindent
On any fixed compact set of separated cross ratios, each odd correlator and every fixed-order coordinate derivative are $O(t^5)$ by Eq.~\eqref{eq:G-real-imag-main}. The entire odd signal is therefore of order $nt^5=t_0^5 n^{-2/3}$ or smaller as $n\to\infty$ through positive integers, although its anomaly stays finite. In particular, all fixed samples of the odd correlator approach their vacuum values. Adding the displacement norms of the three pairs in each copy and summing over all $n$ copies gives
\[
n\big[4C(t)+2C(2t)\big]
=\frac{24}{\pi^2}\big(t_0^2n^{1/3}-3t_0^4n^{-1/3}\big).
\]
At any fixed precision and any fixed set of separated configurations, the signal can thus fall below the measurement error while the anomaly stays fixed. This argument holds when the configurations are kept away from collisions. It gives no uniform bound as two probes approach one another. Both the number of fields and the norm grow along this sequence. An independent upper bound on either quantity would exclude sufficiently large members of this family.
\\

\noindent
Even perfect knowledge of $Y$ cannot tell us how the theory couples to a curved surface or which additional contributions appear only when points coincide. For instance, adding either intrinsic determinant of Sec.~\ref{sec:intrinsic-main} leaves $Y$ unchanged while shifting $a_-$ by $\pm24/\pi$. Thus, reconstructing this specified finite spectrum is consistent with the failure of separated correlators to determine the anomaly of a general surface defect.
\\

\noindent
The example with many small twists hides a finite cubic sum at the cost of a growing displacement norm. In this norm, the positive contributions of opposite twists add. At each absolute twist, the magnitude of the signed count can be no larger than the total number of species with that twist. Bounding the norm therefore limits how much of the cubic sum can remain hidden. For the independent free species considered here, the measured Cartesian norm is $C_D=\sum_{j=1}^N C(|\alpha_j|)$. On the regular branch, $C(\beta)=2\beta^2(1-\beta^2)/\pi^2\geq3\beta^2/(2\pi^2)$, so $\sum_{\beta\in\mathcal S}|\nu_\beta|\beta^2\leq2\pi^2 C_D/3$.
\\

\noindent
We can therefore control the error of a polynomial approximation to the rational weight $1/[x(4-x)^2]$ entering $a_-$. A uniform approximation of this rational weight alone is impossible at $x=0$. What matters is the error after multiplication by the mode weight $w_\beta$. At small $\beta$, $w_\beta$ contains five powers of $\beta$, of which two compensate the pole $1/x=1/(4\beta^2)$. Two more powers can be summed using $C_D$. The remaining factor of $\beta$ explains why a weighted approximation is sufficient.
\\

\noindent
To use this even measurement, define $d(x)=x(4-x)^2/9$ for $0\leq x\leq1$. It satisfies $x\leq d(x)\leq1$, since $(4-x)^2\geq9$, $d(1)=1$, and $9d'(x)=(4-x)(4-3x)>0$.
\\

\noindent
For each integer $j\geq0$, let $T_j$ be the Chebyshev polynomial of the first kind, defined by $T_j(\cos\theta)=\cos(j\theta)$ for $0\leq\theta\leq\pi$. The cosine addition rule gives
\[
T_0(s)=1,\quad T_1(s)=s,\quad
T_{j+1}(s)=2sT_j(s)-T_{j-1}(s),\qquad j=1,2,\ldots .
\]
The recurrence shows that $T_j$ is a polynomial of degree $j$ with the parity of $j$. Its usefulness here is that $|T_j(s)|\leq1$ throughout $[-1,1]$ even for large $j$. For each integer $n\geq1$, form the polynomials
\[
R_n(u)=\frac{(-1)^n T_{2n+1}(\sqrt u)}
{(2n+1)\sqrt u},\qquad
P_n(x)=\frac{1-R_n(d(x))}{9d(x)}
=\sum_{k=0}^{3n-3}p_{nk}x^k .
\]
For $0<u\leq1$, take the nonnegative square root and extend to $u=0$ by continuity. Differentiating $T_j(\cos\theta)=\cos(j\theta)$ gives $T_j'(\cos\theta)\sin\theta=j\sin(j\theta)$. Evaluating at $\theta=\pi/2$, we see that $T_{2n+1}$ is odd and $T'_{2n+1}(0)=(-1)^n(2n+1)$, so $R_n$ is a polynomial of degree $n$ with $R_n(0)=1$. The constant term of $1-R_n(u)$ vanishes, so dividing by $u$ leaves degree $n-1$. Substituting the cubic $u=d(x)$ and dividing by nine in $P_n$ gives a polynomial of degree $3n-3$.
\\

\noindent
The measured moments $m_k=Y^{(2k+1)}(0)$ for $k=0,\ldots,3n-3$ are available at the single separated cross ratio $z=\ii$. Defining $a_-^{(n)}=16\pi^3\sum_{k=0}^{3n-3}p_{nk}m_k$ and using $16\pi^3 w_\beta/[x_\beta(4-x_\beta)^2]=2\nu_\beta\beta^3/\pi$ gives
\begin{equation}
\begin{aligned}
a_- - a_-^{(n)}
&=\frac2\pi\sum_{\beta\in\mathcal S}
\nu_\beta\beta^3 R_n(d(x_\beta)),\\
|a_- - a_-^{(n)}|
&\leq\frac{2\pi C_D}{3(2n+1)} .
\end{aligned}
\label{eq:bounded-norm-separated-estimator}
\end{equation}
For the bound, $|T_{2n+1}(\sqrt d)|\leq1$ and $x\leq d(x)$ give $\sqrt{x}|R_n(d(x))|\leq1/(2n+1)$. Writing the last power of $\beta$ as $\sqrt{x_\beta}/2$ gives the explicit estimate
\[
|a_--a_-^{(n)}|
\leq\frac{1}{\pi}\sum_{\beta\in\mathcal S}
|\nu_\beta|\beta^2\sqrt{x_\beta}\,|R_n(d(x_\beta))|
\leq\frac{1}{\pi(2n+1)}\sum_{\beta\in\mathcal S}|\nu_\beta|\beta^2 .
\]
The norm bound on the sum gives the second line of Eq.~\eqref{eq:bounded-norm-separated-estimator}.
The constant is sharp for this estimator. For a single positive-chirality Weyl fermion with $\beta\to1/2$ from below, $d(x_\beta)\to1$, $|R_n(1)|=1/(2n+1)$, and $2\beta^3/[\pi C(\beta)]\to2\pi/3$.
For $n=1$, the polynomial $T_3(z)=4z^3-3z$ gives $P_1=4/27$. The estimate is then $a_-^{(1)}=64\pi^3 Y'(0)/27$, and its absolute error is bounded by $2\pi C_D/9$, with the ratio of error to $C_D$ approaching $2\pi/9$ at the upper endpoint. Therefore, $|Y'(0)|>3C_D/(32\pi^2)$ certifies that $a_-$ has the sign of this single measured slope.
The general bound holds independently of the smallest twist and the number of species, using derivatives through order $6n-5$. If the measured moments have absolute errors at most $\epsilon_k$ for $k=0,\ldots,3n-3$, their additional contribution to the error is at most $16\pi^3\sum_{k=0}^{3n-3}|p_{nk}|\epsilon_k$.
\\

\noindent
For finite measurements, take the values $\widehat Y(jh)$ at positive odd integers $j\leq6n-5$ with spacing $h>0$ and absolute error at most $\epsilon$, and extend them by oddness. For $k=0,\ldots,3n-3$ and $\ell=2k+1$, use the centered difference $\widehat m_k(h)$ and the following error in the preceding estimate,
\[
\begin{aligned}
\widehat m_k(h)&=(2h)^{-\ell}\sum_{j=0}^{\ell}(-1)^j\binom{\ell}{j}
\widehat Y((\ell-2j)h),\\
\epsilon_k&=\frac{3 C_D}{8\pi^2}
\left[\left(\frac{\sinh h}{h}\right)^\ell-1\right]+\epsilon h^{-\ell}.
\end{aligned}
\]
The first term bounds the spacing error uniformly in the number of species. For a fixed derivative order $\ell$, the expansion $\sinh h=h+h^3/6+O(h^5)$ gives $[\sinh(h)/h]^\ell-1=\ell h^2/6+O(h^4)$ as $h\to0^+$. The second term accounts for the amplification of sample errors when nearby values are subtracted. For instance, at $k=0$, oddness gives $\widehat m_0(h)=\widehat Y(h)/h$, so even the first derivative amplifies the absolute sample error by $1/h$.
\\

\noindent
To derive these two error terms, observe that a shift by $\pm h$ multiplies $\exp(\lambda y)$ by $\exp(\pm\lambda h)$. Applying the binomial theorem to the positive exponential at $y=0$ gives
\[
\frac{1}{(2h)^\ell}\sum_{j=0}^{\ell}(-1)^j
\binom{\ell}{j}e^{(\ell-2j)\lambda h}
=\left(\frac{e^{\lambda h}-e^{-\lambda h}}{2h}\right)^\ell .
\]
Changing $\lambda$ to $-\lambda$ reverses the sign for odd $\ell$. Taking half the difference therefore gives $[\sinh(\lambda h)/h]^\ell$ on $\sinh(\lambda y)$ at $y=0$ for odd $\ell$, in place of the exact derivative $\lambda^\ell$. The series $\sinh x/x=\sum_{r=0}^\infty x^{2r}/(2r+1)!$ for real $x\ne0$ gives $1\leq\sinh(\lambda h)/(\lambda h)\leq\sinh(h)/h$ for $0<\lambda=2\beta<1$. Since $\lambda^\ell\leq1$ and $C$ increases on the positive branch, the sum of the absolute mode weights is bounded by $\sum_{\beta\in\mathcal S}|\nu_\beta|C(\beta)^2\leq C(1/2)C_D=3C_D/(8\pi^2)$, using its continuous endpoint value. The absolute binomial coefficients sum to $2^\ell$, giving a sample-error bound of $\epsilon h^{-\ell}$ even when two terms use the same measured value.
\\

\noindent
For $n=1$, the two sources of measurement error compete directly. Combining the bounds gives
\[
\left|a_--\frac{64\pi^3}{27}\frac{\widehat Y(h)}h\right|
\leq\frac{2\pi C_D}{9}+\frac{64\pi^3}{27}
\left[\frac{3C_D}{8\pi^2}\left(\frac{\sinh h}{h}-1\right)
+\frac{\epsilon}{h}\right].
\]
For $C_D>0$ and fixed $\epsilon>0$, the leading small-$h$ expression inside the brackets is $C_D h^2/(16\pi^2)+\epsilon/h$. Its derivative vanishes at $h=(8\pi^2\epsilon/C_D)^{1/3}$. When this spacing is small compared with one, it gives a practical scale at which to sample. Decreasing the spacing far below this scale amplifies measurement errors, while the first term $2\pi C_D/9$ remains even for an exact derivative.

\subsubsection{Sign Test at One Separated Configuration}

\noindent
Given the displacement norm, a single measurement of sufficiently large magnitude at distinct points fixes the sign of $a_-$ without a slope measurement. This test works for any number of twists. Species with opposite twists and the same chirality can cancel in both odd measurements. Each species with nonzero twist still contributes a positive weight to the norm. Dividing by that weight lets us bound the error for one species before summing over the whole multiplet. Fix $h>0$ and set $B=1/2$. For one Weyl species of positive chirality and positive twist $\beta$, its contributions to $a_-$ and $Y(h)$ per unit displacement norm are, respectively,
\[
f(\beta)=\frac{2\beta^3}{\pi C(\beta)}
=\frac{\pi\beta}{1-\beta^2},
\qquad
g_h(\beta)=C(\beta)\sinh(2h\beta).
\]
Use the continuous endpoint values $f(0)=g_h(0)=0$, $f(B)=2\pi/3$ and $g_h(B)=3\sinh(h)/(8\pi^2)$ in the definitions of $M_h$ and $t_h$ below. These constants give the bound in the second line,
\begin{equation}
\begin{aligned}
M_h&=\max_{0\leq u\leq B}
\frac{f(u)g_h(B)-f(B)g_h(u)}{f(B)+f(u)},\qquad
t_h=\frac{g_h(B)-M_h}{f(B)},\\
|Y(h)-t_h a_-|&\leq M_h C_D .
\end{aligned}
\label{eq:one-separated-value-bound}
\end{equation}
To obtain the second line, observe that $g_h(\beta)/f(\beta)=(2/\pi^3)[\beta(1-\beta^2)]^2\sinh(2h\beta)/\beta$ increases on $(0,B)$. Both factors depending on $\beta$ increase there, since $1-3\beta^2>0$ and the series for $\sinh(2h\beta)/\beta$ has positive coefficients in $\beta^2$. To understand the choice of $M_h$, imagine approximating $g_h$ by a multiple of $f$. We want the error to stay between $-M_h$ and $M_h$ for every twist. Choose the slope $t_h$ so that $g_h(B)-t_h f(B)=M_h$. Imposing the opposite inequality at any $u$, namely $g_h(u)-t_h f(u)\geq-M_h$, requires
\[
M_h[f(B)+f(u)]\geq f(u)g_h(B)-f(B)g_h(u).
\]
The maximum in Eq.~\eqref{eq:one-separated-value-bound} is precisely the smallest number that satisfies all these inequalities. The reverse inequality follows from the monotonicity of $g_h/f$ and the increase of $f$,
\[
g_h(\beta)-t_h f(\beta)
\leq f(\beta)\left[\frac{g_h(B)}{f(B)}-t_h\right]
=M_h\,\frac{f(\beta)}{f(B)}\leq M_h .
\]
Each species with $\beta=|\alpha_j|>0$ contributes its sign $\chi_j\operatorname{sgn}(\alpha_j)$ times $C(\beta)[g_h(\beta)-t_h f(\beta)]$ to the difference, so the triangle inequality gives Eq.~\eqref{eq:one-separated-value-bound}.
\\

\noindent
The increasing ratio $g_h/f$ makes the numerator in the maximum positive for $0<u<B$. The maximum is strictly smaller than $g_h(B)$, since $f(u)/[f(B)+f(u)]\leq1/2$ and $g_h(u)\geq0$. Thus, $0<M_h<g_h(B)$ and $t_h$ is positive. If a measured value $\widehat Y(h)$ has absolute error at most $\epsilon$, then $|\widehat Y(h)|>M_h C_D+\epsilon$ guarantees that $a_-$ has its sign. At $z=2\ii$, one has $h=\ln 2$ and $Y(h)=-4\operatorname{Im}G_{\rm tot}(2\ii)$. An explicit sign criterion at this cross ratio follows from two analytic bounds on the sharp variational threshold,
\[
\frac{9}{32\pi^2}\frac{96-25\sqrt2}{336}
\ \leq\ M_{\ln 2}\ <\ \frac{27}{512\pi^2}.
\]
To obtain them, write $q=2u\in[0,1]$, $x=f(u)/f(B)=3q/(4-q^2)$, and $y=g_h(u)/g_h(B)$ with $h=\ln2$. The function to maximize in units of $g_h(B)=9/(32\pi^2)$ is $(x-y)/(1+x)$. At $u=1/4$, one has $x=2/5$ and $y=5\sqrt{2}/48$, which give the lower bound.
\\

\noindent
For the upper bound, write the normalized response of one species as
\[
y=\frac{q^2(4-q^2)\sinh(hq)}{3\sinh h}.
\]
Here, $\sinh h=3/4$, and integrating $2/(1-s^2)=2\sum_{j=0}^{\infty}s^{2j}$ from $s=0$ to $s=1/3$ gives $\ln[(1+1/3)/(1-1/3)]=\ln2$. The first two terms of $\ln2=2\sum_{j=0}^{\infty}(1/3)^{2j+1}/(2j+1)$ give $\ln2>56/81$. Define $a_0=224/243$. Then, $y\geq (a_0/3)q^3(4-q^2)$, since $\sinh(hq)\geq hq$. After multiplying by the positive denominator $4-q^2$, the inequality $(x-y)/(1+x)<3/16$ follows from
\[
P(q)=\frac{3}{16}(4+3q-q^2)-3q+\frac{a_0}{3}q^3(4-q^2)^2>0 .
\]
To check the sign by finite algebra, use $q=v+t/2$ with $0\leq t\leq1$ and $v=0$ or $1/2$. The Bernstein polynomials of degree seven are $B_{k,7}(t)=\binom7k t^k(1-t)^{7-k}$ for $k=0,\ldots,7$. They are nonnegative on $[0,1]$ and sum to $[t+(1-t)]^7=1$. Consequently, $P(v+t/2)=\sum_{k=0}^7 b_k(v)B_{k,7}(t)$ is a weighted average of its coefficients, which are
\[
b_k(v)=\sum_{j=0}^k
\frac{\binom{k}{j}}{\binom{7}{j}}\,
\frac{P^{(j)}(v)}{2^j j!},\qquad k=0,\ldots,7 .
\]
To see this, use the exact Taylor expansion $P(v+t/2)=\sum_{j=0}^7 P^{(j)}(v)t^j/(2^j j!)$, where $P^{(j)}$ denotes the $j$th derivative and $P^{(0)}=P$. For $j=0,\ldots,7$, the binomial theorem gives
\[
t^j=t^j[t+(1-t)]^{7-j}
=\sum_{k=j}^{7}\frac{\binom{7-j}{k-j}}{\binom7k} B_{k,7}(t)
=\sum_{k=j}^{7}\frac{\binom{k}{j}}{\binom7j}B_{k,7}(t).
\]
Substitution of the displayed polynomial gives
\[
\min_{0\leq k\leq7} b_k(0)=b_6(0)=\frac{17}{15552},
\qquad
\min_{0\leq k\leq7} b_k(1/2)=b_0(1/2)=\frac{127}{5184}.
\]
Both minima are positive, and the basis functions are nonnegative with sum one, proving the bound on both halves of the interval. Consequently, $|\widehat Y(\ln2)|>27 C_D/(512\pi^2)+\epsilon$ suffices to determine the sign of $a_-$.
\\

\noindent
To see this criterion at work, consider the three axial pairs with left twists $(1/6,1/6,-1/3)$ again. Put $v=(\ln2)/3$, so $2\beta h$ equals $v$ or $2v$ at $h=\ln2$. The norm adds the contributions of all six fields with positive signs. In $Y$, the last pair has negative signed multiplicity. Consequently,
\[
\begin{aligned}
C_D&=\frac{4\cdot35+2\cdot128}{648\pi^2}
=\frac{396}{648\pi^2},\\
Y(\ln2)&=\frac{4900\sinh v-32768\sinh(2v)}{648^2\pi^4},\\
-\frac{\pi^2Y(\ln2)}{C_D}
&=\frac{(65536\cosh v-4900)\sinh v}{648\cdot396}.
\end{aligned}
\]
The last line uses $\sinh(2v)=2\sinh v\cosh v$. Since $(5/4)^3<2$, we have $\exp(v)>5/4$. Both $(r-r^{-1})/2$ and $(r+r^{-1})/2$ increase for $r>1$, so $\sinh v>9/40$ and $\cosh v>41/40$. The normalized negative signal therefore satisfies
\[
-\frac{\pi^2Y(\ln2)}{C_D}>
\frac{(65536\cdot41/40-4900)\,9/40}{648\cdot396}
=\frac{77843}{1425600}>\frac{27}{512}.
\]
Thus, a single separated value and the norm suffice to certify $a_-<0$ in this example. The direct calculation gives $a_-=-1/(9\pi)$. To allow for measurement errors, note that the last two fractions differ by $21319/11404800>2/1200$. If $C_D$ is exact and $\epsilon\leq C_D/(1200\pi^2)$, even a shift of the sample toward zero by $\epsilon$ leaves enough margin for the additional $\epsilon$ in the sign criterion.
\\

\noindent
The optimality of the one-value threshold in Eq.~\eqref{eq:one-separated-value-bound} can be seen with two absolute twists. Take $n_+$ positive contributions at twist $b$ and $n_-$ negative contributions at twist $c$, where $0<c<b<B$ and $n_+,n_-$ are positive integers. By Eq.~\eqref{eq:reconstructed-anomaly-traces}, $a_-=0$ precisely when $n_+b^3=n_-c^3$. Let $p=n_+ C(b)/C_D$ be the fraction of the norm carried by the positive group. Cancellation requires $p f(b)=(1-p)f(c)$, so $p=f(c)/[f(b)+f(c)]$. Substitution in $Y(h)/C_D=p g_h(b)-(1-p)g_h(c)$ gives
\[
\frac{Y(h)}{C_D}
=\frac{f(c)g_h(b)-f(b)g_h(c)}{f(b)+f(c)} .
\]
Let $u_*$ be a maximizer in the definition of $M_h$ in Eq.~\eqref{eq:one-separated-value-bound}. It lies in $(0,B)$ because the numerator vanishes at both endpoints and $g_h/f$ increases strictly. Take $b\to B^-$, choose rational ratios $0<n_+/n_-<1$ tending to $(u_*/B)^3$ along the sequence, and set $c=b(n_+/n_-)^{1/3}$. Every multiplet has exactly zero cubic trace, and its normalized signal tends to $M_h$ by continuity. Reversing all signs gives the opposite limiting signal. Thus, any smaller universal threshold would assign a sign to some multiplets with zero cubic anomaly.
\\

\noindent
The linear anomaly $\kappa$ is harder to determine. A collection of weak twists can have a fixed linear sum even as the sum of their squares tends to zero. Choose $0<t_0<1/2$ and $n$ positive-chirality Weyl species all at twist $t_0/n$. Let $n\to\infty$ through positive integers, keeping $t_0$ fixed. Their gravitational anomaly is $t_0$, while their total displacement norm $nC(t_0/n)$ tends to zero as $O(n^{-1})$. Their odd signal and each fixed-order derivative on a compact separated set are $O(n^{-4})$ by Eq.~\eqref{eq:G-real-imag-main}.
\\

\noindent
Even knowing the norm exactly does not resolve the problem. To hold the total norm fixed, add two species of opposite chirality and identical twist $\gamma_n$. Choose $0<\gamma_*<1/2$ and fix the positive norm $C_*=2C(\gamma_*)$. For sufficiently large $n$, the strictly increasing function $C$ admits $0<\gamma_n<\gamma_*$ satisfying $2C(\gamma_n)=C_*-nC(t_0/n)$. These two species cancel from $Y$, $\kappa$ and $a_-$, and the full multiplet has norm $C_*$. Its separated odd-data approach matches the two-species theory at $\gamma_*$, which has the same $C_*$ and $\kappa=0$, while the sequence's gravitational anomaly remains $t_0$. The uniform estimate for $a_-$ in Eq.~\eqref{eq:bounded-norm-separated-estimator} and this loss of uniformity for $\kappa$ both refer to the free Weyl family with its fixed geometrical coupling.

\subsection{Separated Chirality with Vanishing Anomaly Traces}
\label{sec:quintet-main}

\noindent
Exact knowledge of the two anomaly coefficients in Eq.~\eqref{eq:reconstructed-anomaly-traces} fixes only the linear and cubic sums of signed twists. We can now reverse the inference. If both sums vanish, can a measurement at distinct points still distinguish opposite twist orientations? At weak twist, the first candidate for a surviving signal is the fifth power. We construct a family in which that power survives, then check the sign over the full open branch. Consider five axial Dirac pairs with integer charges $q_j$ and twists $q_jt$, where $j=1,\ldots,5$, $t\in\mathbb R$, and $|q_jt|<1/2$ for every pair. For the selected flavor symmetry $\mathrm{U}(1)$, the group of complex phases of unit modulus, the left and right Weyl fields in pair $j$ have charges $q_j$ and $-q_j$, respectively, and twists $q_jt$ and $-q_jt$. We choose the charges to satisfy
\begin{equation}
S_m=\sum_{j=1}^5q_j^m,\qquad m=1,2,\ldots,
\qquad S_1=S_3=0.
\end{equation}
The selected $\mathrm{U}(1)$ cubic and mixed gauge--gravitational anomalies are proportional to $2S_3$ and $2S_1$, respectively. To see their full effect on the surface, let $x_F=F_{\mathrm{reg}}/(2\pi)$ be the regular curvature of this selected background, normalized for unit charge, with $F_{\mathrm{reg}}$ its nonsingular field-strength two-form. In Eq.~\eqref{eq:poly}, the left member uses $(x_F,\alpha)\mapsto(q_jx_F,q_jt)$, while the right member reverses both charges and the chirality. The terms $\alpha x_F^2$, $\alpha^2x_F\mathsf n$ and $\alpha^3\mathsf n^2$ each acquire the factor $q_j^3$ for the left member, whereas the curvature term linear in $\alpha$ acquires $q_j$. Reversing the sign of $q_j$ and the chirality together leaves each term invariant. Summing the five pairs gives
\begin{align*}
I_{4,\mathrm{tot}}^{\mathrm{rel}}
&=S_3\left(t x_F^2+t^2x_F\mathsf n
+\frac{t^3}{3}\mathsf n^2\right)\\
&\quad-\frac{tS_1}{12}\left[p_1(T\Sigma)+\mathsf n^2\right]=0.
\end{align*}
Here, $\mathsf n=e(N\Sigma)$ is the normal Euler class and $p_1(T\Sigma)$ is the first Pontryagin class of the tangent bundle. The polynomial vanishes for arbitrary regular curvature of this selected $\mathrm{U}(1)$ and for arbitrary tangent and normal curvatures. In particular, $\kappa=a_-=0$. Other independent flavor backgrounds are held at zero.

\subsubsection{First Nonzero Twist Power}
\label{sec:quintet-expansion}

\noindent
For one axial pair, the two Weyl fields contribute equally to $J=-\operatorname{Im}G(2\ii)$. The five pairs therefore give
\begin{equation}
J_{\mathrm{tot}}(t)
=\frac2{\pi^4}\sum_{j=1}^5(q_jt)^4
[1-(q_jt)^2]^2\sinh(2q_jt\ln2).
\end{equation}
Write $L=\ln2$ and retain the polynomial $[1-(q_jt)^2]^2=1-2q_j^2t^2+q_j^4t^4$. For $j=1,\ldots,5$, set $z_j=q_jt$. Multiplication by the series $\sinh(2Lz_j)=\sum_{r=0}^\infty(2Lz_j)^{2r+1}/(2r+1)!$ gives
\[
\begin{aligned}
z_j^4(1-z_j^2)^2\sinh(2Lz_j)
&=2Lz_j^5+\left(\frac{(2L)^3}{6}-4L\right)z_j^7\\
&\quad+\left(\frac{(2L)^5}{120}-\frac{(2L)^3}{3}+2L\right)z_j^9
+O(z_j^{11}).
\end{aligned}
\]
Summing and restoring the common normalization gives, as $t\to0$ from either side at fixed charges,
\begin{align}
J_{\mathrm{tot}}(t)
&=\frac{4L}{\pi^4}S_5t^5
+\frac{\frac83L^3-8L}{\pi^4}S_7t^7\nonumber\\
&\quad+\frac{\frac8{15}L^5-\frac{16}3L^3+4L}{\pi^4}S_9t^9
+O(t^{11}).
\label{eq:quintet-higher-expansion}
\end{align}
The fifth power probes the first odd power sum left free by the anomaly constraints. The seventh and ninth powers probe additional sums without changing those constraints.
\\

\noindent
Define the elementary symmetric polynomials by $e_0=1$ and
\[
e_k=\sum_{1\leq j_1<\cdots<j_k\leq5}
q_{j_1}\cdots q_{j_k},\qquad k=1,\ldots,5.
\]
Set $Q_5(X)=\prod_{j=1}^5(X-q_j)=\sum_{k=0}^5(-1)^ke_kX^{5-k}$. For $|X|>\max_{1\leq j\leq5}|q_j|$, the logarithmic derivative is
\[
\frac{XQ_5'(X)}{Q_5(X)}
=\sum_{j=1}^5\frac{1}{1-q_j/X}=5+\sum_{m=1}^\infty\frac{S_m}{X^m}.
\]
Multiplying by $Q_5(X)$ and matching coefficients of $X^{5-k}$ for $k=1,\ldots,5$ yields Newton's identities. The first gives $e_1=S_1$, and the third and fifth read
\begin{align}
S_3-e_1S_2+e_2S_1-3e_3&=0,\nonumber\\
S_5-e_1S_4+e_2S_3-e_3S_2+e_4S_1-5e_5&=0.
\end{align}
Since $S_1=S_3=0$, we obtain $e_1=e_3=0$ and $S_5=5e_5=5\prod_{j=1}^5 q_j$. Hence,
\begin{equation}
J_{\mathrm{tot}}(t)
=\frac{20\ln2}{\pi^4}
\left(\prod_{j=1}^5q_j\right)t^5+O(t^7).
\label{eq:quintet-small-main}
\end{equation}
This also explains why five is the smallest number of axial pairs for the effect within this free family. With at most four pairs, append zeros to make a quartet. The conditions $S_1=S_3=0$ set $e_1=e_3=0$ in its charge polynomial, leaving only even powers. Nonzero roots then occur in opposite pairs, so their entire separated odd signal cancels. With five pairs, the constant term $-e_5$ in the degree-five polynomial can obstruct this pairing.
\\

\noindent
Every quintet satisfying the two anomaly constraints has a nonzero fifth-order response if all five charges are nonzero. One such charge assignment is $(1,5,-7,-8,9)$~\cite{Batra:2005rh}, whose product is $2520$. The sums cancel since $1+5+9=7+8$ and $1^3+5^3+9^3=7^3+8^3=855$. Its largest absolute charge is nine, so the regular branch extends over $0<|t|<1/18$. Eq.~\eqref{eq:quintet-small-main} establishes the sign near the origin. A separate argument is needed at finite twist.

\subsubsection{Opposite Signs throughout Regular Branch}
\label{app:opposite-signs-throughout-regular-branch}

\noindent
To test whether the separated measurement in Sec.~\ref{sec:separated-quintet-main} works throughout the branch, first consider the slope on the imaginary cross-ratio axis. Differentiate Eq.~\eqref{eq:Y-main} with respect to $y$, holding $t$ fixed. For one axial pair, differentiating Eq.~\eqref{eq:finite-sinh-main} gives $Y'(0)=4\alpha C(\alpha)^2$. The quintet therefore has
\[
Y'(0)=\frac{16t^5}{\pi^4}
\left(S_5-2t^2S_7+t^4S_9\right).
\]
For $(1,5,-7,-8,9)$, the power sums are
\[
S_5=12600,\qquad S_7=1940400,\qquad S_9=214802280.
\]
Hence,
\begin{equation}
Y'(0)=\frac{16t^5}{\pi^4}
\left[12600-3880800t^2+214802280t^4\right].
\label{eq:quintet-derivative-main}
\end{equation}
Let $u=t^2$ and denote the bracket by $Q(u)$. On $0\leq u\leq1/324$,
\[
\begin{aligned}
Q'(u)&=-3880800+429604560u\leq-2554860<0,\\
Q(1/324)&=\frac{144095}{54}>0.
\end{aligned}
\]
Thus, the bracket stays positive and $Y'(0)$ has the sign of $t$ throughout $0<|t|<1/18$. This slope measures the response to varying a separated configuration around $z=\ii$. The odd correlator at $z=\ii$ vanishes because each term in Eq.~\eqref{eq:finite-sinh-main} is odd in $y$.
\\

\noindent
A fixed pair of separated configurations also distinguishes the two twist orientations throughout the branch. Write $G_{\mathrm{tot}}(z;t)$ and $Y_t(y)$ for the quintet observables at fixed $t$. For any real $y$, the two cross ratios $z=\ii\exp(y)$ and $\bar z=-\ii\exp(y)$ describe reflected configurations, and Eq.~\eqref{eq:Y-main} gives
\begin{align}
\mathscr R_t(y)
&=\frac{G_{\mathrm{tot}}(-\ii\exp(y);t)
-G_{\mathrm{tot}}(\ii\exp(y);t)}{2\ii}
=2\exp(-3y)Y_t(y),\nonumber\\
\mathscr R_t(y)&=2Y'_t(0)y+O(y^2),\qquad y\to0.
\label{eq:quintet-finite-reflection}
\end{align}
To determine its sign at finite $y$, put $v=2ty$ and $A_q(u)=q^5(1-q^2u)^2$ for positive absolute charge $q$ and $u=t^2$. Eq.~\eqref{eq:finite-sinh-main} gives
\begin{equation}
Y_t(y)=\frac{8t^4}{\pi^4}\left[
\sum_{q\in\{1,5,9\}} A_q(u)\frac{\sinh(qv)}{q}
-\sum_{q\in\{7,8\}} A_q(u)\frac{\sinh(qv)}{q}\right].
\end{equation}
For $v>0$, the function $H_v(q)=\sinh(qv)/q=\sum_{r=0}^{\infty}q^{2r}v^{2r+1}/(2r+1)!$ increases strictly for $q>0$. In particular,
\[
A_7(u)H_v(7)+A_8(u)H_v(8)
<[A_7(u)+A_8(u)]H_v(9).
\]
The $q=1,5$ terms are positive, so it suffices to show that $A_9>A_7+A_8$ on the branch.
\\

\noindent
For $q=7,8$, the ratio $A_q/A_9$ increases with $u$ since $(1-q^2u)/(1-81u)$ has derivative $(81-q^2)/(1-81u)^2>0$. At the upper endpoint of the closed interval $0\leq u\leq1/324$, direct substitution gives
\[
(A_9-A_7-A_8)(1/324)
=\frac{9^5(243)^2-7^5(275)^2-8^5(260)^2}{324^2}
=\frac{11819}{1944}>0.
\]
Hence, the positive $q=9$ term exceeds both negative terms combined throughout the branch. By oddness in $v$, $\mathscr R_t(y)$ has the sign of $ty$ for every $y\ne0$.
\\

\noindent
In particular, choosing $y=\ln 2$ gives $\mathscr R_t(\ln 2)=J_{\mathrm{tot}}(t)$ at the same cross ratio $z=2\ii$ for every $0<|t|<1/18$. The two defects with parameters $t$ and $-t$ have the same absolute twists. Their relative anomaly polynomials vanish for the selected flavor symmetry, and their parity-even coefficients agree because these depend only on even powers of the twists. Their responses at this fixed configuration have opposite nonzero signs, even though both have $\kappa=a_-=0$.
\\

\noindent
Together with the intrinsic examples, this result shows what each measurement misses. For the surface fermions, coincident pairs carry an anomaly invisible at distinct points. For these five bulk pairs, a signal at distinct points survives the cancellation of both anomaly coefficients.

\end{document}